\documentclass{article}
\usepackage[letterpaper,margin=1in,headheight=14pt]{geometry}
\usepackage[T1]{fontenc}
\usepackage{lmodern,microtype}
\usepackage{xcolor,natbib,enumitem}
\usepackage{amsmath,amssymb,amsthm,mathtools,booktabs}
\usepackage{fancyhdr}
\definecolor{inkblue}{RGB}{27,64,97}
\definecolor{teal}{RGB}{4,96,98}
\usepackage{tikz}
\usetikzlibrary{arrows.meta}
\usepackage[unicode,colorlinks=true,linkcolor=inkblue,citecolor=inkblue,
 urlcolor=inkblue,bookmarksnumbered=true,bookmarksopen=true,
 bookmarksopenlevel=0,bookmarksdepth=3,
 pdftitle={EFX Allocations Exist for Four Agents with Additive Goods},
 pdfauthor={Xiaolin Bu, Wentao He, Jiarong Jin, Biaoshuai Tao}]{hyperref}
\allowdisplaybreaks[2]
\setlist{topsep=4pt plus 1pt,itemsep=2pt plus 1pt,parsep=2pt plus 1pt}
\renewcommand{\subsectionmark}[1]{}
\newtheorem{theorem}{Theorem}
\newtheorem*{maintheorem}{Main Theorem}

\newtheorem{lemma}[theorem]{Lemma}
\newtheorem{proposition}[theorem]{Proposition}
\newtheorem{observation}[theorem]{Observation}
\newtheorem{corollary}[theorem]{Corollary}
\newtheorem{claim}{Claim}
\newtheorem{appclaim}[theorem]{Claim}

\theoremstyle{definition}
\newtheorem{definition}[theorem]{Definition}
\newtheorem{remark}[theorem]{Remark}

\title{EFX Allocations Exist for Four Agents with Additive Goods}
\author{%
  Xiaolin Bu\\
  Shanghai Jiao Tong University\\
  \texttt{lin\_bu@sjtu.edu.cn}\\
  \and
  Wentao He \\
  Shanghai Jiao Tong University \\
  \texttt{dlpt13@sjtu.edu.cn} \\
  \and
  Jiarong Jin \\
  Shanghai Jiao Tong University \\
  \texttt{jinjiarong@sjtu.edu.cn} \\
  \and
  Biaoshuai Tao \\
  Shanghai Jiao Tong University \\
  \texttt{bstao@sjtu.edu.cn} \\
}

\date{}

\begin{document}

\maketitle

\begin{abstract}
We study the fair division problem of indivisible goods with additive valuations.
We show that an EFX (envy-free up to any item) allocation always exists for four agents.
Our result is formally verified by Lean 4.
\end{abstract}

\setcounter{tocdepth}{2}
\tableofcontents

\newpage

\section{Introduction}
\label{sec:intro}

Fair division studies the allocation of resources among agents with heterogeneous preferences.
In a canonical setting, multiple goods are allocated to multiple agents, where each agent has her own valuation on subsets of goods.
Specifically, each agent's valuation is a monotone set function that assigns a value to each set of goods.
An important special case is \emph{additive valuation} where the function is additive: each agent's value on a set of goods is the sum of her values on individual goods in the set.

A central fairness criterion is \emph{envy-freeness} (EF)~\citep{foley1967resource,varian1974equity,heilmann2021no}, which requires that no agent prefer another agent's share to her own.
For divisible goods and additive valuations, giving each of \(n\) agents a \(1/n\) share of every good is envy-free, regardless of how the agents value the goods. 
For indivisible goods, envy-freeness cannot be guaranteed (even in the very special case when all agents assign unit value to every good, an envy-free allocation of all the goods exists only if their number is a multiple of \(n\).).

The indivisibility of goods has motivated several relaxations of
envy-freeness. An allocation is \emph{envy-free up to one good}
(EF1) if, whenever agent \(i\) envies agent \(j\), the removal of
some good from \(j\)'s bundle eliminates \(i\)'s
envy~\citep{budish2011combinatorial}. A complete EF1 allocation
always exists and can be computed in polynomial
time~\citep{Lipton04onapproximately}. A stronger notion,
\emph{envy-freeness up to any good}
(EFX)~\citep{gourves2014near,caragiannis2019unreasonable}, requires
that the envy disappear upon the removal of \emph{any} good from
\(j\)'s bundle. For additive valuations, the distinction is
particularly simple. EF1 bounds \(i\)'s envy by her value for the
most valuable good in \(j\)'s bundle, whereas EFX bounds it by her
value for the least valuable one.\footnote{Following
\citet{plaut2020almost}, we include goods of zero value to \(i\).
The definition of~\citet{caragiannis2019unreasonable} considers
only goods of positive value to \(i\).}

Whether an EFX allocation always exists when all goods must be
allocated has been a central question in discrete fair
division~\citep{procaccia2020perspective,amanatidis2023fair}.
For general monotone valuations, \citet{akrami2026counterexample}
recently answered this question in the negative. They constructed
an instance with three agents and eight goods that admits no
complete EFX allocation, even when all three valuations are
submodular.

For additive valuations, the existence question remains open for
an arbitrary number of agents. For two agents, existence follows
from the cut-and-choose procedure of~\citet{plaut2020almost}.
\citet{chaudhury2024efx} established existence for three agents.
This guarantee extends to any number of agents provided that
there are at most three distinct additive valuation
functions~\citep{hv2025efx}.

This left four agents with distinct additive valuations as the
first unresolved case. For four agents, \citet{berger2022almost}
proved that an EFX allocation exists with at most one good
unallocated. Complete EFX allocations were known to exist for up
to nine goods~\citep{alkassar2026complete} and, more recently,
for up to ten goods~\citep{li2026cycle}.


\subsection{Our Results}
In this paper, we consider additive valuations and  resolve the EFX existence problem for four agents. We show that \emph{every instance with four agents and nonnegative additive valuations admits a complete EFX allocation}
(Section~\ref{sec:main}).
Our result is formally verified by Lean~4~\citep{efxLean4}.
There is no restriction on the number of goods or on the number of distinct item values. 
Consequently, any counterexample to EFX existence for additive goods must involve at least five agents. 
Our result also separates goods and chores (items with disutilities or negative values) in the four-agent setting. 
For chores, EFX can fail even when the additive costs take only three distinct values~\citep{he2026chores}.

\subsection{Related Work}

We focus on EFX and refer the reader to the survey
of~\citet{amanatidis2023fair} for a broader discussion of fair division of
indivisible goods.

\paragraph{General monotone valuations.}
For two agents, the cut-and-choose argument of~\citet{plaut2020almost}
applies to arbitrary monotone valuations. For three agents, a restriction
on just one valuation can suffice. \citet{akrami2025efx} proved existence
when one agent has an additive valuation and the other two have arbitrary
monotone valuations. Their proof only requires the first agent's valuation
to be \emph{maximin share feasible}. That is, for any two bipartitions of
the same set of goods, the minimum of the two bundle values in the first
partition is at most the maximum of the two bundle values in the second.
\citet{alkassar2026compatible} extended this result to a compatibility
condition on two of the three valuations. Any maximin share feasible
valuation forms a compatible pair with any monotone valuation. Existence
also follows if one agent strictly prefers \(A\) to \(B\) whenever
\(|A|>|B|\)~\citep{akrami2026counterexample}.

For \(n\ge 3\) agents with arbitrary monotone valuations, the exact
threshold for guaranteed existence is \(n+4\) goods.
\citet{mahara2024extension} proved existence for at most \(n+3\) goods,
and \citet{cui2026threshold} extended this guarantee to \(n+4\) goods. For
every \(n\ge 3\) and \(m\ge n+5\), \citet{akrami2026counterexample}
constructed an instance with \(n\) agents and \(m\) goods admitting no
complete EFX allocation, even for weighted coverage valuations, a subclass
of submodular valuations. For four agents, eight goods therefore always
admit an EFX allocation, whereas nine goods suffice for nonexistence. The
computer-assisted proofs of~\citet{alkassar2026complete}
and~\citet{li2026cycle} established existence for additive valuations in
the first two cases beyond this threshold, namely nine and ten goods. 

\paragraph{Special cases of valuation functions.}
Several existence results allow arbitrarily many agents and goods but
restrict the number of distinct valuations. For identical monotone
valuations, a variant of the leximin solution yields an EFX
allocation~\citep{plaut2020almost}. With two types of agents, existence is
known for additive valuations~\citep{mahara2023existence} and, more
generally, for monotone valuations~\citep{mahara2024extension}. For
additive valuations, \citet{ghosal2025almost} proved existence when all
but two agents have the same valuation. This covers every four-agent
instance in which two agents have identical valuations. \citet{hv2025efx}
allowed three distinct additive valuations with arbitrarily many agents of
each type.

A different restriction concerns the entries of the additive valuation
matrix. \citet{amanatidis2021maximum} proved existence when at most two
distinct values occur in the entire matrix. For \emph{personalized
bi-valued} valuations, each agent \(i\) has her own pair of positive
values \(a_i,b_i\), and may assign either value to each good. EFX
allocations also exist in this
setting~\citep{jin2025pareto,byrka2026probing}.
\citet{gorantla2023multiset} proved existence for \emph{two types of
goods}. In this model, the goods admit a common partition into two
classes. Each agent values all goods in the same class equally, but agents
may disagree on which class is better.

Under \emph{restricted additive} valuations, each good \(g\) has a value
\(w_g>0\), and \(v_i(g)\in\{0,w_g\}\) for every agent \(i\). Here the
treatment of zero values matters. A complete allocation always exists
under the weaker definition of EFX that tests only the removal of goods
worth a positive amount to the comparing
agent~\citep{camacho2023generalized,barman2024parameterized,akrami2026share}.
Under the definition used in this paper, \citet{kaviani2026tale} proved
existence when at most two agents value each good positively. If all
\(w_g=1\), there is no need to bound the number of agents who value a
good. In fact, existence extends to nonadditive valuations with all
marginal gains in \(\{0,1\}\). \citet{babaioff2021fair} proved this under
submodularity, and \citet{bu2023efx} removed the submodularity assumption.

When at most two agents value each good positively, one can represent the
instance by a graph. Agents are vertices, goods are edges, and each
agent's valuation depends only on her incident edges.
\citet{christodoulou2023graphs} proved existence on simple graphs for
arbitrary monotone valuations. Allowing multiple goods for the same pair
of agents leads to the multigraph model studied
by~\citet{christodoulou2026multigraphs} and~\citet{afshinmehr2026graphs}.
The latter proved existence on arbitrary multigraphs for cancelable
valuations, which include additive valuations. In particular, the two
endpoints of an edge may assign it different positive values.

\paragraph{Approximate EFX.}
For \(0<\alpha\le 1\), an allocation \(X\) is \(\alpha\)-EFX if
\(v_i(X_i)\ge\alpha\,v_i(X_j\setminus\{g\})\) for every pair of distinct
agents \(i,j\) and every \(g\in X_j\). \citet{plaut2020almost} proved that
complete \(1/2\)-EFX allocations exist for subadditive valuations. In
fact, for these valuations, any partial \(1/2\)-EFX allocation can be
completed without decreasing any agent's utility while preserving
\(1/2\)-EFX~\citep[Section~3.2, full version]{garg2023approximating}. For
every \(\alpha>2^{-1/6}\), \citet{akrami2026counterexample} gave
subadditive instances admitting no complete \(\alpha\)-EFX allocation.

For additive valuations, \citet{amanatidis2020multiple} obtained a factor
of \((\sqrt{5}-1)/2\), and \citet{farhadi2021almost} obtained the same
guarantee using a Nash social welfare matching.
\citet{amanatidis2024pushing} proved a factor of \(2/3\) for at most seven
agents, and \citet{filos2026eight} extended this guarantee to eight
agents. \citet{kaviani2026tale} obtained a factor of \(1/\sqrt{2}\) for
restricted additive valuations, and \citet{afshinmehr2026approx}
established this guarantee for arbitrarily many agents with nonnegative
additive valuations.

Another relaxation, EF2X, requires envy to disappear after the removal of
\emph{any two} goods from the envied bundle. \citet{akrami2022restricted}
proved that complete EF2X allocations exist for restricted additive
valuations. For four agents, \citet{ashuri2025ef2x} proved the same
guarantee when three valuations are cancelable and the fourth is any
monotone valuation.

\paragraph{Partial EFX allocations.}
One can retain the exact EFX inequalities while leaving some goods
unallocated. For additive valuations, \citet{caragiannis2019envy} obtained
a partial EFX allocation with at least half the maximum Nash social
welfare attainable with all goods. More generally,
\citet{feldman2024optimal} showed that a partial \(\alpha\)-EFX allocation
can guarantee a \(1/(1+\alpha)\) fraction of the maximum Nash social
welfare and that this bound is tight.

One can also bound the number of unallocated goods directly. For monotone
valuations, \citet{chaudhury2021little} obtained a partial EFX allocation
with at most \(n-1\) unallocated goods in which no agent prefers the
entire set of unallocated goods to her own bundle. For \(n\ge 2\),
\citet{berger2022almost} reduced the bound to \(n-2\) for additive
valuations and to one good for four additive agents.
\citet{mahara2024extension} established the \(n-2\) bound for arbitrary
monotone valuations. For \(k\ge 2\) distinct additive valuations,
\citet{ghosal2025almost} bounded the number of unallocated goods by
\(k-2\). For restricted additive valuations, \citet{akrami2022restricted}
obtained a bound of \(\lfloor n/2\rfloor-1\) for \(n\ge 2\).

Allowing a small multiplicative loss yields sublinear bounds for additive
valuations. For fixed \(0<\varepsilon<1/2\), \citet{chaudhury2024rainbow}
introduced the rainbow cycle number to obtain a partial
\((1-\varepsilon)\)-EFX allocation with \(O((n/\varepsilon)^{4/5})\)
unallocated goods. \citet{akrami2025efx} improved this bound to
\(\widetilde{O}(\sqrt{n/\varepsilon})\).

Our proof concerns a different aspect of partial allocations. Given a
partial EFX allocation, can we redistribute all the goods while preserving
EFX and making no agent worse off? For two agents with additive
valuations, this is always possible~\citep[proof of Lemma~2, full
version]{bu2025approximability}. For three agents,
\citet{chaudhury2024efx} exhibited an additive instance in which a partial
EFX allocation with just one good unallocated has higher Nash social
welfare than every complete EFX allocation. Thus, every completion
preserving EFX must make some agent worse off in this instance.
Theorem~\ref{thm:three} gives two sufficient conditions for completion
subject to prescribed lower bounds on the three agents' utilities. We use
this theorem in both parts of our four-agent proof.

\paragraph{Compatibility with Pareto optimality.}
For two agents with additive valuations, \citet{plaut2020almost} showed
that EFX and Pareto optimality can be achieved simultaneously when all
item values are strictly positive, but can be incompatible when zero
values are allowed. For any number of agents, the two properties are
compatible when all item values belong to a common pair of positive
numbers~\citep{amanatidis2021maximum,bu2024best} or when there are two types of goods
and all values are strictly positive~\citep{davidiuk2026goods}.

For four agents, strict positivity alone does not suffice.
\citet{mahabadi2026pareto} constructed an instance with four agents and
eight goods in which every agent values every good positively, yet no EFX
allocation is Pareto optimal. They further showed that for every
\(\alpha>2/3\), there is a positive additive instance with four agents and
nine goods in which no \(\alpha\)-EFX allocation is Pareto optimal. Thus
our main theorem cannot be strengthened to guarantee Pareto optimality,
even under strict positivity.

\paragraph{EFX for chores.}
For chores, the item is removed from the envious agent's own bundle.
Writing \(c_i\) for agent \(i\)'s cost function, EFX requires
\(c_i(X_i\setminus\{g\})\le c_i(X_j)\) for all \(i\ne j\) and all \(g\in
X_i\). For \(\alpha\ge 1\), \(\alpha\)-EFX allows the right-hand side to
be multiplied by \(\alpha\). \citet{christoforidis2024pursuit} showed that
EFX can fail for three agents and six chores with superadditive costs. The
existence result for goods with binary marginals also fails for chores.
\citet{lin2026nonexistence} constructed two instances with 18 agents and
53 chores admitting no EFX allocation, one with XOS costs and the other
with supermodular costs, both with all marginal costs in \(\{0,1\}\). For
binary XOS costs, \citet{christoforidis2026note} ruled out a guarantee of
\(\alpha\)-EFX for any \(\alpha<2\).

For additive costs, \citet{he2026chores} showed that for every \(n\ge 4\),
EFX can fail with only three distinct costs, three types of chores, and
two types of agents. For four agents with bi-valued costs, however, they
proved that EFX always exists, although it can be incompatible with Pareto
optimality. For three agents with bi-valued costs, the two properties are
compatible~\citep{garg2023new}. For any number of agents with costs in
\(\{1,k\}\), where \(k>1\), \citet{lin2025approximately} obtained a
\((2-1/k)\)-EFX allocation that is also fractionally Pareto optimal,
meaning that even a fractional reallocation cannot make one agent better
off without making another worse off. For general additive costs,
\citet{garg2026existence} proved that \(2\)-EFX allocations always exist.

Several restrictions on additive costs allow exact guarantees for
arbitrarily many agents. For two types of chores, EFX always
exists~\citep{aziz2023fair} and can be combined with Pareto optimality
when all costs are positive~\citep{davidiuk2026chores}. For binary
additive costs, \citet{tao2025existence} established compatibility of EFX
and Pareto optimality. \citet{lin2026revisiting} obtained a lottery that
is envy-free in expectation and whose every realization is EFX and
fractionally Pareto optimal. For restricted additive costs, where
\(c_i(g)\in\{0,c(g)\}\) for each chore \(g\), \citet{lin2026allocating}
obtained an EFX allocation in which each agent's cost is at most her
maximin share.

For three agents, \citet{yin2022envy} proved existence when one cost
function is arbitrary and monotone and the other two are additive, induce
the same ranking of chores, and assign every pair of chores a higher cost
than every singleton. With three additive cost functions, EFX is
guaranteed for at most eight
chores~\citep{kobayashi2025efx,zhang2026eight} or for any number of chores
if the cost matrix has rank at most two~\citep{zhang2026rank}. The rank
condition ceases to suffice with four agents. Indeed, the cost matrices in
the counterexamples of~\citet{he2026chores} have only two distinct rows.

\section{Preliminaries}
\label{sec:prelim}
Let \(M\) be a finite set of indivisible goods/items and let \([n]=\{1,\ldots,n\}\) be the set of agents.
Each agent \(i\) has a nonnegative additive valuation
\(v_i(G)=\sum_{g\in G}v_i(g)\) for \(G\subseteq M\).
An allocation \(X=(X_1,\ldots,X_n)\) consists of pairwise disjoint
bundles, possibly empty. It is \emph{complete} if their union is \(M\).
A partial allocation may leave goods unallocated.
A partition into $k$ bundles consists of $k$ indexed, pairwise disjoint
bundles whose union is the set being partitioned. 

Agent \(i\) \emph{envies} agent \(j\), written \(i\to j\), if
\(v_i(X_j)>v_i(X_i)\). An allocation is \emph{envy-free} (EF) if there
is no envy. 
An allocation \(X\) is \emph{envy-free up to any good} (EFX) if
\[
    v_i(X_i) \ge v_i(X_j \setminus \{g\})
    \qquad \text{for all } i \ne j \text{ and all } g \in X_j.
\]
In particular, the inequality must hold even when \(v_i(g)=0\).
We write \(+\) for disjoint
union and \(-\) for set difference, identifying a good with its singleton
in set expressions. Write
\[
 \tau_i(G)=\max_{g\in G}v_i(G-g)\quad(G\ne\varnothing),
 \qquad \tau_i(\varnothing)=0 .
\]
Thus, an allocation $X$ is EFX if and only if $v_i(X_i)\geq\tau_i(X_j)$ for every pair of agents $i$ and $j$.
We call any bundle of the form \(G-g\), where \(g\in G\), a \emph{deletion} of \(G\). 
We say that \(i\) \emph{covers} \(G\) \emph{on deletion} if her own bundle is worth at least \(\tau_i(G)\), and \emph{covers} \(G\) \emph{in full} if it is worth at least \(v_i(G)\). 
Deleting a cheapest good attains the maximum.
The function \(\tau_i\) is monotone under inclusion and satisfies
\begin{equation}\label{eqn:add}
 \tau_i(G+g)=\max\{v_i(G),\tau_i(G)+v_i(g)\}
 \qquad(G\ne\varnothing,\ g\notin G).
\end{equation}
Agent $i$ \emph{strongly envies} a bundle $G$ if $v_i(X_i)<\tau_i(G)$.
In particular, she strongly envies agent $j$ if she strongly envies $X_j$.

Throughout, minimality of a set means inclusion-minimality unless specified otherwise.

Two agents \(i\) and \(j\) holding bundles \(X_i\) and \(X_j\),
respectively, satisfy \emph{mutual EFX} if each covers the other's bundle on deletion, i.e.,
\[
    v_i(X_i)\geq \tau_i(X_j)
    \qquad\text{and}\qquad
    v_j(X_j)\geq \tau_j(X_i).
\]
Thus, an allocation is EFX if and only if every pair of agents satisfies mutual EFX.

For additive valuations, \citet{chaudhury2024efx} show that it suffices to consider
\emph{non-degenerate} instances, in which every agent assigns distinct
values to distinct bundles. \citet{berger2022almost} use the same reduction.
Our four-agent proof uses the following stronger condition.

\begin{definition}[Generic instance]\label{def:generic}
An instance is \emph{generic} if, for every agent \(i\),
all item values are strictly positive and, for any
\((a_g)_{g\in M}\in\mathbb{Z}^{M}\),
\[
    \sum_{g\in M} a_g v_i(g)=0
    \quad\Longrightarrow\quad
    a_g=0 \quad\text{for every }g\in M.
\]
\end{definition}

In particular, in a generic instance, every agent assigns distinct values to distinct bundles, i.e.,
\[
    v_i(G_1)\neq v_i(G_2)
    \qquad\text{for all } G_1,G_2\subseteq M \text{ with } G_1\neq G_2.
\]

In the proposition below, we show that we can consider generic instances without loss of generality.

\begin{proposition}[Reduction to generic instances]
\label{prop:generic}
For any fixed number of agents \(n\), if every generic instance
admits a complete EFX allocation, then every instance with
nonnegative additive valuations admits a complete EFX allocation.
\end{proposition}

\begin{proof}
Consider an arbitrary instance with valuation profile
\(v=(v_1,\ldots,v_n)\). We construct a generic instance with
valuation profile \(v'=(v'_1,\ldots,v'_n)\) that preserves all
strict comparisons between bundles, i.e.,
\[
    v_i(G_1)>v_i(G_2)
    \quad\Longrightarrow\quad
    v'_i(G_1)>v'_i(G_2)
\]
for every agent \(i\) and every pair of bundles \(G_1,G_2\subseteq M\).

Since there are only finitely many such comparisons, there exists
\(\varepsilon>0\) such that all strict comparisons are preserved
whenever
\[
    |v'_i(g)-v_i(g)|<\varepsilon
    \qquad\text{for all }i\in[n]\text{ and }g\in M.
\]
For each agent \(i\), process the goods in an arbitrary order.
For each good \(g\), choose
\[
    v'_i(g)\in(v_i(g),v_i(g)+\varepsilon)
\]
outside the rational span of the previously chosen item values
for agent \(i\). Such a choice is always possible, since the
rational span of finitely many real numbers is countable,
whereas every nonempty open interval is uncountable.
The resulting instance is generic.

By hypothesis, there exists a complete EFX allocation \(X\)
under \(v'\). If \(X\) were not EFX under \(v\), there would
exist two agents \(i,j\) and a good \(g\in X_j\) such that
\[
    v_i(X_i)<v_i(X_j-g).
\]
By preservation of strict comparisons, we would have
\[
    v'_i(X_i)<v'_i(X_j-g),
\]
contradicting that \(X\) is EFX under \(v'\).
\end{proof}

The following proposition collects two known properties of
EFX allocations for two agents. The first follows immediately
from the cut-and-choose procedure of~\citet{plaut2020almost}, while the second is established in
the proof of Lemma~2 in the full version of~\citet{bu2025approximability}.
We include a short proof for completeness.

\begin{proposition}\label{prop:absorb}
Let \(i,j\) be two distinct agents, and let \(G\subseteq M\).
The following statements hold.
\begin{enumerate}[label=\textup{(\roman*)}]
\item Fix $p_i,p_j\in\mathbb{R}$. Suppose there exists a partition
$(A,B)$ of $G$ such that
\[
    \min\{v_i(A),v_i(B)\}\ge p_i,
    \qquad v_j(G)\ge 2p_j.
\]
Then there exists a complete EFX allocation \((Y_i,Y_j)\) of \(G\)
between agents \(i\) and \(j\) such that
\[
    v_i(Y_i)\ge p_i
    \qquad\text{and}\qquad
    v_j(Y_j)\ge p_j.
\]

\item Suppose \((X_i,X_j)\) is a partial EFX allocation
of \(G\) between agents \(i\) and \(j\).
Then there exists a complete EFX allocation \((Y_i,Y_j)\)
of \(G\) such that
\[
    v_i(Y_i)\ge v_i(X_i)
    \qquad\text{and}\qquad
    v_j(Y_j)\ge v_j(X_j).
\]
\end{enumerate}
\end{proposition}
\begin{proof}
\textup{(i)}
Among all ordered partitions $(A,B)$ of $G$ with $v_i(A)\le v_i(B)$,
choose one maximizing $v_i(A)$, breaking ties by minimizing $|B|$.
By hypothesis, $v_i(A)\ge p_i$.
Moreover, $v_i(A)\ge\tau_i(B)$, since otherwise moving a good
$g\in B$ with $v_i(B-g)>v_i(A)$ from $B$ to $A$ would either
increase the minimum value or preserve it while decreasing $|B|$.

Let agent $j$ choose her preferred bundle and assign the remaining
bundle to agent $i$. The resulting allocation is EFX, and
\[
    v_i(Y_i)\ge v_i(A)\ge p_i,
    \qquad
    v_j(Y_j)\ge\tfrac12 v_j(G)\ge p_j.
\]

\textup{(ii)}
Let $U=G\setminus(X_i + X_j)$ be the set of unallocated goods.
If either $(X_i+U,X_j)$ or $(X_i,X_j+U)$ is EFX, we are done.
Otherwise, in each case, the agent whose bundle remains unchanged
must strongly envy the other. Hence $v_i(X_j+U)>v_i(X_i)$ and
$v_j(X_i+U)>v_j(X_j)$.

Thus, agent $i$ values both bundles in the partition $(X_i,X_j+U)$
at least as much as $X_i$, while $v_j(G)>2v_j(X_j)$.
Applying \textup{(i)} with $p_i=v_i(X_i)$ and $p_j=v_j(X_j)$
completes the proof.

\end{proof}

We refer to the operation in
Proposition~\ref{prop:absorb}\textup{(ii)} as
\emph{absorbing} the unallocated goods
\(U=G\setminus(X_i+ X_j)\).
Notice that this operation may involve reallocating goods
in \(X_i + X_j\).

\section{Main Result, and Structure of Its Proof}
\label{sec:main}
We state the main theorem and reduce its proof to two claims.

\begin{maintheorem}
Every instance with four agents and nonnegative additive valuations admits a complete EFX allocation.
\end{maintheorem}

Suppose for a contradiction that a four-agent instance admits no
complete EFX allocation. By Proposition~\ref{prop:generic}, we may
assume that this instance is generic. It has at least five goods,
since otherwise assigning each good to a different agent gives a
complete EFX allocation. We refer to these assumptions as the
\emph{counterexample assumption} throughout the four-agent proof.

Call agents \(1,2,3\) the \emph{helpers} throughout the proof.
In a partition of \(M\) into four bundles, an agent \emph{accepts} a bundle if she values it at least as much as every deletion of every other bundle. 
A helper assigned a bundle she accepts is \emph{seated}.
Each seated helper \emph{occupies} one bundle, and different helpers occupy different bundles.
Unoccupied bundles are \emph{free}. A bundle \(S\) is a \emph{vacancy} if three seated helpers (i.e., agents $1$, $2$, and $3$) can leave it free.
Two bundles \(S\) and \(T\) are \emph{jointly-vacant} if two seated helpers can leave both free in the same partition.
We call \((S,T)\) a \emph{vacant-pair} and refer to this property as \emph{joint-vacancy}.

\begin{remark}
A vacancy requires all three helpers to be seated, whereas joint-vacancy requires only two.
Saying that \(S\) and \(T\) are jointly-vacant makes no assertion about whether either bundle is a vacancy on its own.
We use the three hyphenated terms (jointly-vacant, vacant-pair, joint-vacancy) exclusively for the two-bundle notion to make this distinction explicit.
\end{remark}

The existences of vacancy and joint-vacancy are obvious.
The empty bundle is a vacancy because a complete EFX allocation exists for three agents~\citep{chaudhury2024efx}. Whenever the three helpers are seated and leave a bundle $S$ free, agent~$4$ must strongly envy at least one occupied bundle if she receives $S$. 
Otherwise, we would have a complete EFX allocation.
Two empty bundles form a vacant-pair. 
Indeed, by Proposition~\ref{prop:absorb}(ii), any two helpers can obtain a complete EFX allocation of $M$ by absorbing all goods into two initially empty bundles.
We use the following maximum over all vacant-pairs.

\begin{definition}\label{def:K-T}
    Define
    \[K=\max_{(A,B)\text{ a vacant-pair}}\min\{v_4(A),v_4(B)\}.\]
    Let $T$ be a bundle with $v_4(T)=K$.
    A bundle $S$ is \emph{high} if $v_4(S)>K$.
\end{definition}

In the proof of our main theorem, we will reserve the two letters $K$ and $T$ to refer to Definition~\ref{def:K-T}, unless we explicitly consider a more general pair of free bundles.
Genericity makes $T$ unique. 
Moreover, $K>0$. Indeed, any two distinct singletons are jointly-vacant, since two helpers can divide the remaining goods in a complete EFX allocation and each singleton has deletion value zero. 
Both singletons have positive value to agent~$4$.

\begin{proposition}
\label{prop:linked}
The following properties hold for jointly-vacant bundles:
\begin{enumerate}[label=\textup{(\roman*)}]
\item If \(A\) and \(B\) are jointly-vacant, then \(A'\) and \(B'\) are jointly-vacant
for every \(A'\subseteq A\) and \(B'\subseteq B\).

\item There exists an inclusion-minimal high bundle \(S\)
such that \(S\) and \(T\) are jointly-vacant.

\item No two high bundles are jointly-vacant.

\item No high bundle is a vacancy.
\end{enumerate}
\end{proposition}
\begin{proof}
\textup{(i)}
Consider a partition realizing the joint-vacancy of \(A\) and \(B\).
Replace \(A,B\) by \(A',B'\), respectively.
By the monotonicity of \(\tau_i\) under set inclusion,
both helpers still cover \(A'\) and \(B'\) on deletion.
By Proposition~\ref{prop:absorb}\textup{(ii)}, they can absorb
the remaining goods \((A\setminus A')\cup(B\setminus B')\)
while preserving mutual EFX and weakly increasing their
respective utilities. Thus, \(A'\) and \(B'\) are jointly-vacant.

\textup{(ii)}
Let \((A,B)\) be a vacant-pair attaining the maximum
in the definition of \(K\). Without loss of generality,
assume \(v_4(A)\le v_4(B)\).
Since \(K>0\), both bundles are nonempty and hence distinct.
By genericity, \(v_4(A)=K<v_4(B).\)
Therefore, \(A=T\) and \(B\) is high.
Let \(S\subseteq B\) be an inclusion-minimal high bundle.
By \textup{(i)}, \(S\) and \(T\) are jointly-vacant.

\textup{(iii)}
If two high bundles \(A\) and \(B\) were jointly-vacant, then \(\min\{v_4(A),v_4(B)\}>K, \) contradicting the definition of \(K\).

\textup{(iv)}
Suppose that three seated helpers leave a high bundle \(S\)
free. If agent~\(4\) accepts \(S\), we obtain a complete EFX
allocation, contradicting the counterexample assumption.
Otherwise, some occupied bundle \(X\) satisfies
\( \tau_4(X)>v_4(S)>K. \)
In particular, \(X\) is high. Releasing its holder shows that
the two high bundles \(S\) and \(X\) are jointly-vacant, contradicting \textup{(iii)}.
\end{proof}

Based on the definition of $T$, we define the following notion.

\begin{definition}\label{def:full-coverage}
A \emph{full-coverage assignment} is a complete EFX allocation \((X_1,X_2,X_3)\) of \(M\setminus T\) among the helpers such that
\[
    v_i(X_i)\ge v_i(T)\qquad \forall i\in\{1,2,3\}.
\]
Equivalently, all three helpers are seated, the specific bundle \(T\) is free, and every helper covers it in full.
\end{definition}

Full coverage imposes a stronger requirement than leaving $T$ as a vacancy. 
Each helper must value her bundle at least as much as $T$ itself.
In other words, saying $T$ is a vacancy only requires each helper to not strongly envy $T$.
On the other hand, in a full-coverage assignment, no helper can envy $T$ at all.
Existence of a full-coverage assignment is non-trivial, and it is a central step in proving the first of the following two claims.

\begin{claim}[Existence]\label{claim:existence}
There is a high bundle $S$ satisfying the following two conditions.
\begin{enumerate}[label=\textup{(\alph*)},nosep]
\item In some full-coverage assignment, a helper holds \(S+h\) for a good \(h\notin S\).
\item In no full-coverage assignment does any helper hold \(S\).
\end{enumerate}
\end{claim}

\begin{claim}[Vacancy]\label{claim:vacancy}
Every high $S$ satisfying \textup{(a)} and \textup{(b)} of Claim~\ref{claim:existence} is a vacancy.
\end{claim}

The two claims imply our main theorem. Claim~\ref{claim:existence} supplies a high bundle $S$ satisfying (a) and (b). 
By Claim~\ref{claim:vacancy}, this bundle is a vacancy, contradicting Proposition~\ref{prop:linked}(iv).

Both claims rely on \emph{a completion problem for three agents}, informally described below.
Consider a fair division problem with three agents.
For each agent \(i\), let \(f_i\geq 0\) be a prescribed lower bound on her utility, which we call her \emph{utility floor}.
Suppose we are given a partial EFX allocation \(X\) in which every agent meets her utility floor, i.e., \(v_i(X_i)\geq f_i\) for all \(i\).
Our goal is to obtain a complete EFX allocation that respects the same utility floors, possibly by redistributing goods that have already been allocated. 
Theorem~\ref{thm:three} in the next section gives two sufficient conditions for such a completion to be possible.

For Claim~\ref{claim:existence}, a crucial first step is to establish the existence of a full-coverage assignment.
Equivalently, we seek a complete EFX allocation of \(M-T\) among the three helpers with utility floors \(f_i=v_i(T)\).
Theorem~\ref{thm:three}(i) in the next section provides a sufficient condition for completion. 
If no full-coverage assignment exists, then no partial EFX allocation meeting these floors can satisfy this sufficient condition. 
We will show that the structural restrictions imposed by the nonexistence of such a partial allocation lead to a contradiction, thereby establishing the existence of a full-coverage assignment. 
We will then use a potential argument to prove Claim~\ref{claim:existence}.

For Claim~\ref{claim:vacancy}, we set aside \(S\) rather than \(T\) and seek a complete EFX allocation of \(M\setminus S\) among the three helpers with utility floors \(f_i=\tau_i(S)\).
The main challenge is to construct a partial EFX allocation satisfying the sufficient condition for completion in Theorem~\ref{thm:three}(ii).

\subsection{Structure of the remaining part of this paper}
We will present the above-mentioned completion theorem (Theorem~\ref{thm:three}) for three agents and sketch its proof in Section~\ref{sec:three-agent}.
The formal proof is given in Appendices~\ref{append:common-three} and \ref{append:three}.
After this, Theorem~\ref{thm:three} can be used as a black box in the later sections.
Readers can skip Appendices~\ref{append:common-three} and \ref{append:three} without understanding Sections~\ref{sec:claim1} and \ref{sec:claim2}.

Claim~\ref{claim:existence} and \ref{claim:vacancy} are sketched in Sections~\ref{sec:claim1} and \ref{sec:claim2}, respectively.
In the main text, the proofs of three lemmas, Lemma~\ref{lem:links}, Lemma~\ref{lem:marks}, and Lemma~\ref{lem:exchange}, are deferred to Appendices~\ref{append:links}, \ref{append:marks}, and \ref{append:exchange}, respectively.
Appendix~\ref{append:common-four} states and proves some technical lemmas that are used in common.
Appendices~\ref{append:links}, \ref{append:marks}, and \ref{append:exchange} are based on Appendix~\ref{append:common-four}, but they are mutually independent.
As mentioned, Sections~\ref{sec:claim1} and \ref{sec:claim2}, as well as Appendix~\ref{append:common-four}, ~\ref{append:links}, \ref{append:marks}, and \ref{append:exchange}, only use Theorem~\ref{thm:three} as a black box, and they do not depend on Appendices~\ref{append:common-three} and \ref{append:three}.

The picture below draws the logical dependence of all lemmas/theorems/propositions/claims in the main text, including some that are used in later sections.
Readers can refer back to this picture when reading the later sections.

\par\medskip\noindent\makebox[\linewidth]{%
\begin{tikzpicture}[
  x=.01\linewidth, y=.985cm,
  box/.style={draw=inkblue!65, rounded corners=2pt,
    fill=inkblue!3, align=center, font=\small,
    text width=.25\linewidth, minimum height=10mm, inner sep=3pt},
  three/.style={box, draw=teal, fill=teal!5},
  result/.style={box, draw=inkblue, fill=inkblue!10, line width=.8pt},
  use/.style={-{Stealth[length=4.5pt]}, draw=inkblue!85,
    line width=.6pt, rounded corners=3pt},
  fromthree/.style={use, draw=teal},
  note/.style={font=\footnotesize, align=center, fill=white, inner sep=2pt}
]
\node[box] (two) at (17,0)
  {\textbf{Proposition~\ref{prop:absorb}}\\Two-agent EFX and\\absorption};
\node[three] (w) at (52,0)
  {\textbf{Theorem~\ref{thm:three}(i)}\\Three-agent completion\\from a witness};
\node[three] (ef) at (86,0)
  {\textbf{Theorem~\ref{thm:three-ef}}\\Completion from\\envy-freeness};
\node[box] (k) at (17,-1.7)
  {\textbf{Proposition~\ref{prop:linked}}\\High bundles and\\joint-vacancy};
\node[box] (t) at (17,-3.5)
  {\textbf{Lemma~\ref{lem:links}}\\Full coverage, potential\\and active helpers};
\node[box] (p) at (52,-3.5)
  {\textbf{Proposition~\ref{prop:physical}}\\Restrictions on splits and\\the unique active helper};
\node[box] (m) at (52,-5.1)
  {\textbf{Lemma~\ref{lem:marks}}\\Bundle values at a mark};
\node[box] (s) at (52,-6.7)
  {\textbf{Lemma~\ref{lem:selection}}\\Selecting a low mark\\maximizing $v_1(P_1)$};
\node[box] (e) at (52,-8.3)
  {\textbf{Lemma~\ref{lem:exchange}}\\A partial allocation\\obtained by an exchange};
\node[three] (c) at (86,-3.5)
  {\textbf{Theorem~\ref{thm:three}(ii)}\\Completion under bounds\\on the unused goods};
\node[result] (a) at (17,-10.1)
  {\textbf{Claim~\ref{claim:existence}}\\A high $S$ satisfying\\(a) and (b) exists};
\node[result] (b) at (52,-10.1)
  {\textbf{Claim~\ref{claim:vacancy}}\\Every such $S$\\is a vacancy};
\node[box] (g) at (86,-12)
  {\textbf{Proposition~\ref{prop:generic}}\\Reduction to\\generic instances};
\node[result,text width=.40\linewidth] (main) at (34.5,-12)
  {\textbf{Main Theorem}\\EFX exists for four agents\\with additive valuations};

\draw[use] (two) -- (k);
\draw[use] (k.south) -- (t.north);
\draw[use] (k.west) -- (1,-1.7) |- (main.west);
\draw[use] (t) -- node[note]{(i) and (ii)\\Minimize the potential,\\then the bundle size} (a);
\draw[use] (t) -- node[note,above]{(iii)} (p);
\foreach \src/\dst in {p/m,m/s,s/e,e/b} \draw[use] (\src) -- (\dst);
\draw[use] ([xshift=-12mm]p.south) -- ++(0,-.21) -| (32,-8.3) -- (e.west);
\draw[use] (m.west) -- (35,-5.1) |- ([yshift=3mm]e.west);
\draw[use] (g) -- (main);
\draw[use] (a.south) -- (17,-11.1) -| ([xshift=-16mm]main.north);
\draw[use] (b.south) -- (52,-11.1) -| ([xshift=16mm]main.north);

\draw[fromthree] (w) -- (ef);
\draw[fromthree] (w.west) -- (35,0) -- (35,-2.5)
  -| ([xshift=11mm]t.north);
\node[note,text=teal] at (35,-1.5) {For (i)\\and (iii)};
\draw[fromthree] (w.south) -- ++(0,-1.15) -| (69,-8.3) -- (e.east);
\draw[fromthree] (69,-5.1) -- (m.east);
\fill[teal] (69,-5.1) circle (1pt);
\draw[fromthree] ([xshift=12mm]w.south) -- ++(0,-.55) -| (c.north);
\draw[fromthree] (c.south) |- (b.east);
\node[note,text=teal] at (86,-6.75)
  {Apply part (ii) to the\\allocation constructed\\in Lemma~\ref{lem:exchange}};
\node[note,rotate=90] at (1,-7.4) {(iv) No high bundle is a vacancy};
\end{tikzpicture}}\par\medskip

\section{Completion for Three Agents}
\label{sec:three-agent}
In this section, we consider three agents and an arbitrary finite set $M$ of goods. 
The results are independent of the four-agent problem.
We make no counterexample assumption and allow ties and zero values.
Both results hold for all nonnegative additive valuations, although the proof of Theorem~\ref{thm:three} first reduces to generic instances.

We seek a complete EFX allocation that respects three prescribed lower bounds on utility. 
The goods already allocated may be redistributed.

\begin{definition}\label{def:feasible}
    Given $f_1,f_2,f_3\in[0,\infty)$, a partial allocation $X=(X_1,X_2,X_3)$ is \emph{feasible} if it is EFX and $v_i(X_i)\geq f_i$ for each $i\in\{1,2,3\}$.
\end{definition}

Unlike the two-agent setting in Proposition~3(ii), a partial
EFX allocation for three agents cannot always be completed
without decreasing some agent's utility.
Indeed, \citet{chaudhury2024efx} constructed an instance with
three agents and seven goods that admits a partial EFX
allocation of six goods whose Nash welfare is strictly higher
than that of every complete EFX allocation.
Consequently, feasibility alone does not guarantee the existence
of a complete feasible allocation, even when only one good
remains unallocated.

The following theorem provides two sufficient conditions
under which such a completion is possible. We will use it in both four-agent claims.

\begin{theorem}[Completion with floors]\label{thm:three}
Let \(X\) be feasible with respect to some $f_1,f_2,f_3\in[0,\infty)$.
Fix any permutation \((i,j,k)\) of \((1,2,3)\).
If either of the following conditions holds for this permutation, then there exists a complete feasible allocation $Y$.
\begin{enumerate}[label=\textup{(\roman*)}]
\item Agent \(i\) satisfies
\begin{equation}\label{eqn:wtest}
 v_i(X_i)\ge v_i(X_j)\ge\max\{f_i,\tau_i(X_k)\}.
\end{equation}
\item The unused goods $U=M\setminus(X_1\cup X_2\cup X_3)$ satisfy
\begin{equation}\label{eqn:close}
\begin{aligned}
 v_k(X_k)&\ge\max\{\tau_k(X_i+U),v_k(X_j+U)\},\\
 v_j(g)&\le v_j(a)\qquad\forall g\in U,\ \forall a\in X_i.
\end{aligned}
\end{equation}
\end{enumerate}
\end{theorem}

Condition (i) says that agent $i$ does not envy agent $j$ in the partial allocation $X$, and $X_j$ would suffice for agent $i$ to meet her floor and cover $X_k$ on deletion.
We will define the following frequently used notion based on (i).

\begin{definition}[Witness]
\label{def:witness}
Consider three agents with utility floors \(f_1,f_2,f_3\),
and let \(X=(X_1,X_2,X_3)\) be a feasible partial allocation.
For any permutation \((i,j,k)\) of \((1,2,3)\), we say that
agent \(i\) \emph{witnesses toward} \(X_j\) if
\[v_i(X_i)\ge v_i(X_j)\ge\max\{f_i,\tau_i(X_k)\}.\]
We call \(X\) a \emph{witness} if there exists a permutation
\((i,j,k)\) of \((1,2,3)\) such that agent \(i\) witnesses
toward \(X_j\). In this case, we also say that \(X\) is a
\emph{witness in the order \((i,j,k)\)}.
\end{definition}

Condition (ii) has the following interpretation.
Suppose agent \(k\) would not strongly envy agent \(i\) even if
all unallocated goods were given to \(i\), and would not envy
agent \(j\) even if all unallocated goods were given to \(j\).
If, in addition, agent \(j\) values every unallocated good
no more than any good in \(i\)'s bundle, then a complete
feasible allocation exists.

The proof of Theorem~\ref{thm:three} appears in
Appendices~\ref{append:common-three} and~\ref{append:three}.
The former develops comparisons for the three-agent completion
problem. The latter uses these comparisons to prove part~(i)
and then derives part~(ii) from part~(i).
We sketch both arguments here.

The four-agent proof uses only the statement of Theorem~\ref{thm:three}.
Readers interested in the four-agent argument can therefore skip
the proof sketches and proceed directly to Section~\ref{sec:claim1}.

\paragraph{Proof sketch of Theorem~\ref{thm:three}.}

Firstly, by Lemma~\ref{w:generic}, it suffices to prove both parts of the theorem for generic instances (Definition~\ref{def:generic}) with positive utility floors.

\medskip
\noindent\emph{Condition~(i).}
We will prove Condition~(i) by contradiction.
Suppose there is a witness but no completion. 
We raise the floors as far as possible subject to the existence of a witness.
For every witness \(X\) in the order \((i,j,k)\), we now have
\[
   f_i=v_i(X_j),\qquad f_j=v_j(X_j),\qquad f_k=v_k(X_k).
\]
Indeed, raising the floors to these values preserves the witness.
By genericity, each agent has a unique bundle worth exactly her floor. 
For two agents, whom we call agents~\(1\) and~\(2\), this is the same bundle \(L\). 
For agent~\(3\), it is a different bundle \(R\). 
Thus, in every witness, agent~\(3\) receives \(R\), and either agent~\(1\) or agent~\(2\) receives \(L\).
Writing \(\mathcal D=M-L-R\), we will further show that, after interchanging agents~\(1\) and~\(2\) if necessary, we can obtain an envy-free witness \((\mathcal D-a,L,R)\) with exactly one unallocated good \(a\).

Suppose we give agent~\(1\) the remaining good $a$.
We will consider two cases based on whether agent~\(3\) would then strongly envy agent~\(1\).
In the first case, agent~\(3\) strongly envies agent~\(1\).
We will show that \(\mathcal D\) must then contain a bundle that agent~\(3\) prefers to \(R\) but that neither agent~\(1\) nor agent~\(2\) values enough to meet her own floor.
However, we will then show that the existence of such a bundle contradicts our assumption that no completion exists.

In the second case, agent $3$ does not strongly envy agent $1$. 
Agent~\(2\) must then strongly envy agent~\(1\), for otherwise we would have a completion.
We will show that in this case, there are two envy-free witnesses
\[
   (\mathcal D-g,L,R) \qquad\text{and}\qquad
   (L,\mathcal D-h,R), \qquad g\ne h,
\]
where \(g\) and \(h\) are the least valuable goods in \(\mathcal D\) for agents~\(1\) and~\(2\), respectively.

Now consider giving the unallocated good to agent~\(3\) in each witness.
We ask whether agent~\(1\) would strongly envy agent~\(3\)
in the first allocation and whether agent~\(2\) would do so
in the second allocation.
Whenever the answer is no, the holder of \(L\) must strongly envy agent~\(3\), or we would have a completion.
We will consider three cases based on the answers to these
questions: both answers are negative, both are
affirmative, or they differ.
We will derive a contradiction in each case.

\medskip
\noindent\emph{Condition~(ii).}
Suppose again that no completion exists. 
By Condition~(i), there
is no witness, even at higher floors.
We consider giving the unused goods to \(i\), one at a time, in nonincreasing order of their values to \(j\).
We will use Lemma~\ref{w:envy} and~\eqref{eqn:close} to show
that \(j\) does not envy \(i\) before each addition.
By the ordering and~\eqref{eqn:close}, each new good is
cheapest for \(j\) in \(i\)'s enlarged bundle, so \(j\) still
satisfies EFX. Agent~\(k\) satisfies EFX even if \(i\) receives
all the unallocated goods. 
Thus each step preserves feasibility, giving a completion and hence a contradiction.

\medskip
\noindent
For a more detailed proof sketch, see the introduction to
Appendix~\ref{append:three}.

\subsection{A completion theorem of independent interest}
Theorem~\ref{thm:three} has a very clean corollary.
The following consequence of Theorem~\ref{thm:three}(i) is of independent interest and is not used in the proof of our main theorem.
Given a partial envy-free allocation and any two of its bundles,
we can find a complete EFX allocation in which each agent receives
at least the value she assigns to her preferred bundle of the two.

\begin{theorem}[Completion from envy-freeness]\label{thm:three-ef}
Let \(X\) be a partial envy-free allocation. Choose any two of its
bundles, say \(X_2,X_3\). There is a complete EFX allocation \(Y\) with
\[
 v_i(Y_i)\ge\max\{v_i(X_2),v_i(X_3)\}\qquad\forall i\in\{1,2,3\}.
\]
\end{theorem}
\begin{proof}
Set \(f_\ell=\max\{v_\ell(X_2),v_\ell(X_3)\}\) for each agent \(\ell\).
Envy-freeness makes \(X\) feasible. Order \(j,k\in\{2,3\}\) so that
\(v_1(X_j)\ge v_1(X_k)\). Then
\[
 v_1(X_1)\ge v_1(X_j)=f_1\ge v_1(X_k)\ge\tau_1(X_k).
\]
Applying Theorem~\ref{thm:three}(i) with the permutation \((1,j,k)\) proves this theorem.
\end{proof}

\section{Proof of Claim~\ref{claim:existence}}
\label{sec:claim1}
We return to the four-agent instance and the assumptions of Section~\ref{sec:main}.
In particular, we keep the counterexample assumption in this section.
Recall that $T$ is the unique bundle worth $K$ to agent~$4$ in Definition~\ref{def:K-T}.

Lemma~\ref{lem:links} is the key to prove Claim~\ref{claim:existence}.
Lemma~\ref{lem:links}(i) shows the existence of full-coverage assignments, which is the premise to the claim.
With the existence, Lemma~\ref{lem:links}(ii) provides an important property that will directly imply Claim~\ref{claim:existence}.
We will explain intuitively what it says and why it is needed below.
Lemma~\ref{lem:links}(iii) is an intermediate property used to show (i).
It is not directly needed to prove Claim~\ref{claim:existence}.
We include it in the lemma because it is needed in proving Claim~\ref{claim:vacancy}.

Before stating the key lemma in this section, we first define and motivate a potential function that is needed in the lemma statement.

In every full-coverage assignment, the utility of each helper $i$ is at least $v_i(T)$.
If an occupied bundle contains $L$, each helper must also receive at
least $\tau_i(L)$ in her own valuation. This follows from EFX for the
other helpers and from monotonicity for the holder. We define the
potential of $L$ to be the sum of the increases in these lower bounds.
\begin{equation}\label{eqn:potential}
    \Phi(L)=\sum_{i\ne 4}\max\{0,\tau_i(L)-v_i(T)\}.
\end{equation}

Recall that our goal in Claim~\ref{claim:existence} is to find a
high bundle $S$ such that $S+h$ is occupied in some full-coverage
assignment, whereas $S$ itself is never occupied in any
full-coverage assignment.

Suppose we have found an inclusion-minimal high set $S_0$ that
is properly contained in an occupied bundle in some full-coverage
assignment. Among all occupied bundles properly containing $S_0$
across all full-coverage assignments, choose one of minimum
cardinality, denoted by $L$. Take any $h\in L\setminus S_0$ and
let $S=L-h$. Clearly, $S$ is high and satisfies condition~(a).
Moreover, if $S$ properly contains $S_0$, then $S$ must also
satisfy condition~(b), since otherwise we could have chosen $S$
instead of $L$, contradicting the minimality of $|L|$.

The only difficulty arises when $S=S_0$. In this case, even if
$S$ is occupied in some full-coverage assignment, we cannot
derive a contradiction from the minimality of $|L|$, since $S$
no longer properly contains $S_0$. This is where the potential
function $\Phi$ comes into play. We will show that whenever an
inclusion-minimal high set $S_0$ is itself occupied in a
full-coverage assignment, there exists another inclusion-minimal
high set $S_1$ that is properly contained in an occupied bundle
and satisfies $\Phi(S_1)<\Phi(S_0)$. Thus, by choosing $S_0$
to minimize $\Phi(S_0)$ in the first place, we can rule out
this remaining possibility.

\begin{lemma}\label{lem:links}
Let $T$ be the unique bundle worth $K$ to agent~$4$ as in
Definition~\ref{def:K-T}. The following statements hold.
\begin{enumerate}[label=\textup{(\roman*)},nosep]
\item A full-coverage assignment exists.
\item If a helper holds an inclusion-minimal high set \(S_0\) in a
full-coverage assignment, a different occupied bundle properly contains
an inclusion-minimal high set \(S_1\) with \(\Phi(S_1)<\Phi(S_0)\).
\item For every high bundle \(S\) such that \(S\) and \(T\) are jointly-vacant, we have \(v_i(T)>\tau_i(S)\) for at most one helper $i$.
\end{enumerate}
\end{lemma}

With Lemma~\ref{lem:links}, Claim~\ref{claim:existence} follows easily.

\begin{proof}[Proof of Claim~\ref{claim:existence}]
By Lemma~\ref{lem:links}(i) there is a full-coverage assignment.
In every such assignment, giving $T$ to agent~$4$ makes her
strongly envy some helper by the counterexample assumption.
Thus, some occupied bundle \(L\) remains high after deleting one item, and it properly contains a minimal high set \(S_0\).
Over all such assignments and choices, minimize \((\Phi(S_0),|L|)\) lexicographically.
Take any \(h\in L-S_0\) and set \(S=L-h\).
Then \(S\) contains \(S_0\), so it is high, and \(L=S+h\) gives (a).

Suppose a full-coverage assignment occupies \(S\) itself.
If \(S_0\subsetneq S\), then \((S_0,S)\) gives the same potential with
a smaller occupied bundle, contradicting the second minimization.
If \(S=S_0\), Lemma~\ref{lem:links}(ii) applied in that assignment
gives a strictly smaller potential, contradicting the first minimization.
This proves (b).
\end{proof}

The proof of Lemma~\ref{lem:links} appears in
Appendices~\ref{append:common-four} and~\ref{append:links}.
Part~I of Appendix~\ref{append:common-four}
(Sections~\ref{sec:transfer}--\ref{sec:omission}) collects the
results shared by both claims. These are the only results from
that appendix needed for Lemma~\ref{lem:links}, so readers can
proceed directly from Part~I to Appendix~\ref{append:links}.
Part~II (Sections~\ref{sec:envybounds}--\ref{sec:enlarge}) is
needed only for Claim~\ref{claim:vacancy}.

\paragraph{Proof sketch of Lemma~\ref{lem:links}.}
We first establish a potential-decrease property that implies (ii) and helps prove (iii). We then use this property together with (iii) to establish (i). Theorem~\ref{thm:three}(i) plays a crucial
role in proving~(i) and~(iii). It allows us to translate
the nonexistence of a complete feasible allocation into
restrictions on partial allocations by ruling out witnesses.
We will apply this argument twice, with different choices
of the goods available to the three helpers and their
utility floors.

Fix an inclusion-minimal high bundle $S_0$ jointly-vacant
with $T$, whose existence follows from
Proposition~\ref{prop:linked}(ii). By
Proposition~\ref{prop:linked}(i) and inclusion-minimality,
no deletion of $S_0$ is high. We distinguish two cases.

\medskip
\noindent\emph{When the remaining helper can take a free bundle.}
Suppose there exists a partition realizing the joint-vacancy
of $S_0$ and $T$ in which the remaining helper can take
a free bundle. She must take $S_0$, since taking $T$
would make the high bundle $S_0$ a vacancy.

By the counterexample assumption, agent~$4$ must strongly
envy some occupied bundle if she receives $T$. Since no
deletion of $S_0$ is high, another occupied bundle $P$
must have a high deletion. Choose an inclusion-minimal
high bundle $S_1$ inside that deletion. Denote the
remaining occupied bundle by $Q$ and its holder by $b$.
Our goal is to show that $\Phi(S_1)<\Phi(S_0)$.

Move all goods in $P-S_1$ to $Q$, obtaining the partition
\[
    S_0,\qquad S_1,\qquad T,\qquad L=Q+(P-S_1).
\]
Clearly, helper $b$ remains seated at $L$.
Moreover, agent~$4$ now accepts $T$. Indeed, neither
$S_0$ nor $S_1$ has a high deletion by inclusion-minimality.
If $L-g$ were high for some $g\in L$, then $T+g$ would
also be high, giving a partition of $M$ into four high
bundles. Such a partition can be ruled out by extending
the argument that two high bundles cannot be jointly-vacant
using the two-agent cut-and-choose procedure.

Since helper $b$ accepts $L$ and agent~$4$ accepts $T$,
there is no way to assign $S_0$ and $S_1$ to the two
remaining helpers such that both accept their respective
bundles. Otherwise, we would obtain a complete EFX
allocation.

The key observation is that each of these two helpers
accepts her favorite of $S_0,S_1$. Consequently, they
must have the same favorite. Since the original holder
of $S_0$ prefers $S_0$ to $S_1$, both helpers must prefer
$S_0$, and neither accepts $S_1$.

By exploiting these comparisons, we establish that
\[
    \tau_i(S_0)>\max\{v_i(T),v_i(S_1)\}
    \qquad\text{for each helper }i\ne b,
    \qquad
    v_b(T)>\tau_b(S_1).
\]
The technical details establishing these inequalities
and the preceding observation are given in
Sections~\ref{sec:transfer} and~\ref{sec:lowerpotential}.

Thus, the contributions of both helpers other than $b$
to the potential strictly decrease, whereas helper $b$
contributes zero to $\Phi(S_1)$. Hence
$\Phi(S_1)<\Phi(S_0)$.

This proves~(ii), since releasing the holder of $S_0$
in a full-coverage assignment gives precisely a
realization of the joint-vacancy considered in this case.
The same inequalities also establish~(iii) in this case.

\medskip
\noindent\emph{When the remaining helper cannot take either
free bundle.}
Suppose that in every partition realizing the joint-vacancy
of $S_0$ and $T$, the remaining helper cannot take either
free bundle. We establish~(iii) by contradiction. Suppose
that helpers $1$ and $2$ both satisfy
\[
    v_i(T)>\tau_i(S_0).
\]

In every such partition, the remaining helper must value
some deletion of an occupied bundle above both free
bundles. Otherwise, she could take her favorite free
bundle. In particular, she can replace the holder of
her favorite occupied bundle. By repeatedly changing
the holders and redistributing goods, we can arrange
for any prescribed pair of helpers to be seated, each
strictly preferring her receipt to both free bundles
(Section~\ref{core:threshold}).

Among all partitions $(P_1,P_2,S_0,T)$ in which helpers
$1$ and $2$ are seated at $P_1$ and $P_2$, respectively,
and both strictly prefer their receipts to $T$, choose
one minimizing
\[
    \max\{\tau_3(P_1),\tau_3(P_2)\}.
\]
Suppose without loss of generality that the maximum
is attained by $P_1-p$ for some $p\in P_1$.

Consider temporarily assigning $P_1-p$ to helper~$3$
and keeping $P_2$ with helper~$2$. We claim that
helper~$1$ must strongly envy one of these two bundles
if she receives $T$. This is where
Theorem~\ref{thm:three}(i) comes into play.

Indeed, consider the three-agent instance on $M-S_0$
with utility floors $f_i=\tau_i(S_0)$. A complete
feasible allocation would make $S_0$ a vacancy.
Hence, by Theorem~\ref{thm:three}(i), no witness exists.
If helper~$1$ could take $T$, the partial allocation
\[
    (T,P_2,P_1-p)
\]
would be feasible. Moreover, helper~$2$ prefers $P_2$
to both other bundles, and $T$ alone suffices for her
to meet her floor. She would therefore witness toward
her preferred bundle among $T$ and $P_1-p$, a
contradiction. Notice that this argument allows us to
derive a contradiction without having to allocate $p$.

Another useful restriction is that whenever two helpers
receive disjoint bundles outside $S_0$ and $T$, meet
their floors, and satisfy mutual EFX, leaving a good
$g$ unused, at least one of them must strongly envy
$T+g$. Otherwise, by absorbing all other unused goods,
they would make the two high bundles $S_0$ and $T+g$
jointly-vacant.

By exploiting these two restrictions, we establish the following two consequences. Importantly, neither consequence relies on the minimality of the chosen partition. Both hold for every partition satisfying the above requirements in which helper $3$’s most valuable deletion comes from \(P_1\).
\begin{itemize}
    \item We have $\tau_2(P_2)<v_2(T)$.
    \item We can move some good $t$ from $P_1$ to $P_2$
    while preserving the requirements in our minimization
    and ensuring that $\tau_1(P_1-t)>v_1(T)$.
\end{itemize}
Establishing these two consequences is the main technical
difficulty in this case. The details are given in
Section~\ref{core:active}, using the structural results
of Sections~\ref{sec:commoncut} and~\ref{sec:omission}.

The purpose of our minimization now becomes clear.
After moving $t$ from $P_1$ to $P_2$, we have
$\tau_3(P_1-t)<\tau_3(P_1)$. By minimality, helper~$3$'s
most valuable deletion must now come from $P_2+t$.
Applying the first consequence with the roles of
helpers $1$ and $2$ interchanged gives
$\tau_1(P_1-t)<v_1(T)$, contradicting the second
consequence.

This establishes~(iii) for inclusion-minimal high
bundles. The general case follows by shrinking any
high bundle to an inclusion-minimal high subset,
which preserves joint-vacancy with $T$ and can only
decrease the deletion values.

\medskip
\noindent\emph{Obtaining a full-coverage assignment.}
We finally prove~(i). Among all inclusion-minimal high
bundles jointly-vacant with $T$, choose $S_0$ minimizing
$\Phi(S_0)$.

The first case is impossible, since it would produce
a bundle $S_1$ with $\Phi(S_1)<\Phi(S_0)$. Releasing
the holder of $P$ and shrinking $P$ to $S_1$ would
make $S_1$ and $T$ jointly-vacant, contradicting
our choice of $S_0$.

We are therefore in the second case. In particular,
we can seat two helpers who both prefer their receipts
to $T$. Keeping this full-coverage requirement for the
two seated helpers, enlarge $S_0$ to an inclusion-maximal
bundle $U$ that can still be left free together with $T$.

The key idea is now to interchange the roles of the
two free bundles in the argument of the second case.
Previously, we reserved $S_0$ and considered the
three-agent instance on $M-S_0$ with floors $\tau_i(S_0)$.
We now reserve $T$ and consider the three-agent instance
on $M-T$ with floors $v_i(T)$. The other free bundle
is now $U$.

Suppose no full-coverage assignment exists. The two
restrictions used in the second case continue to hold.
First, by Theorem~\ref{thm:three}(i), no witness exists
at these new floors. Second, leaving a good $g$ unused
forces at least one of the two holders to strongly envy
$U+g$, since otherwise absorption would contradict
the maximality of $U$.

Consequently, if the remaining helper could never take
a free bundle while respecting the full-coverage
requirement for $T$, the same argument as in the
second case would imply that at most one helper $i$
satisfies $v_i(U)>v_i(T)$. However, by~(iii) and
genericity, at least two helpers satisfy
\[
    v_i(U)\ge v_i(S_0)\ge\tau_i(S_0)>v_i(T),
\]
a contradiction.

Hence, the remaining helper can take a free bundle
in some such partition. She cannot take $T$, since
this would make the high bundle $U$ a vacancy.
She must therefore take $U$ while covering $T$ in
full. This gives the desired full-coverage assignment,
proving~(i).

\section{Proof of Claim~\ref{claim:vacancy}}
\label{sec:claim2}
We prove Claim~\ref{claim:vacancy} for \emph{any} high bundle $S$
satisfying (a) and (b) of Claim~\ref{claim:existence}.
Again, we keep the counterexample assumption in this section.
In (a), let $h_0$ be the extra good.
Since $T$ is free, $S+h_0$ is disjoint from $T$.
Write
\[f_i=\tau_i(S)\qquad(i=1,2,3).\]

\begin{definition}[Active and inactive helpers]
\label{def:active}
A helper $i$ is \emph{active} if $v_i(T)>f_i$ and
\emph{inactive} if $v_i(T)<f_i$.
\end{definition}

By genericity, $v_i(T)\ne f_i$ for every helper $i$,
since $T$ is nonempty and disjoint from $S$.
Thus, every helper is either active or inactive.
Intuitively, a helper is active precisely when receiving $T$ alone suffices to meet her utility floor.
Since $S$ and $T$ are fixed, activeness is a stationary property.

Observe that there is at most one active helper.
Indeed, by condition~(a) of Claim~\ref{claim:existence}, there exists a full-coverage assignment in which a helper holds $S+h_0$. 
Releasing this helper shows that $S+h_0$
and $T$ are jointly-vacant. 
By Proposition~\ref{prop:linked}(i), $S$ and $T$ are also jointly-vacant. 
Since $S$ is high, Lemma~\ref{lem:links}(iii) implies that at most one helper is active.
We will show in Section~\ref{sec:first} that \emph{there is exactly one active helper}.

Our goal is to show that $S$ is a vacancy. Equivalently, we seek
a complete EFX allocation of $M-S$ among the three helpers in which
each helper $i$ receives a bundle worth at least $f_i=\tau_i(S)$.
These utility floors ensure that no helper strongly envies $S$.

Consider the full-coverage assignment guaranteed by condition~(a),
and denote the three occupied bundles by $P_1,P_2,S+h_0$.
A natural attempt is to replace $S+h_0$ by $T+h_0$ while keeping
$P_1$ and $P_2$ unchanged. This would allocate exactly the goods in $M-S$ and leave $S$ free. 
Unfortunately, as we will show below, at least one of the holders of $P_1$ and $P_2$ must strongly envy $T+h_0$ (the omission property mentioned below). 
Thus, a more substantial redistribution of goods is necessary. Our proof proceeds in three steps.

\paragraph{Step 1. Establishing properties and identifying the active helper.}
In Section~\ref{sec:first}, we study how two helpers can divide
the goods in $M\setminus(S\cup T)$. We establish two properties that will be used
repeatedly throughout the proof. 
The first, called the \emph{omission property} (Proposition~\ref{prop:physical}(i)), concerns the case where at least one
good $g\in M\setminus(S\cup T)$ remains unallocated.
It states that, if two helpers receive disjoint bundles in mutual EFX and meet their utility floors, then, for every unallocated good $g\in M\setminus(S\cup T)$, at least one of them must strongly envy $T+g$.
The second, called the \emph{support bound} (Proposition~\ref{prop:physical}(ii)), concerns the case where all goods in $M\setminus(S\cup T)$ are allocated to the two helpers under certain conditions.
It states that, if the two helpers additionally allocate all the goods in $M\setminus(S\cup T)$ between them and both strictly prefer their own bundles to $T$, then the remaining helper must strongly envy at least one of the two allocated bundles, even if she receives her preferred bundle among $S$ and $T$.

We then apply the omission property to the initial assignment
$P_1,P_2,S+h_0$ guaranteed by condition~(a). Retaining only the
assignments of $P_1$ and $P_2$ leaves exactly one good, $h_0$,
unassigned among the goods of $M\setminus(S\cup T)$.
The omission property implies that at least one holder strongly
envies $T+h_0$. 
We show in Proposition~\ref{prop:physical}(iii) that this helper must be active. 
Hence, as remarked earlier, by Lemma~\ref{lem:links}(iii), this helper is the unique active helper.
We label her agent~$1$ throughout the remainder of the proof.

\paragraph{Step 2. Choosing a suitable split of $M\setminus(S\cup T)$.}
Recall that, in the initial full-coverage assignment, agents~\(1\) and~\(2\) hold \(P_1\) and \(P_2\), respectively, while agent~\(3\) holds \(S+h_0\).
In Section~\ref{sec:vary}, we fix \(S,T\) and the identity of the unique active helper, agent~\(1\).
We consider all possible partitions of $M\setminus(S\cup T)$ into two new bundles and an extra good.
From now on, we continue to use \(P_1,P_2\) to denote the two bundles in the new partition under consideration, which may differ from those in the initial full-coverage assignment, and use $h$ to denote the extra good.
That is, we consider partitions of the form
\[
    M\setminus(S\cup T)=P_1+P_2+h.
\]
We also allow either inactive helper to serve as agent~\(2\), with the other called agent~\(3\).

We consider only those choices of partitions for which agents~\(1\) and~\(2\), receiving \(P_1\) and \(P_2\) in the new partition respectively, are mutually EFX, both cover \(S+h\) on deletion, and both cover \(T\) in full.
We temporarily impose no requirement on agent~\(3\).

Among all such choices, we select one maximizing $v_1(P_1)$,
with a tie-breaking rule that yields the following inequalities.
\[
    v_1(P_2)<f_1,\qquad
    v_2(P_1)<f_2,\qquad
    \max\{v_3(P_1),v_3(P_2)\}<f_3.
\]
In other words, each of $P_1$ and $P_2$ is worth less than the
utility floor of either helper other than its holder. These
inequalities, together with the maximality of $v_1(P_1)$,
provide the basis for the exchange in the final step.

\paragraph{Step 3. Exchanging goods and applying the three-agent completion theorem.}
We now fix the partition \(M\setminus(S\cup T)=P_1+P_2+h\) and the identities of agents~\(2\) and~\(3\) selected in Step~2.
In Section~\ref{sec:complete}, we redistribute the goods in \(P_1,P_2,T\) and the extra good \(h\) among the three helpers.
Although agent~$3$ values each of $P_1,P_2,T$ below her floor,
we show that replacing a suitable good of $P_1$ by $h$ gives
her a bundle worth more than $v_3(S)$. Starting from this
observation, we construct, through a further exchange of goods,
a feasible partial allocation of $M-S$ satisfying the hypotheses
of Theorem~\ref{thm:three}(ii). Applying that theorem yields
a complete feasible allocation of $M-S$, establishing that $S$
is a vacancy.

\subsection{Properties of splits, and uniqueness of active helper}
\label{sec:first}
In this subsection, we establish the key properties for a split of $M\setminus (S\cup T)$ among two helpers.
We also show that there is a unique active (Definition~\ref{def:active}) helper.

\begin{definition}[Support]\label{def:support}
Let $j,k$ be two distinct helpers. An ordered partition $(G,H)$
of $M\setminus(S\cup T)$ is called a \emph{support} for agents $j$ and $k$ if
assigning $G$ to agent $j$ and $H$ to agent $k$ satisfies
all three conditions below.
\begin{enumerate}[label=\textup{(\roman*)},nosep]
    \item The two agents are mutually EFX, i.e.,
    \[
        v_j(G)\ge \tau_j(H)
        \quad\text{and}\quad
        v_k(H)\ge \tau_k(G).
    \]
    \item Both agents meet their utility floors, i.e.,
    \[
        v_j(G)\ge f_j
        \quad\text{and}\quad
        v_k(H)\ge f_k.
    \]
    \item Both agents strictly prefer their own bundles to $T$,
    i.e.,
    \[
        v_j(G)>v_j(T)
        \quad\text{and}\quad
        v_k(H)>v_k(T).
    \]
\end{enumerate}
\end{definition}

In other words, a support allows two helpers to occupy $G$
and $H$, leaving $S$ and $T$ free, with both helpers covering
$T$ in full.

\begin{proposition}\label{prop:physical}
Fix $T$ as in Definition~\ref{def:K-T} and any high $S$ satisfying
conditions~(a) and~(b) of Claim~\ref{claim:existence}.
\begin{enumerate}[label=\textup{(\roman*)},nosep]
\item \emph{Omission.} For every $g\in M\setminus(S\cup T)$, two helpers
holding disjoint subsets of $M\setminus(S\cup T\cup\{g\})$
in mutual EFX and meeting their utility floors cannot both
cover $T+g$ on deletion.
\item \emph{Support bound.} For any support $(G,H)$ for helpers $j,k$,
the remaining helper $i$ satisfies
\begin{equation}\label{eqn:support}
    \max\{\tau_i(G),\tau_i(H)\}
    >\max\{v_i(S),v_i(T)\}.
\end{equation}
\item \emph{The active helper.} 
There is exactly one active helper. In the full-coverage assignment in condition~(a) with partition
$(P_1,P_2,S+h_0,T)$, the active helper holds either $P_1$ or $P_2$. Moreover, Letting agent~$i$ be the active helper holding $P_i$ (where $i\in\{1,2\}$), we further have $\tau_i(T)>f_i$ and $\tau_i(T+h_0)>v_i(P_i).$
\end{enumerate}
\end{proposition}
\begin{proof}
For (i), meeting the floors ensures that the two helpers cover \(S\)
on deletion. If both also covered \(T+g\) on deletion, they could absorb
the remaining goods of $M\setminus(S\cup T\cup\{g\})$ by
Proposition~\ref{prop:absorb}(ii). This would make $S$ and $T+g$ jointly-vacant.
Both bundles are high, since $S$ is high by assumption and
$v_4(T+g)=K+v_4(g)>K$. This contradicts Proposition~\ref{prop:linked}(iii).

For (ii), the two helpers holding \(G,H\) are seated with \(S,T\)
free. If \eqref{eqn:support} failed, the missing helper could take
her favorite of \(S,T\). Taking \(T\) would leave a high vacancy, contradicting Proposition~\ref{prop:linked}(iv).
Taking \(S\) would give a full-coverage assignment in which she holds
\(S\), contrary to (b) in Claim~\ref{claim:existence}.

For (iii), the two holders of $P_1,P_2$ already cover $S$ on deletion
and $T$ in full. They can absorb $h_0$ by Proposition~\ref{prop:absorb}(ii),
so $S$ and $T$ are jointly-vacant. Before this absorption, (i) with $g=h_0$
implies that one of them fails to cover $T+h_0$ on deletion.
Call her agent~$1$ and her bundle $P_1$.
Since \(v_1(P_1)\ge v_1(T)\), the larger term in
\eqref{eqn:add} for \(T+h_0\) must be \(\tau_1(T)+v_1(h_0)\).
She also covers \(S+h_0\) on deletion. Thus,
\[
 \tau_1(T)+v_1(h_0)=\tau_1(T+h_0)>v_1(P_1)\ge f_1+v_1(h_0).
\]
Thus, \(\tau_1(T)>f_1\), so agent~\(1\) is active.
By Lemma~\ref{lem:links}(iii), there can be no more active helper.
\end{proof}

A support uses every good of $M\setminus(S\cup T)$. In contrast,
if we set aside $S+h_0$ and keep only $P_1$ and $P_2$ from the
assignment in~(a), we leave $h_0$ unused in $M\setminus(S\cup T)$.
We next vary both the identity of the unused good and the division
of the other goods between two helpers.

\subsection{Varying the split and the second holder}
\label{sec:vary}
By Proposition~\ref{prop:physical}(iii), there is a unique active helper, and we will assume this unique helper is agent $1$ from now on. 
Proposition~\ref{prop:physical}(iii) gives
\begin{equation}\label{eqn:activestart}
 \tau_1(T)>f_1,\quad v_2(T)<f_2,\quad v_3(T)<f_3,\quad \tau_1(T+h)>v_1(P_1).
\end{equation}
After fixing agent $1$ to be the active helper, we allow either of the two inactive helpers to serve as agent~$2$, with the other called agent~$3$. Whenever we interchange their labels, their valuations and utility floors are relabeled accordingly.

With the initial labeling, agents~$1$ and~$2$ hold $P_1$ and $P_2$, respectively, while agent~$3$ holds $S+h_0$. 
We now allow $P_1$, $P_2$, the extra good $h$ (initially $h_0$), and the identity of agent~$2$ to vary.
We retain all the requirements imposed on agents~$1$ and~$2$ by a full-coverage assignment, but temporarily impose no requirement on agent~$3$.

\begin{definition}[Mark and low mark]\label{def:mark}
A \emph{mark} consists of a choice of an inactive helper as
agent~$2$ and a partition of $M\setminus(S\cup T)$ into two
bundles $P_1,P_2$ and a single good $h$ satisfying
\begin{equation}\label{eqn:numerical}
\begin{aligned}
v_1(P_1)&>\max\{v_1(T),v_1(S),f_1+v_1(h),\tau_1(P_2)\},\\
v_2(P_2)&>\max\{v_2(S),f_2+v_2(h),\tau_2(P_1)\}.
\end{aligned}
\end{equation}
We call $v_1(P_2)$ and $v_2(P_1)$ the \emph{cross values}
of the mark. A mark is called \emph{low} if both cross values
are below the respective utility floors, i.e.,
\[
    v_1(P_2)<f_1
    \quad\text{and}\quad
    v_2(P_1)<f_2.
\]
\end{definition}

By \eqref{eqn:add}, genericity, and the inactivity of agent~$2$,
the inequalities in \eqref{eqn:numerical} are equivalent to
requiring that agents~$1$ and~$2$ are mutually EFX, both cover
$S+h$ on deletion, and both cover $T$ in full. Indeed, covering
the nonempty bundle $T$ in full forces both assigned bundles to
be nonempty, so disjointness and genericity make the comparisons
strict. For agent~$2$, $v_2(T)<f_2$ makes the comparison with $T$
redundant. 

The initial assignment $(P_1,P_2,S+h_0,T)$ provides a mark with $h=h_0$, and, as mentioned, we will update $P_1,P_2$, the identity of $h$, and the identity of agent $2$.


Before stating the next lemma, it is instructive to compare
a mark (Definition~\ref{def:mark}) with a support (Definition~\ref{def:support}). If $P_1,P_2$ form a support for
agents~$1,2$, then all goods in $M\setminus(S\cup T)$ are
allocated to these two agents. By
Proposition~\ref{prop:physical}(ii), agent~$3$ must strongly
envy at least one of $P_1,P_2$ even if she receives her
preferred bundle among $S$ and $T$.

At a mark, exactly one good $h$ remains unallocated among
the goods in $M\setminus(S\cup T)$, and both holders are
additionally required to cover $S+h$ on deletion.
Recall that, in defining a mark, we temporarily imposed
no requirement on agent~\(3\).
Interestingly, the first assertion of the following lemma
shows that agent~\(3\) nevertheless values \emph{both}
\(P_1\) and \(P_2\) strictly below her utility floor
\(f_3=\tau_3(S)\).
This difference between supports and marks will play a
crucial role in the exchange in Section~\ref{sec:complete}.

The remaining two assertions concern the cross values of
a mark and will allow us to select a low mark while
maximizing the utility of the active helper.

\begin{lemma}\label{lem:marks}
The following hold for either second holder (either choice of the inactive helper serving as agent~\(2\)).
\begin{enumerate}[label=\textup{(\roman*)}]
\item At every mark, \(v_3(P_2)<f_3\) and \(v_3(P_1)<f_3\).
\item At every mark, \(v_1(P_2)<f_1\) if and only if \(v_2(P_1)<f_2\).
\item For a fixed second holder, any mark Pareto maximal for
\((v_1(P_1),v_2(P_2))\) among marks with this holder is low.
\end{enumerate}
\end{lemma}

The proof of Lemma~\ref{lem:marks} is technical and is deferred to Appendix~\ref{append:marks}.
It uses both the restrictions on unused goods established in Part~I of Appendix~\ref{append:common-four} and the additional restrictions on shared bundles established in Part~II.
The main idea of the proof is as follows.
Since $S$ is high, a complete feasible allocation of $M-S$
with utility floors $f_i=\tau_i(S)$ would make $S$ a vacancy,
contradicting Proposition~\ref{prop:linked}(iv).
Hence, Theorem~\ref{thm:three}(i) rules out the existence
of any witness. Intuitively, if agent~$3$ values either
occupied bundle above her floor, or if either cross value
exceeds the corresponding floor, we gain additional
flexibility in redistributing goods among the helpers.
We exploit this flexibility to derive a contradiction
to the nonexistence of witnesses or to the Pareto
maximality of the mark.

We can now see why it suffices to impose requirements
on only two helpers when defining a mark.
By Lemma~\ref{lem:marks}(i) and the inactivity of agent~\(3\),
we have
\[
    v_3(S+h)>f_3>
    \max\{v_3(P_1),v_3(P_2),v_3(T)\}.
\]
Thus, agent~\(3\) strictly prefers \(S+h\) to each of
the other three bundles.
Consequently, every mark can be extended to a full-coverage
assignment by assigning \(S+h\) to agent~\(3\).
Moreover, agent~\(2\) covers \(T+h\) in full by \(v_2(T)<f_2\) and \eqref{eqn:numerical}.
By omission at \(h\), we have at every mark
\begin{equation}\label{eqn:third}
 v_3(P_2),v_3(P_1)<f_3,\qquad v_2(P_2)>v_2(T+h),\qquad \tau_1(T+h)>v_1(P_1).
\end{equation}

Our next goal is to maximize the utility of agent~$1$ over all marks, including both possible choices of the inactive helper receiving $P_2$. 
The following lemma shows that we can achieve this maximum while also requiring the mark to be low.

\begin{lemma}\label{lem:selection}
There exists a low mark that maximizes $v_1(P_1)$
among all marks.
\end{lemma}
\begin{proof}
Choose a mark maximizing $v_1(P_1)$ among all marks,
where either inactive helper may serve as agent~$2$.
Fix the identity of agent~$2$ to be the helper receiving
$P_2$ in this mark.

Among all marks with this fixed choice of agent~$2$
that attain the same maximum value of $v_1(P_1)$,
choose one maximizing $v_2(P_2)$.

We claim that the resulting mark is Pareto maximal
for $(v_1(P_1),v_2(P_2))$ among all marks with this
fixed choice of agent~$2$. Indeed, any Pareto improvement
would either strictly increase $v_1(P_1)$, contradicting
the first maximization, or preserve $v_1(P_1)$ and
strictly increase $v_2(P_2)$, contradicting the second
maximization.

By Lemma~\ref{lem:marks}(iii), the selected mark is low.
\end{proof}

Now choose, among \emph{all low marks} attaining this global maximum,
one minimizing \(v_1(h)\), allowing either holder. For this fixed mark we have
\begin{equation}\label{eqn:reddata}
\begin{aligned}
 v_1(P_1)&>\max\{v_1(S),v_1(T),f_1+v_1(h)\}, & v_1(P_2)&<f_1,\\
 v_2(P_2)&>\max\{v_2(S),f_2+v_2(h)\}, & v_2(P_1)&<f_2,\\
 v_3(P_2),v_3(P_1),v_3(T)&<f_3, & \tau_1(T+h)&>v_1(P_1).
\end{aligned}
\end{equation}
Any alternative mark keeping \(P_1\) must also be low. Indeed either
possible second holder values \(P_1\) below her floor, so
Lemma~\ref{lem:marks}(ii) applies. Thus, an exchange producing a mark
can neither improve \(P_1\) for agent~\(1\) nor keep \(P_1\) and leave a cheaper
spare good for agent~\(1\).

\subsection{The exchange and completion}
\label{sec:complete}
Throughout this subsection, we fix the low mark selected at
the end of Section~\ref{sec:vary}. In particular, we fix the
identities of the three helpers, the bundles $P_1,P_2$, and
the extra good $h$. Recall that this mark maximizes $v_1(P_1)$
among all marks and minimizes $v_1(h)$ among all low marks
attaining this maximum.

Recall that each of $P_1,P_2,T$ is worth less than
$f_3$ to agent~$3$. We first show that, by adding
the spare good $h$ to $P_1$ and removing a suitably
chosen good from $P_1$, we can obtain a bundle that
agent~$3$ values even more than $S$.

To see this, consider assigning $P_1+h$ and $P_2$
to agents~$1$ and~$2$, respectively. Since the
selected mark is low, we have
\[
    v_2(P_1+h)<f_2+v_2(h)<v_2(P_2),
    \qquad
    v_1(P_2)<f_1<v_1(P_1).
\]
Thus, neither agent envies the other. Moreover, both
agents still meet their utility floors and strictly
prefer their own bundles to $T$. Since all goods in
$M\setminus(S\cup T)$ are now allocated to these two
agents, $(P_1+h,P_2)$ forms a support.

Applying the support bound in
Proposition~\ref{prop:physical}(ii), we obtain
\[
    \max\{\tau_3(P_1+h),\tau_3(P_2)\}
    >\max\{v_3(S),v_3(T)\}.
\]
Since $v_3(P_2)<f_3\le v_3(S)$, we must have
\[
    \tau_3(P_1+h)>v_3(S)\ge f_3.
\]

Let $t$ be the cheapest good in $P_1$ according to agent~$3$,
and define $J=P_1-t+h$. Since deleting $h$ from $P_1+h$
leaves $P_1$, whose value to agent~$3$ is below $f_3$, we
must have $\tau_3(P_1+h)=v_3(J)$. Consequently,
\begin{equation}\label{eqn:J}
    v_3(J)>v_3(S)
    \qquad\text{and}\qquad
    v_3(t)<v_3(h).
\end{equation}

Giving \(J\) to agent~\(3\) leaves \(T,P_2\), and the displaced
good \(t\) for the other two helpers. Since agent~\(1\) is active,
a natural first attempt is to give her \(T\) and let agent~\(2\)
keep \(P_2\) and take \(t\) as well. The resulting allocation
\((T,P_2+t,J)\) uses all of \(M-S\) and meets all three utility
floors. It must therefore violate EFX, since otherwise \(S\)
would be a high vacancy, contrary to
Proposition~\ref{prop:linked}(iv).

Suppose that agent~\(1\) strongly envies agent~\(2\) in this
allocation. Then we could give agent~\(1\) a deletion of
\(P_2+t\) that she prefers to \(T\). Since
\(v_1(P_2)<f_1<v_1(T)\), this deletion must take the form
\(P_2-e+t\) for some \(e\in P_2\).

This would free \(T\) for agent~\(2\), but \(T\) alone falls
below her utility floor. A natural idea is to offer the
removed good \(e\) to agent~\(3\) in exchange for a good
\(z\) from \(J\), which we can then give to agent~\(2\)
together with \(T\). As the following lemma shows, we can
carry out this exchange even while leaving some goods of
\(T\) unallocated.

\begin{lemma}
\label{lem:exchange}
At the low mark selected in Section~\ref{sec:vary}, let $t$ be the cheapest good in $P_1$ according to agent $3$ and $J=P_1-t+h$. 
There exist $U\subseteq T$, $e\in P_2$, and $z\in P_1-t$
such that the partial allocation of $M\setminus S$
given by
\[
    X_1=P_2-e+t,\qquad
    X_2=T-U+z,\qquad
    X_3=J-z+e,
\]
with $U$ being the set of unallocated goods, satisfies
\begin{align*}
 v_1(X_1)&>v_1(T)>\tau_1(X_3), & v_1(X_2)&<f_1,\\
 v_2(X_2)&>v_2(P_2), & \max\{v_2(X_1),v_2(X_3-h)\}&<f_2,\\
 v_3(X_3-h)&>f_3>v_3(P_2-e+U), & v_3(z)&<v_3(h).
\end{align*}
Moreover \(v_2(U)<v_2(t)=\min_{a\in X_1}v_2(a)\).
\end{lemma}

The proof of Lemma~\ref{lem:exchange} is deferred to Appendix~\ref{append:exchange}.
It uses both parts of Appendix~\ref{append:common-four}, together with Lemmas~\ref{lem:marks} and~\ref{lem:selection}.

\medskip
\paragraph{Proof sketch of Lemma~\ref{lem:exchange}.}
We first construct a candidate bundle for each of agents~\(1\)
and~\(2\). For the moment, we allow both candidates to contain \(t\).
\[
    X_1=P_2-e+t \quad\text{for agent~\(1\)},\qquad
    Q=T-U+t \quad\text{for agent~\(2\)}.
\]
We then keep \(t\) in \(X_1\) and use \(e\) to obtain a substitute
for \(t\) in \(Q\). The full proof appears in Appendix~\ref{append:exchange}.

\smallskip
\noindent\emph{Why agent~\(2\) wants part of \(T\) together with \(t\).}
To decide how much of \(T\) to give agent~\(2\), we start with
agent~\(1\)'s strong envy of \(T+h\) at \(P_1\) in \eqref{eqn:reddata}.
Choose an inclusion-minimal subset of \(T+h\) that she prefers to
\(P_1\). It must contain \(h\), since she prefers \(P_1\) to \(T\).
Write it as \(I+h\) and let \(Z=T-I\).

What happens if we exchange \(h\) and \(t\) between \(I+h\) and
\(P_1\)? We obtain \(I+t\) and \(J\). Two preliminary results
(Propositions~\ref{core:red} and~\ref{l:Jlow}) give
\(v_3(I+h)<f_3\) and \(v_1(J)<f_1\). Thus agent~\(3\) prefers
\(J\) to \(I+t\), since she values \(t\) less than \(h\).
Agent~\(1\) prefers \(I+t\) even to \(P_1\), since
\[
 v_1(I+t)-v_1(P_1)=v_1(I+h)-v_1(J)>0.
\]

The key step is to show that agent~\(2\) prefers \(I+t\) to
\(P_2\). Suppose otherwise. Since she also values \(J\) below
\(P_2\) by \eqref{eqn:reddata}, the partial allocation
\((I+t,P_2,J)\) would be envy-free, with only \(Z\) unused. Consider every way of dividing \(Z\) between
\(P_2\) and \(J\). Since agent~\(1\) prefers \(I+h\) to \(T=I+Z\),
she values \(Z\) less than \(h\). Even giving all of \(Z\) to
either rival therefore leaves that bundle below
\(f_1+v_1(h)<v_1(P_1)<v_1(I+t)\) for her. Yet each division
must violate EFX, so one of agents~\(2\) and~\(3\) must strongly
envy the other.

Comparing these divisions, we find a single good \(g\in Z\)
such that both agents always prefer the bundle containing \(g\)
(Lemma~\ref{l:pivotal}). We now give \(Z-g\) to agent~\(1\)
along with \(I+t\), balance \(J+g\) and \(P_2\) for agent~\(2\),
and let agent~\(3\) choose first. This forces the EFX violation
back to agent~\(1\). In Proposition~\ref{l:whigh} we use the
resulting bounds to find two goods \(x,y\in P_2\) such that we can
give \(P_2-x-y+h\) to agent~\(3\) and \(P_1+x\) to agent~\(1\),
where agent~\(1\) prefers \(x\) to \(y\). Both holders meet their
floors and satisfy mutual EFX, yet neither strongly envies
\(T+y\) even though \(y\) is unused.
This contradicts the omission property.

We now shrink \(I+t\) to an inclusion-minimal bundle \(Q\)
that agent~\(2\) prefers to \(P_2\). Thus she prefers \(P_2\)
to every deletion of \(Q\). Since even \(T\) falls below her
floor, \(Q\) must retain \(t\). Write \(Q=T-U+t\).
The goods we set aside will help us choose \(e\), and their
total value to agent~\(2\) is small. Indeed, \(v_2(Q)>v_2(T)\)
gives \(v_2(U)<v_2(t)\).

\smallskip
\noindent\emph{Which good should we remove from \(P_2+t\)?}
We now return to the allocation \((T,P_2+t,J)\) considered
before Lemma~\ref{lem:exchange}. In
Proposition~\ref{l:magend}, we show that the only violation
of EFX in this allocation is indeed agent~\(1\)'s strong
envy of agent~\(2\). Thus, there exists a good \(e\in P_2\)
such that agent~\(1\) prefers \(X_1=P_2-e+t\) to \(T\).

The difficulty is to choose \(e\) so that agent~\(2\)
also values \(X_1\) below her floor. In other words,
removing \(e\) must cost agent~\(1\) little enough to
preserve her preference for \(X_1\) over \(T\), but cost
agent~\(2\) enough to bring \(X_1\) below her floor.

Suppose every such deletion met agent~\(2\)'s floor. Then either
of the first two agents could hold agent~\(1\)'s favorite deletion while agent~\(3\)
holds \(J\). In Lemma~\ref{l:singlefind} we use this flexibility
and the support bound to show that agent~\(1\) could give up
\emph{two} goods from \(P_2+t\) and still prefer the remainder
to \(T\). This frees one good for each of the other two agents.
Give agent~\(3\) her preferred one together with \(J\), and call
the other \(b\). Although agent~\(2\) prefers \(t\) to \(b\), we can
compensate her with \(Z\). In the complete allocation
\((I+h,P_2-b+t,P_1-t+b+Z)\), we show that the only possible
EFX violation is agent~\(2\)'s strong envy of agent~\(3\).
In particular,
\(v_2(P_1-t+b+Z)>v_2(P_2-b+t)>v_2(P_1)\), so \(v_2(b+Z)>v_2(t)\).
Since \(Q\subseteq I+t\), all of \(Z\) lies in \(U\).
We can therefore replace \(t\) in \(Q\) by \(b+Z\) and
give \(U-Z\) to agent~\(1\). The resulting allocation is complete
and feasible, a contradiction.

Fix \(e\) with \(v_1(X_1)>v_1(T)\) and \(v_2(X_1)<f_2\).
To compare the candidates without using \(t\) twice, temporarily
replace \(t\) in \(X_1\) by \(U\). The proof of Lemma~\ref{l:removals} shows
that \((P_2-e+U,Q,J)\) is feasible and envy-free. Each agent
must value both other bundles below her floor, or she would
witness toward her preferred one and Theorem~\ref{thm:three}(i)
would give a completion. In particular,
\(v_1(Q)<f_1\) and \(v_3(P_2-e+U)<f_3\).

\smallskip
\noindent\emph{Why \(z\) can replace \(t\) in \(Q\).}
Return \(t\) to \(X_1\) and give \(e\) to agent~\(3\).
We want her to meet her floor even after deleting \(h\) from
her final bundle. To leave her as much value as possible after
this deletion, choose \(z\) to be her cheapest good in \(J+e-h\).
The proof of Lemma~\ref{l:Mprices} shows that \(X_1+h,J+e-h\)
form a support for agents~\(1,2\). Since \(v_3(X_1+h)<f_3\),
the support bound forces
\[
 v_3(X_3-h)=v_3(J+e-h-z)=\tau_3(J+e-h)>v_3(S).
\]
Deleting \(e\) would leave \(P_1-t\) below agent~\(3\)'s floor,
so \(z\in P_1-t\). The same lemma gives \(v_3(z)<v_3(h)\) and
\(v_2(X_3-h)<f_2\). Lemma~\ref{l:Mcap} ensures that agent~\(1\)
prefers \(T\) to every deletion of \(X_3\).

To see how agent~\(2\) values \(z\), temporarily give it to
agent~\(1\). In Lemma~\ref{l:tcheap} we show that \(X_1+z,X_3\)
form a support for agents~\(1,3\) and that \(h\) is agent~\(2\)'s
cheapest good in \(X_3\), so \(\tau_2(X_3)<f_2\). By the same support
bound, agent~\(2\) prefers some deletion of \(X_1+z\) to \(S\).
Deleting \(z\) leaves \(X_1\) below her floor. Hence her cheapest
good in \(X_1+z\) is some \(r\in X_1\), with \(v_2(r)<v_2(z)\).

Now give \(X_1+z-r\) to agent~\(2\) and \(X_3-h\) to agent~\(3\).
Neither envies the other, both prefer their bundles to \(T\),
and \(r,h\) remain unused. Lemma~\ref{core:unused}(ii) then gives
\(v_1(X_1+z-r)<f_1<v_1(X_1)\), so \(v_1(r)>v_1(z)\).
If \(r\in P_2\), exchanging \(r\) and \(z\) in the original mark
would improve both holders' bundles and lower both cross values,
contradicting the maximality of \(v_1(P_1)\). Hence \(r=t\).

Thus \(X_2=Q-t+z\) is worth more than \(Q\) to agent~\(2\)
and less to agent~\(1\). The exchange leaves precisely \(U\)
unused. Since \(t\) is agent~\(2\)'s cheapest good in \(X_1\),
our earlier bound \(v_2(U)<v_2(t)\) gives the last assertion
of the lemma.

\paragraph{Conclusion of the proof of Claim~\ref{claim:vacancy}.}
Consider the partial allocation $(X_1,X_2,X_3)$ given
by Lemma~\ref{lem:exchange}. Recall that
\[
    X_1=P_2-e+t,\qquad
    X_2=T-U+z,\qquad
    X_3=J-z+e,
\]
where $J=P_1-t+h$. Since
$M-S=P_1+P_2+T+h$, we have
\[
    M-S=X_1+X_2+X_3+U.
\]
Thus, $U$ is precisely the set of unallocated goods
in the three-agent instance on $M-S$.

We will apply Theorem~\ref{thm:three}(ii) with
$(i,j,k)=(1,2,3)$ to obtain a complete feasible
allocation of $M-S$.

We first verify that each agent meets her utility floor
and is EFX toward the bundles of the other two agents.

\smallskip
\noindent
\emph{Agent~$1$.}
Since agent~$1$ is active, $v_1(T)>f_1$.
By Lemma~\ref{lem:exchange},
\[
    v_1(X_1)>v_1(T)>f_1>v_1(X_2)
\]
and
\[
    v_1(X_1)>v_1(T)>\tau_1(X_3).
\]
Thus, agent~$1$ meets her floor, does not envy
agent~$2$, and is EFX toward agent~$3$.

\smallskip
\noindent
\emph{Agent~$2$.}
By Lemma~\ref{lem:exchange} and \eqref{eqn:reddata},
\[
    v_2(X_2)>v_2(P_2)>f_2>v_2(X_1).
\]
Moreover, since $v_2(X_3-h)<f_2$, we have
\[
\begin{aligned}
    v_2(X_3)
    &=v_2(X_3-h)+v_2(h)\\
    &<f_2+v_2(h)\\
    &<v_2(P_2)\\
    &<v_2(X_2),
\end{aligned}
\]
where the second inequality follows from
\eqref{eqn:reddata}.
Thus, agent~$2$ meets her floor and envies neither
agent~$1$ nor agent~$3$.

\smallskip
\noindent
\emph{Agent~$3$.}
By Lemma~\ref{lem:exchange},
\[
    v_3(X_3)
    =v_3(X_3-h)+v_3(h)
    >f_3+v_3(h).
\]
In particular, agent~$3$ meets her floor.
We will show a stronger property than envy-freeness
for agent~$3$. Even if all the unallocated goods in
$U$ were added to either $X_1$ or $X_2$, agent~$3$
would still strictly prefer her own bundle.

Indeed, by Lemma~\ref{lem:exchange} and \eqref{eqn:J},
\[
\begin{aligned}
    v_3(X_1+U)
    &=v_3(P_2-e+U)+v_3(t)\\
    &<f_3+v_3(h)\\
    &<v_3(X_3),
\end{aligned}
\]
where we use $v_3(P_2-e+U)<f_3$ and $v_3(t)<v_3(h)$.
Similarly, since agent~$3$ is inactive and
$v_3(z)<v_3(h)$, we have
\[
\begin{aligned}
    v_3(X_2+U)
    &=v_3(T)+v_3(z)\\
    &<f_3+v_3(h)\\
    &<v_3(X_3).
\end{aligned}
\]
Consequently, agent~$3$ envies neither agent~$1$
nor agent~$2$ in the partial allocation.

This establishes the feasibility of $(X_1,X_2,X_3)$.

Next, we verify the additional conditions of Theorem~\ref{thm:three}(ii).
For $(i,j,k)=(1,2,3)$, the first condition in
\eqref{eqn:close} requires
\[
    v_3(X_3)\ge
    \max\{\tau_3(X_1+U),v_3(X_2+U)\}.
\]
This follows immediately from the stronger inequalities established for agent~$3$.

The second condition requires that agent~$2$ value
every unallocated good no more than any good in $X_1$.
By Lemma~\ref{lem:exchange}, for every $g\in U$
and every $a\in X_1$, we have
\[
    v_2(g)\le v_2(U)
    <v_2(t)
    =\min_{b\in X_1}v_2(b)
    \le v_2(a).
\]
Thus, both conditions in \eqref{eqn:close} hold.

Finally, by Theorem~\ref{thm:three}(ii), there exists a complete
feasible allocation $(Y_1,Y_2,Y_3)$ of $M-S$ among
the three helpers. In particular, this allocation is
EFX and satisfies
\[
    v_i(Y_i)\ge f_i=\tau_i(S)
    \qquad\text{for every }i\in\{1,2,3\}.
\]
Hence, in the partition $(Y_1,Y_2,Y_3,S)$ of $M$,
all three helpers are seated and $S$ is free.
By definition, $S$ is a vacancy.

\section{Future Work}
The apparent problem that remains open is the existence of EFX allocations for more than four agents with additive valuations.
Indeed, this problem for many special cases on additive valuations is still open.
For example, the existence of EFX allocations for more than four agents is open even for restrictive additive valuations and for tri-valued additive valuations.
Resolving them may be a progress towards resolving the EFX problem for general additive valuations.

\section*{Disclosure of AI Usage}
The preliminary version of the proof was generated by OpenAI's Codex 6.3 Astra with both the Persistent and Pro modes.
We worked out by ourselves the proof structure presented in the main text of this paper.
We then interacted with OpenAI's Codex 6.3 Astra Pro to modify the proof based on our proposed structure.
We further used it to interpret many parts of the proof and to help us write this paper.
Below we discuss how we obtained the first version of the proof from interactions with Codex 6.3 Astra.

\paragraph{Phase I: finding necessary conditions for counterexamples.}
We started by focusing on searching for counterexamples, as we initially believed it is more likely a counterexample exists for four agents.
We directly asked Codex 6.3 Astra on Persistent mode to search for counterexamples, but it failed to find one.
We then began to think about the possibility for the existence of EFX allocations.
We also directly asked Codex 6.3 Astra on Persistent mode for this, but it again failed to resolve the problem at that time.
We then worked with Codex 6.3 Pro to find some natural necessary conditions for a non-existence counterexample.
We plan to derive a set of strong necessary conditions that are too strong so that no instance can satisfy.
This will show the existence of EFX allocations.

Plenty of necessary conditions for counterexamples had then been found through intensive interactions with Codex 6.3 Astra Pro.
At the end, we found one based on two or three helpers with corresponding vacant-pair and vacancy bundles to be promising (the terms ``helper'' and ``vacancy'' used in this paper were not originally used during our communication with Codex).
In addition, throughout this process, we also worked out two special cases.
For four agents where the valuation matrix has rank at most 2, a complete EFX allocation always exists.
For four agents with restrictive additive valuations, a complete EFX allocation always exists.
Many ideas eventually used in this paper had been derived in this first phase, including the two-agent cut-and-choose and absorption arguments, a transfer of a cheapest good, and the idea of maximizing the smaller value of two free bundles.

\paragraph{Phase II: five lines of investigation.}
We summarized our findings in a document, including the necessary conditions and the solutions to the more restrictive cases (restrictive additive valuations and valuation matrices with rank at most $2$) derived in Phase I.
We then organized the work into five Codex projects. 
All five received the same document at the start-up.
\begin{enumerate}
    \item Investigate whether a small perturbation of one agent's valuation could destroy all EFX allocations, and whether the four-agent problem could be reduced to a three-agent completion problem with utility floors.
    \item Use Hall's theorem and the cancellation properties of additive valuations to derive contradictions from the nonexistence of EFX allocations.
    \item Use linear programming to study the structural properties of extremal counterexamples to the existence of EFX allocations.
    \item Study how EFX allocations change when one agent's valuation varies continuously, and whether an allocation that ceases to be EFX can be repaired by redistributing the goods.
    \item Explore whether tools from combinatorial Hodge theory, particularly generating polynomials and log-concavity, could be used to establish the existence of EFX allocations.
\end{enumerate}

These five lines did not return a solution.
However, at some point, we initiated a new ``meta-project'' that summarizes the findings in those five independent projects, sees if there are any convergence, and continues working on the problem.
This new project eventually gave a first proof for the existence of EFX allocations for four agents.
It told us that it found the first and the fifth directions above are most helpful.

\bibliographystyle{plainnat}
\bibliography{reference}

\clearpage

\appendix
\setcounter{secnumdepth}{3}
\counterwithin{theorem}{section}
\counterwithin{equation}{section}
\renewcommand{\theHsection}{app.\Alph{section}}
\renewcommand{\theHtheorem}{app.\Alph{section}.\arabic{theorem}}
\renewcommand{\theHequation}{app.\Alph{section}.\arabic{equation}}
\renewcommand{\subsectionmark}[1]{\markboth{\thesubsection\quad #1}{}}
\newcommand{\proofat}[1]{\par\nobreak\hfill
 {\normalfont\small\hyperref[#1]{Proof in Section~\ref*{#1}, p.~\pageref*{#1}}}\par}
\newcommand{\route}[3]{\par\medskip\noindent
 {\sffamily\bfseries\color{inkblue}\hyperref[#1]{\ref*{#1}\quad #2}%
 \hfill\hyperref[#1]{p.~\pageref*{#1}}}\par\nobreak
 \vspace{-3pt}\noindent\ignorespaces #3\par}
\newcommand{\guidehead}[1]{\par\medskip
 {\sffamily\bfseries\color{teal}#1\par}\nobreak\vspace{-2pt}}
\newenvironment{overview}{\par\begingroup\setlength{\parindent}{0pt}\setlength{\parskip}{4pt}}{\par\endgroup}

\section{Structural properties of the three-agent completion problem}
\label{append:common-three}

We work in the three-agent setting of Section~\ref{sec:three-agent}.
Here and in Appendix~\ref{append:three}, \(M\) is the set of goods
available to the three agents. 
Recall that a partial allocation is \emph{feasible} if it is EFX and meets the three utility floors (Definition~\ref{def:feasible}). 
A \emph{completion} is a complete feasible allocation, with redistribution allowed.

In proving Theorem~\ref{thm:three}, the main technical challenge comes from proving (i), and (ii) will follow from (i) relatively easily.
Recall that Theorem~\ref{thm:three}(i) says that every \emph{witness} (Definition~\ref{def:witness}) has a completion.
The notion ``witness'' is the main focus in this section.

To be more specific, we will eventually prove Theorem~\ref{thm:three}(i) by contradiction.
We will assume that there exists an instance admitting a witness but no completion.
The purpose of the present appendix is to establish structural restrictions on such a hypothetical counterexample.
In particular, we identify conditions under which certain witnesses cannot exist and derive the resulting restrictions on feasible allocations and the agents' valuations.
In Appendix~\ref{append:three}, we will exploit these restrictions to progressively narrow down the structure of the counterexample and ultimately establish its impossibility.

To be further specific, in this section, we will consider \emph{a specific fixed bundle $B$} that can be potentially allocated to two agents $i$ and $j$ (i.e., with $v_i(B)\geq f_i$ and $v_j(B)\geq f_j$).
Let $k$ be the remaining agent.
We are particularly interested in witnesses of the following two forms.
\begin{itemize}
    \item \textbf{Possibility 1}: Agent $i$ takes some bundle $Z$, agent $j$ takes $B$, and agent $k$ takes some bundle $W$;
    \item \textbf{Possibility 2}: Agent $i$ takes $B$, agent $j$ takes some bundle $Z$, and agent $k$ takes some bundle $W$.
\end{itemize}
In the first possibility, agent $i$ witnesses toward $B$. In the second possibility, agent $j$ witnesses toward $B$.

We investigate two levels of restrictions on the existence of such witnesses.
\begin{itemize}
    \item \textbf{Weaker Restriction}: No such witness exists for a specified $B$ and a specified $W$, regardless of $Z$;
    \item \textbf{Stronger Restriction}: No such witness exists for a specific $B$, regardless of both $W$ and $Z$.
\end{itemize}

Section~\ref{a:fixed} investigates the consequences of the weaker restriction (assuming it holds), while Sections~\ref{a:balance}
and~\ref{a:subsets} investigate the consequences of the stronger restriction (assuming it holds).
In Section~\ref{a:envy}, we introduce a condition on the utility floors under which we can prove that these restrictions hold for particular choices of $B$ and $W$.

We then exploit these restrictions to establish two important results. 
Lemma~\ref{w:envy} shows that every feasible allocation
has at most one envy edge and derives bounds on how the agents value the envied bundle and its complement.
Lemma~\ref{w:move} investigates which of these properties are preserved when additional goods are added to the envied bundle in Lemma~\ref{w:envy}.
Both lemmas are stated in Section~\ref{a:envy} and proved in Sections~\ref{pr:envy} and~\ref{pr:move}, respectively.

\subsection{Seeking a witness with two fixed bundles}\label{a:fixed}

Recall from Definition~\ref{def:witness} that a feasible allocation
\(X\) is a witness in the order \((i,j,k)\) if
\[
 v_i(X_i)\ge v_i(X_j)\ge\max\{f_i,\tau_i(X_k)\}.
\]
In particular, if such a witness exists, then both \(i\) and \(j\)
value \(X_j\) at least as much as their respective floors,
by the witness condition for \(i\) and feasibility for \(j\).

Motivated by this observation, fix an arbitrary permutation
\((i,j,k)\) of \((1,2,3)\) (note that we do not assume that a witness exists in this order) and a bundle \(B\subseteq M\) satisfying
\(v_i(B)\ge f_i\) and \(v_j(B)\ge f_j\).
Thus, either \(i\) or \(j\) can receive \(B\) and meet her floor.
Denote
\[
 V=M-B,\qquad
 d_\ell=\max\{f_\ell,\tau_\ell(B)\}\qquad(\ell=i,j,k).
\]
Here, \(d_\ell\) denotes the least utility that \(\ell\) needs to meet her floor and satisfy EFX toward \(B\) when another agent holds \(B\).

\begin{definition}
Let \(W\subseteq V\) be a bundle.
\begin{itemize}
    \item \(W\) is \emph{light} if \(\tau_i(W)\le v_i(B)\) and
    \(\tau_j(W)\le v_j(B)\). Thus, either potential holder \(i\)
    or \(j\) of \(B\) would be EFX toward \(W\).

    \item \(W\) is \emph{compatible with \(B\)} if it is light and
    \(v_k(W)\ge d_k\). The latter condition ensures that \(k\)
    meets her floor and is EFX toward \(B\) upon receiving \(W\).
\end{itemize}
If \(W\) is compatible with \(B\), we say that \(k\) can take
\(W\) \emph{opposite} either holder of \(B\), meaning that both
agents meet their floors and satisfy mutual EFX.
\end{definition}



Suppose that $W$ is compatible with $B$. Thus, we can
assign $W$ to $k$ and $B$ to either $i$ or $j$ while
satisfying their utility floors and mutual EFX.
The question is whether we can find a suitable bundle
for the remaining agent so that she witnesses toward $B$.

The following lemma shows that if some available bundle
$Z$ is worth at least as much as $B$ to either $i$ or $j$,
then we can either construct such a witness or find a
compatible bundle that $k$ strictly prefers to $W$.

\begin{lemma}[Key lemma]\label{key:lemma}
Let \(W\) be compatible with \(B\) and let \(Z\subseteq V-W\).
If at least one of \(i,j\) values \(Z\) at least as much as \(B\),
then at least one of the following holds.
\begin{enumerate}[label=\textup{(\roman*)},nosep]
\item There is a feasible triple in which one of \(i,j\) witnesses toward
\(B\), the other holds \(B\), and \(k\) holds \(W\).
\item A proper subset \(W'\subsetneq Z\) is compatible with \(B\) and
\(v_k(W')>v_k(W)\).
\end{enumerate}
\end{lemma}
\begin{proof}
Choose an inclusion-minimal $H\subseteq Z$ such that
\[
    v_i(H)\geq v_i(B)
    \qquad\text{or}\qquad
    v_j(H)\geq v_j(B).
\]
Such a set exists because $Z$ satisfies at least one of
the two inequalities.

By minimality, every proper subset $G\subsetneq H$
satisfies both $v_i(G)<v_i(B)$ and $v_j(G)<v_j(B)$.
In particular,
\[
    \tau_i(H)\leq v_i(B)
    \qquad\text{and}\qquad
    \tau_j(H)\leq v_j(B).
\]

Without loss of generality, suppose \(v_i(H)\ge v_i(B)\).
Give \(H,B,W\) to \(i,j,k\), respectively.
By compatibility, \(j\) and \(k\)
meet their floors and satisfy mutual EFX. Agent \(j\) also covers
\(H\) on deletion by minimality. Since \(B\) meets \(i\)'s floor and
\(W\) is light,
\[
 v_i(H)\ge v_i(B)\ge\max\{f_i,\tau_i(W)\}.
\]
Thus, \(i\) meets her floor, does not envy \(j\), and covers \(W\)
on deletion. 

To check whether (i) holds, we only need to check whether \(k\) is EFX toward \(H\).
If \(v_k(W)\ge\tau_k(H)\), the proposed allocation is feasible
and gives \textup{(i)}. Otherwise, there is a good \(g\in H\) such
that \(W'=H-g\) satisfies \(v_k(W')>v_k(W)\). Since \(W'\) is a
proper subset of \(H\), minimality of \(H\) gives
\(\tau_\ell(W')\le v_\ell(W')<v_\ell(B)\) for each \(\ell\in\{i,j\}\).
Hence, \(W'\) is light. Moreover,
\(v_k(W')>v_k(W)\ge d_k\), so \(W'\) is compatible with \(B\).
As \(W'\subsetneq H\subseteq Z\), this proves \textup{(ii)}.
\end{proof}

The significance of Lemma~\ref{key:lemma} is that the
failure to construct a witness provides a way to strictly
improve the bundle of agent $k$ while preserving
compatibility with $B$. We will repeatedly exploit this
observation by considering compatible bundles of maximum
value to $k$.

We next consider the situation in which the first
conclusion of Lemma~\ref{key:lemma} fails.
For a fixed compatible bundle $W$, the following lemma
gives upper bounds on the values of bundles disjoint
from $B$ and $W$ to agents $i$ and $j$.
An important feature is that
\emph{one comparison by agent $k$ implies two strict
comparisons by agents $i$ and $j$}.
In particular, to establish that both $i$ and $j$
strictly prefer $B$ to $Z$, it suffices to verify that
$k$, upon receiving $W$, would be EFX toward $Z$.
This also implies that $Z$ is light.

\begin{lemma}[Upper bounds from a fixed bundle]\label{w:cap}
Let \(W\) be compatible with \(B\). Suppose no witness as in
Lemma~\ref{key:lemma}(i) exists with \(k\) holding this particular
\(W\). Then every \(Z\subseteq V-W\) satisfying
\(\tau_k(Z)\le v_k(W)\) also satisfies
\begin{equation}\label{app:bound}
 v_i(Z)<v_i(B)\qquad\text{and}\qquad v_j(Z)<v_j(B).
\end{equation}
\end{lemma}
\begin{proof}
Suppose one of the strict inequalities in \eqref{app:bound} fails.
Then at least one of \(i,j\) values \(Z\) at least as much as \(B\).
Since Lemma~\ref{key:lemma}(i) is excluded,
Lemma~\ref{key:lemma}(ii) will hold and give a proper subset \(W'\subsetneq Z\)
with \(v_k(W')>v_k(W)\).

Choose any \(g\in Z-W'\). Since \(W'\subseteq Z-g\), monotonicity gives
\[
 v_k(W')\le v_k(Z-g)\le\tau_k(Z)\le v_k(W).
\]
This contradicts \(v_k(W')>v_k(W)\).
\end{proof}

\paragraph{Two additional assumptions for the subsequent lemmas.}
For a fixed bundle \(B\) and its two possible holders \(i,j\), we
introduce the following assumptions for use in
Sections~\ref{a:balance} and~\ref{a:subsets}.
Notice that we will not assume them throughout the remaining subsections.
Instead, we will assume them only when explicitly stated.
\begin{enumerate}[label=\textup{(\alph*)},nosep]
\item\label{local:wit} No feasible allocation has one of \(i,j\) witnessing toward \(B\) while the other holds \(B\), regardless of the bundle assigned to \(k\).
\item\label{local:full} There is no complete feasible allocation \(X\) such that \(X_i=B\) or \(X_j=B\).
\end{enumerate}


Assumption~\textup{(a)} covers even partial allocations.
Lemma~\ref{w:cap} requires the absence of a witness of the form in
Lemma~\ref{key:lemma}(i) for one fixed \(W\). Assumption~\textup{(a)}
excludes such a witness for \emph{every} choice of \(W\), so we can
apply Lemma~\ref{w:cap} as the bundle assigned to \(k\) varies.
Section~\ref{a:envy} gives a sufficient condition for
\textup{(a)}.

Assumption~\textup{(b)} concerns only complete allocations. It holds
whenever there is no complete feasible allocation. Thus, if we
distribute all the goods and give \(B\) to \(i\) or \(j\), some floor
or EFX comparison must fail, even if nobody witnesses toward \(B\).

\subsection{Bounding the values of bundles outside the fixed bundle \(B\)}\label{a:balance}
Fix \(B\) and its two possible holders \(i,j\) as in
Section~\ref{a:fixed}. Recall that \(V=M-B\) and that
\(d_r=\max\{f_r,\tau_r(B)\}\). We assume \textup{(a)} and \textup{(b)} hold throughout
this subsection.

Suppose we would like to assign $B$ to one of $i,j$
and divide all the remaining goods in $V=M-B$ between
the other agent and $k$.

Consider a partition $V=P+Q$. We say that the partition
is \emph{balanced for $k$} if, regardless of which of
$P,Q$ agent $k$ receives, she is EFX toward the other
bundle. That is,
\[
    v_k(P)\ge\tau_k(Q)
    \qquad\text{and}\qquad
    v_k(Q)\ge\tau_k(P).
\]

The following lemma shows that, starting from a suitable
initial partition of $V$, we can obtain a partition into
two light bundles that is balanced for $k$, without
decreasing the smaller of the two values to $k$.
It also establishes upper bounds on the values of both
bundles to agents $i$ and $j$.

\begin{lemma}[Balancing]\label{w:balance}
Assume \textup{(a)} and \textup{(b)}.
Suppose we are given a partition \(V=P_0+Q_0\) in which both
bundles are worth at least \(d_k\) to \(k\) and at least one is
light. Let \(m=\min\{v_k(P_0),v_k(Q_0)\}\).

Then there is a partition $V=P+Q$ into two light bundles, each worth at least $m$ to $k$, that is balanced for $k$.
Moreover, we can simultaneously keep on their original sides all
goods \(g\in V\) satisfying
\begin{equation}\label{w:fixedgoods}
 v_k(g)\ge v_k(V)-2m.
\end{equation}
In every partition \(V=P+Q\) into two light bundles that is
balanced for \(k\) and satisfies \(v_k(P),v_k(Q)\ge d_k\), we have
\begin{equation}\label{w:balanced}
 v_r(P),v_r(Q)<d_r,\quad\text{and hence}\quad v_r(V)<2d_r
 \qquad(r=i,j).
\end{equation}
\end{lemma}
\begin{proof}
We first establish the existence of the desired partition
by maximizing the smaller of the two values to $k$.
The main difficulty is that only one of the two bundles
is initially known to be light. We will use
Lemma~\ref{key:lemma} to establish lightness of the other
bundle and then derive balance from maximality.

Consider all ordered partitions \(V=P+Q\) satisfying the following: at least one of \(P,Q\) is light, both \(P\) and \(Q\) are worth at least \(m\) to \(k\), and every good satisfying \eqref{w:fixedgoods} remains on its original side.
Such a partition exists, since the initial partition \(P_0,Q_0\)
satisfies all three conditions. Among all such partitions, choose
one maximizing
\(\min\{v_k(P),v_k(Q)\}\).
Subject to this, maximize the minimum cardinality of a bundle
attaining this smaller value.
Without loss of generality, suppose that \(P\) is light.

We first show that no light proper subset \(G\subsetneq Q\) can satisfy that \(v_k(G)>v_k(P)\).
Suppose otherwise.
Consider moving all goods in \(Q-G\) from \(Q\) to \(P\).

Since \(G\) is light, the new partition still has at least one
light bundle. Moreover, both bundles are worth at least \(m\)
to \(k\). We also have
\[
 v_k(Q-G)<v_k(Q)-m\le v_k(V)-2m,
\]
thus none of the moved goods satisfies \eqref{w:fixedgoods}.
Consequently, the new partition satisfies all three conditions.

Since \(v_k(Q)\ge v_k(G)>v_k(P)\), the original smaller value
is \(v_k(P)\). If \(v_k(Q-G)>0\), then both bundles in the new
partition are worth strictly more than \(v_k(P)\) to \(k\),
contradicting maximality.
If \(v_k(Q-G)=0\), then \(P+(Q-G)\) remains the unique bundle
of smaller value, but its cardinality strictly increases because
\(G\subsetneq Q\). This contradicts our tie-breaking rule.

We conclude that \(v_k(G)\le v_k(P)\)
for every light proper subset \(G\subsetneq Q\).

Since \(P\) is light and \(v_k(P)\ge m\ge d_k\), it is compatible
with \(B\). 
If \(i\) or \(j\) valued \(Q\) at least as much as \(B\), we could
apply Lemma~\ref{key:lemma} with \(W=P\) and \(Z=Q\).
There are two possible conclusions.
\begin{enumerate}[label=\textup{(\roman*)},nosep]
\item There is a witness toward \(B\). 
This contradicts assumption \textup{(a)}.
\item There is a proper subset \(G\subsetneq Q\) compatible with \(B\) and \(v_k(G)>v_k(P)\). 
Since compatibility implies lightness, this contradicts the previous conclusion.
\end{enumerate}
Thus both \(i\) and \(j\) value \(Q\) strictly less than \(B\).
In particular, \(Q\) is light.

Since \(Q\) is light, every subset of \(Q\) is also light.
Thus \(v_k(G)\le v_k(P)\) for every proper subset \(G\subsetneq Q\).
In particular, for every \(g\in Q\), we have
\(v_k(Q-g)\le v_k(P)\). Therefore,
\(v_k(P)\ge\tau_k(Q)\).
Since both bundles are now known to be light, repeating the
maximality argument with the roles of \(P\) and \(Q\) interchanged
gives \(v_k(Q)\ge\tau_k(P)\).
This proves that the partition is balanced for \(k\), completing
the existence part of the lemma.

It remains to prove \eqref{w:balanced}. Consider any partition
\(V=P+Q\) into two light bundles that is balanced for \(k\)
and satisfies \(v_k(P),v_k(Q)\ge d_k\).

Suppose that \(\max\{v_i(P),v_i(Q)\}\ge d_i\).
Without loss of generality, assume that \(v_i(P)\ge v_i(Q)\).
Give \(P,B,Q\) to \(i,j,k\), respectively. We verify that this
is a complete feasible allocation.
\begin{itemize}[nosep]
\item Agent \(i\) meets her floor and passes her EFX test toward
\(B\) because \(v_i(P)\ge d_i\). She does not envy \(k\) because
\(v_i(P)\ge v_i(Q)\).
\item Agent \(j\) meets her floor because \(v_j(B)\ge f_j\).
She passes her EFX tests toward both \(P\) and \(Q\) because
both bundles are light.
\item Agent \(k\) meets her floor and passes her EFX test toward
\(B\) because \(v_k(Q)\ge d_k\). She also passes her EFX test
toward \(P\) because the partition is balanced for \(k\).
\end{itemize}
This contradicts assumption~\textup{(b)}. Hence
\(v_i(P),v_i(Q)<d_i\).
Interchanging \(i\) and \(j\) gives \(v_j(P),v_j(Q)<d_j\).
Finally, by additivity, \(v_r(V)=v_r(P)+v_r(Q)<2d_r\) for \(r=i,j\).
\end{proof}

The advantage of a balanced partition is that we can
let $i$ choose her preferred bundle among $P,Q$ and
give the other bundle to $k$, knowing that $k$ will
satisfy her EFX comparison toward $i$. As the proof
shows, if $i$'s preferred bundle were worth at least
$d_i$, assigning $B$ to $j$ would then yield a complete
feasible allocation, contradicting \textup{(b)}.

An important consequence of Lemma~\ref{w:balance} is
that the bounds $v_i(V)<2d_i$ and $v_j(V)<2d_j$
are independent of the particular balanced partition.
Thus, once we find any initial partition satisfying
the hypotheses of the lemma, we immediately obtain
upper bounds on the values of \emph{all} goods outside
$B$ to both possible holders of $B$.

The previous rebalancing may change the very bundle \(P\) whose value we want
to bound. The next lemma keeps \(P\) unchanged and uses the bound
on all of \(V\) from Lemma~\ref{w:balance}. Moreover, it requires only one of
the two EFX comparisons defining balance and allows
some goods of $V$ to remain unallocated.

\begin{lemma}[One-sided comparison]\label{w:shift}
Assume \textup{(a)} and \textup{(b)}.
Let \(P,Q\subseteq V\) be disjoint, with at least one light. If
\[
 v_k(P)\ge d_k,\qquad v_k(Q)\ge\max\{d_k,\tau_k(P)\},
\]
then \(v_i(P)<d_i\) and \(v_j(P)<d_j\).
\end{lemma}
\begin{proof}
If \(Q\) is light, \eqref{app:bound} at \(Q\) makes \(P\) light as
well. Thus \(P\) is light in all cases. Enlarge \(Q\) to \(V-P\).
This preserves \(v_k(Q)\ge\max\{d_k,\tau_k(P)\}\).
Suppose \(v_i(P)\ge d_i\). The total bounds in Lemma~\ref{w:balance}
give \(v_i(Q)=v_i(V)-v_i(P)<d_i\) and \(v_j(V)<2d_j\). Assigning \(P,B,Q\) to
\(i,j,k\) would contradict \textup{(b)}. The only possible failure is
\(\tau_j(Q)>v_j(B)\).

Take \(D\subseteq Q\) minimal with \(v_j(D)>v_j(B)\), and put
\(G=V-D\). We have \(v_j(G)<d_j\) and \(v_i(D)<d_i\). Thus \(D\)
is light, and \eqref{app:bound} at \(P\) forces
\(\tau_k(D)>v_k(P)\). In particular \(D\) is compatible.
As \(G\) contains \(P\), the complete allocation \(G,B,D\)
can now fail only if \(\tau_k(G)>v_k(D)\).

Take \(H\subseteq G\) minimal with \(v_k(H)>v_k(D)\).
Since \(\tau_k(H)\le v_k(D)\), \eqref{app:bound} at \(D\) gives
\(v_i(H)<v_i(B)\). Give \(B,D,H\) to \(i,j,k\), respectively.
Agent \(i\) covers both other bundles in full, \(k\) covers \(D\)
in full and \(B\) on deletion, and \(v_j(H)\le v_j(G)<d_j\le v_j(B)\).
Thus \(j\) witnesses toward \(B\), contradicting \textup{(a)}.
Interchanging \(i,j\) proves the other bound.
\end{proof}

\subsection{Extending the valuation bounds using compatible subsets}\label{a:subsets}

Both Lemmas~\ref{w:balance} and~\ref{w:shift} require
at least one of the two bundles under consideration
to be light. In some cases, however, we can
only establish that one of these bundles contains
a subset compatible with $B$.

The purpose of this subsection is to show that this
information suffices to apply the preceding comparisons.
The following lemma establishes that, under
assumption~\textup{(a)}, the bundle of smaller value
to $k$ must be light.

\begin{lemma}[Compatible subset corollary]\label{key:subset}
Assume \textup{(a)}.
Let \(P,Q\subseteq V\) be disjoint and \(v_k(P)\ge v_k(Q)\).
If either bundle contains a subset compatible with \(B\), then
\[
 v_i(Q)<v_i(B),\qquad v_j(Q)<v_j(B),
\]
and \(P\) contains a compatible subset \(W\) with \(v_k(W)\ge v_k(Q)\).
\end{lemma}
\begin{proof}
Among all compatible subsets of \(P\) or \(Q\), choose \(W\) maximizing
\(v_k(W)\). If possible, choose such a maximizer from \(P\).
Let \(D\) denote the other bundle, so \(D=Q\) if we chose \(W\)
from \(P\), and \(D=P\) otherwise.

If either \(i\) or \(j\) valued \(D\) at least as much as \(B\),
Lemma~\ref{key:lemma} applied to \(W\) and \(Z=D\) would give
a witness forbidden by \textup{(a)} or a compatible subset of
\(D\) worth strictly more to \(k\) than \(W\). The latter contradicts
maximality. Thus both \(i\) and \(j\) strictly prefer \(B\) to \(D\),
so \(D\) is light.

If we had chosen \(W\) from \(Q\), then \(D=P\) and
\[
 v_k(P)\ge v_k(Q)\ge v_k(W)\ge d_k.
\]
Hence \(P\) itself would be compatible and would attain the maximum,
contrary to our choice of \(W\). We therefore chose \(W\) from \(P\),
and \(D=Q\). Finally, if \(v_k(Q)>v_k(W)\), then \(Q\) itself would
be compatible and would contradict maximality.
\end{proof}

Under assumption~\textup{(a)}, we can therefore replace the
lightness hypothesis of Section~\ref{a:balance} by a condition
that may be easier to verify. For disjoint \(P,Q\subseteq V\)
with \(v_k(P),v_k(Q)\ge d_k\), the following are equivalent.
\begin{enumerate}[label=\textup{(\roman*)},nosep]
\item At least one of \(P,Q\) is light.
\item At least one of \(P,Q\) contains a subset compatible with \(B\).
\end{enumerate}
Indeed, a light bundle among \(P,Q\) is itself compatible since
its value to \(k\) is at least \(d_k\). Conversely, given
\textup{(ii)}, if \(v_k(P)\ge v_k(Q)\), Lemma~\ref{key:subset}
shows that \(Q\) is light. If \(v_k(Q)\ge v_k(P)\), the same
argument shows that \(P\) is light. In particular, both bundles
are light in case of a tie.

Combining the above equivalence with
Lemma~\ref{w:shift} immediately gives the following
version of the one-sided comparison, in which the
lightness hypothesis is replaced by the existence
of a compatible subset.

\begin{lemma}[One-sided comparison with a compatible subset]\label{key:comparison}
Assume \textup{(a)} and \textup{(b)}.
Let \(P,Q\subseteq V\) be disjoint with \(v_k(P),v_k(Q)\ge d_k\).
Suppose at least one of \(P,Q\) contains a subset compatible
with \(B\). If \(v_k(Q)\ge\tau_k(P)\), then
\[
 v_i(P)<d_i\qquad\text{and}\qquad v_j(P)<d_j.
\]
\end{lemma}


\subsection{The floor condition and its structural consequences}\label{a:envy}

From this point through the end of Appendix~\ref{append:common-three},
we assume that the instance is generic in the sense of
Definition~\ref{def:generic}. In particular, all item values are
positive and each agent assigns distinct values to distinct bundles.

\paragraph{A condition on the floors.}
The next two lemmas use the following \emph{floor condition}.
\begin{quote}
For every agent \(r\) and every \(\varepsilon>0\), if we raise
\(f_r\) to \(f_r+\varepsilon\) and keep the other two floors
fixed, then no allocation is a witness in any order.
\end{quote}
Here the goods and valuations are fixed, but we may change both
the allocation and the order of the agents when looking for a
witness at the higher floors.

If no witness exists at the current floors, the condition holds
automatically. Indeed, a witness at higher floors would also be
a witness at the current floors.

If a witness exists, the condition is equivalent to the floors
being \emph{coordinatewise maximal among those admitting a witness}.
This means that we cannot raise one or more floors, without
lowering any other floor, and still have a witness. It suffices to
consider raising one floor at a time because any witness that
survives several increases also survives each increase on its own.

\paragraph{Consequences of the floor condition.}
Suppose that the floor vector $(f_1,f_2,f_3)$ satisfies
the floor condition. Then, for every feasible allocation
$X$ and every permutation $(i,j,k)$ for which $X$ is a
witness, we have
\begin{equation}\label{w:tight}
    f_i=v_i(X_j),\qquad
    f_j=v_j(X_j),\qquad
    f_k=v_k(X_k).
\end{equation}
To see why, consider how far we could raise each floor while
keeping \(X\) a witness in this order. For \(j\) and \(k\),
feasibility gives
\[
    f_j\le v_j(X_j)\qquad\text{and}\qquad f_k\le v_k(X_k).
\]
For \(i\), the witness condition gives
\[
    f_i\le v_i(X_j)\le v_i(X_i).
\]
In particular, even if \(i\) strictly prefers her own bundle to
\(X_j\), her floor can be at most her value for \(X_j\).

If any floor were strictly below its upper bound in
\eqref{w:tight}, we could raise that floor to the bound.
All agents would still meet their floors, the EFX comparisons
would be unchanged, and \(i\) would still witness toward \(X_j\).
This would contradict the floor condition.

\paragraph{Applying the comparisons of Section~\ref{a:balance}.}
Suppose the floor condition holds and there is no completion, that
is, no complete EFX allocation of \(M\) meeting all three floors,
even if previously allocated goods may be reassigned.
Consider a bundle \(B\) with \(v_i(B)\ge f_i\) and \(v_j(B)\ge f_j\).
The absence of a completion gives assumption~\textup{(b)} of
Section~\ref{a:fixed}. If either inequality is strict, we also
obtain assumption~\textup{(a)}. Indeed, if one of \(i,j\) witnessed
toward \(B\) while the other held it, then \eqref{w:tight} would give
\[
    v_i(B)=f_i\qquad\text{and}\qquad v_j(B)=f_j,
\]
regardless of which of the two agents held \(B\).

An envy edge supplies precisely the strict inequality we need.
If \(x\) envies \(z\) in a feasible allocation \(X\), the bundle
\(A=X_z\) satisfies
\[
    v_x(A)>v_x(X_x)\ge f_x,\qquad v_z(A)\ge f_z.
\]
Thus, both assumptions hold for \(B=A\) with possible holders
\(x,z\).

Having established that an envied bundle satisfies
the two assumptions of Section~\ref{a:fixed}, we now
investigate the structure of envy in feasible
allocations.

The following lemma shows that the envy graph of
every feasible allocation has at most one edge.
Moreover, if an envy edge exists, it establishes
bounds on how the three agents value the envied
bundle and its complement.
Proof of Lemma~\ref{w:envy} is deferred to Section~\ref{pr:envy}.

\begin{lemma}[Bounds at an envy edge]\label{w:envy}
Suppose the instance is generic and there is no completion.
Suppose also that increasing any one floor by any positive amount
while keeping the other two fixed leaves no witness in any order.

Then every feasible allocation \(X\) satisfies the following two
conclusions.
\begin{enumerate}[label=\textup{(\roman*)},nosep]
\item The envy graph of \(X\) has at most one edge.
\item If \(x\to z\) is an envy edge, let \(A=X_z\), let \(y\)
be the remaining agent, and put \(q_0=v_y(X_y)\). Then
\begin{equation}\label{w:envyprices}
\begin{aligned}
 v_y(A)&< f_y,& v_y(M-A)&>2q_0,\\
 v_i(M-A)&<2\max\{f_i,\tau_i(A)\} &&(i=x,z).
\end{aligned}
\end{equation}
\end{enumerate}
\end{lemma}

\paragraph{From an envied bundle to an enlargement.}
We next investigate what happens when we add goods to an
envied bundle. More precisely, by an \emph{enlargement} of
a bundle \(A\), we mean any bundle \(C\) satisfying
\(A\subseteq C\subseteq M\). We do not require \(C\) to
be allocated to any agent in a feasible allocation.

In Lemma~\ref{w:envy}(ii), relabel \(x,z,y\) as \(1,2,3\),
respectively. The envied bundle \(A\) meets the floors of
agents~\(1\) and~\(2\) but falls below agent~\(3\)'s floor.
Moreover, since \(q_0\ge f_3\), \eqref{w:envyprices} gives
\(v_3(M-A)>2f_3\), together with upper bounds on the value
of \(M-A\) to agents~\(1\) and~\(2\).
We would like to understand which structural properties
of \(A\) are preserved when we enlarge \(A\) to an
arbitrary bundle \(C\) such that \(v_3(M-C)>2f_3\).

We consider a slightly more general setting in which
\(A\) is any bundle satisfying the inequalities obtained
above, regardless of whether it arises from an envy edge.
Writing \(Y=M-A\), we require
\begin{equation}\label{w:movehyp}
\begin{aligned}
 s_1=v_1(A)&\ge f_1,& s_2=v_2(A)&\ge f_2,& v_3(A)&<f_3,\\
 v_1(Y)&<2p_1,& v_2(Y)&<2p_2,& v_3(Y)&>2f_3,\\
 p_1&=\max\{f_1,\tau_1(A)\},&
 p_2&=\max\{f_2,\tau_2(A)\}.
\end{aligned}
\end{equation}
Thus \(p_1\le s_1\) and \(p_2\le s_2\).
A \emph{trigger} for \(A\) is a subset \(W\) of \(Y\) with
\(v_3(W)<f_3\) and either \(v_1(W)>s_1\) or \(v_2(W)>s_2\).
Call \(A\) \emph{terminal} if it has no trigger in this order.

Enlarging \(A\) to \(C\) makes it harder to find a trigger.
Some goods of the original trigger may now belong to \(C\).
Even if the trigger remains intact, the agent who preferred it
to \(A\) may now prefer \(C\).

To see the role of the threshold \(2f_3\), first keep the
comparisons with \(A\) fixed. A trigger is worth less than
\(f_3\) to agent~\(3\). If the available goods are worth more
than \(2f_3\) to her, setting aside a trigger leaves more than
\(f_3\) in value. The proof uses these goods to find a second,
disjoint trigger for \(A\). As we add the goods of \(C-A\) one
at a time, at least one trigger for \(A\) survives each step,
so we can restore the pair.

The harder step is to obtain two disjoint triggers for \(C\)
itself, one for each of agents~\(1\) and~\(2\). The lemma also
shows that \(C\) still falls below agent~\(3\)'s floor.
Proof of Lemma~\ref{w:move} is deferred to Section~\ref{pr:move}.

\begin{lemma}[Enlargement]\label{w:move}
Assume the hypotheses of Lemma~\ref{w:envy}. Suppose in addition
that the floors are positive and that whenever \(v_i(D)=f_i\)
for some \(D\subseteq M\) and some agent \(i\), we have
\(v_j(D)\le f_j\) for every agent \(j\).

Let \(A\) satisfy \eqref{w:movehyp} and have a trigger.
For every \(C\) with \(A\subseteq C\subseteq M\), put \(\Gamma=M-C\).
If \(v_3(\Gamma)>2f_3\), then \(v_3(C)<f_3\) and there exist
disjoint bundles \(U',V'\subseteq\Gamma\) with
\[
 v_1(U')>v_1(C),\qquad v_2(V')>v_2(C),\qquad v_3(U'),v_3(V')<f_3.
\]
\end{lemma}

Sections~\ref{pr:envy} and~\ref{pr:move} prove
Lemmas~\ref{w:envy} and~\ref{w:move}, respectively.
The intermediate results in those sections are used only within
these proofs. Readers interested in the applications of the two
lemmas may proceed directly to Appendix~\ref{append:three}.

\subsection{Proof of Lemma~\ref{w:envy}}\label{pr:envy}

Throughout this proof we assume the hypotheses of Lemma~\ref{w:envy}.
In particular, the floor condition gives \eqref{w:tight} whenever
we construct a witness, even if we change the allocation or the order
of the agents. A \emph{row} means an agent's valuation. We first
prove that the envy graph has at most one edge. When an edge does
occur, an exchange at the two unenvied bundles will give the strict
bounds in \eqref{w:envyprices}.

\subsubsection{The envy graph}\label{w:graph}
There is an edge \(x\to z\) if \(x\) values \(z\)'s entire
bundle strictly above her own. A source has no incoming edge.
We shall use the following restriction to retain particular
edges during exchanges.

\begin{observation}\label{w:retain}
Suppose that \(x\to z\) in a feasible allocation, where
\(z\)'s bundle is \(A\). No feasible allocation can have either
of the following properties.
\begin{enumerate}[label=(\alph*)]
\item One of \(x,z\) holds \(A\) and the other, say \(i\), gets
      strictly more than \(v_i(A)\), with \(v_i(A)\) covering the
      third bundle on deletion.
\item The third row holds \(A\), both \(x,z\) receive strictly
      more than their respective values of \(A\), and one of
      \(x,z\) covers the other's new bundle on deletion at her
      value of \(A\).
\end{enumerate}
\end{observation}

\begin{proof}
Let \(Y\) be a proposed feasible allocation of either type.
In the original allocation, \(x\) envies the holder of \(A\), so
\[
    v_x(A)>f_x,\qquad v_z(A)\ge f_z.
\]
In particular, \(A\) meets the floors of both \(x\) and \(z\).

In case~\textup{(a)}, agent \(i\) witnesses toward \(A\) in \(Y\).
Indeed, she strictly prefers her new bundle to \(A\), and her
value for \(A\) suffices both to meet her floor and to cover the
third bundle on deletion. Since \(x\) either witnesses toward
\(A\) or holds it, \eqref{w:tight} gives \(f_x=v_x(A)\), a
contradiction.

In case~\textup{(b)}, the agent among \(x,z\) who covers the
other's new bundle on deletion at her value for \(A\) witnesses
toward \(A\). If this agent is \(x\), we again obtain
\(f_x=v_x(A)\). If she is \(z\), then \(x\) is the third agent
in the witness order. In that case \eqref{w:tight} gives
\[
    f_x=v_x(Y_x)>v_x(A)>f_x,
\]
again a contradiction.
\end{proof}

Given an allocation and a set of goods, a \emph{minimal improvement}
will mean a subset minimal under inclusion for being strictly
preferred by at least one row to its current bundle. Every row
covers its deletions at her current value. If \(P\) is a source's
bundle and \(h\) is unused, a minimal improvement in \(P+h\)
exists by positivity and contains \(h\), since nobody strictly
prefers \(P\) to her own bundle.

\begin{lemma}\label{w:path}
The envy graph is acyclic. For a source, no other row reachable
from it by an envy path can prefer a minimal improvement in
\(P+h\) to its own bundle.
\end{lemma}

\begin{proof}
Rotating the bundles of a directed cycle strictly improves all its
rows, preserving feasibility since the bundles are unchanged.
For the first edge \(x\to z\) of the cycle, \(x\) now holds
\(A\), the old bundle of \(z\). The improved row \(z\) covers any
remaining old bundle on deletion at \(v_z(A)\), contrary to
Observation~\ref{w:retain}(a).

For a path from the source, give the minimal improvement to its
last row if she prefers it, and give each other row on the path
the old bundle of her successor. The new bundles are disjoint because
the first bundle has been released. Everyone weakly improves, and
the single new bundle is covered on deletion at all old values.
For the first edge, the old holder of its target bundle improves
strictly and covers the remaining bundle on deletion from her old
value, whether that bundle is old or is the minimal improvement.
This again contradicts Observation~\ref{w:retain}(a).
\end{proof}

We use the following exchange twice. For this exchange alone,
label the two sources \(1,2\) and their bundles \(P_1,P_2\).
These labels are independent of the order in any witness.
Suppose the remaining row has no outgoing edge. For the same
unused \(h\) choose minimal improvements
\[
 W_i=D_i+h,\qquad P_i=D_i+E_i,\quad i=1,2.
\]
Suppose \(W_i\) improves the other source but does not improve
\(i\). Each row \(i\) values \(E_i\) above \(h\) and \(E_j\)
below \(h\) for the other index \(j\). Indeed, it strictly
prefers \(P_i\) to \(W_i\) by genericity, and \(W_j\) to \(P_j\)
since it strictly prefers \(W_j\) to \(P_i\).
Thus the bundles
\[
 X_1=D_2+E_1,\qquad X_2=D_1+E_2
\]
strictly improve both agents' own values. Each agent values
the other new bundle below her own old bundle. To check this last assertion for
\(X_i\), row \(j\) values it below \(D_j+h=W_j\), which she
values below \(P_j\).

Since \(X_1+X_2=P_1+P_2\), the remaining row values at least
one of \(X_1,X_2\), say \(X_i\), at most at her old value.
Give \(X_i\) to \(i\), \(W_i\) to \(j\), and keep the third
bundle fixed. This improves both sources. Feasibility follows since
\(X_i\) is covered in full by the other rows at old values, and
\(W_i\) on deletion by minimality. Any old edge from a source to
the fixed third row must persist. Otherwise the improving source
would exceed her value of that row's bundle and would cover the
other new bundle on deletion at her old, lower value, contrary to
Observation~\ref{w:retain}(a).

\begin{lemma}\label{w:oneedge}
Every feasible allocation has at most one envy edge.
\end{lemma}

\begin{proof}
First suppose a graph with a unique source occurs. Among feasible
allocations with this fixed graph maximize the sum of the three
own values. Since there is no complete feasible allocation, an unused \(h\)
exists. The unique source reaches every row in the acyclic graph.
By Lemma~\ref{w:path} only the source can prefer a minimal
improvement in \(P+h\), so the source does prefer it. Give it
to her. The other rows do not envy her, and her old outgoing
edges persist by Observation~\ref{w:retain}(a), since the other
bundles are unchanged. Her improvement cannot add outgoing edges.
This contradicts maximality at the fixed graph.

A graph with at least two edges and more than one source must
now consist of two sources both envying the third row. Again
maximize the sum of own values with this graph fixed. Label the
sources \(1,2\) locally and form \(W_1,W_2\) as above. Neither can improve the third row by
Lemma~\ref{w:path}. If \(W_i\) improves \(i\), giving it to her
preserves the two edges by Observation~\ref{w:retain}(a).
Any extra edge gives a unique source or a cycle, already excluded.
Thus the sum improves within the graph, a contradiction.
It follows that \(W_1,W_2\) improve only the other sources.
The exchange above again increases the sum, retaining both edges
and hence the entire graph. This proves the lemma.
\end{proof}

\subsubsection{Bounds at the envied bundle}\label{w:envysection}
\begin{proof}[Proof of Lemma~\ref{w:envy}]
The first assertion is Lemma~\ref{w:oneedge}. Fix a feasible allocation
with edge \(x\to z\), and write \(A=X_z\) and \(q_0=v_y(X_y)\)
as in the statement. Among feasible
allocations keeping \(A\) with \(z\), retaining the edge \(x\to z\)
and preserving at least the three original own values, maximize
the sum of own values. Let \(P,Q\) be the resulting bundles of
\(x,y\) with \(p=v_x(P)\), \(q=v_y(Q)\). Thus \(q\ge q_0\).
For a common unused good \(h\) choose minimal improvements
\[
 W=D_1+h\subseteq P+h,\qquad V=D_2+h\subseteq Q+h,
 \qquad E_1=P-D_1,\qquad E_2=Q-D_2.
\]
Neither source \(x,y\) can improve by taking the set formed
from her own bundle. That change would preserve the edge by
Observation~\ref{w:retain}(a) if \(x\) moves, and trivially if
\(y\) moves, contradicting maximality. By Lemma~\ref{w:path},
\(z\) cannot prefer \(W\) to \(A\). Hence \(v_y(W)>q\).
If \(v_x(V)>p\), the exchange of Section~\ref{w:graph} improves
both sources with \(A\) and the edge retained, impossible.
Thus \(z\) alone improves at \(V\).

This gives \(v_y(M-A)\ge v_y(Q+W)>2q\). Moreover
\[
 v_y(D_1+E_2)>q,\qquad v_z(D_1+E_2)<v_z(W)<v_z(A),\qquad v_x(V)<p .
\]
Indeed \(v_y(E_2)>v_y(h)\) since \(v_y(V)<q\), whereas
\(v_z(E_2)<v_z(h)\) since \(v_z(V)>v_z(A)>v_z(Q)\).

Suppose \(v_y(A)\ge f_y\). Put \(t=\max\{v_y(A),v_y(V)\}<q\),
and take \(J\subseteq D_1+E_2\) minimal for
\[
 v_x(J)>v_x(A)\quad\text{or}\quad v_y(J)\ge t .
\]
If \(v_y(J)\ge t\), give \(A,J,V\) to \(x,y,z\).
Row \(x\) covers \(J\) on deletion and \(V\) in full.
Row \(y\) covers both in full, and \(z\) improves on \(A\)
while \(v_z(J)<v_z(A)\). This violates
Observation~\ref{w:retain}(a).

If \(v_x(J)>v_x(A)\), give \(J\) to \(x\), let \(y\) choose
between \(A,V\), and give \(z\) the other bundle. Row \(y\)
earns \(t\) and covers \(J\) on deletion. Row \(z\) earns
at least \(v_z(A)\), covering \(J\) in full and the opposite
bundle on deletion by minimality of \(V\) if she takes \(A\).
Row \(x\) improves on \(A\) while \(v_x(V)<v_x(A)\). This violates
Observation~\ref{w:retain}(a) or (b) according to who holds
\(A\). Thus \(v_y(A)<f_y\).

Finally, apply Lemma~\ref{w:balance} with \(B=A\) and possible
holders \(x,z\). A witness toward \(A\) by either of these agents
with the other holding \(A\) would force \(f_x=v_x(A)\) by
\eqref{w:tight}, contradicting \(v_x(A)>f_x\). This verifies
\textup{(a)}, and the absence of a completion gives \textup{(b)}.
The split \(W,M-A-W\) reaches \(f_y\) on both sides since the
second bundle contains \(Q\), and \(f_y>\tau_y(A)\).
Both \(x,z\) cover \(W\) on deletion at their \(A\) values by
minimality. The balance bound gives the last line of
\eqref{w:envyprices}.
\end{proof}

\subsection{Proof of Lemma~\ref{w:move}}\label{pr:move}

We use the assumptions and notation of Lemma~\ref{w:move}.
A \emph{row} is an agent's valuation. We call a set \(3\)-high
if its value to agent \(3\) strictly exceeds \(f_3\), and \(3\)-low
if it is strictly below \(f_3\). At a bundle shared by two possible
holders we also call a light set \emph{clean}.

We will use \eqref{w:tight} in two ways. Consider a bundle \(B\)
that meets the floors of two possible holders \(i,j\), and let
\(k\) be the remaining agent. If one of \(i,j\) witnesses toward
\(B\) while the other holds it and \(k\) holds \(W\), then
\eqref{w:tight} gives
\[
    v_i(B)=f_i,\qquad v_j(B)=f_j,\qquad v_k(W)=f_k.
\]
Consequently, if either possible holder values \(B\) strictly
above her floor, assumption~\textup{(a)} of Section~\ref{a:fixed}
holds for \(B\), regardless of the bundle given to \(k\).
Even when both possible holders value \(B\) exactly at their
floors, we can exclude such a witness for any \emph{fixed}
compatible bundle \(W\) with \(v_k(W)>f_k\). This suffices to apply
Lemma~\ref{w:cap} with that \(W\). Assumption~\textup{(b)} holds
throughout because there is no completion.

\begin{proof}
\emph{Preserving two triggers.}
Fix \(A\subseteq C\subseteq M\) with \(v_3(\Gamma)>2f_3\), where \(\Gamma=M-C\).
We first show that if \(W\subseteq Y\), \(v_3(W)<f_3\),
\(v_1(W)>s_1\), then every \(D\subseteq Y-W\) with \(v_3(D)>f_3\)
satisfies
\begin{equation}\label{w:oppositetrigger}
 \tau_2(D)>s_2 .
\end{equation}
Indeed \(v_1(D)<p_1\) by the total bound. If
\(\tau_2(D)\le s_2\), apply Lemma~\ref{w:cap} at \(A\) with
agent~\(3\) on \(D\) and \(W\) as test. Indeed \(D\) is light,
\(v_3(D)>f_3>v_3(A)\), and \(\tau_3(W)<f_3\). The conclusion
\(v_1(W)<s_1\) is impossible. This proves
\eqref{w:oppositetrigger}. For \(D\) minimal \(3\)-high,
a \(v_2\)-best deletion is \(3\)-low. It cannot attain \(f_3\)
since it strictly exceeds \(f_2\). The same conclusions apply
with agents~\(1\) and \(2\) reversed.

We now remove the goods of \(C-A\) from \(Y\) one at a time.
Throughout this process, the triggers are for the \emph{original}
bundle \(A\), so the comparisons are always with \(s_1\) and \(s_2\).
We claim that the remaining goods contain two disjoint triggers
for \(A\), one for each of agents~\(1\) and~\(2\), both initially
and after every removal.

To see this, let \(Y'\) be the set of goods remaining at any stage.
Since \(\Gamma\subseteq Y'\), we have \(v_3(Y')>2f_3\).
Suppose \(Y'\) contains a trigger \(W\) with \(v_1(W)>s_1\).
Then \(v_3(Y'-W)>f_3\) because \(v_3(W)<f_3\).
Choose a minimal \(3\)-high set \(D\subseteq Y'-W\).
By \eqref{w:oppositetrigger}, a \(v_2\)-best deletion of \(D\)
is worth more than \(s_2\) to agent~\(2\), and the preceding
argument shows that it is \(3\)-low. This gives a second trigger
disjoint from \(W\). The same reasoning applies with agents~\(1\)
and~\(2\) interchanged.

Initially a trigger exists by hypothesis. Each removal leaves
at least one of the two disjoint triggers intact, so the same
argument restores the pair.

At the end, both triggers lie in \(\Gamma\). Consequently the maxima
\[
 \alpha=\max_{\substack{W\subseteq \Gamma\\v_3(W)<f_3}} v_1(W),\qquad
 \beta=\max_{\substack{W\subseteq \Gamma\\v_3(W)<f_3}} v_2(W)
\]
satisfy \(\alpha>s_1\) and \(\beta>s_2\). Denote the maximizing
sets by \(U,V\), respectively. Since we maximize separately, \(U\)
and \(V\) may overlap.

For any minimal \(3\)-high \(D\subseteq \Gamma\) we have
\begin{equation}\label{w:maxdeletions}
 \tau_1(D)\le\alpha,\qquad \tau_2(D)\le\beta,
\end{equation}
since a deletion at value exactly \(f_3\) in row~\(3\) cannot exceed
the floor of agent \(1\) or \(2\).

\medskip\noindent\emph{Bounds within the enlargement.}
For any minimal \(3\)-high \(D\subseteq \Gamma-U\), and any
\(X\subseteq C\), we claim
\begin{equation}\label{w:minside}
 \left.\begin{aligned}
 v_1(X)&\ge p_1\\
 \tau_1(X)&\le\alpha
 \end{aligned}\right\}
 \quad\Longrightarrow\quad
 v_3(X)<f_3,\qquad v_2(X)<\tau_2(D)\le\beta .
\end{equation}
Such \(D\) exists since \(v_3(U)<f_3\), and
\(\tau_2(D)>s_2\) by \eqref{w:oppositetrigger}.
By the totals \(v_1(D)<p_1,\ v_2(U)<p_2\).
Use Lemma~\ref{w:shift} at \(D\) with agents~\(2\) and \(3\) as endpoints
and agent~\(1\) comparing \(X\) to \(U\). Indeed \(U\) is clean,
\(v_1(X)\ge p_1>v_1(D)\), and \(v_1(U)=\alpha\ge\tau_1(X)\).
As \(\tau_3(D)\le f_3\) and \(\tau_2(D)>s_2\), this gives
\eqref{w:minside}. Here \(D\) is strictly above both holders' floors,
so conditions (a) and (b) hold.

Suppose \(v_1(C)>\alpha\) or \(v_2(C)>\beta\). Both must hold
by \eqref{w:minside} and its reverse applied to \(X=C\), since
\(C\supseteq A\). Choose arbitrary inclusion-minimal
\(Z_1,Z_2\subseteq C\) for the inequalities \(v_1(Z_1)>\alpha\),
\(v_2(Z_2)>\beta\), respectively. We have
\begin{equation}\label{w:Zminor}
 v_3(Z_1),v_3(Z_2)<f_3,\qquad v_2(Z_1)<p_2,\qquad v_1(Z_2)<p_1 .
\end{equation}
For instance \eqref{w:minside} gives \(v_3(Z_1)<f_3\) and
\(v_2(Z_1)<\beta\). If \(v_2(Z_1)\ge p_2\), its reverse would
give \(v_1(Z_1)<\alpha\).

\medskip\noindent\emph{The complements of the maximizing sets.}
We show that \(A_1=\Gamma-V\) and \(A_2=\Gamma-U\) are minimal
\(3\)-high sets. Take \(D\) minimal \(3\)-high in \(\Gamma-V\),
so \(\tau_1(D)>s_1\) by the reverse of \eqref{w:oppositetrigger}.
If \(v_3(\Gamma-D)>f_3\), take \(D'\) minimal \(3\)-high inside
\(\Gamma-D\). Applying \eqref{w:oppositetrigger} to a \(v_1\)-best
deletion of \(D\) gives \(\tau_2(D')>s_2\).
At \(D\) shared by agents~\(1\) and \(3\), use Lemma~\ref{w:cap} with agent~\(2\)
on \(Z_2\) and test \(D'\). The bundle \(Z_2\) is clean by
\eqref{w:Zminor} and covers both on deletion in row~\(2\)
by \eqref{w:maxdeletions}. Thus \(v_3(D')<v_3(D)\).
Reversing at \(D'\) with agent~\(1\) on \(Z_1\) gives a contradiction.
Hence \(v_3(\Gamma-D)\le f_3\). Equality is impossible since \(\Gamma-D\)
contains \(V\) with \(v_2(V)>f_2\). Maximality of \(v_2(V)\)
and positivity force \(V=\Gamma-D\). This proves the claim for
\(A_1\), and the argument for \(A_2\) interchanges agents~\(1\) and \(2\).

The triple \(Z_1,V,A_1\) is feasible. Indeed
\(v_2(A_1)<p_2\) and \(v_1(V)<p_1\) by the totals and
\(\tau_1(A_1)>s_1\), while agent~\(1\) covers \(A_1\) on deletion
by \eqref{w:maxdeletions}. The remaining comparisons follow from
\eqref{w:Zminor} and \(v_3(V)<f_3\). Lemma~\ref{w:cap} at \(A_1\)
with agent~\(2\) on \(V\), testing \(Z_1\), forces \(v_1(A_1)>v_1(Z_1)\).
Hence \eqref{w:envyprices} gives
\[
 v_1(C+V)<2\alpha,\qquad v_3(C+V)<2f_3 .
\]
Put \(F_1=C-Z_1\). Then \(v_1(V+F_1)<\alpha\), so the
complete triple \(Z_1,V+F_1,A_1\) can fail only by
\begin{equation}\label{w:movefail}
 \tau_3(V+F_1)>v_3(A_1).
\end{equation}
The symmetric statements hold for \(F_2=C-Z_2\).

Let \(u=f_3-v_3(U)\), \(v=f_3-v_3(V)\), and \(\gamma=v_3(\Gamma)-2f_3\).
All are positive. Each \(E\subseteq F_1\) satisfies
\begin{equation}\label{w:largeelement}
 v_3(E)<v\qquad\text{or}\qquad
 v_3(x)>\gamma+2v\quad\text{for some }x\in E .
\end{equation}
Indeed equality \(v_3(E)=v\) would put \(V+E\) at agent~\(3\)'s floor despite \(v_2(V)>f_2\). If \(v_3(E)>v\) take
\(E'\subseteq E\) minimal above \(v\). At \(V+E'\) shared
by agents~\(2\) and \(3\), apply Lemma~\ref{w:cap} with agent~\(1\) on \(Z_1\),
testing \(A_1\). Here \(v_1(V+E')<\alpha\),
\(\tau_1(A_1)\le\alpha\), and \(v_2(Z_1)<p_2<v_2(V)\).
Thus
\[
 v_3(V+E')>v_3(A_1)=f_3+\gamma+v,\qquad v_3(E')>\gamma+2v .
\]
By minimality, two proper subparts could not sum to such a value,
so \(E'\) is a singleton. In particular \(F_1\) contains such
a singleton by \eqref{w:movefail}.

\medskip\noindent\emph{Excluding the two excesses.}
Write \(r_1=v_1(C)-\alpha\), \(r_2=v_2(C)-\beta\).
As \(Z_1\) varies, \(F_1\) ranges over all inclusion-maximal
subsets of \(C\) with value to agent~\(1\) below \(r_1\). Define
\[
 I_1=\{x\in C:v_1(x)<r_1,\ v_3(x)>v\},\qquad
 I_2=\{y\in C:v_2(y)<r_2,\ v_3(y)>u\}.
\]
Every \(F_1\) contains an element of \(I_1\) by
\eqref{w:largeelement} and \eqref{w:movefail}, and every
\(x\in I_1\) belongs to some \(F_1\). The same holds for agent~\(2\).

For \(x\in I_1,\ y\in I_2\) we claim
\begin{equation}\label{w:activeorder}
 v_3(x)\ge v_3(y)\ \Longrightarrow\ v_1(x)>v_1(y),\qquad
 v_3(y)\ge v_3(x)\ \Longrightarrow\ v_2(y)>v_2(x).
\end{equation}
To prove the first implication take \(F_1,F_2\) containing
\(x,y\), respectively. The reverse of \eqref{w:largeelement}
at \(\{y\}\) gives \(v_3(U+y)>v_3(A_2)\). Choose \(W\subseteq U+y\)
minimal above \(v_3(A_2)\), necessarily containing \(y\).
We claim that \(v_1(W)<p_1\). Suppose instead that \(v_1(W)\ge p_1\).
We apply Lemma~\ref{w:shift} with
\[
 B=W,\qquad (i,j,k)=(3,1,2),\qquad (P,Q)=(A_2,Z_2).
\]
The three bundles are pairwise disjoint since \(A_2=\Gamma-U\),
\(W\subseteq U+y\), and \(y\in F_2=C-Z_2\). Both possible holders
of \(W\) meet their floors, since \(v_3(W)>v_3(A_2)>f_3\) and
\(v_1(W)\ge p_1\ge f_1\). Since \(v_3(W)>f_3\), a witness
toward \(W\) by either agent with the other holding it would
contradict \eqref{w:tight}. This gives \textup{(a)}, and the
absence of a completion gives \textup{(b)}.

The bundle \(A_2\) is light relative to \(W\). Indeed,
\(v_3(A_2)<v_3(W)\), and the total bound in \eqref{w:movehyp}
together with \(v_1(U)=\alpha>p_1\) gives
\(v_1(A_2)<p_1\le v_1(W)\).
Interchanging agents~\(1\) and~\(2\) in the argument for \(A_1\) gives
\(v_2(A_2)>v_2(Z_2)\) and \(v_2(U+F_2)<\beta\).
Since \(W\subseteq U+F_2\), we obtain
\[
 v_2(A_2)>v_2(Z_2)>\beta>\max\{f_2,v_2(W)\}
 \ge \max\{f_2,\tau_2(W)\}.
\]
Also \(\tau_2(A_2)\le\beta<v_2(Z_2)\) by \eqref{w:maxdeletions}.
Lemma~\ref{w:shift} now gives
\[
 v_3(A_2)<\max\{f_3,\tau_3(W)\}\le v_3(A_2),
\]
where the last inequality follows from the minimality of \(W\)
and \(v_3(A_2)>f_3\). This proves the claim.

Thus if \(v_1(x)\le v_1(y)\) and \(v_3(x)\ge v_3(y)\), then
\(W-y+x\) is worth less than \(p_1\) to agent~\(1\) and more
than \(v_3(A_2)\) to agent~\(3\). It is disjoint from \(A_2\) and
\(Z_1\) since \(W-y\subseteq U\) and \(x\in F_1\).
Now take \(A_2\) as the fixed bundle shared by agents~\(2,3\).
Agent~\(1\) can take \(Z_1\) opposite either holder of \(A_2\).
Indeed, \eqref{w:Zminor} makes \(Z_1\) light relative to \(A_2\),
and \(v_1(Z_1)>\alpha\ge\max\{f_1,\tau_1(A_2)\}\) by
\eqref{w:maxdeletions}. Since
\(\tau_1(W-y+x)\le v_1(W-y+x)<p_1<v_1(Z_1)\),
Lemma~\ref{w:cap} gives \(v_3(W-y+x)<v_3(A_2)\), a contradiction.
This proves the first implication, even if \(x=y\).
The second follows by symmetry.

Orient \(u\le v\). Every \(x\in I_1\) satisfies
\(v_3(x)>v\ge u\), so \(x\notin I_2\) by \eqref{w:activeorder}
implies \(v_2(x)\ge r_2\). Thus no such \(x\) belongs to any
\(F_2\). Every \(y\in I_2\) has \(v_2(y)<v_2(x)\), hence
\(v_3(y)<v_3(x)\) and \(v_1(y)<v_1(x)\) by \eqref{w:activeorder}.

Fix \(F_2\) and put \(Q=F_2-I_2\), removing the elements
of \(I_2\) it contains. By the reverse of \eqref{w:largeelement},
\(v_3(Q)<u\). Now \(U+Q,Z_2,A_2\) is feasible by
\(v_2(U+Q)<\beta\), \(v_3(U+Q)<f_3\), and the comparisons for
\(U,Z_2,A_2\). Row~\(2\) still envies agent~\(3\), so
\eqref{w:envyprices} for the isolated row~\(1\) gives
\[
 v_1(C+U)>2v_1(U+Q),\qquad v_1(Q)<r_1/2 .
\]
But \(v_1(F_2)=v_1(C)-v_1(Z_2)>v_1(C)-p_1>r_1\).
Extend \(Q\) inside \(F_2\) to a maximal \(W\) with
\(v_1(W)<r_1\), then extend \(W\) inside \(C\) to some \(F_1\).
Choose \(y\in F_2-W\), necessarily in \(I_2\), and
\(x\in F_1\cap I_1\). Since \(x\notin F_2\), we obtain
\[
 v_1(F_1)\ge v_1(W)+v_1(x)>v_1(W)+v_1(y)\ge r_1 ,
\]
a contradiction.

We have ruled out both \(v_1(C)>\alpha\) and \(v_2(C)>\beta\).
Equality is impossible in either comparison. Indeed, \(U\) and
\(V\) are nonempty since \(\alpha>s_1\) and \(\beta>s_2\), and
both are disjoint from \(C\). Genericity therefore gives
\[
 v_1(C)<\alpha=v_1(U),\qquad v_2(C)<\beta=v_2(V).
\]

To obtain two disjoint triggers for \(C\), take \(U'=U\) and choose
a minimal \(3\)-high set \(D\subseteq\Gamma-U\). Such a set exists
since \(v_3(\Gamma)>2f_3\) and \(v_3(U)<f_3\). As
\(v_1(C)\ge s_1\ge p_1\) and \(\tau_1(C)\le v_1(C)<\alpha\),
we may apply \eqref{w:minside} with \(X=C\) to obtain
\[
 v_3(C)<f_3,\qquad v_2(C)<\tau_2(D).
\]
Choose \(V'\) to be a \(v_2\)-best deletion of \(D\). Then
\(V'\subseteq\Gamma-U'\) and
\(v_2(V')=\tau_2(D)>v_2(C)\ge f_2\).
Minimality of \(D\) gives \(v_3(V')\le f_3\). Equality would
force \(v_2(V')\le f_2\) by the hypothesis on bundles attaining
a floor. Hence \(v_3(V')<f_3\), and \(U',V'\) have all the
required properties.
\end{proof}

\section{Proof of Theorem~\ref{thm:three}}
\label{append:three}

Theorem~\ref{thm:three} gives two sufficient conditions for completing a partial EFX allocation among three agents.
Recall that each agent $i$ has a prescribed utility floor $f_i$ and already receives a bundle worth at least that much to her from this partial allocation. 
Our goal is to find a complete feasible allocation that is still EFX and each agent still meets her floor. 
We may reallocate previously assigned goods.
Throughout the section, we will use $M$ to denote the set of goods available to the three agents.

Condition~(i) of Theorem~\ref{thm:three} considers the assumption that in the partial feasible allocation, a bundle could serve either of two agents.
Suppose, for example, that agent~\(1\) likes her own bundle at least as much as agent~\(2\)'s, and that agent~\(2\)'s bundle would itself suffice for agent~\(1\) to meet her floor and satisfy EFX toward agent~\(3\). 
In this case, agent $2$'s bundle could serve either agent $1$ or $2$.
Recall that such an allocation is called a witness (Definition~\ref{def:witness}).
Condition~(i) says that the existence of a witness guarantees a completion. 
We prove this in Sections~\ref{w:chapter}--\ref{w:conclusion}.

Condition~(ii) of Theorem~\ref{thm:three} considers a different sufficient condition in terms of how the agents value the unallocated goods. 
We prove it in Section~\ref{w:ordered}, once Condition~(i) is available. 
The key observation is that, if assuming no completion exists, Condition~(i) will exclude every witness.
This allows us to apply Lemma~\ref{w:envy} at every feasible intermediate allocation.
We can then assign the unallocated goods to one agent, one at a time, while preserving feasibility.

To prove Condition~(i), suppose that a witness exists but no completion exists. 
A difficulty is that the same instance may admit many different witnesses, with little apparent relation between their bundles.
Our first objective is therefore to reduce the problem to a more structured counterexample.
In particular, Section~\ref{w:chapter} shows that if a counterexample exists, then there is one in which \emph{two bundles are common to every witness}.
This will allow us to study how the remaining bundle and its recipient can vary.
To obtain this structure, we first remove ties and then raise the utility floors as far as possible subject to the existence of a witness.
At these maximal floors, the witness condition becomes so restrictive that the floors themselves determine two of the bundles, denoted by \(L\) and \(R\), that appear in every witness.

Specifically, in this reduced instance, agent~\(3\) always receives bundle \(R\) in a witness, and one of agents \(1,2\) receives bundle \(L\). 
Each of agents \(1,2\) values \(L\) exactly at her own floor, i.e., $v_1(L)=f_1$ and $v_2(L)=f_2$, and agent~\(3\) values \(R\) exactly at hers, i.e., $v_3(R)=f_3$. 
Write \(\mathcal D=M-L-R\) for the goods outside these two bundles. 
Thus, every witness has one of the following two forms:
\[
    (H,L,R)\qquad\text{or}\qquad(L,H,R),
    \qquad H\subsetneq\mathcal D.
\]
Once we decide who receives \(L\), we need only specify which subset \(H\) of \(\mathcal D\) the other agent receives.
When looking for a completion, we remain free to split and redistribute \(L\) and \(R\).

Proposition~\ref{w:normalize} also guarantees the existence of an envy-free witness in this reduced instance.
However, this witness may leave many goods unallocated.
Our next objective is to obtain an envy-free witness with \emph{exactly one unallocated good}.

To see how we achieve this, consider an envy-free witness \((H,L,R)\) (if the envy-free witness is \((L,H,R)\), we interchange the names of agents $1$ and $2$).
We first choose any unallocated good \(g\in\mathcal D-H\).
We would like to give all the other unallocated goods to agent~\(1\), thereby enlarging her bundle from \(H\) to \(\mathcal D-g\).
The difficulty is that agents~\(2\) and~\(3\) might now envy agent~\(1\).
In Section~\ref{w:states}, we first show that after this enlargement, neither agent strongly envies agent~\(1\), in particular, agent~\(2\) does not envy agent~\(1\).
Thus, \((\mathcal D-g,L,R)\) is a feasible witness with only \(g\) unallocated (Corollary~\ref{w:feasiblespare}).
Building on this, in Section~\ref{w:cenvy}, we further show agent~\(3\) does not envy agent~\(1\).
Consequently, \((\mathcal D-g,L,R)\) is an envy-free witness with only \(g\) unallocated (Corollary~\ref{w:efspare}).
In fact, this conclusion holds for every good \(g\) that is left unallocated in some witness.

We therefore have one of the following two witnesses.
\[
             (\mathcal D-g,L,R)
             \qquad\text{or}\qquad
             (L,\mathcal D-g,R).
\]
For ease of exposition we call the recipient of \(L\) agent~\(2\).

The most direct way to complete this partial allocation is to give \(g\) to agent~\(1\), so that she receives all of \(\mathcal D\). 
She only gains, and the comparison between \(L\) and \(R\) is unchanged. 
Since we have assumed the existence of a counterexample, this cannot be a completion, therefore agent~\(2\) or agent~\(3\) must strongly envy agent~\(1\). 
The proof now divides according to whether agent~\(3\) does strongly envy agent $1$. 
Section~\ref{w:private} treats the case in which she does, i.e., $\tau_3(\mathcal D)>f_3$, and Sections~\ref{w:opposite}--\ref{w:onehigh} treat the case in which she does not, i.e., $\tau_3(\mathcal D)<f_3$.
Note that \(\tau_3(\mathcal D)\neq f_3\) by genericity, because \(R\) is the unique bundle worth \(f_3\) to agent~\(3\).

In the first case, \(\tau_3(\mathcal D)>f_3\). 
Equivalently, even after removing her least valuable good from \(\mathcal D\), agent~\(3\) prefers what remains to \(R\), which is the bundle fixed to her. 
In this case, Proposition~\ref{w:dichotomy} shows that \(\mathcal D\) must then contain a bundle that agent~\(3\) prefers to \(R\) but that neither agent~\(1\) nor agent~\(2\) values enough to meet her own floor. 
Section~\ref{w:private} derives a contradiction from the existence of such a bundle, which excludes the possibility of $\tau_3(\mathcal{D})>f_3$.

To see the main difficulty in this case, consider the envy-free witness \((\mathcal D-g,L,R)\).
Giving \(g\) to agent~\(1\) would cause agent~\(3\) to strongly envy her, since \(\tau_3(\mathcal D)>f_3\).
Giving \(g\) to agent~\(3\), on the other hand, would cause agent~\(2\) to strongly envy her by Lemma~\ref{w:privateprice}(a).
One might therefore try to give \(g\) to agent~\(3\) while transferring some goods of \(R\) to other agents.
However, we show that as long as agent~\(3\) values the goods removed from \(R\) less than \(g\), agent~\(2\) would still strongly envy her if she retained \(L\).

This motivates us to consider more general exchanges involving goods from both \(L\) and \(R\).
Since we have assumed that no complete feasible allocation exists, every proposed complete allocation must either violate EFX or leave some agent below her utility floor.
By identifying which requirement must fail in each of the proposed allocations, we derive a series of inequalities concerning the agents' valuations.
Section~\ref{w:private} shows that these inequalities ultimately lead to a contradiction, thereby excluding
the first case.

In the second case, \(\tau_3(\mathcal D)<f_3\). Giving all of \(\mathcal D\) to agent~\(1\) would satisfy agent~\(3\)'s EFX requirement. 
It must therefore be agent~\(2\) who would strongly envy agent~\(1\), so $\tau_2(\mathcal D)>f_2$. 
In particular, even if we remove the good in \(\mathcal D\) that agent~\(2\) values least, she still prefers what remains to \(L\). 
This suggests letting agent~\(2\) take that bundle and giving \(L\) to agent~\(1\).

Section~\ref{w:opposite} builds on this possibility.
Proposition~\ref{w:dichotomy} shows that each of agents~\(1\) and~\(2\) can receive her most valuable proper subset of \(\mathcal D\) in an envy-free witness.
From now on, let \(g\) be agent~\(1\)'s least valuable good in \(\mathcal D\) and \(h\) agent~\(2\)'s.
The following table describes two such different envy-free witnesses for the \emph{same} instance.
\[
\begin{array}{@{}lcccc@{}}
\toprule
 & \text{Agent }1 & \text{Agent }2 & \text{Agent }3
 & \text{Unallocated good}\\
\midrule
\text{First witness} & \mathcal D-g & L & R & g\\
\text{Second witness} & L & \mathcal D-h & R & h\\
\bottomrule
\end{array}
\]

Note that \(g\) and \(h\) must be different. 
For otherwise, suppose that \(g=h\).
Recall that agent~\(2\) strictly prefers \(\mathcal D-h\) to \(L\) because $\tau_2(\mathcal D)>f_2$.
Since \(\mathcal D-g=\mathcal D-h\), agent~\(2\) would then envy agent~\(1\) in the first witness, contradicting its envy-freeness.

We now attempt to complete each of the two witnesses by giving its unallocated good to agent~\(3\).
This yields the following two complete allocations
\[
    (\mathcal D-g,L,R+g)
    \qquad\text{and}\qquad
    (L,\mathcal D-h,R+h).
\]
Since both witnesses are envy-free, the only possible EFX violations in either allocation arise from agents~\(1\) and~\(2\) strongly envying agent~\(3\).
Moreover, since no completion exists, at least one of them must strongly envy agent~\(3\) in each allocation.
In the first allocation, we ask whether agent~\(1\) strongly envies agent~\(3\).
In the second allocation, we ask whether agent~\(2\) strongly envies agent~\(3\). 
Whenever the answer is negative, it must be the agent holding \(L\) who strongly envies agent~\(3\).

These two questions naturally lead to three cases.
The agent receiving all but one good of \(\mathcal D\) (i.e., agent $1$ in the first allocation and agent $2$ in the second allocation) may strongly envy agent~\(3\) in neither allocation (we will refer to this as the case of \emph{two small deletion values}), in both allocations (\emph{two large deletion values}), or in exactly one of them (\emph{the mixed case}).

As explained in Section~\ref{w:optree}, certain mixed cases can be handled by the same argument as the case of two small deletion values, depending on how the agents value \(g\) and \(h\).
We therefore treat these cases together in
Section~\ref{w:smallcase}.
Section~\ref{w:bothhigh} treats the case of two large deletion values, and Section~\ref{w:onehigh} treats the remaining mixed cases.
Each section starts from the same two witnesses and derives a contradiction under its respective case assumptions.
Together, these three sections rule out all possible cases, thereby completing the proof of Condition~(i) of Theorem~\ref{thm:three}.

\emph{Section~\ref{w:smallcase} treats two small deletion values and some mixed cases.} 
We keep \(R\) with agent~\(3\) and try to give \(g\) to agent~\(2\) in the first witness \((\mathcal D-g,L,R)\).
To prevent her bundle from becoming too attractive to agent~\(1\), we transfer some of \(L\) to agent~\(1\). 
However, transferring too many goods could leave agent~\(2\) below her floor or cause agent~\(3\) to strongly envy agent~\(1\).
We use the second witness \((L,\mathcal D-h,R)\) to help determine which goods to transfer.
We will show that either the agents' valuations lead to a contradiction or we can find a subset to transfer, which gives a complete feasible allocation.

\emph{Section~\ref{w:bothhigh} treats two large deletion values.}
Giving \(g\) to agent~\(3\) in the first witness causes agent~\(1\) to strongly envy her, while giving \(h\) to agent~\(3\) in the second witness causes agent~\(2\) to strongly envy her.
We therefore consider whether agent~\(3\) could give up some goods from \(R\) in exchange for \(h\) while still meeting her utility floor.
If some such exchange leaves agent~\(3\) with a bundle that agent~\(1\) values below her floor, we show how to redistribute the remaining goods to obtain a completion.
Otherwise, we derive two incompatible conclusions about how agent~\(3\) values subsets of \(L\).
We will first identify a subset of \(L\) that agent~\(3\) values more than \(h\).
We will then show that a bundle containing this subset must be worth less than half her value for \(h\).
This contradicts the monotonicity of her valuation.

\emph{Section~\ref{w:onehigh} treats the remaining mixed cases.}
Here the same agent, say agent~\(1\), strongly envies agent~\(3\) in both attempts. 
We therefore look for a different bundle for agent~\(1\). 
Starting from the second witness
\((L,\mathcal D-h,R)\), we give agent~\(1\) the unallocated good \(h\) and remove some goods from her original bundle \(L\) for redistribution among agents~\(2\) and~\(3\).
We show that we can choose a nonempty subset \(I\subseteq L\) such that only agent~\(1\) can meet her floor with \(L-I+h\).
Consequently, neither agent~\(2\) nor agent~\(3\) will envy agent~\(1\) as long as they meet their own floors.
We then investigate how to redistribute the remaining goods between agents~\(2\) and~\(3\).
If \(I\) consists of a single good, we consider giving it to either agent.
If \(I\) contains several goods, we can also divide them between the two agents.
In both cases, the assumption that no completion exists ultimately leads to a contradiction.

Section~\ref{w:conclusion} brings these cases together to conclude the proof of Condition~(i).
For Condition~(ii), Section~\ref{w:ordered} returns to the partial allocation and the utility floors in the statement of the theorem.
Suppose again that no completion exists.
By Condition~(i), no witness can exist at the given floors.
We will consider giving all unallocated goods to agent~\(i\), one at a time, in nonincreasing order of their values to
agent~\(j\).
The key to preserving feasibility is to show that agent~\(j\) does not envy agent~\(i\) before each addition.
We establish this by applying Lemma~\ref{w:envy} together with the hypotheses of Condition~(ii).
Moreover, our choice of ordering ensures that each newly added good is a least valuable good to agent~\(j\) in agent~\(i\)'s enlarged bundle.
Consequently, agent~\(j\) does not strongly envy agent~\(i\) after the addition.
Agent~\(k\)'s EFX requirement is guaranteed by the hypotheses of Condition~(ii), even if all unallocated goods are given to agent~\(i\).
Thus, each addition preserves feasibility, and assigning the last good yields a complete feasible allocation, a contradiction.

\subsection{Reducing to an envy-free witness with one unallocated good}\label{w:chapter}

We will show that if Theorem~\ref{thm:three}(i) has a
counterexample, then it has one with an \emph{envy-free witness
leaving exactly one good unallocated}. The reduction also fixes
two bundles common to every witness in the resulting instance.
This will allow us to compare different ways of allocating the
last good.

We begin with an arbitrary counterexample. A witness exists,
but there is no complete feasible allocation at the given floors.
The valuations may have ties, and some floors may be zero.
Recall that \(\tau_i(A)\) is the largest value left to
agent \(i\) after removing one good from \(A\), with
\(\tau_i(\varnothing)=0\). Saying that \(i\) covers \(A\) on
deletion means exactly that her own utility is at least \(\tau_i(A)\).

Write the given witness in the order \((1,2,3)\), with bundles
\(H,L,R\) respectively. In addition to feasibility, we know
\begin{equation}\label{w:definition}
 v_1(H)\ge v_1(L)\ge\max\{f_1,\tau_1(R)\}.
\end{equation}
We say that agent~\(1\) witnesses toward \(L\). In later
allocations the order may change. The valuation and the floor
of each agent stay with her. A useful way to recognize a witness
is to find an agent who envies nobody and values one of the other
two bundles at least at her floor. She witnesses toward her
preferred one of those two bundles, since it is worth at least
as much as the other bundle even before a good is removed.

An agent witnessing toward \(L\) need not be free of envy toward
\(R\). Nor does \eqref{w:definition} rule out envy by either of
the other agents. We first show that if a counterexample exists,
then one exists with an envy-free witness. We allow changes to
the goods, the valuations, the floors and the witness itself.

\begin{proposition}[Reduction to envy-freeness]\label{w:normalize}
Suppose some instance admits a witness but has no complete feasible
allocation. Then there is a three-agent instance, possibly with new
goods and valuations, with the following properties.
\begin{enumerate}[label=\textup{(\roman*)},nosep]
\item For each agent the values of individual goods are positive and
linearly independent over the rationals. The floors are
positive and maximal among floor vectors admitting a witness, in the
coordinatewise order.
\item There is an envy-free witness \((H,L,R)\) with
\[
 f_1=v_1(L),\quad f_2=v_2(L),\quad f_3=v_3(R),\qquad
 f_i=\max\{v_i(L),v_i(R)\}\quad(i=1,2,3).
\]
\item No complete feasible allocation exists.
\end{enumerate}
\end{proposition}

Sections~\ref{w:reduction}--\ref{w:fixedsection} prove this
proposition. Section~\ref{w:reduction} makes the floors maximal
and shows why all witnesses then have two bundles in common.
Section~\ref{w:comparisons} uses this restriction to compare
disjoint bundles. Section~\ref{w:fixedsection} applies the comparison
and the envy bounds of Lemma~\ref{w:envy} to obtain the promised
envy-free witness. These arguments use neither part of
Theorem~\ref{thm:three} nor its consequence,
Theorem~\ref{thm:three-ef}.

The envy-free witness \((H,L,R)\) may still leave many goods
unallocated. Choose any one of them, \(g\), and give all the
other unallocated goods to agent~\(1\). We keep the instance
and the floors fixed throughout.

In Section~\ref{w:states}, we use Lemma~\ref{w:unique} to show
that neither agent~\(2\) nor agent~\(3\) strongly envies
agent~\(1\) after this change. We thus obtain a feasible
witness with only \(g\) unallocated. We will also show that
agent~\(2\) does not envy agent~\(1\). It remains to rule out
the possibility that agent~\(3\) prefers agent~\(1\)'s
enlarged bundle to \(R\).
In Section~\ref{w:cenvy}, Proposition~\ref{w:noenvy} rules out
this last possibility, showing that the same witness is
envy-free.

More generally, for every good \(g\) left unallocated in some
witness, we will show that there is an envy-free witness
leaving only \(g\) unallocated.
After establishing an auxiliary comparison for later exchanges
in Section~\ref{w:terminalsubsection}, we use this conclusion
about unallocated goods in Section~\ref{w:division} to derive
the two alternatives that determine the rest of the proof of
part~(i).

\subsubsection{Removing ties and raising the floors while keeping a witness}\label{w:reduction}

We first remove ties for \emph{both} parts of the theorem. The
reason for adding a good to every bundle is that small changes
in the values of the original goods alone could destroy a weak
comparison, or even prevent an empty bundle from meeting its floor.
The three new goods give us a way to order the bundles while
retaining the original comparisons in the limit.

\begin{lemma}[A common reduction for the two criteria]\label{w:generic}
Fix either part of Theorem~\ref{thm:three}. If that part fails,
it fails for a generic instance with positive floors. For part~(i)
we may additionally require strict inequalities in
\eqref{eqn:wtest} for the given order.
\end{lemma}

\begin{proof}
Fix an allocation \(X\) and an order \((i,j,k)\) satisfying
the hypotheses of the chosen part. Let \(U\) be the unassigned
goods and let \(b>1+\max_\ell v_\ell(M)\).
We show that completions of arbitrarily small perturbations
would yield a completion of this instance.

\emph{Making the comparisons strict.}
Add a new good \(b_\ell\) to \(X_\ell\) for each agent \(\ell\),
and replace \(f_\ell\) by \(f_\ell+b\). For \(\varepsilon>0\)
give each new good value \(b\) plus a bonus. Each agent assigns
\(3\varepsilon\) to her own new good as a bonus, and bonuses
\(2\varepsilon,\varepsilon\) to the other two. Agent~\(i\) assigns
the larger of the latter bonuses to \(b_j\). For agent~\(j\), also
raise the value of each original good of \(X_i\) by
\(\varepsilon^2\). No good in \(U\) is moved.

Choose \(\varepsilon\) small enough that
\(|M|\varepsilon^2<\varepsilon/2\) and the total value of the
original goods remains below \(b\) for every agent.
All floors are now met strictly. For EFX, deleting an original
good preserves the new good on both sides of the comparison.
The advantage of at least \(\varepsilon\) in the bonuses
outweighs all changes to original goods. Deleting a new good
leaves only original goods, worth less than \(b\).

\emph{Preserving the additional hypothesis.}
In part~(i), agent~\(i\)'s bonuses give the strict order
needed for the comparisons of \(X_i\) with \(X_j\) and of
\(X_j\) with every deletion of \(X_k\). Deleting \(b_k\)
itself again leaves less than \(b\).
In part~(ii), agent \(k\)'s own bonus makes both comparisons
with \(X_i+U\) on deletion and with \(X_j+U\) in full strict.
For the item comparisons for agent~\(j\), each old good of
\(X_i\) gained \(\varepsilon^2\) while no good in \(U\) gained
anything. The new good \(b_i\) alone is worth more than \(U\)
to \(j\). This also treats \(X_i=\varnothing\).

Increase the individual values further by less than
\(\varepsilon^3\) each to make each agent's values positive and rationally
independent. As in Proposition~\ref{prop:generic}, choose the
coordinates successively outside the rational span of the
preceding ones. The number of goods is fixed, so these changes
preserve all the strict comparisons above for small
\(\varepsilon\), including those with margin \(\varepsilon^2\).

\emph{Removing the added goods.}
In any completion, the raised floors force every agent to
receive at least one new good, hence exactly one. The new good
she receives need not be the one she started with. If there are
completions for arbitrarily small \(\varepsilon\), finiteness gives
a sequence tending to zero along which the entire allocation is
constant. Write \(Y_\ell\) for the original goods received by
agent \(\ell\) in this allocation. Passing to the limit gives
\[
 v_\ell(Y_\ell)+b\ge f_\ell+b,\qquad
 v_\ell(Y_\ell)+b\ge v_\ell(Y_t-a)+b
       \quad(t\ne\ell,\ a\in Y_t).
\]
After cancelling \(b\) these are precisely the original floor
and EFX inequalities, including deletions of zero-valued goods.
The \(Y_\ell\) partition \(M\), so they give a completion.
\end{proof}

From here through Section~\ref{w:conclusion} we consider only
part~(i). By Lemma~\ref{w:generic} we can assume genericity and
positive floors. Keeping these goods and valuations fixed, we
maximize the vector of floors. Both the witnessing allocation
and the order of the agents may change in this maximization.

\begin{definition}[Maximal case]\label{def:Bmaximal}
A \emph{maximal case} is a generic instance with positive floors
admitting a witness but no completion, in which increasing one or
more floors without decreasing any of the others leaves no witness
in any order.
\end{definition}

To see that we can reach a maximal case, consider any witness
in any order \((i,j,k)\). With its allocation fixed we can raise
the three floors, in this order, to
\[
                 v_i(X_j),\qquad v_j(X_j),\qquad v_k(X_k).
\]
The first value is allowed by \eqref{eqn:wtest}, and the last
two are the agents' own utilities. None of the EFX inequalities
changes. Conversely these three numbers bound the floors from
above for that witness. There are finitely many such triples,
recorded in the original agent order. Among the triples dominating
the initial floor vector, choose a coordinatewise maximal one.
Any further increase admitting a witness would be dominated by
another triple on the list, a contradiction. Increasing floors
cannot create a completion, so the chosen floors give a maximal case.

At the chosen vector the three bounds must be equalities for
\emph{every} witness. Choose one witness and name its agents
\(1,2,3\) as in \eqref{w:definition}. Then
\begin{equation}\label{w:floors}
 f_1=v_1(L),\qquad f_2=v_2(L),\qquad f_3=v_3(R).
\end{equation}
Each agent has exactly one bundle worth her floor, by genericity.
These three bundles, listed by agent, are \(L,L,R\), with
\(L,R\) disjoint and nonempty. In any other witness, the first
two agents in its order must again have the same floor-attaining
bundle. Only agents~\(1,2\) do. Hence they can exchange roles,
but the second bundle in the witness order must be \(L\), and
agent~\(3\) must receive \(R\).

This argument also verifies the floor condition of
Lemma~\ref{w:envy}. We can therefore use that lemma at
\emph{every feasible allocation} in this instance, whether or
not it is a witness. In particular two envy edges are impossible.
For a single envy edge, we call the agent at neither endpoint
the \emph{isolated agent}.

\subsubsection{How much the two possible holders of \(A\) value a third bundle}\label{w:comparisons}

The fixed bundles let us strengthen the comparisons of
Appendix~\ref{append:common-three}. In that appendix an alternative
to a strict bound was the existence of a witness. Here we know
exactly which bundles can appear in the last two positions of
such a witness. We shall use this information even when considering
a bundle other than \(L\).

For the comparisons in this subsection, let \(i,j,k\) be any
permutation of the three agents and let a nonempty \(A\subseteq M\)
meet the floors of \(i\) and \(j\). Recall from
Section~\ref{a:fixed} that a bundle \(W\subseteq M-A\) is
\emph{light} for these two agents if, on receiving \(A\), either
one of them would satisfy EFX toward \(W\). In symbols,
\begin{equation}\label{w:capnotation}
 \tau_i(W)\le v_i(A),\qquad \tau_j(W)\le v_j(A).
\end{equation}
Such a bundle is compatible with \(A\) if agent~\(k\) can take
\(W\), meet her floor and satisfy EFX toward \(A\), that is,
\(v_k(W)\ge\max\{f_k,\tau_k(A)\}\).

\begin{definition}[Exceptional choice]\label{def:Bexception}
The fixed bundle \(A\) and its two possible holders \(i,j\)
are \emph{exceptional} if \(A=L\) and \(\{i,j\}=\{1,2\}\).
All other choices are \emph{nonexceptional}.
\end{definition}

In Appendix~\ref{append:common-three} we needed to assume that a
certain witness did not exist before deriving bounds on the
remaining goods. Now \eqref{w:floors} tells us exactly when
that assumption can fail.
\begin{lemma}[Upper bounds from a fixed bundle]\label{w:capexception}
Suppose \(W\) is compatible with \(A\) and \(V\subseteq M-A-W\)
satisfies \(\tau_k(V)\le v_k(W)\). Then
\[
 v_i(V)<v_i(A),\qquad v_j(V)<v_j(A)
\]
unless \(A=L\), \(\{i,j\}=\{1,2\}\), and \(W=R\).
\end{lemma}

\begin{proof}
If either strict bound
fails, Lemma~\ref{w:cap} forces a witness toward \(A\) with one
of \(i,j\) holding \(A\) and \(k\) holding \(W\).
The identities in \eqref{w:floors} force exactly the exception stated.
\end{proof}

We frequently use this comparison in both directions.
Suppose \(A,V,W\) are pairwise disjoint and nonempty, both
agents \(i,j\) meet their respective floors with either \(A\) or
\(V\), and \(W\) is compatible with both. Fix \(A\) first.
Compatibility with \(V\) gives \(\tau_k(V)\le v_k(W)\).
Lemma~\ref{w:capexception} gives \(v_i(V)<v_i(A)\).
Fixing \(V\) instead gives \(v_i(A)<v_i(V)\), a contradiction,
provided neither application is exceptional with \(W=R\).
Later uses of the comparison \emph{in both directions} have
precisely this meaning.

In the one-sided comparison
of Lemma~\ref{w:shift}, it matters which of the two disjoint
bundles is called \(P\), since the conclusion bounds the values of
\(P\). It suffices that either \(P\) or \(Q\) be light.
Whenever the fixed bundle and the pair
of agents are nonexceptional, both local restrictions of
Section~\ref{a:fixed} hold. Indeed there is no completion, and any
witness of the indicated form would force the exceptional choice of
the bundle and the two agents. Hence Lemmas~\ref{w:balance}
and~\ref{w:shift} apply, including the retention of goods in
\eqref{w:fixedgoods}.
\subsubsection{Finding an envy-free witness with the fixed bundles \(L\) and \(R\)}\label{w:fixedsection}

It remains to obtain an envy-free witness at the maximal floors.
By genericity, if an agent assigns two bundles the same value,
they must be the same bundle.
The bundles \(L,R\) in \eqref{w:floors} are fixed across witnesses,
but we have yet to control the cross values \(v_1(R),v_2(R),v_3(L)\).

In a witness \(H,L,R\), we have \(v_3(L)<f_3\). Otherwise
agent~\(3\) envies agent~\(2\), and Lemma~\ref{w:envy} gives
\(v_1(L)<f_1\), a contradiction.

The next lemma locates the only bundles that can be envied
when both agents on the edge already satisfy the deletion
bounds at their floors. We will arrange this condition by
trimming \(H\).

\begin{lemma}\label{w:intersection}
If \(A\) is envied in a feasible allocation and
\(\tau_i(A)\le f_i\) for each agent \(i\) at an endpoint of the
envy edge, then \(A\) meets \(L\).
\end{lemma}

\begin{proof}
Suppose \(A\) is disjoint from \(L\). It is nonexceptional
for its two endpoints since the envier values it strictly
above her floor. If the isolated agent is one of agents~\(1\) and \(2\),
call her \(k\) and the other one \(i\). Apply
Lemma~\ref{w:shift} at \(A\) with \(j=3\), \(P=L\), and \(Q=M-A-L\).
Indeed \(v_3(L)<f_3\le v_3(A)\), \(v_i(L)=f_i\), and \(v_k(A)<f_k\).
Also \(v_k(M-A)>2f_k\), so \(v_k(M-A-L)>f_k=v_k(L)\).
Thus \(P\) is light and \(Q\) meets the required bound for
agent~\(k\). We obtain \(v_i(L)<\max\{f_i,\tau_i(A)\}=f_i\),
a contradiction.

Otherwise the endpoints are agents~\(1\) and \(2\), and agent~\(3\) is isolated.
By \eqref{w:envyprices}, agents~\(1\) and \(2\) value \(M-A-L\) strictly below their
respective floors, and agent~\(3\) values it strictly above hers.
Give \(A,L\) to agents~\(1\) and \(2\), and the remainder to agent~\(3\).
The endpoint deletion conditions, \(v_3(A)<f_3\) and \(v_3(L)<f_3\)
give a complete feasible allocation, again impossible.
\end{proof}

The preceding intersection property will exclude envy of
\(H\) and \(R\) at once, since both are disjoint from \(L\).
We also need to show that each of agents \(1\) and \(2\) prefers
\(L\) to \(R\), even when her own bundle is worth more than \(L\).

\begin{lemma}\label{w:fixed}
In the maximal case
\[
 v_1(R)<f_1,\qquad v_2(R)<f_2,\qquad v_3(L)<f_3 .
\]
There exists a witness \((H,L,R)\) in which each agent values
each of the other two bundles below her floor, with the single
exception \(v_1(L)=f_1\). In particular, no agent values \(L\)
or \(R\) above her floor.
\end{lemma}

\begin{proof}
Trim \(H\) in the original witness minimally subject to
\(v_1(H)>f_1\). This preserves feasibility since agent~\(1\) covers
\(R\) on deletion from \(f_1\) and \(L\) in full at \(f_1\).
Each agent now values every deletion of every bundle below her
floor. Indeed weak inequalities follow from the
three floor identities, minimality of \(H\), and the witness
and feasibility conditions. Equality would identify a deletion
with the entire \(L\) or \(R\), impossible by disjointness and
positivity. By Lemma~\ref{w:intersection}, neither \(H\)
nor \(R\) can be envied, and \(L\) is already unenvied.
Consequently \(v_2(H)<f_2\), \(v_3(H)<f_3\), \(v_2(R)<f_2\).
If \(v_1(R)>f_1\), then agent~\(1\) could witness toward \(R\),
contradicting the fixed floor identity. Thus \(v_1(R)<f_1\).
\end{proof}

\begin{proof}[Proof of Proposition~\ref{w:normalize}]
Apply Lemma~\ref{w:generic} and maximize the floors as in
Section~\ref{w:reduction}. A complete allocation at the raised floors
would meet the previous ones, so failure persists. In the witness
provided by Lemma~\ref{w:fixed}, the comparisons are
\[
\begin{array}{c@{\qquad}ccc}
       & H & L & R\\ \hline
 v_1   & >f_1 & =f_1 & <f_1\\
 v_2   & <f_2 & =f_2 & <f_2\\
 v_3   & <f_3 & <f_3 & =f_3 .
\end{array}
\]
Every agent prefers her own bundle, and the larger entry in the last two
columns is her floor. This proves the reduction.
\end{proof}

From Section~\ref{w:states} through Section~\ref{w:conclusion},
fix the instance supplied by Proposition~\ref{w:normalize}.
In particular the valuations are generic, the positive floors
are coordinatewise maximal among those admitting a witness,
and no complete feasible allocation exists. We use \(M,v_i,f_i\)
for the goods, valuations and floors of this reduced instance.
A contradiction here suffices, since any failure in the original
problem would give such an instance.

The last two columns of the table are fixed by \(L\) and \(R\).
The first column describes \emph{one} choice of \(H\).
By Section~\ref{w:reduction}, every witness, written in agent order,
has the form
\[
              (H',L,R)\quad\text{or}\quad(L,H',R),
              \qquad H'\subsetneq\mathcal D=M-L-R.
\]
The holder of \(H'\) witnesses toward \(L\). We must determine
which \(H'\) are possible and whether either other agent can
envy the holder. The bundles \(L\) and \(R\) remain fixed when
comparing witnesses. They may be redistributed in any attempt
to construct a completion.

\subsubsection{Choosing one good to leave out and allocating all the others}\label{w:states}

We want to leave just one good unallocated. More precisely,
we will choose any good \(g\) left out by a witness and allocate
all the other goods without changing who holds \(L\) and \(R\).
The resulting witness must satisfy EFX. We will deal with
ordinary envy in Section~\ref{w:cenvy}.

Agents \(1\) and \(2\) play symmetric roles. Unless a different
order is specified, \(i,j\) denote these two agents in either
order. Relabeling agents always carries their valuations and
their floors with them.

\begin{definition}[Comparisons with a floor]\label{def:Bhigh}
A bundle \(A\) is
\emph{\(i\)-high} if \(v_i(A)>f_i\) and \emph{\(i\)-low}
if \(v_i(A)<f_i\). A bundle worth exactly the floor is neither.
A comparison for a set of agents holds for each of them.
\end{definition}

\begin{definition}[States and omittable goods]\label{def:Bstate}
For \(\{i,j\}=\{1,2\}\), an \emph{\(i\)-state}
is a bundle \(H\subseteq\mathcal D\) satisfying
\[
 v_i(H)>f_i,\qquad \tau_j(H)<f_j,\qquad \tau_3(H)<f_3 .
\]
It represents the allocation \(X_i=H,\ X_j=L,\ X_3=R\).
A good \(g\in\mathcal D\) is \emph{omittable} if
\(g\notin H\) for at least one \(1\)-state or \(2\)-state \(H\).
A state is \emph{unenvied} if neither of the other agents
envies its holder in the indicated allocation.
\end{definition}

These conditions describe exactly the choices of \(H\) that
give a witness with \(X_i=H,\ X_j=L,\ X_3=R\).
Indeed, agent~\(i\) prefers \(H\) to \(L\) and \(L\) to \(R\)
by Lemma~\ref{w:fixed}, so she witnesses toward \(L\).
Agents \(j\) and \(3\) prefer their respective bundles to each
other's, and the two deletion bounds give EFX toward \(H\).
Conversely, feasibility and the witness condition give the
weak versions of the three inequalities. They are strict since
neither \(H\) nor a deletion of \(H\) can equal \(L\) or \(R\).
Every state omits at least one good, as \(H=\mathcal D\) would
give a completion.

In these terms, we need to show that if an \(i\)-state omits
\(g\), then \(\mathcal D-g\) is itself an \(i\)-state. The first two lemmas
control envy of the state holder. Lemma~\ref{w:twospares} rules it
out with at least two unallocated goods, and Lemma~\ref{w:holderenvy}
rules out envy by agent~\(j\) even with one unallocated good.
Lemma~\ref{w:omittable} then uses \(R+g\) to restrict the subsets
of \(\mathcal D-g\) that agent~\(3\) could prefer to \(R\).
Lemma~\ref{w:unique} combines these restrictions to prove the
desired enlargement.

We use the following observation repeatedly.
In any feasible allocation \((H,L,W)\) with \(v_3(W)>f_3\),
agent~\(1\) must envy agent~\(3\). Otherwise she envies nobody
and can witness toward her preferred one of \(L,W\), since
\(v_1(L)=f_1\). A witness toward \(W\) would have the wrong
common bundle, and one toward \(L\) would give agent~\(3\)
a bundle different from \(R\). Both violate \eqref{w:floors}.

\begin{lemma}\label{w:twospares}
A state omitting at least two goods is unenvied.
\end{lemma}

\begin{proof}
Take a \(1\)-state \(H\) and suppose that the set
\(G=\mathcal D-H\) of unallocated goods contains at least two goods.

\emph{Case 1.} Suppose first that agent~\(2\) envies agent~\(1\). By
\eqref{w:envyprices}, \(v_2(R+G)<f_2\) and
\(v_1(L+R+G)<2v_1(H)\). For any \(g\in G\), if
\(\tau_1(R+g)\le v_1(H)\), the feasible triple \(H,L,R+g\)
would have two envy edges. Agent~\(2\) would still envy agent~\(1\),
and agent~\(1\) would envy agent~\(3\).
Thus \(\tau_1(R+g)>v_1(H)\) for every \(g\in G\).
Using two distinct goods gives
\[
 v_1(L+R+G)>f_1+v_1(R)+2(v_1(H)-v_1(R))>2v_1(H),
\]
a contradiction.

\emph{Case 2.} Suppose instead that agent~\(3\) envies agent~\(1\).
Now \(v_3(L+G)<f_3\), \(v_1(L+R+G)<2v_1(H)\), and \(v_2(H)<f_2\)
by \eqref{w:envyprices}. For each \(g\in G\),
\(\tau_1(L+g)>v_1(H)\), since otherwise \(H,L+g,R\)
would have a second edge or yield a witness for agent~\(1\) toward
\(L+g\). Fix distinct \(g,h\in G\). Since \(v_1(L+g)>v_1(H)\),
we have \(v_1(R+h)<v_1(H)\). We must have \(\tau_2(R+h)>f_2\),
since otherwise \(H,L,R+h\) would be feasible without the required envy by agent~\(1\). Choose a minimal \(2\)-high \(V\subseteq R+h\).
It is \(3\)-low since \(H,L,V\) would otherwise be feasible
with no envy by agent~\(1\) and a gain for agent~\(3\). Equality for agent~\(3\)
would require \(V=R\), which is \(2\)-low.

Choose \(D\subseteq L+g\) minimal with \(v_1(D)>v_1(H)\).
We claim \(v_2(D)<f_2\). Equality would imply \(D=L\),
contrary to \(v_1(D)>v_1(H)>f_1\). Suppose \(v_2(D)>f_2\) and
put \(\Gamma=M-H-D\). We have
\[
 v_1(\Gamma)=v_1(L+R+G)-v_1(D)<v_1(H),\qquad
 v_3(\Gamma)\ge f_3,\qquad v_3(D)\le v_3(L+G)<f_3 ,
\]
where the middle inequality uses \(R\subseteq\Gamma\).
If \(v_2(\Gamma)\le v_2(D)\), the complete allocation
\((H,D,\Gamma)\) is feasible. Indeed, \(\tau_1(D)\le v_1(H)\)
by minimality, \(v_2(H)<f_2\), and \(\tau_3(H)<f_3\)
by the state condition. All other comparisons hold even
without a deletion.

Otherwise apply Lemma~\ref{w:shift} with fixed bundle \(H\),
possible holders \(1,3\), remaining agent \(2\), and
\(P=D,\ Q=\Gamma\). This is nonexceptional. Both holders
value \(H\) above their floors, and \(D\) is light because
\(\tau_1(D)\le v_1(H)\) and \(v_3(D)<f_3<v_3(H)\).
The threshold for agent~\(2\) is \(f_2\), and
\(v_2(\Gamma)>v_2(D)>f_2\). The lemma would give
\[
 v_1(D)<\max\{f_1,\tau_1(H)\}\le v_1(H),
\]
contrary to the choice of \(D\). This proves the claim.

Now \(D,V,H\) are disjoint since \(g\ne h\). Each recipient
strictly exceeds her floor and
\[
 v_1(D)>v_1(H)>v_1(V),\qquad
 v_2(D),v_2(H)<f_2,\qquad v_3(D),v_3(V)<f_3 .
\]
Thus \((D,V,H)\) is feasible and agent~\(1\) witnesses toward
\(H\ne L\). This rules out envy by agent~\(3\).
\end{proof}

If agent~\(j\) envies the holder of an \(i\)-state, the preceding lemma
leaves exactly one unallocated good. We create a second unallocated good by removing
a cheapest good from the state. The key point is to show that
the resulting smaller bundle still meets its holder's floor.

\begin{lemma}[The holder of \(L\) does not envy a state]\label{w:holderenvy}
For a \(1\)-state \(Z\), \(v_2(Z)<f_2\), and symmetrically
\(v_1(Z)<f_1\) for a \(2\)-state.
\end{lemma}

\begin{proof}
Suppose agent~\(2\) envies the \(1\)-state \(Z\). Then
\(\mathcal D=Z+g\) by Lemma~\ref{w:twospares}. Since agent~\(3\) is
isolated, Lemma~\ref{w:envy} gives
\[
 v_3(Z)<f_3,\qquad v_3(L+g)>f_3,\qquad v_2(R+g)<f_2,\qquad
 v_1(L+R+g)<2\max\{f_1,\tau_1(Z)\}.
\]
We must have \(\tau_1(R+g)>v_1(Z)\), since otherwise
\(Z,L,R+g\) is complete and feasible. Let \(e\) be cheapest for agent~\(1\)
in \(Z\), and let \(H=Z-e\), so \(v_1(H)=\tau_1(Z)\).
Since \(v_1(R+g)\ge\tau_1(R+g)>v_1(Z)\), the total bound gives
\(2\max\{f_1,v_1(H)\}>f_1+v_1(Z)\). The maximum cannot be
\(f_1\), since \(v_1(Z)>f_1\). Substituting
\(v_1(Z)=v_1(H)+v_1(e)\) gives \(v_1(H)>f_1+v_1(e)\).
In particular \(H\) is a \(1\)-state with two unallocated goods and
\(v_1(R+e)<v_1(H)\). As above, \(H,L,R+e\) forces
\(\tau_2(R+e)>f_2\), and a minimal \(2\)-high bundle
\(Y\subseteq R+e\) is \(3\)-low by the trial \(H,L,Y\).

Choose \(D+g\subseteq R+g\) minimal with \(v_1(D+g)>v_1(Z)\).
Then \(v_3(D+g)<f_3\). Otherwise \(Z,L,D+g\) would have two
edges, from agent~\(2\) to agent~\(1\) and from agent~\(1\) to agent~\(3\).
Here agent~\(1\) covers \(D+g\) on deletion by minimality and
\(v_2(R+g)<f_2\).

Choose \(I+g\subseteq L+g\) minimal \(3\)-high and put
\(J=L-I\). Apply Lemma~\ref{w:capexception} to \(Z\) with
agents \(1\) and \(2\) as its possible holders and agent~\(3\) on
\(R\), comparing with \(I+g\).
This gives
\[
 v_1(I+g)<v_1(Z),\qquad v_2(I+g)<v_2(Z).
\]
Also \(v_3(J)<v_3(g)\) since \(v_3(I+g)>f_3>v_3(L)\).
Hence \(v_3(J+D)<v_3(D+g)<f_3\). Use the same bound at \(Z\)
with agent~\(3\) on \(I+g\), comparing with \(J+D\). We get
\[
 v_1(J+D)<v_1(Z)<v_1(D+g).
\]
Thus \(v_1(J)<v_1(g)\), so \(v_1(I+g)>f_1\).
If \(v_2(I+g)>f_2\), Lemma~\ref{w:capexception} at \(I+g\) with agent~\(3\)
on \(R\), comparing with \(Z\), contradicts the first bound.
Therefore \(v_2(I+g)<f_2\).

Finally \(v_1(I+g)<v_1(H)\). Otherwise \(I+g,Z,R\) is feasible,
since \(v_1(H)=\tau_1(Z)\) and \(\tau_3(I+g)\le f_3\).
It has both envy edges \(1\to 2\) and \(3\to 1\).
Now \(H,Y,I+g\) is feasible. In particular \(v_2(H)<f_2\) by
Lemma~\ref{w:twospares}, \(v_3(H)<f_3\), and
\(v_1(Y)\le v_1(R+e)<v_1(H)\). Agent~\(1\) witnesses toward
her preferred bundle among \(Y\) and \(I+g\), since \(v_1(I+g)>f_1\).
Neither bundle is \(L\), a contradiction.
\end{proof}

Fix an omittable \(g\). We do not yet know whether one can use
all the other goods of \(\mathcal D\). Part~(a) extracts from
\(R+g\) a bundle that one of agents \(1,2\) can take, leaving
every deletion below every floor. Part~(b) uses this option to
show that if agent~\(3\) prefers a proper subset of \(\mathcal D-g\)
to \(R\), then both agents \(1,2\) must prefer some deletion of
that subset to \(L\). They may prefer different deletions.

\begin{lemma}[Consequences of being able to omit a good]\label{w:omittable}
Let \(g\) be omittable.
\begin{enumerate}[label=(\alph*)]
\item There is a \(V\subsetneq R+g\) containing \(g\), high for
      at least one of agents \(1,2\) and low for agent~\(3\), whose deletions are
      strictly below all three floors.
\item If \(D\subsetneq \mathcal D-g\) and \(v_3(D)>f_3\), then
      \(\tau_1(D)>f_1\) and \(\tau_2(D)>f_2\).
\end{enumerate}
\end{lemma}

\begin{proof}
Interchange agents \(1\) and \(2\) if necessary so that \(H\subseteq \mathcal D-g\)
is a \(1\)-state. Trim it minimally with \(v_1(H)>f_1\).
Then \(H\) is unenvied by Lemma~\ref{w:intersection}.
Inside \(R+g\), choose \(V\) inclusion-minimal subject to
exceeding at least one agent's floor. Such a \(V\) exists since \(v_3(R+g)>f_3\).
It contains \(g\), by Lemma~\ref{w:fixed}. By minimality, the value of every deletion
to each agent is at most her floor. If \(v_3(V)>f_3\), then \(H,L,V\)
is feasible. The improvement of agent~\(3\) forces agent~\(1\) to envy
\(V\), impossible by Lemma~\ref{w:intersection}, since \(V\)
is disjoint from \(L\). Thus \(v_3(V)<f_3\), the equality case
being excluded by \(g\in V\). In particular \(V\) is proper
in \(R+g\), and no deletion can equal \(R\) or \(L\).
This proves (a).

For (b), suppose instead that \(\tau_2(D)\le f_2\).
Take \(D'\subseteq D\) minimal \(3\)-high. Its \(v_3\)-deletions
are strictly below \(f_3\) since \(D'\) is disjoint from \(R\).
If \(v_1(D')>f_1\), it is a \(1\)-state envied by agent~\(3\) with
at least two unallocated goods. If \(v_1(D')<f_1\) and \(v_2(D')>f_2\), the
same holds with agent~\(2\) holding \(D'\). Both cases contradict
Lemma~\ref{w:twospares}. If \(v_i(D')<f_i\) for \(i=1,2\), choose
\(i\in\{1,2\}\) with \(v_i(V)>f_i\) as in (a). Give \(V\) to \(i\),
\(L\) to \(j\) and \(D'\) to agent~\(3\). These bundles are
disjoint, and the comparisons in (a) give feasibility. Agent~\(i\)
witnesses toward \(L\) with agent~\(3\) strictly improved, impossible.
Exchanging agents~\(1\) and \(2\) proves the other inequality.
\end{proof}

We now pass from knowing that \(\mathcal D-g\) \emph{contains}
a state to showing that it \emph{is} a state. If only one of
agents \(1,2\) values the remainder above her floor, the preceding
lemma gives the required deletion bound for agent~\(3\). The
difficulty is to rule out the possibility that both agents value
it above their floors. In that event we choose a minimal subset
\(Z\) with this property and balance the goods outside \(Z\) for
agent~\(3\).

\begin{lemma}[Using all but the specified good]\label{w:unique}
For each omittable \(g\), there is exactly one \(i\in\{1,2\}\)
with \(v_i(\mathcal D-g)>f_i\), and \(\mathcal D-g\) is an
\(i\)-state.
\end{lemma}

\begin{proof}
The bundle \(\mathcal D-g\) contains a state. Suppose that both
agents \(1,2\) value it above their floors and take
\(Z\subseteq\mathcal D-g\) minimal with that property.
Write
\[
 E=\mathcal D-Z,\qquad W=M-Z=L+R+E,\qquad
 p_i=\max\{f_i,\tau_i(Z)\}\quad(i=1,2).
\]
Every proper subset of \(Z\) is below the floor of at least one of agents \(1,2\),
so it is \(3\)-low by Lemma~\ref{w:omittable}(b).
Thus \(\tau_3(Z)<f_3\).
We must have \(\tau_3(L+g)>f_3\). Otherwise both \(Z\) and
\(L+g\) are high for agents \(1,2\), and agent~\(3\) on \(R\)
covers both on deletion. Since \(v_i(R)<f_i\) for \(i=1,2\),
applying Lemma~\ref{w:capexception} in both directions gives a contradiction.

Balance outside \(Z\) by Lemma~\ref{w:balance}, starting with
\(R,L+E\), where \(R\) is light and \(v_3(L+E)>f_3\). This gives a
\(v_3\)-balanced split \(P,Q\) of \(W\) satisfying
\[
 v_3(P),v_3(Q)>f_3,\qquad v_i(P),v_i(Q)<p_i\quad (i=1,2).
\]
Indeed neither bundle can be \(R\), since
\(\tau_3(L+E)>f_3\) precludes balance against \(R\).
When \(p_i>f_i\), let \(H_i\) be a deletion of \(Z\) attaining
\(p_i\) for agent~\(i\). By the minimality of \(Z\) and the bound
on \(\tau_3(Z)\), we have \(v_j(H_i)<f_j\) and \(v_3(H_i)<f_3\),
so \(H_i\) is an unenvied \(i\)-state.

Since \(g\in E\), Lemma~\ref{w:omittable}(a) gives one of agents
\(1,2\), say agent~\(1\), for whom
\(v_1(R+E)>f_1\). Thus \(v_1(W)>2f_1\), so \(p_1>f_1\).
If \(v_2(R+E)>f_2\) also, give agent~\(1\) the bundle \(H_1\), agent~\(2\)
her preferred one of \(P,Q\), and agent~\(3\) the other.
Agent~\(2\) earns more than \(f_2\) since \(v_2(W)>2f_2\), and agent~\(3\) satisfies EFX by balance. Agent~\(1\) witnesses toward her preferred
one of \(P,Q\), since its value exceeds \(f_1\) but is below
\(p_1\). This contradicts agent~\(3\)'s strict improvement.
Thus \(v_2(R+E)<f_2\).

In fact \(v_1(R+E)>p_1\). Otherwise \(H_1,L,R+E\) gives
agent~\(1\) witnessing toward \(R+E\), since \(v_1(R+E)>f_1\).
It follows that \(v_1(W)>f_1+p_1\), so \(v_1(P),v_1(Q)>f_1\),
as each is below \(p_1\). If \(p_2>f_2\), give agent~\(2\) the bundle
\(H_2\), agent~\(1\) her preferred one of \(P,Q\), and agent~\(3\) the
other. This time agent~\(1\) witnesses toward agent~\(3\)'s bundle since
\(v_1(H_2)<f_1\). Consequently \(p_2=f_2\). Since no deletion
of \(Z\) is \(L\), we have \(\tau_2(Z)<f_2\). Thus \(Z\)
is a \(1\)-state envied by agent~\(2\), contradicting
Lemma~\ref{w:holderenvy}.

Thus exactly one \(i\in\{1,2\}\) values \(\mathcal D-g\) above
her floor. For the other agent \(j\) we have \(v_j(\mathcal D-g)<f_j\).
If any deletion of \(\mathcal D-g\) were worth more than \(f_3\)
to agent~\(3\), Lemma~\ref{w:omittable}(b) would give a further
deletion worth more than \(f_j\) to agent~\(j\), which is impossible.
Equality with \(f_3\) would identify a subset of \(\mathcal D\)
with \(R\). Hence \(\tau_3(\mathcal D-g)<f_3\), as required.
\end{proof}

\begin{corollary}[A feasible witness with one prescribed good left unallocated]\label{w:feasiblespare}
For any \(i\)-state \(H\) and any \(g\in\mathcal D-H\), the
bundle \(\mathcal D-g\) is an \(i\)-state. In particular, there
exists a feasible witness with exactly one unallocated good.
\end{corollary}

\begin{proof}
The good \(g\) is omittable. Since \(H\subseteq\mathcal D-g\),
\[
             v_i(\mathcal D-g)\ge v_i(H)>f_i .
\]
Thus \(i\) is the unique agent identified by Lemma~\ref{w:unique}.
Giving \(\mathcal D-g\) to \(i\), \(L\) to \(j\), and \(R\)
to agent~\(3\) leaves exactly \(g\) unallocated. To see that
this construction can be applied, take the state in
Proposition~\ref{w:normalize}(ii) and any good it omits.
\end{proof}

\subsubsection{Why agent 3 does not envy the recipient of \texorpdfstring{\(\mathcal D-g\)}{D-g}}\label{w:cenvy}

We now show that the witness leaving only \(g\) unallocated
is envy-free. It remains to rule out envy by agent~\(3\).

Consider the witness from Corollary~\ref{w:feasiblespare}.
The holder \(j\) of \(L\) does not envy agent~\(i\), but so far
we have only \(\tau_3(\mathcal D-g)<f_3\). Agent~\(3\) could
still prefer \(\mathcal D-g\) to \(R\). This is the only envy
edge left to exclude, since states with more than one unallocated good
are already unenvied by Lemma~\ref{w:twospares}.

After relabeling \(i=1\) and \(j=2\), we exchange the unallocated good
with a good of the state and balance the remaining goods for agent~\(2\).
The value bound in \eqref{w:fixedgoods} keeps a particular
subset of \(L\) together. Exchanging it for one good gives
a witness with agent~\(3\) strictly improved.

\begin{proposition}\label{w:noenvy}
Every state is unenvied.
\end{proposition}

\begin{proof}
By Lemmas~\ref{w:twospares} and~\ref{w:holderenvy}, after a
possible interchange of agents~\(1\) and \(2\) we need only rule out a
\(1\)-state \(H\) with \(\mathcal D=H+g\) and \(v_3(H)>f_3\).
Assume such a state exists. Let \(e\) be the good in \(H\) that
agent~\(1\) values least. Thus \(v_1(H-e)=\tau_1(H)\).
We plan to give her \(C=H-e+g\). To keep track of the exchanges
we use the following differences in value.
\begin{equation}\label{w:enviedparam}
\begin{aligned}
 \delta&=v_1(H-e)-f_1, & \alpha&=v_1(L+g)-v_1(H),\\
 \lambda&=f_2-v_2(R), & \mu&=f_3-v_3(L).
\end{aligned}
\end{equation}
We already know \(v_2(H)<f_2\) and \(\lambda,\mu>0\).

\emph{Plan of the case analysis.}
Replacing \(e\) by \(g\) will improve agent~\(1\)'s bundle.
A balanced split of the goods outside \(H\)
then leaves just one possible EFX violation. We use it to
identify goods of \(L\) that stayed together in that split.
The final exchange will move those goods together, giving
agent~\(3\) strictly more than \(f_3\) in a new witness.

\par\medskip\noindent\textbf{Exchange the unallocated good and balance the remaining goods.}

By Lemma~\ref{w:intersection}, since \(H\) is disjoint from \(L\)
and \(\tau_3(H)<f_3\), we have \(v_1(H-e)>f_1\). The bounds
\eqref{w:envyprices} at \(H\) give
\[
 v_3(L+g)<f_3,\qquad v_2(R+g)>f_2,\qquad v_1(L+R+g)<2v_1(H-e) .
\]
Giving \(g\) to agent~\(2\) would complete the allocation unless
\(\tau_1(L+g)>v_1(H)\). Thus \(v_1(L+g)=v_1(H)+\alpha>v_1(H)\), and the
last total bound gives \(v_1(R+e)<v_1(H-e)\).
In particular
\[
 \delta,\alpha>0,\qquad v_1(C)=v_1(H)+\delta+\alpha>v_1(H) .
\]
The bundle \(H-e\) is a \(1\)-state omitting \(e\), so
Lemma~\ref{w:unique} shows that \(C\) is also a \(1\)-state.
If \(v_3(C)>f_3\), we have \(v_3(L+e)<f_3\) by
\eqref{w:envyprices} at \(C\). Then \(C,L+e,R\) is complete
and feasible since \(v_1(L+e)<v_1(H)<v_1(C)\) and \(v_2(C)<f_2\).
Hence \(v_3(C)<f_3\). In any event the same trial forces
\(\tau_3(L+e)>f_3\), so
\begin{equation}\label{w:mu}
 v_3(g)<\mu<v_3(e),\qquad \xi:=v_3(e)-\mu>0 .
\end{equation}

With \(H\) above the floors of agents~\(1\) and \(3\), balance the goods outside \(H\) for agent~\(2\)
by Lemma~\ref{w:balance}, starting at \(L,R+g\).
Here \(L\) is light and the threshold for agent~\(2\) is \(f_2\).
Since \(v_2(R+g)>v_2(L)=f_2\), the initial minimum is \(f_2\).
Choose the split \(L+R+g=P_1+P_2\) preserving the goods specified
in \eqref{w:fixedgoods}, with \(P_1\) on the original side of \(L\).
The bound for retaining a good on its original side is
\[
 v_2(L+R+g)-2f_2=v_2(g)-\lambda<v_2(g).
\]
Thus \(g\in P_2\), and for goods of \(L\) we have
\begin{equation}\label{w:keptL}
 u\in L,\quad v_2(u)\ge v_2(g)-\lambda
          \quad\Longrightarrow\quad u\in P_1 .
\end{equation}
The two bundles cover each other on deletion for agent~\(2\) and satisfy
\begin{equation}\label{w:Pis}
 v_1(P_i)<v_1(H-e),\qquad v_2(P_i)>f_2,\qquad
 v_3(L+g)<v_3(P_i)<f_3 \qquad (i=1,2).
\end{equation}
Indeed the upper bounds follow from \eqref{w:balanced}, the
lower bound for agent~\(3\) by addition, and equality to \(f_2\) for agent~\(2\)
would identify one bundle with \(L\), leaving the other above \(f_3\).

Replace \(g\) by \(e\) in \(P_2\). By \eqref{w:mu}, \eqref{w:Pis}
and \(v_1(g)>v_1(e)\), we have
\[
 v_3(P_2-g+e)>v_3(L+e)>f_3,\qquad v_1(P_2-g+e)<v_1(H-e).
\]
Consider \((C,P_1,P_2-g+e)\). These bundles exhaust \(M\), since
\(C=H-e+g\). Agent~\(1\) earns above \(v_1(H-e)\)
and values both other bundles below it. Agent~\(3\) values \(C,P_1\)
below \(f_3\). Agent~\(2\) earns above \(f_2\) and values \(C\)
below it. Thus agent~\(2\) must reject \(P_2-g+e\) on deletion.
Deleting \(e\) leaves \(P_2-g\), which she covers by balance.
For any other deletion \(a\), if \(v_2(e)\le v_2(g)\), then
\[
 v_2(P_2-g+e-a)\le v_2(P_2-a)\le v_2(P_1).
\]
Hence \(v_2(e)>v_2(g)\). Together with \(v_2(R+g)>f_2\) this gives
\begin{equation}\label{w:Benvious}
 v_2(e)>v_2(g)>\lambda .
\end{equation}

\par\medskip\noindent\textbf{Identify how much of each fixed bundle can be removed.}

Choose arbitrary inclusion-minimal sets of the forms
\[
 W=L-Q+e,\quad v_3(W)>f_3,\qquad
 F=R-E+e,\quad v_2(F)>f_2 .
\]
They exist by \eqref{w:mu} and \eqref{w:Benvious}, and the
minimal sets must include \(e\). We claim
\begin{equation}\label{w:WF}
\begin{aligned}
 v_2(W)&<f_2,& v_3(Q)&<\xi,& v_2(Q)&>v_2(e),\\
 v_3(F)&<f_3,& v_2(E)&<v_2(e)-\lambda,& v_3(E)&>v_3(e).
\end{aligned}
\end{equation}
Indeed \(v_3(F)>f_3\) would give a witness for agent~\(1\) in \(C,L,F\)
toward the preferred one of the other bundles, using \(v_1(F)<v_1(H-e)\) and
\(\tau_2(F)\le f_2\), with agent~\(3\) strictly improved.
If \(v_2(W)>f_2\), the triple \(C,W,R\) is feasible since
\(v_1(W)\le f_1+v_1(e)<v_1(H)\), \(v_2(C)<f_2\), and \(\tau_3(W)\le f_3\).
Agent~\(3\) envies agent~\(2\). Using \eqref{w:envyprices} with agent~\(1\)
isolated and agent~\(3\) an endpoint gives
\[
 v_1(R+Q)>v_1(C),\qquad v_3(C+Q)<f_3.
\]
Hence \(H-e+Q\) has value to agent~\(1\) more than \(C\), has value to agent~\(2\)
less than \(f_2\) by \(v_2(Q)<v_2(e)\), and has value to agent~\(3\) less than
\(f_3\). Opposite \(H-e+Q\), both \(W\) and \(R+g\) are high
for agents~\(2\) and \(3\) and covered in full by agent~\(1\), since \(v_1(R)<v_1(H-e)\).
This contradicts Lemma~\ref{w:capexception} applied in both directions.
Thus \(v_2(W)<f_2\), and the remaining assertions of \eqref{w:WF}
follow by subtraction.

\par\medskip\noindent\textbf{Compare small subsets of the common bundle.}

We first show
\begin{equation}\label{w:smallD}
 \alpha>v_1(e),\qquad
 D\subseteq L,\quad v_1(D)<v_1(e)
       \quad\Longrightarrow\quad v_2(D)<v_2(g),\quad v_3(D)<\xi .
\end{equation}
For \(J\subseteq L\) write \(X=L-J+g\). There exists a \(J\)
with
\begin{equation}\label{w:Js}
              v_1(J)<\alpha,\qquad v_2(J)>v_2(g).
\end{equation}
Indeed take \(X\) minimal with \(v_1(X)>v_1(H)\). Then
\(v_3(X)<f_3\) and \(v_1(R+J)<2v_1(H-e)-v_1(X)<v_1(H-e)\).
If \(v_2(X)>f_2\), the triple \(H,X,R+J\) is complete and
feasible unless \(v_2(R+J)>v_2(X)\). But then
Lemma~\ref{w:shift} at \(H\) with light bundle \(X\) and
opposite bundle \(R+J\) gives \(v_1(X)<v_1(H-e)\). Thus \(v_2(X)<f_2\),
as desired.

Every \(J\) satisfying \eqref{w:Js} has \(v_1(J)>v_1(e)\).
Suppose otherwise. Then \(v_1(X)>v_1(H)\), \(v_2(X)<f_2,\ v_3(X)<f_3\)
and \(v_1(R+J)<v_1(H-e)\).
\begin{itemize}
\item If \(v_2(J)<v_2(e)\), then \(L-J+e\) is \(2\)-high.
It is \(3\)-low, since otherwise it and \(R+J\) are high in
both agents~\(2\) and \(3\) opposite agent~\(1\) at \(C\), contradicting
Lemma~\ref{w:capexception} in both directions. But \(v_1(L-J+e)>f_1\),
so \(C,L-J+e,R\) gives an impermissible witness.
\item If \(v_2(J)>v_2(e)\), then \(R-E+J\) is \(2\)-high by
\eqref{w:WF}. The triple \(X,R-E+J,H\) gives agent~\(1\)
witnessing toward \(H\) unless \(\tau_3(R-E+J)>v_3(H)\).
Thus \(v_3(J)>v_3(E)>v_3(e)\), so \(H-e+J\) is \(3\)-high.
It must be \(2\)-low, since otherwise \(H-e+J,R+e\) are
both high for agents~\(2\) and \(3\) opposite agent~\(1\) at \(X\). Here
\(v_1(H-e+J)<v_1(H)\) and \(v_1(R+e)<v_1(H-e)\). Now \(X,F,H-e+J\)
gives agent~\(1\) witnessing toward \(H-e+J\), using
\(v_1(F)<v_1(H-e),\ v_3(F)<f_3\).
\end{itemize}
Existence in \eqref{w:Js} proves \(\alpha>v_1(e)\), so every
\(D\subseteq L\) with \(v_1(D)<v_1(e)\) has \(v_2(D)<v_2(g)\).
Then \(L-D+e\) is \(2\)-high and must be \(3\)-high as
well, or \(C,L-D+e,R\) gives an impermissible witness.
This proves \eqref{w:smallD}.

Consequently
\begin{equation}\label{w:senvied}
                   v_1(H-e)<v_1(R+g)<v_1(H-e)+\delta .
\end{equation}
The upper bound follows from \(v_1(L+R+g)<2v_1(H-e)\).
For the lower one, choose \(D\subseteq L\) with \(v_1(D)<v_1(e)\)
and \(\tau_1(L-D+e)\le v_1(H-e)\). Take \(D=\varnothing\)
if \(v_1(L+e)\le v_1(H-e)\), and otherwise retain a minimal
subset of \(L+e\) above \(v_1(H-e)\). It must contain \(e\),
and \(v_1(D)<v_1(e)\) follows from \(v_1(H-e)>f_1\).
Both \(L-D+e\) and \(R+g\) are high for agents~\(2\) and \(3\) by
\eqref{w:smallD} and \eqref{w:Benvious}. If \(v_1(R+g)<v_1(H-e)\),
Lemma~\ref{w:capexception} in both directions with agent~\(1\) at \(H-e\)
gives a contradiction.

\par\medskip\noindent\textbf{Keep the costly goods on one side.}

We prove that
\begin{equation}\label{w:cheapD}
 D\subseteq L,\quad v_2(D)<v_2(e),\quad v_3(D)<\xi
      \quad\Longrightarrow\quad v_2(D)<\lambda,\quad 2v_3(D)<\xi .
\end{equation}
First suppose \(v_1(R+D)<v_1(C)\). For nonempty \(D\), compare
\(L-D+e,R+D\) opposite \(C\). The first is high for agents~\(2\) and \(3\).
Lemma~\ref{w:capexception} gives \(v_3(R+D)<v_3(L-D+e)\), hence
\(2v_3(D)<\xi\). The reverse comparison forbids \(v_2(R+D)>f_2\),
so \(v_2(D)<\lambda\). The empty case is immediate.

If any \(D\) satisfying the hypotheses has \(v_1(R+D)>v_1(C)\),
choose one minimal for that inequality. For \(U\subseteq D\)
with \(v_1(U)\ge v_1(C)-v_1(H)=\delta+\alpha\), the bundle \(H-e+U\)
is worth at least as much to agent~\(1\) as either \(L-U+e\) or \(R+g\), by
\eqref{w:smallD} and \eqref{w:senvied}. Both alternatives
are high for agents~\(2\) and \(3\), and \(v_2(H-e+U)<v_2(H)<f_2\).
By Lemma~\ref{w:capexception} in both directions we must have
\[
                        \tau_3(H-e+U)>f_3 .
\]
A deletion from \(H-e\) cannot do this, since \(v_3(U)<v_3(e)\)
and \(\tau_3(H)<f_3\). For singleton \(U\), deleting its only good leaves
\(v_3(H-e)<f_3\) as well. Thus each \(u\in D\) has value to agent~\(1\) less than
\(v_1(C)-v_1(H)\). Applying the displayed bound to \(U=D\) gives
some \(J=D-u\) with \(v_3(H-e+J)>f_3\).

Now \(v_2(J)<\lambda\), \(2v_3(J)<\xi\) by minimality. Hence
\(v_3(H)>f_3+v_3(e)-v_3(J)>f_3+v_3(J)\). Also
\[
 v_1(R+J)>v_1(H),\qquad v_1(J)>v_1(H)-v_1(R)>\alpha ,
\]
where the last inequality uses \(v_1(R+g)<v_1(H-e)+\delta\) and
\(v_1(g)=\delta+v_1(e)+\alpha\). Thus \(R+J,L-J+g,H\)
is complete and feasible. Indeed \(v_1(L-J+g)<v_1(H)\),
\(v_2(L-J+g)>f_2>v_2(R+J)\), and \(v_3(L+g)<f_3\).
This proves \eqref{w:cheapD}.

\par\medskip\noindent\textbf{Perform the exchange.}
We need a subset of \(P_1\) that is more valuable than \(e\)
to agent~\(2\) and cheap enough for agent~\(3\).
Equation~\eqref{w:WF} already gives these inequalities for \(Q\),
but does not tell us that its goods lie in \(P_1\). Minimality
and \eqref{w:cheapD} will give the required containment.

Finally take \(D\subseteq Q\) minimal with \(v_2(D)>v_2(e)\),
using \eqref{w:WF}. Since \(v_3(D)<\xi\), \eqref{w:cheapD}
at \(D-u\) gives, for every \(u\in D\),
\[
              v_2(u)>v_2(e)-\lambda>v_2(g)-\lambda .
\]
By \eqref{w:keptL} the whole of \(D\) lies in \(P_1\).
Put \(X=P_1-D+e\). From \eqref{w:smallD}, \(v_1(D)>v_1(e)\), so
\[
 v_1(X)<v_1(P_1)<v_1(H-e),\qquad
 v_3(X)>v_3(P_1)+\mu>f_3,\qquad v_2(X)<v_2(P_1).
\]
For an old good \(u\in X-e\) we have
\(v_2(X-u)<v_2(P_1-u)\le v_2(P_2)\) by balance. Deleting \(e\)
also suffices, since \(v_2(P_1)-v_2(P_2)<v_2(g)-\lambda<v_2(D)\).
Finally \(v_1(P_2)>f_1\) by \eqref{w:senvied} and \(v_1(P_1)<v_1(H-e)\).
Thus \(H-e,P_2,X\) is feasible, with agent~\(1\) witnessing toward
the bundle she prefers among the other two and agent~\(3\) strictly improved. This
contradicts the fixed floors and proves the proposition.
\end{proof}

\begin{corollary}[An envy-free witness with one prescribed good left unallocated]\label{w:efspare}
For every omittable \(g\) there is an envy-free witness leaving
only \(g\) unallocated. More precisely, there is a unique ordering
\(i,j\) of agents \(1,2\) such that
\begin{equation}\label{w:oneomission}
 v_i(\mathcal D-g)>f_i,\qquad
 v_j(\mathcal D-g)<f_j,\qquad v_3(\mathcal D-g)<f_3 .
\end{equation}
In this witness \(i\) receives \(\mathcal D-g\), \(j\) receives
\(L\), and agent~\(3\) receives \(R\).
\end{corollary}

\begin{proof}
Lemma~\ref{w:unique} gives the unique \(i\) and the state
\(\mathcal D-g\). By Proposition~\ref{w:noenvy}, neither \(j\)
nor agent~\(3\) envies \(i\). The two upper bounds in
\eqref{w:oneomission} are strict by genericity. Agent~\(i\)
prefers her state to \(L\) and to \(R\), and the other two agents
prefer their own bundles to each other's by Lemma~\ref{w:fixed}.
\end{proof}

The last two inequalities in \eqref{w:oneomission} bound the
\emph{full} bundle. In particular, no \(j\)-state can omit \(g\),
since it would be contained in \(\mathcal D-g\). We have shown
that every omittable good can be left out alone. Other witnesses
may still leave several goods out.

\subsubsection{When a bundle must be worth more than half the remaining goods}\label{w:terminalsubsection}

Before dividing the proof according to \(\tau_3(\mathcal D)\),
we record a comparison used when the exchanges change the
bundles under consideration. Suppose a bundle \(A\) meets the
floors of two agents and falls below the third agent's floor,
with the additional bounds in \eqref{w:movehyp}. In this
subsection only, number the two possible recipients of \(A\)
as \(1,2\) and the remaining agent as \(3\), carrying their
valuations and floors with them. In applications the pair can
differ from the original two possible holders of \(L\).

\begin{definition}[Trigger and terminal bundle, recalled from
Section~\ref{a:envy}]\label{def:Bterminal}
Let \(A\) satisfy \eqref{w:movehyp}.
A \emph{trigger} is a bundle \(W\subseteq M-A\) with \(v_3(W)<f_3\)
and either \(v_1(W)>v_1(A)\) or \(v_2(W)>v_2(A)\).
We call \(A\) \emph{terminal} in this order if it has no trigger.
\end{definition}

When a trigger exists, Lemma~\ref{w:move} keeps agent~\(3\)'s value
for any enlargement \(C\supseteq A\) below \(f_3\) as long as
\(v_3(M-C)>2f_3\). It also gives two disjoint alternatives in
\(M-C\), each better than \(C\) for a different holder.
The extra floor hypothesis of that lemma follows from Lemma~\ref{w:fixed},
since only \(L,R\) attain a floor and neither exceeds any floor.
When no trigger exists, the definition bounds values by the full
values \(v_i(A)\). We need the sharper bounds
\(p_i=\max\{f_i,\tau_i(A)\}\) for \(i=1,2\), which may
be strictly smaller. The following lemma supplies them.

\begin{lemma}[The terminal case]\label{w:terminalcase}
Suppose \eqref{w:movehyp} holds and \(A\) is terminal.
If \(X\subseteq M-A\) with \(v_3(X)<f_3\), then
\(v_i(X)\le p_i\) for \(i=1,2\). Equality is possible only if
\(p_i=f_i\). If \(A\) and its two possible holders are
nonexceptional, then
\begin{equation}\label{w:halftest}
 X\subseteq M-A,\quad v_1(X)>p_1\ \text{or}\ v_2(X)>p_2
 \quad\Longrightarrow\quad 2v_3(X)>v_3(M-A).
\end{equation}
\end{lemma}

\begin{proof}
Suppose \(v_3(X)<f_3,\ v_1(X)>p_1\). Put \(V=M-A-X\).
Then \(v_3(V)>f_3,\ v_1(V)<p_1\). If \(v_2(V)<v_2(A)\) then
\(X,A,V\) is complete and feasible, since \(v_2(X)<v_2(A)\)
by terminality, \(v_3(A)<f_3\) and \(v_1(X)>\tau_1(A)\).
If \(v_2(V)>v_2(A)\), choose \(D\subseteq V\) minimal above
\(v_2(A)\) for agent~\(2\). Then \(v_3(D)>f_3\) by terminality and the
floor identities. Apply Lemma~\ref{w:shift} at \(D\) shared
by agents~\(2\) and \(3\), with auxiliary set \(A\). Indeed \(v_2(A)\) covers
all \(v_2\)-deletions of \(D\), \(v_3(A)<f_3\),
\(v_1(D)<p_1\le v_1(A)\), and the remaining set contains \(X\)
with \(v_1(X)>p_1\). This is impossible. Symmetry gives the
other bound, and equality with a deletion value strictly above
floor would identify \(X\) with a nonempty subset of \(A\).

For the last assertion suppose \(X\) exceeds one of the two
thresholds. Let \(D\subseteq X\) be minimal for
strictly exceeding either threshold, say \(v_1(D)>p_1\).
Then \(v_3(D)>f_3\) by the first assertion, and \(D\) is light
by minimality. If \(v_3(M-A-D)\ge\max\{f_3,\tau_3(D)\}\), use
Lemma~\ref{w:shift} at \(A\) with auxiliary set \(D\).
Consequently \(v_3(M-A-D)<\max\{f_3,\tau_3(D)\}<v_3(D)\),
which proves \eqref{w:halftest}.
\end{proof}

\subsubsection{Giving all of \texorpdfstring{\(\mathcal D\)}{D} to agent 1 forces strong envy}\label{w:division}

We now divide the proof according to which agent strongly
envies the recipient of \(\mathcal D\). This will give the two
alternatives in Proposition~\ref{w:dichotomy}.

Return to the agent numbering in \eqref{w:floors}. We have an
envy-free witness \((\mathcal D-g,L,R)\) for some omittable \(g\),
after interchanging agents \(1\) and \(2\) if needed. In the
complete allocation \((\mathcal D,L,R)\), agent~\(1\) only gains
and the comparisons between agents \(2,3\) are unchanged. At
least one of these two agents must therefore strongly envy
agent~\(1\). If agent~\(3\) does, some proper subset of
\(\mathcal D\) exceeds her floor. We show that a minimal such
subset has a special property. If she does not, the strong
envy of agent~\(2\) supplies a second state.

\begin{definition}[Private bundle]\label{def:Bprivate}
A bundle \(A\) is \emph{private} if
\(v_3(A)>f_3,\ v_1(A)<f_1,\ v_2(A)<f_2\).
Only agent~\(3\) can meet her floor with this bundle.
The word describes values, without specifying where \(A\)
lies or who receives it.
\end{definition}

The next lemma applies to a private bundle anywhere in \(M-L\),
including one that uses goods of \(R\). It bounds the total
value outside \(L\) for each of agents \(1,2\). Part~(a) tells us
when giving \(W\) to \(i\) and \(U\) to agent~\(3\) forces the
holder \(j\) of \(L\) to strongly envy \(U\). Part~(b) instead
considers two disjoint bundles, each minimal for exceeding its
intended recipient's floor.
\begin{lemma}[Consequences of a private bundle outside the common bundle]\label{w:privateprice}
If \(M-L\) contains a private bundle, then
\[
 v_1(M-L)<2f_1,\qquad v_2(M-L)<2f_2 .
\]
In this case the following statements hold for either ordering
\(i,j\) of agents \(1\) and \(2\).
\begin{enumerate}[label=(\alph*)]
 \item If \(W,U\) are disjoint subsets of \(M-L\) with
 \(v_i(W)>f_i,\ v_3(W)<f_3,\ v_3(U)>f_3\), then
 \[
 \tau_j(U)>f_j,\qquad v_3(M-U)<2f_3 .
 \]
 \item If \(W_i,W_j\subseteq M-L\) are disjoint and each \(W_\ell\)
 is inclusion-minimal subject to \(v_\ell(W_\ell)>f_\ell\),
 then agent~\(3\) values both bundles below her floor.
\end{enumerate}
\end{lemma}

\begin{proof}
\emph{The total outside \(L\).}
Among the private subsets of \(M-L\) choose \(X\) maximizing
\(v_3(X)\). We show that \(v_i(M-L-X)<f_i\) for \(i=1,2\).
Equality cannot occur since \(M-L\) is disjoint from \(L\).
If either bound fails, choose \(V\subseteq M-L-X\) inclusion-minimal
subject to \(v_1(V)>f_1\) or \(v_2(V)>f_2\). Every proper subset
of \(V\) is then below the respective floors of both agents.

The bundle \(X\) is compatible with \(L\) for the two possible
holders \(1,2\), since \(X\) is private and \(v_3(L)<f_3\).
If \(\tau_3(V)\le v_3(X)\), Lemma~\ref{w:capexception} would give
\(v_i(V)<f_i\) for \(i=1,2\), since \(X\ne R\). Hence
\(\tau_3(V)>v_3(X)\). A deletion attaining this value is a
proper subset of \(V\) and thus below the floors of agents \(1,2\).
This gives another private bundle in \(M-L\) preferred by
agent~\(3\) to \(X\), a contradiction. Adding the values
of \(X\) and \(M-L-X\) now gives the two total bounds.

\emph{Part (a).}
Since \(W,U\) are disjoint and \(v_i(W)>f_i\), we have
\[
 v_i(U)\le v_i(M-L)-v_i(W)<2f_i-f_i=f_i .
\]
If \(\tau_j(U)\le f_j\), then \(U\) is compatible with \(L\)
for the two possible holders \(i,j\). Moreover,
\(\tau_3(W)\le v_3(W)<f_3<v_3(U)\). Lemma~\ref{w:capexception}
would give \(v_i(W)<f_i\), since \(U\ne R\). This proves the
first inequality. Apply this same argument to
a minimal \(3\)-high \(U'\subseteq U\). It is high for agents~\(j\) and \(3\),
with \(v_i(U')<f_i\) and \(\tau_3(U')\le f_3\).
Outside \(U'\) the split \(L,M-L-U'\) reaches \(f_i\) on both
sides, since \(W\subseteq M-L-U'\). The first bundle is light
at \(U'\). Lemma~\ref{w:balance} therefore gives
\(v_3(M-U)\le v_3(M-U')<2f_3\).

\emph{Part (b).}
If agent~\(3\) values either bundle above her floor, give her
the bundle she prefers, say \(W_i\), give
\(W_j\) to \(j\), and \(L\) to \(i\). The total bounds give
\(v_i(W_j)<f_i,\ v_j(W_i)<f_j\). By minimality, \(i\) covers
\(W_i\) on deletion. Thus \(j\) witnesses toward \(L\)
with agent~\(3\) strictly improved, impossible. Neither bundle equals
\(R\), proving the claim.
\end{proof}

We now turn from \(M-L\) to its subset \(\mathcal D=M-L-R\).
Below the third floor, exceeding the floor of agent~\(i\in\{1,2\}\)
turns out to suffice for a proper subset to be an \(i\)-state.
Above the third floor, trimming the subset until it barely
exceeds that floor always produces a private bundle.

\begin{lemma}[Which proper subsets can serve as states]\label{w:proper}
Let \(U\subsetneq\mathcal D\). If \(v_3(U)<f_3\) and
\(v_i(U)>f_i\) for \(i\in\{1,2\}\), then \(U\) is an \(i\)-state.
If \(U\) is inclusion-minimal subject to \(v_3(U)>f_3\), then
\(U\) is private.
\end{lemma}

\begin{proof}
Let \(U\subsetneq \mathcal D\) be low for agent~\(3\) and high for agent~\(1\).
Trim \(U\) to a minimal \(1\)-high subset \(V\).
If \(v_2(V)>f_2\), then \(V\) is a \(2\)-state envied by agent~\(1\)
since \(\tau_1(V)<f_1\). Thus \(v_2(V)<f_2\) by
Proposition~\ref{w:noenvy} and \(V\) is a \(1\)-state.
For any \(g\in \mathcal D-U\), Lemma~\ref{w:unique} now gives
\(v_2(\mathcal D-g)<f_2\), hence \(v_2(U)<f_2\). Thus \(U\) is also
a \(1\)-state. The proof for agent~\(2\) is symmetric.

If \(U\subsetneq \mathcal D\) is minimal \(3\)-high and \(v_1(U)>f_1\),
we must have \(\tau_2(U)>f_2\), since otherwise \(U\) is a
\(1\)-state envied by agent~\(3\). A \(v_2\)-best deletion is now high
for agent~\(2\) and low for agent~\(3\), so is a \(2\)-state. For
\(g\in \mathcal D-U\), Lemma~\ref{w:unique} and
Proposition~\ref{w:noenvy} give \(v_3(\mathcal D-g)<f_3\), a contradiction.
The same reasoning rules out \(v_2(U)>f_2\). This proves the lemma.
\end{proof}

We can now identify the precise consequence of each possible
comparison between \(\tau_3(\mathcal D)\) and \(f_3\). The existence
of two different omissions in the second alternative will follow
from the failure of a single proposed completion.

\begin{proposition}[Two alternatives]\label{w:dichotomy}
In the maximal case with the fixed bundles \(L,R\), exactly one
of the following alternatives holds.
\begin{enumerate}[label=\textup{(\alph*)},nosep]
\item \(\tau_3(\mathcal D)>f_3\). Then \(\mathcal D\) contains a
private bundle, and every such bundle contains every omittable good.
\item \(\tau_3(\mathcal D)<f_3\). Then every proper subset of
\(\mathcal D\) is \(3\)-low. Let \(g,h\) be the cheapest goods
of \(\mathcal D\) for agents \(1,2\), respectively.
We have \(g\ne h\), and both
\[
            (\mathcal D-g,L,R)\qquad\text{and}\qquad
            (L,\mathcal D-h,R)
\]
are envy-free witnesses.
\end{enumerate}
\end{proposition}

\begin{proof}
The only bundle worth \(f_3\) to agent~\(3\) is \(R\), which
is nonempty and disjoint from \(\mathcal D\). Thus equality is
impossible. If \(\tau_3(\mathcal D)>f_3\), some proper subset
of \(\mathcal D\) is \(3\)-high. Take an inclusion-minimal such
subset and apply Lemma~\ref{w:proper}. Conversely, \(\mathcal D\)
contains a state, so it cannot itself be private. Any private
subset is therefore contained in a one-good deletion. This proves
\begin{equation}\label{w:privateequiv}
 \mathcal D\text{ contains a private bundle}
 \quad\Longleftrightarrow\quad \tau_3(\mathcal D)>f_3 .
\end{equation}
If a private \(A\subseteq\mathcal D\) excluded an omittable \(g\),
Corollary~\ref{w:efspare} would give
\[
                 f_3<v_3(A)\le v_3(\mathcal D-g)<f_3 .
\]
This proves~\textup{(a)}.

Suppose now that \(\tau_3(\mathcal D)<f_3\). Every proper subset
is contained in some deletion, so every proper subset is \(3\)-low.
We have a \(1\)-state \(H_0\) by Proposition~\ref{w:normalize}(ii).
In \((\mathcal D,L,R)\), agent~\(1\) gains relative to
\((H_0,L,R)\), agent~\(3\) satisfies EFX toward \(\mathcal D\),
and neither comparison between \(L\) and \(R\) changes. The only
possible reason this is not a completion is that
\(\tau_2(\mathcal D)>f_2\). Hence
\[
\begin{aligned}
 v_2(\mathcal D-h)&=\tau_2(\mathcal D)>f_2,\\
 v_1(\mathcal D-g)&=\tau_1(\mathcal D)\ge v_1(H_0)>f_1 .
\end{aligned}
\]
The second line uses \(H_0\subsetneq\mathcal D\).
Lemma~\ref{w:proper} makes \(\mathcal D-h\) a \(2\)-state and
\(\mathcal D-g\) a \(1\)-state. If \(g=h\), both agents would
value the same remainder above their floors, contradicting
Lemma~\ref{w:unique}. The two witnesses are envy-free by
Corollary~\ref{w:efspare}.
\end{proof}

Section~\ref{w:private} treats alternative~\textup{(a)}.
To see the obstruction there, take any \(1\)-state
\(\mathcal D-g\) and any \(E\subseteq R\) with
\(v_3(E)<v_3(g)\). The bundle \(U=R-E+g\) exceeds \(f_3\)
for agent~\(3\). Since \(\mathcal D-g,U\) are disjoint subsets of \(M-L\)
and \(v_1(\mathcal D-g)>f_1,\ v_3(\mathcal D-g)<f_3\), Lemma~\ref{w:privateprice}(a)
gives \(\tau_2(U)>f_2\). Thus agent~\(2\) on \(L\) would strongly
envy \(U\), even if we left \(E\) unallocated.
After excluding~\textup{(a)}, we return in Section~\ref{w:opposite}
to the two witnesses in~\textup{(b)}.

\subsection{Why no subset of \texorpdfstring{\(\mathcal D\)}{D} can meet only agent 3's floor}
\label{w:private}

We will rule out the first alternative of
Proposition~\ref{w:dichotomy}. Our goal is to show that no subset
of \(\mathcal D\) can exceed agent~\(3\)'s floor while falling
short of both other agents' floors. This will leave the two
witnesses in the second alternative as the only possibility.

Keep the instance, maximal floors and bundles \(L,R\) obtained
in Proposition~\ref{w:normalize}. There is no completion. Suppose
\(\tau_3(\mathcal D)>f_3\). By Proposition~\ref{w:dichotomy},
there is a bundle \(A_0\subseteq\mathcal D=M-L-R\) with
\[
 v_3(A_0)>f_3,\qquad v_1(A_0)<f_1,\qquad v_2(A_0)<f_2.
\]
We will derive a contradiction. Only the conclusion of
Proposition~\ref{w:privateexcluded} will be needed later. It
concerns bundles \emph{inside \(\mathcal D\)}.

To see how this assumption restricts a witness, take any omittable
good \(g\). By \eqref{w:oneomission}, agent~\(3\) values
\(\mathcal D-g\) below \(f_3\), so \(A_0\) must contain \(g\).
Thus every private subset of \(\mathcal D\) contains every
omittable good. Moreover, \(A_0\) is also a private subset of
\(M-L\). Lemma~\ref{w:privateprice} and the identities
\(v_1(L)=f_1\) and \(v_2(L)=f_2\) therefore give
\[
 v_i(\mathcal D+R)<2f_i,\qquad v_i(M)<3f_i\qquad(i=1,2).
\]
For each \(i\in\{1,2\}\), at most one of any two disjoint bundles
outside \(L\) can meet agent~\(i\)'s floor. We will repeatedly
use this bound to control how one agent values another's bundle.

We know from \eqref{w:oneomission} that, after relabeling if needed,
there is an envy-free witness \((\mathcal D-g,L,R)\).
At this point we do not know whether agent~\(2\)
also has a state. Giving \(g\) to agent~\(3\) would allocate every
good, but agent~\(2\) would strongly envy \(R+g\).
In Section~\ref{w:privateinitial} we use this strong envy
to find \(E\subseteq R\)
such that \(R-E+g\) exceeds only agent~\(2\)'s floor. This leaves
the goods of \(E\) available for an exchange.

To decide which goods of \(L\) to exchange for \(E\), we first
restrict the possible splits of \(L+R\) in
Section~\ref{w:privateorientation} and determine what the
existence of a \(2\)-state would imply for \(R+g\) in
Section~\ref{w:twoprivate}. Sections~\ref{w:privatecrossing}
and~\ref{w:privateprices} then find \(J\subseteq L\) such that
agents~\(1\) and \(2\) each prefer \(J\) to \(g\), while agent~\(3\)
prefers \(g\) to \(J\) by more than \(f_3-v_3(L)\).
Consequently \(L-J+g\) exceeds only agent~\(3\)'s floor.
We now have two ways to use the same good \(g\), one in a bundle
for agent~\(2\) and the other in a bundle for agent~\(3\).

The main case analysis concerns the existence of a trigger for
\(R+g\), with agents~\(2\) and \(3\) as its possible holders.
In the absence of a trigger, Section~\ref{w:privateendcase} uses
a good of \(J\) to force two envy edges in a feasible allocation.
In the presence of a trigger, Section~\ref{w:privateactive}
first rules out a singleton \(J\). For larger \(J\), we obtain two
incompatible conclusions about a subset of \(R\). It must admit
a partition into two bundles each worth at most \(\tfrac34 v_3(g)\)
to agent~\(3\), yet agent~\(1\)'s values preclude such a partition.

\subsubsection{Choosing the omitted good \(g\) and deciding what to remove from \(R\)}\label{w:privateinitial}

Our aim is to find a bundle for agent~\(2\) by adding the last
good to \(R\) and removing some goods from it. We first choose
the witness, then show how to make the resulting bundle meet
only agent~\(2\)'s floor.

For each \(i\in\{1,2\}\) for which an \(i\)-state exists, choose
an \(i\)-state maximizing agent~\(i\)'s value. Such a state leaves exactly one
good unallocated. Indeed, it omits some good \(g\), and
Lemma~\ref{w:unique} gives an \(i\)-state \(\mathcal D-g\)
containing it. Strict containment would contradict optimality
because all goods have positive value.

If only one of agents~\(1\) and \(2\) has a state, call her
agent~\(1\). If both have states, their optimal states omit
different goods by Lemma~\ref{w:unique}. In this case, label
the agents so that agent~\(3\) values the good omitted by
agent~\(1\) more than the good omitted by agent~\(2\).

Let \(g\) be the good omitted by the optimal \(1\)-state.
If a \(2\)-state exists, let \(h\) be the good omitted by the
optimal \(2\)-state. We compare proposed bundles for agent~\(1\)
with \(\mathcal D-g\). For agent~\(2\) the corresponding benchmark
depends on whether she can take such a bundle at all. Put
\[
 q=
 \begin{cases}
 v_2(\mathcal D-h) & \text{if a }2\text{-state exists},\\
 f_2 & \text{otherwise}.
 \end{cases}
\]
Thus \(q>f_2\) holds exactly when a \(2\)-state exists.

For an exchange to work we must know how much each agent
can afford to give up. The differences from the floors that
we will use repeatedly are
\begin{equation}\label{w:privatenotation}
 \begin{aligned}
 \delta&=v_1(\mathcal D-g)-f_1, & r&=f_1-v_1(R),\\
 \phi&=v_2(\mathcal D)-f_2, & \lambda&=f_2-v_2(R),\\
 w&=v_3(\mathcal D)-f_3, & \mu&=f_3-v_3(L).
 \end{aligned}
\end{equation}
The three quantities on the right are positive by Lemma~\ref{w:fixed}.
On the left, \(\delta>0\) by the choice of \(g\), and \(w>0\)
because \(\mathcal D\) contains a bundle above agent~\(3\)'s floor.
If agent~\(2\) has no state, we do not yet know the sign of
\(\phi\). The total bounds in Lemma~\ref{w:privateprice} give
\(r>v_1(g)+\delta\) and \(\lambda>\phi\).
By Proposition~\ref{w:noenvy}, the other two agents prefer
their own bundles to \(\mathcal D-g\), so
\[
 v_2(\mathcal D-g)=f_2+\phi-v_2(g)<f_2,\qquad
 v_3(\mathcal D-g)=f_3+w-v_3(g)<f_3.
\]
If \(q>f_2\), the same reasoning gives \(v_3(\mathcal D-h)<f_3\),
so \(w<v_3(h)<v_3(g)\) by the choice of labels.

When we compare bundles for agent~\(3\), two further differences
will matter. The first measures how much she loses by taking
\(\mathcal D-g\) in place of \(R\), and the second measures the
change if she takes \(L+g\) instead of \(R\). Write
\[
 \nu=f_3-v_3(\mathcal D-g)=v_3(g)-w>0,\qquad
 \xi=v_3(L+g)-f_3=v_3(g)-\mu .
\]

In the complete allocation \((\mathcal D-g,L,R+g)\), agent~\(1\) does not envy
anyone, since \(v_1(R+g)=f_1-r+v_1(g)<f_1<v_1(\mathcal D-g)\). Agent~\(3\) also envies
nobody. Thus agent~\(2\) must strongly envy \(R+g\).
The next lemma shows that this obstruction survives removing
\emph{any} part of \(R\) worth less than \(g\) to agent~\(3\).
Write \(s=v_2(R+g)-f_2=v_2(g)-\lambda\). Thus agent~\(2\)
still values the enlarged bundle above her floor if we remove
goods worth less than \(s\) to her.

\begin{lemma}[Removing goods from the enlarged third bundle]\label{w:privateT}
We have \(s>0\) and \(v_3(g)<f_3\). For every \(F\subseteq R\)
with \(v_3(F)<v_3(g)\) we have
\[
 \tau_2(R-F+g)>f_2 .
\]
In particular \(F\) extends to an \(E\subseteq R\) with
\(v_2(E)<s,\ v_3(E)>v_3(g)\). Every \(E\) maximal under the first
inequality has the second.
\end{lemma}

\begin{proof}
Since \(v_3(R-F+g)=f_3+v_3(g)-v_3(F)>f_3\), we may apply
Lemma~\ref{w:privateprice}(a) to the disjoint bundles \(\mathcal D-g\) and
\(R-F+g\). Here \(v_1(\mathcal D-g)>f_1\) and \(v_3(\mathcal D-g)<f_3\).
It follows that \(\tau_2(R-F+g)>f_2\). With \(F=\varnothing\)
this gives \(s>0\). If \(v_3(g)>f_3\), we could use \(F=R\) and obtain
\(\tau_2(\{g\})>f_2\), which is impossible. Genericity excludes
\(v_3(g)=v_3(R)\).

Deleting \(g\) leaves a subset of \(R\), worth less than \(f_2\) to
agent~\(2\). Hence some \(t\in R-F\) satisfies
\[
 f_2<v_2(R-F-t+g)=f_2+s-v_2(F+t).
\]
Thus \(v_2(F+t)<s\). Repeat this enlargement as long as the
current subset of \(R\) has value below \(v_3(g)\) to agent~\(3\).
The process is finite, and genericity rules out a tie with \(g\)
for agent~\(3\). This also proves the assertion about every
maximal choice.
\end{proof}

\begin{definition}[Admissible omission from \(R\)]\label{def:admissibleR}
An \emph{admissible omission} is a set \(E\subseteq R\) satisfying
\begin{equation}\label{w:Econditions}
 v_3(E)>v_3(g),\qquad v_2(E)<s.
\end{equation}
\end{definition}

Here the goods in \(E\) are removed from \(R\) for redistribution.
The only good omitted from the witness \((\mathcal D-g,L,R)\) is still \(g\).
The point of this definition is that \(Z=R-E+g\) is now high
\emph{only} for agent~\(2\). Its value to agent~\(1\) is at most
\(v_1(R+g)<f_1\), and the other two comparisons are precisely
\eqref{w:Econditions}. We will repeatedly use the following way to
obtain such a \(Z\). Choose \(E_0\subseteq R\) maximal under
\(v_3(E_0)<v_3(g)\). The bundle \(Q=R-E_0+g\) is minimal \(3\)-high,
since deleting \(g\) leaves at most \(f_3\) and deleting any other
good enlarges \(E_0\). A deletion attaining \(\tau_2(Q)>f_2\)
removes a good \(t\in R-E_0\), so \(E=E_0+t\) is admissible.

We next compare two possible sources of goods for an exchange.
One is \(E\) from \(R\). The other is a set \(D'\) that can be removed
from \(\mathcal D\) while keeping agent~\(3\) above her floor.
The latter requirement is just \(v_3(D')<w\).

\begin{lemma}[Comparing omissions from the two bundles]\label{w:Dstar}
For each \(D'\subseteq \mathcal D\) with \(v_3(D')<w\) we have
\(D'\subseteq \mathcal D-g\), \(v_3(D')<\mu\), and for every admissible
\(E\) from \eqref{w:Econditions}
\begin{equation}\label{w:Domission}
 v_1(D')<v_1(E)+\delta .
\end{equation}
If \(D^*\subseteq \mathcal D\) is maximal under \(v_3(D^*)<w\), then
\begin{equation}\label{w:Dstareq}
 v_1(D^*)>v_1(g)+\delta,\qquad \phi<v_2(D^*)<v_2(g) .
\end{equation}
In particular \(v_1(E)>v_1(g)\) for every admissible \(E\).
\end{lemma}

\begin{proof}
Since \(v_3(g)>w\), we have \(D'\subseteq \mathcal D-g\).
At \(L\) with agents~\(1\) and \(2\) as possible holders, the hypotheses
\eqref{w:movehyp} hold by Lemma~\ref{w:privateprice} and
\(v_3(\mathcal D+R)=2f_3+w\), and \(\mathcal D-g\) is a trigger.
Lemma~\ref{w:move} at \(C=L+D'\) gives \(v_3(L+D')<f_3\)
because \(v_3(\mathcal D-D'+R)>2f_3\). Thus \(v_3(D')<\mu\).
Also \(\mathcal D-g-D'+E\) is high for agent~\(3\) and disjoint from
\(Z=R-E+g\), since \(v_3(\mathcal D-g)=f_3-\nu\), \(v_3(D')<w\), and
\(v_3(E)>v_3(g)\). Applying Lemma~\ref{w:privateprice}(a) with
\(Z\) as the \(2\)-high, \(3\)-low bundle shows that
\(\mathcal D-g-D'+E\) is high for agent~\(1\), which is \eqref{w:Domission}.

For maximal \(D^*\), the bundle \(\mathcal D-D^*\) is minimal \(3\)-high.
It is proper, since \(\mathcal D\) itself contains a strictly smaller
\(3\)-high bundle, namely the private bundle in our assumption.
By Lemma~\ref{w:proper}, \(\mathcal D-D^*\) is private. Subtracting
its values to agents~\(1\) and \(2\) from \(v_1(\mathcal D)=f_1+v_1(g)+\delta\) and
\(v_2(\mathcal D)=f_2+\phi\) gives the lower bounds in
\eqref{w:Dstareq}.

Apply Lemma~\ref{w:capexception} at \(L\) with agent~\(3\) receiving
\(\mathcal D-D^*\) and with the comparison bundle \(D^*+R-E\).
The former bundle is private and hence light at \(L\), and it
differs from \(R\). The latter is worth less than \(f_3\) to
agent~\(3\) since \(v_3(D^*)<w<v_3(g)<v_3(E)\). We obtain
\[
 v_2(D^*)+f_2-\lambda-v_2(E)<v_2(L)=f_2,
 \qquad v_2(D^*)<\lambda+v_2(E)<v_2(g).
\]
Combining \(v_1(D^*)>v_1(g)+\delta\) with
\eqref{w:Domission} proves \(v_1(E)>v_1(g)\).
\end{proof}

\subsubsection{Which part of \(L+R\) agent 3 must prefer to \(R\)}
\label{w:privateorientation}

For an admissible \(E\subseteq R\), the bundle \(R-E+g\) leaves
\(E\) available to combine with goods of \(L\). We will need to
rule out certain splits \(U,W\) of \(L+R\) by comparing them with
a bundle \(A\) for agent~\(3\). If \(A=\mathcal D\), agents~\(1\)
and \(2\) may strongly envy \(A\) even when \(U,W\) meet their
floors. We therefore examine when we can remove goods from
\(\mathcal D\) while leaving a bundle above the floor of
agent~\(3\) and above that of at least one of agents~\(1,2\).
The next lemma allows us to choose the remainder \(A\) so
that every deletion from it is below both \(f_1\) and \(f_2\)
in the respective valuations.

\begin{lemma}[Removing goods from \(\mathcal D\) while preserving two strict inequalities]\label{w:smallomission}
Let \(\varnothing\ne J\subseteq \mathcal D\) satisfy \(v_3(J)<w\)
and \(v_i(\mathcal D-J)>f_i\) for some \(i\in\{1,2\}\). Then
\begin{equation}\label{w:Jbounds}
 v_1(J)<r,\qquad v_2(J)<\lambda,\qquad v_3(J)<\min\{\mu,w/2\}.
\end{equation}
Moreover \(J\) is contained in a \(D\subseteq \mathcal D\) satisfying
the same bounds such that \(A=\mathcal D-D\) satisfies
\(v_\ell(A)>f_\ell\) for at least one \(\ell\in\{1,2\}\) and
\(\tau_1(A)<f_1,\ \tau_2(A)<f_2\).
\end{lemma}

\begin{proof}
No \(3\)-low subset of \(\mathcal D-J\) can exceed the floor of
agent~\(1\) or agent~\(2\). Such a subset would be a state by
Lemma~\ref{w:proper}, omitting any \(t\in J\). Yet \(v_3(t)<w\)
implies \(v_3(\mathcal D-t)>f_3\), contrary to \eqref{w:oneomission}.

Choose \(A\subseteq\mathcal D-J\) inclusion-minimal subject to
\(v_1(A)>f_1\) or \(v_2(A)>f_2\). Then \(v_3(A)>f_3\),
and every deletion from \(A\) is below the floors of both
agents~\(1\) and \(2\), since only \(L\) attains either floor
in the corresponding valuation. Put \(D=\mathcal D-A\).
Then \(J\subseteq D\) and \(v_3(D)<w\).

Choose \(i,j\) with \(\{i,j\}=\{1,2\}\) and \(v_i(A)>f_i\).
Since \(A\) and \(R+D\) partition \(M-L\), the total bound in
Lemma~\ref{w:privateprice} gives \(v_i(R+D)<f_i\).
If \(v_j(R+D)>f_j\), choose a minimal \(j\)-high subset of
\(R+D\). This subset and the minimal \(i\)-high bundle \(A\)
contradict part~(b) of that lemma because \(v_3(A)>f_3\).
Hence \(v_j(R+D)<f_j\) as well.
Thus \(v_1(D)<r,\ v_2(D)<\lambda\). With \(L\) fixed, agent~\(3\)
can receive \(R+D\), which agents~\(1\) and \(2\) value below
their floors and which differs from \(R\) since \(D\) is nonempty.
If \(\tau_3(A)\le v_3(R+D)\), Lemma~\ref{w:capexception} would give
both \(v_1(A)<f_1\) and \(v_2(A)<f_2\). Consequently
\[
 f_3+w-v_3(D)=v_3(A)>\tau_3(A)>v_3(R+D)=f_3+v_3(D).
\]
This proves \(2v_3(D)<w\). Lemma~\ref{w:Dstar} supplies
\(v_3(D)<\mu\). These bounds pass to \(J\subseteq D\) by monotonicity.
\end{proof}

We now fix the same bundle \(A\) for every split of \(L+R\).
Here \(\mathcal D\) denotes all goods outside \(L+R\),
and \(D\) denotes the goods set aside from \(\mathcal D\) when
choosing \(A\).

If any \(J\) as in Lemma~\ref{w:smallomission} exists,
choose \(A,D\) as in that lemma and set \(\alpha=f_1,\ \beta=f_2\).
Otherwise take \(A=\mathcal D,\ D=\varnothing,\ \alpha=v_1(\mathcal D-g),\ \beta=q\).
In the latter case every deletion of \(\mathcal D\) exceeding the
floor of agent~\(1\) or agent~\(2\)
is \(3\)-low, since a \(3\)-high deletion would give such a
singleton \(J\). Hence it is a state by Lemma~\ref{w:proper}.
The optimality of the chosen states, using \(q=f_2\) when there is no
\(2\)-state, gives in either case
\begin{equation}\label{w:orientdata}
\begin{aligned}
 A&=\mathcal D-D,& v_3(A)&>f_3+v_3(D),& v_3(D)&<\mu,\\
 \tau_1(A)&\le\alpha,& \tau_2(A)&\le\beta,\\
 v_1(R+D)&<f_1,& v_2(R+D)&<f_2 .
\end{aligned}
\end{equation}
We also have \(v_1(A)>f_1\) or \(v_2(A)>f_2\). The letter \(A\) in
\eqref{w:orientdata} will refer to this choice unless we explicitly
specify a different set.

Consider a split \(U,W\) whose values to agents~\(1\) and \(2\)
respectively exceed the thresholds \(\alpha,\beta\).
If \(v_1(A)>f_1\), then the bundle \(W\) intended for agent~\(2\)
must exceed agent~\(3\)'s floor. Otherwise, we can either complete
the allocation by giving \(A\) to agent~\(3\) or use \(A\) and \(U\)
as two competing bundles for agents~\(1\) and \(3\).
The same reasoning applies with agents~\(1\) and \(2\) interchanged.

\begin{lemma}[Which side of a split exceeds the third floor]\label{w:orientation}
For any split \(U,W\) of \(L+R\) with
\(v_1(U)>\alpha,\ v_2(W)>\beta\), we have
\[
 v_1(A)>f_1\ \Longrightarrow\ v_3(W)>f_3,\qquad
 v_2(A)>f_2\ \Longrightarrow\ v_3(U)>f_3 .
\]
Also, if \(F\subseteq L\) with \(v_1(F)<v_1(g)\) and \(v_2(F)>\lambda\),
then \(v_1(A)>f_1\).
\end{lemma}

\begin{proof}
For the first implication suppose \(v_1(A)>f_1,\ v_3(W)<f_3\).
Equality \(v_3(W)=f_3\) would force \(W=R\), whereas
\(v_2(W)>\beta\ge f_2>v_2(R)\). The totals on \(L+R\) give
\(v_1(W)<v_1(R)\) and \(v_2(U)<v_2(R)\).
If \(v_3(U)>f_3\), both \(A\) and \(U\) meet the floors of
agents~\(1,3\). Both can be paired with agent~\(2\) receiving \(W\).
Indeed, \(W\) is low for agents~\(1\) and \(3\), and
\(v_2(W)>\beta\ge\tau_2(A)\) and \(v_2(W)>v_2(U)\).
Lemma~\ref{w:capexception} in both directions gives a contradiction.

Thus \(v_3(U)<f_3\), since \(U\ne R\). Consider \((U,W+D,A)\).
Agents~\(1\) and \(2\) satisfy EFX toward \(A\) by \eqref{w:orientdata}.
They do not envy one another, since
\(v_1(W+D)<v_1(R+D)<f_1\) and \(v_2(U)<v_2(R)<f_2\).
Agent~\(3\) prefers \(A\) to both other bundles, as
\(v_3(W+D)<f_3+v_3(D)<v_3(A)\). This is a completion, proving
the first implication. The second follows by symmetry.

For the last assertion suppose \(v_1(A)<f_1\).
Then \(v_2(A)>f_2,\ v_1(D)>v_1(g)+\delta,\ v_2(D)<\phi\).
The bundles \(A,R+F\) are both high for agents~\(2\) and \(3\) and low for agent~\(1\),
since \(F\) is nonempty and \(v_1(F)<v_1(g)<r\).
The disjoint bundle \(L-F+D\) is high for agent~\(1\) but low for agents~\(2\) and \(3\),
using \(v_2(F)>\lambda>\phi\) and \(v_3(D)<\mu\).
This contradicts Lemma~\ref{w:capexception} in both directions.
\end{proof}

\subsubsection{Why a witness giving \(L\) to agent 1 rules out a trigger for \(R+g\)}
\label{w:twoprivate}

We next relate the existence of a \(2\)-state to the existence
of a trigger for \(R+g\). Here the possible holders of \(R+g\) are
agents~\(2\) and \(3\), with agent~\(1\) in the third role of
Definition~\ref{def:Bterminal}. Thus a trigger is a subset of
\(\mathcal D-g+L\) worth less than \(f_1\) to agent~\(1\) that agent~\(2\)
or agent~\(3\) prefers to \(R+g\).
Lemma~\ref{w:secondterminal} will show that the existence of
a \(2\)-state forces \(R+g\) to be terminal.

The bundle \(R+g\) is high for agents~\(2\) and \(3\) and low for agent~\(1\).
More generally if \(E_0\subseteq R\) with \(v_3(E_0)<v_3(g)\),
then \(Q=R-E_0+g\) is high for agents~\(2\) and \(3\) and low for agent~\(1\)
by Lemma~\ref{w:privateT}. At \(Q\), with agents~\(2\) and \(3\) in the
first two roles and agent~\(1\) third, \eqref{w:movehyp} holds.
Indeed \(M-Q=\mathcal D-g+L+E_0\) has value to agent~\(1\) more than \(2f_1\),
and the split \(\mathcal D-g,L+E_0\) reaches \(f_1\) on both sides with
\(\mathcal D-g\) light, so Lemma~\ref{w:balance} gives the other two
total bounds. We can therefore apply
Lemmas~\ref{w:move} and~\ref{w:terminalcase}.
In particular, if \(R+g\) is terminal then so is every such
\(Q\). Otherwise Lemma~\ref{w:move} with \(C=R+g\) would
produce a trigger for \(R+g\).

\begin{lemma}[A second state forces terminality]\label{w:secondterminal}
If \(q>f_2\), then \(R+g\) is terminal with respect to agents~\(2\) and \(3\)
with agent~\(1\) in the third role.
\end{lemma}

\begin{proof}
By the counterpart of
Lemma~\ref{w:privateT} for \(\mathcal D-h\), \(v_1(h)>r>v_1(g)\).
Moreover \(v_2(h)+q-f_2=\phi<\lambda<v_2(g)\).

If \(R+g\) has a trigger, Lemma~\ref{w:move} with
\(C=R+g\) supplies in particular \(W\subseteq \mathcal D-g+L\) with
\[
 v_1(W)<f_1,\qquad v_2(W)>v_2(R+g)=f_2+s .
\]
Put \(V=\mathcal D-g+L-W\). Then \(v_1(V)>f_1,\ v_2(V)<f_2-s\).
If \(\tau_3(V)\le f_3+v_3(g)\), then \(V\) is light at \(R+g\)
for agents~\(2\) and \(3\) and is suitable for agent~\(1\).
Since \(v_1(W)<f_1\), Lemma~\ref{w:capexception} applied to \(W\)
would give \(v_2(W)<v_2(R+g)\). Thus \(\tau_3(V)>f_3+v_3(g)\).
In particular \(v_3(W+g)<f_3\), by \(v_3(\mathcal D-g),v_3(L)<f_3\).

\par\smallskip\noindent\emph{Locating the other omitted good.}
The good \(h\) belongs to \(V\). Otherwise \(V,R+h\)
are both high for agents~\(1\) and \(3\) and low for agent~\(2\).
Agent~\(2\) on \(W-h+g\) earns more than \(f_2\) while agents~\(1\) and \(3\)
value it below their floors by \(v_1(h)>v_1(g)\) and \(v_3(W+g)<f_3\).
This contradicts Lemma~\ref{w:capexception} in both directions.

Take \(E\subseteq R\) maximal under \(v_3(E)<v_3(h)\)
and put \(U=R-E+h\). This is minimal \(3\)-high, high
for agent~\(1\) and low for agent~\(2\) by the counterparts of
Lemma~\ref{w:privateT} and the bound \(v_2(R+h)<f_2\).
Also \(v_2(E)<s\) since \(v_3(E)<v_3(h)<v_3(g)\), by
Lemma~\ref{w:privateT} itself. Hence \(Q'=V-h+E\) satisfies
\[
 v_3(Q')>f_3+v_3(g)-v_3(h)>f_3,\qquad v_2(Q')<f_2 .
\]
We have \(v_1(Q')<f_1\), since otherwise \(U,Q'\) contradict
Lemma~\ref{w:capexception} in both directions with agent~\(2\) on \(W\).

\par\smallskip\noindent\emph{Using the partition of all the goods.}
In \((U,W+g,Q')\), agent~\(2\) prefers \(W+g\) to both \(2\)-low
alternatives. Agent~\(3\) satisfies EFX toward \(U\) by its
minimality and does not envy \(W+g\). Since \(v_1(Q')<f_1\),
the only possible failure is \(\tau_1(W+g)>v_1(U)\).
Choose \(J\subseteq W+g\) minimal with \(v_1(J)>v_1(U)\).
It contains \(g\), since \(v_1(W)<f_1\).
If \(v_2(J)>f_2\), apply Lemma~\ref{w:shift} at \(J\) shared
by agents~\(1\) and \(2\), with auxiliary set \(U\). Indeed
\(\tau_1(J)\le v_1(U)<v_1(J)\), \(v_2(U)<f_2,\ v_3(J)<f_3\),
and the remaining bundle includes \(Q'\) with
\(v_3(Q')>f_3\ge\tau_3(U)\). Thus \(v_2(J)<f_2\).

Since \(J\subseteq \mathcal D-h+L\), the bundle \(F=\mathcal D-h+L-J\) contains
\(V-h\). We have
\[
 v_3(F)>f_3,\qquad v_1(F)<f_1,\qquad v_2(F)>f_2
\]
by \(v_3(V)>f_3+v_3(g),\ v_3(h)<v_3(g),\ v_1(\mathcal D-h)<f_1\), and \(v_2(\mathcal D-h)>f_2\).
Now \(F,R+g\) are high for agents~\(2\) and \(3\) and low for agent~\(1\).
The remaining bundle \(J-g+h\) is high for agent~\(1\) and low for agents~\(2\) and \(3\), since \(v_1(h)>v_1(g),\ v_2(h)<v_2(g),\ v_3(h)<v_3(g)\).
One last application of Lemma~\ref{w:capexception} in both directions
gives a contradiction.
\end{proof}

Consequently the case \(q>f_2\) will disappear as soon as we
establish that \(R+g\) has a trigger. Until then, we keep both
possibilities for \(q\).

\subsubsection{Giving \(g\) to agent 2 in exchange for goods from \(L\)}
\label{w:privatecrossing}

We return to the witness \((\mathcal D-g,L,R)\). Instead of adding \(g\)
to \(R\), give it to agent~\(2\) and remove a set \(F\) from \(L\).
Write \(Y=L-F+g\). The condition \(v_1(F)<v_1(g)-\delta\) means
precisely that agent~\(1\) prefers \(Y\) to \(\mathcal D-g\). Under this
condition, Lemma~\ref{w:crossing} shows that \(Y\) exceeds
agent~\(2\)'s floor. Lemma~\ref{w:upgrade} then shows that
in \((\mathcal D-g,Y,R)\) at least one of agents~\(1\) and \(3\) must
strongly envy agent~\(2\). Both arguments use the restriction
on splits in Lemma~\ref{w:orientation}, which applies even if
there is no \(2\)-state.

When \(q>f_2\) the following strengthening of terminality will be
useful. Choose \(E_0\subseteq R\) maximal under \(v_3(E_0)<v_3(g)\)
and write \(Q=R-E_0+g\). By Section~\ref{w:twoprivate} and
Lemma~\ref{w:secondterminal}, \(Q\) is terminal. It is minimal
\(3\)-high with \(\tau_2(Q)>f_2\), so Lemma~\ref{w:terminalcase}
gives
\begin{equation}\label{w:termQprivate}
 X\subseteq \mathcal D-g+L,\quad v_1(X)<f_1
 \quad\Longrightarrow\quad v_3(X)\le f_3,\quad v_2(X)<\tau_2(Q) .
\end{equation}
In particular, if \(F\subseteq L,\ v_1(F)<v_1(g)-\delta\), take
\(D^*\subseteq \mathcal D-g\) maximal under \(v_3(D^*)<w\).
Then \(\mathcal D-g-D^*+F\) is \(1\)-low by \eqref{w:Dstareq},
so \(v_3(\mathcal D-g-D^*+F)\le f_3\), giving
\begin{equation}\label{w:termFprivate}
 q>f_2,\quad v_1(F)<v_1(g)-\delta
 \quad\Longrightarrow\quad v_3(F)\le\nu+v_3(D^*)<v_3(g) .
\end{equation}

To compare how agents~\(1\) and \(2\) value the same set \(F\),
we distinguish the two possibilities for \(q\).
In the proof, a second state gives a short argument by terminality.
Without it, we use two minimal choices. We first shrink a hypothetical
counterexample \(F\) as far as possible. Then we choose a small
subset \(D_0\) of \(\mathcal D-g\). Together these choices give a lower bound
on the value of \emph{every} good of \(F\) to agent~\(2\). We
can therefore let agent~\(3\)'s values determine which good to move.

\begin{lemma}[How much agent~2 values a set removed from the common bundle]\label{w:crossing}
For every \(F\subseteq L\) with \(v_1(F)<v_1(g)-\delta\),
we have \(v_2(F)<v_2(g)\).
\end{lemma}

\begin{proof}
If the assertion fails, choose \(F\subseteq L\) inclusion-minimal
subject to \(v_1(F)<v_1(g)-\delta\) and \(v_2(F)>v_2(g)\). Equality in the
second comparison is impossible because \(g\notin L\).
Every proper subset still satisfies the first bound, so
\[
 v_2(F-t)<v_2(g) \qquad(t\in F).
\]
By Lemma~\ref{w:orientation}, \(v_1(A)>f_1\), since \(v_2(g)>\lambda\).

\par\smallskip\noindent\emph{Case 1. A \(2\)-state exists.}
If \(q>f_2\), use \(Q\) as in \eqref{w:termQprivate}.
The bundle \(X=\mathcal D-g-h+F\) has \(v_1(X)<f_1\)
and \(v_2(X)>q\), and lies in \(\mathcal D-g+L\).
A \(v_2\)-best deletion \(Z=R-E+g\) of \(Q\) therefore
has \(v_2(Z)>q\) by \eqref{w:termQprivate}. Here \(E\)
satisfies \eqref{w:Econditions}. The split
\[
 U=L-F+E,\qquad W=R-E+F
\]
has \(v_1(U)>v_1(\mathcal D-g),\ v_2(W)>q\) and \(v_3(W)<f_3\) by \(v_1(E)>v_1(g)\),
\(v_2(F)>v_2(g)\) and \eqref{w:termFprivate}. This contradicts
Lemma~\ref{w:orientation}.

\par\smallskip\noindent\emph{Case 2. There is no \(2\)-state.}
It remains to consider \(q=f_2\), so \(\beta=f_2\).
For each admissible \(E\) put
\[
 \begin{gathered}
 V=R-E,\quad Z=V+g,\quad U=L-F+E,\quad W=V+F,\\
 d=v_3(F)-v_3(g),\qquad e=v_3(E)-v_3(g)>0 .
 \end{gathered}
\]
We again have \(v_1(U)>v_1(\mathcal D-g),\ v_2(W)>f_2\). Thus \(v_1(W)<v_1(R)\),
\(v_2(U)<v_2(R)\), and \(v_3(W)>f_3\) by Lemma~\ref{w:orientation}.
This yields \(v_3(U)<f_3\) and \(v_2(A)<f_2\), the latter by
the second implication of that lemma. To compare \(A\) and \(W\),
fix \(W\) for agents~\(2\) and \(3\). Agent~\(1\) can take \(U\) since
\(U\) is low for agents~\(2\) and \(3\) and \(W\) is low for agent~\(1\).
Moreover \(v_1(U)>v_1(\mathcal D-g)\ge\tau_1(A)\). Thus
Lemma~\ref{w:capexception} gives \(v_3(W)>v_3(A)\). As
\(v_3(D)<w/2\), this yields
\begin{equation}\label{w:expensiveW}
 f_3+d-e=v_3(W)>v_3(A)=f_3+w-v_3(D),\qquad d>w/2 .
\end{equation}

\par\smallskip\noindent\emph{Choosing \(E\) so that every good of \(Z\)
is valuable to agent~\(3\).}

Choose \(D^*\) maximal under \(v_3(D^*)<w\) in \(\mathcal D\), containing
\(D\), and put \(I=\mathcal D-g-D^*,\ \sigma=w-v_3(D^*)>0\).
By Lemma~\ref{w:Dstar}, \(Y=L-F+D^*\) is high for agent~\(1\)
and low for agents~\(2\) and \(3\). Also \(v_1(I+F)<f_1\) and
\(v_3(I+F)=f_3+\sigma+d\). For any \(J'\subseteq R\) with
\(v_3(J')<v_3(g)\), the bundle \(R-J'+g\) is high for agents~\(2\) and \(3\) and
low for agent~\(1\). Agent~\(1\) can take \(Y\) alongside this bundle,
and \(v_1(I+F)<f_1<v_1(Y)\). Applying Lemma~\ref{w:capexception}
to \(I+F\) therefore gives
\[
 f_3+\sigma+d=v_3(I+F)<v_3(R-J'+g)=f_3+v_3(g)-v_3(J'),
 \qquad v_3(J')<v_3(g)-d-\sigma .
\]
Choose \(J'\) maximal under \(v_3(J')<v_3(g)\). Then every good of
\(R-J'\) has value to agent~\(3\) at least \(v_3(g)-v_3(J')>d+\sigma\), and
\(v_3(g)>d+\sigma\) as well. By Lemma~\ref{w:privateT}
fix an admissible \(E\) containing \(J'\). All goods of
\(Z=V+g\) therefore have value to agent~\(3\) more than \(d+\sigma\).

\par\smallskip\noindent\emph{A lower bound on the value of each good
of \(F\) to agent~\(2\).}
We want to exchange a small part of \(\mathcal D-g\) with \(F\). Choose
\(D_0\subseteq D^*\) inclusion-minimal subject to
\[
 D_0=D^* \quad\text{or}\quad v_3(D_0)>w/2,
 \qquad\text{and put}\qquad I_0=\mathcal D-g-D_0.
\]
The option \(D_0=D^*\) ensures existence even when \(v_3(D^*)\le w/2\).
Every deletion from \(D_0\) leaves agent~\(3\) with value at most \(w/2\).
We claim that
\begin{equation}\label{w:smallerpacket}
 \begin{aligned}
 v_1(D_0)&>v_1(g)+\delta,& \phi&<v_2(D_0)<v_2(g),\\
 v_3(D_0)&<\min\{w,\mu\},&
 v_1(E)&>v_1(D_0)-\delta>v_1(g) .
 \end{aligned}
\end{equation}
For \(D_0=D^*\) these are exactly Lemma~\ref{w:Dstar}.
Otherwise \(w/2<v_3(D_0)<w\). If \(\mathcal D-D_0\) exceeded
agent~\(1\)'s or agent~\(2\)'s floor, Lemma~\ref{w:smallomission}
would force \(v_3(D_0)<w/2\). Thus \(v_i(\mathcal D-D_0)<f_i\)
for both \(i=1,2\), which gives the first two lower bounds.
The upper bounds pass from
\(D^*\) to \(D_0\), and the last comparison is \eqref{w:Domission}.

Consider the complete allocation
\[
                 (U,\ Z+D_0,\ I_0+F).
\]
Agent~\(1\) prefers \(U\) to both alternatives, since
\[
 \begin{aligned}
 v_1(Z+D_0)&=f_1-r+v_1(g)-v_1(E)+v_1(D_0)
               < f_1-r+v_1(g)+\delta < f_1,\\
 v_1(I_0+F)&=v_1(\mathcal D-g)-v_1(D_0)+v_1(F)<f_1.
 \end{aligned}
\]
Agent~\(3\) receives \(f_3+w-v_3(D_0)+d>f_3+d\) and values
\(U\) below \(f_3\). A deletion from \(D_0\) in the second bundle
leaves agent~\(3\) with value at most \(v_3(Z)+w/2<f_3+d\).
A deletion from \(Z\) leaves less than
\(f_3+w-d<f_3+d\), since every good there is worth more than
\(d+\sigma\) and \(d>w/2\). This verifies both EFX inequalities
for agent~\(3\).

Agent~\(2\) exceeds her floor and values \(U\) below it.
Since the allocation cannot be a completion, she must strongly
envy \(I_0+F\). In particular
\[
 f_2+\phi-v_2(g)-v_2(D_0)+v_2(F)=v_2(I_0+F)
      >v_2(Z+D_0)=f_2+s-v_2(E)+v_2(D_0).
\]
Minimality of \(F\) now gives, for \emph{every} \(t\in F\),
\begin{equation}\label{w:crossprice}
 v_2(t)>v_2(F)-v_2(g)
       >s-v_2(E)+2v_2(D_0)-\phi>v_2(D_0).
\end{equation}
The last inequality uses \(v_2(E)<s\) and \(v_2(D_0)>\phi\).

\par\smallskip\noindent\emph{Choosing a good that is cheap for
agent~\(3\).}
We can use Lemma~\ref{w:shift} at \(W\) with possible holders
\(3,2\), third agent \(1\), and the two outside bundles \(A,U\)
in that order. Indeed, \(A\) is light at \(W\) by
\(v_2(A)<f_2\) and \(v_3(A)<v_3(W)\). The threshold for
agent~\(1\) is \(f_1\), as \(v_1(W)<f_1\). We have
\(v_1(A)>f_1\) and \(v_1(U)>v_1(\mathcal D-g)\ge\tau_1(A)\).
The lemma gives
\[
 f_3<v_3(A)<\max\{f_3,\tau_3(W)\},
\]
so some deletion from \(W=V+F\) leaves more than \(f_3\).
Since \(v_3(W)=f_3+d-e<f_3+d\), agent~\(3\) values the deleted good at
less than \(d\). Every good of \(V\subseteq Z\) is worth more than
\(d\) to agent~\(3\). Thus the deleted good is some \(t\in F\).

\par\smallskip\noindent\emph{Transferring \(t\) to agent~\(2\).}
To justify the exchange for agent~\(1\), fix \(I_0+E\) for
agents~\(1,3\). It is high for both by \eqref{w:smallerpacket},
\(v_3(D_0)<w\), and \(v_3(E)>v_3(g)\). It is low for agent~\(2\), as
\[
 v_2(I_0+E)\le v_2(\mathcal D-g)+v_2(E)<f_2+\phi-\lambda<f_2.
\]
Agent~\(2\) can take \(Z\), which is high only for her.
The remaining bundle \(L-t+D_0\) is low for agent~\(2\) by
\eqref{w:crossprice} and for agent~\(3\) by \(v_3(D_0)<\mu\).
By Lemma~\ref{w:capexception},
\[
 v_1(\mathcal D-g)-v_1(D_0)+v_1(E)=v_1(I_0+E)
    >v_1(L-t+D_0)=f_1-v_1(t)+v_1(D_0).
\]
Consequently
\[
 \begin{aligned}
 v_1(U)-v_1(\mathcal D-g+F-t)
   &=v_1(E)-\delta-2v_1(F)+v_1(t)\\
   &>2\bigl(v_1(D_0)-\delta-v_1(F)\bigr)>0,
 \end{aligned}
\]
where \(v_1(D_0)>v_1(g)+\delta\) and \(v_1(F)<v_1(g)\).

We now give the agents the complete allocation
\[
                     (U,\ Z+t,\ \mathcal D-g+F-t).
\]
Agent~\(1\) prefers \(U\) to the third bundle by the last comparison
and to the second because \(v_1(t)<v_1(g)<v_1(E)\) and \(v_1(R+g)<f_1\).
Agent~\(2\) values \(U\) below her floor and
\[
 v_2(\mathcal D-g+F-t)< f_2+\phi < v_2(Z+t),
\]
using \(v_2(F-t)<v_2(g)\) and \(v_2(t)>v_2(D_0)>\phi\).
Finally, agent~\(3\) values \(U\) below her floor and receives
\[
 v_3(\mathcal D-g+F-t)=f_3+w+d-v_3(t)>f_3>\tau_3(Z+t)=v_3(Z).
\]
Here \(t\) is cheapest in \(Z+t\) for agent~\(3\). All three floors
and all EFX inequalities hold, the required contradiction.
\end{proof}

Lemma~\ref{w:crossing} tells us who can receive \(Y=L-F+g\)
when \(v_1(Y)>v_1(\mathcal D-g)\). In particular agent~\(2\) can receive \(Y\)
and meet her floor. The next lemma shows why this does not
immediately give a useful allocation. If agents~\(1\) and~\(3\)
could both satisfy EFX toward \(Y\) while keeping \(\mathcal D-g,R\),
we could use the still unassigned set \(F\) to contradict the
restriction on splits of \(L+R\).

\begin{lemma}[The two EFX inequalities cannot both hold]\label{w:upgrade}
There is no \(F\subseteq L\) for which \(Y=L-F+g\) satisfies
\begin{equation}\label{w:upgradedata}
 v_1(Y)>v_1(\mathcal D-g),\qquad v_2(Y)>f_2,\qquad
 \tau_1(Y)\le v_1(\mathcal D-g),\qquad \tau_3(Y)\le f_3 .
\end{equation}
\end{lemma}

\begin{proof}
\par\smallskip\noindent\emph{Consequences of the proposed allocation.}
Suppose \eqref{w:upgradedata} holds. Then \(v_1(F)<v_1(g)-\delta\)
and \(v_2(F)<v_2(g)\). In the feasible triple \(\mathcal D-g,Y,R\), agent~\(1\)
envies agent~\(2\). By \eqref{w:envyprices} for the isolated agent~\(3\),
\[
 v_3(Y)<f_3,\qquad v_3(\mathcal D-g+F)>f_3 .
\]
Since \(v_1(R+F)<f_1\), the complete triple \(\mathcal D-g,Y,R+F\)
forces \(\tau_2(R+F)>v_2(Y)\). In particular \(v_2(F)>\lambda\),
so \(v_1(A)>f_1\) by Lemma~\ref{w:orientation}. Put
\[
 \eta=v_1(Y)-v_1(\mathcal D-g)=v_1(g)-\delta-v_1(F)>0,\qquad r_0=v_3(F)-\nu>0 .
\]

We will eventually replace part of \(R\) by part of \(F\) to
obtain an impossible split. The main issue is to control the
value to agent~\(1\) of the goods removed from \(R\).
First we study how agent~\(3\) can reach her floor using \(\mathcal D-g+F\).

Take any minimal \(3\)-high \(P\subseteq \mathcal D-g+F\), written
\(P=\mathcal D-g-D'+I\) with \(D'\subseteq \mathcal D-g,\ I\subseteq F\).
We have
\begin{equation}\label{w:upgradeP}
 v_1(P)<v_1(\mathcal D-g),\qquad v_1(D')>v_1(I),\qquad v_3(D')<v_3(I)-\nu .
\end{equation}
Indeed if \(v_1(P)>v_1(\mathcal D-g)\), then \(v_2(P)>f_2\) would contradict
Lemma~\ref{w:capexception} at \(P,Y\) with agent~\(3\) on \(R\) in both
directions, since \(\tau_3(P),\tau_3(Y)\le f_3\).
So \(v_2(P)<f_2\). The triple \(P,Y,R\) would now be feasible,
with agent~\(3\) envying agent~\(1\), and either agent~\(1\) envying agent~\(2\) or
agent~\(1\) witnessing toward \(Y\), both impossible. Equality
\(v_1(P)=v_1(\mathcal D-g)\) is impossible since \(P\ne \mathcal D-g\). The other bounds
follow by subtraction.

We claim \(\beta=f_2\) in \eqref{w:orientdata}. This is automatic
for \(q=f_2\). If \(q>f_2\), then \(v_3(F)<v_3(g)\) by
\eqref{w:termFprivate}. In this case \eqref{w:termQprivate}
gives \(v_1(P)>f_1\) since \(v_3(P)>f_3\), so \(D'\) is a nonempty
set with \(v_3(D')<v_3(g)-\nu=w\) and
\(v_1(D')<v_1(I)+\delta<v_1(g)\). Hence \(\mathcal D-D'\) is high for agent~\(1\),
and the choice of \eqref{w:orientdata} gives \(\alpha=f_1,\ \beta=f_2\).

\par\smallskip\noindent\emph{Finding goods to remove from \(\mathcal D-g\).}
Our next aim is to find \(D_1\subseteq \mathcal D-g\) with
\begin{equation}\label{w:upgradeD}
 v_3(D_1)<r_0,\qquad v_1(D_1)>v_1(F)-\eta+\alpha-f_1 .
\end{equation}

These two inequalities serve different purposes. The first keeps
\(\mathcal D-g-D_1+F\) above \(f_3\) for agent~\(3\). The second will make
the final split exceed the required threshold \(\alpha\) for
agent~\(1\). Recall that \(\alpha\) is either \(v_1(\mathcal D-g)\) or \(f_1\).
If \(\alpha=v_1(\mathcal D-g)\) and \(v_3(F)<v_3(g)\), take \(D_1=D'\)
from \eqref{w:upgradeP}. This nonempty set satisfies
\(v_3(D')<r_0<w\), so \(v_1(D')>v_1(g)+\delta\) by the choice
of \(\alpha=v_1(\mathcal D-g)\), since otherwise \(\mathcal D-D'\) is high for agent~\(1\).
If \(\alpha=v_1(\mathcal D-g)\) and \(v_3(F)>v_3(g)\), take \(D_1=D^*\) from
Lemma~\ref{w:Dstar}, with \(v_3(D^*)<w<r_0\).
These choices give \eqref{w:upgradeD} since \(v_1(F)<v_1(g)\).

\par\smallskip\noindent\emph{The case \(\alpha=f_1\).}
For the case \(\alpha=f_1\), we use two comparisons.
First, for every \(J\subseteq F\) with \(v_3(J)<\nu\),
\begin{equation}\label{w:upgradeJ}
 v_1(J)<\eta .
\end{equation}
Indeed \(v_3(\mathcal D-g+J)<f_3\). If \(v_2(\mathcal D-g+J)>f_2\),
Lemma~\ref{w:capexception} in both directions at \(\mathcal D-g+J,Y\)
with agent~\(3\) on \(R\) contradicts \eqref{w:upgradedata}.
Hence \(\mathcal D-g+J,Y,R\) is feasible, and if \(v_1(J)>\eta\) then
agent~\(1\) witnesses toward \(Y\). Equality would identify two
disjoint nonempty bundles in value to agent~\(1\).

Second, for every \(I'\subseteq F\) with \(v_3(I')>\nu\),
\begin{equation}\label{w:upgradeI}
 v_2(R+F-I')<v_2(Y).
\end{equation}
Suppose the reverse. Take a minimal \(3\)-high
\(P'\subseteq \mathcal D-g+I'\), so \(v_1(P')<v_1(\mathcal D-g)\) by \eqref{w:upgradeP},
and \(W'\subseteq R+F-I'\) minimal with \(v_2(W')>v_2(Y)\).
We have \(v_3(W')<f_3\). Indeed if \(v_3(W')>f_3\) we can apply
Lemma~\ref{w:shift} at \(W'\) shared by agents~\(2\) and \(3\), with
auxiliary set \(Y\), since
\[
 \tau_2(W')\le v_2(Y),\quad v_3(Y)<f_3,\quad v_1(W')<f_1<v_1(Y),
 \quad v_1(\mathcal D-g)\ge\tau_1(Y),
\]
and \(\mathcal D-g\) remains available. This argument for \(W'\)
works for any such minimal subset of \(R+F\).
Now \(v_2(P')<f_2\) by \(v_2(M)<3f_2\), since \(P'\) is disjoint
from the two disjoint \(2\)-high sets \(Y,W'\).
Thus \(Y,W',P'\) is feasible with agent~\(2\) witnessing toward
\(Y\), a contradiction. This proves \eqref{w:upgradeI}.

The two comparisons constrain which parts of \(F\) can be given to
agent~\(1\) together with \(\mathcal D-g\). If a part just exceeds \(\nu\)
for agent~\(3\), the complementary part together with \(R\) may
already prevent envy by agent~\(3\). We show that this intermediate
range must be empty.

We deduce that no \(I'\subseteq F\) satisfies
\[
 \nu<v_3(I')\le (v_3(F)+\nu)/2 .
\]
Otherwise \(v_3(\mathcal D-g+I')\le v_3(R+F-I')\).
If \(v_2(\mathcal D-g+I')>v_2(Y)\), apply Lemma~\ref{w:capexception} in both
directions at \(\mathcal D-g+I',Y\) with agent~\(3\) on \(R+F-I'\).
This is valid by \eqref{w:upgradeI}, \(v_1(R+F)<f_1\) and
\(v_3(Y)<f_3\). If \(v_2(\mathcal D-g+I')<v_2(Y)\) then \(\mathcal D-g+I',Y,R+F-I'\)
is complete and feasible, using \(v_1(\mathcal D-g+I')\ge v_1(\mathcal D-g)\).
Consequently in \eqref{w:upgradeP} we have
\(v_3(I)>(v_3(F)+\nu)/2\), so \(v_3(F-I)<(v_3(F)+\nu)/2\)
and by this same exclusion \(v_3(F-I)<\nu\).
Here a tie at \(\nu\) would identify \(\mathcal D-g+F-I\) with \(R\).
By \eqref{w:upgradeJ}, \(v_1(F-I)<\eta\).
Taking \(D_1=D'\) in \eqref{w:upgradeP} now proves
\eqref{w:upgradeD} for \(\alpha=f_1\).

\par\smallskip\noindent\emph{The forbidden split of \(L+R\).}
To finish, choose \(W\subseteq R+F\) inclusion-minimal with
\(v_2(W)>v_2(Y)\). This is possible since
\(\tau_2(R+F)>v_2(Y)\). We explain why \(v_3(W)<f_3\) for
\emph{either} value of \(\alpha\). If \(v_3(W)>f_3\), apply
Lemma~\ref{w:shift} at \(W\) for agents~\(2\) and \(3\) with third
agent~\(1\) and outside bundles \(Y,\mathcal D-g\). Here \(Y\) is light
since \(v_2(Y)<v_2(W)\) and \(v_3(Y)<f_3\). Moreover
\(v_1(W)<f_1<v_1(Y)\) and \(v_1(\mathcal D-g)\ge\tau_1(Y)\).
The lemma would give
\(v_2(Y)<\max\{f_2,\tau_2(W)\}\le v_2(Y)\), a contradiction.
The equality \(v_3(W)=f_3\) would force \(W=R\).
Write
\[
 W=R-E+F_1,\qquad E\subseteq R,\quad F_1\subseteq F,
 \qquad X=\mathcal D-g-D_1+E+(F-F_1) .
\]
Since \(v_3(E)>v_3(F_1)\) and \(v_3(D_1)<v_3(F)-\nu\), we have
\[
 v_3(X)=f_3+\bigl(v_3(F)-\nu-v_3(D_1)\bigr)
               +\bigl(v_3(E)-v_3(F_1)\bigr)>f_3.
\]
Also \(v_2(X)<f_2\) by \(v_2(M)<3f_2\) and
\(v_2(Y),v_2(W)>f_2\). Suppose \(\tau_1(X)\le v_1(Y)\).
In \((Y,W,X)\), agent~\(1\) values \(W\subseteq R+F\) below \(f_1\),
and agent~\(3\) values both \(Y,W\) below \(f_3\). Agent~\(2\)
strictly prefers \(W\) to \(Y\) and values \(X\) below \(f_2\).
Thus agent~\(2\) would witness toward \(Y\), impossible since
\(g\in Y\) and \(g\notin L\).
We conclude \(v_1(X)\ge\tau_1(X)>v_1(Y)=v_1(\mathcal D-g)+\eta\), whence
\[
 v_1(E)>v_1(D_1)+\eta-v_1(F-F_1)>v_1(F_1)+\alpha-f_1
\]
by \eqref{w:upgradeD}. But then \(L-F_1+E,W\) is a split
of \(L+R\) with the first bundle above \(\alpha\) for agent~\(1\)
and \(W\) above \(f_2=\beta\) for agent~\(2\), yet \(v_3(W)<f_3\).
This contradicts Lemma~\ref{w:orientation} since \(v_1(A)>f_1\).
\end{proof}

\subsubsection{Finding a subset of \(L\) that agents 1 and 2 prefer to \(g\)}
\label{w:privateprices}

Suppose \(Y=L-F+g\) is worth more than \(\mathcal D-g\) to agent~\(1\).
By Lemma~\ref{w:crossing}, \(Y\) is also worth more than \(L\)
to agent~\(2\). Enlarge \(F\) until \(Y\) only just beats
\(\mathcal D-g\) for agent~\(1\). This makes agent~\(1\)'s EFX inequality
automatic. Lemma~\ref{w:upgrade} then identifies agent~\(3\) as
the obstruction. The following lemma quantifies how large that
obstruction must be, even when the removed goods go to agent~\(3\).

\begin{lemma}[A lower bound on the third deletion value]\label{w:affordable}
We have \(\tau_3(L+g)>f_3\) and \(\xi=v_3(g)-\mu>0\).
For \(F\subseteq L\),
\begin{equation}\label{w:affordA}
 v_1(F)<v_1(g)-\delta\quad\Longrightarrow\quad
 v_2(F)<v_2(g),\qquad \tau_3(L-F+g)>f_3 .
\end{equation}
Also
\begin{equation}\label{w:affordC}
 \left.\begin{aligned}
 v_3(F)&<\xi,\quad v_2(F)<v_2(g)\\
 \tau_1(R+F)&\le v_1(\mathcal D-g)
 \end{aligned}\right\}
 \quad\Longrightarrow\quad
 \begin{aligned}
 v_2(F)&<\lambda,\\
 \tau_3(L-F+g)&>f_3+v_3(F).
 \end{aligned}
\end{equation}
\end{lemma}

\begin{proof}
If \(v_1(F)<v_1(g)-\delta\), extend \(F\) to a maximal subset
\(\widehat F\subseteq L\) under the same bound.
Then \(Y=L-\widehat F+g\) has \(v_1(Y)>v_1(\mathcal D-g),\ v_2(Y)>f_2\)
by Lemma~\ref{w:crossing}. Maximality gives
\(\tau_1(Y)\le v_1(\mathcal D-g)\), since deleting \(g\) leaves at most \(f_1\)
for agent~\(1\) and deleting any other good corresponds to enlarging
\(\widehat F\). Lemma~\ref{w:upgrade} therefore gives
\(\tau_3(Y)>f_3\). Passing back to the larger \(L-F+g\)
proves \eqref{w:affordA}. In particular \(\tau_3(L+g)>f_3\)
if \(v_1(g)>\delta\). If \(v_1(g)\le\delta\), the complete trial
\(\mathcal D-g,L+g,R\) gives this same inequality since \(v_1(L+g)\le v_1(\mathcal D-g)\).
In either case \(v_3(L+g)=f_3+\xi>f_3\).

Under the hypotheses of \eqref{w:affordC}, when \(v_1(F)<v_1(g)-\delta\)
again extend \(F\) to \(\widehat F\) as above. Otherwise put
\(\widehat F=F\). In both cases \(Y=L-\widehat F+g\) is high
for agents~\(2\) and \(3\), and agent~\(1\) at \(\mathcal D-g\) covers \(Y,R+\widehat F\) on
deletion. In the case of extension use \(v_1(R+\widehat F)<f_1\),
and without extension use \(v_1(Y)\le v_1(\mathcal D-g)\).
If \(v_2(R+\widehat F)>f_2\), then \(\widehat F\) is nonempty,
so both \(Y\) and \(R+\widehat F\) are high for agents~\(2\) and \(3\),
contradicting Lemma~\ref{w:capexception} in both directions
with agent~\(1\) on \(\mathcal D-g\). Thus \(v_2(R+\widehat F)<f_2\).
The complete triple \(\mathcal D-g,Y,R+\widehat F\) forces
\(\tau_3(Y)>f_3+v_3(\widehat F)\). This proves \eqref{w:affordC}
by restriction to \(F\).
\end{proof}

The positive number \(\xi=v_3(L+g)-f_3\) is exactly the amount by
which \(L+g\) exceeds agent~\(3\)'s floor. We seek \(J\subseteq L\)
with \(v_3(J)<\xi\) but \(v_2(J)>v_2(g)\). Thus \(L-J+g\) would
remain high for agent~\(3\) while falling below agent~\(2\)'s floor.
The next two lemmas exclude the obstruction to finding such a \(J\).
The first says that a bundle in \(\mathcal D-g+R\) which improves on \(\mathcal D-g\)
for agent~\(1\), while remaining low for agent~\(3\), must also
improve on \(\mathcal D-g\) for agent~\(3\).

\begin{lemma}[Comparisons with the optimal state]\label{w:compareH}
For \(X\subseteq \mathcal D-g+R\) with \(v_1(X)>v_1(\mathcal D-g),\ v_3(X)<f_3\),
we have \(v_3(X)>v_3(\mathcal D-g)\).
\end{lemma}

\begin{proof}
Choose \(\widehat F\subseteq L\) maximal under
\(v_1(\widehat F)<v_1(g)-\delta\) if \(v_1(g)>\delta\), and empty
otherwise. By the proof of Lemma~\ref{w:affordable} the bundle
\(Y=L-\widehat F+g\) is high for agents~\(2\) and \(3\) with
\(\tau_1(Y)\le v_1(\mathcal D-g)\).
Suppose \(v_3(X)<v_3(\mathcal D-g)\), so \(\mathcal D-g+R-X\) is high for agent~\(3\).
It is high for agent~\(2\) by Lemma~\ref{w:privateprice}(a)
using the disjoint bundle \(X\). The bounds on \(v_1(M-L)\) and
\(v_2(M-L)\) give \(v_2(X)<f_2\) and
\(v_1(\mathcal D-g+R-X)<f_1\). Thus \(Y,\mathcal D-g+R-X\) contradict
Lemma~\ref{w:capexception} in both directions with agent~\(1\) on \(X\).
Equality would give \(X=\mathcal D-g\), proving the strict inequality.
\end{proof}

Suppose \(I\subseteq L\) is small for agent~\(3\) and its value
to agent~\(2\) falls just short of \(v_2(g)\). We show that it must then
be expensive for agent~\(1\). The width of the interval below \(v_2(g)\)
is determined by \(D^*\) from Lemma~\ref{w:Dstar}.

\begin{lemma}[A lower bound for agent~\(1\)]\label{w:simultaneous}
For any \(D^*\subseteq \mathcal D-g\) maximal at \(v_3(D^*)<w\)
and \(I\subseteq L\),
\[
 v_3(I)<\xi,\qquad v_2(g)-v_2(D^*)<v_2(I)<v_2(g)
 \quad\Longrightarrow\quad v_1(I)>r+2v_1(D^*)-\delta>r .
\]
\end{lemma}

\begin{proof}
As in Lemma~\ref{w:Dstar}, use Lemma~\ref{w:move} at \(L\)
enlarged to \(L+D^*\). It gives disjoint \(3\)-low bundles
\(U,V\) in \(M-L-D^*\) with
\[
 v_1(U)>f_1+v_1(D^*),\qquad v_2(V)>f_2+v_2(D^*) .
\]
In particular \(v_2(U)<f_2\) by Lemma~\ref{w:privateprice}.
We have \(g\notin U\). Otherwise \(X=U-g+D^*\subseteq \mathcal D-g+R\)
satisfies \(v_1(X)>v_1(\mathcal D-g),\ v_3(X)<f_3\) by \(v_1(D^*)>v_1(g)+\delta\)
and \(v_3(D^*)<w<v_3(g)\). Its complement in \(\mathcal D-g+R\) has
value to agent~\(3\) above \(f_3\), since it is \(M-L-D^*-U\)
and \(v_3(M-L-D^*)>2f_3\). Thus \(v_3(X)<v_3(\mathcal D-g)\), contradicting
Lemma~\ref{w:compareH}.

Put \(v^*=v_1(U)-v_1(\mathcal D-g)>v_1(D^*)-\delta>v_1(g)\) and
\(V_0=\mathcal D-g+R-U\). Then
\[
 v_1(V_0)=f_1-r-v^*,\qquad v_2(V_0)>f_2+2v_2(D^*)-v_2(g) ,
\]
since \(V_0\) contains \(D^*\) and all but possibly \(g\)
of \(V\). For \(I\) as in the statement, \(L-I+g\) is high
for agents~\(2\) and \(3\), and \(v_2(V_0+I)>f_2+v_2(g)-v_2(I)=v_2(L-I+g)\).
Apply Lemma~\ref{w:capexception} at \(L-I+g\) with agent~\(1\) on \(U\),
with comparison bundle \(V_0+I\). Since \(v_1(U)>f_1+v_1(g)\) covers \(L-I+g\),
we must have \(\tau_1(V_0+I)>v_1(U)\).
Thus \(v_1(I)>r+\delta+2v^*>r+2v_1(D^*)-\delta\), as claimed.
\end{proof}

We can now choose \(J\). First maximize it under the third agent's
bound. If agent~\(2\) does not prefer \(J\) to \(g\), the goods outside
\(L-J+g\) must contain a set \(I\) of the kind just studied.
Agent~\(1\)'s value for \(I\) would violate the lower bound
in Lemma~\ref{w:simultaneous}. A separate
argument shows that agent~\(1\) also prefers \(J\) to \(g\).

\begin{proposition}[A subset that agents~\(1\) and \(2\) prefer to the omitted good]\label{w:packet}
There exists \(J\subseteq L\) with \(v_3(J)<\xi,\ v_2(J)>v_2(g)\).
Every such \(J\) has \(v_1(J)>v_1(g)\).
\end{proposition}

\begin{proof}
\par\smallskip\noindent\emph{Existence of \(J\).}
Choose \(J\) maximal under \(v_3(J)<\xi\). Suppose \(v_2(J)<v_2(g)\).
Then \(Y=L-J+g\) is minimal \(3\)-high and is \(2\)-high.
We have \(\tau_1(Y)\le v_1(\mathcal D-g)\). Indeed a deletion above \(v_1(\mathcal D-g)\)
must remove \(t\in L-J\), giving \(v_1(J+t)<v_1(g)-\delta\).
But then \eqref{w:affordA} gives \(v_3(Y-t)>f_3\), impossible.
Thus \(\mathcal D-g,Y,R\) is feasible with agent~\(3\) envying agent~\(2\).
By \eqref{w:envyprices}, \(v_1(Y)<f_1\) and
\(v_3(\mathcal D-g+J)<f_3\), the latter since \(v_3(M-Y)<2f_3\).
Reassigning \(J\) to agent~\(1\) gives the complete allocation
\((\mathcal D-g+J,Y,R)\). Agent~\(1\) only gains, and agent~\(3\) satisfies
EFX toward \(Y\) by minimality and toward \(\mathcal D-g+J\) by the last
inequality. Thus agent~\(2\) must strongly envy \(\mathcal D-g+J\), giving
\(\tau_2(\mathcal D-g+J)>v_2(Y)\).

Choose \(P=\mathcal D-g-D'+I\) minimal above \(v_2(Y)\) in \(\mathcal D-g+J\),
with \(D'\subseteq \mathcal D-g,\ I\subseteq J\).
If \(v_1(P)>f_1\), then \(P,Y,R\) is feasible with both
agent~\(3\) envying agent~\(2\) and agent~\(2\) envying agent~\(1\). Thus \(v_1(P)<f_1\).
Since \(v_2(\mathcal D-g)=f_2+\phi-v_2(g),\ v_2(I)<v_2(g)\), we obtain
\[
 v_2(D')<\phi,\qquad v_2(I)>v_2(g)-\phi,\qquad v_1(I)<v_1(D')-\delta .
\]
In particular \(D'\ne\varnothing\). We must have \(v_3(D')<w\).
Otherwise \(\mathcal D-D'\) is high for agent~\(2\) and low for agent~\(3\), hence
a \(2\)-state by Lemma~\ref{w:proper}. Each \(h'\in D'\)
therefore gives a \(2\)-state \(\mathcal D-h'\) by Lemma~\ref{w:unique}.
A minimal \(3\)-high subset \(U'\) of \(R+h'\) is high for agent~\(1\) by Lemma~\ref{w:privateprice}(a) using the disjoint state \(\mathcal D-h'\),
and low for agent~\(2\) by the total bound. At \(Y\) shared by
agents~\(2\) and \(3\), apply Lemma~\ref{w:capexception} with agent~\(1\) on \(U'\),
with comparison bundle \(P\). The conditions hold by \(\tau_3(U')\le f_3\)
and \(v_1(Y),v_1(P)<f_1\), contradicting \(v_2(P)>v_2(Y)\).

Since \(v_3(D')<w\) and \(v_2(D')<\phi\),
Lemma~\ref{w:smallomission} gives \(v_1(D')<r\).
Yet Lemma~\ref{w:simultaneous} gives \(v_1(I)>r\), since
\(v_3(I)<\xi,\ v_2(g)-v_2(D^*)<v_2(g)-\phi<v_2(I)<v_2(g)\)
for any \(D^*\) from Lemma~\ref{w:Dstar}. This contradiction
proves \(v_2(J)>v_2(g)\), giving existence.

\par\smallskip\noindent\emph{The comparison for agent~\(1\).}
For any \(J\subseteq L\) with \(v_3(J)<\xi,\ v_2(J)>v_2(g)\),
suppose \(v_1(J)<v_1(g)\). Then \(v_1(A)>f_1\) by
Lemma~\ref{w:orientation}. If \(\beta=f_2\), choose \(E\)
as in \eqref{w:Econditions}. The split \(L-J+E,R-E+J\)
has its first bundle above \(f_1\) for agent~\(1\) and its second above
\(f_2\) for agent~\(2\) and low for agent~\(3\). Moreover by
\eqref{w:orientdata} we can compare \(A,L-J+E\), both high
for agents~\(1\) and \(3\), with agent~\(2\) on \(R-E+J\). Indeed \(v_3(E)>v_3(g)\),
\(v_3(J)<v_3(g)-\mu,\ v_1(R-E+J)<f_1,\ v_2(L-J+E)<f_2\), and
\(\tau_2(A)\le f_2\). This contradicts Lemma~\ref{w:capexception}
in both directions.

If \(\beta>f_2\), then \(q>f_2\). Instead compare \(L-J+g,R+h\)
with agent~\(2\) receiving \(\mathcal D-g-h+J\).
Both compared bundles are high for agents~\(1\) and \(3\) and low for agent~\(2\).
The third is high for agent~\(2\) since \(v_2(J)>v_2(g)\), and low
for agents~\(1\) and \(3\) since \(v_1(\mathcal D-h)<f_1,\ v_1(J)<v_1(g),\ v_3(\mathcal D-h)<f_3,\ v_3(J)<v_3(g)\).
Again Lemma~\ref{w:capexception} in both directions is contradictory.
Thus \(v_1(J)>v_1(g)\).
\end{proof}

From now on we minimize \(v_3(J)\) among all subsets of \(L\)
that are worth more than \(g\) to agent~\(2\). This is possible
by Proposition~\ref{w:packet}. The unused part
\(\sigma=\xi-v_3(J)\) of the third agent's margin is positive.
Minimizing gives upper bounds for how much agents~\(2,3\)
can value a proper subset of \(J\). We use both bounds when
moving one good of \(J\).

\begin{lemma}[Bounds for proper subsets of the minimizing set]\label{w:Jproper}
Let \(J\subseteq L\) minimize \(v_3(J)\) subject to \(v_2(J)>v_2(g)\),
and write \(\sigma=\xi-v_3(J)>0\). Every \(I\subsetneq J\)
satisfies
\[
 v_2(I)<v_2(g),\qquad v_3(I)<\nu+2\sigma .
\]
\end{lemma}

\begin{proof}
The bound for agent~\(2\) follows from minimality of \(v_3(J)\). Enlarge
\(I\) to \(I'\subseteq L\) maximal under \(v_2(I')<v_2(g),\ v_3(I')<\xi\).
Put \(Y=L-I'+g\). Then \(v_2(Y)>f_2,\ v_3(Y)>f_3\), and
\(\tau_3(Y)\le f_3+\sigma\). Indeed a deletion above \(f_3\)
must remove \(t\in L-I'\), leaving \(v_3(I'+t)<\xi\).
Thus \(v_2(I'+t)>v_2(g)\) by maximality, so \(v_3(I'+t)\ge v_3(J)\).

If \(\tau_1(R+I')\le v_1(\mathcal D-g)\), then \eqref{w:affordC} gives
\(v_3(I')<\sigma\). Otherwise \(v_1(I')>r+\delta>v_1(g)\),
giving \(v_1(Y)<f_1\). Use Lemma~\ref{w:balance} at \(Y\)
shared by agents~\(2\) and \(3\) with the exterior split \(\mathcal D-g,R+I'\)
for agent~\(1\). The bundle \(\mathcal D-g\) is light and both reach \(f_1\), so
\[
 2f_3+v_3(I')-\nu=v_3(M-Y)<2(f_3+\sigma).
\]
This gives the assertion in either case.
\end{proof}

For the rest of this subsection we will no longer need the
specific \(A,D\) from \eqref{w:orientdata}. By Lemma~\ref{w:orientation} there are no disjoint
\(3\)-low \(U,W\subseteq L+R\) satisfying
\begin{equation}\label{w:nowide}
 v_1(U)>v_1(\mathcal D-g),\qquad v_2(W)>q .
\end{equation}
Indeed at least one of \(v_1(A)>f_1,\ v_2(A)>f_2\) holds. Put any unused goods into \(U\) in the first case,
or into \(W\) in the second. The resulting split violates the
corresponding implication of that lemma.

The minimizing bundle \(J\) now serves two purposes.
In any bundle containing \(g\) and disjoint from \(J\), replacing
\(g\) by \(J\) increases the value to each of agents~\(1\) and
\(2\) while decreasing the value to agent~\(3\). Conversely, replacing \(J\) by \(g\) in \(L\)
produces a bundle that exceeds only agent~\(3\)'s floor, since
\[
 v_1(L-J+g)<f_1,\qquad v_2(L-J+g)<f_2,\qquad
 v_3(L-J+g)=f_3+\sigma>f_3.
\]
Throughout Sections~\ref{w:privateendcase} and~\ref{w:privateactive}
we keep this choice of \(J\), the restriction \eqref{w:nowide},
and the hypothesis that \(\mathcal D\) contains a private bundle.
How we use \(J\) depends on whether \(R+g\) has a trigger.

\subsubsection{How the absence of a trigger for \(R+g\) forces two envy edges}
\label{w:privateendcase}

Assume \(R+g\) is terminal for agents~\(2\) and \(3\), with
agent~\(1\) in the third role. We allow both \(q=f_2\) and
\(q>f_2\). We will construct a feasible allocation in which
agent~\(3\) envies both agents~\(1\) and \(2\), contradicting
Lemma~\ref{w:envy}. To do this, we transfer a cheapest good
\(t\) of \(J\) for agent~\(1\) to agent~\(2\), then adjust the
transfer so that agent~\(3\)'s envy of both agents is compatible
with EFX. To bound the value of \(t\) to agent~\(3\), we need
a comparison that also applies to certain replacements for \(J\).

For every \(E_0\subseteq R\) maximal under \(v_3(E_0)<v_3(g)\),
write \(Q=R-E_0+g\) and take a \(v_2\)-best deletion
\(Z=R-E+g\) of \(Q\). By Lemma~\ref{w:privateT}, \(E\)
satisfies \eqref{w:Econditions}. As in \eqref{w:termQprivate},
inheritance of terminality and Lemma~\ref{w:terminalcase}
give the implication on the whole exterior of \(Q\),
\begin{equation}\label{w:Qfull}
 X\subseteq \mathcal D-g+L+E_0,\quad v_1(X)<f_1
 \quad\Longrightarrow\quad v_3(X)\le f_3,\qquad v_2(X)<v_2(Z).
\end{equation}
In particular all \(3\)-high subsets there are \(1\)-high.

Put
\[
 \eta=q-f_2\ge0,\qquad z=\tfrac12\max\{\phi-\eta,0\},
 \qquad \Delta=w-\mu=\xi-\nu .
\]
If \(q>f_2\), then \(\eta<\phi\) since \(q=v_2(\mathcal D-h)<v_2(\mathcal D)\).
In all cases \(\phi-2z\le\eta\) and \(z<\lambda\).

The following lemma will be used twice. First take \(P=J\).
Later replace its cheapest good for agent~\(1\) by goods from \(R\).
We allow \(v_2(P)\) to drop slightly below \(v_2(g)\), by an amount
controlled by \(z\). Whenever \(P\) still meets the specified
bounds, agent~\(3\) must value \(P\) very close to
\(\xi\), in the precise sense \(2(\xi-v_3(P))<\Delta\).

\begin{lemma}[A bound on the margin for agent~\(3\)]\label{w:terminalmixed}
Let \(P\subseteq L+R\) satisfy
\[
 v_3(P)<\xi,\qquad v_1(P)>v_1(g),\qquad v_2(P)>v_2(g)-z,\qquad
 \sigma'=\xi-v_3(P).
\]
Then \(\Delta>2\sigma'\). More precisely, choose
\(E_0\supseteq P\cap R\) maximal under \(v_3(E_0)<v_3(g)\)
and \(Q,Z,E\) as above. Put
\[
 A=L+E-P,\qquad e=v_3(E)-v_3(g)>0 .
\]
Then \(v_1(A)<f_1,\ v_2(A)<f_2,\ v_3(A)=f_3+\sigma'+e\).
If \(\mathcal D-g+P\) is high for agent~\(2\), every minimal subset \(C\)
of \(\mathcal D-g+P\) high for both agents~\(1\) and \(2\) satisfies
\[
 v_3(C)>f_3,\qquad \tau_2(C)<v_2(Z),\qquad \tau_3(C)>v_3(A) .
\]
If \(\mathcal D-g+P\) is low for agent~\(2\), we have \(\tau_3(\mathcal D-g+P)>v_3(A)\).
\end{lemma}

\begin{proof}
The choice of \(E_0\) is possible since \(\xi<v_3(g)\).
We have \(v_2(A)<f_2\) by \(v_2(E)<s=v_2(g)-\lambda<v_2(g)-z\),
and the identity for \(v_3(A)\) follows by addition.
The bundles \(\mathcal D-g+P,Z,A\) partition \(M\).

\par\smallskip\noindent\emph{Case 1. Agent~\(2\) values \(\mathcal D-g+P\) above her floor.}
Suppose first \(v_2(\mathcal D-g+P)>f_2\), and choose \(C\) as in the statement.
Every \(2\)-high deletion of \(C\) is low for agent~\(1\) by minimality,
and belongs to \(\mathcal D-g+L+E_0\). By \eqref{w:Qfull}, agent~\(2\)
values each such deletion strictly below \(v_2(Z)\). She values
all other deletions at most at \(f_2<v_2(Z)\), so \(\tau_2(C)<v_2(Z)\).
We claim \(v_3(C)>f_3\). Otherwise \(v_3(C)<f_3\) and \(C\)
satisfies \eqref{w:movehyp} for agents~\(1\) and \(2\) with agent~\(3\) third.
Indeed the total bounds on agents~\(1\) and \(2\) follow from
Lemma~\ref{w:privateprice}, and
\[
 v_3(M-C)\ge v_3(M-(\mathcal D-g)-P)=2f_3+\sigma' .
\]
The bundle \(Z\) is low for agent~\(3\) and high for agent~\(2\), with
\(v_2(Z)>\tau_2(C)\). So \(C\) cannot be terminal by
Lemma~\ref{w:terminalcase}.

Since \(C\) has a trigger, apply Lemma~\ref{w:move} with
enlargement \(\mathcal D-g+P\), using the displayed inequality for its
complement. We obtain two disjoint \(3\)-low bundles outside
\(\mathcal D-g+P\), the first worth more than \(v_1(\mathcal D-g+P)\) to agent~\(1\)
and the second worth more than \(v_2(\mathcal D-g+P)\) to agent~\(2\).
Their only possible good outside \(L+R\) is \(g\). Replace it,
if present, by \(P\). The bundles remain disjoint. The replacement
decreases agent~\(3\)'s value for the modified bundle and increases
agent~\(1\)'s value for it, since \(v_3(P)<\xi<v_3(g)\) and \(v_1(P)>v_1(g)\).

Agent~\(1\) therefore still prefers the first bundle to \(\mathcal D-g\).
If \(\phi>0\), agent~\(2\)'s original value for the second bundle exceeds
\[
 v_2(\mathcal D-g+P)=f_2+\phi-v_2(g)+v_2(P)>f_2+\phi-z.
\]
She loses at most \(z\), so her new value for that bundle exceeds
\(f_2+\phi-2z=q\). If \(\phi\le0\), then \(z=0\) and \(q=f_2\),
and replacing \(g\) can only increase her value for the bundle.
This contradicts \eqref{w:nowide}, proving \(v_3(C)>f_3\).

If \(v_1(A)>f_1\), apply Lemma~\ref{w:capexception} in both directions
at \(C,A\) with agent~\(2\) on \(Z\), using \(\tau_2(C)<v_2(Z)\)
and \(v_2(A)<f_2\). Thus \(v_1(A)<f_1\). Now if
\(\tau_3(C)\le v_3(A)\), the triple \(C,Z,A\) is feasible.
When \(v_3(A)>v_3(C)\), agent~\(3\) witnesses toward \(C\).
When \(v_3(A)<v_3(C)\), agent~\(3\) envies agent~\(1\) despite \(v_2(C)>f_2\),
contradicting the bound for the isolated agent in \eqref{w:envyprices}.
This proves \(\tau_3(C)>v_3(A)\).

\par\smallskip\noindent\emph{Case 2. Agent~\(2\) values \(\mathcal D-g+P\) below her floor.}
Suppose instead \(v_2(\mathcal D-g+P)<f_2\). Then \(\phi<0,\ z=0\)
and \(v_2(P)>v_2(g)\), since \(v_2(\mathcal D-g+P)>f_2+\phi-z\).
If \(v_1(A)>f_1\), the bundles \(A,\mathcal D\) are high for agents~\(1\) and \(3\)
with agent~\(2\) on \(R-E+P\). The latter bundle is high for agent~\(2\)
by \(v_2(P)>v_2(g),\ v_2(E)<s\), low for agent~\(1\) by the total on \(L+R\),
and low for agent~\(3\) since \(v_3(P)<v_3(g)<v_3(E)\).
Both \(A,\mathcal D\) are low for agent~\(2\), so Lemma~\ref{w:capexception}
in both directions is contradictory. Hence \(v_1(A)<f_1\).
Now \(\mathcal D-g+P,Z,A\) is a complete feasible allocation unless
\(\tau_3(\mathcal D-g+P)>v_3(A)\).

In either case \(f_3+\Delta-\sigma'=v_3(\mathcal D-g+P)>v_3(A)=f_3+\sigma'+e\),
as required.
\end{proof}

Recall that \(J\subseteq L\) minimizes \(v_3(J)\) subject to
\(v_2(J)>v_2(g)\). By Proposition~\ref{w:packet}, \(v_3(J)<\xi\)
and \(v_1(J)>v_1(g)\). We can therefore apply Lemma~\ref{w:terminalmixed}
at \(P=J\). Fix the resulting \(E_0,Q,Z,E,A,e\). For the rest of
this case \(A\) means \(L+E-J\), the bundle intended for agent~\(3\).
Write
\[
 k=v_2(J)-v_2(g)>0,\qquad \sigma=\xi-v_3(J)>0,\qquad
 d=v_2(Z)-f_2=s-v_2(E)>0 .
\]
Thus \(\Delta>2\sigma\). We have
\begin{equation}\label{w:Zterminal}
 \begin{aligned}
 v_1(A)&<f_1,& v_2(A)&=f_2-\lambda-d-k,& v_3(A)&=f_3+\sigma+e,\\
 v_1(g)&<v_1(E)<v_1(J), &&& d&>\eta .
 \end{aligned}
\end{equation}
The bounds on \(v_1(E)\) are Lemma~\ref{w:Dstar} and \(v_1(A)<f_1\).
For \(d>\eta\) we need only consider \(q>f_2\).
Then \(\mathcal D-g-h+J\) has value to agent~\(3\) below \(f_3\) by \(v_3(J)<v_3(g)\),
and value to agent~\(2\) \(f_2+\eta+k\). Its value to agent~\(1\) must be
below \(f_1\), since otherwise it contains a \(3\)-low minimal
\(\{1,2\}\)-high subset of \(\mathcal D-g+J\), impossible by
Lemma~\ref{w:terminalmixed}. Thus \eqref{w:Qfull} gives
\(d>\eta+k\).

We seek a bundle \(U\) for agent~\(1\) such that \((U,Z,A)\) is
feasible and has the edge \(3\to1\). We choose \(U\) minimal above
\(v_3(A)\) so that the edge is compatible with EFX. The crucial
additional requirement is that \(U\) remain below \(f_2\).

There is a subset \(U\subseteq \mathcal D-g+J\) minimal above \(v_3(A)\)
for agent~\(3\), with \(v_2(U)<f_2\). To see this, if \(v_2(\mathcal D-g+J)<f_2\),
choose \(U\) in \(\mathcal D-g+J\) using Lemma~\ref{w:terminalmixed}.
Otherwise choose it inside a simultaneous minimal \(\{1,2\}\)-high
set \(C\) from that lemma, using \(\tau_3(C)>v_3(A)\) to
choose \(U\subsetneq C\). Then \(v_1(U)>f_1\) by
\eqref{w:Qfull}, so \(v_2(U)<f_2\) by minimality of \(C\).

Fix \emph{any} such \(U\) minimal with \(v_3(U)>v_3(A)\)
with \(v_2(U)<f_2\). It is high for agent~\(1\) by \eqref{w:Qfull}.
Write
\[
 U=\mathcal D-g-D+I,\qquad D\subseteq \mathcal D-g,\quad I\subseteq J,\quad F=J-I .
\]
By comparing \(v_3(U)\) with \(v_3(A)\) and \(v_3(\mathcal D-g+J)\) we have
\begin{equation}\label{w:terminalDI}
 v_3(I)>\nu+\sigma+e+v_3(D),\qquad
 v_3(D+F)<\Delta-2\sigma-e<w .
\end{equation}
In particular \(I\) is nonempty. In \((U,Z,A)\), agents~\(1,2\)
value their own bundles above their floors and the other bundles
below them. Agent~\(3\) values \(Z\) below her floor and
\(\tau_3(U)\le v_3(A)<v_3(U)\). Thus the allocation is feasible
with the edge \(3\to1\), and the unallocated goods are \(D+F\).
By \eqref{w:envyprices},
\(v_3(M-U)<2\max\{f_3,\tau_3(U)\}\le2v_3(A)\), yielding
\begin{equation}\label{w:terminalF}
 v_3(Z+D+F)<v_3(A),\qquad v_3(F)<\sigma+2e
\end{equation}
since \(M-U=A+Z+D+F\), \(v_3(Z)=f_3-e\), and
\(v_3(A)=f_3+\sigma+e\).

We may add any \(P'\subseteq D+F\) to \(Z\) for which
\(\tau_1(Z+P')\le v_1(U)\). This preserves EFX for agent~\(1\),
weakly improves agent~\(2\)'s receipt, and leaves agent~\(3\)
preferring \(A\) to \(Z+P'\) by \eqref{w:terminalF}.
The edge \(3\to1\) persists, and the isolated agent~\(2\)
therefore satisfies
\begin{equation}\label{w:terminalisolation}
 2v_2(Z+P')<v_2(M-U)=v_2(A)+v_2(Z)+v_2(D)+v_2(F).
\end{equation}
We may take \(P'=D\). Indeed \eqref{w:Domission} gives
\(v_1(D)<v_1(E)+\delta\), so
\[
 v_1(Z+D)=f_1-r+v_1(g)-v_1(E)+v_1(D)<f_1
\]
by \(r>v_1(g)+\delta\). Thus by \eqref{w:Zterminal},
\[
 v_2(F)>v_2(D)+\lambda+k+2d .
\]
In particular \(F\ne\varnothing\) and \(I\subsetneq J\).
Since \(I\subsetneq J\), Lemma~\ref{w:Jproper} gives
\(v_3(I)<\nu+2\sigma\). Comparing with \eqref{w:terminalDI}
gives \(e<\sigma\). Substituting the bounds for \(I\) and \(F\)
into \(\Delta=\sigma+v_3(F)+v_3(I)-\nu\) thus gives
\begin{equation}\label{w:terminaldelta}
 e<\sigma,\qquad
 \Delta=\sigma+v_3(F)+v_3(I)-\nu<4\sigma+2e .
\end{equation}

The decomposition \(J=I+F\) may depend on the choice of \(U\).
To move one good in a way that works for every such choice,
we show that each good left in \(F\) is more valuable to agent~\(1\)
than \emph{all} of \(I\). Hence her cheapest good in \(J\) must
belong to \(I\) for every \(U\).

\begin{lemma}[The cheapest good must be retained]\label{w:everyF}
For every choice of \(U\) as above and every \(t\in F\),
\[
 v_1(t)>v_1(I)+r-v_1(g) .
\]
\end{lemma}

\begin{proof}
Otherwise \(v_1(Z+t)\le f_1-v_1(E)+v_1(I)<v_1(U)\),
where the strict inequality uses \eqref{w:Domission}.
We may therefore apply \eqref{w:terminalisolation} with \(P'=\{t\}\)
as well as with \(P'=D\). Subtracting \(v_2(t)\) from the resulting
lower bounds for \(v_2(F)\), and using
\(v_2(Z)-v_2(A)=\lambda+k+2d\), gives
\[
 \begin{aligned}
 v_2(F-t)&>\lambda+k+2d+v_2(t)-v_2(D),\\
 v_2(F-t)&>\lambda+k+2d+v_2(D)-v_2(t).
 \end{aligned}
\]
Thus \(v_2(F-t)>\lambda+k+2d+\lvert v_2(t)-v_2(D)\rvert\).
The proper subset \(F-t\) of \(J\) has value to agent~\(2\) less than \(v_2(g)\)
and agent~\(3\) less than \(\xi\). Since \(v_2(F-t)>\lambda\),
\eqref{w:affordC} gives \(\tau_1(R+F-t)>v_1(\mathcal D-g)\), so
\(v_1(F-t)>r+\delta\).

Put \(Y=L-J+t+g\), \(X=R+D+F-t\). Then \(U,Y,X\)
partition \(M\) and
\[
 \begin{aligned}
 v_1(Y)&<f_1,& v_3(Y)&=f_3+\sigma+v_3(t)>f_3,\\
 v_2(X)&>f_2+k+2d+v_2(t),&
 v_2(Y)&=f_2-k+v_2(t)>f_2 .
 \end{aligned}
\]
Here \(v_1(J-t)\ge v_1(F-t)>v_1(g)\), the bound on \(v_2(X)\)
uses the estimate for \(v_2(F-t)\), and \(v_2(J-t)<v_2(g)\) gives
\(v_2(Y)>f_2\).

Of \(U,Y\), trim the one agent~\(3\) values more to an
inclusion-minimal subset she still prefers to the other bundle.
more than the other bundle. Add the goods removed to \(X\), and
retain the names \(U,Y,X\) for the new bundles. This makes
\(U\) and \(Y\) balanced for agent~\(3\).
If \(U\) is trimmed, it
remains high for agent~\(1\) by \eqref{w:Qfull}. If \(Y\) is trimmed,
it remains high for agent~\(2\), since the result has the form
\(L-J'+g\) at value to agent~\(3\) above \(v_3(U)>f_3+\sigma\).
Thus \(v_3(J')<v_3(J)\), giving \(v_2(J')<v_2(g)\).
We now have \(v_1(Y)<f_1,\ v_2(U)<f_2,\ v_2(X)>v_2(Y)>f_2\),
and \(U,Y\) cover one another on deletion for agent~\(3\).

If \(v_1(U)\ge\tau_1(X)\), apply Lemma~\ref{w:capexception} at \(Y\)
shared by agents~\(2\) and \(3\) with agent~\(1\) on \(U\) and comparison bundle \(X\),
contradicting \(v_2(X)>v_2(Y)\). Otherwise use Lemma~\ref{w:shift}
at \(Y\) shared by agents~\(3\) and \(2\) in that order with auxiliary set
\(U\). Here \(v_3(U)>f_3\) covers the deletions of \(Y\),
\(v_2(U)<f_2\), \(v_1(U)>f_1>v_1(Y)\), and \(v_1(X)>v_1(U)\).
This also gives a contradiction.
\end{proof}

Suppose we move the cheapest good \(t\) of \(J\) for agent~\(1\)
from \(\mathcal D-g+J\) to \(Z\). If agent~\(3\) does not envy the new
second bundle, we can find a choice of \(U\) omitting \(t\),
contrary to Lemma~\ref{w:everyF}. Thus the transfer must create
envy. The proof below returns just enough of \(R\) from the second
bundle to the first to make this envy compatible with EFX.

\begin{proposition}[Terminality is impossible]\label{w:notterminal}
The bundle \(R+g\) has a trigger for agents~\(2\) and \(3\) with agent~\(1\) third.
Consequently \(q=f_2\), so there is no \(2\)-state.
\end{proposition}

\begin{proof}
We finish the contradiction under the assumption of terminality.
Let \(t\) be the good in \(J\) that agent~\(1\) values least. It belongs to \(I\)
for every choice of \(U\) above, since \(I\) is nonempty and
Lemma~\ref{w:everyF} excludes \(t\in F\). We already know
\(\lvert J\rvert\ge2\), since \(I,F\) are both nonempty.

\par\smallskip\noindent\emph{The transfer of \(t\) must create envy.}
We claim
\[
 v_2(\mathcal D-g+J-t)<f_2,\qquad v_3(t)>\sigma+2e .
\]
If \(v_2(\mathcal D-g+J-t)>f_2\), choose the minimal \(\{1,2\}\)-high \(C\)
for \(P=J\) in Lemma~\ref{w:terminalmixed} inside \(\mathcal D-g+J-t\),
which is high for agents~\(1\) and \(2\). We can then choose \(U\) inside
\(C\) as above, omitting \(t\), a contradiction. For the
second bound suppose \(v_3(t)\le\sigma+2e\).
In the complete allocation \((\mathcal D-g+J-t,Z+t,A)\),
agent~\(3\) values \(Z+t\) at most \(f_3+\sigma+e=v_3(A)\).
Agent~\(1\) prefers \(\mathcal D-g+J-t\) to \(Z+t\) since
\(v_1(\mathcal D-g)>f_1>v_1(Z)\) and \(v_1(J-t)\ge v_1(t)\).
She also prefers it to \(A\). Agent~\(2\) values both other
bundles below \(f_2\).
The only possible failure is \(\tau_3(\mathcal D-g+J-t)>v_3(A)\).
Taking a minimal subset of \(\mathcal D-g+J-t\) above \(v_3(A)\) again
gives a choice of \(U\) omitting \(t\), proving the claim.

\par\smallskip\noindent\emph{Adjusting the transfer.}
Fix a choice of \(U\) with its \(D,I,F\). We have \(v_1(F)>r\).
Indeed if \(\tau_1(Z+F)\le v_1(U)\), applying
\eqref{w:terminalisolation} at \(P'=F,D\) and adding would
give \(v_2(Z)<v_2(A)\). Thus \(v_1(Z+F)>f_1\), or
\(v_1(F)>r-v_1(g)+v_1(E)>r\).

Take \(D'\subseteq R-E\) maximal under
\[
 v_3(D')<v_3(t)-\sigma-2e .
\]
Put \(P=J-t+D'\), \(\sigma'=\xi-v_3(P)\).
Then \(v_1(P)\ge v_1(F)>v_1(g)\) since \(t\in I\), and
\(\sigma'>2\sigma+2e\). By \eqref{w:terminaldelta},
\(2\sigma'>\Delta\), so Lemma~\ref{w:terminalmixed} forces
\(v_2(P)\le v_2(g)-z\).

Thus agent~\(1\) still prefers \(P\) to \(g\), but agent~\(2\)
values \(P\) at least \(z\) less than \(g\). This second application
of Lemma~\ref{w:terminalmixed} is why its statement allows goods
from \(R\) as well as goods from \(L\).

Now consider the complete triple
\[
 \mathcal D-g+P,\qquad Z+t-D',\qquad A .
\]
We have \(v_2(t)-v_2(D')\ge k+z\), so
\[
 v_2(\mathcal D-g+P)\le f_2+\phi-z<f_2+d+k+z\le v_2(Z+t-D')
\]
by \(d>\eta\) and \(\phi-2z\le\eta\). The second bundle covers
\(A\) for agent~\(2\). Agent~\(1\) envies neither of the other agents, since
\(v_1(J-t)\ge v_1(t)\). Agent~\(3\) envies the second bundle,
which has value \(f_3-e+v_3(t)-v_3(D')>v_3(A)\), but covers its
deletions. Indeed deleting \(t\) or \(g\) leaves at most \(f_3\),
using \(v_3(t)<v_3(g)<v_3(E)\). For a good \(j\in R-E-D'\),
maximality of \(D'\) gives \(v_3(D'+j)\ge v_3(t)-\sigma-2e\),
so this deletion leaves at most \(v_3(A)\).
We conclude \(\tau_3(\mathcal D-g+P)>v_3(A)\).

\par\smallskip\noindent\emph{Obtaining two envy edges.}
Choose \(U'\subseteq \mathcal D-g+P\) minimal with \(v_3(U')>v_3(A)\).
The bundle \(U'\) is high for agent~\(1\) by \eqref{w:Qfull} using an
\(E_0'\supseteq D'\) maximal under \(v_3(E_0')<v_3(g)\).
It retains at least one good of \(J-t\). Indeed \(v_3(t)<\nu+2\sigma\)
by Lemma~\ref{w:Jproper}, so \(v_3(D')<\nu+\sigma-2e\)
and \(v_3(\mathcal D-g+D')<v_3(A)\). Since \(v_3(P)<\xi<v_3(g)\) and
\(v_3(U')>f_3\), we have \(v_3(\mathcal D-g-U')<w\). By
\eqref{w:Domission}, \(v_1(\mathcal D-g-U')<v_1(E)+\delta\).
By the choice of \(t\),
\[
 v_1(U')>f_1+v_1(t)-v_1(E)>v_1(Z+t-D')
\]
using \(r>v_1(g)\). We can now replace \(\mathcal D-g+P\) by \(U'\) and leave the
remaining goods unassigned. Agent~\(1\) exceeds her floor and
prefers \(U'\) to both other bundles, and agent~\(2\)'s comparisons
only improve. Agent~\(3\) satisfies EFX toward \(U'\) by minimality,
and toward \(Z+t-D'\) by maximality of \(D'\). Nevertheless she
envies \emph{both} holders. This contradicts Lemma~\ref{w:envy}.
Therefore \(R+g\) has a trigger.
The claim \(q=f_2\) follows from Lemma~\ref{w:secondterminal}.
\end{proof}

\subsubsection{Ruling out a trigger for \(R+g\) by exchanging goods from \(L\) and \(R\)}
\label{w:privateactive}

Proposition~\ref{w:notterminal} leaves \(R+g\) with a trigger
for agents~\(2\) and \(3\), with agent~\(1\) in the third role.
We therefore know \(q=f_2\) and that agent~\(2\) has no state.
The sign of \(\phi=v_2(\mathcal D)-f_2\) is still undetermined.
We discard the choices of bundles made under the terminality
assumption in Section~\ref{w:privateendcase}.

The trigger gives a partition of \(\mathcal D-g+L\) that restricts the
proper subsets of \(J\). We distinguish two cases. If \(J\)
is a singleton, any subset of \(\mathcal D-g+J\) worth more than \(f_3\)
to agent~\(3\) must contain that good since \(v_3(\mathcal D-g)<f_3\).
Proposition~\ref{w:nosingleJ} uses this fact to rule out the
singleton case. For larger \(J\), removing one good will allow
us to compare \(J\) with every admissible omission \(E\).
These comparisons lead to the contradiction in
Proposition~\ref{w:privateexcluded}.

Continue to take \(J\subseteq L\) minimizing \(v_3(J)\) subject
to \(v_2(J)>v_2(g)\). By Proposition~\ref{w:packet},
\(v_1(J)>v_1(g)\) and \(v_3(J)<\xi\). We will use the following differences.
\begin{equation}\label{w:activeparameters}
 \sigma=\xi-v_3(J)>0,\qquad k=v_2(J)-v_2(g)>0,\qquad
 \Delta=w-\mu .
\end{equation}
For each admissible \(E\subseteq R\), as in \eqref{w:Econditions},
we use
\begin{equation}\label{w:activeE}
 \begin{aligned}
 Z&=R-E+g,& e&=v_3(E)-v_3(g)>0,& d&=s-v_2(E)>0,\\
 v_1(Z)&<f_1,& v_3(Z)&=f_3-e,& v_2(Z)&=f_2+d .
 \end{aligned}
\end{equation}

Although \(R+g\) has a trigger, certain other bundles must be
terminal. In particular, a trigger at a bundle inside \(\mathcal D-g+J\)
that is high only for agents~\(1\) and \(2\) would give two outside
bundles with which we could violate \eqref{w:nowide}. We will use
this fact when trimming subsets of \(\mathcal D-g+J\).

\begin{lemma}[Terminal bundles inside \(\mathcal D-g+J\)]\label{w:activelocal}
If \(P\subseteq \mathcal D-g+J\) is high for agents~\(1\) and \(2\) and low for agent~\(3\),
then \(P\) is terminal for agents~\(1\) and \(2\) with agent~\(3\) third.
In particular
\begin{equation}\label{w:activeB}
 W\subseteq M-P,\quad v_2(W)>f_2,\quad v_3(W)<f_3
 \quad\Longrightarrow\quad \tau_2(P)>v_2(W) .
\end{equation}
\end{lemma}

\begin{proof}
The values of \(M-P\) to agents~\(1\) and \(2\) are strictly below \(2f_1,2f_2\),
respectively, since \(v_1(M)<3f_1\) and \(v_2(M)<3f_2\).
Moreover \(v_3(M-P)\ge v_3(M-(\mathcal D-g)-J)=2f_3+\sigma\).
If \(P\) had a trigger, Lemma~\ref{w:move} enlarged to
\(\mathcal D-g+J\) would give two disjoint \(3\)-low bundles outside
\(\mathcal D-g+J\), one preferred to it by agent~\(1\) and the other
by agent~\(2\). Replacing \(g\) by \(J\) in either bundle containing it
strictly raises its value to agents~\(1\) and \(2\) and lowers
its value to agent~\(3\).
The resulting bundles in \(L+R\) violate \eqref{w:nowide},
since \(v_1(\mathcal D-g+J)>v_1(\mathcal D-g)\) and \(v_2(\mathcal D-g+J)>f_2=q\).
Now \eqref{w:activeB} follows by Lemma~\ref{w:terminalcase}.
\end{proof}

We now use the trigger at \(R+g\) to partition \(\mathcal D-g+L\) into
two bundles with complementary roles. Agent~\(2\) prefers
\(W\) even to \(R+g\). Consequently the other bundle \(P_0\) must
remain valuable to agent~\(3\) even after a deletion.

Choose \(W\subseteq \mathcal D-g+L\)
with \(v_1(W)<f_1,\ v_2(W)>f_2+s\), by Lemma~\ref{w:move}
at \(R+g\) itself. Enlarge \(W\) maximally under \(v_1(W)<f_1\)
in this same set. Put \(P_0=\mathcal D-g+L-W\). Then
\begin{equation}\label{w:Pzero}
 \begin{gathered}
 \tau_1(P_0)\le v_1(\mathcal D-g)<v_1(P_0),\qquad
 v_2(P_0)<f_2+\phi-v_2(g)-s<f_2,\\
 \tau_3(P_0)>f_3+v_3(g),\qquad v_3(W)<f_3-\mu-\nu-v_3(g) .
 \end{gathered}
\end{equation}
The first line follows from the totals and maximality.
For the second, apply Lemma~\ref{w:capexception} at \(R+g\) shared
by agents~\(2\) and \(3\) with agent~\(1\) on \(P_0\) and comparison bundle \(W\).
Since \(v_2(W)>v_2(R+g)\), \(v_1(W)<f_1\) and \(v_2(P_0)<f_2\),
we must have \(\tau_3(P_0)>v_3(R+g)\).
The other inequality follows by summing over \(\mathcal D-g+L\).

We next use \(P_0,W\) to bound the value of each proper subset
of \(J\) to agent~\(2\). A subset worth more than her shortfall
\(\lambda\) on \(R\) must be worth more than \(v_3(g)/2\) to agent~\(3\).
When \(J\) has at least two goods, agent~\(2\) values each
individual good of \(J\) below \(\lambda\).

\begin{lemma}[Proper subsets worth more than the second shortfall]\label{w:activeproper}
For \(I\subsetneq J\) we have
\begin{equation}\label{w:activeI}
 \begin{aligned}
 v_2(I)&<v_2(g),\qquad v_3(I)<\nu+2\sigma,\\
 v_2(I)&>\lambda\quad\Longrightarrow\quad
                  2v_3(I)>v_3(g),\qquad v_1(I)>r+\delta .
 \end{aligned}
\end{equation}
Also every \(t\in J\) with \(v_2(t)<v_2(g)\) satisfies \(v_2(t)<\lambda\).
\end{lemma}

\begin{proof}
The first line is Lemma~\ref{w:Jproper}. When \(v_2(I)>\lambda\),
\eqref{w:affordC} implies \(\tau_1(R+I)>v_1(\mathcal D-g)\), hence
\(v_1(I)>r+\delta\). The bundle \(R+I\) is high for agents~\(1\) and \(2\).
Suppose \(2v_3(I)\le v_3(g)\). Give agent~\(3\) the set \(P_0-I\),
where a difference removes only the items actually present.
In \eqref{w:Pzero} we have
\[
 v_3(P_0-I)>f_3+v_3(g)-v_3(I)\ge v_3(R+I),\qquad v_3((W-I)+g)<f_3.
\]
Thus agent~\(3\) prefers \(P_0-I\) to both \(R+I\) and \((W-I)+g\).
It is light at \(R+I\), since
\(\tau_1(P_0-I)\le v_1(\mathcal D-g)<v_1(R+I)\) and \(v_2(P_0-I)<f_2\).
Lemma~\ref{w:capexception} at \(R+I\), applied to \((W-I)+g\),
contradicts
\[
 v_2((W-I)+g)\ge v_2(W)-v_2(I)+v_2(g)>f_2+s>v_2(R+I) .
\]
This proves the second line.

If \(\lambda<v_2(t)<v_2(g)\) for \(t\in J\), then \(\{t\}\)
is proper in \(J\), so \(v_1(t)>r+\delta>v_1(g)\).
For \(t\in W\), use the same comparison with agent~\(3\) on \(P_0\),
since \(v_3(t)<v_3(g)\). For \(t\in P_0\), give agent~\(3\) the bundle
\(P_0-t+g\) and apply Lemma~\ref{w:capexception} to \(W\) at \(R+t\).
This bundle held by agent~\(3\) has value to agent~\(2\) less than \(f_2\) by
\(v_2(t)>\lambda>\phi\) and \eqref{w:Pzero}. It has
deletion value for agent~\(1\) at most \(v_1(\mathcal D-g)\) since replacing \(t\)
by \(g\) reduces its value to agent~\(1\) and cannot increase its
largest deletion value. Its value to agent~\(3\) increases.
Again \(v_2(W)>f_2+s>v_2(R+t)\) contradicts Lemma~\ref{w:capexception}.
Equality \(v_2(t)=\lambda\) would identify \(R+t\) and \(L\).
\end{proof}

\subsubsection*{Exchanging a single good of \(J\) for goods from \(R\)}

Suppose first that \(J\) consists of one good. We will exchange it
for a suitable part of \(R\). We need three preparations. First
we show that \(J\) carries substantial value for agent~\(1\).
Then we exclude an envy edge toward agent~\(1\) when she holds a
subset of \(\mathcal D-g+J\) valuable to agent~\(3\). Finally, we use this
exclusion to obtain triggers for the bundles we will encounter
during the exchange.

\begin{lemma}[Agent~\(1\) values the singleton highly]\label{w:JsingleD}
If \(J\) is a singleton, then for every \(D\subseteq \mathcal D-g\)
with \(v_3(D)<w\),
\begin{equation}\label{w:singleD}
 v_1(J)>r+2v_1(D)-\delta .
\end{equation}
\end{lemma}

\begin{proof}
Extend \(D\) to \(D^*\) maximal under \(v_3(D^*)<w\) in \(\mathcal D-g\).
Use \(U\) from the proof of Lemma~\ref{w:simultaneous} for
this \(D^*\). Thus \(U\subseteq \mathcal D-g+R\) is low for agents~\(2\) and \(3\) and
\(v_1(U)=v_1(\mathcal D-g)+v^*\) with \(v^*>v_1(D^*)-\delta>v_1(g)\).
Put \(V=\mathcal D-g+R-U\). Then \(v_3(V)<f_3\) by Lemma~\ref{w:compareH},
and \(v_3(V+g)>f_3\) since \(v_3(\mathcal D+R)>2f_3,\ v_3(U)<f_3\).
Thus \(v_2(V+g)>f_2\) by Lemma~\ref{w:privateprice}(a)
using the disjoint bundle \(U\), giving \(v_2(V+J)>f_2\).

Suppose \(v_1(V+J)\le v_1(U)\). The complete triple
\(U,V+J,L-J+g\) can fail only because
\(\tau_3(V+J)>v_3(L-J+g)=f_3+\sigma\), as \(v_1(L-J+g)<f_1,\ v_2(L-J+g)<f_2\).
Take \(A\subseteq V+J\) minimal with \(v_3(A)>v_3(L-J+g)\).
It retains the singleton \(J\), so \(A=V-D'+J\)
for some \(D'\subseteq V\).
Now \(v_3(V-D'+g)>f_3\) by \(v_3(g)>v_3(J)\), so
\(v_2(V-D'+g)>f_2\) by the same comparison using \(U\).
It follows that \(v_2(A)>f_2\) and \(v_2(U+D')<f_2\), the latter
by the total for agent~\(2\) on \(\mathcal D+R\).
Thus \(U,A,L-J+g\) is feasible with agent~\(3\) envying agent~\(2\).
By \eqref{w:envyprices},
\[
 v_3(M-A)<2v_3(L-J+g),\qquad v_3(U+D')<v_3(L-J+g) .
\]
But now \(U+D',A,L-J+g\) is complete and feasible. Consequently
\(v_1(V+J)>v_1(U)\), so
\[
 v_1(J)>v_1(U)-v_1(V)=r+\delta+2v^*>r+2v_1(D)-\delta .
\]
\end{proof}

The preceding bound tells us that agent~\(1\) values \(J\)
more than any part that can be removed from \(\mathcal D-g\) while keeping
\(\mathcal D-g+J\) high for agent~\(3\). Hence the same removal leaves the
bundle high for agent~\(1\). We use this to control the direction
of possible envy.

\begin{lemma}[Excluding envy toward agent~\(1\)]\label{w:Jsingleenvy}
When \(J\) is a singleton, every \(3\)-high
\(A\subseteq \mathcal D-g+J\) is high for agent~\(1\). No feasible allocation
has agent~\(3\) envying agent~\(1\) at such an \(A\). Also \(v_2(\mathcal D-g+J)>f_2\).
\end{lemma}

\begin{proof}
Such an \(A\) retains \(J\), so \(A=\mathcal D-g-D+J\) with
\(v_3(D)<v_3(J)-\nu<w\). By \eqref{w:singleD},
\(v_1(A)=v_1(\mathcal D-g)+v_1(J)-v_1(D)>f_1\).

Fix an admissible \(E\subseteq R\), let \(Z\) be as in
\eqref{w:activeE} and put \(U=L-J+E\).
Then \(v_3(U)=f_3+\sigma+e,\ v_2(U)<f_2\).
Moreover \(v_1(Z+D)<f_1\) by \eqref{w:Domission} and
\(r>v_1(g)+\delta\).
To have agent~\(3\) envy agent~\(1\) at \(A\), the bound for the isolated agent in
requires \(v_2(A)<f_2\). If \(v_1(U)>f_1\), such a \(2\)-low \(A\)
is impossible by Lemma~\ref{w:capexception} at \(U,A\) in both directions
with agent~\(2\) on \(Z\).

For \(v_1(U)<f_1\) we show that every such \(2\)-low \(A\) has
\begin{equation}\label{w:singleU}
 v_3(A)<v_3(U),\qquad v_3(M-A)>2v_3(U).
\end{equation}
If \(v_3(A)>v_3(U)\), trim \(A\) minimally above \(v_3(U)\)
and redefine \(D=\mathcal D-g+J-A\). The bundle retains \(J\) and is
still \(1\)-high, \(2\)-low, with \(v_1(Z+D)<f_1\) as before.
The feasible triple \(A,Z,U\) gives agent~\(3\) envying agent~\(1\),
hence \(v_3(M-A)<2v_3(U)\) by \eqref{w:envyprices}.
This implies \(v_3(Z+D)<v_3(U)\), giving a complete feasible
\(A,Z+D,U\). If instead \(v_3(A)<v_3(U)\) and
\(v_3(M-A)\le2v_3(U)\), the same complete triple works without
trimming. Thus \eqref{w:singleU} holds. To see explicitly why
it excludes an edge \(3\to1\) at \(A\), suppose some feasible
allocation had that edge. Then \eqref{w:envyprices} would give
\[
 v_3(M-A)<2\max\{f_3,\tau_3(A)\}\le 2v_3(A)<2v_3(U),
\]
contrary to \eqref{w:singleU}.

Finally suppose \(v_2(\mathcal D-g+J)<f_2\), so \(\phi<0\).
We must have \(v_1(U)<f_1\), since otherwise \(\mathcal D,U\) are high
for agents~\(1\) and \(3\) and low for agent~\(2\), whereas \(R-E+J\) is high
for agent~\(2\) and low for agents~\(1\) and \(3\). This would contradict
Lemma~\ref{w:capexception} in both directions. Therefore
\(v_3(\mathcal D-g+J)<v_3(U)\) by \eqref{w:singleU} if \(v_3(\mathcal D-g+J)>f_3\)
and directly otherwise. Hence \(\mathcal D-g+J,Z,U\) is complete
feasible, a contradiction.
\end{proof}

For the final exchange in the singleton case we may need two
disjoint bundles outside \(Y\), one preferred to \(Y\) by
agent~\(2\) and one by agent~\(3\). The key is to work first
with a smaller subset \(Q\) of \(Y\) and a suitable subset \(P\)
of \(\mathcal D-g+J\). If \(Q\) were terminal, we would obtain both
\(\tau_2(Q)>\tau_2(P)\) and \(\tau_2(P)>\tau_2(Q)\).

\begin{lemma}[Two bundles outside the proposed exchange]\label{w:Jsingletrigger}
Assume \(J\) is a singleton. Let \(Y\subseteq L-J+R+g\)
be low for agent~\(1\) and high for agents~\(2\) and \(3\). If \(M-Y\) contains
two disjoint \(1\)-high bundles, one low for agents~\(2\) and \(3\), then it
contains disjoint \(1\)-low bundles \(V_2,V_3\) with
\[
 v_2(V_2)>v_2(Y),\qquad v_3(V_3)>v_3(Y).
\]
\end{lemma}

\begin{proof}
By Lemma~\ref{w:Jsingleenvy}, \(\mathcal D-g+J\) contains a bundle \(P\)
minimal subject to exceeding the floors of both agents~\(1\) and \(2\). We first prove
\begin{equation}\label{w:Psingle}
 W'\subseteq M-P,\quad v_1(W')<f_1,\quad v_2(W')>f_2,\quad v_3(W')<f_3
 \quad\Longrightarrow\quad \tau_2(P)>v_2(W') .
\end{equation}
If \(v_3(P)<f_3\), this is \eqref{w:activeB}. Otherwise put
\(X=M-P-W'\). We have \(v_3(X)>f_3\) since
\(v_3(M-P)\ge2f_3+\sigma\), and \(v_2(X)<f_2\) by \(v_2(M)<3f_2\).
Suppose \(v_2(W')>\tau_2(P)\). We must have \(v_1(X)<f_1\),
since otherwise Lemma~\ref{w:capexception} in both directions at \(P,X\)
with agent~\(2\) on \(W'\) gives a contradiction. Now \(P,W',X\)
is a complete feasible allocation unless \(\tau_3(P)>v_3(X)\).
Take \(A\subsetneq P\) minimal with \(v_3(A)>v_3(X)\).
It is high for agent~\(1\) by Lemma~\ref{w:Jsingleenvy}, with
\(v_2(A)<v_2(W')\). Hence \(A,W',X\) is feasible with agent~\(3\)
envying agent~\(1\), which that same lemma excludes. This proves
\eqref{w:Psingle}.

Choose \(Q\subseteq Y\) minimal high for agents~\(2\) and \(3\).
It satisfies \eqref{w:movehyp} in the order \(2,3,1\).
Indeed \(v_1(M-Q)\ge v_1(M-Y)>2f_1\). The two \(1\)-high
bundles outside \(Y\), one low for agents~\(2\) and \(3\), give an exterior
split at \(Q\) with one light side by adding all remaining
goods outside \(Q\) to the other side, so we can use
Lemma~\ref{w:balance} for the other total bounds.
An optimal \(v_2\)-deletion of \(P\) has value to agent~\(2\) more than
\(f_2\), by \eqref{w:Psingle} with \(W'=Z\) from any
admissible omission. This deletion is \(1\)-low by minimality
of \(P\), and lies outside \(Q\). If \(Q\) were terminal,
Lemma~\ref{w:terminalcase} would give \(\tau_2(Q)>\tau_2(P)\).
Then an optimal \(v_2\)-deletion of \(Q\) would be high for agent~\(2\),
low for agent~\(3\) by minimality, and low for agent~\(1\) since \(Q\subseteq Y\).
Such a deletion is disjoint from \(P\), contradicting
\eqref{w:Psingle}. Thus \(Q\) has a trigger. Use
Lemma~\ref{w:move} from \(Q\) to \(Y\) to conclude.
\end{proof}

We can now choose the part \(F\) of \(R\) to exchange for \(J\).
We make \(R-F+J\) just exceed \(v_1(\mathcal D-g)\) for agent~\(1\), so she can
keep \(\mathcal D-g\) without strongly envying this bundle. The difficult
point is to determine which of the two new bundles should go to
agent~\(2\).

\begin{proposition}[Excluding the singleton case]\label{w:nosingleJ}
The minimizing \(J\) has at least two goods.
\end{proposition}

\begin{proof}
Suppose \(J\) is a singleton. We have
\(\Theta=v_1(J)-r-\delta>0\) by \eqref{w:singleD} at \(D^*\)
from Lemma~\ref{w:Dstar}, since \(v_1(D^*)>v_1(g)+\delta\).
Choose \(F\subseteq R\) maximal under \(v_1(F)<\Theta\).
Set
\[
 X=R-F+J,\qquad Y=L-J+F+g .
\]
We have \(v_1(X)>v_1(\mathcal D-g),\ \tau_1(X)\le v_1(\mathcal D-g)\) by maximality,
since deleting the singleton \(J\) leaves a \(1\)-low bundle.
Also \(v_1(Y)<f_1\) by \(v_1(F)<v_1(J)-r-\delta\), and
\(v_3(Y)=f_3+\sigma+v_3(F)>f_3\).

\par\smallskip\noindent\emph{Agent~\(2\) cannot meet her floor with \(Y\).}
Suppose \(v_2(Y)>f_2\), equivalently \(v_2(F)>k\).
The exterior of \(Y\) splits as \(\mathcal D-g,X\), so
Lemma~\ref{w:Jsingletrigger} gives the two bundles \(V_2,V_3\)
in its conclusion. If \(v_3(F)>v_3(g)\), replace the singleton \(J\)
by \(F+g\) in whichever of the two bundles contains \(J\),
if either does. This decreases the value to agent~\(1\) since \(v_1(F)+v_1(g)<v_1(J)\),
and increases the values to agents~\(2,3\) by \(v_2(F)>k\) and \(v_3(F)>v_3(g)>v_3(J)\).
The resulting bundles are disjoint in \(\mathcal D+R\), one \(2\)-high
and the other above \(f_3+v_3(g)\) for agent~\(3\). By the totals
\(v_3(\mathcal D+R)=2f_3+w<2f_3+v_3(g),\ v_2(\mathcal D+R)<2f_2\), the first is \(3\)-low
and the second \(2\)-low. Both are \(1\)-low. Use
Lemma~\ref{w:capexception} at \(L\) with agent~\(3\) on the second bundle
and the first as the comparison bundle. This is impossible since the first is \(2\)-high and the second is strictly above \(f_3\), hence different from \(R\).

It remains to consider \(v_3(F)<v_3(g)\), since \(F\) and \(\{g\}\)
have different values. Then \(v_2(F)<s\) by Lemma~\ref{w:privateT}.
Thus \(f_2<v_2(X)=f_2+s+k-v_2(F)<f_2+s\), and \(v_3(X)<f_3+v_3(g)\).
Recall \(W,P_0\) from \eqref{w:Pzero}.
If \(J\subseteq W\), apply Lemma~\ref{w:capexception} at \(X\)
shared by agents~\(1\) and \(2\), with agent~\(3\) on \(P_0\) and comparison bundle
\(W-J+g+F\). The latter bundle has value to agent~\(2\) more than
\(f_2+s\) since \(v_2(F)>k\), and has value to agent~\(3\) less than
\(f_3+v_3(g)\) by \eqref{w:Pzero} and \(v_3(F)<v_3(g)\).
This contradicts \(v_2(X)<f_2+s\). If \(J\subseteq P_0\),
give agent~\(3\) the bundle \(P_0-J+g\) and use \(W+F\) as the comparison bundle.
The new bundle held by agent~\(3\) has increased value to agent~\(3\) and has no
larger deletion values for agents~\(1\) and \(2\) by \(v_1(J)>v_1(g),\ v_2(J)>v_2(g)\).
The same contradiction results. These cases exhaust the
singleton \(J\), proving \(v_2(Y)<f_2\).

\par\smallskip\noindent\emph{Assigning a subset of \(X\) to agent~\(2\).}
Thus \(v_2(F)<k\), so \(v_2(X)>f_2+s\).
In \((\mathcal D-g,X,Y)\), agent~\(1\) satisfies EFX toward \(X\) by
\(\tau_1(X)\le v_1(\mathcal D-g)\), and \(v_1(Y)<f_1\). Agent~\(2\) values both
other bundles below floor, and agent~\(3\) values \(\mathcal D-g\) below
floor. Consequently \(\tau_3(X)>v_3(Y)\). Deleting \(J\) cannot
give this excess, since the remaining bundle lies in \(R\).
Writing \(v_3(X)=f_3-v_3(F)+v_3(J)\) and
\(v_3(Y)=f_3+\sigma+v_3(F)\), we see that there is a nonempty
\(D\subseteq R-F\) with
\[
 v_3(D)<v_3(J)-\sigma-2v_3(F).
\]
Choose such a \(D\) maximal. Set \(X'=X-D\). Then
\(v_3(X')>v_3(Y)\) and \(\tau_3(X')\le v_3(Y)\).
Since \(v_3(D+F)<v_3(g)\), we have \(v_2(D+F)<s\) by
Lemma~\ref{w:privateT}, giving \(v_2(X')>f_2\).
Also \(v_1(X')\le\tau_1(X)\le v_1(\mathcal D-g)\), and in fact \(v_1(X')<f_1\).
Otherwise apply Lemma~\ref{w:capexception} at \(X'\) shared by agents~\(1\) and \(2\),
with agent~\(3\) on \(Y\) and \(\mathcal D-g\) as the comparison bundle, contradicting
\(v_1(\mathcal D-g)\ge v_1(X')\).

\par\smallskip\noindent\emph{Returning \(D\) to agent~\(1\).}
Now \(\mathcal D-g+D,X',Y\) is a complete feasible allocation unless
\(\tau_3(\mathcal D-g+D)>v_3(Y)\), since \(v_2(\mathcal D-g+D)<f_2\) by
\(v_2(D)<s,\ \phi<\lambda\). Take \(A\subseteq \mathcal D-g+D\)
minimal with \(v_3(A)>v_3(Y)\). By Lemma~\ref{w:privateT}
choose an admissible \(E'\subseteq R\) containing \(D\).
The bundle \(R-E'+g\) is \(2\)-high, \(3\)-low, and disjoint
from \(A\), so \(v_1(A)>f_1\) by Lemma~\ref{w:privateprice}(a).
Thus \(A,X',Y\) is feasible with agent~\(3\) envying both other agents,
contradicting Lemma~\ref{w:envy}. This rules out the singleton
case.
\end{proof}

\subsubsection*{Removing agent 1's cheapest good from \(J\)}

Now \(\lvert J\rvert\ge2\). The argument changes because a
subset of \(\mathcal D-g+J\) above \(f_3\) for agent~\(3\) can omit some
goods of \(J\). We will remove a cheapest good \(t\) for
agent~\(1\) and work with \(\mathcal D-g+(J-t)\). The next lemma allows us
to trim this bundle according to either agent~\(2\)'s or
agent~\(3\)'s valuation while keeping agent~\(1\) above her floor.

\begin{lemma}[Retaining the first floor under trimming]\label{w:properactiveparts}
For \(I\subsetneq J\) and \(P\subseteq \mathcal D-g+I\), either of the
conditions \(v_2(P)>f_2\) and \(v_3(P)>f_3+\sigma\) implies \(v_1(P)>f_1\).
\end{lemma}

\begin{proof}
Write \(P=\mathcal D-g-D+F\) with \(D\subseteq \mathcal D-g,\ F\subseteq I\).
If \(v_2(P)>f_2\), then \(v_2(D)<\phi\) and \(v_2(F)>v_2(g)-\phi\),
since \(v_2(F)<v_2(g)\) by \eqref{w:activeI}. In this case \(v_1(D)<r\).
For nonempty \(D\), the bundle \(\mathcal D-D\) is high for agent~\(2\) and must
be high for agent~\(3\) by Lemma~\ref{w:proper}, since there is no
\(2\)-state. Thus \(v_3(D)<w\), and Lemma~\ref{w:smallomission}
applies. For empty \(D\) the bound is immediate.
For any \(D^*\) as in Lemma~\ref{w:Dstar}, we have
\(v_2(D^*)>\phi\). Hence Lemma~\ref{w:simultaneous} gives
\(v_1(F)>r\) because \(v_2(g)-v_2(D^*)<v_2(F)<v_2(g)\) and \(v_3(F)<\xi\).
This gives \(v_1(P)>f_1\).

Next suppose \(v_3(P)>f_3+\sigma\). Thus
\(v_3(F)>\nu+\sigma+v_3(D)\), giving \(v_3(D)<w\) and
\(F\ne\varnothing\). Suppose \(v_1(P)<f_1\).
Then for any admissible \(E\), \eqref{w:Domission} gives
\[
 v_1(F)<v_1(D)-\delta<v_1(E).
\]
We must have \(v_2(\mathcal D-g+F)<f_2\). Otherwise \(v_2(F)>v_2(g)-\phi\),
and Lemma~\ref{w:simultaneous} with \(D^*\supseteq D\)
gives \(v_1(F)>r+2v_1(D^*)-\delta>v_1(D)-\delta\).

Now \(\mathcal D-g+F,L-F+E\) are both high for agents~\(1\) and \(3\), since
\(v_3(F)>\nu\) and \(v_3(E)-v_3(F)>v_3(g)-\xi=\mu\).
If \(v_2(F)\ge s\), then \(v_2(L-F+E)<f_2\), and
Lemma~\ref{w:capexception} in both directions with agent~\(2\) on \(Z\)
from \eqref{w:activeE} gives a contradiction.
Thus \(v_2(F)<s\), so \(v_2(J-F)>\lambda\).
As \(J-F\subsetneq J\), \eqref{w:activeI} gives
\(2v_3(J-F)>v_3(g)\) and \(v_3(J-F)<\nu+2\sigma\).
But \(v_3(F)>\nu+\sigma\) also gives
\(v_3(J-F)<\Delta-2\sigma\). Adding the last two upper bounds
gives \(2v_3(J-F)<\nu+\Delta=\xi<v_3(g)\), impossible.
\end{proof}

An admissible \(E\) is already worth more than \(g\) to agent~\(1\)
by Lemma~\ref{w:Dstar}. We need the stronger bound that she
prefers \(E\) even to \(J\). It will ensure that exchanging
\(J\) for \(E\) in \(L\) leaves a bundle high for agents~\(1\) and \(3\)
simultaneously. The proof uses a case analysis of the two possible
destinations of \(t\).

\begin{lemma}[Agent~\(1\) prefers every admissible omission to \(J\)]\label{w:allEexpensive}
For every admissible \(E\) from \eqref{w:Econditions},
\(v_1(E)>v_1(J)\).
\end{lemma}

\begin{proof}
Let \(t\) be the good in \(J\) that agent~\(1\) values least, and put
\(I=J-t,\ C=\mathcal D-g+I\).
Then \(v_1(t)<v_1(I)\) and \(v_2(I)>s+k\) by
Lemma~\ref{w:activeproper}, since \(v_2(t)<\lambda\).
Also \(v_3(C)<f_3+2\sigma\) by \eqref{w:activeI}.
Use \(Z,e,d\) from \eqref{w:activeE}. Suppose \(v_1(E)<v_1(J)\).
Then \(U=L-J+E\) is low for agents~\(1\) and \(2\) with
\[
 v_3(U)=f_3+\sigma+e,\qquad v_2(U)=f_2-\lambda-d-k .
\]
We have \(v_1(Z+t)<v_1(C)\).

Every \(P\subseteq C\) high for agent~\(2\) is high for agent~\(1\)
by Lemma~\ref{w:properactiveparts}. If such a \(P\)
is minimal above \(v_2(W')\) for a \(2\)-high \(3\)-low \(W'\)
disjoint from \(P\), then \(v_3(P)>f_3\). Indeed, \(\tau_2(P)\le v_2(W')\)
would contradict \eqref{w:activeB} if \(v_3(P)<f_3\).

\par\smallskip\noindent\emph{Trying \(t\) with agent~\(3\).}
Suppose \(v_3(t)+e\ge\sigma\).
Then \(v_3(U+t)\ge f_3+2\sigma>v_3(C)\), \(v_2(U+t)<f_2\)
by \(v_2(I)>s\), and \(v_1(U+t)<f_1+v_1(t)<v_1(C)\).
The complete trial \(C,Z,U+t\) can therefore fail only if
\(\tau_2(C)>v_2(Z)\). Take \(P\subseteq C\) minimal above
\(v_2(Z)\) for agent~\(2\). As just shown, \(P\) is high for agents~\(1\) and \(3\).
If \(v_1(U+t)>f_1\), apply Lemma~\ref{w:capexception} in both directions
at \(P,U+t\) with agent~\(2\) on \(Z\). Otherwise \(P,Z,U+t\)
is feasible and agent~\(3\) witnesses toward \(P\), since
\(v_3(U+t)>v_3(P)>f_3>v_3(Z)\). This proves \(v_3(t)+e<\sigma\).

\par\smallskip\noindent\emph{Moving \(t\) to agent~\(2\).}
Put \(Q=Z+t\), so \(v_3(Q)<v_3(U)\). We claim there is
\(P\subseteq C\) with
\begin{equation}\label{w:properP}
 v_1(P)>f_1,\qquad \tau_2(P)\le v_2(Q),\qquad \tau_3(P)>v_3(U).
\end{equation}

The point is to force a violation of EFX by agent~\(3\) while
keeping agent~\(2\)'s EFX inequality. Then we can trim \(P\)
to create precisely the envy edge \(3\to1\).
If \(v_2(C)<v_2(Q)\), use \(P=C\). The last inequality is forced
by the complete triple \(C,Q,U\). If \(v_2(C)>v_2(Q)\), take
\(P\subseteq C\) minimal with \(v_2(P)>v_2(Q)\), so \(v_1(P)>f_1\).
When \(v_3(Q)<f_3\), the initial observation gives \(v_3(P)>f_3\).
When \(v_3(Q)>f_3\), suppose \(v_3(P)<f_3\).
If \(v_1(Q)>f_1\), apply Lemma~\ref{w:capexception} in both directions
at \(P,Q\) with agent~\(3\) on \(U\), using \(v_3(Q)<v_3(U)\).
If \(v_1(Q)<f_1\), apply Lemma~\ref{w:shift} at \(P\) shared
by agents~\(2\) and \(1\), with auxiliary set \(Q\). Indeed
\(\tau_2(P)\le v_2(Q)<v_2(P)\), \(v_1(Q)<f_1,\ v_3(Q)>f_3>v_3(P)\),
and \(U\) remains with \(v_3(U)>v_3(Q)\).
Thus \(v_3(P)>f_3\) in all cases.

If \(\tau_3(P)\le v_3(U)\) for this \(P\), then \(v_1(Q)>f_1\)
is again excluded by Lemma~\ref{w:capexception} in both directions
at \(P,Q\). Otherwise \(P,Q,U\) is feasible. If agent~\(3\)
envies agent~\(1\), this contradicts \(v_2(P)>f_2\) by isolation.
If \(v_3(U)>v_3(P)\), then agent~\(3\) witnesses toward the preferred
one of \(P,Q\), since \(v_3(Q)<v_3(U)\) and \(v_3(P)>f_3\).
This proves \eqref{w:properP}.

\par\smallskip\noindent\emph{Using the same envy edge twice.}
Choose \(A\subsetneq P\) minimal with \(v_3(A)>v_3(U)\).
It is high for agent~\(1\) by Lemma~\ref{w:properactiveparts}.
Write \(A=\mathcal D-g-D+I'\), \(F=I-I'\). Then \(I'\ne\varnothing\)
and \(v_3(D)<w\) since \(v_3(I')<v_3(g)\) and \(v_3(A)>f_3\).
By \eqref{w:Domission} and the choice of \(t\),
\[
 v_1(A)>f_1+v_1(t)-v_1(E)>v_1(Q).
\]
Consequently \(A,Q,U\) is feasible with agent~\(3\) envying agent~\(1\),
using \(v_2(A)\le\tau_2(P)\le v_2(Q)\). Applying
\eqref{w:envyprices} with the isolated agent~\(2\) gives
\(v_2(A)<f_2\) and \(v_2(M-A)>2v_2(Q)\). For agent~\(3\), the same bound at an envy edge gives \(v_3(M-A)<2v_3(U)\), so
\(v_3(Z+D)<v_3(U)\). Also \(v_1(Z+D)<f_1\) by
\eqref{w:Domission}. Thus we may replace \(Q=Z+t\) by \(Z+D\),
leaving \(t\) unallocated. Agent~\(2\) still values both \(A,U\)
below her floor, and agents~\(1,3\) do not envy her.
We obtain the same edge in \((A,Z+D,U)\), giving
\(v_2(M-A)>2v_2(Z+D)\). Combining the two bounds yields
\[
 \begin{aligned}
 v_2(M-A)&>2v_2(Z)+2\max\{v_2(t),v_2(D)\},\\
 v_2(F)&>\lambda+k+2d+\lvert v_2(t)-v_2(D)\rvert .
 \end{aligned}
\]
For the second line use \(M-A=Z+t+U+D+F\).
But \(v_3(C)<f_3+2\sigma\) and \(v_3(A)>v_3(U)\) give
\(v_3(F)<\sigma-e\). Moreover
\(v_3(\mathcal D-g+J)=f_3+\Delta-\sigma\ge v_3(C)>f_3+\sigma\),
so \(2\sigma<\Delta\). Thus \(2v_3(F)<\Delta<v_3(g)\),
contradicting \eqref{w:activeI} for \(F\subsetneq J\)
with \(v_2(F)>\lambda\). This proves the lemma.
\end{proof}

\subsubsection*{A partition of goods from \(R\) that contradicts additivity}

We now set up the final comparison, which no longer requires a
case analysis of how to assign \(t\). The goal is to force every
admissible \(E\) to satisfy \(v_3(E)<\tfrac54 v_3(g)\). Recall
that every \(F\subseteq R\) maximal under \(v_3(F)<v_3(g)\) extends
to \emph{some} admissible \(E\) by adding one good. The gap
between \(v_3(g)\) and \(\tfrac54 v_3(g)\) will let us select such an \(F\)
with no individual good of value greater than \(\tfrac34 v_3(g)\).

For each admissible \(E\), put \(U=L-J+E\), \(W'=R-E+J\).
By Lemma~\ref{w:allEexpensive} and \eqref{w:activeE},
\begin{equation}\label{w:activeUW}
 \begin{aligned}
 v_1(U)&>f_1,& v_2(U)&=f_2-\lambda-k-d,& v_3(U)&=f_3+\sigma+e,\\
 v_1(W')&<f_1,& v_2(W')&=f_2+k+d,& v_3(W')&<f_3 .
 \end{aligned}
\end{equation}
Both \(\mathcal D\) and \(U\) exceed the floors of agents~\(1,3\).
Agent~\(2\) prefers \(W'\) to \(U\), and agents~\(1,3\) value
\(W'\) below their floors. If \(\tau_2(\mathcal D)\le v_2(W')\),
we could apply Lemma~\ref{w:capexception} in both directions at
\(\mathcal D,U\) with agent~\(2\) on \(W'\). Therefore
\begin{equation}\label{w:strongphi}
 v_2(\mathcal D)>\tau_2(\mathcal D)>v_2(W'),\qquad \phi>k+d>0 .
\end{equation}
We now remove goods from \(\mathcal D\) until agent~\(2\)'s
value for what remains only just exceeds \(f_2\).

Choose \(D_0\subseteq \mathcal D-g\) maximal under \(v_2(D_0)<\phi\).
Then \(A=\mathcal D-D_0\) is minimal \(2\)-high. For a good
other than \(g\), this follows by maximality of \(D_0\). Deleting
\(g\) takes the value below \(f_2\) because \(v_2(g)>\phi\).
It is \(3\)-high, since otherwise it would be a \(2\)-state
by Lemma~\ref{w:proper}, and \(\mathcal D\) itself is \(3\)-high.
It is low for agent~\(1\), since otherwise we can now compare
\(A,U\) in both directions with agent~\(2\) on \(W'\).
In particular \(D_0\ne\varnothing\), and \(v_3(D_0)<w\).
Lemma~\ref{w:smallomission} yields
\begin{equation}\label{w:activeDzero}
 v_3(D_0)<\min\{\mu,w/2\},\qquad v_1(D_0)<r .
\end{equation}

We claim that for every admissible \(E\) and every \(1\)-high
bundle \(U_0\subseteq U+D_0\),
\begin{equation}\label{w:activeUzero}
 \tau_3(U_0)>v_3(A)>f_3+\max\{w/2,\Delta\}.
\end{equation}
The second inequality follows from \eqref{w:activeDzero}.
For the first, we have \(v_2(U+D_0)<f_2\) by
\eqref{w:activeUW} and \(v_2(D_0)<\phi<\lambda\).
If \(\tau_3(U_0)\le v_3(A)\), then \(U_0,W',A\) is feasible,
using \(\tau_2(A)\le f_2\). If \(v_2(W')>v_2(A)\), agent~\(2\)
witnesses toward \(A\), which is impossible. Otherwise agent~\(2\)
envies agent~\(3\) and the isolated agent~\(1\) gives \(v_1(M-A)>2f_1\),
contradicting \(v_1(M-A)=v_1(L+R+D_0)<2f_1\).
This proves \eqref{w:activeUzero}.

The bundle \(A\) above gives a uniform lower bound on agent~\(3\)'s
values in \eqref{w:activeUzero}. Next choose \(P\) from \(\mathcal D-g+J\)
so that agent~\(2\) prefers \(P\) to \emph{every} bundle \(R-E+g\)
obtained by an admissible omission.

Among admissible \(E\), choose \(E^*\) maximizing
\(d^*=s-v_2(E^*)\), and put \(Z^*=R-E^*+g\).
By \eqref{w:strongphi}, \(v_2(\mathcal D-g+J)=f_2+\phi+k>f_2+d^*=v_2(Z^*)\).
Take \(P\subseteq \mathcal D-g+J\) minimal with \(v_2(P)>v_2(Z^*)\).
If \(v_1(P)>f_1\), then \(v_3(P)>f_3\) by \eqref{w:activeB},
since \(\tau_2(P)\le v_2(Z^*)\). But then compare \(P,L-J+E^*\)
in both directions with agent~\(2\) on \(Z^*\), using
\eqref{w:activeUW}, a contradiction. Thus \(v_1(P)<f_1\).
By Lemma~\ref{w:properactiveparts}, \(P\) must contain all of
\(J\). Write
\begin{equation}\label{w:activePd}
 P=\mathcal D-g-D+J,\qquad v_1(D)>v_1(J)+\delta,\qquad
 v_2(P)=f_2+\beta>f_2+d^*,\qquad v_2(D)=\phi+k-\beta .
\end{equation}

In particular \(D\) in \eqref{w:activePd} is fixed independently
of \(E\). The next bound controls both \(v_3(D)\) and
the excess \(e=v_3(E)-v_3(g)\). Its proof uses the enlargement lemma
to obtain two outside bundles. We then separate the goods of
\(J\) from the rest and derive upper and lower bounds on agent~\(3\)'s
value for the part taken from \(J\).

\begin{lemma}[A uniform upper bound on the excess for agent~\(3\)]\label{w:quarter}
For every admissible \(E\),
\begin{equation}\label{w:fourth}
 \sigma+e+v_3(D)<v_3(g)/4 .
\end{equation}
\end{lemma}

\begin{proof}
Take \(U_0\subseteq U=L-J+E\) minimal \(1\)-high.
By \eqref{w:activeUzero}, \(v_3(U_0)>f_3+\max\{w/2,\Delta\}\),
and \(v_2(U_0)<f_2\). Put \(C=U+D\), with \(D\) now from
\eqref{w:activePd}. We have
\[
 \begin{aligned}
 v_2(C)&=f_2-\lambda+\phi-\beta-d<f_2,& v_2(M-C)&=2f_2+\beta+d>2f_2,\\
 v_1(C)&>v_1(\mathcal D-g)+v_1(E),& v_3(C)&=f_3+\sigma+e+v_3(D).
 \end{aligned}
\]
Consequently \(U_0\) satisfies \eqref{w:movehyp} for
agents~\(1\) and \(3\) with agent~\(2\) third. Indeed \(v_1(M)<3f_1\),
\(v_3(M)=3f_3+\Delta\), and \(U_0\subseteq C\). The bundle \(\mathcal D-g\)
outside \(U_0\) is \(2\)-low with \(v_1(\mathcal D-g)>f_1\ge\tau_1(U_0)\),
so Lemma~\ref{w:terminalcase} precludes terminality.
Apply Lemma~\ref{w:move} to \(C\) to obtain disjoint
\(2\)-low \(V_1,V_3\) outside \(C\) with
\[
 v_1(V_1)>v_1(C),\qquad v_3(V_3)>v_3(C).
\]

Put \(X=V_1-J,\ Y=V_3-J,\ I=V_3\cap J\), removing only
the goods of \(J\) present in each bundle. We have
\(v_1(X)>v_1(\mathcal D-g)\) since \(v_1(E)>v_1(J)\). Also
\[
 v_3(X)\le v_3(V_1)<f_3+\Delta-2\sigma-2e-2v_3(D)<f_3
\]
by disjointness from \(C,V_3\), since \(v_3(U)>f_3+w/2\) and
\(\Delta<w\). The bundles \(X,Y+E\) are disjoint in \(\mathcal D+R\),
and \(v_3(Y+E)>f_3\) since \(v_3(Y+I)>f_3\) and \(v_3(E)>v_3(g)>v_3(J)\).
Hence \(v_2(Y+E)>f_2\) by Lemma~\ref{w:privateprice}(a)
using the disjoint bundle \(X\). Since \(v_2(Y+I)<f_2\), this gives
\begin{equation}\label{w:activeIE}
 v_2(I)<v_2(E)<s .
\end{equation}

If \(g\in X\), then \(X'=X-g+D\) lies in \(\mathcal D-g+R\) and
has value to agent~\(1\) more than \(v_1(\mathcal D-g)\) by \(v_1(D)>v_1(J)+\delta>v_1(g)\).
Yet
\[
 v_3(X')<f_3+\Delta-v_3(g)-2\sigma-2e-v_3(D)<f_3-\nu=v_3(\mathcal D-g),
\]
contradicting Lemma~\ref{w:compareH}. Thus \(X\subseteq \mathcal D-g+R\)
and the same lemma gives \(v_3(X)>f_3-\nu\).
Since \(X,Y\) lie disjointly in \(\mathcal D+R-D-E\), we obtain
\[
 \begin{aligned}
 v_3(Y)&<2f_3-\nu-e-v_3(D)-(f_3-\nu)=f_3-e-v_3(D),\\
 v_3(I)&=v_3(V_3)-v_3(Y)>\sigma+2e+2v_3(D).
 \end{aligned}
\]
In particular \(I\ne\varnothing\), so \(J-I\) is proper
in \(J\), with \(v_2(J-I)>\lambda\) by \eqref{w:activeIE}.
Then \(2v_3(J-I)>v_3(g)\) by \eqref{w:activeI}. We conclude
\[
 \sigma+2e+2v_3(D)<v_3(I)<v_3(J)-v_3(g)/2=v_3(g)/2-\mu-\sigma ,
\]
proving \eqref{w:fourth}.
\end{proof}

The estimate \eqref{w:fourth} has two consequences.
First, \(v_3(E)=v_3(g)+e<\tfrac54 v_3(g)\) for every admissible \(E\).
Second, \(v_3(L-J+D)=f_3-v_3(g)+\sigma+v_3(D)<f_3-\tfrac34 v_3(g)\).
The second inequality will rule out a partition into two bundles
worth at most \(\tfrac34 v_3(g)\) each to agent~\(3\). The first will let
us construct exactly such a partition.

\begin{proposition}[Exclusion of private bundles among the remaining goods]\label{w:privateexcluded}
In the maximal case, \(\mathcal D\) contains no private bundle.
\end{proposition}

\begin{proof}
We finish the argument under the hypothesis of a private bundle.
\par\smallskip\noindent\emph{Extending a maximal \(F\) by one good.}
Take any \(F\subseteq R\) maximal under \(v_3(F)<v_3(g)\) and put
\(Q=R-F+g\). It is minimal \(3\)-high, and
Lemma~\ref{w:privateprice}(a) applied to \(\mathcal D-g,Q\) gives
\[
 \tau_2(Q)>f_2,\qquad v_3(Q)>v_3(M)-2f_3=f_3+\Delta .
\]
A \(v_2\)-best deletion \(Q-z\) must remove a good
\(z\in R-F\), since \(v_2(R)<f_2\). Then \(E=F+z\) is admissible
by maximality of \(F\) and \(v_2(Q-z)>f_2\).
Hence \(\tau_2(Q)\le f_2+d^*<v_2(P)\), with \(P\) as in
\eqref{w:activePd}.

\par\smallskip\noindent\emph{A restriction on partitions of \(F\).}
Put \(Y_0=L-J+D\). We have
\[
 v_1(Y_0)>v_1(\mathcal D-g),\qquad v_2(Y_0+F)<f_2,\qquad v_3(Y_0)<f_3-\tfrac34 v_3(g) .
\]
The first bound follows from \(v_1(D)>v_1(J)+\delta\), the
second by \(v_2(F)<s\) and \(v_2(D)=\phi+k-\beta\)
with \(\phi<\lambda\), and the last by
\(v_3(Y_0)=f_3-v_3(g)+\sigma+v_3(D)\) and \eqref{w:fourth}.
Also \(v_3(P)=f_3+\Delta-\sigma-v_3(D)<v_3(Q)\) and \(v_1(Q)<f_1\).
The bundle \(Q\) is high for agents~\(2\) and \(3\). Agent~\(1\) can take
\(Y_0\) alongside it, since \(Y_0\) is low for agents~\(2\) and \(3\).
Since \(v_1(P)<f_1<v_1(Y_0)\), Lemma~\ref{w:capexception}
applied at \(Q\) to \(P\) yields
\[
                   \tau_2(Q)<v_2(P)<v_2(Q).
\]
This is the strict comparison that will produce an envy edge
without violating EFX.

For every \(F'\subseteq F\) with \(v_3(F')\le\tfrac34 v_3(g)\),
the triple \(Y_0+F',P,Q\) is feasible. Indeed agent~\(1\) sees
both other bundles below \(f_1\), agent~\(2\) sees the first bundle below \(f_2\)
and covers \(Q\) on deletion, and agent~\(3\) covers both in full.
Thus agent~\(2\) envies agent~\(3\) and \eqref{w:envyprices} gives
\[
 2v_1(Y_0+F')<v_1(M-Q)=v_1(Y_0)+v_1(P)+v_1(F).
\]
As \(v_1(P)<f_1<v_1(Y_0)\), we have
\[
 F'\subseteq F,\qquad v_3(F')\le \tfrac34 v_3(g)
 \quad\Longrightarrow\quad 2v_1(F')<v_1(F).
\]
Consequently \(F\) cannot be partitioned into two bundles each
worth at most \(\tfrac34 v_3(g)\) to agent~\(3\). Applying the last strict
inequality to both bundles and adding would give
\(2v_1(F)<2v_1(F)\).

\par\smallskip\noindent\emph{Constructing a forbidden partition.}
The preceding argument applies to \emph{every} inclusion-maximal
\(F\subseteq R\) with \(v_3(F)<v_3(g)\). We therefore have the freedom
to choose one that can be partitioned as desired.

First take \(F_0\subseteq R\) inclusion-maximal subject to the
two conditions
\[
 v_3(F_0)<v_3(g),\qquad v_3(a)\le \tfrac34 v_3(g)\quad(a\in F_0).
\]
Extend \(F_0\) to \(F\subseteq R\) maximal under \(v_3(F)<v_3(g)\)
alone. The extension argument above gives \(z\in R-F\) such
that \(F+z\) is admissible,
so \(v_3(F+z)<\tfrac54 v_3(g)\) by \eqref{w:fourth}.
If \(F\ne F_0\), any \(a\in F-F_0\) must have \(v_3(a)>\tfrac34 v_3(g)\)
by the maximality of \(F_0\). This gives
\[
 v_3(F_0+z)\le v_3(F+z)-v_3(a)<\tfrac54 v_3(g)-\tfrac34 v_3(g)=v_3(g)/2.
\]
In particular \(v_3(z)<v_3(g)/2\), so \(F_0+z\) satisfies both original
conditions. This contradicts maximality. Hence \(F=F_0\).

If some good of \(F\) is worth at least \(v_3(g)/4\) to agent~\(3\),
put it alone on one side. Its value is at most \(\tfrac34 v_3(g)\) and the
other side is worth less than \(v_3(g)-v_3(g)/4=\tfrac34 v_3(g)\).
Otherwise add goods to the first side until its value reaches
\(v_3(g)/4\) or no goods remain. Its value is less than \(v_3(g)/2\), and
the other side is either empty or worth less than \(\tfrac34 v_3(g)\).
In either case the two bundles give the forbidden partition of
\(F\). This contradiction rules out a private bundle in
\(\mathcal D\).
\end{proof}

This settles the first alternative of Proposition~\ref{w:dichotomy}.
In Section~\ref{w:opposite} we return to the fixed instance with
its floors and bundles \(L,R\). We retain the conclusion that
\(\mathcal D\) contains no private bundle and discard all choices
and inequalities that relied on its existence.

\subsection{Comparing the two ways to give the last good to agent 3}
\label{w:opposite}

Our goal is to divide the remaining argument into three cases
by comparing the two attempts to give the last good to agent~\(3\).
Before separating the cases, we establish the restrictions on
exchanges that hold in all three.

We keep the generic instance with maximal floors and fixed bundles
\(L,R\) obtained in Proposition~\ref{w:normalize}. It admits no
complete feasible allocation.
Proposition~\ref{w:privateexcluded} rules out a private bundle in
\(\mathcal D=M-L-R\). By Proposition~\ref{w:dichotomy}, we therefore
have \(\tau_3(\mathcal D)<f_3\) and two envy-free witnesses, each
leaving a different good unallocated. These conclusions will be
used throughout Sections~\ref{w:opposite}--\ref{w:onehigh}.
We no longer use the local choices of bundles in
Section~\ref{w:private}.

In either witness the simplest way to obtain a complete allocation is
to give the unallocated good to agent~\(3\). Since neither allocation
can be feasible, at least one of agents~\(1\) and~\(2\) must strongly
envy agent~\(3\) in each attempt. We first identify which of their
comparisons can fail. We then study two ways to redistribute goods
when they do. Section~\ref{w:trimsplit} allows goods to be removed
from \(R\), and Section~\ref{w:preliminaries} instead considers
transfers from \(L\). All these comparisons are available in each
of the three cases distinguished in Section~\ref{w:optree}.

\subsubsection{How agents 1 and 2 rank \texorpdfstring{\(\mathcal D-g\)}{D-g}, \(L\) and \texorpdfstring{\(\mathcal D-h\)}{D-h}}\label{w:opnotation}

We first compare how agents \(1\) and \(2\) value the bundles
in the two witnesses. This will explain why the identity of
the good left out matters.

Recall that \(g\) is the least valuable good in \(\mathcal D\)
for agent~\(1\), and \(h\) is the least valuable one for
agent~\(2\). By Proposition~\ref{w:dichotomy}, \(g\ne h\) and
both allocations below are envy-free witnesses for the same
instance at the same floors.
\begin{equation}\label{w:opsets}
\begin{array}{@{}lcccc@{}}
\toprule
 &\text{Agent }1&\text{Agent }2&\text{Agent }3&\text{Unallocated good}\\
\midrule
 \text{First witness} & \mathcal D-g & L & R & g\\
 \text{Second witness}& L & \mathcal D-h & R & h\\
\bottomrule
\end{array}
\end{equation}
In both witnesses, \(L\) is worth exactly the floor to each of
agents \(1\) and \(2\), and \(R\) is worth exactly the floor to
agent~\(3\). By Lemma~\ref{w:fixed}, agents \(1\) and \(2\) prefer
\(L\) to \(R\), and agent~\(3\) prefers \(R\) to \(L\).

Read the two rows from agent~\(1\)'s perspective. In the first witness,
agent~\(1\) prefers \(\mathcal D-g\) to \(L\). In the second, she
prefers \(L\) to \(\mathcal D-h\). Agent~\(2\) has the reverse
preferences. Since the omitted good in each row is the least
valuable one to the agent receiving the rest of \(\mathcal D\),
we obtain the first two comparisons below. The third is the
remaining alternative in Proposition~\ref{w:dichotomy}.
\begin{equation}\label{w:oprelations}
\begin{aligned}
 v_1(\mathcal D-h)&< f_1 < v_1(\mathcal D-g)=\tau_1(\mathcal D),\\
 v_2(\mathcal D-g)&< f_2 < v_2(\mathcal D-h)=\tau_2(\mathcal D),\\
 \tau_3(\mathcal D)&<f_3.
\end{aligned}
\end{equation}
Each of agents \(1\) and \(2\) can therefore receive her favorite
proper subset of \(\mathcal D\) in a witness. Neither would meet
her floor with the other's favorite.
Agent~\(3\), by contrast, cannot meet her floor with \emph{any}
proper subset of \(\mathcal D\), since \(\tau_3(\mathcal D)<f_3\).
In particular, for every \(a\in\mathcal D\),
\[
 v_3(\mathcal D)-f_3<v_3(a)<f_3 .
\]
The first inequality follows by removing \(a\), and the second
by keeping only \(a\). Both leave proper subsets because \(g\ne h\).

When we redistribute goods, it matters how much the recipient
of \(\mathcal D-g\) or \(\mathcal D-h\) can afford to give up.
We write these two positive differences as
\begin{equation}\label{w:opvalues}
 \delta=v_1(\mathcal D-g)-f_1,\qquad
 \eta=v_2(\mathcal D-h)-f_2 .
\end{equation}
For example, agent~\(1\) can give up a subset of \(\mathcal D-g\)
worth at most \(\delta\) to her and still meet her floor.

Whenever we interchange agents \(1\) and \(2\), we interchange
their valuations and floors as well. In \eqref{w:opsets} this
exchanges the two witnesses, so \(g,h\) exchange roles, as do
\(\delta,\eta\). The bundles \(L,R\) and agent~\(3\) stay fixed.

\subsubsection{Why removing goods from \(R\) need not resolve strong envy}
\label{w:trimsplit}

Our goal is to show that even if agent~\(3\) gives up some
of \(R\) when she receives the last good, strong envy persists
as long as she remains above her floor.

Giving the unallocated good to agent~\(3\) yields the two
candidate completions
\[
 (\mathcal D-g,L,R+g)\qquad\text{and}\qquad (L,\mathcal D-h,R+h).
\]
Every agent still meets her floor. Only comparisons toward the
enlarged third bundle can violate EFX, since the first two bundles
are unchanged and agent~\(3\) gains. Nonexistence of a completion
therefore forces both of the following disjunctions, one for each
allocation.
\[
\begin{aligned}
 \tau_1(R+g)>\tau_1(\mathcal D) &\quad\text{or}\quad \tau_2(R+g)>f_2,\\
 \tau_2(R+h)>\tau_2(\mathcal D) &\quad\text{or}\quad \tau_1(R+h)>f_1.
\end{aligned}
\]
Lemma~\ref{w:Ttest} shows that the corresponding disjunction
continues to hold after removing any goods from \(R\) that leave
agent~\(3\) strictly above her floor. This extension needs a proof
because the resulting allocation may be partial.

For the exchanges below it is useful to know exactly how much
each of these two agents would gain or lose by taking agent~\(3\)'s
enlarged bundle in place of her own. Write
\begin{equation}\label{w:opsigns}
\begin{aligned}
 d&=v_1(R+g)-v_1(\mathcal D-g),& v_1(M)&=3f_1+2\delta+d,\\
 e&=v_2(R+h)-v_2(\mathcal D-h),& v_2(M)&=3f_2+2\eta+e .
\end{aligned}
\end{equation}
To obtain the first total, add agent~\(1\)'s values for
\(\mathcal D-g,L,R+g\). The second total follows from the other
allocation. The signs of \(d,e\) are not yet known. Neither
difference can be zero, by genericity.

We first consider giving all of \(\mathcal D\) to agent~\(1\).
If we can divide \(L+R\) so that agent~\(3\) exceeds her floor
and agent~\(2\) receives more than \(\tau_2(\mathcal D)\), both satisfy EFX
toward \(\mathcal D\) by \eqref{w:oprelations} and
\(\tau_3(\mathcal D)<f_3\). The next lemma identifies the
comparison that must prevent this allocation from being feasible.

\begin{lemma}\label{w:crossedLT}
Suppose \(U,V\) split \(L+R\) with \(v_3(U)>f_3,\ v_2(V)>\tau_2(\mathcal D)\).
Then
\[
 v_1(V)<f_1,\qquad \tau_1(U)>v_1(\mathcal D),\qquad v_3(\mathcal D)<f_3 .
\]
In particular, for \(J\subseteq L,\ E\subseteq R\) with
\(v_3(E)>f_3-v_3(L)+v_3(J),\ v_2(J)>f_2-v_2(R)+\eta+v_2(E)\), we have
\begin{equation}\label{w:crossedLTprice}
 \tau_1(L-J+E)>v_1(\mathcal D),\qquad v_1(E)>v_1(J)+v_1(g)+\delta .
\end{equation}
For \(v_3(\mathcal D)>f_3\), every \(V\subseteq L+R\) with \(v_3(V)<v_3(L)\)
satisfies \(v_1(V)<\tau_1(\mathcal D),\ v_2(V)<\tau_2(\mathcal D)\), and no split of \(L+R\)
has one side above \(\tau_1(\mathcal D)\) for agent~\(1\) and the other above \(\tau_2(\mathcal D)\)
for agent~\(2\).
\end{lemma}

\begin{proof}
Since \(v_3(L+R)=f_3+v_3(L)\) and \(v_2(L+R)=f_2+v_2(R)\),
we have \(v_3(V)<f_3\) and \(v_2(U)<f_2\).
Suppose \(v_1(V)>f_1\). Then \(v_1(U)<f_1\) by the corresponding
total \(f_1+v_1(R)\). Both \(V\) and \(\mathcal D\) are high for agents \(1\) and \(2\). For agent~\(3\), \(U\) is compatible with either bundle.
Indeed she prefers \(U\) to \(V\), and
\(v_3(U)>f_3>\tau_3(\mathcal D)\). Agents~\(1\) and~\(2\) value
\(U\) below their floors. Lemma~\ref{w:capexception} applied in
both directions gives a contradiction. Since \(V\ne L\), we have
\(v_1(V)<f_1\).

Now consider \((\mathcal D,V,U)\). Agents~\(2\) and~\(3\)
prefer their own bundles to each other's and satisfy EFX toward
\(\mathcal D\) by \eqref{w:oprelations}. Agent~\(1\) meets her
floor and does not envy agent~\(2\). The only possible failure is
\(\tau_1(U)>v_1(\mathcal D)\). If \(v_3(\mathcal D)>f_3\), both \(\mathcal D\)
and \(U\) would therefore be high for agents \(1\) and \(3\), and \(V\)
would be compatible with either bundle for agent~\(2\). Again
Lemma~\ref{w:capexception} in both directions is impossible.
Hence \(v_3(\mathcal D)<f_3\).

For \(U=L-J+E\) and \(V=R-E+J\), the two hypotheses on \(J,E\)
give \(v_3(U)>f_3\) and \(v_2(V)>\tau_2(\mathcal D)\). Substituting
\(v_1(U)=f_1-v_1(J)+v_1(E)\) and
\(v_1(\mathcal D)=f_1+v_1(g)+\delta\) proves \eqref{w:crossedLTprice}.

Finally let \(v_3(\mathcal D)>f_3\). If \(v_3(V)<v_3(L)\), then its complement
in \(L+R\) is \(3\)-high. The first assertion and its symmetric
version forbid \(v_2(V)>\tau_2(\mathcal D)\) and \(v_1(V)>\tau_1(\mathcal D)\), respectively.
Ties are impossible since \(V\subseteq L+R\) and the bundles
\(\mathcal D-g,\mathcal D-h\) are nonempty and disjoint from \(L+R\).
Suppose a split \(U,V\) satisfied \(v_1(U)>\tau_1(\mathcal D)\) and \(v_2(V)>\tau_2(\mathcal D)\).
Then both sides have value to agent~\(3\) at least \(v_3(L)\), so neither
exceeds \(v_3(R)=f_3\) for agent~\(3\). Also \(v_1(V)<f_1\) and
\(v_2(U)<f_2\) by the totals. Hence \((U,V,\mathcal D)\) is
a completion, since \(v_3(\mathcal D)>f_3\) and agents~\(1\) and~\(2\)
satisfy EFX toward \(\mathcal D\).
\end{proof}

We can now remove any set \(E\) from \(R+g\) whose value to
agent~\(3\) is smaller than that of \(g\). We show that a failure
of the desired assertion would give exactly the kind of split
controlled by Lemma~\ref{w:crossedLT}, with agents~\(1\) and~\(2\) interchanged.

\begin{lemma}\label{w:Ttest}
For \(E\subseteq R\) with \(v_3(E)<v_3(g)\), we have
\begin{equation}\label{w:Ttesteq}
 \tau_1(R-E+g)>\tau_1(\mathcal D)\quad\text{or}\quad \tau_2(R-E+g)>f_2 .
\end{equation}
Symmetrically, if \(v_3(E)<v_3(h)\), then
\(\tau_2(R-E+h)>\tau_2(\mathcal D)\) or \(\tau_1(R-E+h)>f_1\).
\end{lemma}

\begin{proof}
Put \(U=R-E+g\). Suppose that \(\tau_1(U)\le \tau_1(\mathcal D)\) and
\(\tau_2(U)\le f_2\). Since \(v_3(U)>f_3\), the allocation
\((\mathcal D-g,L,U)\) is feasible. Agent~\(1\) must envy agent~\(3\).
Otherwise she witnesses toward her preferred bundle among \(L,U\).
If she prefers \(L\), this would leave agent~\(3\) holding
\(U\ne R\) in a witness. If she prefers \(U\), she would witness
toward \(U\ne L\). Both conclusions violate \eqref{w:floors}
and uniqueness of the bundles attaining the floors.

For the edge \(1\to 3\), \eqref{w:envyprices} gives
\[
 v_1(U)>\tau_1(\mathcal D),\qquad v_2(U)<f_2,\qquad
 v_2(\mathcal D-g+E)>f_2,\qquad v_1(L+E)<\tau_1(\mathcal D) .
\]
Indeed \(M-U=\mathcal D-g+L+E\), and the bounds on its values are
\(v_2(M-U)>2f_2\) and
\(v_1(M-U)<2\max\{f_1,\tau_1(U)\}\le 2\tau_1(\mathcal D)\).
Thus giving \(E\) to agent~\(2\) would meet all floors and
preserve EFX for agents~\(1\) and~\(2\). Since \((\mathcal D-g,L+E,U)\) cannot
be a completion, \(\tau_3(L+E)>v_3(U)\).

We next compare \(\mathcal D-g-h+E\) with the floors of agents~\(2\) and~\(3\).
Take \(B\subseteq \mathcal D-g+E\) inclusion-minimal with \(v_2(B)>f_2\).
Apply Lemma~\ref{w:shift} at \(U\) with possible holders \(1,3\),
remaining agent~\(2\), and \(P=B,\ Q=L\). Both holders strictly
exceed their floors at \(U\). The bundle \(L\) is light,
\(v_2(U)<f_2\), and \(v_2(L)=f_2\ge\tau_2(B)\) by minimality.
Consequently
\[
 v_1(B)<\max\{f_1,\tau_1(U)\}\le \tau_1(\mathcal D)=v_1(\mathcal D-g).
\]
Some good of \(\mathcal D-g\) is therefore missing from \(B\). As \(h\) is
cheapest for agent~\(2\) in \(\mathcal D-g\), we have
\[
 v_2(\mathcal D-g-h+E)\ge v_2(B)>f_2 .
\]
Also \(v_3(\mathcal D-g-h+E)=v_3(\mathcal D)-v_3(g)-v_3(h)+v_3(E)<f_3\), since \(v_3(E)<v_3(g)\)
and \(v_3(\mathcal D)-f_3<v_3(h)\).

We will now use these two bounds to obtain a forbidden split of \(L+R\).
Choose \(V\subseteq L+E\) inclusion-minimal with
\(v_3(V)>v_3(U)\), so \(\tau_3(V)\le v_3(U)\).
If \(v_2(V)\ge f_2\), then \((\mathcal D-g,V,U)\) is feasible.
Indeed \(v_1(V)\le v_1(L+E)<\tau_1(\mathcal D)\), agent~\(2\) values \(\mathcal D-g,U\)
below her floor, and agent~\(3\) satisfies EFX toward \(V\)
and prefers \(U\) to \(\mathcal D-g\). This would give two envy edges,
\(1\to3\) and \(3\to2\), contrary to Lemma~\ref{w:envy}.
Hence \(v_2(V)<f_2\). Put
\[
 Z=\mathcal D-g-h+\bigl((L+E)-V\bigr),\qquad P=(L+R)-V .
\]
Relative to \(\mathcal D-g-h+E\), the value of \(Z\) changes for agent~\(i\) by
\(v_i(L)-v_i(V)\). This is positive for agent~\(2\) and negative
for agent~\(3\). The bounds on \(\mathcal D-g-h+E\) thus give \(v_2(Z)>f_2,\ v_3(Z)<f_3\).

If \(\tau_1(Z)\le v_1(U)\), then \(Z\) is compatible with \(U\)
for agent~\(2\) when agents~\(1\) and~\(3\) can hold \(U\). Since
\(\tau_2(V)\le v_2(V)<f_2<v_2(Z)\), Lemma~\ref{w:capexception}
at \(U\) gives \(v_3(V)<v_3(U)\), a contradiction. We conclude
\(v_1(Z)\ge\tau_1(Z)>v_1(U)>\tau_1(\mathcal D)\). Moreover,
\[
 v_1(R-E)=v_1(U)-v_1(g)>\tau_1(\mathcal D)-v_1(g)>\tau_1(\mathcal D)-v_1(h)=v_1(\mathcal D-g-h).
\]
Replacing \(\mathcal D-g-h\) in \(Z\) by \(R-E\) therefore gives \(v_1(P)>\tau_1(\mathcal D)\).
Now \(V,P\) partition \(L+R\), with \(v_3(V)>f_3\) and \(v_1(P)>\tau_1(\mathcal D)\).
Lemma~\ref{w:crossedLT} with agents~\(1\) and~\(2\) interchanged yields
\(\tau_2(V)>v_2(\mathcal D)>f_2\), contrary to \(v_2(V)<f_2\).
The assertion for \(h\) follows by symmetry.
\end{proof}

The quantifier over \(E\) is important. In particular we can
trim \(R+g\) to any minimal \(3\)-high subset and still apply
\eqref{w:Ttesteq}, since the subset must contain \(g\).
The following two consequences will be used repeatedly.

\begin{itemize}[nosep]
\item If \(V\subseteq R+g\) is inclusion-minimal subject to
\(v_1(V)>\tau_1(\mathcal D)\) or \(v_2(V)>f_2\), then \(g\in V\) and
\(\tau_1(V)\le \tau_1(\mathcal D),\ \tau_2(V)\le f_2\). Thus \(v_3(V)<f_3\)
by \eqref{w:Ttesteq} and \(V\ne R\).
\item If \(\tau_2(R+h)<\tau_2(\mathcal D)\), then
\(\tau_2(R-E+h)<\tau_2(\mathcal D)\) for every \(E\subseteq R\). Hence
\(v_3(E)<v_3(h)\) implies \(\tau_1(R-E+h)>f_1\).
Taking \(E=\varnothing\) gives \(v_1(R+h)>f_1\).
Symmetrically, \(\tau_1(R+g)<\tau_1(\mathcal D)\) implies \(v_2(R+g)>f_2\).
\end{itemize}

\subsubsection{Transferring part of \(L\) after giving its holder \(g\) or \(h\)}
\label{w:preliminaries}

Since adding the unallocated good to \(R\) always violates EFX,
try giving it to the holder of \(L\). We can then transfer a
subset \(I\subseteq L\) to the other agent. The resulting
allocations are
\[
 (\mathcal D-g+I,L-I+g,R)\qquad\text{and}\qquad(L-I+h,\mathcal D-h+I,R).
\]
In the first allocation, transferring \(I\) reduces the difference
between agent~\(1\)'s values for the second and first bundles by
\(2v_1(I)\). The same reasoning applies to agent~\(2\) in the
second allocation.

\begin{definition}[Value differences before the transfer]\label{w:transferbundles}
Before transferring any goods of \(L\), the differences just
described are
\[
 \alpha=v_1(L+g)-v_1(\mathcal D-g)=v_1(g)-\delta,\qquad
 \beta=v_2(L+h)-v_2(\mathcal D-h)=v_2(h)-\eta .
\]
\end{definition}

Suppose \(L-I+g\) is above the floors of agents~\(1\) and~\(2\),
and that agent~\(3\) satisfies EFX toward it while holding \(R\).
If \(v_1(L-I+g)\le \tau_1(\mathcal D)\), then \((\mathcal D-g,L-I+g,R)\) would be a witness
with \(L-I+g\ne L\) as the common bundle. The following lemma
expresses this obstruction in terms of the transfer \(I\) and
gives its counterpart for the second witness.

\begin{lemma}\label{w:prelim}
For \(I\subseteq L\) the following implications hold.
\begin{align*}
 v_1(I)<v_1(g),\quad v_2(I)<v_2(g),\quad \tau_3(L-I+g)\le f_3
     &\quad\Longrightarrow\quad v_1(I)<\alpha,\\
 v_2(I)<v_2(h),\quad v_1(I)<v_1(h),\quad \tau_3(L-I+h)\le f_3
     &\quad\Longrightarrow\quad v_2(I)<\beta .
\end{align*}
\end{lemma}

\begin{proof}
If \(v_1(I)\ge\alpha\) under the first hypotheses, then
\(f_1<v_1(L-I+g)\le \tau_1(\mathcal D)\) and \(v_2(L-I+g)>f_2\).
Thus \(\mathcal D-g,L-I+g,R\) is feasible with agent~\(1\) witnessing toward
\(L-I+g\ne L\), a contradiction. The second implication is
symmetric.
\end{proof}

When \(\alpha>0\), agent~\(1\) prefers \(L+g\) to \(\mathcal D-g\). We
can reduce this discrepancy by transferring goods of \(L\) to
\(\mathcal D-g\). The two values become
\(\tau_1(\mathcal D)+v_1(I)\) and \(\tau_1(\mathcal D)+\alpha-v_1(I)\).
Maximizing the smaller one makes agent~\(1\) willing, in the
sense of EFX, to take either bundle. This will let us offer
agent~\(2\) her preferred bundle in Section~\ref{w:capclose}.

\begin{lemma}\label{w:balancedI}
If \(\alpha>0\), some \(I\subseteq L\) gives a split
\(\mathcal D-g+I,L-I+g\) balanced for agent~\(1\), with
\[
 v_1(I)+\tau_1(I)<\alpha .
\]
In particular one can take any maximizer of the smaller
value to agent~\(1\) of the two bundles. The symmetric assertion holds
when \(\beta>0\).
\end{lemma}

\begin{proof}
At \(I=\varnothing\) the smaller value is \(\tau_1(\mathcal D)\) since
\(f_1+v_1(g)>\tau_1(\mathcal D)\). For a maximizer we have \(v_1(L-I+g)\ge \tau_1(\mathcal D)\),
so \(v_1(I)<\alpha\), with equality excluded by disjointness
from \(\mathcal D-g\). A deletion of \(L-I+g\) above \(v_1(\mathcal D-g+I)\)
cannot delete \(g\), since that leaves at most \(f_1\).
Moving the deleted good of \(L\) to \(I\) would increase the
minimum. Conversely, a deletion of \(\mathcal D-g+I\) above \(v_1(L-I+g)\)
requires \(I\ne\varnothing\). Each good of \(I\) is worth less
than \(v_1(g)\), while each good of \(\mathcal D-g\) is worth more. Thus we could
move a cheapest good of \(I\) to \(L-I+g\), again increasing
the minimum. This proves balance. If \(I\ne\varnothing\),
then \(\tau_1(\mathcal D)+\tau_1(I)=\tau_1(\mathcal D-g+I)<v_1(L-I+g)\) by balance and
genericity, yielding the claim. If \(I=\varnothing\), use
\(\alpha>0\).
\end{proof}

Even if a proposed transfer fails to give a completion, a partial
allocation can still tell us how much agent~\(2\) values a bundle.
In particular, suppose agent~\(3\) envies agent~\(2\) in a feasible
allocation and the bundle of agent~\(2\) is a minimal \(3\)-high
subset of \(\mathcal D-h+L\). We show that agent~\(2\) must have received
more than half of \(v_2(\mathcal D-h+L)=2f_2+\eta\). To prove this,
we first obtain the same bound from a comparison with a disjoint
subset of \(R+h\). That comparison will also be useful in
Section~\ref{w:onehigh}.

\begin{lemma}\label{w:capenvy}
Let \(Z\subseteq\mathcal D-h+L\) be minimal \(3\)-high, low for agent~\(1\)
and high for agent~\(2\). Write \(t=v_2(Z)-f_2\).
\begin{enumerate}[label=\textup{(\roman*)},nosep]
\item If there is a minimal \(3\)-high \(V\subseteq R+h\) with
\(v_1(V)>f_1\) and \(v_2(V)<v_2(Z)\), then \(2t>\eta\).
In particular, \(2t>\eta\) whenever \(v_2(R+h)<f_2\).
\item If in a feasible allocation agent~\(2\) holds \(Z\) and
agent~\(3\) envies her, then
\begin{equation}\label{w:capenvyeq}
 3t>\eta+v_2(R+h)-f_2,\qquad 2t>\eta .
\end{equation}
\end{enumerate}
\end{lemma}

\begin{proof}
For (i), suppose \(2t\le\eta\), and let
\(C=(\mathcal D-h+L)-Z\). Then
\[
 v_2(C)=f_2+\eta-t\ge v_2(Z).
\]
Fix \(Z\) for possible holders \(3,2\). The bundle \(V\) is
compatible with \(Z\) for agent~\(1\). Indeed \(v_1(V)>f_1>v_1(Z)\),
\(\tau_3(V)\le f_3<v_3(Z)\), and \(v_2(V)<v_2(Z)\).
If \(\tau_1(C)\le v_1(V)\), Lemma~\ref{w:capexception}
would imply \(v_2(C)<v_2(Z)\). Hence
\(v_1(C)\ge\tau_1(C)>v_1(V)\).
We can therefore apply Lemma~\ref{w:shift} at \(Z\) with
\(P=V,\ Q=C\). Here \(V\) is light, the threshold for agent~\(1\)
is \(f_1\), and \(v_1(C)>\tau_1(V)\). This yields
\[
 v_3(V)<\max\{f_3,\tau_3(Z)\}=f_3,
\]
contrary to the choice of \(V\).

Now suppose \(v_2(R+h)<f_2\).
Take any minimal \(3\)-high subset \(V\) of \(R+h\).
It contains \(h\), so the symmetric assertion of
Lemma~\ref{w:Ttest} gives \(\tau_1(V)>f_1\), since \(\tau_2(V)<\tau_2(\mathcal D)\).
Thus (i) applies.

For (ii), the bound \eqref{w:envyprices} on the envied agent gives
\[
 2f_2+\eta+v_2(R+h)=v_2(M)
 < 3v_2(Z)=3f_2+3t,
\]
proving the first inequality. If \(2t\le\eta\), then
\(v_2(R+h)-f_2<3t-\eta\le t\), so
\(v_2(R+h)<v_2(Z)<\tau_2(\mathcal D)\). As in (i), any minimal \(3\)-high
\(V\subseteq R+h\) has \(\tau_1(V)>f_1\).
Part~(i) now gives \(2t>\eta\), a contradiction.
\end{proof}

For later use, whenever \(Z\subseteq\mathcal D-h+L\) is minimal
\(3\)-high, low for agent~\(1\), and held by agent~\(2\) whom
agent~\(3\) envies in a feasible allocation, we have
\begin{equation}\label{w:edgebound}
 2(v_2(Z)-f_2)>\eta .
\end{equation}
Indeed \(Z\) then meets agent~\(2\)'s floor and cannot be \(L\),
so it is automatically \(2\)-high. Interchanging agents~\(1\)
and~\(2\) gives the corresponding bound inside \(\mathcal D-g+L\).

The same envy edge will also allow us to use the enlargement
lemma. Suppose agent~\(1\) receives \(Z=L-I+h\), a bundle that
only she values above her floor. The goods outside \(Z\) and \(R\)
are exactly \(\mathcal D-h+I\). If agent~\(2\) can take a minimal
\(3\)-high subset \(U\) of these goods as in the next lemma,
then \((Z,U,R)\) is feasible with the edge \(3\to2\).
Giving all unallocated goods to agent~\(1\) must violate EFX.
A subset of the offending deletion will give us a trigger for \(U\).

\begin{lemma}\label{w:sharedtrigger}
Let \(I\subseteq L\) and suppose \(Z=L-I+h\) is high for agent~\(1\)
and low for agents \(2\) and \(3\). Let \(U\subseteq\mathcal D-h+I\) be minimal
\(3\)-high, high for agent~\(2\) and low for agent~\(1\). Put
\(P=(\mathcal D+L)-U\) and \(t=v_2(U)-f_2\).
Then \((Z,U,R)\) is feasible with the edge \(3\to2\), and
\[
 v_1(M-U)>2v_1(Z),\qquad
 v_2(M-U)<2\max\{f_2,\tau_2(U)\},\qquad v_3(P)<f_3 .
\]
The bundle \(U\) satisfies \eqref{w:movehyp} for possible holders
\(2,3\) with agent~\(1\) third. It has a trigger \(W\subseteq P\)
such that
\[
 v_1(W)<f_1,\quad v_3(W)<f_3,\quad v_2(W)>v_2(U),\quad
 v_2(P-W)<v_2(h)+\eta-2t .
\]
Moreover, every \(U'\supseteq U\) with
\(v_1(U')<v_1(R+g)+\delta\) satisfies \(v_1(U')<f_1\).
\end{lemma}

\begin{proof}
The three bundles \(Z,U,R\) are disjoint. Agents~\(1\) and~\(2\)
each prefer their own bundle to both alternatives.
Agent~\(3\) values \(Z\) below
\(f_3\), and by minimality \(\tau_3(U)\le f_3<v_3(U)\).
This proves feasibility and the envy assertion.
By \eqref{w:envyprices}, the first two displayed bounds hold and
\(v_3(M-U)<2f_3\). Since \(M-U=P+R\), we have \(v_3(P)<f_3\).
These bounds give \eqref{w:movehyp} in the indicated order.

Now give \emph{all} of \(P\) to agent~\(1\). Since \(Z\subseteq P\),
she only gains. Agent~\(3\) values \(P\) below her floor, so the
only obstacle to completion is \(\tau_2(P)>v_2(U)\).
Take \(W\subseteq P\) inclusion-minimal with \(v_2(W)>v_2(U)\).
If \(v_1(W)\ge f_1\), then \((W,U,R)\) is feasible. In fact,
\(U,R\) are \(1\)-low, \(W\) is \(3\)-low, and
\(\tau_2(W)\le v_2(U)\). But this gives the two edges
\(2\to1\) and \(3\to2\), forbidden by Lemma~\ref{w:envy}.
Thus \(v_1(W)<f_1\), making \(W\) a trigger. Subtracting
\(v_2(W)>f_2+t\) from \(v_2(P)=f_2+v_2(h)+\eta-t\) gives the bound
on \(P-W\).

Finally \(v_1(M)=2f_1+v_1(R+g)+\delta\). The stated upper bound on
\(v_1(U')\) therefore implies \(v_1(M-U')>2f_1\), and
Lemma~\ref{w:move} yields \(v_1(U')<f_1\).
\end{proof}

\subsubsection{Who strongly envies agent 3 in the two proposed allocations}\label{w:optree}

We now determine which exchanges to consider in
Sections~\ref{w:smallcase}--\ref{w:onehigh}. We do so by identifying
which agent prevents each proposed completion.

Return to the two witnesses in \eqref{w:opsets} and give the
unallocated good to agent~\(3\) in each. In the first allocation
we ask whether agent~\(1\) strongly envies agent~\(3\), and in the
second we ask the same of agent~\(2\). The comparisons are
\[
\begin{array}{c@{\qquad}c@{\quad}c@{\quad}c}
 &\text{Value after deletion}& &\text{Value of own bundle}\\
 \text{Agent }1 &\tau_1(R+g)&\text{versus}&v_1(\mathcal D-g)\\
 \text{Agent }2 &\tau_2(R+h)&\text{versus}&v_2(\mathcal D-h).
\end{array}
\]
We call the deletion value \emph{large} if it exceeds the value
on the right and \emph{small} otherwise. Both comparisons are
strict by genericity. For instance, \(\mathcal D-g\) contains \(h\),
which no deletion of \(R+g\) contains.

A large deletion value means that the agent in that comparison
strongly envies agent~\(3\). A small deletion value means that
she satisfies EFX toward agent~\(3\). In the latter event, the
agent holding \(L\) must strongly envy agent~\(3\), since otherwise
the allocation would be a completion.

There are three possibilities up to interchanging agents \(1\)
and \(2\). Both values can be small, both can be large, or exactly
one can be large. The exchange in Section~\ref{w:smallcase} uses
the small value in the second comparison. What it needs from the
first comparison is a consequence that can also hold when the
first value is large. We therefore include some mixed cases in
the first part of the following proposition.

\begin{proposition}[Classification of the two omissions]\label{w:classification}
In the setting of Section~\ref{w:opnotation}, we can order agents
\(1\) and \(2\) and their corresponding omissions so that exactly
one of the following cases applies.
\begin{enumerate}[label=\textup{(\roman*)}]
\item \emph{Two small deletion values and certain mixed cases.}
We have
\begin{equation}\label{w:capcase}
 \tau_2(R+h)<\tau_2(\mathcal D),\qquad v_2(R+g)>f_2,\qquad
 \text{either }v_3(g)<v_3(h)\text{ or }v_2(R+h)>f_2 .
\end{equation}
\item \emph{Two large deletion values.} We have
\[
 \tau_1(R+g)>\tau_1(\mathcal D),\qquad
 \tau_2(R+h)>\tau_2(\mathcal D).
\]
In this case we choose the order so that \(v_3(g)>v_3(h)\).
\item \emph{The remaining mixed cases.} We have
\[
 \tau_1(R+g)>\tau_1(\mathcal D),\qquad
 \tau_2(R+h)<\tau_2(\mathcal D),
\]
and either \(v_2(R+g)<f_2\) or both
\(v_2(R+h)<f_2<v_2(R+g)\) and \(v_3(g)>v_3(h)\).
\end{enumerate}
\end{proposition}

\begin{proof}
Since \(g\ne h\), agent~\(3\) strictly prefers one of them.
Also, neither \(R+g\) nor \(R+h\) is worth exactly \(f_2\) to
agent~\(2\), since only \(L\) has that value.

If both deletion values are small, choose the order so that
\(v_3(g)<v_3(h)\). In the first witness, giving \(g\) to
agent~\(3\) must provoke strong envy from agent~\(2\). Thus
\(v_2(R+g)\ge\tau_2(R+g)>f_2\), as required in
\eqref{w:capcase}. If both values are large, we are in (ii).

In the mixed case, choose the unique order in which the second
value is small. If \(v_2(R+g)<f_2\), we are in (iii). Otherwise
the only way \eqref{w:capcase} can fail is if agent~\(3\) prefers
\(g\) to \(h\) and agent~\(2\) values \(R+h\) below her floor.
This is precisely the other possibility in (iii).
\end{proof}

Notice that in case~(iii) we always have \(v_2(R+h)<f_2\), since
\(v_2(h)<v_2(g)\). Sections~\ref{w:smallcase}, \ref{w:bothhigh},
and~\ref{w:onehigh} exclude cases~(i), (ii), and~(iii), respectively.
Each starts from the two witnesses in \eqref{w:opsets} and uses
only its own additional hypotheses.

\subsection{Giving \(g\) to agent 2 and part of \(L\) to agent 1}
\label{w:smallcase}

Our goal is to rule out case~(i) of
Proposition~\ref{w:classification}. We assume \eqref{w:capcase}
and show how an exchange between agents \(1\) and \(2\) leads
to a completion unless we reach a contradiction earlier.
The central idea is to use the witness omitting \(h\) to determine
where to place \(g\) in the other witness. We will keep \(R\) with
agent~\(3\), give \(g\) to agent~\(2\), and transfer a subset
\(F\subseteq L\) to agent~\(1\). This would give
\[
                   (\mathcal D-g+F,\ L-F+g,\ R).
\]
Each good added to \(F\) improves agent~\(1\)'s comparison with
agent~\(2\), but agent~\(2\) gives up value and agent~\(3\) may
come to envy agent~\(1\). We need a single transfer that works for all
three agents.

By \eqref{w:capcase}, \(v_2(R+g)>f_2\). Either \(R+h\) also
exceeds agent~\(2\)'s floor, or replacing \(h\) by \(g\) reduces
the value of a bundle to agent~\(3\). The argument uses this
alternative and the fact that agent~\(2\) satisfies EFX toward
\(R+h\) in the second proposed completion. It does not require
agent~\(1\) to satisfy EFX toward \(R+g\) in the first.

Section~\ref{w:capped} uses the obstruction at \(R+h\) to compare
the values of agents~\(2\) and~\(3\) on subsets of \(\mathcal D-h+L\).
Since \(g\in\mathcal D-h\), such subsets include every bundle
\(L-F+g\) we want to offer agent~\(2\). Section~\ref{w:capprices}
therefore translates these comparisons into bounds on \(F\).
Sections~\ref{w:capretainsection} and~\ref{w:capjoint} study
transfers involving \(h\) to obtain an additional bound from
agent~\(3\)'s EFX requirement. Section~\ref{w:capclose} combines
the bounds to choose \(F\) or derive an earlier contradiction.

Throughout Section~\ref{w:smallcase} we assume \eqref{w:capcase}
except in lemmas explicitly stated in the setting of
Section~\ref{w:opnotation}. Such lemmas use the common hypotheses
of Section~\ref{w:opposite} and the additional hypotheses stated
in each lemma. This distinction will allow us to use them again in
Sections~\ref{w:bothhigh} and~\ref{w:onehigh}.

\subsubsection{Why exceeding agent 3's floor outside \(R+h\) suffices for agent 2}\label{w:capped}

Our first objective is to show that
\emph{every \(3\)-high subset of \(\mathcal D-h+L\) is \(2\)-high}.
We will obtain this comparison by examining what agent~\(2\)
can receive when agent~\(3\) is offered a subset of \(R+h\)
that just exceeds her floor.

Fix \(E\subseteq R\) inclusion-maximal under \(v_3(E)<v_3(h)\) and put
\(V=R-E+h\). We keep this \(V\) for the comparisons in
Lemmas~\ref{w:capterminal}, \ref{w:capone}, and~\ref{w:capretain}.
Removing \(h\) leaves a subset of \(R\), and removing
any good of \(R-E\) makes the lost value at least \(v_3(h)\). Thus \(V\)
is minimal \(3\)-high. Moreover
\[
 \tau_2(V)\le\tau_2(R+h)<\tau_2(\mathcal D),\qquad \tau_1(V)>f_1
\]
by Lemma~\ref{w:Ttest}. In particular \(v_1(R+h)>f_1\).
Agent~\(2\) may value \(V\) above or below her floor.
If she values it below her floor, we can regard \(V\) as a bundle
for agents \(1\) and \(3\). Proving it terminal then bounds how much of
\(\mathcal D-h+L\) agent~\(2\) must value whenever another agent wants
part of it.

\begin{lemma}\label{w:capterminal}
If \(v_2(R+h)<f_2\), then \(R+h\) is terminal for agents~\(1\) and \(3\)
with agent~\(2\) third. Whenever \(v_2(V)<f_2\), the bundle \(V\)
is terminal in those roles and, for \(Z\subseteq \mathcal D-h+L\),
\begin{equation}\label{w:caphalf}
 v_3(Z)>f_3\quad\text{or}\quad v_1(Z)>\tau_1(V)
 \quad\Longrightarrow\quad 2v_2(Z)>2f_2+\eta .
\end{equation}
\end{lemma}

\begin{proof}
Suppose first that \(v_2(R+h)<f_2\).
By \eqref{w:capcase} we have \(v_3(g)<v_3(h)\). We show that \(R+h\) has
no trigger. Working with the entire bundle \(R+h\) lets us use
the fact that its complement is exactly \(\mathcal D-h+L\).
The hypotheses \eqref{w:movehyp} for possible holders \(1,3\)
follow from
\[
 v_2(\mathcal D-h+L)=2f_2+\eta,\qquad
 v_1(\mathcal D-h+L)<2f_1,\qquad v_3(\mathcal D-h+L)<2f_3 .
\]
Suppose \(R+h\) has a trigger. Apply Lemma~\ref{w:move} with the
bundle itself as enlargement. In particular there is a
\(W\subseteq\mathcal D-h+L\) satisfying
\[
 v_2(W)<f_2,\qquad v_1(W)>v_1(R+h).
\]
Put \(Z=(\mathcal D-h+L)-W\), so \(v_2(Z)>\tau_2(\mathcal D)\) and \(v_1(Z)<f_1\).
If \(\tau_3(Z)\le v_3(R+h)\), then \(Z\) is compatible with
\(R+h\) for agent~\(2\). Since \(v_2(W)<v_2(Z)\),
Lemma~\ref{w:capexception} would give \(v_1(W)<v_1(R+h)\).
Thus \(\tau_3(Z)>f_3+v_3(h)\). Since \(Z\) and \(W\)
partition \(\mathcal D-h+L\), it follows that
\[
 v_3(W)<v_3(\mathcal D+L)-f_3-2v_3(h),\qquad v_3(W+h)<f_3 .
\]

If \(g\in W\), both \(Z\) and \(R+g\) are high for agents \(2\) and \(3\),
since \(v_2(R+g)>f_2\). For agent~\(1\), \(W-g+h\) is compatible with both.
Indeed
\[
 v_1(W-g+h)>v_1(W)>v_1(R+h)>v_1(R+g),\qquad v_1(Z)<f_1.
\]
Also \(v_2(W-g+h)<v_2(W)<f_2\) by \(v_2(g)>v_2(h)\), and
\(v_3(W-g+h)<f_3\). This contradicts Lemma~\ref{w:capexception}
in both directions. Hence \(g\in Z\). With \(F=Z-g\), we have
\[
 v_3(F)>f_3+v_3(h)-v_3(g),\qquad
 v_1(F)=v_1(\mathcal D-g-h+L)-v_1(W)<f_1+\delta-2v_1(h)+f_1-v_1(R) .
\]
Here \(F,W\) partition \(\mathcal D-g-h+L\). We now distinguish the signs of
\(d\), according to whether agent~\(1\) values \(R+g\) above
or below \(\tau_1(\mathcal D)\).

\emph{Case \(d>0\).}
Since \(v_1(R+g)-f_1>\delta\) and \(v_1(h)>v_1(g)\), we have \(v_1(R+h)-f_1>\delta\).
Thus \(v_1(F+h)<f_1\), whereas
\(v_3(F+h)>f_3+2v_3(h)-v_3(g)>f_3+v_3(g)\). Fix \(R+g\) for agents \(2\) and \(3\),
both of whom value it above their floors. Agent~\(1\) prefers
\(W\) to \(R+g\) and \(F+h\), and \(W\) is low for agents \(2\) and \(3\).
Lemma~\ref{w:capexception} now gives
\(v_3(F+h)<v_3(R+g)=f_3+v_3(g)\), a contradiction.

\emph{Case \(d<0\).}
Trim \(R+g\) to a minimal \(3\)-high subset \(U=R-E_g+g\)
by taking \(E_g\subseteq R\) maximal under \(v_3(E_g)<v_3(g)\).
Since \(v_1(R+g)<\tau_1(\mathcal D)\), Lemma~\ref{w:Ttest} gives
\(\tau_2(U)>f_2\). Also \(v_3(E_g)<v_3(g)<v_3(h)\). Thus the symmetric
assertion of that lemma and \(\tau_2(R+h)<\tau_2(\mathcal D)\) imply
\(v_1(R-E_g+h)>f_1\), or \(v_1(E_g)<v_1(R+h)-f_1\). It follows that
\[
 v_1(F+E_g)<f_1+\delta-v_1(h)<f_1,\qquad v_3(F+E_g)>f_3 .
\]
If \(F+E_g\) met agent~\(2\)'s floor, then both \(U,F+E_g\)
would meet the floors of \(2,3\). Agent~\(1\) on \(W\) prefers
\(W\) to both, and \(W\) is low for agents \(2\) and \(3\). This is impossible
by Lemma~\ref{w:capexception} in both directions.
Thus \(v_2(F+E_g)<f_2\).

Consider the partition \((W+h,U,F+E_g)\). Agent~\(1\) prefers
her own bundle to both alternatives. Agent~\(3\) does not envy
agent~\(1\) and satisfies EFX toward \(U\) by its minimality.
Agent~\(2\) meets her floor and values \(F+E_g\) below that
floor. Since this is not a completion,
\(\tau_2(W+h)>v_2(U)\). Take \(W'\subseteq W+h\) minimal
above \(v_2(U)\) for agent~\(2\) and let \(I=(W+h)-W'\).
As \(v_2(W)<f_2<v_2(W')\), we have \(v_2(I)<v_2(h)\).
Every good in \(\mathcal D\) is worth at least \(v_2(h)\)
to agent~\(2\), so \(I\subseteq W\cap L\).

We claim \(v_1(I)<v_1(h)\). Equality would identify \(I\) with \(h\).
Suppose \(v_1(I)>v_1(h)\). Then \(v_1(\mathcal D-g-h+I)>\tau_1(\mathcal D)\) and \(v_2(\mathcal D-g-h+I)<f_2\).
If \(v_3(\mathcal D-g-h+I)>f_3\), then \(v_3(I)>f_3-v_3(\mathcal D-g-h)\), giving
\(v_3(L-I+g)<f_3\). The bundle \(L-I+g\) is also \(1\)-low
and \(2\)-high by \(v_1(I)>v_1(h)>v_1(g)\) and \(v_2(I)<v_2(h)<v_2(g)\).
Thus \(L-I+g\) is compatible with both \(\mathcal D-g-h+I\) and \(R+h\)
for agent~\(2\), with possible holders \(1,3\). Lemma~\ref{w:capexception}
in both directions excludes this. Hence \(v_3(\mathcal D-g-h+I)<f_3\).

Now fix \(U\) for agents \(2\) and \(3\) and give \(\mathcal D-g-h+I\) to agent~\(1\).
She prefers it to \(U\), since \(v_1(U)<\tau_1(\mathcal D)\), and to \(L-I+h\),
since \(v_1(I)>v_1(h)\). The other agents value \(\mathcal D-g-h+I\) below their
floors. Lemma~\ref{w:capexception} implies \(v_2(L-I+h)<v_2(U)\).
But
\[
 v_2(L-I+h)=f_2+v_2(h)-v_2(I)>v_2(W)+v_2(h)-v_2(I)=v_2(W')>v_2(U).
\]
This proves the claim.

Consequently \(v_1(W')>v_1(W)>v_1(U)\). At \(W'\) with
possible holders \(2,1\), apply Lemma~\ref{w:shift} to
\(P=U\), \(Q=F+E_g\). Indeed \(U\) is light, as
\(v_2(U)<v_2(W')\) and \(v_1(U)<v_1(W')\).
Agent~\(3\)'s threshold is \(f_3\) since \(v_3(W')<f_3\),
and \(v_3(Q)>f_3\ge\tau_3(U)\). We obtain
\(v_2(U)<\max\{f_2,\tau_2(W')\}\le v_2(U)\) by the choice
of \(W'\). This contradiction proves terminality of \(R+h\)
when \(v_2(R+h)<f_2\).

We now turn to \(V\), assuming only \(v_2(V)<f_2\) in addition
to \eqref{w:capcase}. The partition
\(M-V=L+(\mathcal D-h+E)\) has both sides worth at least \(f_2\)
to agent~\(2\), and \(L\) is light for possible holders \(1,3\)
of \(V\). Lemma~\ref{w:balance} gives the two upper bounds of
\eqref{w:movehyp}, and \(v_2(M-V)\ge2f_2+\eta\).
If \(V\) had a trigger, Lemma~\ref{w:move} would apply to
\(R+h\), since \(v_2(M-(R+h))=2f_2+\eta\).
It would give \(v_2(R+h)<f_2\) and
a trigger at \(R+h\), contradicting the terminality just proved. Thus \(V\) is terminal.
Finally \eqref{w:halftest} applies with
\(\tau_1(V)>f_1\) and \(\tau_3(V)\le f_3\). For either hypothesis
in \eqref{w:caphalf}, it gives \(2v_2(Z)>v_2(M-V)\ge2f_2+\eta\).
\end{proof}

If \(v_2(V)>f_2\), we can use \(V\) as a bundle for agent~\(2\)
as well. The next lemma obtains two comparisons valid on either
side of \(f_2\). The first constrains every \(3\)-high subset
of \(\mathcal D-h+L\), while the second lets us find triggers for certain
bundles high for agents~\(1\) and~\(2\). Those triggers will be needed in
Lemma~\ref{w:capJlarge}.

\begin{lemma}\label{w:capone}
For every \(Z\subseteq \mathcal D-h+L\),
\begin{equation}\label{w:caponeeq}
 \begin{aligned}
 v_3(Z)>f_3&\quad\Longrightarrow\quad v_2(Z)>f_2,\\
 v_3(Z)<f_3,\quad v_2(Z)<f_2&\quad\Longrightarrow\quad v_1(Z)<\tau_1(V) .
 \end{aligned}
\end{equation}
Furthermore, if \(Z\subseteq \mathcal D-h+L\) is high for agents~\(1\) and \(2\) and low
for agent~\(3\), with \(v_3(\mathcal D+L-Z)>f_3\), then it has a trigger for
agents~\(1\) and \(2\) with agent~\(3\) third.
\end{lemma}

\begin{proof}
For \(v_2(V)<f_2\), both implications follow from
\eqref{w:caphalf}, since a set disjoint from \(V\) cannot have
value to agent~\(1\) equal to \(\tau_1(V)>f_1\). Thus for the two
implications assume \(v_2(V)>f_2\). Equality is impossible
because \(V\ne L\).

\emph{First implication.} Suppose the assertion fails.
A \(3\)-high \(Z\subseteq\mathcal D-h+L\) with \(v_2(Z)\le f_2\)
is distinct from \(L\), so \(v_2(Z)<f_2\). Shrink it to a
minimal \(3\)-high subset and keep its name.
The bundle \(Q=\mathcal D-h+L-Z\) satisfies \(v_2(Q)>\tau_2(\mathcal D),\ v_3(Q)<f_3\).
If \(v_1(Z)>f_1\), then \(v_1(Q)<f_1\) by the total on \(\mathcal D-h+L\),
so \(Z,V\) are high for agents~\(1\) and \(3\). For agent~\(2\),
\(Q\) is compatible with both, contradicting
Lemma~\ref{w:capexception} in both directions. If \(v_1(Q)>f_1\), apply that lemma in both
directions at \(Q,V\) shared by agents~\(1\) and \(2\) with agent~\(3\) on \(Z\),
using \(\tau_3(V)\le f_3\). Thus \(Z,Q\) are both \(1\)-low.
Now \(V,Q,Z\) is feasible since \(\tau_2(V)<\tau_2(\mathcal D)\) and
\(\tau_3(V)\le f_3\). Either agent~\(3\) witnesses toward \(V\)
or she envies agent~\(1\). The first outcome contradicts the fixed
floor identities, since the common bundle would be \(V\ne L\).
In the second, \eqref{w:envyprices} requires the remaining
agent~\(2\) to value \(V\) below \(f_2\), also impossible.

\emph{Second implication.}
Suppose \(Z\) is low for agents \(2\) and \(3\) and \(v_1(Z)\ge\tau_1(V)\).
Again equality is impossible by disjointness, so
\(v_1(Z)>\tau_1(V)\). Put \(Q=\mathcal D-h+L-Z\), so \(v_1(Q)<f_1\)
and \(v_2(Q)>\tau_2(\mathcal D)\). If \(v_3(Q)>f_3\), compare \(Q,V\) for agents~\(2\) and \(3\)
with agent~\(1\) on \(Z\) by Lemma~\ref{w:capexception} in both directions.
Hence \(v_3(Q)<f_3\). The triple \(Z,Q,V\) is now feasible,
with agent~\(1\) witnessing toward \(V\) or agent~\(1\) envying agent~\(3\)
despite \(v_2(V)>f_2\). The first option is excluded by the
floor identities and the second by \eqref{w:envyprices}.

\emph{Existence of a trigger.}
This last part applies regardless of \(v_2(V)\).
Take \(Z'\subseteq Z\) minimal high
for agents~\(1\) and \(2\). At \(Z'\), the exterior split \(R,\mathcal D+L-Z'\)
for agent~\(3\) reaches \(f_3\) on both sides with \(R\) light.
Thus \eqref{w:movehyp} holds by Lemma~\ref{w:balance}
and \(v_3(\mathcal D+L-Z')>f_3\). A \(v_1\)-best deletion of \(V\)
outside \(Z'\) is high for agent~\(1\) and low for agent~\(3\).
Indeed it cannot equal \(R\), since \(v_1(R)<f_1\).
If \(Z'\) is terminal, Lemma~\ref{w:terminalcase} gives
\(\tau_1(Z')>\tau_1(V)\). A \(v_1\)-best deletion of \(Z'\)
then has value to agent~\(2\) below \(f_2\) by minimality, since a tie at
\(f_2\) would identify the deletion with \(L\), which has value to agent~\(1\) only \(f_1\). This contradicts the second implication
of \eqref{w:caponeeq}. Hence \(Z'\) has a trigger,
and so does \(Z\) by Lemma~\ref{w:move} since \(v_3(M-Z)>2f_3\).
\end{proof}

\subsubsection{What agents 1 and 2 can give up from \(L\) in exchange for \(g\)}\label{w:capprices}

For \(F\subseteq L\), the inequality \(v_3(F)<v_3(L+g)-f_3\)
means exactly that \(L-F+g\) is \(3\)-high.
We will show in case~(i) that every such \(F\) satisfies both
\(v_1(F)<\alpha\) and \(v_2(F)<v_2(g)\). In other words, even after
returning \(F\), the bundle \(L-F+g\) is worth more than \(\tau_1(\mathcal D)\)
to agent~\(1\) and more than \(f_2\) to agent~\(2\).

The next three lemmas separate the ingredients of this argument.
All are stated in the setting of Section~\ref{w:opnotation}
so they may also be used in the other cases.
First take \(F\) maximal under agent~\(3\)'s bound. This makes
\(L-F+g\) minimal \(3\)-high. If agent~\(2\) values it above
her floor, assigning it to her produces precisely the margin
\eqref{w:edgebound} whenever \(L-F+g\) is \(1\)-low.

\begin{lemma}\label{w:capmaximalF}
In the setting of Section~\ref{w:opnotation},
let \(F\subseteq L\) be maximal under \(v_3(F)<v_3(L+g)-f_3\).
If \(v_2(F)<v_2(g)\), then \(v_1(F)<\alpha\).
\end{lemma}

\begin{proof}
The set \(A=L-F+g\subseteq \mathcal D-h+L\) is minimal \(3\)-high
and \(v_2(A)>f_2\). Indeed, deleting \(g\) leaves a subset
of \(L\), while any other deletion would enlarge \(F\).
Equality \(v_1(F)=v_1(g)\) is excluded because \(g\notin L\).
If \(v_1(F)>v_1(g)\), then \(v_1(A)<f_1\), and \(\mathcal D-g,A,R\) is feasible
with agent~\(3\) envying agent~\(2\). By \eqref{w:edgebound},
\[
 2v_2(A)>2f_2+\eta=v_2(\mathcal D-h+L),\qquad v_2(\mathcal D-g-h+F)<v_2(A).
\]

The second inequality follows by subtracting \(v_2(A)\),
since \(\mathcal D-h+L=A+(\mathcal D-g-h+F)\). We will use it to ensure that
a subset of \(\mathcal D-g+F\) worth more than \(A\) to agent~\(2\)
must contain all of \(\mathcal D-g\).

Choose \(F_0\subseteq F\) minimal with \(v_3(\mathcal D-g+F_0)>f_3\)
if such a set exists, and take \(F_0=F\) otherwise.
Then \(\tau_3(\mathcal D-g+F_0)<f_3\). Deleting a good of \(\mathcal D-g\) removes
more than \(v_3(\mathcal D)-f_3\) while \(v_3(F)<v_3(g)\), and any deletion from
\(F_0\) is covered by minimality or the absence of a \(3\)-high
bundle of this form.

Any subset of \(\mathcal D-g+F_0\) above \(v_2(A)\) for agent~\(2\) contains
all of \(\mathcal D-g\), since \(h\) is cheapest for agent~\(2\) in \(\mathcal D-g\) and
\(v_2(\mathcal D-g-h+F)<v_2(A)\). A minimal such subset \(P\) would give
\(P,A,R\) feasible with agent~\(2\) envying agent~\(1\) and agent~\(3\) envying
agent~\(2\). Therefore \(v_2(\mathcal D-g+F_0)<v_2(A)\) and \(\mathcal D-g+F_0,A,R\)
is feasible. Either agent~\(3\) envies both other agents, or
\(F_0=F\) and the triple is complete. This contradiction
gives \(v_1(F)<v_1(g)\), so Lemma~\ref{w:prelim} gives
\(v_1(F)<\alpha\).
\end{proof}

The preceding lemma applies to maximal subsets. Its conclusion
passes to smaller subsets once \(v_2(F)<v_2(g)\) is known for each
maximal choice. This is where we use the first implication in
\eqref{w:caponeeq} in case~(i).

\begin{lemma}\label{w:caplow}
In the setting of Section~\ref{w:opnotation}, suppose every
\(3\)-high subset of \(\mathcal D-h+L\) is \(2\)-high.
We have \(\alpha>0\) and, for \(F\subseteq L\),
\begin{equation}\label{w:caploweq}
 v_3(F)<v_3(L+g)-f_3\quad\Longrightarrow\quad v_1(F)<\alpha,\qquad v_2(F)<v_2(g) .
\end{equation}
\end{lemma}

\begin{proof}
If \(v_3(L+g)<f_3\), the implication is vacuous. In this case
the complete allocation \((\mathcal D-g,L+g,R)\) forces \(\tau_1(L+g)>\tau_1(\mathcal D)\),
giving \(\alpha>0\). We cannot have \(v_3(L+g)=f_3\) since
\(L+g\ne R\). Thus suppose \(v_3(L+g)>f_3\). Extend \(F\) maximally
under \(v_3(F)<v_3(L+g)-f_3\) and keep its name. Then
\(A=L-F+g\subseteq \mathcal D-h+L\) is minimal \(3\)-high, so
\(v_2(A)>f_2\) by hypothesis, giving \(v_2(F)<v_2(g)\).
Lemma~\ref{w:capmaximalF} gives \(v_1(F)<\alpha\).
Both bounds pass to subsets and \(\alpha>0\) follows by
starting with the empty set.
\end{proof}

In case~(i), Lemma~\ref{w:capone} verifies the hypothesis of
Lemma~\ref{w:caplow}, so \eqref{w:caploweq} is now available.
In case~(iii), that hypothesis need not be available.
Proposition~\ref{w:oneprice} will establish \eqref{w:caploweq}
there by a different argument. The following lemma requires only
the bound itself in addition to the common hypotheses.

To see how the bound will be used, take \(J\subseteq L\) worth
more than \(g\) to agent~\(1\). It must already satisfy
\(v_3(J)>v_3(L+g)-f_3\) by \eqref{w:caploweq} and genericity. If \(J\)
also has sufficiently small value to agent~\(2\), we need it to be worth
\emph{more than \(g\) itself} to agent~\(3\). The extra term in
\eqref{w:Cthresholdprice} will also allow us to replace a good
of \(\mathcal D-g\) by \(J\).

\begin{lemma}\label{w:Cthreshold}
In the setting of Section~\ref{w:opnotation}, assume
\eqref{w:caploweq} holds for all \(F\subseteq L\).
If \(J\subseteq L\) satisfies
\[
 v_1(J)>v_1(g),\qquad v_2(J)<v_2(h),\qquad
 2v_2(J)<v_2(g)+f_2-v_2(R),
\]
then
\begin{equation}\label{w:Cthresholdprice}
 v_3(J)>f_3-v_3(\mathcal D-g)+\min_{k\in\mathcal D-g}v_3(k)>v_3(g).
\end{equation}
\end{lemma}

\begin{proof}
Assume the three hypotheses on \(J\). The bundle \(A=L-J+g\)
is low for agent~\(1\), high for agent~\(2\), and low for agent~\(3\) by
\eqref{w:caploweq}, since \(v_1(J)>v_1(g)>\alpha\).
Suppose \(v_3(J)\le f_3-v_3(\mathcal D-g)+\min_{k\in \mathcal D-g}v_3(k)\).
Take \(J_0\subseteq J\) minimal with \(v_3(\mathcal D-g+J_0)>f_3\)
if possible, and let \(J_0=J\) otherwise.
Then \(\tau_3(\mathcal D-g+J_0)<f_3\) by the assumed upper bound for
deletions from \(\mathcal D-g\), and minimality or the choice of \(J_0\)
for deletions from \(J_0\). No deletion can equal \(R\).

We examine \((\mathcal D-g+J_0,A,R)\). Agent~\(1\) strictly prefers
\(\mathcal D-g+J_0\) to the other two bundles. Agent~\(3\) satisfies EFX
toward both. We consider whether agent~\(2\) envies agent~\(1\).

If \(v_2(\mathcal D-g+J_0)>v_2(A)\), take \(W\subseteq \mathcal D-g+J_0\) minimal
above \(v_2(A)\) for agent~\(2\). It contains \(\mathcal D-g\), since removing
even the cheapest good \(h\) of \(\mathcal D-g\) leaves at most
\(v_2(\mathcal D-g-h+J)<v_2(A)\), using \(2v_2(J)<2v_2(h)<2v_2(g)-\eta\).
Then \(W,A,R\) is feasible with agent~\(2\) envying agent~\(1\).

By \eqref{w:envyprices} the remaining agent~\(3\) satisfies
\(v_3(M-W)>2f_3\). Since
\[
 v_3(M-W)=f_3+v_3(L+g)-v_3(W-(\mathcal D-g)),
\]
we get \(v_3(W-(\mathcal D-g))<v_3(L+g)-f_3\). Extend \(W-(\mathcal D-g)\) to \(J'\subseteq L\)
maximal under this last bound. Now \(L-J'+g\) is minimal
\(3\)-high and high for agents~\(1\) and \(2\) by \eqref{w:caploweq}.
It is disjoint from \(W\), which is also high for agents~\(1\) and \(2\).
Applying Lemma~\ref{w:capexception} in both directions with agent~\(3\)
on \(R\) gives a contradiction.

Thus \(v_2(\mathcal D-g+J_0)<v_2(A)\), so \(\mathcal D-g+J_0,A,R\) is feasible.
If \(v_3(\mathcal D-g+J_0)<f_3\), then \(J_0=J\) and this is complete.

Otherwise agent~\(3\) envies agent~\(1\). Applying
\eqref{w:envyprices} to agent~\(2\), who is uninvolved in this edge, gives
\(v_2(A)+v_2(R+J-J_0)>2v_2(A)\), or
\(2v_2(J)>v_2(g)+f_2-v_2(R)+v_2(J_0)\). This contradicts the hypothesis,
proving the first bound. Every good of \(\mathcal D-g\) has value to agent~\(3\)
more than \(v_3(\mathcal D)-f_3\), proving the second.
\end{proof}

\subsubsection{When a bundle for agent 3 must contain all of \texorpdfstring{\(\mathcal D-h\)}{D-h}}
\label{w:capretainsection}

We will need to know how much we must add to \(\mathcal D-h\) for
agent~\(1\) to meet her floor. By \eqref{w:oprelations} the
shortfall is positive. Write
\[
 G=f_1-v_1(\mathcal D-h).
\]
Since the two bundles in \eqref{w:opsets} differ only in \(g,h\),
we have \(v_1(h)-v_1(g)=v_1(\mathcal D-g)-v_1(\mathcal D-h)=\delta+G\).

We have bounded the value that can be removed from \(L+g\)
while keeping agent~\(3\) above her floor. We now consider a
different exchange, giving \(Z=L-I+h\) to agent~\(1\) and leaving
\(\mathcal D-h+I\) outside \(Z\) and \(R\). The conditions in
\eqref{w:retainI} mean that \(v_1(Z)>f_1+v_1(h)-\alpha\),
\(v_2(Z)<f_2\) and \(v_3(Z)<f_3\). In case~(i) we will show
that every \(3\)-high subset of \(\mathcal D-h+I\) must contain the
\emph{entire} bundle \(\mathcal D-h\). In particular,
Lemma~\ref{w:capretain} will rule out any such \(I\) satisfying
the bound on a balanced transfer in Lemma~\ref{w:balancedI}.

We first prove a reduction valid also in Section~\ref{w:bothhigh}.
If even one good of \(\mathcal D-h\) can be omitted, the only possible
omission from \(\mathcal D-h\) is \(g\). This also forces \(v_3(g)<v_3(h)\)
and produces another \(3\)-high bundle with less than half of
\(v_2(\mathcal D-h+L)\). Those consequences will rule out the omission
in the cases where we need the full containment.

\begin{lemma}\label{w:capretainreduction}
In the setting of Section~\ref{w:opnotation}, suppose
\(v_2(R+g)>f_2\) and every \(3\)-high subset of \(\mathcal D-h+L\) is
\(2\)-high. Let \(I\subseteq L\) satisfy
\begin{equation}\label{w:retainI}
 v_1(I)<\alpha,\qquad v_2(I)>v_2(h),\qquad v_3(I)>v_3(L+h)-f_3 .
\end{equation}
If a minimal \(3\)-high \(U\subseteq \mathcal D-h+I\) omits a good of
\(\mathcal D-h\), then \(U=\mathcal D-g-h+I'\) with \(I'\subseteq I\), and \(v_3(g)<v_3(h)\).
Furthermore, writing \(t=v_2(U)-f_2\), we have
\[
 3t>\eta+v_2(R+h)-f_2,\qquad 2t>\eta,\qquad
 v_3(I')>f_3-v_3(\mathcal D-g-h) ,
\]
and there is a \(3\)-high subset of \(\mathcal D-h+L\) of value to agent~\(2\)
less than \(f_2+\eta-t\).
\end{lemma}

\begin{proof}
The hypotheses give \eqref{w:caploweq} by Lemma~\ref{w:caplow},
so Lemma~\ref{w:Cthreshold} is available. Write
\(U=\mathcal D-h-D_0+I'\) with \(\varnothing\ne D_0\subseteq \mathcal D-h,\ I'\subseteq I\).
Then \(v_1(U)<f_1\), since the removed goods are worth at least \(v_1(g)\)
for agent~\(1\), and \(v_2(U)=f_2+t>f_2\) by hypothesis.
The bundle \(Z=L-I+h\) is high for agent~\(1\) and low for agents~\(2\) and \(3\).

Apply Lemma~\ref{w:sharedtrigger} to \(Z,U\). The edge
\(3\to2\) gives \(3t>\eta+v_2(R+h)-f_2\) and \(2t>\eta\)
by \eqref{w:capenvyeq}. With \(P=(\mathcal D+L)-U\),
that lemma also gives \(v_3(P)<f_3\) and a trigger
\(W\subseteq P\) with \(v_1(W)<f_1\) and
\[
 v_2(J)<v_2(h)+\eta-2t<v_2(h),\qquad J=P-W .
\]
Since \(h\) is cheapest for agent~\(2\) in \(\mathcal D\),
the remainder \(J\) contains none of \(\mathcal D\), so
\(J\subseteq L-I'\). Also \(P=(L-I')+h+D_0\).
Subtracting \(v_1(W)<f_1\) from \(v_1(P)\), and using
\(v_1(I')<\alpha<v_1(g)\le v_1(D_0)\), gives the first of the
following two bounds.
\[
 v_1(J)>v_1(h)+v_1(D_0)-v_1(I')>v_1(g),\qquad 2v_2(J)<v_2(g)+f_2-v_2(R) .
\]
For the latter inequality, when \(v_2(R+h)>f_2\) we have
\(2v_2(J)<2(v_2(h)+\eta+2(f_2-v_2(R)))/3<v_2(g)+f_2-v_2(R)\) by
\(3t>\eta+v_2(R+h)-f_2\). When \(v_2(R+h)<f_2\) use \(v_2(J)<v_2(h)\).
Thus \eqref{w:Cthresholdprice} applies.

\emph{Identify the omitted goods.}
If \(g\notin D_0\), the bundle \(U-g+J\) is high for agent~\(3\) by
\(v_3(J)>v_3(g)\) but low for agent~\(2\), since
\[
 v_2(U-g+J)<f_2+t-v_2(g)+v_2(h)+\eta-2t<f_2 .
\]
This contradicts the hypothesis on \(\mathcal D-h+L\). Hence \(g\in D_0\).
If \(D_0\ne\{g\}\), put \(P'=P-g\).
Then \(v_1(P')>f_1+v_1(h)\), since \(P'\) contains \(h,L-I'\)
and another good of \(\mathcal D\) worth more than \(v_1(g)>v_1(I')\).
Also \(v_2(P')=f_2+v_2(h)+\eta-t-v_2(g)<f_2\), and \(v_3(P')<f_3\).
The two disjoint bundles \(U,R+g\) are high for agents~\(2\) and \(3\) by
\(v_2(R+g)>f_2\). They are covered in full by agent~\(1\) on \(P'\),
a contradiction by Lemma~\ref{w:capexception} in both directions.

\emph{Construct a \(3\)-high set of small value to agent~\(2\).}
Thus \(D_0=\{g\}\) and \(U=\mathcal D-g-h+I'\).
Since \(v_2(\mathcal D-g-h+J)<f_2\) by \(v_2(J)<v_2(h)\), the same hypothesis gives
\(v_3(\mathcal D-g-h+J)<f_3\), that is \(v_3(J)<f_3-v_3(\mathcal D-g-h)\).
Together with \eqref{w:Cthresholdprice} this yields
\(\min_{k\in \mathcal D-g}v_3(k)<v_3(h)\), attained at some \(k\in \mathcal D-g-h\),
and \(v_3(J)>v_3(k)\). So \(U-k+J\subseteq \mathcal D-h+L\) is \(3\)-high,
with
\[
 v_2(U-k+J)<f_2+t-v_2(h)+v_2(h)+\eta-2t=f_2+\eta-t<f_2+\eta/2 .
\]
Also \(v_3(I')>f_3-v_3(\mathcal D-g-h)\) by \(v_3(\mathcal D-g-h+I')>f_3\).
The conclusion \(D_0=\{g\}\) holds for every such minimal
\(U\). If \(v_3(k)\le v_3(g)\), then \(U-k+g\) would still be
\(3\)-high and would contain a minimal \(3\)-high subset
omitting \(k\in \mathcal D-g-h\), a contradiction. Thus \(v_3(g)<v_3(k)<v_3(h)\).
\end{proof}

In case~(i) we can now exclude the remaining possibility
\(U=\mathcal D-g-h+I'\). The main difficulty is that Lemma~\ref{w:capterminal}
directly rules out this low value to agent~\(2\) only when agent~\(2\)
values \(V\) below her floor. In the other case a balancing
argument first bounds \(v_2(V)\) from above. We can then recover
the required lower bound for every \(3\)-high subset of
\(\mathcal D-h+L\).

\begin{lemma}\label{w:capretain}
Under \eqref{w:capcase}, suppose \(I\subseteq L\) satisfies
\eqref{w:retainI}. Then every \(3\)-high subset of \(\mathcal D-h+I\)
contains \(\mathcal D-h\). In particular no such \(I\) can have
\(v_1(I)+\tau_1(I)<\alpha\).
\end{lemma}

\begin{proof}
Suppose a minimal \(3\)-high \(U\subseteq \mathcal D-h+I\) omits a
good of \(\mathcal D-h\). By Lemma~\ref{w:capone},
Lemma~\ref{w:capretainreduction} applies. Write \(U=\mathcal D-g-h+I'\)
and \(t=v_2(U)-f_2\) as there, and take a \(3\)-high bundle
\(W_0\subseteq \mathcal D-h+L\) with \(v_2(W_0)<f_2+\eta-t<f_2+\eta/2\).
This contradicts \eqref{w:caphalf} when \(v_2(V)<f_2\),
and \eqref{w:caponeeq} when \(t\ge\eta\).

It remains to consider \(v_2(V)>f_2,\ t<\eta\).
We have \(v_3(I')>f_3-v_3(\mathcal D-g-h)>v_3(g)\) since \(v_3(U)>f_3\).
Thus \(C=L-I'+g\) is low for agent~\(3\) and high for agents~\(1\) and \(2\),
with \(v_2(C)=f_2+\eta-t\). Balance outside \(C\) for agent~\(3\),
starting from \(R,U+h\) with \(R\) light.
Lemma~\ref{w:balance} yields
\[
 f_2+t+v_2(R+h)=v_2(M-C)<2v_2(C)=2f_2+2\eta-2t .
\]
Combining with \(3t>\eta+v_2(R+h)-f_2\) gives
\(2(v_2(R+h)-f_2)<\eta\). Hence \(f_2<v_2(V)\le v_2(R+h)<f_2+\eta/2\).

We now show that every \(3\)-high bundle of \(\mathcal D-h+L\) has value to agent~\(2\) more than \(f_2+\eta/2\).
Otherwise take one, \(Z'\), minimal \(3\)-high with
\(v_2(Z')\le f_2+\eta/2\), and put \(Q=\mathcal D-h+L-Z'\).
By \eqref{w:caponeeq} we have \(v_2(Z')>f_2\).
Also \(v_2(Q)\ge f_2+\eta/2>v_2(V)\) and \(v_3(Q)<f_3\).
Neither \(Z'\) nor \(Q\) can be \(L\), since both are \(2\)-high.
Thus neither gives agent~\(1\) exactly \(f_1\).
If \(v_1(Z')>f_1\), use Lemma~\ref{w:capexception} in both directions
at \(Z',V\) with agent~\(2\) on \(Q\), since \(v_1(Q)<f_1\)
and \(v_2(Q)\ge v_2(Z')\). Thus \(v_1(Z')<f_1\).
If \(v_2(Z')>v_2(V)\), the first assertion of
Lemma~\ref{w:capenvy} gives the desired contradiction.
Otherwise \(v_2(Z')<v_2(V)\), so \(v_1(Q)>f_1\) is excluded
by Lemma~\ref{w:capexception} in both directions at \(Q,V\) with agent~\(3\)
on \(Z'\), because \(v_2(Z')<v_2(V)<v_2(Q)\). Thus \(v_1(Q)<f_1\)
and \(V,Q,Z'\) is feasible. It gives agent~\(3\) witnessing toward
\(V\) or agent~\(3\) envying agent~\(1\) despite \(v_2(V)>f_2\).
This proves the claimed bound and excludes \(W_0\).
The containment assertion follows.

Finally suppose \(v_1(I)+\tau_1(I)<\alpha\) under
\eqref{w:retainI}. Put \(Z=L-I+h\). Then \(I\ne\varnothing\) by
\(v_2(I)>v_2(h)\). Every good of \(I\) has value to agent~\(1\) less
than \(v_1(g)\), the smallest value of a good of \(\mathcal D-h\) to her.
Consequently
\[
 \tau_1(\mathcal D-h+I)=v_1(\mathcal D-h)+\tau_1(I)
   < f_1+v_1(h)-v_1(I)=v_1(Z),
\]
where the strict inequality uses \(v_1(I)+\tau_1(I)<\alpha<v_1(h)+G\).
In the partition \((Z,\mathcal D-h+I,R)\), agents~\(1\) and~\(2\) thus meet their
floors and satisfy EFX. Agent~\(3\) values \(Z\) below \(f_3\).
Hence \(\tau_3(\mathcal D-h+I)>f_3\).

A minimal \(3\)-high subset of a \(3\)-high deletion has the form
\(U=\mathcal D-h+F\) with \(\varnothing\ne F\subsetneq I\), by the
containment just proved and \(v_3(\mathcal D-h)<f_3\). Since
\(v_1(U)\le\tau_1(\mathcal D-h+I)<v_1(Z)\) and \(v_2(U)\ge \tau_2(\mathcal D)\),
the allocation \((Z,U,R)\) is feasible with agent~\(3\) envying
agent~\(2\). Applying \eqref{w:envyprices} to the isolated
agent~\(1\) and using \(M-U=Z+(R+I-F)\) gives
\[
 v_1(R+I-F)>v_1(Z),\qquad
 v_1(I-F)>v_1(h)-v_1(I)+f_1-v_1(R) .
\]
This contradicts \(v_1(I-F)\le\tau_1(I)<\alpha-v_1(I)\).

\end{proof}

Here is the last consequence of containment that we need.
Recall \(G=f_1-v_1(\mathcal D-h)\). Thus \(v_1(F)<G\)
means that even adding \(F\) to \(\mathcal D-h\) leaves agent~\(1\)
below her floor. We obtain this stronger bound by comparing
\(\mathcal D-h+F\) with a disjoint replacement of the common bundle.

\begin{lemma}\label{w:crossjump}
In the setting of Section~\ref{w:opnotation}, suppose
\(I\subseteq L\) satisfies
\[
 v_1(I)<v_1(g),\qquad v_2(I)>v_2(h),\qquad v_3(I)>v_3(L+h)-f_3
\]
and every \(3\)-high subset of \(\mathcal D-h+I\) contains \(\mathcal D-h\).
Let \(F\subseteq I\), and suppose that some \(F'\) with
\(F\subseteq F'\subseteq L\) has \(L-F'+h\) high for agents~\(1\) and \(2\)
and \(\tau_3(L-F'+h)\le f_3\). Then \(v_1(F)<G\).
\end{lemma}

\begin{proof}
Put \(Z=L-I+h\), which is high for agent~\(1\) and low for agents~\(2\) and \(3\).
Equality \(v_1(F)=G\) would imply \(\mathcal D-h+F=L\), impossible
since \(g\in\mathcal D-h\). Suppose \(v_1(F)>G\), so \(\mathcal D-h+F\)
is high for agents~\(1\) and \(2\).
By Lemma~\ref{w:capexception} in both directions at \(\mathcal D-h+F,L-F'+h\)
with agent~\(3\) on \(R\), we must have \(\tau_3(\mathcal D-h+F)>f_3\).
Take a minimal \(3\)-high subset \(U\subseteq \mathcal D-h+F\).
It has the form \(\mathcal D-h+F_0\) by hypothesis, and \(v_1(U)<f_1\)
by the same two comparisons at \(U,L-F'+h\) with agent~\(3\) on \(R\).

The set \(U\) is high for agent~\(2\) because it contains \(\mathcal D-h\).
Lemma~\ref{w:sharedtrigger} therefore gives \(v_1(M-U)>2v_1(Z)\)
and ensures that any enlargement of \(U\) worth less than
\(v_1(R+g)+\delta\) to agent~\(1\) is \(1\)-low.

Since \(M-U=Z+(R+I-F_0)\), the first of these bounds gives
\[
 v_1(I-F_0)>v_1(h)-v_1(I)+f_1-v_1(R)>G+\delta+f_1-v_1(R) .
\]
In particular \(v_1(g)>v_1(I)\ge v_1(I-F_0)>G+\delta+f_1-v_1(R)\),
so \(v_1(R+g)-f_1+\delta>G\).

Add the goods of \(F-F_0\) to \(U\) one at a time until reaching
\(\mathcal D-h+F\). The initial set is \(1\)-low and the final one is
\(1\)-high. None of the intermediate sets equals \(L\), since
each contains \(\mathcal D-h\). The first addition to cross \(f_1\)
raises agent~\(1\)'s value to at least \(v_1(R+g)+\delta\).
Thus the good \(z\) that first crosses the floor satisfies
\[
 v_1(z)>v_1(R+g)-f_1+\delta>G ,
\]
since the preceding set is strictly below \(f_1\). Hence \(\mathcal D-h+z\)
is high for agents~\(1\) and \(2\), so its deletion value for agent~\(3\) exceeds \(f_3\)
by comparison with \(L-F'+h\) as above. But \(\mathcal D-h\) is \(3\)-low,
so this gives a \(3\)-high subset of \(\mathcal D-h+I\) omitting a good
of \(\mathcal D-h\), contrary to hypothesis.
\end{proof}

\subsubsection{When agent 3 strongly envies the holder of \(L-F+h\)}\label{w:capjoint}

We return to the assumptions of case~(i). Our goal is
Proposition~\ref{w:caph}. If \(F\subseteq L\) satisfies
\(v_1(F)<\alpha\) and \(v_2(F)<\beta\), then agent~\(3\) on
\(R\) must strongly envy the holder of \(L-F+h\). To see how
the other omission enters, choose an inclusion-maximal
counterexample \(F\). We first show that \(F\) is maximal even
under the single condition \(v_1(F)<\alpha\). This makes
\(L-F+g\) minimal among its subsets worth more than \(\tau_1(\mathcal D)\)
to agent~\(1\).

\begin{lemma}\label{w:capmax}
Suppose \(F\subseteq L\) is maximal under
\(v_1(F)<\alpha,\ v_2(F)<\beta\), and \(\tau_3(L-F+h)\le f_3\).
Then \(F\) is maximal under \(v_1(F)<\alpha\) alone.
\end{lemma}

\begin{proof}
Suppose \(f\in L-F\) satisfies \(v_1(F+f)<\alpha\), and
put \(I=F+f,\ Z=L-I+h\).
Since \(Z=L-F+h-f\), we have \(v_3(Z)\le f_3\), with equality
excluded by \(Z\ne R\). In particular \(\tau_3(Z)\le f_3\), so
maximality gives \(v_2(I)\ge\beta\).
If \(v_2(I)<v_2(h)\), Lemma~\ref{w:prelim} applies, since
\(v_1(I)<\alpha<v_1(h)\), and yields \(v_2(I)<\beta\).
Equality at \(v_2(h)\) would identify \(I\) with \(h\). Hence
\(v_2(I)>v_2(h)\). Together with \(v_3(I)>v_3(L+h)-f_3\) from the strict
bound on \(v_3(Z)\), this verifies \eqref{w:retainI}.

\emph{Control agent~\(1\)'s value before assigning the goods.}
By Lemma~\ref{w:capretain}, every \(3\)-high subset of
\(\mathcal D-h+I\) contains \(\mathcal D-h\). In particular
\(\tau_3(\mathcal D-h+f)<f_3\). Indeed, deleting \(f\) leaves
\(\mathcal D-h\), which is \(3\)-low, and deleting from \(\mathcal D-h\)
violates the containment needed for a \(3\)-high set. Neither
deletion can give \(R\).

Apply Lemma~\ref{w:crossjump} immediately with \(F'=F\).
The bundle \(L-F+h\) is high for agents~\(1\) and~\(2\) since
\(v_1(F)<\alpha<v_1(h)\) and \(v_2(F)<\beta<v_2(h)\), and it satisfies
the required deletion bound for agent~\(3\) by hypothesis. Thus
\(v_1(F)<G\). In particular
\[
 v_1(R+F)<f_1+G<f_1+G+2\delta<v_1(Z),
\]
where the last inequality uses \(v_1(h)=v_1(g)+\delta+G\) and
\(v_1(I)<v_1(g)-\delta\).

\emph{Only agent~\(2\) can prevent completion.}
Consider \((Z,\mathcal D-h+f,R+F)\), a partition of \(M\).
Agent~\(1\) prefers \(Z\) to \(R+F\) and satisfies EFX toward
\(\mathcal D-h+f\) since \(v_1(f)<v_1(g)\), so
\(\tau_1(\mathcal D-h+f)=v_1(\mathcal D-h)<f_1\).
Agent~\(3\) meets her floor and satisfies EFX toward both
other bundles. Agent~\(2\) values \(Z\) below \(f_2\) and
\(\mathcal D-h+f\) above \(\tau_2(\mathcal D)\). Thus nonexistence of a completion
forces \(\tau_2(R+F)>v_2(\mathcal D-h+f)\).

Take \(W\subseteq R+F\) inclusion-minimal with
\(v_2(W)>v_2(\mathcal D-h+f)\). It contains all of \(R\).
Indeed, if \(b\in R-W\), then \(v_2(F)<\beta<v_2(h)\) gives
\[
 v_2(W)\le v_2(R-b+F)<v_2(R-b+h)
      \le \tau_2(R+h)<\tau_2(\mathcal D),
\]
which is impossible. Also \(W\ne R\), since \(v_2(R)<f_2\).

\emph{Use the remaining agent's bound at the envy edge.}
The allocation \((Z,\mathcal D-h+f,W)\) is feasible. Agent~\(3\)
still meets her floor since \(R\subseteq W\), and minimality gives
\(\tau_2(W)\le v_2(\mathcal D-h+f)\). Agent~\(2\) envies agent~\(3\),
so by Lemma~\ref{w:envy} agent~\(1\) envies nobody.
If \(v_1(\mathcal D-h+f)\ge f_1\), agent~\(1\) witnesses toward her
preferred one of \(\mathcal D-h+f,W\), neither of which equals \(L\).
Hence \(v_1(\mathcal D-h+f)<f_1\).
But \(M-W\) consists of \(Z,\mathcal D-h+f\) and a subset of \(F\).
By \eqref{w:envyprices} we would have
\[
 2v_1(Z)<v_1(M-W)
 \le v_1(Z)+v_1(\mathcal D-h+f)+v_1(F)
 <v_1(Z)+f_1+G<2v_1(Z),
\]
a contradiction.
\end{proof}

We can now reverse the role of the two omitted goods. Maximality
of \(F\) under the first bound makes \(L-F+g\) just large
enough to exceed \(\tau_1(\mathcal D)\) for agent~\(1\), with every deletion worth
at most \(\tau_1(\mathcal D)\). The following lemma shows that such a choice of
\(F\) must be worth more than \(h\) to agent~\(2\). Its assumptions are
also available in Section~\ref{w:onehigh}.

\begin{lemma}\label{w:reversebound}
In the setting of Section~\ref{w:opnotation}, assume
\(\tau_2(R+h)<\tau_2(\mathcal D)\) and \eqref{w:caploweq} for all subsets of
\(L\). If \(F\subseteq L\) is maximal under \(v_1(F)<\alpha\),
then
\begin{equation}\label{w:reverseprice}
 v_3(F)>v_3(L+g)-f_3,\qquad v_2(F)>\max\{v_2(h),\min\{f_2-v_2(R),v_2(g)\}\}.
\end{equation}
\end{lemma}

\begin{proof}
Put \(Z=L-F+g\). We have \(v_1(Z)>\tau_1(\mathcal D)\ge\tau_1(Z)\)
by maximality, since removing \(g\) leaves at most \(f_1\)
for agent~\(1\) and any other deletion corresponds to enlarging \(F\).
If \(v_3(Z)>f_3\), then \(v_3(F)<v_3(L+g)-f_3\), and any extension of
\(F\) under that bound would keep \(v_1(F)<\alpha\) by
\eqref{w:caploweq}. Thus \(Z\) is minimal \(3\)-high,
and \(v_2(F)<v_2(g)\) gives \(v_2(Z)>f_2\). Now \(\mathcal D-g,Z,R\) is feasible
with both agents~\(1\) and \(3\) envying agent~\(2\). This proves \(v_3(Z)<f_3\),
or \(v_3(F)>v_3(L+g)-f_3\).

It remains to treat \(v_2(F)<v_2(g)\), since \(v_2(g)>v_2(h)\) and equality
would identify \(F\) with \(g\). Then \(v_2(Z)>f_2\) and
\(\mathcal D-g,Z,R\) is feasible with agent~\(1\) envying agent~\(2\).
By the endpoint bound \eqref{w:envyprices},
\[
 \tau_1(\mathcal D)+v_1(R+F)=v_1(M-Z)<2\max\{f_1,\tau_1(Z)\}\le 2\tau_1(\mathcal D) .
\]
In particular \(v_1(R+F)<\tau_1(\mathcal D)\). The complete triple \(\mathcal D-g,Z,R+F\)
therefore forces \(\tau_2(R+F)>v_2(Z)\), since \(\mathcal D-g,Z\)
are low for agent~\(3\) and \(v_2(\mathcal D-g)<f_2\). Thus
\[
 v_2(R)+v_2(F)>f_2+v_2(g)-v_2(F),\qquad 2v_2(F)>v_2(g)+f_2-v_2(R) .
\]
Thus \(v_2(F)>f_2-v_2(R)\) because \(v_2(F)<v_2(g)\).
It remains to exclude \(v_2(F)<v_2(h)\).

Under that supposition, \(v_2(Z)>f_2+v_2(g)-v_2(h)>\tau_2(\mathcal D)\).
Choose \(U\subseteq R+F\) minimal above \(v_2(Z)\) for agent~\(2\).
It contains all of \(R\). Indeed if \(t\in R-U\), then
\[
 v_2(U)\le v_2(R-t+F)<v_2(R-t+h)\le\tau_2(R+h)<\tau_2(\mathcal D)<v_2(Z).
\]
Also \(U\ne R\) since \(v_2(R)<f_2\).
Thus \(v_3(U)>f_3\), so \(\mathcal D-g,Z,U\) is feasible, using
\(v_1(U)<\tau_1(\mathcal D)\) and \(\tau_2(U)\le v_2(Z)\). It has two envy
edges \(1\to 2\) and \(2\to 3\), a contradiction. A tie
at \(v_2(h)\) would identify \(F\) with \(h\). This proves the lemma.
\end{proof}

We combine the two preceding lemmas. The first turns three
maximality conditions into just one. The second shows that the
resulting bundle violates one of our original conditions.

\begin{proposition}\label{w:caph}
For every \(F\subseteq L\),
\begin{equation}\label{w:caphbound}
 v_1(F)<\alpha,\qquad v_2(F)<\beta
 \quad\Longrightarrow\quad \tau_3(L-F+h)>f_3 .
\end{equation}
Also \(\tau_3(L+h)>f_3\), so \(v_3(L+h)>f_3\).
\end{proposition}

\begin{proof}
If the implication fails, enlarge \(F\) maximally under the
two bounds on \(v_1(F)\) and \(v_2(F)\), preserving \(\tau_3(L-F+h)\le f_3\).
By Lemma~\ref{w:capmax}, \(F\) is maximal at \(v_1(F)<\alpha\)
alone. Since \(\tau_2(R+h)<\tau_2(\mathcal D)\) and \eqref{w:caploweq}
holds by Lemma~\ref{w:caplow}, Lemma~\ref{w:reversebound}
gives \(v_2(F)>v_2(h)\). This contradicts \(v_2(F)<\beta<v_2(h)\),
proving \eqref{w:caphbound}.

Finally if \(\tau_3(L+h)\le f_3\), Lemma~\ref{w:prelim}
at the empty set yields \(\beta>0\).
Since \(\alpha>0\) by Lemma~\ref{w:caplow}, this contradicts
\eqref{w:caphbound} at the empty set.
\end{proof}

\subsubsection{Using the witness that omits \(h\) to allocate \(g\)}\label{w:capclose}

We finish case~(i) by constructing a completion with \(R\) assigned
to agent~\(3\), except where a contradiction is obtained earlier.
The intended partition is
\[
 (\mathcal D-g+F,\ L-F+g,\ R).
\]
Agent~\(1\) compares \(\tau_1(\mathcal D)+v_1(F)\) with \(\tau_1(\mathcal D)+\alpha-v_1(F)\), so she
prefers her own bundle precisely when \(2v_1(F)>\alpha\).
For agent~\(3\), the two other bundles have values
\[
 v_3(\mathcal D-g+F)=v_3(\mathcal D)-v_3(g)+v_3(F),\qquad
 v_3(L-F+g)=v_3(L+g)-v_3(F).
\]
Thus she prefers \(R\) to both bundles precisely when
\(v_3(L+g)-f_3<v_3(F)<f_3-v_3(\mathcal D-g)\). The problem is to find a single
\(F\subseteq L\) satisfying these inequalities while leaving agent~\(2\)
enough value in \(L-F+g\) to meet her floor and satisfy EFX.

The construction uses both omitted goods. We first study how to remove as
much as possible from \(L+h\) while keeping agent~\(3\)'s
value above her floor. We then use the balanced split for \(g\)
from Lemma~\ref{w:balancedI} to select the part \(F\) to transfer.
The case analysis below depends on whether the removed set
\(J\) is worth less or more to agent~\(1\) than \(h\).

Take \(J\subseteq L\) maximal under \(v_3(J)<v_3(L+h)-f_3\), possible
by Proposition~\ref{w:caph}. Then \(A=L-J+h\) is minimal \(3\)-high.

If \(v_1(J)<v_1(h)\), agent~\(1\) values \(A\) above her floor.
We show that agent~\(2\) must do so too, with enough room to
control certain transfers from \(J\) to \(\mathcal D-h\).

\begin{lemma}\label{w:capJsmall}
If \(v_1(J)<v_1(h)\), then \(v_2(J)<\beta\), \(v_1(J)>\alpha\), and
every \(E_1\subseteq J\) with \(\tau_3(\mathcal D-h+E_1)\le f_3\)
satisfies
\begin{equation}\label{w:capJsmallB}
 v_1(E_1)<G,\qquad v_2(J)+v_2(E_1)<\beta .
\end{equation}
\end{lemma}

\begin{proof}
Put \(d_0=v_1(h)-v_1(J)>0\). We first exclude \(v_2(J)>v_2(h)\).
Otherwise \(v_1(A)=f_1+d_0,\ v_2(A)<f_2\), and \(A,\mathcal D-h,R\)
is feasible with agent~\(3\) envying agent~\(1\). By \eqref{w:envyprices},
\[
 v_3(\mathcal D-h+J)<f_3,\qquad 3d_0>v_1(R+g)-f_1+\delta .
\]
For the latter bound use \(v_1(M-A)<2v_1(A)\).
To bound \(v_1(\mathcal D-h+J)\), we first compare
\(A\) with a subset of the bundle from the other omission.
We claim \(2d_0>\delta\). Otherwise \(3d_0>v_1(R+g)-f_1+\delta\) gives
\[
 v_1(R+g)<f_1+3d_0-\delta\le v_1(A)<\tau_1(\mathcal D) .
\]

Take \(V'\subseteq R+g\) minimal \(3\)-high.
By Lemma~\ref{w:Ttest}, \(\tau_2(V')>f_2\). Apply
Lemma~\ref{w:shift} at \(A\) shared by agents~\(3\) and \(1\) with
auxiliary set \(V'\). We have
\[
 v_3(V')>f_3\ge\tau_3(A),\quad \tau_3(V')\le f_3,\quad
 v_1(V')<v_1(A),\quad v_2(V')>f_2>v_2(A).
\]

If \(v_2(M-A-V')\ge\tau_2(V')\), then the pair \(P=V'\),
\(Q=M-A-V'\) would satisfy the hypotheses of
Lemma~\ref{w:shift}, as \(\tau_2(V')>f_2>v_2(A)\).
It would follow that \(v_3(V')<f_3\).
Consequently \(v_2(M-A-V')<\tau_2(V')\).
Thus Lemma~\ref{w:capexception} at \(A\) with agent~\(2\) on \(V'\),
with \(\mathcal D-g-h+J\subseteq M-A-V'\) as the comparison bundle, gives
\[
 f_1+\delta-d_0=v_1(\mathcal D-g-h+J)<v_1(A)=f_1+d_0 ,
\]
proving the claim.

Now consider \((A,\mathcal D-h+J,R)\).
Agent~\(2\) meets her floor and prefers \(\mathcal D-h+J\)
to \(A,R\). Agent~\(3\) satisfies EFX toward \(A\) by minimality
and does not envy \(\mathcal D-h+J\). Agent~\(1\) prefers \(A\)
to \(R\). Hence we must have
\(\tau_1(\mathcal D-h+J)>v_1(A)\).
Every subset of \(\mathcal D-h+J\) above \(v_1(A)\)
for agent~\(1\) contains \(\mathcal D-h\), since even removing a cheapest
good \(g\) of \(\mathcal D-h\) leaves \(v_1(\mathcal D-g-h+J)<v_1(A)\).
Take an inclusion-minimal such subset \(B\). Then \((A,B,R)\)
is feasible. Indeed, \(B\) contains \(\mathcal D-h\), so agent~\(2\)
still exceeds her floor and values \(A,R\) below it. Agent~\(3\)
values \(B\) below her floor, and minimality gives
\(\tau_1(B)\le v_1(A)\). This gives two envy edges,
\(3\to1\) and \(1\to2\), contradicting Lemma~\ref{w:envy}.
Thus \(v_2(J)<v_2(h)\), since equality would identify \(J\) with \(\{h\}\). Then \(v_2(J)<\beta\) by Lemma~\ref{w:prelim}.
By \eqref{w:caphbound} we cannot have \(v_1(J)<\alpha\),
and equality would identify \(L-J+g\) with \(\mathcal D-g\).

For \(E_1\) as stated, \(v_1(\mathcal D-h+E_1)<f_1\) by Lemma~\ref{w:capexception}
in both directions at \(\mathcal D-h+E_1,A\) with agent~\(3\) on \(R\)
if \(\mathcal D-h+E_1\) were high for agent~\(1\). Here \(v_2(A)>f_2\)
since \(v_2(J)<v_2(h)\). If \(v_2(\mathcal D-h+E_1)\ge v_2(A)\), then \(A,\mathcal D-h+E_1,R\)
would be feasible with agent~\(3\) envying agent~\(1\) despite \(v_2(A)>f_2\).
Thus \(v_2(A)>v_2(\mathcal D-h+E_1)\), or
\(f_2+v_2(h)-v_2(J)>f_2+\eta+v_2(E_1)\). This and
\(v_1(\mathcal D-h+E_1)=f_1-G+v_1(E_1)<f_1\)
give \eqref{w:capJsmallB}.
\end{proof}

The case \(v_3(g)>v_3(h)\) is now excluded. Indeed \(v_3(J)<v_3(L+h)-f_3<v_3(L+g)-f_3\)
would give \(v_1(J)<\alpha<v_1(h)\) by \eqref{w:caploweq}, contradicting
Lemma~\ref{w:capJsmall}.

We are left with \(v_3(g)<v_3(h)\). So far \(J\) has been arbitrary among
the maximal subsets of \(L\) satisfying \(v_3(J)<v_3(L+h)-f_3\).
We will now choose such a \(J\) containing a set \(I\) that
balances the first two bundles for agent~\(1\). The difference
\(J-I\) will be the transfer we seek.

Choose \(I\subseteq L\) maximizing the smaller value to
agent~\(1\) of \(\mathcal D-g+I,L-I+g\) as in Lemma~\ref{w:balancedI}.
Their values are \(\tau_1(\mathcal D)+v_1(I)\) and \(\tau_1(\mathcal D)+\alpha-v_1(I)\), so this
maximizes \(\min\{v_1(I),\alpha-v_1(I)\}\).
By that lemma, \(v_1(I)+\tau_1(I)<\alpha\).
We claim
\begin{equation}\label{w:capi}
 f_3-v_3(\mathcal D-g)<v_3(I)<v_3(L+h)-f_3,\qquad \tau_3(\mathcal D-g+I)>f_3 .
\end{equation}
If \(v_3(I)>v_3(L+h)-f_3\), then \(L-I+h\) is low for agent~\(3\).
By \eqref{w:caphbound} we have \(v_2(I)\ge\beta\), and then
Lemma~\ref{w:prelim} forces \(v_2(I)>v_2(h)\).
Thus \(I\) satisfies \eqref{w:retainI}, contrary to
Lemma~\ref{w:capretain} since \(v_1(I)+\tau_1(I)<\alpha\).

Suppose \(\tau_3(\mathcal D-g+I)\le f_3\). If \(v_3(I)>v_3(L+g)-f_3\),
then \(L-I+g\) is low for agent~\(3\). Let agent~\(2\) choose her
preferred bundle of \(\mathcal D-g+I,L-I+g\), give agent~\(1\) the other
bundle and agent~\(3\) the bundle \(R\). This gives a completion
by balance for agent~\(1\). Both bundles are worth at least \(\tau_1(\mathcal D)\)
to agent~\(1\),
and \(v_2(\mathcal D+L)>2f_2\) ensures that the preferred
bundle meets agent~\(2\)'s floor. Agents~\(1\) and~\(2\) value \(R\) below
their floors. Thus this possibility is excluded.

If \(v_3(I)<v_3(L+g)-f_3\), extend \(I\)
maximally to \(F_0\subseteq L\) under \(v_3(F_0)<v_3(L+g)-f_3\).
Then \(L-F_0+g\) is minimal \(3\)-high and high for agents~\(1\) and \(2\)
by \eqref{w:caploweq}. Lemma~\ref{w:capexception} in both directions
with agent~\(3\) on \(R\) forces \(v_2(\mathcal D-g+I)<f_2\).
Thus \(\mathcal D-g+I,L-F_0+g,R\) is feasible, since agent~\(1\) covers
the deletions of \(L-F_0+g\) by balance and containment
in \(L-I+g\). Agent~\(3\) envies agent~\(2\), and agent~\(1\) must
either envy agent~\(2\) or witness toward the second bundle.
The first possibility would give two envy edges, and the second
would make \(L-F_0+g\ne L\) the common bundle of a witness.
This proves \(\tau_3(\mathcal D-g+I)>f_3\), hence \(v_3(I)>f_3-v_3(\mathcal D-g)\).
In these arguments a tie at \(v_3(L+h)-f_3\) or \(v_3(L+g)-f_3\) would
give value \(f_3\) to a set containing \(h\) or \(g\), respectively.

By \eqref{w:capi} we can now extend \(I\) to a maximal
\(J\subseteq L\) with \(v_3(J)<v_3(L+h)-f_3\). As before, put
\(A=L-J+h\). Set \(F=J-I\).
If \(v_1(J)<v_1(h)\), then \(v_2(J)<\beta\) by Lemma~\ref{w:capJsmall}.
In this case \(v_1(J)>v_1(g)\). Otherwise \(v_1(J)<v_1(g)\), and
\(L-J+g\) has deletion value for agent~\(3\) at most \(f_3\) by replacing
\(h\) by \(g\) in \(A\). Since \(v_2(J)<\beta<v_2(g)\),
Lemma~\ref{w:prelim} gives \(v_1(J)<\alpha\), contradicting
Lemma~\ref{w:capJsmall}.

The previous lemma settled the comparisons we need when
\(v_1(J)<v_1(h)\). In the remaining case \(v_1(J)>v_1(h)\),
\(A\) no longer meets agent~\(1\)'s floor. Instead, we use
enlargement to obtain an upper bound on \(v_2(J)\).
The stronger, conditional bound below will apply once we have
shown \(\mathcal D-h+F\) is \(3\)-low.

\begin{lemma}\label{w:capJlarge}
Suppose \(v_1(J)>v_1(h)\), and \(Z=\mathcal D-h+J\) contains a subset high
for agents~\(1\) and \(2\) and low for agent~\(3\). Then
\begin{equation}\label{w:capJlargeB}
 2v_2(J)+2\eta+v_2(I)<v_2(R+g)-f_2 .
\end{equation}
In all cases with \(v_1(J)>v_1(h)\), we have \(v_2(J)<v_2(g)-\eta\).
\end{lemma}

\begin{proof}
Write \(\sigma=v_1(J)-v_1(h)>0\).
Since \(M-Z=A+R\) exceeds \(2f_3\) for agent~\(3\), any subset
as stated has a trigger by Lemma~\ref{w:capone} and satisfies
the local hypotheses as in that proof. Lemma~\ref{w:move}
enlarging to \(Z\) gives \(v_3(Z)<f_3\) and disjoint \(3\)-low
bundles \(W,V'\subseteq A+R\) with
\[
 v_1(W)>v_1(Z)=f_1+\delta+v_1(g)+\sigma,\qquad v_2(V')>v_2(Z)=f_2+\eta+v_2(J) .
\]

To see why enlargement is available, let \(B\subseteq Z\)
be the subset in the hypothesis. The partition of \(M-B\)
into \(R\) and \(\mathcal D+L-B\) gives agent~\(3\) at least
\(f_3\) on both sides. Indeed, the second side contains \(A\).
Since \(R\) is light and \(\tau_3(B)<f_3\), Lemma~\ref{w:balance}
gives \eqref{w:movehyp} for \(B\). Lemma~\ref{w:capone} supplies
the trigger, and the strict bound on \(v_3(M-Z)\) permits enlargement
from \(B\) to \(Z\).

Then \(v_1(V')<f_1\) since \(v_1(A+R)<2f_1\). Also
\(v_2(W)<v_2(Z)\) by Lemma~\ref{w:balance} at \(Z\), with
the exterior split \(R,A\) for agent~\(3\), since \(R\) is light
and \(v_2(A+R)<2v_2(Z)\).

More explicitly, that bound and \(v_2(V')>v_2(Z)\) leave
less than \(v_2(Z)\) in \(A+R-V'\), which contains \(W\).

Put \(U=\mathcal D-g+I\). We have \(v_1(U)<v_1(Z)\), \(v_2(U)<v_2(Z)\)
by \(v_2(I)\le v_2(J)\), and \(v_3(U)>f_3\) by \eqref{w:capi}.
If \(h\in V'\), then \(V'-h+g\) is low for agents~\(1\) and \(3\)
and increases for agent~\(2\), since \(v_1(h)>v_1(g),\ v_3(h)>v_3(g),\ v_2(g)>v_2(h)\).
It is disjoint from \(U,W\), which are themselves disjoint
in this case. Apply Lemma~\ref{w:capexception} at \(U\) shared
by agents~\(1\) and \(3\), with agent~\(2\) on \(V'-h+g\) and
\(W\) as the comparison bundle.
This contradicts \(v_1(W)>v_1(U)\).

Hence \(h\notin V'\). Put \(Q=A+R-V'\), containing \(h\)
and \(W\). We get
\[
 \begin{aligned}
 v_1(M-U-V')&=v_1(F+g+Q-h)\\
 &>v_1(F)+v_1(g)+v_1(Z)-v_1(h)\\
 &=f_1+\delta+2v_1(g)+2\sigma-v_1(I)>v_1(U).
 \end{aligned}
\]

For the last inequality we used \(v_1(I)<\alpha<v_1(g)\) and
\(v_1(U)=f_1+\delta+v_1(I)\). The bundle \(V'\) is compatible with
\(U\), because \(V'\) is low for agents \(1\) and \(3\) and
\(v_2(V')>v_2(Z)>v_2(U)\).
Lemma~\ref{w:capexception} at \(U\) with agent~\(2\) on \(V'\)
and remaining bundle \(M-U-V'\) therefore forces
\(v_2(M-U-V')>v_2(V')\). Since \(v_2(M-U)=f_2+v_2(R+g)-v_2(I)\),
this gives \eqref{w:capJlargeB}.

If \(v_2(J)>v_2(g)-\eta\), then \(\mathcal D-g-h+J\subseteq Z\) is high for agents~\(1\) and \(2\)
and low for agent~\(3\) by \(v_3(J)<v_3(L+h)-f_3\) and \(v_3(\mathcal D)-f_3<v_3(g)\).
Thus \eqref{w:capJlargeB} applies and contradicts
\(v_2(J)>v_2(g)-\eta\). Equality would force \(L-J+g=\mathcal D-h\), hence
both \(L-J\) and \(\mathcal D-g-h\) would be empty. This is impossible since then \(A=h\)
would be low for agent~\(3\).
\end{proof}

We now verify that \(F=J-I\) gives the desired exchange in both
cases for \(v_1(J)\). We first obtain lower bounds on \(v_3(I)\)
and \(v_3(F)\). Since their sum is small, these also give upper
bounds. We can then apply the comparisons from the two preceding
lemmas to show that agent~\(2\) is willing to accept \(L-F+g\).
A last application of Lemma~\ref{w:capexception} will exclude
envy by agent~\(3\).

\begin{proposition}\label{w:capexcluded}
The inequalities \eqref{w:capcase} cannot hold in the maximal
case with the omissions of \eqref{w:opsets}.
\end{proposition}

\begin{proof}
It remains to complete the case \(v_3(g)<v_3(h)\).
In both alternatives for \(v_1(J)\) just discussed,
\[
 v_1(J)>v_1(g),\qquad v_2(J)<v_2(g)-\eta .
\]
By \eqref{w:caploweq}, \(v_3(J)>v_3(L+g)-f_3\). Thus \(W=L-J+g\)
is low for agents~\(1\) and \(3\) and high for agent~\(2\).

We know from \eqref{w:capi} that \(v_3(I)>f_3-v_3(\mathcal D-g)\), and we will
use optimality of \(I\) to prove \(2v_1(F)>\alpha\).
The next implication turns either of these inequalities into
the same lower bound for agent~\(3\).
We claim for every \(E_1\subseteq J\) that
\begin{equation}\label{w:capthird}
 v_3(E_1)>f_3-v_3(\mathcal D-g)\quad\text{or}\quad 2v_1(E_1)>\alpha
 \quad\Longrightarrow\quad v_3(E_1)>v_3(L+g)-f_3 .
\end{equation}
Suppose \(v_3(E_1)<v_3(L+g)-f_3\) and extend \(E_1\) maximally inside
\(L\) to \(E_2\) under \(v_3(E_2)<v_3(L+g)-f_3\).
Then \(V'=L-E_2+g\) is minimal \(3\)-high and high
for agents~\(1\) and \(2\) by \eqref{w:caploweq}.
If \(v_3(E_1)>f_3-v_3(\mathcal D-g)\), take \(E_3\subseteq E_1\) minimal at this
strict inequality. Then \(U'=\mathcal D-g+E_3\) is minimal \(3\)-high.
Indeed \(v_3(E_3)<v_3(g)\) and each good of \(\mathcal D-g\) has value to agent~\(3\)
more than \(v_3(\mathcal D)-f_3\), so every deletion from \(\mathcal D-g\) is covered,
and deletions from \(E_3\) are covered by minimality.
It follows that \(v_2(U')<f_2\), by Lemma~\ref{w:capexception} in both
directions at \(U',V'\) with agent~\(3\) on \(R\) otherwise.
Thus \(U',W,R\) is feasible with agent~\(3\) envying agent~\(1\).
But \(v_3(M-U')=f_3+v_3(L+g)-v_3(E_3)>2f_3\), contrary to
\eqref{w:envyprices}.

If \(v_3(E_1)<f_3-v_3(\mathcal D-g)\), then \(\mathcal D-g+E_1\) is low for agent~\(3\),
and \(v_2(\mathcal D-g+E_1)<f_2\) by the same comparison with \(V'\).
If \(2v_1(E_1)>\alpha\), we have \(v_1(\mathcal D-g+E_1)>v_1(V')\),
since \(v_1(E_2)\ge v_1(E_1)\).
Agent~\(2\) prefers \(V'\) to both alternatives, and
agent~\(3\) satisfies EFX by minimality of \(V'\). Thus
\((\mathcal D-g+E_1,V',R)\) gives agent~\(1\) witnessing toward \(V'\),
impossible. A tie at \(f_3-v_3(\mathcal D-g)\) would give \(v_3(\mathcal D-g+E_1)=f_3\),
and one at \(v_3(L+g)-f_3\) would give \(v_3(L-E_1+g)=f_3\).
This proves \eqref{w:capthird}.

To use \eqref{w:capthird} at \(F\), observe that
\(v_1(F)>\alpha-v_1(I)\) by \(v_1(J)>v_1(g)>\alpha\).
If \(2v_1(F)\le\alpha\), we would have
\[
 \min\{v_1(F),\alpha-v_1(F)\}=v_1(F)>\alpha-v_1(I)
 \ge \min\{v_1(I),\alpha-v_1(I)\},
\]
contrary to the choice of \(I\). Hence \(2v_1(F)>\alpha\).
Using \eqref{w:capi} and \eqref{w:capthird} at \(I,F\)
and summing to \(v_3(J)<v_3(L+h)-f_3\), we obtain
\[
 v_3(L+g)-f_3<v_3(I),v_3(F)<v_3(h)-v_3(g)<f_3-v_3(\mathcal D-h) .
\]
Thus \(\mathcal D-h+I,\mathcal D-h+F\) are low for agent~\(3\).

We next check the comparisons for agent~\(2\).
If \(v_1(J)<v_1(h)\), then \eqref{w:capJsmallB} applies to both
\(I,F\). If \(v_1(J)>v_1(h)\), then \(v_1(F)>v_1(h)-v_1(I)>G\), so \(\mathcal D-h+F\)
is high for agents~\(1\) and \(2\) and low for agent~\(3\). Thus
\eqref{w:capJlargeB} applies in this case. For either
\(E_1=I\) or \(E_1=F\), we conclude
\[
 v_2(\mathcal D-g+E_1)<v_2(W),\qquad v_2(R+E_1)<v_2(W).
\]
Indeed \(v_2(W)=f_2+v_2(g)-v_2(J)\), and in the first case
\(v_2(J)+v_2(E_1)<\beta<v_2(g)\), while in the second case
\(v_2(J)+v_2(E_1)\le 2v_2(J)<v_2(g)\).

It remains to check agent~\(3\)'s comparisons. In the partition
\((\mathcal D-g+I,W,R+F)\), agent~\(2\) prefers \(W\) to the other two
bundles by the preceding inequalities. Agents~\(1\) and~\(3\)
value \(W\) below their floors, and \(\mathcal D-g+I\) exceeds both of
those floors by \eqref{w:capi}.
At \(\mathcal D-g+I\) shared by agents~\(1\) and \(3\), use Lemma~\ref{w:capexception}
with agent~\(2\) on \(W\), comparing \(R+F\) with \(\mathcal D-g+I\).
This gives \(v_3(F)<v_3(I)-v_3(g)+v_3(\mathcal D)-f_3<v_3(I)\).
If \(v_3(\mathcal D-g+F)>f_3\), the same comparison with \(I,F\)
interchanged gives \(v_3(I)<v_3(F)\), impossible.
Thus \(v_3(\mathcal D-g+F)<f_3\), since equality would identify \(\mathcal D-g+F\)
with \(R\).

Finally consider \((\mathcal D-g+F,L-F+g,R)\). This allocates all goods,
and \(L-F+g=W+I\). Agent~\(1\) is above her floor and prefers
\(\mathcal D-g+F\) to \(L-F+g\) by \(2v_1(F)>\alpha\), and to \(R\)
by \(v_1(R)<f_1\). Agent~\(2\) receives at least
\(v_2(W)=f_2+v_2(g)-v_2(J)>f_2\), which exceeds both \(v_2(\mathcal D-g+F)\)
and \(v_2(R)\). Agent~\(3\) receives her floor and prefers
\(R\) to both other bundles since \(v_3(F)>v_3(L+g)-f_3\) and
\(v_3(\mathcal D-g+F)<f_3\). This is a complete feasible allocation,
the desired contradiction.

\end{proof}

\subsection{When agent 1 strongly envies \(R+g\) and agent 2 strongly envies \(R+h\)}
\label{w:bothhigh}

We now rule out case~(ii) of Proposition~\ref{w:classification},
in which both attempts to give the last good to agent~\(3\)
provoke strong envy from the agent holding the rest of \(\mathcal D\). We return to the two
witnesses in \eqref{w:opsets} and discard the assumptions of
Section~\ref{w:smallcase}. Ordering agents \(1\) and \(2\) as
in the proposition, we assume throughout this section that
\begin{equation}\label{w:both}
 \tau_1(R+g)>\tau_1(\mathcal D),\qquad \tau_2(R+h)>\tau_2(\mathcal D),\qquad v_3(g)>v_3(h) .
\end{equation}
In \((\mathcal D-g,L,R+g)\), agent~\(1\) strongly envies agent~\(3\).
In \((L,\mathcal D-h,R+h)\), agent~\(2\) strongly envies agent~\(3\).
In particular, \(v_1(R+g)>\tau_1(\mathcal D)\) and \(v_2(R+h)>\tau_2(\mathcal D)\), so \(d,e>0\)
by \eqref{w:opsigns}. In fact, both enlarged bundles exceed all
three floors, since \(v_1(h)>v_1(g)\) and \(v_2(g)>v_2(h)\).

The proof of Proposition~\ref{w:bothexcluded} requires a lengthy
case analysis. The first aim, in Sections~\ref{w:twothresholds}
and~\ref{w:twoprivsection}, is to find a private bundle inside
\(\mathcal D-h+L\). This is consistent with Proposition~\ref{w:privateexcluded},
which excludes private bundles only inside \(\mathcal D\).
Since \(v_3(\mathcal D-h)<f_3\), the new private bundle must use goods
of \(L\). Its presence outside \(R+h\) will help us control what
happens when we remove goods from \(R+h\).

Specifically, consider replacing \(E\subseteq R\) by \(h\).
For \(v_3(E)<v_3(h)\), agent~\(3\) strictly prefers \(R-E+h\) to \(R\).
We will show that agent~\(2\) still strongly envies her when
holding \(\mathcal D-h\). We distinguish two possibilities according to
agent~\(1\)'s value for \(R-E+h\). If some such replacement leaves
this value below \(f_1\), then \(v_1(E)>v_1(R+h)-f_1\).
Sections~\ref{w:large} and~\ref{w:largedisjoint} use this \(E\)
and two goods of \(L\) to construct a complete feasible allocation.

Once this possibility is excluded, every such replacement leaves
\(R-E+h\) above all three floors. In
Sections~\ref{w:small}--\ref{w:smallend} we use this restriction
to find nested sets \(F_0\subseteq J'\subseteq L\) with
\(v_3(F_0)>v_3(h)\) and \(2v_3(J')<v_3(h)\). This will contradict monotonicity.

\subsubsection{Finding a bundle outside \(R+h\) above agent 3's floor and below agent 2's}\label{w:twothresholds}

We seek a bundle outside \(R+h\) that exceeds agent~\(3\)'s
floor but falls short of agent~\(2\)'s floor. To find one we
use the shortfall of agent~\(2\) if she receives
\(\mathcal D-g\) instead of \(L\). By \eqref{w:oprelations},
\[
 \Delta=f_2-v_2(\mathcal D-g)>0,\qquad
 v_2(g)-v_2(h)=v_2(\mathcal D-h)-v_2(\mathcal D-g)=\eta+\Delta .
\]
As before, \(G=f_1-v_1(\mathcal D-h)\) is the corresponding shortfall
for agent~\(1\).

Lemma~\ref{w:twoBlow} will give the desired bundle.
Section~\ref{w:twoprivsection} will then address the remaining
difficulty of meeting only agent~\(3\)'s floor.
Although this case differs from that of Section~\ref{w:smallcase},
we can still use results stated there under the common hypotheses
of Section~\ref{w:opnotation}, provided we verify their additional
conditions in each application.

We start with a comparison between disjoint regions of \(M\).
If agent~\(3\) can exceed her floor inside \(R+g\) with a bundle
worth less than \(f_1\) to agent~\(1\), then every bundle in
\(\mathcal D-g+L\) above agent~\(3\)'s floor must account for more than half
of agent~\(1\)'s value for \(\mathcal D-g+L\). We will often use the
contrapositive of this comparison.

\begin{lemma}\label{w:twoterminal}
If \(R+g\) contains a \(3\)-high, \(1\)-low bundle, then
every \(3\)-high bundle \(W\subseteq \mathcal D-g+L\) satisfies
\(2v_1(W)>2f_1+\delta\). In particular, the presence of a
\(3\)-high, \(1\)-low bundle in \(\mathcal D-g+L\) implies
\begin{equation}\label{w:twoterminaleq}
 E\subseteq R,\quad v_3(E)<v_3(g)\quad\Longrightarrow\quad v_1(E)<v_1(R+g)-f_1 .
\end{equation}
Both assertions hold also with agents~\(1\) and \(2\) interchanged.
\end{lemma}

\begin{proof}
Take a minimal \(3\)-high, \(1\)-low bundle \(U\) inside
\(R+g\). We have \(v_2(U)>f_2\) by Lemma~\ref{w:privateprice},
since \(v_1(\mathcal D+R)>2f_1\). Outside \(U\) the split \(L,\mathcal D+R-U\)
meets the floor for agent~\(1\) on both sides with \(L\) light,
and \(v_1(M-U)\ge v_1(\mathcal D-g+L)=2f_1+\delta\). Thus by
Lemma~\ref{w:balance} the hypotheses \eqref{w:movehyp}
hold for agents~\(2\) and \(3\) with agent~\(1\) third. A trigger would allow
enlargement to \(R+g\) by Lemma~\ref{w:move}, contradicting
\(v_1(R+g)>f_1\). Thus \eqref{w:halftest} gives the first
conclusion, since \(\tau_3(U)\le f_3\).
For \eqref{w:twoterminaleq}, suppose there is a \(3\)-high,
\(1\)-low bundle in \(\mathcal D-g+L\). Such a bundle violates the first
conclusion, since \(2f_1<2f_1+\delta\). Hence \(R+g\) has no
\(3\)-high, \(1\)-low subset. If \(v_3(E)<v_3(g)\), then \(R-E+g\)
is \(3\)-high and cannot equal \(L\). Thus
\(v_1(R)-v_1(E)+v_1(g)=v_1(R-E+g)>f_1\), which gives the bound.
The argument did not use the order
of \(v_3(g),v_3(h)\).
\end{proof}

The two thresholds for removing \(F\) from \(L\) arise from
\(v_3(L-F+g)-f_3=v_3(L+g)-f_3-v_3(F)\) and
\(v_3(L-F+h)-f_3=v_3(L+h)-f_3-v_3(F)\). Below the smaller threshold
both exchanges leave agent~\(3\) above her floor. We show that
this forces both \(v_1(F)\) and \(v_2(F)\) to be small.

\begin{lemma}\label{w:twosmall}
For \(F\subseteq L\) we have
\begin{equation}\label{w:twosmalleq}
 v_3(F)<v_3(L+h)-f_3\quad\Longrightarrow\quad v_1(F)<v_1(h),\qquad v_2(F)<\beta .
\end{equation}
Consequently \(v_1(F)<v_1(h),\ v_2(F)<v_2(h)\) imply \(v_2(F)<\beta\).
\end{lemma}

\begin{proof}
We may extend \(F\) to \(I\subseteq L\) maximal under
\(v_3(I)<v_3(L+h)-f_3\). Suppose \(v_1(I)>v_1(h)\), and extend \(I\)
to \(J\) maximal under \(v_3(J)<v_3(L+g)-f_3\), using \(v_3(h)<v_3(g)\).
Since \(v_1(J)>v_1(g)\), Lemma~\ref{w:capmaximalF} gives \(v_2(J)>v_2(g)\).
Thus \(A=L-J+g\) is minimal \(3\)-high and falls below the
floors of agents \(1\) and \(2\). The bundle
\(P=\mathcal D-g-h+J\) exceeds both of their floors and falls
below agent~\(3\)'s floor. Indeed,
\[
 \begin{aligned}
 v_1(\mathcal D-g-h)&=f_1-v_1(g)-G,\\
 v_2(\mathcal D-g-h)&=f_2-v_2(h)-\Delta,\\
 v_3(\mathcal D-g-h)&=v_3(\mathcal D)-v_3(g)-v_3(h)<f_3-v_3(g).
 \end{aligned}
\]
For the last inequality, recall that \(v_3(\mathcal D-h)<f_3\).
Also \(L-I+h\subseteq \mathcal D-g+L\) is high for agent~\(3\) and low for agent~\(1\).
Choose \(E\subseteq R\) maximal under \(v_3(E)<v_3(h)\).
Apply \eqref{w:twoterminaleq} and its mirror using \(L-I+h\)
and \(A\subseteq \mathcal D-h+L\). We get \(v_1(E)<v_1(R+g)-f_1<v_1(R+h)-f_1\) and
\(v_2(E)<v_2(R+h)-f_2\). Thus \(R-E+h\) is minimal \(3\)-high
and high for agents~\(1\) and \(2\). This contradicts Lemma~\ref{w:capexception}
in both directions at \(P,R-E+h\) with agent~\(3\) on \(A\).

Hence \(v_1(I)<v_1(h)\). By the mirror of Lemma~\ref{w:capmaximalF},
we get \(v_2(I)<\beta\). Both bounds pass
to \(F\). For the last assertion the other case is
\(v_3(F)>v_3(L+h)-f_3\). Then \(v_3(L-F+h)<f_3\) and
Lemma~\ref{w:prelim} applies.
\end{proof}

Consider a transfer \(I\) from \(L\) to \(\mathcal D-h\) that is minimal
among those worth more than \(v_2(h)\) to agent~\(2\). Provided that
\(v_1(I)<v_1(g)\), we show that agent~\(3\) can exceed her floor in
\(\mathcal D-h+I\) even after some good of \(\mathcal D-h\) is removed. We
will use this observation here and in Section~\ref{w:smallmirror}.

\begin{lemma}\label{w:twoomission}
Suppose \(I\subseteq L\) is minimal above \(v_2(h)\) for agent~\(2\)
and \(v_1(I)<v_1(g)\). Then \(v_3(I)>v_3(L+h)-f_3\) and there is a
minimal \(3\)-high subset of \(\mathcal D-h+I\) omitting a good of \(\mathcal D-h\).
\end{lemma}

\begin{proof}
Lemma~\ref{w:twosmall} gives \(v_3(I)>v_3(L+h)-f_3\) and
\(v_2(F)<\beta\) for every proper \(F\subsetneq I\).
Suppose every \(3\)-high subset of \(\mathcal D-h+I\) contains \(\mathcal D-h\).
For each such \(F\), if \(v_3(F)>v_3(L+h)-f_3\), take \(F'=F\).
Otherwise extend \(F\) to \(F'\subseteq L\) maximal under
\(v_3(F')<v_3(L+h)-f_3\). In either case \(L-F'+h\) is high for agents~\(1\) and \(2\)
and has deletion value for agent~\(3\) at most \(f_3\), using
\eqref{w:twosmalleq} in the latter case.
Thus Lemma~\ref{w:crossjump} gives \(v_1(F)<G\) for every
proper \(F\subsetneq I\).

Since every good of \(I\) has value to agent~\(1\) less than every good of
\(\mathcal D-h\), this gives \(\tau_1(\mathcal D-h+I)<f_1\).
Write \(Z=L-I+h\), which is high for agent~\(1\) and low for agents~\(2\) and \(3\).
The complete trial \(Z,\mathcal D-h+I,R\) forces \(\tau_3(\mathcal D-h+I)>f_3\).
A minimal \(3\)-high bundle in a high deletion is \(\mathcal D-h+F_0\)
for some nonempty proper \(F_0\subsetneq I\), by our assumption
and \(v_3(\mathcal D-h)<f_3\). Hence \(Z,\mathcal D-h+F_0,R\) is feasible with agent~\(3\)
envying agent~\(2\). Isolation requires
\[
 v_1(R+I-F_0)>v_1(Z)>f_1+G ,
\]
contrary to \(v_1(I-F_0)<G\).
\end{proof}

We can now force a bundle above agent~\(3\)'s floor and
below agent~\(2\)'s floor in \(\mathcal D-h+L\). If this failed,
the restrictions just proved would let us distribute
\(\mathcal D+L\) between agents~\(1\) and \(2\) while leaving \(R\) fixed.

\begin{lemma}\label{w:twoBlow}
There exists a \(3\)-high, \(2\)-low bundle in \(\mathcal D-h+L\).
\end{lemma}

\begin{proof}
Suppose instead every \(3\)-high subset of \(\mathcal D-h+L\) is
\(2\)-high. We claim
\[
 I\subseteq L,\quad v_1(I)<\alpha
 \quad\Longrightarrow\quad v_2(I)<\beta .
\]
By Lemma~\ref{w:twosmall}, a failure gives \(v_2(I)>v_2(h)\).
Shrink \(I\) minimally above \(v_2(h)\). Then Lemma~\ref{w:twoomission}
gives \(v_3(I)>v_3(L+h)-f_3\) and a minimal \(3\)-high subset of \(\mathcal D-h+I\)
omitting a good of \(\mathcal D-h\). Our supposition gives the
hypothesis on all \(3\)-high subsets of \(\mathcal D-h+L\) in
Lemma~\ref{w:capretainreduction}, and \(e>0\) gives
\(f_2<v_2(R+h)<v_2(R+g)\). That lemma now implies \(v_3(g)<v_3(h)\), contradicting
\eqref{w:both}.

Take \(I\subseteq L\) maximal under \(v_1(I)<\alpha\), so
\(v_2(I)<\beta\). Write \(A=L-I+g\). Then \(v_2(A)>f_2\)
and \(v_1(A)>\tau_1(\mathcal D)\ge\tau_1(A)\). Indeed, removing \(g\) leaves
at most \(f_1\), and removing any other good gives the bound by
maximality of \(I\). If \(v_3(I)<v_3(L+g)-f_3\), then our supposition
allows us to apply Lemma~\ref{w:caplow}. Every extension of \(I\)
satisfying this bound for agent~\(3\) would still have value to agent~\(1\)
below \(\alpha\), so \(I\) is maximal under the bound for agent~\(3\)
as well. Thus \(A\) is minimal \(3\)-high
and \(\mathcal D-g,A,R\) is feasible with both agents~\(1\) and \(3\) envying agent~\(2\).
Consequently \(v_3(I)>v_3(L+g)-f_3\), so \(v_3(A)<f_3\).

Every \(3\)-high subset of \(\mathcal D-g+I\) contains \(\mathcal D-g\). Indeed
\(v_2(\mathcal D-g-h+I)<f_2\), so \(v_3(\mathcal D-g-h+I)<f_3\) by our supposition. If a
bundle contains \(h\) but misses some \(k\in \mathcal D-g-h\), replacing \(h\)
by \(g\) strictly increases its value to agent~\(3\) and puts it in
\(\mathcal D-h-k+I\). Yet \(v_2(\mathcal D-h-k+I)<f_2\) by \(v_2(I)<\beta\)
and \(v_2(k)>v_2(h)\).

If \(v_3(\mathcal D-g+I)>f_3\), take a minimal \(3\)-high subset
\(U=\mathcal D-g+I_0\). Then \(v_1(U)\ge \tau_1(\mathcal D)\). If \(v_2(U)>f_2\), apply
Lemma~\ref{w:capexception} in both directions at \(U,A\) with agent~\(3\)
on \(R\). Otherwise \(U,A,R\) is feasible with agent~\(3\) envying
agent~\(1\), while agent~\(1\) envies agent~\(2\) or witnesses toward \(A\ne L\).
Both are impossible, so \(v_3(\mathcal D-g+I)<f_3\). The same comparisons
at \(\mathcal D-g+I,A\) force \(v_2(\mathcal D-g+I)<f_2\). To see the resulting
contradiction, give \(\mathcal D-g+I,A,R\) to agents~\(1,2,3\), respectively.
The first agent receives at least \(\tau_1(\mathcal D)\ge\tau_1(A)\) and values
\(R\) below her floor. The second receives more than her floor
and values both other bundles below it. The third receives her
floor and values both other bundles below it as well. All goods
are assigned, so this is a completion.

\end{proof}

\subsubsection{Finding a bundle outside \(R+h\) that meets only agent 3's floor}\label{w:twoprivsection}

We seek a private bundle in \(\mathcal D-h+L\).
Lemma~\ref{w:twoBlow} gives a bundle \(P\) there with
\(v_3(P)>f_3\) and \(v_2(P)<f_2\). We do not yet know
whether \(v_1(P)<f_1\). Even without this inequality,
the presence of \(P\) outside \(R+h\) forces agent~\(2\)'s
strong envy toward \(R+h\) to persist when we remove any
\(E\subseteq R\) worth less to agent~\(3\) than \(h\).
The next lemma records this fact in a form that applies
to every such \(P\).

\begin{lemma}\label{w:uniform}
Suppose \(P\subseteq \mathcal D-h+L\) is high for agent~\(3\) and low for agent~\(2\).
Write \(Q=\mathcal D-h+L-P\). For every \(E\subseteq R\) with \(v_3(E)<v_3(h)\)
we have
\begin{equation}\label{w:uniformeq}
 v_2(R-E+h)>f_2,\qquad \tau_2(R-E+h)>\tau_2(\mathcal D) .
\end{equation}
If \(V=R-E+h\) is minimal \(3\)-high and \(v_1(V)>f_1\),
then also
\begin{equation}\label{w:uniformmore}
 v_1(Q)<f_1,\qquad \tau_2(V)>v_2(Q).
\end{equation}
All assertions hold with agents~\(1\) and \(2\) interchanged, assuming
the corresponding existence of a \(3\)-high, \(1\)-low bundle
in \(\mathcal D-g+L\).
\end{lemma}

\begin{proof}
The first inequality of \eqref{w:uniformeq} follows by the
mirror of Lemma~\ref{w:twoterminal}. We have
\(v_2(Q)>\tau_2(\mathcal D),\ v_3(Q)<f_3\) by the totals on \(\mathcal D-h+L\).
Suppose \(V\) is minimal \(3\)-high and \(v_1(V)>f_1\).
If \(v_1(Q)>f_1\), then \(v_1(P)<f_1\) by \(v_1(\mathcal D-h+L)<2f_1\).
The bundles \(Q,V\) are high for agents~\(1\) and \(2\) with agent~\(3\) on \(P\)
covering both on deletion, impossible by Lemma~\ref{w:capexception}
in both directions. Thus \(v_1(Q)<f_1\).

Suppose now \(\tau_2(V)\le v_2(Q)\). If \(v_1(P)>f_1\), apply
the same lemma in both directions at \(P,V\) shared by
agents~\(1\) and \(3\) with agent~\(2\) on \(Q\). Thus \(v_1(P)<f_1\), and
\(V,Q,P\) is feasible. Either agent~\(3\) witnesses toward \(V\)
or agent~\(3\) envies agent~\(1\) despite \(v_2(V)>f_2\). This proves
\eqref{w:uniformmore}.

To see the second inequality of \eqref{w:uniformeq}, extend
\(E\) maximally under \(v_3(E)<v_3(h)\), so \(V\) becomes minimal
\(3\)-high. If \(\tau_2(V)\le \tau_2(\mathcal D)\), then \(v_1(V)>f_1\) by
Lemma~\ref{w:Ttest}, contradicting \eqref{w:uniformmore}.
This bound passes to the original \(E\) by monotonicity
of deletion values. The argument is independent of the order of \(v_3(g),v_3(h)\).
\end{proof}

In particular, by Lemmas~\ref{w:twoBlow} and~\ref{w:uniform},
if \(F\subseteq R\) is maximal under \(v_2(F)<e\), then
\begin{equation}\label{w:uniformF}
 v_3(F)>v_3(h) .
\end{equation}
Indeed \(\tau_2(R-F+h)\le \tau_2(\mathcal D)\) since \(v_2(R)<f_2\) and
\(v_2(R+h)=\tau_2(\mathcal D)+e\).

The bundle from Lemma~\ref{w:twoBlow} is private if it is
also below \(f_1\). The difficulty is that agents~\(1\) and
\(3\) may both want it. The following lemma treats this situation
after shrinking the bundle to a minimal \(3\)-high set \(U\).
First we find a subset \(J\) of \(L\) worth little to agent~\(1\)
and a great deal to agent~\(2\). We then enlarge a subset of
\(R+J\) to obtain two disjoint bundles outside it. One of them,
\(C\), will be valuable enough to agent~\(3\) to survive the loss
of \(h\) once we establish \(v_3(J)>v_3(h)\). We state all the bounds because we will use this
argument again with agents~\(1\) and \(2\) interchanged.

\begin{lemma}\label{w:twoshared}
Let \(U\subseteq \mathcal D+L\) satisfy
\begin{equation}\label{w:twosharedhyp}
\begin{aligned}
 &v_3(U)>f_3\ge\tau_3(U),\qquad v_1(U)=f_1+t>f_1,\qquad v_2(U)=f_2-s<f_2,\\
 &v_3(M-U)<2f_3,\qquad v_1(M-U)<2\max\{f_1,\tau_1(U)\}.
\end{aligned}
\end{equation}
There is a set \(J\subseteq L-U\) with
\begin{equation}\label{w:twosharedJ}
 v_1(J)<\min\{f_1-v_1(R),v_1(g)+\delta-2t\},\qquad v_2(J)>v_2(h)+\eta+s .
\end{equation}
Every \(2\)-high subset of \(R+J\) has deletion value for agent~\(3\)
above \(v_3(U)\), and every minimal \(2\)-high subset is low
for agent~\(1\) and has a trigger for agents~\(2\) and \(3\) with agent~\(1\) third,
satisfying \eqref{w:movehyp} in those roles. There are disjoint
\(1\)-low bundles \(C,P\subseteq \mathcal D+L-J\) with
\begin{equation}\label{w:twosharedMP}
 v_3(C)>f_3+v_3(J),\qquad v_2(P)>v_2(R+J) .
\end{equation}
These assertions hold also with agents~\(1\) and \(2\) interchanged.
\end{lemma}

\begin{proof}
\emph{Finding \(J\) from a failed completion.}
Put \(V=\mathcal D+L-U\). Subtracting the value of \(R\)
from that of \(M-U\) gives \(v_3(V)<f_3\), and
\(v_2(V)=f_2+v_2(h)+\eta+s\). Also
\[
 2f_1+2\delta+d-t=v_1(M-U)
   <2\max\{f_1,\tau_1(U)\}\le 2(f_1+t),
\]
so \(3t>2\delta+d\). Consider the complete allocation
\((U,V,R)\). Agent~\(2\) values both other bundles below her
floor. Agent~\(3\) has \(f_3\ge\tau_3(U)\) and \(f_3>v_3(V)\).
Agent~\(1\) prefers \(U\) to \(R\). Consequently the only way
this allocation can fail is that \(\tau_1(V)>v_1(U)\).

Choose \(W\subseteq V\) minimal above \(v_1(U)\) for agent~\(1\).
It is low for agent~\(2\), since otherwise \(U,W,R\) is feasible
with agent~\(1\) envying agent~\(2\) and agent~\(3\) envying agent~\(1\).
Thus \(J=V-W\) satisfies
\[
 v_1(J)<v_1(g)+\delta-2t<v_1(g),\qquad v_2(J)>v_2(h)+\eta+s ,
\]
where the last strict bound on \(v_1(J)\) uses \(2t>\delta\).
Every good of \(\mathcal D\) is worth at least \(v_1(g)\) to
agent~\(1\), so \(J\subseteq L-U\). Moreover,
\[
 v_1(R+J)<v_1(R+g)+\delta-2t
          =f_1+2\delta+d-2t<f_1+t=v_1(U).
\]

\emph{What agent~\(3\) must value in \(R+J\).}
If \(Z\subseteq R+J\) is high for agent~\(2\),
apply Lemma~\ref{w:capexception} at \(U\) shared by agents~\(1\) and \(3\) with
agent~\(2\) on \(Z\), using \(W\). Since \(v_1(W)>v_1(U)\) and
\(v_2(W)<f_2\), this forces \(\tau_3(Z)>v_3(U)\).

\emph{Obtaining the bounds outside a minimal \(Z\).}
Choose any such \(Z\) minimal high for agent~\(2\), possible by
\(v_2(J)>v_2(h)>f_2-v_2(R)\). Then \(\tau_2(Z)<f_2\), since \(J\)
cannot contain \(L\) by \(v_1(J)<v_1(g)<f_1\). Outside \(Z\) split off
\(W\), leaving a bundle containing \(U\). This split has values to agent~\(1\)
above \(f_1\) and above \(v_1(Z)\), and \(W\) is light for agents~\(2\) and \(3\).
Thus Lemma~\ref{w:balance} gives the two upper bounds in
\eqref{w:movehyp} for agents~\(2\) and \(3\), in particular \(v_2(M-Z)<2f_2\).
Write \(Z=R-E+J'\) with \(J'\subseteq J\), and put
\(O=L-J'+E+h\), so that \(M=O+(\mathcal D-h)+Z\).
For example, \(v_2(M)=2f_2+v_2(R+h)+\eta\), so subtracting
the upper bound \(2f_2\) on \(v_2(M-Z)\) gives the first lower
bound below. Subtracting \(v_2(\mathcal D-h)=\tau_2(\mathcal D)\) from \(v_2(M-Z)\)
gives the upper bound on \(v_2(O)\). Thus
\[
\begin{aligned}
 v_2(Z)&>v_2(R+h)+\eta>\tau_2(\mathcal D),& v_2(O)&<f_2-\eta,\\
 v_1(O)&\ge f_1+v_1(h)-v_1(J)>f_1+G+2t,& v_1(U)&>v_1(Z).
\end{aligned}
\]

\emph{Finding a trigger for \(Z\).}
Consider \((O,\mathcal D-h,Z)\). For agent~\(1\) we have
\(v_1(O)>v_1(U)>v_1(Z)\) and \(v_1(\mathcal D-h)<f_1\).
For agent~\(2\) both \(v_2(O)\) and \(\tau_2(Z)\) are below
\(f_2\). Agent~\(3\) values \(Z\) above her floor and \(\mathcal D-h\)
below it. As all goods are used, we must have
\(\tau_3(O)>v_3(Z)\).
Choose \(V'\subseteq O\) minimal above \(v_3(Z)\) for agent~\(3\).
We claim \(v_1(Z),v_1(V')<f_1\). If \(v_1(Z)>f_1\) and
\(v_1(V')<v_1(Z)\), the triple \(Z,\mathcal D-h,V'\) is feasible with
agent~\(3\) witnessing toward \(Z\), since \(v_3(\mathcal D-h)<f_3<v_3(Z)\).
If \(v_1(V')>f_1\) and \(v_1(V')>v_1(Z)\), the triple \(V',\mathcal D-h,Z\)
is feasible with agent~\(2\) envying agent~\(3\) and agent~\(3\) envying agent~\(1\).
In this last trial agent~\(2\) covers \(Z\) on deletion by
\(\tau_2(Z)<f_2\), and agent~\(3\) covers \(V'\) on deletion by
minimality. This proves the claim.

\emph{Enlarging to \(R+J\).}
We have just exhibited a trigger \(V'\) for \(Z\) with agent~\(1\)
third. The remaining inequality \(v_1(M-Z)>2f_1\) follows already
from \(U,W\), and
\[
 v_1(M-R-J)=v_1(U+W)>2f_1 .
\]
Hence Lemma~\ref{w:move} applies to \(R+J\), yielding
\(v_1(R+J)<f_1\) and the disjoint bundles in \eqref{w:twosharedMP}.
This proves also \(v_1(J)<f_1-v_1(R)\). The proof is independent of
the order of \(v_3(g),v_3(h)\).
\end{proof}

The last two inequalities of Lemma~\ref{w:twoshared} have
different jobs. The bound on \(P\) makes \(C\) inexpensive for
agent~\(2\). Once we show that
\(v_3(J)>v_3(h)\), the excess of \(v_3(C)\) over \(f_3\) lets us
remove \(h\) and place the resulting bundle inside \(\mathcal D-h+L\).

\begin{corollary}\label{w:twoexists}
There is a private bundle in \(\mathcal D-h+L\). More specifically, if
any \(U\subseteq \mathcal D+L\) satisfies \eqref{w:twosharedhyp}, then
there is a private bundle in \(\mathcal D-h+L\) with value to agent~\(2\) below \(f_2-e\).
\end{corollary}

\begin{proof}
Given such a \(U\), take the sets \(J,C,P\) from
Lemma~\ref{w:twoshared}. Choose \(F\subseteq R\) maximal
under \(v_2(F)<e\), so \(v_3(F)>v_3(h)\) by \eqref{w:uniformF}.
Then \(R-F+J\) is high for agent~\(2\), since
\(v_2(J)>v_2(h)+\eta>f_2-v_2(R)+e\). Its deletion value for agent~\(3\) exceeds
\(v_3(U)>f_3\), giving \(v_3(J)>v_3(F)>v_3(h)\).
We also have
\[
 v_2(C)<f_2+v_2(h)+\eta+f_2-v_2(R)-2v_2(J)<f_2-e .
\]
Removing \(h\) from \(C\) if present thus produces the asserted
private bundle in \(\mathcal D-h+L\), since \(v_3(C)>f_3+v_3(J)>f_3+v_3(h)\).

To prove existence unconditionally, shrink the bundle from
Lemma~\ref{w:twoBlow} to \(U\subseteq \mathcal D-h+L\) minimal \(3\)-high.
If \(v_1(U)<f_1\), it is private. If \(v_1(U)>f_1\), then
\(\mathcal D-h+L-U,R+h\) is a split outside \(U\) with both values to agent~\(2\)
above \(f_2\) and the first bundle light for agents~\(1\) and \(3\). Indeed
\(v_1(\mathcal D-h+L)<2f_1,\ v_3(\mathcal D-h+L)<2f_3\). Lemma~\ref{w:balance} gives
\eqref{w:twosharedhyp}, so the first paragraph applies.
\end{proof}

We next choose how much of \(L\) to transfer to \(\mathcal D-h\),
leaving \(h\) with the rest of \(L\). We maximize the smaller
of the resulting two values to agent~\(2\). If agent~\(1\)
can still take the bundle containing \(h\), we locate a precise
obstruction for agent~\(3\), namely a deletion of the other bundle
worth more than \(R\). Both branches below use this observation.

\begin{lemma}\label{w:balancedK}
Suppose \(I\subseteq L\) maximizes
\(\min\{v_2(I),\beta-v_2(I)\}\) and \(v_1(I)<v_1(h)\).
Then \(v_2(I)+\tau_2(I)<\beta\) and \(\tau_3(\mathcal D-h+I)>f_3\).
Furthermore, there is a bundle \(A\subseteq L-I+h\) high
for agents~\(1\) and \(2\) with \(\tau_3(A)\le f_3\).
\end{lemma}

\begin{proof}
The smaller value to agent~\(2\) of \(\mathcal D-h+I,L-I+h\) is
\(\tau_2(\mathcal D)+\min\{v_2(I),\beta-v_2(I)\}\). Hence by the mirror of
Lemma~\ref{w:balancedI}, this split is balanced for agent~\(2\)
and \(v_2(I)+\tau_2(I)<\beta\).
If \(v_3(I)>v_3(L+h)-f_3\), put \(A=L-I+h\). Then \(v_3(A)<f_3\)
and \(A\) is high for agents~\(1\) and \(2\) since \(v_1(I)<v_1(h),\ v_2(I)<\beta\).
Otherwise extend \(I\) to \(J\subseteq L\) maximal under
\(v_3(J)<v_3(L+h)-f_3\), and put \(A=L-J+h\). This bundle is minimal
\(3\)-high and high for agents~\(1\) and \(2\) by Lemma~\ref{w:twosmall}.

Suppose \(\tau_3(\mathcal D-h+I)\le f_3\). If \(v_1(\mathcal D-h+I)>f_1\), apply
Lemma~\ref{w:capexception} in both directions at \(A,\mathcal D-h+I\) with agent~\(3\)
on \(R\). If \(v_1(\mathcal D-h+I)<f_1\), the triple \(A,\mathcal D-h+I,R\) is feasible
since \(v_2(\mathcal D-h+I)\ge\tau_2(L-I+h)\ge\tau_2(A)\).
If \(v_3(A)<f_3\), this is complete by our choice of \(A\).
Otherwise agent~\(3\) envies agent~\(1\) while agent~\(2\) envies agent~\(1\) or
witnesses toward \(A\ne L\), both impossible. This proves
\(\tau_3(\mathcal D-h+I)>f_3\).
\end{proof}

We will also use the following immediate consequence of the
same optimization. If \(J\supseteq I\) and \(v_2(J)<\beta\), then
\begin{equation}\label{w:balancedKdiff}
 2v_2(J-I)<\beta .
\end{equation}
Indeed otherwise
\(\min\{v_2(J-I),\beta-v_2(J-I)\}=\beta-v_2(J-I)>v_2(I)\),
contradicting maximality of the minimum at \(I\).

\subsubsection{Trying to lower the value of \(R+h\) below agent 1's floor}
\label{w:large}

We now consider whether removing some \(E\subseteq R\) from
\(R+h\) can bring the bundle below agent~\(1\)'s floor while
keeping it above agent~\(3\)'s floor. Our goal in this section
and Section~\ref{w:largedisjoint} is to rule out such a removal.
We will use the following consequence of the upper bounds in
Lemma~\ref{w:balance}. It holds independently of \eqref{w:both}.

\begin{lemma}\label{w:overlap}
Let \(i,j,k\) be the three agents in any order. Suppose two sets \(B_1,B_2\)
are high in \(i,j\) and low in \(k\), and for \(r=i,j\) and
\(\ell=1,2\) we have
\[
 v_r(M-B_\ell)<2\max\{f_r,\tau_r(B_\ell)\}.
\]
If \(B_1,B_2\) are disjoint, then \(v_k(M-B_1-B_2)<f_k\).
\end{lemma}

\begin{proof}
Let \(W=M-B_1-B_2\) and suppose \(v_k(W)\ge f_k\).
For each \(r=i,j\), let \(B_\ell\) be the set of lower value for agent~\(r\).
Then
\[
 v_r(W)<2v_r(B_\ell)-v_r(B_{3-\ell})\le v_r(B_\ell) .
\]
Thus \(W\) is low enough in \(i,j\) to apply Lemma~\ref{w:capexception}
at \(B_1,B_2\) in both directions with \(k\) on \(W\).
\end{proof}

We now begin the first branch. An \(E\) as below would allow
agent~\(3\) to gain by exchanging \(E\) for \(h\) while making
her new bundle unattractive to agent~\(1\). Our aim is to use
this freedom to construct a completion.

Suppose, aiming at a contradiction, there is a subset of \(R\)
of value to agent~\(3\) below \(v_3(h)\) and value to agent~\(1\) above \(v_1(R+h)-f_1\).
Fix an inclusion-minimal such subset \(E\), so
\begin{equation}\label{w:largeE}
 E\subseteq R,\qquad v_3(E)<v_3(h),\qquad v_1(E)>v_1(R+h)-f_1=G+2\delta+d .
\end{equation}
Let \(V=R-E+h\). This bundle is low for agent~\(1\), high for agent~\(3\),
and has \(v_2(V)>\tau_2(\mathcal D)\) by Lemma~\ref{w:uniform}.

The new bundle \(V\) strengthens the half-value comparison
from Lemma~\ref{w:twoterminal}. The extra term \(v_1(E)\)
will force the transfers from \(L\) to be large.

\begin{lemma}\label{w:largeprices}
For \(Z\subseteq \mathcal D-g+L+E\) we have
\begin{equation}\label{w:largehalf}
 v_3(Z)>f_3\quad\Longrightarrow\quad 2v_1(Z)>2f_1+\delta+v_1(E).
\end{equation}
Furthermore
\begin{equation}\label{w:largecleaneq}
 v_1(E)<v_1(g)+G,\quad \tau_1(\mathcal D-h+E)<f_1,\quad v_3(\mathcal D-h+E)<f_3,\quad v_3(\mathcal D)-f_3<v_3(h)-v_3(E).
\end{equation}
\end{lemma}

\begin{proof}
Inside \(R-E+g\), which is high for agent~\(3\) and low for agent~\(1\),
take a minimal \(3\)-high bundle. As in the proof of
Lemma~\ref{w:twoterminal}, it is high for agent~\(2\) and terminal
for agents~\(2\) and \(3\) with agent~\(1\) third. Its complement contains \(\mathcal D-g+L+E\).
Now \eqref{w:halftest} gives \eqref{w:largehalf}.

Next take a minimal \(3\)-high bundle inside \(V\).
This is low for agent~\(1\) and high for agent~\(2\) by \eqref{w:uniformeq}.
Again the exterior split \(L\) and the rest meets \(f_1\) on
both sides with \(L\) light, and the exterior value to agent~\(1\)
exceeds \(2f_1\). Thus \eqref{w:movehyp} holds by
Lemma~\ref{w:balance}. The private bundle in \(\mathcal D-h+L\) from
Corollary~\ref{w:twoexists} rules out terminality by
Lemma~\ref{w:terminalcase}, since it is low for agent~\(1\) and
high for agent~\(3\), whereas the deletion value for agent~\(3\) of the chosen
bundle is at most \(f_3\).

If \(v_1(E)>v_1(g)+G\), the enlargement to \(V+g\) has outside
value to agent~\(1\) \(v_1(\mathcal D-g-h+L+E)>2f_1\). Lemma~\ref{w:move} thus gives
a \(3\)-high, \(1\)-low bundle in \(\mathcal D-g-h+L+E\), contradicting
\eqref{w:largehalf}. Equality \(v_1(E)=v_1(g)+G\) would imply
\(v_1(\mathcal D-g-h+E)=f_1\), impossible. Also if \(F\subseteq E\)
has \(v_1(F)>G\), then \(v_1(\mathcal D-h+L+F)>2f_1\). Enlarge to
\(R-F+h\) to obtain \(v_1(R-F+h)<f_1\), or \(v_1(F)>v_1(R+h)-f_1\).
By minimality of \(E\), every proper \(F\subsetneq E\)
therefore has \(v_1(F)<G\).

It follows that \(\tau_1(\mathcal D-h+E)<f_1\). Indeed, deleting from
\(E\) uses the last bound, and deleting from \(\mathcal D-h\) removes
at least \(v_1(g)\) for agent~\(1\) while \(v_1(E)<v_1(g)+G\).
If \(v_3(\mathcal D-h+E)>f_3\), the bundles \(\mathcal D-h+E,V\) share agents~\(2\) and \(3\)
with agent~\(1\) on \(L\) covering both on deletion, contradicting
Lemma~\ref{w:capexception} in both directions. Thus \(v_3(\mathcal D-h+E)<f_3\),
equivalently \(v_3(\mathcal D)-f_3<v_3(h)-v_3(E)\).
\end{proof}

We need to apply the preceding comparison to the maximizing
split of Lemma~\ref{w:balancedK}. The second implication below
puts every maximizer in the required range, since it applies to
any \(I\) satisfying the inequality from Lemma~\ref{w:balancedI}
with agents~\(1\) and \(2\) interchanged.

\begin{lemma}\label{w:largeI}
For any \(I\subseteq L\),
\begin{align}
 v_1(I)>v_1(g),\quad v_2(I)<v_2(g)
   &\quad\Longrightarrow\quad v_3(I)>v_3(L+g)-f_3 ,\label{w:largeintersection}\\
 v_2(I)+\tau_2(I)<\beta
   &\quad\Longrightarrow\quad v_1(I)<v_1(g) .\label{w:largeoptimizer}
\end{align}
\end{lemma}

\begin{proof}
For \eqref{w:largeintersection}, suppose \(v_3(I)<v_3(L+g)-f_3\).
Then \(A=L-I+g\) and \(V\) are disjoint, high for agents~\(2\) and \(3\)
and low for agent~\(1\). Outside \(V\) split \(L,\mathcal D-h+E\), and outside
\(A\) split \(\mathcal D-g,R+I\). Both splits have values to agent~\(1\) at least
\(f_1\) with the first bundle light, since \(v_1(E)>G\)
and \(v_1(I)>v_1(g)>f_1-v_1(R)\). The upper bounds of Lemma~\ref{w:balance}
therefore apply to \(A,V\). Yet the joint remainder
\(\mathcal D-g-h+I+E\) is high for agent~\(1\) since \(v_1(\mathcal D-g-h)=f_1-v_1(g)-G\).
This contradicts Lemma~\ref{w:overlap}.

For \eqref{w:largeoptimizer}, suppose \(v_2(I)+\tau_2(I)<\beta\)
and \(v_1(I)>v_1(g)\). Then \(v_3(I)>v_3(L+g)-f_3\) by
\eqref{w:largeintersection}. Apply the mirror of
Lemma~\ref{w:capretainreduction}. Its assumptions hold since
\(v_1(R+h)>f_1\), every \(3\)-high subset of \(\mathcal D-g+L\) is high
for agent~\(1\) by \eqref{w:largehalf}, and \(v_2(I)<\beta\).
It follows that every \(3\)-high bundle inside \(\mathcal D-g+I\) contains
\(\mathcal D-g\). Otherwise that lemma gives a \(3\)-high subset of
\(\mathcal D-g+L\) of value to agent~\(1\) less than \(f_1+\delta-t\) for some
\(2t>\delta\), contrary to \eqref{w:largehalf}.

The bundle \(Z=L-I+g\) is low for agents~\(1\) and \(3\), high for agent~\(2\),
and
\[
 \tau_2(\mathcal D-g+I)=f_2-\Delta+\tau_2(I)<v_2(Z).
\]
Here \(I\) is nonempty and every good in it has value to agent~\(2\)
less than \(v_2(h)\). Thus the complete trial \(\mathcal D-g+I,Z,R\) requires
\(\tau_3(\mathcal D-g+I)>f_3\). A minimal \(3\)-high bundle in a high deletion
is \(U=\mathcal D-g+F\) for a nonempty proper \(F\subsetneq I\).
Now \(U,Z,R\) is feasible with agent~\(3\) envying agent~\(1\), so
isolation gives \(v_2(R+I-F)>v_2(Z)\). But
\[
 v_2(R+I-F)\le v_2(R)+\tau_2(I)
 <f_2+\beta-v_2(I)<v_2(Z),
\]
a contradiction.
\end{proof}

\subsubsection{Completing the allocation with two distinct goods from \(L\)}\label{w:largedisjoint}

Continue to assume \eqref{w:largeE}, with \(E\) chosen
inclusion-minimally as in Section~\ref{w:large}. We find two
disjoint subsets of \(L\) whose values to agents~\(1\) and \(2\)
lie in narrow ranges. We then show that both subsets must
be singletons and use them to complete the allocation.

\begin{lemma}\label{w:largecross}
For \(F\subseteq L\) with \(v_2(F)<\beta\) and \(v_1(F)<v_1(g)\),
\begin{equation}\label{w:largecrossprice}
 v_3(\mathcal D-h+F)>f_3\quad\Longrightarrow\quad
 v_1(F)>v_1(E)-\delta>G,\qquad v_2(F)>v_2(E)-\eta .
\end{equation}
There exists \(I_0\subseteq L\) maximizing
\(\min\{v_2(I_0),\beta-v_2(I_0)\}\) with
\begin{equation}\label{w:largeIzero}
 v_2(I_0)+\tau_2(I_0)<\beta,\qquad G<v_1(I_0)<v_1(g),\qquad
 \tau_3(\mathcal D-h+I_0)>f_3 .
\end{equation}
\end{lemma}

\begin{proof}
If \(v_3(\mathcal D-h+F)>f_3\), then \(v_3(F)>f_3-v_3(\mathcal D-h)>v_3(E)\) by
\eqref{w:largecleaneq}. Thus \(U=R-E+F\) is high for agent~\(3\).
It is low for agent~\(1\) since \(v_1(E)>v_1(R+h)-f_1\), and
\(v_2(U)<f_2+v_2(h)\) since \(v_2(F)<\beta\). By Lemma~\ref{w:crossedLT}
and its mirror, the complement \(L-F+E\) in \(L+R\) must have
value to agent~\(1\) below \(\tau_1(\mathcal D)\) and value to agent~\(2\) below \(\tau_2(\mathcal D)\). Indeed a higher value
for either agent would force \(\tau_2(U)>v_2(\mathcal D)>f_2+v_2(h)\) or
\(\tau_1(U)>v_1(\mathcal D)>f_1\). This proves \eqref{w:largecrossprice},
using \(v_1(E)-\delta>G\) from \eqref{w:largeE}.

Take any maximizer \(I_0\). By the mirror of
Lemma~\ref{w:balancedI}, \(v_2(I_0)+\tau_2(I_0)<\beta\),
so \(v_1(I_0)<v_1(g)\) by \eqref{w:largeoptimizer}.
Thus \(\tau_3(\mathcal D-h+I_0)>f_3\) by Lemma~\ref{w:balancedK}, and
\eqref{w:largecrossprice} gives \(v_1(I_0)>G\).
\end{proof}

Consider any \(I\subseteq L\) such that
\begin{equation}\label{w:largepairhyp}
 G<v_1(I)<v_1(g),\qquad v_2(I)<\beta,\qquad
 v_1(F)<G\quad(F\subsetneq I).
\end{equation}
At least one exists by shrinking \(I_0\) minimally above \(G\)
for agent~\(1\). A tie \(v_1(F)=G\) is impossible since
\(\mathcal D-h+F\ne L\).

For each such \(I\), we try giving \(R-E+I\) to agent~\(3\).
The next lemma gives two key inequalities. Agent~\(3\) values
\(I\) more than \(h\), and agent~\(2\)'s value of \(I\) has a
uniform lower bound. We will add these bounds for two disjoint
choices of \(I\).

\begin{lemma}\label{w:largepair}
For \(I\) satisfying \eqref{w:largepairhyp}, put
\(A=L-I+h\), \(P=R-E+I\). There is a good \(k\in \mathcal D-g-h\)
with \(v_3(\mathcal D-h-k+I)>f_3\). Moreover,
\begin{equation}\label{w:largepaireq}
\begin{aligned}
 &v_3(I)>f_3-v_3(\mathcal D-h)+v_3(k)>v_3(h),\qquad \tau_1(\mathcal D-h+I)<f_1,\qquad v_1(I)>v_1(E),\\
 &v_1(P)<f_1,\qquad v_3(P)>f_3+v_3(k),\qquad v_3(A)<f_3,\\
 &v_2(P),v_2(A)>v_2(\mathcal D-h+E),\qquad 3v_2(I)>v_2(h)+\eta+2(f_2-v_2(R))+3v_2(E).
\end{aligned}
\end{equation}
Outside \(P\) the upper bounds of Lemma~\ref{w:balance}
hold for agents~\(2\) and \(3\).
\end{lemma}

\begin{proof}
The bundles \(\mathcal D-h+I,A\) are high for agents~\(1\) and \(2\). If \(v_3(I)<v_3(L+h)-f_3\),
shrink \(A\) to a minimal \(3\)-high bundle \(L-J+h\) by
extending \(I\) maximally under this bound as before, retaining
both high values by Lemma~\ref{w:twosmall}. Otherwise \(v_3(A)<f_3\)
already. In either case we obtain \(\tau_3(\mathcal D-h+I)>f_3\) by
Lemma~\ref{w:capexception} in both directions with agent~\(3\) on \(R\).
A \(3\)-high deletion cannot omit an item of \(I\), by
\eqref{w:largecrossprice} and minimality. Omitting \(g\) would
leave \(\mathcal D-g-h+I\subseteq \mathcal D-g+L\) with \(v_1(\mathcal D-g-h+I)<f_1\), contrary to
\eqref{w:largehalf}. Hence for some \(k\in \mathcal D-g-h\) we have
\(v_3(\mathcal D-h-k+I)>f_3\), or \(v_3(I)>f_3-v_3(\mathcal D-h)+v_3(k)\). Since \(v_3(k)>v_3(\mathcal D)-f_3\)
and \(f_3-v_3(\mathcal D-h)>v_3(E)\), this gives \(v_3(I)>v_3(h)\), \(v_3(A)<f_3\)
and \(v_3(P)>f_3+v_3(k)\).

Every good in \(I\) has value to agent~\(1\) less than every good in \(\mathcal D-h\),
so \(\tau_1(\mathcal D-h+I)<f_1\) by minimality. If \(v_1(I)<v_1(E)\),
consider the bundles \(\mathcal D-h+I,V\), both high for agents~\(2\) and \(3\).
Row~\(1\) on \(L-I+E\) covers both on deletion. This last bundle
is low for agent~\(3\) by \(v_3(I)>v_3(h)>v_3(E)\), and has value to agent~\(2\) below
\(\tau_2(\mathcal D)\) by \eqref{w:largecrossprice}. But \(v_2(V)>\tau_2(\mathcal D)\), so
Lemma~\ref{w:capexception} in both directions is a contradiction.
Thus \(v_1(I)>v_1(E)\). Also \(v_1(P)<f_1\) by \(v_1(I)<v_1(g)<v_1(h)\)
and \(v_1(E)>v_1(R+h)-f_1\).

To obtain the two \(v_2\)-bounds, first apply Lemma~\ref{w:balance}
at \(A\) shared by agents~\(1\) and \(2\). The exterior split \(R,\mathcal D-h+I\)
reaches \(f_3\) for agent~\(3\) on both sides with \(R\) light.
In particular
\[
 v_2(P)+v_2(\mathcal D-h+E)=v_2(M-A)<2\max\{f_2,\tau_2(A)\}\le 2v_2(A).
\]
If \(v_2(P)\le v_2(\mathcal D-h+E)\), then \(v_2(P)<v_2(A)\). The bundles
\(A,\mathcal D-h+E\) are high for agents~\(1\) and \(2\) and low for agent~\(3\) by
\eqref{w:largecleaneq}, with \(v_1(\mathcal D-h+E)>f_1\) since \(v_1(E)>G\).
Thus Lemma~\ref{w:capexception} in both directions with agent~\(3\) on \(P\)
gives a contradiction. Hence \(v_2(P)>v_2(\mathcal D-h+E)\), and the last
display yields \(v_2(A)>v_2(\mathcal D-h+E)\) as well.

Now apply Lemma~\ref{w:balance} at \(P\) shared by agents~\(2\) and \(3\)
with exterior \(v_1\)-split \(A,\mathcal D-h+E\), where \(\mathcal D-h+E\) is light.
This gives both promised upper bounds. In particular
\[
 v_2(A)+v_2(\mathcal D-h+E)<2v_2(P),
\]
equivalent to the last inequality of \eqref{w:largepaireq}.
\end{proof}

So far we have only one set \(I\), inside a maximizing \(I_0\).
We construct another one outside \(I_0\). The two sets
together must be so valuable to agent~\(1\) that neither can
be split into two nonempty proper subsets. In the next lemma
and its application, \(i\) and \(j\) denote individual goods of
\(L\).

\begin{lemma}\label{w:largesingletons}
There are distinct goods \(i,j\in L\), each satisfying
\eqref{w:largepairhyp} as a singleton, with
\begin{equation}\label{w:largesingletonseq}
 v_2(i)+v_2(j)<\beta-v_2(E),\qquad v_1(i)+v_1(j)>v_1(h)+v_1(E) .
\end{equation}
\end{lemma}

\begin{proof}
Take \(I_0\) from Lemma~\ref{w:largecross} and
\(I\subseteq I_0\) satisfying \eqref{w:largepairhyp}.
Keep \(P=R-E+I\) and \(A_0=L-I_0+h\). We have
\(v_3(A_0)<f_3\) since \(v_3(I_0)\ge v_3(I)>v_3(h)\).

We need a minimal subset of \(A_0\) above \(v_2(\mathcal D-h+E)\) for agent~\(2\).
To see that it exists and to control its value to agent~\(1\), note
that any \(Z=L-J+h\subseteq A_0\) with \(v_1(Z)>f_1,\ v_2(Z)>f_2\)
has
\begin{equation}\label{w:largeZ}
 \tau_2(Z)>v_2(\mathcal D-h+E).
\end{equation}
Indeed the split \(R,\mathcal D-h+J\) outside \(Z\) reaches \(f_3\)
on both sides with \(R\) light, since \(J\supseteq I_0\).
By Lemma~\ref{w:balance},
\[
 2\max\{f_2,\tau_2(Z)\}>v_2(M-Z)\ge v_2(\mathcal D-h+E)+v_2(P)>2v_2(\mathcal D-h+E).
\]
Apply \eqref{w:largeZ} first to \(A_0\), using
\(v_1(I_0)<v_1(g),\ v_2(I_0)<\beta\). We may thus choose a subset of
\(A_0\) minimal above \(v_2(\mathcal D-h+E)\) for agent~\(2\). It contains \(h\)
since \(v_2(L)=f_2\), so is \(L-J+h\) with \(J\supseteq I_0\).
By \eqref{w:largeZ} and minimality this subset is low for agent~\(1\).
Consequently
\[
 v_1(J)>v_1(h),\qquad v_2(J)<\beta-v_2(E).
\]

Put \(J'=J-I_0\). We have \(2v_2(J')<\beta\) by
\eqref{w:balancedKdiff}. Thus
\(v_2(J')+\tau_2(J')<\beta\) and \(v_1(J')<v_1(g)\) by
\eqref{w:largeoptimizer}. Since \(v_1(J')>v_1(h)-v_1(g)>G\), we can
take \(I'\subseteq J'\) satisfying \eqref{w:largepairhyp}.
In particular \(I,I'\) are disjoint and
\(v_2(I)+v_2(I')<\beta-v_2(E)\).

We claim \(v_1(I)+v_1(I')>v_1(h)+v_1(E)\). Otherwise use the two
disjoint bundles \(P,\mathcal D-h+I'\), both high for agents~\(2\) and \(3\). Put
\[
 W=L-I-I'+h+E .
\]
Then \(v_1(W)\ge f_1\), so agent~\(1\) on \(W\) covers both bundles on
deletion by Lemma~\ref{w:largepair}. We have \(v_3(W)<f_3\)
since \(v_3(I),v_3(I')>v_3(h)>v_3(E)\). Take the last inequality
of \eqref{w:largepaireq} for \(I\) with weight \(2/3\) and
for \(I'\) with weight \(1/3\), then reverse the weights. We get
\[
 2v_2(I)+v_2(I'),\ v_2(I)+2v_2(I')>v_2(h)+\eta+2(f_2-v_2(R))+3v_2(E).
\]
Therefore
\[
 v_2(W)=f_2+v_2(h)-v_2(I)-v_2(I')+v_2(E)<\min\{v_2(P),v_2(\mathcal D-h+I')\}.
\]
This contradicts Lemma~\ref{w:capexception} in both directions, proving
the claim.

Now \(v_1(I')<v_1(g)\) gives
\(v_1(I)>\delta+G+v_1(E)>2G\). If \(I\) has at least two goods,
it splits into two proper subsets each below \(G\) for agent~\(1\),
a contradiction. The same argument applies to \(I'\).
Their goods give \(i,j\) as claimed.
\end{proof}

We will put \(i\) in place of \(E\) in \(R\), give \(\mathcal D-g+j\) to
agent~\(1\), and give all remaining goods to agent~\(2\).
To verify EFX we first bound the deletion value of \(\mathcal D-g+z\)
to agent~\(3\) for either choice of \(z\in\{i,j\}\).

\begin{proposition}\label{w:largenone}
Under \eqref{w:both}, for every \(E'\subseteq R\),
\[
 v_3(E')<v_3(h)\quad\Longrightarrow\quad v_1(E')<v_1(R+h)-f_1 .
\]
\end{proposition}

\begin{proof}
To complete the contradiction under \eqref{w:largeE},
take \(i,j\) from Lemma~\ref{w:largesingletons}.
For each \(z\in\{i,j\}\) we have
\begin{equation}\label{w:largeend}
 \tau_3(\mathcal D-g+z)<f_3,\qquad v_2(z)<\Delta .
\end{equation}
Indeed all deletions of \(\mathcal D-g+z\) have value to agent~\(1\) at most \(\tau_1(\mathcal D)\)
since \(v_1(z)<v_1(g)\), whereas
\(2\tau_1(\mathcal D)<2f_1+\delta+v_1(E)\). Thus \eqref{w:largehalf} gives
the first bound.
If \(v_2(z)>\Delta\), then \(\mathcal D-g+z,L-z+g\) are high for agents~\(1\) and \(2\).
By Lemma~\ref{w:capexception} in both directions with agent~\(3\) on \(R\),
we need \(v_3(L-z+g)>f_3\). Thus the exterior split
\(R,L-z+g\) at \(\mathcal D-g+z\) reaches \(f_3\) on both sides with
\(R\) light. Since \(\tau_2(\mathcal D-g+z)=v_2(\mathcal D-g)<f_2\) by \(v_2(z)<v_2(h)\),
Lemma~\ref{w:balance} gives
\[
 2f_2>v_2(R)+v_2(L-z+g)=f_2+v_2(R+g)-v_2(z).
\]
This is impossible because the other singleton has value to agent~\(2\)
more than \(f_2-v_2(R)\) by \eqref{w:largepaireq}, and
\(v_2(i)+v_2(j)<\beta<v_2(g)\). This proves \eqref{w:largeend}.

\emph{The allocation that uses all goods.}

Put \(W=L-i-j+g+E\) and \(P=R-E+i\). Then \(v_1(W)<f_1\) by
\eqref{w:largesingletonseq}, and
\[
 v_2(W)=f_2+v_2(g)-v_2(i)-v_2(j)+v_2(E)>f_2+\Delta>f_2+\max\{v_2(i),v_2(j)\}.
\]
Suppose \(v_3(W)>f_3\). The exterior split \(\mathcal D-g,R-E+i+j\)
has both values to agent~\(1\) above \(f_1\), using
\(v_1(i)+v_1(j)>v_1(h)+v_1(E)\) and \(v_1(R+h)>f_1\), with \(\mathcal D-g\) light
for agents~\(2\) and \(3\). Hence Lemma~\ref{w:balance} supplies the upper
bounds for those two agents on \(W\). They also hold for \(P\)
by Lemma~\ref{w:largepair}. But the remainder outside \(W,P\)
is \(\mathcal D-g+j\) with \(v_1(\mathcal D-g+j)>f_1\), contrary to Lemma~\ref{w:overlap}.
Thus \(v_3(W)<f_3\).

Now \(\mathcal D-g+j,W,P\) is complete feasible. Row~\(1\) sees \(W,P\)
below \(f_1\). Row~\(2\) sees \(\mathcal D-g+j\) below \(f_2\) by
\eqref{w:largeend}, and \(v_2(P)<f_2+v_2(i)<v_2(W)\). Row~\(3\)
covers \(W\) in full and \(\mathcal D-g+j\) on deletion by
\eqref{w:largeend}. This contradiction rules out
\eqref{w:largeE}, and equality \(v_1(E')=v_1(R+h)-f_1\) would give
\(v_1(R-E'+h)=f_1\), impossible.
\end{proof}

\subsubsection{How much agents 1 and 2 value a bundle that only agent 3 can take}
\label{w:small}

We return to \eqref{w:both} and drop the temporary assumption
\eqref{w:largeE}. By Proposition~\ref{w:largenone}, every
replacement of \(E\subseteq R\) by \(h\) that benefits agent~\(3\)
leaves \(R-E+h\) above agent~\(1\)'s floor. Together with
\eqref{w:uniformeq}, this gives
\begin{equation}\label{w:smallV}
 E\subseteq R,\quad v_3(E)<v_3(h)
 \quad\Longrightarrow\quad v_1(R-E+h)>f_1,\quad v_2(R-E+h)>f_2 .
\end{equation}
Our remaining goal is to derive the incompatible bounds on
nested subsets of \(L\) described at the start of
Section~\ref{w:bothhigh}. By Corollary~\ref{w:twoexists}, there
is a private bundle in \(\mathcal D-h+L\). We use \eqref{w:smallV} to
bound its values to agents~\(1\) and \(2\) from below, and then
restrict which goods of \(\mathcal D-h\) can be missing from it.

\begin{lemma}\label{w:smallprice}
Let \(P\subseteq \mathcal D-h+L\) be high for agent~\(3\) and low for agent~\(2\).
Put \(Q=\mathcal D-h+L-P\), \(\sigma=f_2-v_2(P)\). Then
\begin{equation}\label{w:smalllower}
 v_1(P)>f_1-G,\qquad v_2(P)>f_2-e .
\end{equation}
For every \(E\subseteq R\) with \(v_3(E)<v_3(h)\),
\begin{equation}\label{w:smalldel}
 \tau_2(R-E+h)>v_2(Q)=\tau_2(\mathcal D)+\sigma .
\end{equation}
If in addition \(P\) is private and \(v_3(Q+E)<f_3\), then
\begin{equation}\label{w:smallB}
 2v_2(E)<e-\sigma .
\end{equation}
\end{lemma}

\begin{proof}
Take \(V\subseteq R-E+h\) minimal \(3\)-high. By
\eqref{w:smallV}, \(V\) is high for agents~\(1\) and \(2\).
Thus \eqref{w:uniformmore} gives \(v_1(Q)<f_1\) and
\(\tau_2(V)>v_2(Q)\), implying \(v_1(P)>f_1-G\) and
\eqref{w:smalldel}. At \(E=\varnothing\), we obtain
\(\tau_2(\mathcal D)+e=v_2(R+h)>\tau_2(\mathcal D)+\sigma\), giving the other lower bound.

Suppose \(P\) is private and \(v_3(Q+E)<f_3\).
If \(v_1(Q+E)>f_1\), apply Lemma~\ref{w:capexception} in both directions
at \(Q+E,V\) shared by agents~\(1\) and \(2\) with agent~\(3\) on \(P\).
Thus \(v_1(Q+E)<f_1\). If \(v_2(Q+E)\ge\tau_2(V)\), the
triple \(V,Q+E,P\) is feasible with agent~\(3\) witnessing toward
\(V\) or envying agent~\(1\) despite \(v_2(V)>f_2\). Hence
\[
 \tau_2(\mathcal D)+\sigma+v_2(E)=v_2(Q+E)<\tau_2(V)\le \tau_2(\mathcal D)+e-v_2(E),
\]
as desired.
\end{proof}

It follows from \eqref{w:smalllower} and
Corollary~\ref{w:twoexists} that \emph{no}
\(U\subseteq \mathcal D+L\) satisfies \eqref{w:twosharedhyp}.
We record two ways to use this fact.

\begin{lemma}\label{w:noAC}
Every minimal \(3\)-high, \(2\)-low bundle in \(\mathcal D-h+L\) is private.
Also, in a feasible triple, agent~\(3\) cannot envy agent~\(1\) at
a minimal \(3\)-high bundle \(U\subseteq \mathcal D+L\).
\end{lemma}

\begin{proof}
For the first assertion, if such a bundle \(U\) is high for agent~\(1\),
the split \(\mathcal D-h+L-U,R+h\) outside \(U\) reaches \(f_2\) on both
sides with \(\mathcal D-h+L-U\) light for agents~\(1\) and \(3\) by the totals on \(\mathcal D-h+L\).
Thus Lemma~\ref{w:balance} yields \eqref{w:twosharedhyp}.
For the second assertion, the envy edge gives all the conditions
of \eqref{w:twosharedhyp} by Lemma~\ref{w:envy}. In particular
\(v_2(U)<f_2\), and \(v_1(U)>f_1\) because \(U\ne L\).
\end{proof}

In particular, if only a small amount of agent~\(2\)'s value
is added to \(\mathcal D-h\), the first inequality we need is a
counting bound. Losing two goods would lower the value to
agent~\(2\) too much.

\begin{lemma}\label{w:smallKeepD}
Suppose \(I\subseteq L\) and \(v_2(I)<\beta\).
Every \(3\)-high subset of \(\mathcal D-h+I\) contains all but at most
one good of \(\mathcal D-h\), and every \(3\)-high subset of \(\mathcal D-g+I\)
contains \(\mathcal D-g-h\). Thus a minimal \(3\)-high subset of \(\mathcal D-g+I\)
omitting \(h\) is a private bundle \(\mathcal D-g-h+F\) with \(F\subseteq I\).
\end{lemma}

\begin{proof}
Omitting two goods of \(\mathcal D-h\) from \(\mathcal D-h+I\) leaves value to agent~\(2\)
strictly below \(\tau_2(\mathcal D)+\beta-2v_2(h)=f_2-v_2(h)<f_2-e\), since each
omitted good is worth more than \(v_2(h)\). This contradicts
\eqref{w:smalllower} if the remaining bundle is \(3\)-high.

For the second, suppose \(\mathcal D-g-k+I\) contains a minimal
\(3\)-high bundle \(U\) for some \(k\in \mathcal D-g-h\).
The bundle must contain \(h\), and must contain every other
good of \(\mathcal D-g-h\) besides \(k\), by the first assertion applied
directly or after replacing \(h\) by \(g\) to increase
the value to agent~\(3\). Thus \(U=\mathcal D-g-k+F\) with \(F\subseteq I\).
Replacing \(h\) by \(g\) gives a \(3\)-high bundle \(\mathcal D-h-k+F\)
of value to agent~\(2\) below \(f_2\). By \eqref{w:smalllower} it has value to agent~\(1\) above \(f_1-G\), so \(v_1(F)>v_1(k)>v_1(g)\). Also \(v_3(U)>f_3\)
gives \(v_3(F)>f_3-v_3(\mathcal D-g)+v_3(k)>v_3(g)\). Hence \(L-F+g\) is low for agents~\(1\) and \(3\) and high for agent~\(2\), whereas \(v_1(U)>\tau_1(\mathcal D),\ v_2(U)<f_2\).
The triple \(U,L-F+g,R\) is feasible with agent~\(3\) envying agent~\(1\),
contradicting Lemma~\ref{w:noAC}. Finally \(\mathcal D-g-h+F\subseteq \mathcal D-h+L\)
has value to agent~\(2\) below \(f_2\) by \(v_2(F)<\beta\), so if minimal
\(3\)-high it is private by the same lemma.
\end{proof}

\subsubsection{Adding just enough of \(L\) to \texorpdfstring{\(\mathcal D-h\)}{D-h} for agent 3}
\label{w:smallone}

We continue under \eqref{w:both} and its consequence
\eqref{w:smallV}. We seek \(F_0\subseteq L\) such that
\(\mathcal D-h+F_0\) is minimal above the third floor and \(F_0\)
is contained in a maximizing transfer from Lemma~\ref{w:balancedK}.
For this we must control bundles that exceed that floor after
losing a good of \(\mathcal D-h\). Consider a private bundle of the form
\(\mathcal D-h-k+F\), where \(k=g\) or \(k\in \mathcal D-g-h\). The proof treats
these two possibilities together except for the initial
construction of a bundle inside \(R+k\).

This is the main case analysis for the one remaining
omission. The desired conclusion is \eqref{w:smallnotcheap}.
It excludes precisely the type of omission that could interfere
with a maximizing split. We first find a single good \(t\) in
\(R\). We then show that failure of \eqref{w:smallnotcheap}
would force \(F\) itself to be a singleton, and give a complete
allocation using \(t\) and that singleton.

\begin{lemma}\label{w:smallgap}
Let \(k\in \mathcal D-h\), \(F\subseteq L\), \(v_2(F)<\beta\), and let
\(P=\mathcal D-h-k+F\) be private. If \(k\ne g\), assume also
\[
 v_1(F)<v_1(g)+G,\qquad v_3(F)<v_3(L+g)-f_3 .
\]
Put \(\Delta_k=v_2(k)-v_2(h)-\eta\). Then
\begin{equation}\label{w:smallgapeq}
 0<\Delta_k<e,\qquad \text{some } f\in F\text{ has }v_2(f)>\Delta_k .
\end{equation}
Furthermore
\begin{equation}\label{w:smallnotcheap}
 v_2(F)+\tau_2(F)>\beta .
\end{equation}
\end{lemma}

\begin{proof}
Write \(\xi=f_1-v_1(P)\), \(\sigma=f_2-v_2(P)\).
By \eqref{w:smalllower} and the definitions,
\begin{align*}
 0&<\xi<G,& 0&<\sigma<e,\\
 v_1(F)&=v_1(k)+G-\xi>v_1(k),& v_2(F)&=v_2(h)+\Delta_k-\sigma,\\
 v_1(k)&<v_1(g)+\xi,& \Delta_k&<\sigma-\eta .
\end{align*}
Here \(v_1(k)<v_1(g)+\xi\) follows from \(v_1(F)<v_1(g)+G\) if \(k\ne g\)
and from \(\xi>0\) if \(k=g\). In particular \(v_1(F)<v_1(g)+G\)
in both cases. Also \(v_3(F)>f_3-v_3(\mathcal D-h)+v_3(k)>\max\{v_3(h),v_3(k)\}\).
Set
\[
 A=L-F+h,\qquad Z=L-F+k .
\]
Then \(A\) is high for agents~\(1\) and \(2\) and low for agent~\(3\), while \(Z\)
is low for agents~\(1\) and \(3\) and \(v_2(Z)=\tau_2(\mathcal D)+\sigma\).

\medskip
\noindent\emph{A minimal bundle in \(R+k\).}
Take \(V\subseteq R+k\) minimal \(3\)-high. It contains \(k\).
If it is high for agents~\(1\) and \(2\), the bundles \(A,V\) contradict
Lemma~\ref{w:capexception} in both directions with agent~\(3\) on \(P\).
If \(k=g\), then \(P=\mathcal D-g-h+F\subseteq \mathcal D-g+L\) is private, so
the mirror of Lemma~\ref{w:uniform} gives \(v_1(V)>f_1\).

For \(k\ne g\), if \(v_1(V)<f_1\), then \(v_2(V)>f_2\) by
Lemma~\ref{w:privateprice} since \(v_1(\mathcal D+R)>2f_1\).
The bundle \(L-F+g\) is high for agents~\(2\) and \(3\) and low for agent~\(1\)
by our assumption on \(v_3(F)\) and \(v_1(F)>v_1(k)>v_1(g)\).
Outside \(V\) take the \(v_1\)-split \(L,\mathcal D+R-V\), and outside
\(L-F+g\) take \(\mathcal D-g,R+F\). Both meet \(f_1\) on both sides,
since \(v_1(R+F)>f_1\), and have the first bundle light for agents~\(2\) and \(3\).
By Lemma~\ref{w:balance} both \(V,L-F+g\) satisfy the upper
bounds for these two agents. Their joint remainder has
value to agent~\(1\) above \(v_1(M)-2f_1>f_1\), contrary to
Lemma~\ref{w:overlap}.

Thus \(v_1(V)>f_1\) and \(v_2(V)<f_2\). The split \(L,\mathcal D+R-V\)
outside \(V\) reaches \(f_2\) on both sides for agent~\(2\), since
\(v_2(\mathcal D+R)>2f_2\), and \(L\) is light for agents~\(1\) and \(3\).
Lemma~\ref{w:balance} gives \eqref{w:movehyp} in these roles.
Moreover \(P\) is disjoint from \(V\), with \(v_2(P)<f_2\)
and \(v_3(P)>f_3\ge\tau_3(V)\), so Lemma~\ref{w:terminalcase}
rules out terminality.

\medskip
\noindent\emph{A single good of \(R\).}
Within \(R+k-V\), take \(E\) minimal above \(v_2(R)+v_2(k)-f_2\)
for agent~\(2\), possible since \(v_2(V)<f_2\). Then \(E\subseteq R\)
and \(v_3(E)<v_3(k)\). For \(J\subseteq E\) the set \(R-J+k\)
contains \(V\), with outside value to agent~\(2\) \(2f_2-\Delta_k+v_2(J)\).
Thus Lemma~\ref{w:move} gives
\begin{equation}\label{w:smallgapT}
 v_2(J)>\Delta_k\quad\Longrightarrow\quad v_2(J)>v_2(R)+v_2(k)-f_2 .
\end{equation}
Since \(v_2(k)>v_2(h)>f_2-v_2(R)\), taking \(J=\varnothing\) gives
\(\Delta_k\ge0\). Equality would imply \(v_2(\mathcal D-k)=f_2\), impossible.
Hence \(0<\Delta_k<\sigma<e\). Every proper subset of \(E\)
has value to agent~\(2\) at most \(\Delta_k\) by \eqref{w:smallgapT},
while
\[
 v_2(E)>v_2(R)+v_2(k)-f_2=\Delta_k+2\eta+e>2\Delta_k.
\]
Therefore \(E\) is a singleton, say \(E=\{t\}\).
Put \(U=R-t+k\). Then \(v_1(U)\ge v_1(V)>f_1\), so
\(v_1(t)<v_1(R)+v_1(k)-f_1\).

We claim \(v_2(t)<v_2(k)-\eta\).
If the reverse strict inequality holds, then
\(v_2(M-U-h)=2f_2+\eta-v_2(k)+v_2(t)>2f_2\). Lemma~\ref{w:move}
at \(V\) applied to \(U+h\) gives \(v_2(U+h)<f_2\), or
\(v_2(t)>v_2(k)+v_2(R+h)-f_2>v_2(k)\), and disjoint \(2\)-low
bundles \(C,W\subseteq \mathcal D-h-k+L+t\) with \(v_3(C)>f_3\) and
\(v_1(W)>v_1(U+h)>f_1+v_1(h)\). Hence
\[
 v_1(C)<f_1-G-v_1(h)-v_1(k)+v_1(t)<f_1-G .
\]
If \(t\notin C\), this contradicts \eqref{w:smalllower}.
If \(t\in C\), replace it by \(k\) to lower the value to agent~\(2\)
and raise the value to agent~\(3\) while keeping the value to agent~\(1\) below
\(f_1-G-v_1(h)\), again impossible. Equality in the claim would
imply \(v_2(\mathcal D-h-k+t)=f_2\), so the claim follows.

\medskip
\noindent\emph{The values of subsets of \(F\).}
Put \(s=f_2-v_2(U)=v_2(t)-v_2(k)+f_2-v_2(R)\). We have
\(0<s<f_2-v_2(R)-\eta\). Since \(U\supseteq V\), enlargement
to \(U+J\) for \(J\subseteq F\) in Lemma~\ref{w:move} gives
\begin{equation}\label{w:smallgapF}
 v_2(J)<2\eta+e+s\quad\Longrightarrow\quad v_2(J)<s .
\end{equation}
Indeed the hypothesis is exactly \(v_2(M-U-J)>2f_2\).
Now \(v_2(F)=v_2(h)+\Delta_k-\sigma>f_2-v_2(R)+\eta+\Delta_k>s\).
Adding the goods of \(F\) one at a time, the first time the
sum reaches or exceeds \(s\) it must reach at least
\(2\eta+e+s\). The good just added therefore has value to agent~\(2\)
more than \(2\eta+e>\Delta_k\). This proves \eqref{w:smallgapeq}.

Suppose \(v_2(F)+\tau_2(F)\le\beta\). Each proper subset of
\(F\) has value to agent~\(2\) at most \(\tau_2(F)\le\beta-v_2(F)<e\)
and hence strictly below \(s\) by \eqref{w:smallgapF}.
If \(F\) had at least two goods, partitioning into two proper
subsets would give \(v_2(F)<s+e\), contradicting
\eqref{w:smallgapF} and \(v_2(F)>s\). Thus \(F\) is a singleton.

\medskip
\noindent\emph{Completing the allocation.}
Give the agents the bundles
\[
 R-t+h,\qquad Z,\qquad P+t .
\]
These cover \(M\) disjointly. The first is high for agent~\(1\) by
\(v_1(t)<v_1(R)+v_1(k)-f_1<v_1(R+g)-f_1+\xi<v_1(R+h)-f_1\), and low for agent~\(2\) since
\(v_2(t)>v_2(R)+v_2(k)-f_2>v_2(R+h)-f_2\).
It is low for agent~\(3\) since \(v_3(t)>v_3(h)\). In fact \(v_3(t)<v_3(h)\)
would imply \(v_2(t)<e\) by \eqref{w:smalldel} at our \(P\),
whereas \(v_2(t)>v_2(R)+v_2(k)-f_2>e\).

All deletions of \(P+t\) are below \(f_1,f_2\) for agents~\(1\) and \(2\).
Removing \(t\) leaves the private bundle \(P\). Removing the
singleton \(F\) leaves \(\mathcal D-h-k+t\), and we have
\(v_1(t)<v_1(k)\), \(v_2(t)<v_2(k)-\eta\). For a removal from
\(\mathcal D-h-k\), use
\[
 v_1(t)<v_1(g)+\xi,\qquad v_2(t)<v_2(h)+\Delta_k<v_2(h)+\sigma ,
\]
and that the removed good has value to agent~\(1\) at least \(v_1(g)\) and value to agent~\(2\)
greater than \(v_2(h)\). Since \(Z\) is low for agents~\(1\) and \(3\) and high for agent~\(2\), all comparisons hold, a contradiction proving
\eqref{w:smallnotcheap}.
\end{proof}

The bound \eqref{w:smallnotcheap} applies to a private
bundle with one omission. We now use it to rule out any
omission when the transfer \(F\) satisfies the opposite strict
inequality. The same inequality holds for every subset of \(F\)
by monotonicity of both terms.

\begin{lemma}\label{w:smallretain}
Let \(F\subseteq L\) satisfy
\begin{equation}\label{w:smallcheap}
 v_2(F)+\tau_2(F)<\beta .
\end{equation}
Then \(v_1(F)<v_1(g)+G\). If \(v_1(F)>v_1(g)\), then \(v_3(F)<v_3(L+g)-f_3\).
Every \(3\)-high subset of \(\mathcal D-h+F\) contains \(\mathcal D-h\).
\end{lemma}

\begin{proof}
Suppose \(v_1(F)>v_1(g)\). If \(v_3(F)>v_3(L+g)-f_3\), then \(A=L-F+g\)
is low for agents~\(1\) and \(3\) and high for agent~\(2\). Since
\(v_2(F)<\beta<v_2(h)\), we have
\[
 \tau_2(\mathcal D-g+F)=f_2-\Delta+\tau_2(F)<v_2(A)
\]
by \eqref{w:smallcheap}. Thus \(\mathcal D-g+F,A,R\) is complete
feasible unless \(\tau_3(\mathcal D-g+F)>f_3\).
Take a minimal \(3\)-high subset \(U\subseteq \mathcal D-g+F\).
If \(U\) contains \(\mathcal D-g\), then \(U,A,R\) is feasible with
agent~\(3\) envying agent~\(1\), contrary to Lemma~\ref{w:noAC}.
Otherwise, by Lemma~\ref{w:smallKeepD}, \(U=\mathcal D-g-h+F_0\) is private
for some \(F_0\subseteq F\). Apply Lemma~\ref{w:smallgap}
with \(k=g\) to contradict \eqref{w:smallcheap} at \(F_0\).
Therefore \(v_3(F)<v_3(L+g)-f_3\).

Extend \(F\) to \(J\subseteq L\) maximal under \(v_3(J)<v_3(L+g)-f_3\).
Since \(v_1(J)>v_1(g)\), Lemma~\ref{w:capmaximalF} gives \(v_2(J)>v_2(g)\). Hence \(L-J+g\subseteq \mathcal D-h+L\) is private.
By \eqref{w:smalllower}, \(v_1(L-J+g)>f_1-G\), or \(v_1(J)<v_1(g)+G\).
This proves the first two assertions, as the bound on \(v_1(F)\)
is automatic for \(v_1(F)<v_1(g)\).

For the last assertion suppose \(P=\mathcal D-h-k+F\) is high for agent~\(3\)
for some \(k\in \mathcal D-h\). We have \(v_2(P)<f_2\) by \(v_2(F)<\beta\)
and \(v_2(k)>v_2(h)\), so \eqref{w:smalllower} yields \(v_1(F)>v_1(k)\).
Now \(v_1(F)>v_1(g)\), \(v_3(F)<v_3(L+g)-f_3\), and
\(v_1(P)=f_1-G-v_1(k)+v_1(F)<f_1\) by the first assertion.
Thus \(P\) is private and Lemma~\ref{w:smallgap} contradicts
\eqref{w:smallcheap}.
\end{proof}

We can now identify the smaller of the two sets promised
at the start of the subsection. Choose a maximizing transfer
\(I_0\). A minimal bundle above agent~\(3\)'s floor inside
\(\mathcal D-h+I_0\) has to keep all of \(\mathcal D-h\), so its remaining
goods form a set \(F_0\subseteq I_0\). The strict lower bound
on \(v_3(F_0)\) is the first line below. We also need a larger
transfer \(I\) to prove the sign of \(v_3(\mathcal D)-f_3\).

\begin{lemma}\label{w:smallextension}
For any \(I_0\subseteq L\) maximizing
\(\min\{v_2(I_0),\beta-v_2(I_0)\}\), there exist
\(F_0\subsetneq I_0\subsetneq I\subseteq L\) with
\begin{equation}\label{w:smallextensioneq}
\begin{aligned}
 &U=\mathcal D-h+F_0\text{ minimal }3\text{-high},\qquad
   v_1(F_0)<G,\qquad v_3(F_0)>f_3-v_3(\mathcal D-h),\\
 &v_1(I)>v_1(h),\qquad v_2(I)<\beta-v_2(F_0).
\end{aligned}
\end{equation}
Both \(I_0\) and \(I-I_0\) satisfy \eqref{w:smallcheap}.
\end{lemma}

\begin{proof}
By the mirror of Lemma~\ref{w:balancedI}, \(I_0\) satisfies
\eqref{w:smallcheap}. Therefore \(v_1(I_0)<v_1(g)+G<v_1(h)\) by
Lemma~\ref{w:smallretain}. Apply Lemma~\ref{w:balancedK} to
obtain \(\tau_3(\mathcal D-h+I_0)>f_3\) and \(A\subseteq L-I_0+h\)
high for agents~\(1\) and \(2\) with \(\tau_3(A)\le f_3\).
A minimal \(3\)-high subset of a high deletion of \(\mathcal D-h+I_0\)
has the form \(U=\mathcal D-h+F_0\), \(F_0\subsetneq I_0\), by
Lemma~\ref{w:smallretain}. This gives \(v_3(F_0)>f_3-v_3(\mathcal D-h)\).
If \(v_1(F_0)>G\), then \(U,A\) share agents~\(1\) and \(2\) with agent~\(3\)
on \(R\) covering both on deletion. Lemma~\ref{w:capexception} in
both directions gives a contradiction. Hence \(v_1(F_0)<G\).

If \(\tau_2(A)\le v_2(U)\), the triple \(A,U,R\) is feasible
with agent~\(3\) envying agent~\(2\) while agent~\(2\) envies agent~\(1\) or witnesses
toward \(A\ne L\). Thus \(\tau_2(A)>v_2(U)\).
Take a proper subset \(Z\subsetneq A\) minimal above \(v_2(U)\)
for agent~\(2\). It is low for agent~\(3\) since \(\tau_3(A)\le f_3\) and
\(Z\ne R\). If \(v_1(Z)>f_1\), the triple \(Z,U,R\) is feasible
with agent~\(3\) envying agent~\(2\) and agent~\(2\) envying agent~\(1\), impossible.
Consequently \(v_1(Z)<f_1\).
Because \(v_2(Z)>f_2\), we have \(Z=L-I+h\) for \(I\supsetneq I_0\).
Now \(v_1(I)>v_1(h)\) and \(v_2(I)<\beta-v_2(F_0)\).
Finally \(2v_2(I-I_0)<\beta\) by \eqref{w:balancedKdiff},
proving the remaining assertion.
\end{proof}

\subsubsection{Bounding agent 3's value for a set containing \texorpdfstring{\(F_0\)}{F0}}\label{w:smallmirror}

Lemma~\ref{w:smallextension} gives a set \(F_0\) with
\(v_3(F_0)>f_3-v_3(\mathcal D-h)\). To obtain an upper bound on a superset of
\(F_0\), we will apply Lemma~\ref{w:twoshared} with agents~\(1\)
and \(2\) interchanged. That lemma explicitly allows the interchange.
We retain \(v_3(g)>v_3(h)\) in the argument below. Since \(h\) is the only
good of \(\mathcal D\) outside \(\mathcal D-h\), we can bound the
value to agent~\(3\) of the set produced by that application.

\begin{lemma}\label{w:smallreplace}
Let \(J\subseteq L\) have \(v_1(J)>v_1(h)\). Then \(v_3(J)>v_3(L+g)-f_3\).
If \(v_2(J)<v_2(h)\) and there are disjoint \(2\)-low bundles
\(C,P\subseteq \mathcal D+L-J\) with
\begin{equation}\label{w:smallreplaceMP}
 v_3(C)>f_3+v_3(J),\qquad v_1(P)>v_1(R+J) ,
\end{equation}
then \(2v_3(J)<v_3(h)\).
\end{lemma}

\begin{proof}
If \(v_3(J)<v_3(L+g)-f_3\), extend \(J\) maximally under this bound
to \(J'\). Then \(v_2(J')>v_2(g)\) by Lemma~\ref{w:capmaximalF}, so \(L-J'+g\) is private. This gives
\(v_1(J')<v_1(g)+G<v_1(h)\) by \eqref{w:smalllower}, a contradiction.

For the second assertion, by the total on \(\mathcal D+L-J\),
\[
 v_1(C)<f_1+v_1(g)+\delta+f_1-v_1(R)-2v_1(J)<f_1-G .
\]
Hence \(h\in C\) by \eqref{w:smalllower}.
Both \(C-h+J\) and \(P\) now lie in \(\mathcal D-h+L\), and they
are disjoint. Since \(v_1(P)>f_1\), we get \(v_1(C-h+J)<f_1-G\).
Also \(v_2(C-h+J)<f_2\) since \(v_2(J)<v_2(h)\).
By \eqref{w:smalllower}, \(C-h+J\) cannot be \(3\)-high.
It cannot equal \(R\) either. Therefore
\[
 f_3>v_3(C-h+J)=v_3(C)-v_3(h)+v_3(J)>f_3+2v_3(J)-v_3(h),
\]
which is the desired bound.

\end{proof}

The preceding bound is useful whenever we can produce
\(J,C,P\) with the indicated properties. The mirror of
Lemma~\ref{w:twoshared} does exactly this for the configuration
in the next lemma.

\begin{lemma}\label{w:smallBC}
There is no \(U\subseteq \mathcal D-h+L\) with
\begin{equation}\label{w:smallBChyp}
\begin{aligned}
 &v_3(U)>f_3\ge\tau_3(U),\qquad v_2(U)=f_2+t>f_2,\qquad v_1(U)=f_1-s<f_1-G,\\
 &v_3(M-U)<2f_3,\qquad v_2(M-U)<2\max\{f_2,\tau_2(U)\}.
\end{aligned}
\end{equation}
\end{lemma}

\begin{proof}
Suppose such a \(U\) exists. Then \(3t>2\eta+e\).
By the mirror of Lemma~\ref{w:twoshared}, there is \(J\subseteq L\)
with \(v_2(J)<f_2-v_2(R)<v_2(h),\ v_1(J)>v_1(g)+\delta+s>v_1(h)\)
and with disjoint \(2\)-low bundles satisfying
\eqref{w:smallreplaceMP}. Every \(1\)-high subset of
\(R+J\) has deletion value for agent~\(3\) above \(v_3(U)\).
Lemma~\ref{w:smallreplace} gives
\[
 v_3(L+g)-f_3<v_3(J)<v_3(h)/2,\qquad f_3-v_3(L)>v_3(g)-v_3(h)/2>v_3(h)/2 .
\]

Take \(E\subseteq R\) maximal under \(v_1(E)<v_1(R+h)-f_1\).
Then \(V=R-E+h\) satisfies \(\tau_1(V)<f_1\), by maximality
for a deletion from \(R-E\) and \(v_1(R)<f_1\) for deletion of \(h\).
Also \(R-E+J\) is high for agent~\(1\) by \(v_1(J)>v_1(h)\), so
\(v_3(R-E+J)>v_3(U)>f_3\). Therefore \(v_3(E)<v_3(J)<v_3(h)/2\).
In particular \(V\) is high for agents~\(2\) and \(3\) by \eqref{w:uniformeq}.

For any \(3\)-high bundle \(P\subseteq \mathcal D-h+L\),
\[
 v_3(\mathcal D-h+L-P+E)<v_3(\mathcal D-h+L)-f_3+v_3(E)<f_3 ,
\]
since \(v_3(\mathcal D)-f_3<v_3(h)\) and \(v_3(E)<f_3-v_3(L)\). Choosing \(P\) private
by Corollary~\ref{w:twoexists}, we obtain \(2v_2(E)<e\)
from \eqref{w:smallB}. Choosing \(P=U\), the same display
shows that \(Z=\mathcal D-h+L-U+E\) is low for agent~\(3\).
It is high for agent~\(1\) since \(s>G\), and
\[
 v_2(Z)=f_2+\eta-t+v_2(E)<\min\{f_2+t,f_2+\eta+e-v_2(E)\}
     =\min\{v_2(U),v_2(V)\},
\]
using \(2t>\eta+e/2\) by \(3t>2\eta+e\).
Thus \(U,V\) contradict Lemma~\ref{w:capexception} in both directions
with agent~\(1\) on \(Z\), covering both on deletion.
\end{proof}

We use the exclusion just obtained to control exchanges
involving \(g\). The last conclusion is the one we shall use
when enlarging \(F_0\) as far as possible under the constraint
\(v_3(J)<v_3(L+g)-f_3\).

\begin{lemma}\label{w:smallA}
For \(I\subseteq L\),
\begin{equation}\label{w:smallAhold}
 v_1(I)<v_1(g)\quad\Longrightarrow\quad v_2(I)<\beta,\qquad
 \tau_3(L-I+g)>f_3 .
\end{equation}
It follows that every \(F\subseteq L\) satisfying
\eqref{w:smallcheap} has \(v_3(F)<v_3(L+g)-f_3\), and if
\(J\subseteq L\) is maximal under \(v_3(J)<v_3(L+g)-f_3\), then
\(L-J+g\) is private, with
\begin{equation}\label{w:smallAmax}
 v_1(g)<v_1(J)<v_1(g)+G,\qquad v_2(g)<v_2(J)<v_2(g)+e .
\end{equation}
\end{lemma}

\begin{proof}
For the first bound in \eqref{w:smallAhold}, suppose it fails.
We have \(v_2(I)>v_2(h)\) by Lemma~\ref{w:twosmall}, so shrink \(I\)
minimally above \(v_2(h)\). Then by Lemma~\ref{w:twoomission},
\(v_3(I)>v_3(L+h)-f_3\) and there is a minimal \(3\)-high bundle
\(U\subseteq \mathcal D-h+I\) omitting a good of \(\mathcal D-h\). Since \(v_1(I)<v_1(g)\),
we have \(v_1(U)<f_1-G\). Thus \(v_2(U)>f_2\) by \eqref{w:smalllower}.
Now \(L-I+h,U,R\) is feasible with agent~\(3\) envying agent~\(2\),
since the first bundle is high for agent~\(1\) and low for agents~\(2\) and \(3\).
Therefore Lemma~\ref{w:envy} gives \eqref{w:smallBChyp},
contradicting Lemma~\ref{w:smallBC}.

For the deletion bound, extend \(I\) maximally under \(v_1(I)<v_1(g)\),
retaining its name. Then \(A=L-I+g\) is high for agents~\(1\) and \(2\),
with \(\tau_1(A)\le f_1\) by maximality. Suppose \(\tau_3(A)\le f_3\).
If \(v_3(A)>f_3\), then \(\mathcal D-g,A,R\) is feasible with agent~\(3\) envying
agent~\(2\) while agent~\(1\) envies agent~\(2\) or witnesses toward \(A\ne L\).
Hence \(v_3(A)<f_3\).

Every \(3\)-high subset of \(\mathcal D-g+I\) contains \(\mathcal D-g-h\) by
Lemma~\ref{w:smallKeepD}. It also contains \(h\), since
\(\mathcal D-g-h+I\subseteq \mathcal D-h+L\) has value to agent~\(1\) below \(f_1-G\) and
value to agent~\(2\) below \(f_2\), so is low for agent~\(3\) by
\eqref{w:smalllower}. If \(v_3(\mathcal D-g+I)>f_3\), take a minimal
\(3\)-high subset \(U\), which then contains \(\mathcal D-g\).
If \(v_2(U)>f_2\), use Lemma~\ref{w:capexception} in both directions
at \(U,A\) with agent~\(3\) on \(R\). Otherwise \(U,A,R\)
is feasible with agent~\(3\) envying agent~\(1\) at \(U\), contrary to
Lemma~\ref{w:noAC}. Thus \(v_3(\mathcal D-g+I)<f_3\), and the same two
comparisons at \(\mathcal D-g+I,A\) give \(v_2(\mathcal D-g+I)<f_2\).
Now \(\mathcal D-g+I,A,R\) is complete feasible. This contradiction
proves \(\tau_3(A)>f_3\), and the bound passes to the original
\(I\) since \(A\) only grows when \(I\) is reduced.

If \(F\) satisfies \eqref{w:smallcheap}, then \(v_3(F)<v_3(L+g)-f_3\)
by \eqref{w:smallAhold} for \(v_1(F)<v_1(g)\) and by
Lemma~\ref{w:smallretain} for \(v_1(F)>v_1(g)\).
Finally \(L-J+g\) is minimal \(3\)-high for \(J\) as in
the statement, so \(v_1(J)>v_1(g)\) by \eqref{w:smallAhold}.
It follows that \(v_2(J)>v_2(g)\) by Lemma~\ref{w:capmaximalF}. Hence \(L-J+g\) is private, and
\eqref{w:smalllower} gives the remaining bounds in
\eqref{w:smallAmax}.
\end{proof}

\subsubsection{Why agent 3 would value \texorpdfstring{\(F_0\)}{F0} more than a set containing it}
\label{w:smallend}

To finish this case, we will find a set containing \(F_0\)
that agent~\(3\) would have to value less than \(F_0\) itself.
This is impossible by monotonicity.

Fix \(F_0\subsetneq I_0\subsetneq I\) as in
Lemma~\ref{w:smallextension}, and write \(V=L-I+g\).
Then \(V\) is low for agents~\(1\) and \(3\) and high for agent~\(2\), since
\(v_1(I)>v_1(h)\) gives \(v_3(I)>v_3(L+g)-f_3\) by Lemma~\ref{w:smallreplace}
and \(v_2(I)<\beta\).

So far we know that agent~\(3\) cannot meet her floor with
a proper subset of \(\mathcal D\). We next show that in the
present case even the whole of \(\mathcal D\) is insufficient.
This strengthens \(v_3(F_0)>f_3-v_3(\mathcal D-h)\) to \(v_3(F_0)>v_3(h)\).

\begin{lemma}\label{w:smallnegative}
We have \(v_3(\mathcal D)<f_3\).
\end{lemma}

\begin{proof}
We first show that at least one of \(I_0,I-I_0\) has value to agent~\(2\)
above \(\Delta\). Otherwise both values are below \(\Delta\),
since equality at a set \(J\) would imply \(v_2(\mathcal D-g+J)=f_2\).
Then \(v_2(I)<2\Delta\) and \(v_2(I)<\beta\), so
\[
 2v_2(I)<\beta+2\Delta<v_2(g)+\Delta,\qquad v_2(\mathcal D-g+I)<v_2(V).
\]
Thus \(\mathcal D-g+I,V,R\) is complete feasible unless \(\tau_3(\mathcal D-g+I)>f_3\).
Choose a minimal \(3\)-high bundle \(U'\subseteq \mathcal D-g+I\).
If \(U'\) contains \(\mathcal D-g\), then \(U',V,R\) is feasible with
agent~\(3\) envying agent~\(1\), impossible by Lemma~\ref{w:noAC}.
Hence Lemma~\ref{w:smallKeepD} gives \(U'=\mathcal D-g-h+F'\) private with
\(F'\subseteq I\). By Lemma~\ref{w:smallgap} at \(k=g\),
some good of \(F'\) has value to agent~\(2\) above \(\Delta_g=\Delta\),
contrary to the bounds on the two bundles of \(I\).

Since \(I_0,I-I_0\) each satisfy \eqref{w:smallcheap}, we can
take \(F\) in one of them minimal above \(\Delta\) for agent~\(2\).
Then \(F\) satisfies \eqref{w:smallcheap}, and \(P=\mathcal D-g+F\)
is high for agents~\(1\) and \(2\) with \(\tau_2(P)<f_2\) by minimality and
\(v_2(F)<v_2(h)\). We claim \(v_3(P)<f_3\). Otherwise let \(U'\subseteq P\)
be minimal \(3\)-high. It contains \(\mathcal D-g-h\) by Lemma~\ref{w:smallKeepD}
and cannot lie in \(\mathcal D-g-h+F\) by Lemma~\ref{w:smallretain}, since
that would omit \(g\) from \(\mathcal D-h+F\). Thus \(U'\) contains \(\mathcal D-g\).
Now \(U',V,R\) is feasible since
\(\tau_2(U')\le\tau_2(P)<f_2\), with agent~\(3\) envying agent~\(1\),
contrary to Lemma~\ref{w:noAC}.

By Lemma~\ref{w:smallA}, extend \(F\) to a set \(J\subseteq L\)
maximal under \(v_3(J)<v_3(L+g)-f_3\). Then \(L-J+g\) is private
with \eqref{w:smallAmax}. At \(P\) shared by agents~\(1\) and \(2\) use the
exterior split \(R,M-P-R\) for agent~\(3\) with \(R\) light and the
other side containing \(L-J+g\). Thus Lemma~\ref{w:balance}
gives \eqref{w:movehyp}. There must be a trigger by
Lemma~\ref{w:terminalcase}, since \(V\) is disjoint from \(P\)
and \(v_3(V)<f_3,\ v_2(V)>f_2>\tau_2(P)\).
Enlarge to \(\mathcal D-g+J\) using Lemma~\ref{w:move}, possible since
\(v_3(R+(L-J+g))>2f_3\). We obtain disjoint bundles \(W_1,W_2\)
in \(R+(L-J+g)\) with
\[
 v_1(W_1)>v_1(\mathcal D-g+J)>\tau_1(\mathcal D),\qquad
 v_2(W_2)>v_2(\mathcal D-g+J)=f_2-\Delta+v_2(J)>\tau_2(\mathcal D) .
\]
If \(g\) lies in either bundle, replace it by \(J\). By
\eqref{w:smallAmax}, both agents~\(1\) and \(2\) prefer
\(J\) to \(g\). We now have disjoint subsets of \(L+R\)
above \(\tau_1(\mathcal D),\tau_2(\mathcal D)\) for agents \(1,2\), respectively, hence
also a split with these strict bounds. Lemma~\ref{w:crossedLT}
rules out \(v_3(\mathcal D)>f_3\), so \(v_3(\mathcal D)<f_3\).
\end{proof}

It remains to build a superset \(J'\) of \(F_0\) to which
Lemma~\ref{w:smallreplace} applies. The intermediate set \(J\)
in the proof serves a different purpose. It provides a split
outside \(U\) so that Lemma~\ref{w:twoshared} can be used with
agents~\(1\) and \(2\) interchanged.

\begin{proposition}\label{w:bothexcluded}
Case~\textup{(ii)} of Proposition~\ref{w:classification} is impossible.
\end{proposition}

\begin{proof}
\emph{Bounding the two values of \(F_0\) that we need.}
Keep the notation of this section. The bundle
\(U=\mathcal D-h+F_0\) satisfies \eqref{w:smallextensioneq}. We have
\[
 v_3(h)<f_3-v_3(\mathcal D-h)<v_3(F_0)<v_3(L+g)-f_3 ,
\]
by \(v_3(\mathcal D)<f_3\) and Lemma~\ref{w:smallA}, since \(F_0\subseteq I_0\)
satisfies \eqref{w:smallcheap}. We claim \(v_2(F_0)<\Delta\).
Otherwise \(\mathcal D-g+F_0\) is high for agents~\(1\) and \(2\) and low for agent~\(3\), using
\(v_3(\mathcal D-g)=v_3(\mathcal D)-v_3(g)\). Apply Lemma~\ref{w:capexception} there with agent~\(3\) on
\(R\), using \(V=L-I+g\). We have \(v_3(V)<f_3\) and
\[
 v_2(V)=f_2+v_2(g)-v_2(I)>f_2+v_2(g)-\beta+v_2(F_0)>v_2(\mathcal D-g+F_0),
\]
a contradiction.

\emph{A split outside \(U\).}
Extend \(F_0\) to \(J\subseteq L\) maximal under \(v_3(J)<v_3(L+g)-f_3\),
so \eqref{w:smallAmax} holds. Put \(A=L-J+h\) and
\(V'=R+(J-F_0)\). Then \(A\) is high for agent~\(1\) and low for agents~\(2\) and \(3\), using \(v_3(J)\ge v_3(F_0)>v_3(h)\). The bundle \(V'\) is
high for agents~\(2\) and \(3\) since \(v_2(J)-v_2(F_0)>v_2(g)-\Delta>f_2-v_2(R)\).
The bundles \(U,V'\) are disjoint, both high for agents~\(2\) and \(3\), with
\(v_1(U)<f_1\). Thus \(v_1(V')>f_1\), since otherwise they would
contradict Lemma~\ref{w:capexception} in both directions with agent~\(1\)
on \(A\).

\emph{Obtaining \(Z\) by interchanging agents~\(1\) and \(2\).}
At \(U\) shared by agents~\(2\) and \(3\), we have the exterior \(v_1\)-split
\(A,V'\) with \(A\) light. Therefore Lemma~\ref{w:balance}
gives the upper bounds needed for the mirror of
Lemma~\ref{w:twoshared} at \(U\), with
\(s=G-v_1(F_0)>0,\ t=\eta+v_2(F_0)>0\).
This yields \(Z\subseteq L-F_0\) with
\[
 v_1(Z)>v_1(h)-v_1(F_0),\qquad v_2(Z)<\beta-2v_2(F_0).
\]
A minimal \(1\)-high bundle of \(R+Z\) exists since \(v_1(Z)>v_1(g)>f_1-v_1(R)\),
and has a trigger and satisfies \eqref{w:movehyp}
for agents~\(1\) and \(3\) with agent~\(2\) third by the same lemma.

\emph{Comparing \(F_0\) with \(J'=Z+F_0\).}
Put \(J'=Z+F_0\). Then \(v_1(J')>v_1(h)\) and \(v_2(J')<\beta\).
To enlarge the last minimal bundle to \(R+J'\), observe that
\[
 v_2(M-R-J')=2f_2+v_2(h)+\eta-v_2(J')
       >2f_2+v_2(h)+\eta-\beta=2f_2+2\eta>2f_2.
\]
Thus Lemma~\ref{w:move} applies.

We obtain \(v_2(J')<f_2-v_2(R)<v_2(h)\) and disjoint \(2\)-low bundles
\(C,P\subseteq \mathcal D+L-J'\) satisfying \eqref{w:smallreplaceMP}
with \(J'\) in place of \(J\). Lemma~\ref{w:smallreplace}
now gives \(2v_3(J')<v_3(h)\), whereas \(v_3(J')\ge v_3(F_0)>v_3(h)\).
This contradiction completes the proof.
\end{proof}

\subsection{The remaining cases where agent 1 blocks both completions}
\label{w:onehigh}

It remains to rule out the mixed cases in
Proposition~\ref{w:classification}(iii). We will show
that the same agent prevents both proposed completions,
then use this fact to find a different bundle for her.
We start again from \eqref{w:opsets}. The assumptions of
Sections~\ref{w:smallcase} and~\ref{w:bothhigh} are set aside.
Here we assume
\begin{equation}\label{w:one}
\begin{gathered}
 \tau_1(R+g)>\tau_1(\mathcal D),\qquad \tau_2(R+h)<\tau_2(\mathcal D),\\
 \text{either }v_2(R+g)<f_2\quad\text{or}\quad
 \bigl(v_2(R+h)<f_2<v_2(R+g)\ \text{ and }\ v_3(g)>v_3(h)\bigr).
\end{gathered}
\end{equation}
These inequalities identify the same obstruction to both
natural completions. In \((\mathcal D-g,L,R+g)\), agent~\(1\) strongly
envies agent~\(3\) by the first inequality. In
\((L,\mathcal D-h,R+h)\), agent~\(2\) satisfies EFX toward agent~\(3\)
by the second inequality. Since this allocation cannot be
feasible, agent~\(1\) must again strongly envy agent~\(3\).
We will therefore look for a different bundle for agent~\(1\)
and redistribute the rest between agents~\(2\) and \(3\).

Recall that \(G=f_1-v_1(\mathcal D-h)\) and \(\Delta=f_2-v_2(\mathcal D-g)\).
These differences are positive in all cases by \eqref{w:oprelations}.
We first record two consequences of \eqref{w:one}. Since
\(v_1(R+g)>\tau_1(R+g)>\tau_1(\mathcal D)\), the difference \(d\) in
\eqref{w:opsigns} is positive.
Equation~\eqref{w:opsigns} gives
\(v_1(\mathcal D+R)=2f_1+2\delta+d>2f_1\).
By Lemma~\ref{w:privateprice}, there is no private bundle even
in \(\mathcal D+R\). Thus for \(\{i,j\}=\{1,2\}\), if a subset
of \(\mathcal D+R\) is above agent~\(3\)'s floor and below
agent~\(i\)'s floor, it must exceed agent~\(j\)'s floor.
Equality would identify that subset with \(L\), which is
disjoint from \(\mathcal D+R\).

We also have \(v_2(R+h)<f_2\) in both alternatives of \eqref{w:one}.
For every \(E\subseteq R\) with \(v_3(E)<v_3(h)\),
the symmetric part of Lemma~\ref{w:Ttest} therefore gives
\begin{equation}\label{w:oneT}
 \tau_1(R-E+h)>f_1,\qquad v_2(R-E+h)<f_2.
\end{equation}

Our first objective is to recover \eqref{w:caploweq}. In
Section~\ref{w:smallcase} that bound relied on every \(3\)-high
subset of \(\mathcal D-h+L\) being \(2\)-high. We have no such
hypothesis here. To see what we can prove directly, consider
replacing \(J\subseteq L\) by \(g\).
In the resulting bundle \(L-J+g\), the three surpluses
over the floors are \(v_1(g)-v_1(J)\), \(v_2(g)-v_2(J)\), and
\(v_3(L+g)-f_3-v_3(J)\). We will first show that a positive surplus
for agent~\(3\) forces positive surpluses for agents~\(1\) and \(2\).
In symbols, for every \(J\subseteq L\),
\begin{equation}\label{w:onegoal}
 v_3(J)<v_3(L+g)-f_3\quad\Longrightarrow\quad v_1(J)<v_1(g),\qquad v_2(J)<v_2(g) .
\end{equation}
Sections~\ref{w:onefirst}--\ref{w:onelarge} prove this
implication and strengthen \(v_1(g)\) to \(\alpha\) in
Proposition~\ref{w:oneprice}. This is the most involved case
analysis in the present subsection. We first use the smaller
of agent~\(3\)'s two values \(v_3(g),v_3(h)\), so that either omitted good
can replace a subset of \(L\) while keeping agent~\(3\) above
her floor. If \(v_3(g)<v_3(h)\), this suffices. If \(v_3(g)>v_3(h)\), we must
also consider sets for which only \(g\) works.

In Section~\ref{w:reverse} we start instead with a bound on
agent~\(1\)'s value. Corollary~\ref{w:chooseI} will give a
nonempty set \(I\subseteq L\) such that \(Z=L-I+h\) exceeds
only agent~\(1\)'s floor. Giving \(Z\) to agent~\(1\) leaves
\(\mathcal D-h+R+I\) for agents~\(2\) and \(3\). How we can divide
these goods depends on whether \(I\) itself can be split.
Sections~\ref{w:single} and~\ref{w:singleend} exclude \(|I|=1\).
Sections~\ref{w:multiple} and~\ref{w:multipleend} exclude
\(|I|\ge 2\). In both arguments we may also change the bundle
assigned to agent~\(1\). Together the two contradictions will
rule out the existence of \(I\).

\subsubsection{Replacing part of \(L\) by whichever of \(g,h\) agent 3 values less}
\label{w:onefirst}

We want to bound how much agents \(1\) and \(2\) value a set
removed from \(L\) if replacing it by either \(g\) or \(h\)
would leave agent~\(3\) above her floor. This will settle
\eqref{w:onegoal} when agent~\(3\) prefers \(h\) to \(g\).

We begin with two comparisons that remain available here.
Lemma~\ref{w:capenvy} applies because \(v_2(R+h)<f_2\), and
Lemma~\ref{w:capmaximalF} requires only the common setting of
Section~\ref{w:opnotation} and the bounds stated in that lemma. If \(J\)
is maximal subject to keeping \(L-J+g\) above agent~\(3\)'s
floor, then a failure of the first bound in \eqref{w:onegoal}
forces a failure of the second as well.

\begin{lemma}[A consequence of the second agent's margin]\label{w:onemax}
For every \(Z\subseteq \mathcal D-h+L\) minimal \(3\)-high, low for agent~\(1\) and high for agent~\(2\), we have \(2v_2(Z)>2f_2+\eta\).
In particular \eqref{w:edgebound} holds, and whenever
\(J\subseteq L\) is maximal under \(v_3(J)<v_3(L+g)-f_3\),
\begin{equation}\label{w:onemaxprice}
 v_1(J)>v_1(g)\quad\Longrightarrow\quad v_2(J)>v_2(g) .
\end{equation}
\end{lemma}

\begin{proof}
Since \(v_2(R+h)<f_2\) by \eqref{w:one}, the inequality for \(Z\)
follows from Lemma~\ref{w:capenvy}(i).
The special case of \eqref{w:edgebound} was recorded there.
For the conclusion about \(J\), suppose \(v_2(J)<v_2(g)\). Then
Lemma~\ref{w:capmaximalF} gives \(v_1(J)<\alpha<v_1(g)\).
Taking the contrapositive yields \eqref{w:onemaxprice}, because
\(v_2(J)=v_2(g)\) would imply \(J=\{g\}\), whereas \(g\notin L\).
\end{proof}

Thus a large value to agent~\(1\) would produce a private bundle
\(L-J+g\). Its use of goods from \(L\) prevents us from
invoking Lemma~\ref{w:privateprice} directly. Instead, a bundle
of this kind outside a set \(U\) allows us to control
\emph{every} subset of \(U\). The next lemma makes this
argument precise for either order of agents~\(1\) and \(2\).

\begin{lemma}[A lower bound for all subsets above the third floor]\label{w:onesubset}
Let \(\{i,j\}=\{1,2\}\). Suppose
\(U\subseteq \mathcal D+R\) has \(v_i(U)>f_i,\ v_i(M-U)>2f_i\),
and \(M-U\) contains a bundle \(V\) high for agent~\(3\) and low
in \(i\). Then every \(3\)-high subset of \(U\) is high
in \(i\).
\end{lemma}

\begin{proof}
Otherwise take \(W\subseteq U\) minimal \(3\)-high and
low in \(i\). A tie at \(f_i\) is impossible since
\(W\ne L\). Then \(W\) is high in \(j\) by the absence of
a private bundle in \(\mathcal D+R\). Outside \(W\), split \(L\)
and the rest. Both sides meet \(f_i\) since
\(v_i(M-W)\ge v_i(M-U)>2f_i\) and \(v_i(L)=f_i\).
For the possible holders \(j,3\) of \(W\), the bundle \(L\)
is light since \(v_j(L)=f_j\) and \(v_3(L)<f_3\).
The threshold for \(i\) is \(f_i\) because \(W\) is low for \(i\).
Lemma~\ref{w:balance} gives the upper bounds on \(v_j(M-W)\)
and \(v_3(M-W)\) in \eqref{w:movehyp}.
If \(W\) were terminal, Lemma~\ref{w:terminalcase} applied
to \(V\) would give \(v_3(V)\le\max\{f_3,\tau_3(W)\}=f_3\),
contrary to the hypothesis. Thus \(W\) has a trigger.
Lemma~\ref{w:move} now applies to its enlargement \(U\), since
\(v_i(M-U)>2f_i\), and gives \(v_i(U)<f_i\), a contradiction.
\end{proof}

The smaller threshold is chosen so that both \(L-I+g\)
and \(L-I+h\) exceed \(f_3\). If the values to agents~\(1\) and~\(2\)
of \(I\) are also large, the last two lemmas will impose
conflicting restrictions on subsets of \(R\). We use \(I\)
temporarily here for an arbitrary candidate. The minimal set
used in the final argument is chosen only in
Section~\ref{w:reverse}.

\begin{lemma}[Incompatible values at the smaller threshold]\label{w:oneboth}
No \(I\subseteq L\) satisfies all three inequalities
\begin{equation}\label{w:onebotheq}
 v_1(I)>v_1(h),\qquad v_3(I)<\min\{v_3(L+g),v_3(L+h)\}-f_3,\qquad v_2(I)>\beta .
\end{equation}
\end{lemma}

\begin{proof}
Suppose such a set exists. Extend \(I\) to \(J\subseteq L\)
maximal under \(v_3(J)<v_3(L+g)-f_3\). Then \(v_2(J)>v_2(g)\) by
\eqref{w:onemaxprice}. Put
\[
 V=L-I+h,\qquad A=L-J+g.
\]
Both are low for agent~\(1\) and high for agent~\(3\), with
\(v_2(V)=f_2+v_2(h)-v_2(I)<\tau_2(\mathcal D)\) and \(v_2(A)<f_2\).
In particular \(A\) is private. Our plan is to find
\(E\subseteq R\) with \(v_1(E)<d\) but \(v_3(E)>v_3(g)\).
Adding \(E\) to \(\mathcal D-g\) will force a lower bound on \(v_1(E)\).
Adding it to \(\mathcal D-h\) will make that bound impossible.

\medskip
\noindent\emph{Finding a subset of \(R\).}
We claim that
\begin{equation}\label{w:onebothA}
 E\subseteq R,\quad v_3(E)<v_3(g)\quad\Longrightarrow\quad
 \tau_1(R-E+g)>\tau_1(\mathcal D) .
\end{equation}
Extend \(E\) maximally under this bound on \(v_3(E)\),
and temporarily keep its name. Then \(U=R-E+g\) is
minimal \(3\)-high, since deleting \(g\) leaves a subset of
\(R\) and every other deletion corresponds to adding a good
to \(E\). We have \(v_1(U)>f_1\)
by Lemma~\ref{w:onesubset} applied to \(R+g\) with \(i=1\)
and exterior bundle \(V\), using \(v_1(L+(\mathcal D-g))>2f_1\).
If \(v_2(U)<f_2\), then \eqref{w:onebothA} follows from
Lemma~\ref{w:Ttest}. Suppose \(v_2(U)>f_2\). The bundle \(Z=\mathcal D-g-h+I\)
has \(v_1(Z)=\tau_1(\mathcal D)-v_1(h)+v_1(I)>\tau_1(\mathcal D)\) and
\(v_3(Z)=v_3(\mathcal D)-v_3(g)-v_3(h)+v_3(I)<f_3\).
If \(v_2(Z)>f_2\), then
\(v_2(I)>v_2(g)-\eta>v_2(h)\), giving \(v_2(V)<f_2\).
The bundles \(Z,U\) would share agents~\(1\) and \(2\) with agent~\(3\) on \(V\),
contradicting Lemma~\ref{w:capexception} in both directions.

Thus \(v_2(Z)<f_2\). Suppose \(\tau_1(U)\le v_1(Z)\).
If \(v_2(V)>f_2\), then \(V,U\) share agents~\(2\) and \(3\) with agent~\(1\)
on \(Z\) covering both on deletion, again impossible.
If \(v_2(V)<f_2\), the allocation \((Z,U,V)\) is feasible.
Indeed \(Z\) and \(V\) are below each other's holders' floors,
and both are low for agent~\(2\). Agent~\(1\) satisfies EFX toward
\(U\) by supposition, and agent~\(3\) does so by minimality of
\(U\). If \(v_3(V)>v_3(U)\), agent~\(3\) witnesses toward \(U\),
contrary to \eqref{w:floors}. If \(v_3(V)<v_3(U)\), she envies
agent~\(2\), so \eqref{w:envyprices} gives \(v_1(U)<f_1\),
again impossible. Hence \(\tau_1(U)>v_1(Z)>\tau_1(\mathcal D)\),
proving \eqref{w:onebothA}
by monotonicity as we return to the original \(E\).

Choose \(E\subseteq R\) maximal under \(v_1(E)<d\).
For each \(b\in R-E\), maximality gives \(v_1(E+b)\ge d\),
so \(v_1(R-E+g-b)=\tau_1(\mathcal D)+d-v_1(E+b)\le \tau_1(\mathcal D)\).
Removing \(g\) leaves value at most \(v_1(R)<f_1\).
Thus \(\tau_1(R-E+g)\le \tau_1(\mathcal D)\).
By \eqref{w:onebothA}, \(v_3(E)\ge v_3(g)\). Equality would
identify \(E\subseteq R\) with \(\{g\}\), so \(v_3(E)>v_3(g)\).
Shrink \(E\)
minimally above \(v_3(g)\) for agent~\(3\), retaining \(v_1(E)<d\).
Put
\[
 P_J=R-E+J,\qquad Q_J=L-J+E .
\]
We have \(v_1(P_J)>f_1+2\delta+G>\tau_1(\mathcal D)\), since
\(v_1(J)\ge v_1(I)>v_1(h)\) and \(v_1(R+h)-f_1-d=2\delta+G\).
Also \(v_3(P_J)<f_3,\ v_3(Q_J)>f_3\), using \(v_3(J)<v_3(L+g)-f_3\).
The mirror of Lemma~\ref{w:crossedLT} gives
\[
 v_3(\mathcal D)<f_3,\qquad v_2(Q_J)>v_2(\mathcal D),\qquad
 v_2(E)>v_2(J)+v_2(h)+\eta,\qquad v_2(P_J)<f_2 .
\]

\medskip
\noindent\emph{Adding \(E\) to each of the two bundles.}
Apply Lemma~\ref{w:onesubset} to \(\mathcal D-g+E\) with \(i=1\)
and exterior bundle \(A\). Indeed \(v_1(\mathcal D-g+E)>f_1\) and
\[
 v_1(L+R+g-E)=f_1+v_1(R+g)-v_1(E)>2f_1.
\]
Every deletion of \(\mathcal D-g+E\) has value to agent~\(3\) below \(f_3\).
A deletion from \(\mathcal D-g\) has value to agent~\(1\) below \(f_1\) since
\(\delta+v_1(E)<v_1(g)\), so the lemma applies. A deletion from
\(E\) leaves a contribution below \(v_3(g)\) for agent~\(3\) by minimality,
while \(v_3(\mathcal D-g)=v_3(\mathcal D)-v_3(g)<f_3-v_3(g)\).
Now \((P_J,\mathcal D-g+E,A)\) partitions \(M\). Agent~\(3\) satisfies
EFX by the deletion bound just proved and \(v_3(P_J)<f_3\).
Agent~\(2\) envies nobody since
\(v_2(\mathcal D-g+E)=f_2-\Delta+v_2(E)>f_2\) and \(v_2(P_J),v_2(A)<f_2\).
Agent~\(1\) prefers \(P_J\) to \(A\).
As no completion exists, \(\tau_1(\mathcal D-g+E)>v_1(P_J)\).
It follows that
\[
 v_1(\mathcal D-g+E)>v_1(P_J)>f_1+2\delta+G,\qquad v_1(E)>G.
\]

Put \(P=R-E+I\). Then \(v_1(P)>f_1+2\delta+G\), and
\(P\subseteq P_J\) is low for agents~\(2\) and \(3\).
Apply Lemma~\ref{w:onesubset} to \(\mathcal D-h+E\) with \(i=1\)
and exterior bundle \(V\). Indeed \(v_1(\mathcal D-h+E)>f_1\) and
\(v_1(L+R+h-E)=f_1+v_1(R+h)-v_1(E)>2f_1\).
Thus every \(3\)-high subset of \(\mathcal D-h+E\) has value to agent~\(1\)
at least \(f_1\) and must contain all of \(\mathcal D-h\). Indeed
omitting a good of \(\mathcal D-h\) loses at least \(v_1(g)\) for agent~\(1\),
more than \(v_1(E)\).

We next show that as we add goods of \(E\) to \(\mathcal D-h\), the
value to agent~\(1\) cannot lie strictly between \(f_1\) and \(v_1(P)\).
Suppose some \(F\subseteq E\) gave such a value.
If \(\tau_3(\mathcal D-h+F)\le v_3(V)\), the triple \((P,\mathcal D-h+F,V)\)
is feasible with agent~\(1\) witnessing toward \(\mathcal D-h+F\ne L\),
since \(v_2(\mathcal D-h+F)\ge \tau_2(\mathcal D)>v_2(V)\) and \(v_1(V)<f_1\).
If \(\tau_3(\mathcal D-h+F)>v_3(V)\), take \(U'\subseteq \mathcal D-h+F\)
minimal above \(v_3(V)\) for agent~\(3\). It contains \(\mathcal D-h\) and is
high for agent~\(1\), so \(P,U',V\) is feasible with agent~\(3\) envying
agent~\(2\) despite \(v_1(U')>f_1\).

Since \(v_1(E)>G=f_1-v_1(\mathcal D-h)\), the bundle
\(\mathcal D-h+E\) is already above \(f_1\) for agent~\(1\).
Consequently \(v_1(\mathcal D-h+E)>v_1(P)\). Choose \(F\subseteq E\)
minimal for \(v_1(\mathcal D-h+F)>v_1(P)\). Every proper subset of \(F\)
has value to agent~\(1\) below \(G\) by the last paragraph, whereas
\[
 v_1(F)>v_1(P)-v_1(\mathcal D-h)>2G ,
\]
where the last inequality follows from \(v_1(P)>f_1+2\delta+G\).
If \(F\) contained two or more goods, splitting it into two
nonempty proper subsets would give \(v_1(F)<2G\). Thus \(F\)
consists of a single good \(f\).
All \(v_3\)-deletions of \(\mathcal D-h+f\) are worth less than \(f_3\) by the
containment of \(\mathcal D-h\) in every \(3\)-high subset and \(v_3(\mathcal D-h)<f_3\).
Also \(\tau_1(\mathcal D-h+f)=v_1(\mathcal D-h)<f_1\). Therefore \(P,\mathcal D-h+f,V\) is
feasible with agent~\(1\) envying agent~\(2\), and \eqref{w:envyprices}
requires \(v_1(L+R+h-f)<2f_1\), contrary to \(v_1(L+R+h-E)>2f_1\).
\end{proof}

We have ruled out \(v_1(I)>v_1(h)\) and \(v_2(I)>\beta\) occurring
together when \(v_3(I)<\min\{v_3(L+g),v_3(L+h)\}-f_3\). We combine this fact with
the deletion comparisons for \(R+g\) and \(R+h\). The order
of \(v_3(g)\) and \(v_3(h)\) matters here. If \(v_3(g)<v_3(h)\) we can finish
\eqref{w:onegoal} immediately. Otherwise we obtain a bound on
agent~\(2\)'s value that will also be useful later for proper
subsets of \(I\).

\begin{lemma}[Consequences for the two possible orders of \(v_3(g),v_3(h)\)]\label{w:onev}
If \(v_2(R+g)<f_2\), then for \(I\subseteq L\)
\begin{equation}\label{w:onevY}
 v_3(I)<v_3(L+h)-f_3,\quad v_1(I)<v_1(h)\quad\Longrightarrow\quad v_2(I)<v_2(g)-\eta.
\end{equation}
If \(v_3(g)<v_3(h)\), then \eqref{w:onegoal} holds. If \(v_3(g)>v_3(h)\), then
\(\eta<v_2(h)\) and for \(I\subseteq L\)
\begin{equation}\label{w:onevbeta}
 v_3(I)<v_3(L+h)-f_3\quad\Longrightarrow\quad v_2(I)<\beta .
\end{equation}
\end{lemma}

\begin{proof}
For \eqref{w:onevY}, suppose \(v_2(I)>v_2(g)-\eta\), since equality
would imply \(v_2(\mathcal D-g-h+I)=f_2\) and \(\mathcal D-g-h+I\ne L\) by
\(v_3(I)<v_3(L+h)-f_3<v_3(L)\). Put \(A=L-I+h\), \(Q=\mathcal D-g-h+I\).
Then \(A\) is high for agents~\(1\) and \(3\) and low for agent~\(2\) since
\(v_2(g)-\eta>v_2(h)\), while \(Q\) is high for agent~\(2\) and satisfies
\(v_3(Q)<f_3,\ v_1(Q)<\tau_1(\mathcal D)\). Take \(V\subseteq R+g\) minimal
\(3\)-high. Since \(v_2(R+g)<f_2\), Lemma~\ref{w:Ttest}
gives \(v_1(V)>\tau_1(\mathcal D)\).

If \(\tau_1(Q)\le v_1(A)\), then \(A,V\) contradict
Lemma~\ref{w:capexception} in both directions with agent~\(2\) on \(Q\),
since \(v_1(V)>\tau_1(\mathcal D)>v_1(Q)\). Thus \(v_1(Q)>v_1(A)>f_1\).
Apply Lemma~\ref{w:capexception} at \(Q\) shared by agents~\(1\) and \(2\) with
agent~\(3\) on \(A\), comparing with \(V\). This gives \(v_1(V)<v_1(Q)\),
a contradiction proving \eqref{w:onevY}.

Suppose now \(v_3(g)<v_3(h)\), so \(v_2(R+g)<f_2\).
Extend \(I\) with \(v_3(I)<v_3(L+g)-f_3\) maximally under this bound.
If \(v_1(I)>v_1(g)\), we have \(v_2(I)>v_2(g)\) by \eqref{w:onemaxprice},
so \eqref{w:onevY} yields \(v_1(I)>v_1(h)\). This contradicts
Lemma~\ref{w:oneboth}. Thus \(v_1(I)<v_1(g)\), and
\eqref{w:onevY} gives \(v_2(I)<v_2(g)\) as well. Both bounds pass
to subsets, proving \eqref{w:onegoal} in this case.

Finally suppose \(v_3(g)>v_3(h)\). Let \(I\subseteq L\) be maximal
under \(v_3(I)<v_3(L+h)-f_3\), if such a set exists, and put
\(V=L-I+h\), a minimal \(3\)-high bundle.
If \(v_1(I)>v_1(h)\), Lemma~\ref{w:oneboth} gives \(v_2(I)<\beta\),
since equality would imply \(v_2(\mathcal D-h+I)=v_2(L+h)\).
Suppose \(v_1(I)<v_1(h)\), and put \(t=v_1(h)-v_1(I)>0\).
If \(v_2(I)>v_2(h)\), the triple \(V,\mathcal D-h,R\) is feasible, with
agent~\(3\) envying agent~\(1\). By \eqref{w:envyprices},
\[
 3t>2\delta+d,\qquad v_3(\mathcal D-h+I)<f_3 .
\]
To see the first inequality, use \(v_1(V)=f_1+t\) and
\(v_1(M-V)<2v_1(V)\) in \eqref{w:opsigns}. For the second,
use \(M-V=R+(\mathcal D-h)+I\) and \(\tau_3(V)\le f_3\).
In \((V,\mathcal D-h+I,R)\) the second agent only gains, and the third
still satisfies EFX. Thus \(\tau_1(\mathcal D-h+I)>v_1(V)\).
Any subset of \(\mathcal D-h+I\) above \(v_1(V)\) for agent~\(1\)
must contain \(\mathcal D-h\), since \(g\) is cheapest there
among goods of \(\mathcal D-h\) and
\(v_1(\mathcal D-g-h+I)=f_1+\delta-t<v_1(V)\) by \(2t>\delta\).
Taking a minimal such subset \(U\), we have
\(v_2(U)\ge \tau_2(\mathcal D)\), \(v_3(U)<f_3\) and \(\tau_1(U)\le v_1(V)\).
Thus the triple \((V,U,R)\)
is feasible with agent~\(1\) envying agent~\(2\) and agent~\(3\) envying agent~\(1\),
a contradiction. Hence \(v_2(I)<v_2(h)\), and the mirror comparison
in Lemma~\ref{w:prelim} gives \(v_2(I)<\beta\).
This proves \eqref{w:onevbeta} by maximal extension, and
also \(\beta>0\) whenever \(v_3(L+h)>f_3\).
When \(v_3(L+h)<f_3\), \((L+h,\mathcal D-h,R)\) has all three agents
envy-free if \(f_2+v_2(h)\le \tau_2(\mathcal D)\), since \(v_3(L+h)<f_3\).
It would be a completion, so \(\eta<v_2(h)\). Finally \(v_3(h)=f_3-v_3(L)\)
would give \(v_3(L+h)=v_3(R)\), impossible by genericity.
\end{proof}

\subsubsection{Removing goods from \(R+g\) while keeping agent 2 above her floor}
\label{w:onebudget}

We will show that if agent~\(2\) can still meet her floor
after we remove goods from \(R+g\), then agent~\(1\) would
strongly envy agent~\(3\) for receiving what remains. We need
this comparison only under the temporary assumption below.

Lemma~\ref{w:onev} proves \eqref{w:onegoal} when \(v_3(g)<v_3(h)\).
We now assume \(v_3(g)>v_3(h)\), so \(v_2(R+h)<f_2\) and \(\eta<v_2(h)\).
In this section and the next, up to Proposition~\ref{w:oneprice},
we suppose for a contradiction that the first bound in
\eqref{w:onegoal} fails. Extending the offending
set to one maximal under \(v_3(J)<v_3(L+g)-f_3\) keeps \(v_1(J)>v_1(g)\),
since values are positive and \(v_1(J)=v_1(g)\) would identify
\(J\subseteq L\) with the good \(g\). Equation~\eqref{w:onemaxprice}
then gives \(v_2(J)>v_2(g)\). For this fixed \(J\), write
\begin{equation}\label{w:oneJ}
\begin{aligned}
 &v_1(J)=v_1(g)+s,\qquad v_2(J)=v_2(g)+t,\qquad C=L-J,\qquad A=C+g,\\
 &v_1(A)=f_1-s,\qquad v_2(A)=f_2-t,\qquad v_3(A)=f_3+\epsilon ,
 \qquad s,t,\epsilon>0 .
\end{aligned}
\end{equation}
Here \(A=L-J+g\) is private and minimal \(3\)-high.
Maximality of \(J\) ensures that deleting any good of \(C\)
from \(A\) leaves value to agent~\(3\) at most \(f_3\), and deleting
\(g\) leaves a subset of \(L\). Also \(v_3(J)>v_3(L+h)-f_3\),
since otherwise \eqref{w:onevbeta} would give
\(v_2(J)<\beta<v_2(g)\), and equality would force \(L-J+h=R\).

The bundle \(A\) lies outside \(\mathcal D-g+R\), so it can serve as
the exterior bundle in Lemma~\ref{w:onesubset} whenever a
subset of \(\mathcal D-g+R\) satisfies the lemma's numerical hypotheses. To exploit this, consider moving \(E\subseteq R\)
out of \(R+g\). Put \(\nu=v_2(R+g)-f_2\). Then
\[
 v_2(R-E+g)=f_2+\nu-v_2(E).
\]
The sign of \(\nu-v_2(E)\) determines whether agent~\(2\)
could still meet her floor with \(R-E+g\). We first study
the positive sign. If \(\nu<0\), this entire subcase is empty.
Our goal is Lemma~\ref{w:oneBallow}, which will show in particular
that every such removal leaves \(R-E+g\) worth more than
\(f_3+v_3(h)\) to agent~\(3\).

The first observation concerns \(\mathcal D-g\). Agent~\(2\) values
it at \(f_2-\Delta\). The next lemma says that a set which
can be removed as above cannot make up this deficit.

\begin{lemma}\label{w:oneBshort}
If \(E\subseteq R\) and \(v_2(E)<\nu\), then \(v_2(E)<\Delta\).
\end{lemma}

\begin{proof}
Otherwise take \(F\subseteq E\) minimal above \(\Delta\)
for agent~\(2\), since equality at \(E\) would imply \(v_2(\mathcal D-g+E)=f_2\).
We have \(\nu=\Delta+v_2(R+h)-f_2+\eta<\Delta+v_2(h)\).
Hence \(U=\mathcal D-g+F\) is minimal \(2\)-high. Indeed the goods of
\(\mathcal D-g\) each have value to agent~\(2\) at least \(v_2(h)\).
Put \(V=R-F+J\). Then \(M=U+V+A\), \(v_2(V)>f_2\), and
\(v_2(V+A)=2f_2+\nu-v_2(F)>2f_2\).
By Lemma~\ref{w:onesubset} with \(i=2\) and exterior bundle \(A\),
every \(3\)-high subset of \(U\) is high for agent~\(2\). Consequently
\(\tau_3(U)\le f_3\), since all proper subsets of \(U\)
have value to agent~\(2\) at most \(f_2\).

If \(v_3(V)>f_3\), apply Lemma~\ref{w:balance} at \(U\) shared
by agents~\(1\) and \(2\) with exterior \(v_3\)-split \(A,V\), where \(A\)
is light. This gives \(v_2(V+A)<2f_2\) by minimality of \(U\),
a contradiction. Thus \(v_3(V)<f_3\).
If \(v_1(V)>f_1\), both \(U,V\) are high for agents \(1\) and \(2\).
Agent~\(3\) can receive \(A\) opposite either one, since
\(v_3(A)>f_3\ge\max\{\tau_3(U),\tau_3(V)\}\)
and \(A\) is private. This contradicts Lemma~\ref{w:capexception}
applied in both directions. If \(v_1(V)<f_1\),
\((U,V,A)\) completes the allocation. Agent~\(1\) envies
nobody, agent~\(2\) satisfies EFX toward \(U\) by
\(\tau_2(U)\le f_2\), and agent~\(3\)'s comparisons were
just verified. Both possibilities are impossible.
\end{proof}

We next seek a bound for agent~\(3\). We first prove it with
two additional assumptions on \(E\), one on its value to agent~\(3\)
and one on its value to agent~\(1\). To do so we start with \(R+h\).
Enlargement there produces a bundle for agent~\(1\) valuable
enough to compare \(R-E+g\) with its alternative below.
Lemma~\ref{w:oneBallow} will remove both extra assumptions.

\begin{lemma}\label{w:oneCB}
If \(\nu>0\) and \(E\subseteq R\), then
\begin{equation}\label{w:oneCBeq}
 v_2(E)<\nu,\quad v_3(E)<v_3(g),\quad v_1(E)<2G+3\delta+2d
 \quad\Longrightarrow\quad v_3(E)<v_3(g)-v_3(h) .
\end{equation}
\end{lemma}

\begin{proof}
Take \(V\subseteq R+h\) minimal \(3\)-high.
It is high for agent~\(1\) and low for agent~\(2\) by \eqref{w:oneT}.
The exterior split \(L,\mathcal D+R-V\) reaches \(f_2\) on both sides
since the second bundle contains \(\mathcal D-h\), and \(L\) is light
for agents~\(1\) and \(3\). Thus by Lemma~\ref{w:balance} and
\(v_2(M-V)\ge v_2(\mathcal D-h+L)>2f_2\), the hypotheses \eqref{w:movehyp}
hold for agents~\(1\) and \(3\) with agent~\(2\) third. The disjoint bundle \(A\)
is high for agent~\(3\) and low for agent~\(2\), so
Lemma~\ref{w:terminalcase} forces a trigger.
Enlarge to \(R+h\) by Lemma~\ref{w:move}. This gives
\(W\subseteq \mathcal D-h+L\) with
\[
 v_2(W)<f_2,\qquad v_1(W)>v_1(R+h)=f_1+G+2\delta+d,
\]
and the remaining bundle \(Q=\mathcal D-h+L-W\) contains a subset above
\(v_3(R+h)=f_3+v_3(h)\) for agent~\(3\). Thus \(v_3(Q)>f_3+v_3(h),\ v_2(Q)>\tau_2(\mathcal D)\)
and \(v_1(Q)<f_1\). Indeed \(v_2(\mathcal D-h+L)=\tau_2(\mathcal D)+f_2\)
and \(v_1(\mathcal D-h+L)=2f_1-G\). Also
\(v_3(W+h)=v_3(\mathcal D+L)-v_3(Q)<f_3\) since \(v_3(\mathcal D)-f_3<v_3(h)\).
If \(g\in W\), then \(Q,R+g\) share agents~\(2\) and \(3\) by \(\nu>0\).
Agent~\(1\) on \(W-g+h\) covers both in full since
\(v_1(W)>v_1(R+h)>v_1(R+g)\), and this bundle is low for agents~\(2\) and \(3\)
by \(v_2(g)>v_2(h)\) and \(v_3(W+h)<f_3\). This contradicts
Lemma~\ref{w:capexception} in both directions, so \(g\in Q\).

Under the assumptions of \eqref{w:oneCBeq} the bundle
\(R-E+g\) is high for agents~\(2\) and \(3\). Apply Lemma~\ref{w:capexception} there
with agent~\(1\) on \(W\), comparing with \(Q-g+h+E\). Indeed \(v_1(W)\)
covers \(R-E+g\) in full, and
\[
 v_1(Q-g+h+E)=2f_1+\delta-v_1(W)+v_1(E)<v_1(W)
\]
since \(2v_1(W)>2f_1+2G+4\delta+2d\) and
\(v_1(E)<2G+3\delta+2d\).
It follows that
\(v_3(Q-g+h+E)<v_3(R-E+g)\). Equivalently,
\[
 2v_3(E)<2v_3(g)-v_3(h)-(v_3(Q)-f_3)<2v_3(g)-2v_3(h) .
\]
\end{proof}

Still under the temporary assumption \eqref{w:oneJ}, we seek
bounds for all removals with \(v_2(E)<\nu\). Once we rule
out \(v_3(E)>v_3(g)\), we can enlarge \(E\) using only its value
to agent~\(2\). The resulting minimality of \(R-E+g\) for agent~\(2\) will give the bound on \(v_1(E)\) needed in
\eqref{w:oneCBeq}.

\begin{lemma}[Removing goods while preserving the second floor]\label{w:oneBallow}
For every \(E\subseteq R\),
\begin{equation}\label{w:oneBalloweq}
 v_2(E)<\nu\quad\Longrightarrow\quad
 v_3(E)<v_3(g)-v_3(h),\qquad 2v_1(E)<d,\qquad \tau_1(R-E+g)>\tau_1(\mathcal D) .
\end{equation}
\end{lemma}

\begin{proof}
We may assume \(\nu>0\).

\medskip\noindent\emph{Consequences of a removal worth more than \(v_3(g)\) to agent~\(3\).}
Suppose \(v_3(E)>v_3(g)\) and shrink \(E\) to a minimal set with
this property. It still satisfies \(v_2(E)<\nu\).
The bundles \(P=R-E+J,\ Q=C+E\) split \(R+L\) and satisfy
\[
 v_3(P)<f_3,\quad v_2(P)=f_2+\nu+t-v_2(E)>f_2,\quad
 v_3(Q)>f_3,\quad v_2(Q)<f_2 .
\]
If \(v_1(P)>f_1\), then \(v_1(Q)<f_1\), so \(\mathcal D,P\) share
agents~\(1\) and \(2\) with agent~\(3\) on \(Q\) covering both on deletion.
This contradicts Lemma~\ref{w:capexception} in both directions.
Thus \(v_1(P)<f_1\), giving
\begin{equation}\label{w:oneAlower}
 v_1(E)>d+\delta+s .
\end{equation}
Also \(v_2(\mathcal D-g+E)<f_2\) by Lemma~\ref{w:oneBshort}.
Consequently \(v_3(\mathcal D-g+E)>f_3\). In fact, if \(v_3(\mathcal D-g+E)<f_3\),
the allocation \((\mathcal D-g+E,P,A)\) would be envy-free and meet all
floors. Each of the three bundles would be high only for its
recipient, and the bundles partition \(M\).

\medskip\noindent\emph{Use enlargement to bound agent~\(1\)'s value for \(E\).}
We will use the private bundle \(A\) to force two disjoint
bundles outside \(\mathcal D-g+E\), one valuable to agent~\(1\) and the
other to agent~\(3\).

Choose a minimal \(3\)-high subset \(U\subseteq \mathcal D-g+E\).
It is high for agent~\(1\) since it is low for agent~\(2\) and no private
bundle lies in \(\mathcal D+R\). Outside \(U\) split \(L,\mathcal D+R-U\).
Both bundles reach \(f_2\) since the second contains \(R-E+g\),
which is high for agent~\(2\). The bundle \(L\) is light for agents~\(1\) and \(3\).
By Lemma~\ref{w:balance} the hypotheses \eqref{w:movehyp}
hold, and \(A\) rules out terminality by
Lemma~\ref{w:terminalcase}. Thus Lemma~\ref{w:move} applies
to \(\mathcal D-g+E\), since \(v_2(L+R+g-E)=2f_2+\nu-v_2(E)>2f_2\).
This gives disjoint \(2\)-low bundles \(W,Z\subseteq L+R-E+g\)
with
\[
 v_1(W)>v_1(\mathcal D-g+E)=\tau_1(\mathcal D)+v_1(E),\qquad v_3(Z)>v_3(\mathcal D-g+E)>f_3 .
\]

If \(g\in Z\), then \(Z-g+E\subseteq L+R\) is high for agent~\(3\)
by \(v_3(E)>v_3(g)\) and low for agent~\(2\) by \(v_2(E)<\nu<v_2(g)\).
Yet its complement in \(L+R\) contains \(W\), contrary to
the mirror of Lemma~\ref{w:crossedLT}, which would give
\(\tau_2(Z-g+E)>v_2(\mathcal D)\). Thus \(g\notin Z\).
By the same lemma applied to \(Z\subseteq L+R\),
\(v_1(L+R-Z)<\tau_1(\mathcal D)\), using \(v_2(Z)<f_2\). As \(W\subseteq L+R-Z-E+g\),
\[
 \tau_1(\mathcal D)+v_1(E)<v_1(W)\le v_1(L+R-Z)-v_1(E)+v_1(g)
      <\tau_1(\mathcal D)-v_1(E)+v_1(g) .
\]

\medskip\noindent\emph{A smaller transfer now gives a completion.}
We have \(2v_1(E)<v_1(g)\). Together with \eqref{w:oneAlower},
this gives \(\delta<v_1(g)/2\), so \(\delta+v_1(E)<v_1(g)\).
Thus deleting any good of \(\mathcal D-g\) from \(\mathcal D-g+E\) leaves a bundle
low for agents~\(1\) and \(2\), hence low for agent~\(3\). In particular
\(v_3(\mathcal D-g-h+E)<f_3\), and \(U=\mathcal D-g+E_0\) for some \(E_0\subseteq E\).
The balance bound \(v_3(M-U)<2f_3\) at \(U\) gives
\(v_3(E_0)>v_3(L+g)-f_3\) upon substituting
\(v_3(M-U)=f_3+v_3(L+g)-v_3(E_0)\). Hence \(P_0=R-E_0+J\)
is low for agent~\(3\) since \(v_3(J)<v_3(L+g)-f_3\), and high for agent~\(2\) since \(P\subseteq P_0\).

We have \(2v_1(E_0)>d+s\). This follows from
\eqref{w:oneAlower} if \(E_0=E\). Otherwise by minimality
of \(E\) and \(v_3(U)>f_3\),
\[
 v_3(g)-v_3(h)<f_3-v_3(\mathcal D-g)<v_3(E_0)<v_3(g) .
\]
Then \eqref{w:oneCBeq} forces \(v_1(E_0)\ge2G+3\delta+2d\).
Since \(v_3(\mathcal D-g-h+E)<f_3\) and \(v_3(\mathcal D-g+E_0)>f_3\), we have
\(v_3(E-E_0)<v_3(h)\). By \eqref{w:oneT},
\[
 v_1(E-E_0)<v_1(R+h)-f_1=G+2\delta+d<v_1(E_0),
\]
so \(2v_1(E_0)>v_1(E)>d+s\), as claimed.
The difference \(v_1(U)-v_1(P_0)=2v_1(E_0)-d-s\)
is therefore positive. It follows that \((U,P_0,A)\) is a
completion. Agent~\(1\) envies neither other bundle, agent~\(2\)
values both \(U,A\) below \(f_2\), and agent~\(3\) satisfies
EFX because \(v_3(P_0)<f_3\) and \(\tau_3(U)\le f_3\).
This rules out \(v_3(E)>v_3(g)\), and equality is impossible since
\(g\notin R\). Thus \(v_3(E)<v_3(g)\) whenever \(v_2(E)<\nu\).

\medskip\noindent\emph{Obtain all three bounds.}
Extend any such \(E\) maximally under \(v_2(E)<\nu\).
The bound \(v_3(E)<v_3(g)\) just proved applies to the extension.
By maximality, deleting any good other than \(g\) from
\(R-E+g\) leaves value to agent~\(2\) at most \(f_2\), as does deleting \(g\).
Then \(R-E+g\) is minimal \(2\)-high, so Lemma~\ref{w:Ttest}
gives \(\tau_1(R-E+g)>\tau_1(\mathcal D)\). Apply Lemma~\ref{w:capexception} there
for agents~\(1\) and \(3\) with agent~\(2\) on \(L\), comparing with \(\mathcal D-g+E\), which is low
for agent~\(2\) by Lemma~\ref{w:oneBshort}. This yields
\(v_1(\mathcal D-g+E)<v_1(R-E+g)\), or \(2v_1(E)<d\).
Thus \eqref{w:oneCBeq} yields \(v_3(E)<v_3(g)-v_3(h)\).
All three bounds pass to the original \(E\).
\end{proof}

\subsubsection{Why agent 1 must prefer \(g\) to the goods removed from \(L\)}\label{w:onelarge}

We continue to assume \(v_3(g)>v_3(h)\) and \eqref{w:oneJ}. Our aim
is to exclude this \(J\), regardless of the sign of \(\nu\).
Now classify \(E\subseteq R\) by \emph{agent~\(3\)'s} value.
If \(v_3(E)<v_3(g)\), she values \(R-E+g\) above her floor.
When \(v_2(E)<\nu\), the preceding lemma forces
\(\tau_1(R-E+g)>\tau_1(\mathcal D)\). When \(v_2(E)>\nu\), agent~\(2\) values
\(R-E+g\) below her floor, so the same conclusion follows
from Lemma~\ref{w:Ttest}. The next lemma derives the numerical
bounds that we will need in both cases.

\begin{lemma}\label{w:onebounds}
For every \(E\subseteq R\) with \(v_3(E)<v_3(g)\),
\begin{equation}\label{w:oneboundseq}
 \tau_1(R-E+g)>\tau_1(\mathcal D),\qquad v_1(E)<d,\qquad
 3v_1(E)<2d+\delta,\qquad v_2(E)<v_2(g)+v_2(h)-\eta .
\end{equation}
\end{lemma}

\begin{proof}
Put \(U=R-E+g\). If \(v_2(E)<\nu\), all the bounds follow
from Lemma~\ref{w:oneBallow} and \(\nu=v_2(R+g)-f_2<v_2(g)+v_2(h)-\eta\)
since \(v_2(h)>\eta\). Otherwise \(v_2(E)>\nu\), since equality
would imply \(v_2(U)=f_2\). Thus \(v_2(U)<f_2\) and Lemma~\ref{w:Ttest}
gives \(\tau_1(U)>\tau_1(\mathcal D)\), hence \(v_1(E)<d\).

If \(2v_1(E)>d\), then \(v_1(\mathcal D-g+E)>v_1(U)\).
Were \(\tau_2(\mathcal D-g+E)\le f_2\), Lemma~\ref{w:capexception} at
\(U\) for agents \(1\) and \(3\), with agent~\(2\) on \(L\), would
give \(v_1(\mathcal D-g+E)<v_1(U)\). Thus \(\tau_2(\mathcal D-g+E)>f_2\).
Hence the split \(L,\mathcal D-g+E\) meets \(f_2\) for agent~\(2\) with \(L\)
light. By Lemma~\ref{w:balance},
\[
 2f_1+\delta+v_1(E)=v_1(M-U)<2v_1(U)=2f_1+2\delta+2d-2v_1(E).
\]
This proves the third bound, which is automatic if \(2v_1(E)\le d\).

Finally suppose \(v_2(E)\ge v_2(g)+v_2(h)-\eta\). Then \(v_2(\mathcal D-g-h+E)\ge f_2+v_2(h)\),
whereas \(\mathcal D-g-h+E\) is low for agents~\(1\) and \(3\) by \(v_1(E)<d\) and \(v_3(E)<v_3(g)\).
Use Lemma~\ref{w:capexception} at \(U\), with agent~\(2\)
on \(\mathcal D-g-h+E\). Since \(v_2(L+h)=f_2+v_2(h)\le v_2(\mathcal D-g-h+E)\), this gives
\(v_1(L+h)<v_1(U)\), contrary to
\(v_1(L+h)=f_1+v_1(h)>v_1(R+g)-v_1(E)=v_1(U)\).
\end{proof}

The direction of choice is now reversed. The last lemma says
that a small value to agent~\(3\) implies a small value to agent~\(1\). Maximizing
a set under the bound for agent~\(1\) forces its value to agent~\(3\)
to be \emph{large}. Such a set \(E\) can replace \(J\) in
\(L\), and the resulting split of \(L+R\) will tell us how
valuable \(E\) must be to agent~\(2\).

\begin{lemma}[Choosing a subset using agent \(1\)'s valuation]\label{w:onepacket}
There is a set \(E\subseteq R\) with
\begin{equation}\label{w:onepacketcondition}
 v_1(E)<d,\qquad v_3(E)>v_3(g) .
\end{equation}
Indeed every set maximal under the first bound has the second.
For any \(E\) satisfying \eqref{w:onepacketcondition}, put
\(P=R-E+J\). Then
\begin{equation}\label{w:onepacketprices}
 v_1(P)>\tau_1(\mathcal D),\qquad v_2(P)<f_2,\qquad v_3(P)<f_3,\qquad
 v_2(E)>v_2(J)+v_2(h)+\eta,\qquad v_3(\mathcal D)<f_3.
\end{equation}
If \(E\) is minimal subject to \eqref{w:onepacketcondition},
then
\begin{equation}\label{w:onepacketdels}
 \tau_3(\mathcal D-g+E)<f_3,\qquad \tau_1(\mathcal D-g+E)>v_1(P).
\end{equation}
\end{lemma}

\begin{proof}
For \(E\) maximal under \(v_1(E)<d\) one has
\(\tau_1(R-E+g)\le \tau_1(\mathcal D)\), since removing \(g\) leaves value
at most \(v_1(R)<f_1\) and every other deletion uses maximality.
Thus \(v_3(E)>v_3(g)\) by \eqref{w:oneboundseq}.
For any \(E\) satisfying \eqref{w:onepacketcondition},
we have \(v_1(P)=\tau_1(\mathcal D)+d+s-v_1(E)>\tau_1(\mathcal D),\ v_3(P)<f_3\) and \(v_3(C+E)>f_3\).
By the mirror of Lemma~\ref{w:crossedLT}, \(v_3(\mathcal D)<f_3\)
and \(v_2(C+E)>v_2(\mathcal D)\), giving \eqref{w:onepacketprices}.

Suppose \(E\) is minimal. A deletion of \(\mathcal D-g+E\) from \(E\)
leaves value to agent~\(3\) below \(f_3\) since \(v_3(\mathcal D)<f_3\).
For a deletion from \(\mathcal D-g\), apply Lemma~\ref{w:onesubset}
with \(i=1\) at \(\mathcal D-g+E\), using \(A\) as the exterior bundle.
Here \(v_1(L+R+g-E)=f_1+v_1(R+g)-v_1(E)>2f_1\).
Since deleting a good of \(\mathcal D-g\) leaves value to agent~\(1\) below
\(f_1\) by \(v_1(E)<d\), the value to agent~\(3\) is below \(f_3\) as well.
This proves the first bound in \eqref{w:onepacketdels}.
Consider \((P,\mathcal D-g+E,A)\). Agent~\(2\) meets her floor because
\(v_2(E)>v_2(J)+v_2(h)+\eta>\Delta\), and values \(P,A\) below
her floor. Agent~\(3\) satisfies EFX by the preceding deletion
bound and \(v_3(P)<f_3\). Agent~\(1\) meets her floor and
prefers \(P\) to the private bundle \(A\). The only possible
obstruction to a completion is therefore
\(\tau_1(\mathcal D-g+E)>v_1(P)\).
\end{proof}

We have obtained a set \(E\) with \eqref{w:onepacketcondition}
from any hypothetical \(J\) as in \eqref{w:oneJ}. To finish,
consider \(\mathcal D-g-h+J\). This bundle is high for agent~\(2\) and low
for agent~\(3\), since
\[
 v_2(\mathcal D-g-h+J)=\tau_2(\mathcal D)+t,\qquad
 v_3(\mathcal D-g-h+J)=v_3(\mathcal D)-v_3(g)-v_3(h)+v_3(J)<f_3.
\]
The remaining comparison is \(v_1(\mathcal D-g-h+J)=f_1+s-G\).
There is no tie, since \(v_3(J)<v_3(L+g)-f_3<v_3(L)\) implies
\(\mathcal D-g-h+J\ne L\). We treat the two cases separately. In the
first, \(\mathcal D-g-h+J\) is a possible bundle for agent~\(2\) alone.
This allows us to fix it while comparing alternative bundles
for agents~\(1\) and~\(3\).

\begin{lemma}[The case \(s<G\)]\label{w:onesbelow}
The supposition \eqref{w:oneJ} is impossible when \(s<G\).
\end{lemma}

\begin{proof}
Take \(Z\subseteq R\) maximal under \(v_3(Z)<v_3(h)\). Then
\(V=R-Z+h\) is minimal \(3\)-high, high for agent~\(1\) and low
for agent~\(2\) by \eqref{w:oneT}. We have \(v_2(\mathcal D-g-h+J)=\tau_2(\mathcal D)+t\),
and \(\mathcal D-g-h+J\) is low for agents~\(1\) and \(3\). Apply Lemma~\ref{w:capexception}
at \(V\) for agents~\(1\) and \(3\) with agent~\(2\) on \(\mathcal D-g-h+J\), comparing with \(A\).
This gives \(v_3(A)<v_3(V)\), or \(v_3(Z)<v_3(h)-\epsilon\).

Also \(v_3(\mathcal D-g-h+J+Z)<f_3\) by \(v_3(J)<v_3(L+g)-f_3\), \(v_3(Z)<v_3(h)\)
and \(v_3(\mathcal D)<f_3\) from Lemma~\ref{w:onepacket}.
If \(v_1(\mathcal D-g-h+J+Z)<f_1\), then \((V,\mathcal D-g-h+J+Z,A)\) is a
completion. In fact the only possible envy is that of agent~\(3\)
toward \(V\), and \(\tau_3(V)\le f_3\). Otherwise \(\mathcal D-g-h+J+Z\)
is high for both agents~\(1\) and \(2\). Apply Lemma~\ref{w:capexception} at
this bundle with agent~\(3\) on \(A\). Since
\(\tau_3(V)\le f_3<v_3(A)\), this gives
\[
 v_1(\mathcal D-g-h+J+Z)>v_1(V),\qquad v_1(Z)>G+\delta+(d-s)/2>d/2 .
\]
By \eqref{w:oneboundseq}, \(v_1(Z)<d\) since \(v_3(h)<v_3(g)\).
Extend \(Z\) maximally under this \(v_1\)-bound.
By Lemma~\ref{w:onepacket} the extension has value to agent~\(3\) above
\(v_3(g)\). Choose \(F\) in the added goods minimal with
\(v_3(Z+F)>v_3(g)\). Then
\begin{equation}\label{w:oneF}
 v_3(F)>v_3(g)-v_3(h)+\epsilon,\qquad v_1(F)<d/2-G-\delta+s/2 .
\end{equation}
If \(v_3(F)>v_3(g)\), then \(F\) itself is minimal under
\eqref{w:onepacketcondition}, so \eqref{w:onepacketdels}
gives \(v_1(\mathcal D-g+F)>v_1(R-F+J)\), or \(2v_1(F)>d+s\),
a contradiction. Thus \(v_3(F)<v_3(g)\).

By Lemma~\ref{w:oneBallow}, \(v_2(F)>\nu\), using
\(v_3(F)>v_3(g)-v_3(h)+\epsilon\) and \(v_2(R-F+g)\ne f_2\).
Now \(R-F+g\) is high for agents~\(1\) and \(3\) by \eqref{w:oneboundseq}
and low for agent~\(2\). Also \(C+h+F\) is high for agents~\(1\) and \(3\), since
\(v_1(C+h)=f_1+\delta+G-s>f_1\) and \(v_3(C)=f_3+\epsilon-v_3(g)\).
Therefore by Lemma~\ref{w:capexception} in both directions with agent~\(2\)
on \(\mathcal D-g-h+J\), which is low for agents~\(1\) and \(3\), we must have
\[
 v_2(C+h+F)>v_2(\mathcal D-g-h+J),\qquad v_2(F)>v_2(g)-v_2(h)+\eta+2t .
\]
Indeed if the first inequality failed, agent~\(2\) with \(\mathcal D-g-h+J\)
would envy neither \(C+h+F\) nor \(R-F+g\), and both potential
holders would satisfy EFX toward \(\mathcal D-g-h+J\). The second inequality
follows from \(v_2(C)=f_2-v_2(g)-t\) and \(v_2(\mathcal D-g-h+J)=\tau_2(\mathcal D)+t\).
Thus \(\mathcal D-g+F\) is high for agents~\(1\) and \(2\) and low for agent~\(3\) by
\(v_3(\mathcal D)<f_3,\ v_3(F)<v_3(g)\). The bundle \(R-F+J\) is low for agent~\(2\) by
the last display and \(v_2(R+h)<f_2\), and has value to agent~\(1\) more than
\(\mathcal D-g+F\) by \eqref{w:oneF}. Lemma~\ref{w:capexception} at \(\mathcal D-g+F\)
with agent~\(3\) on \(A\), comparing with \(R-F+J\), forces
\(v_3(R-F+J)>f_3\). We can therefore balance the exterior of
\(\mathcal D-g+F\) starting from \(A,R-F+J\) with \(A\) light.
By Lemma~\ref{w:balance},
\[
 2f_1+\delta+d-v_1(F)=v_1(L+R+g-F)<2\tau_1(\mathcal D-g+F),
\]
since \(\tau_1(\mathcal D-g+F)\ge \tau_1(\mathcal D)\).

We can now use the same deletion for every nonempty \(F\).
Choose \(z\in F\) cheapest for agent~\(1\). Since
\(v_1(F)<d<v_1(g)\) and every good of \(\mathcal D-g\) is worth at least \(v_1(g)\)
to her, \(\tau_1(\mathcal D-g+F)=\tau_1(\mathcal D)+v_1(F-z)\). Substituting in the
preceding inequality and using \(\tau_1(\mathcal D)=f_1+\delta\) yields
\[
 d-\delta<3v_1(F-z)+v_1(z).
\]
The choice of \(F\) gives \(v_3(Z+F-z)<v_3(g)\), including when
\(F=\{z\}\). Hence \eqref{w:oneboundseq} gives
\(3v_1(F-z)<2d+\delta-3v_1(Z)\).
Also \(v_1(z)\le v_1(F)<d-v_1(Z)\), since \(Z+F\) lies
in the extension selected above. Combining the two upper bounds,
\[
\begin{aligned}
 d-\delta
 &< 3d+\delta-4v_1(Z)\\
 &< d-3\delta-4G+2s < d-\delta .
\end{aligned}
\]
Here we used \(v_1(Z)>G+\delta+(d-s)/2\) and \(s<G\).
This contradiction excludes the first case.
\end{proof}

When \(s>G\), either agent~\(1\) or agent~\(2\) can hold \(\mathcal D-g-h+J\),
so we can balance its complement for agent~\(3\). We will split
the set \(E\) given by Lemma~\ref{w:onepacket} into two parts.
Trying each part with \(\mathcal D-h\) and the other with \(C+h\)
forces one part to be valuable to agent~\(2\). The final
comparison uses that part to enlarge \(\mathcal D-g\) so that either
agent~\(1\) or agent~\(2\) can hold it.

\begin{lemma}[The case \(s>G\)]\label{w:onesabove}
The supposition \eqref{w:oneJ} is impossible when \(s>G\).
\end{lemma}

\begin{proof}
Now \(\mathcal D-g-h+J\) is high for agents~\(1\) and \(2\), with \(v_2(\mathcal D-g-h+J)=\tau_2(\mathcal D)+t\),
and low for agent~\(3\). Its exterior split \(A,R+h\) reaches \(f_3\)
for agent~\(3\) on both sides with \(A\) light. Lemma~\ref{w:balance}
gives
\begin{equation}\label{w:oneslarge}
 2f_1+G+2\delta+d-s=v_1(A+R+h)<2v_1(\mathcal D-g-h+J),\qquad
 3s>3G+2\delta+d .
\end{equation}
Also, for \(Z\subseteq R\),
\begin{equation}\label{w:onesbudget}
 v_1(Z)<d+2G+2\delta-s\quad\Longrightarrow\quad v_3(Z)<v_3(h)-\epsilon .
\end{equation}
Indeed the hypothesis gives \(v_1(R-Z+h)>v_1(\mathcal D-g-h+J)\). Apply
Lemma~\ref{w:capexception} at \(\mathcal D-g-h+J\) with agent~\(3\) on \(A\), comparing with
\(R-Z+h\). This forces \(v_3(R-Z+h)>v_3(A)\), as claimed.

\medskip\noindent\emph{Splitting \(E\).}
We use the deletion bound for agent~\(1\) from
\eqref{w:onepacketdels} to choose the first part \(F\).

Take \(E\) minimal under \eqref{w:onepacketcondition},
and keep \(P=R-E+J\). Put \(\kappa=d-v_1(E)>0\), so
\(v_1(P)=\tau_1(\mathcal D)+s+\kappa\). By \eqref{w:onepacketdels} some
proper \(F\subsetneq E\) has \(v_1(\mathcal D-g+F)>v_1(P)\), since a deletion
of \(\mathcal D-g+E\) from \(\mathcal D-g\) leaves value to agent~\(1\) below \(f_1\).
Choose \(F\) minimal for this inequality, and put \(Q=E-F\).
Then
\[
 v_1(F)>s+\kappa,\qquad v_1(Q)<d-s,\qquad \tau_1(\mathcal D-g+F)\le v_1(P).
\]
For the last bound use minimality for deletions from \(F\),
and the same deletion comparison for goods of \(\mathcal D-g\).
By \eqref{w:onesbudget}, \(v_3(Q)<v_3(h)-\epsilon\).

For \(W=F,Q\) we have
\begin{equation}\label{w:onesW}
 v_2(W)>t+2\eta,\qquad v_1(A+W)<v_1(C+h+W)<v_1(P).
\end{equation}
In fact \(W\) and \(E-W\) are proper subsets of \(E\), so
\eqref{w:oneboundseq} applies to both. Subtract
\(v_2(E-W)<v_2(g)+v_2(h)-\eta\) from \(v_2(E)>v_2(g)+t+v_2(h)+\eta\) to get
the first bound. For the others, use
\[
 v_1(W)<(2d+\delta)/3<2s-G
\]
by \eqref{w:oneslarge}, and \(v_1(C+h)=f_1+\delta+G-s\).

\medskip\noindent\emph{First assignment of the two parts.}
The bundle \(A+Q\) is high for agents~\(2\) and \(3\), since
\(v_2(A)=f_2-t\) and \(v_2(Q)>t\).
Apply Lemma~\ref{w:capexception} there with agent~\(1\)
on \(P\), comparing with \(\mathcal D-g+F\). This is allowed by
\eqref{w:onesW}, \eqref{w:onepacketprices} and
\(\tau_1(\mathcal D-g+F)\le v_1(P)\). It gives
\[
 f_2-t+v_2(Q)>f_2-\Delta+v_2(F),\qquad v_2(\mathcal D-h+Q)>v_2(C+h+F).
\]
Moreover \(C+h+F\) is high for agent~\(3\) since
\(v_3(F)>v_3(g)-v_3(h)+\epsilon\) by \(v_3(E)>v_3(g),\ v_3(Q)<v_3(h)-\epsilon\).
The bundle \(\mathcal D-h+Q\) is low for agent~\(3\) by \(v_3(Q)<v_3(h)\) and \(v_3(\mathcal D)<f_3\).
In the allocation \((P,\mathcal D-h+Q,C+h+F)\), agent~\(2\)
therefore envies neither other bundle, and agent~\(3\) values
both other bundles below her floor. By \eqref{w:onesW},
agent~\(1\) prefers \(P\) to \(C+h+F\). Since there is no
completion, we must have \(\tau_1(\mathcal D-h+Q)>v_1(P)\).
Substituting \(v_1(\mathcal D-h)=f_1-G\) and \(v_1(P)=\tau_1(\mathcal D)+s+\kappa\)
in \(v_1(\mathcal D-h+Q)>v_1(P)\) gives
\[
 v_1(Q)>G+\delta+s+\kappa .
\]

\medskip\noindent\emph{Interchanging \(F\) and \(Q\).}
The lower bound just obtained for \(Q\) will now give an
upper bound for \(F\).

Consequently \(v_1(F)<d-s-G-\delta\), so \eqref{w:onesbudget}
gives \(v_3(F)<v_3(h)-\epsilon\), hence \(v_3(Q)>v_3(g)-v_3(h)+\epsilon\).
Now \(C+h+Q\) is high for agents~\(1\) and \(3\), using the last lower bound
for \(v_1(Q)\). At this bundle apply Lemma~\ref{w:capexception} with agent~\(2\)
on \(\mathcal D-h\), comparing with \(P\). Since \(\mathcal D-h\) is low for agents~\(1\) and \(3\),
\(v_2(P)<f_2\), and \(v_1(P)>v_1(C+h+Q)\), we must have
\(v_2(C+h+Q)>\tau_2(\mathcal D)\). Thus we may apply the lemma at \(C+h+Q\)
shared by agents~\(2\) and \(3\), with agent~\(1\) on \(P\), comparing with \(\mathcal D-h+F\).
Here \(\tau_1(\mathcal D-h+F)\le\tau_1(\mathcal D-g+F)\le v_1(P)\), by replacing
\(h\) by the cheaper \(g\). We get
\[
 f_2+v_2(h)-v_2(J)+v_2(Q)>f_2+\eta+v_2(F).
\]
Adding \(v_2(Q)-v_2(F)>v_2(J)-v_2(h)+\eta\) to \(v_2(E)>v_2(J)+v_2(h)+\eta\)
gives \(v_2(Q)>v_2(J)+\eta\).

Finally \(\mathcal D-g+Q\) is high for agents~\(1\) and \(2\) and low for agent~\(3\), since
\(v_3(\mathcal D)<f_3,\ v_3(Q)<v_3(h)<v_3(g)\). Set \(V=R-Q+J\).
Then \(v_2(V)<f_2\) and
\[
 \tau_1(\mathcal D)<v_1(V)=\tau_1(\mathcal D)+d+s-v_1(Q)<v_1(\mathcal D),\qquad v_1(V)>v_1(\mathcal D-g+Q).
\]
For the upper bound use \(v_1(Q)>G+\delta+s+\kappa\)
and \(d<v_1(g)\). For the last comparison use
\(2v_1(Q)<2(d-s)<d+s\) by \eqref{w:oneslarge}.
By Lemma~\ref{w:capexception} at \(\mathcal D-g+Q\) with agent~\(3\) on \(A\), comparing with
\(V\), we need \(v_3(V)>f_3\). To finish, fix \(V\) with
agents~\(1,3\) as prospective holders and agent~\(2\) as
the third agent. The two exterior bundles are \(\mathcal D\)
and \(C+Q\). The first is light, because
\(\tau_1(\mathcal D)<v_1(V)\) and
\(v_3(\mathcal D)<f_3\). Both bundles are above
\(f_2\) for agent~\(2\), and
\[
 v_2(C+Q)=f_2-v_2(J)+v_2(Q)>\tau_2(\mathcal D).
\]
As \(v_2(V)<f_2\), Lemma~\ref{w:shift} applies with first
exterior bundle \(\mathcal D\). It gives
\(v_1(\mathcal D)<\max\{f_1,\tau_1(V)\}\le v_1(V)\),
contradicting the upper bound just proved.
\end{proof}

This rules out the hypothetical set in \eqref{w:oneJ} for both
signs of \(s-G\). We can now drop that assumption and allow
either order of \(v_3(g),v_3(h)\) under \eqref{w:one}. The preceding
argument gives the first bound of \eqref{w:onegoal} for \(v_3(g)>v_3(h)\).
We combine it with Lemma~\ref{w:onev}, recover the second bound,
and strengthen the first one.

\begin{proposition}[Bounds on transfers from the common bundle]\label{w:oneprice}
Under \eqref{w:one}, for every \(J\subseteq L\) we have
\begin{equation}\label{w:onepriceeq}
 v_3(J)<v_3(L+g)-f_3\quad\Longrightarrow\quad v_1(J)<\alpha,\qquad v_2(J)<v_2(g).
\end{equation}
\end{proposition}

\begin{proof}
For \(v_3(g)<v_3(h)\), Lemma~\ref{w:onev} gives \eqref{w:onegoal}.
For \(v_3(g)>v_3(h)\), Lemmas~\ref{w:onesbelow} and~\ref{w:onesabove}
exclude \eqref{w:oneJ}, so any \(J\) as in the hypothesis
has \(v_1(J)<v_1(g)\) by maximal extension. If \(v_2(J)>v_2(g)\), then
\(\mathcal D-g-h+J\) is high for agent~\(2\) and low for agents~\(1\) and \(3\). The disjoint
bundles \(L-J+g,R+h\) are high for agents~\(1\) and \(3\) and low for agent~\(2\),
contradicting Lemma~\ref{w:capexception} in both directions with
agent~\(2\) on \(\mathcal D-g-h+J\). This proves \eqref{w:onegoal} in both
orders. Extend \(J\) maximally under the stated \(v_3\)-bound,
so \(L-J+g\) is minimal \(3\)-high. Then Lemma~\ref{w:prelim}
gives \(v_1(J)<\alpha\), which passes to the original set.
\end{proof}

\subsubsection{Removing goods from \(L+h\) so that only agent 1 meets her floor}\label{w:reverse}

The previous comparisons now give a concrete way to use \(h\).
We seek goods \(I\) to remove from \(L\) so that \(Z=L-I+h\)
is valuable to agent~\(1\) but below both other floors. Indeed
\[
 (v_1(Z)-f_1,v_2(Z)-f_2,v_3(Z)-f_3)
  =(v_1(h)-v_1(I),\,v_2(h)-v_2(I),\,v_3(L+h)-f_3-v_3(I)).
\]
Since \(\alpha=v_1(g)-\delta<v_1(h)\), the signs we want follow from
\(v_1(I)<\alpha\), \(v_2(I)>v_2(h)\) and \(v_3(I)>v_3(L+h)-f_3\).
We first choose a set maximal by inclusion subject only to the
bound on its value to agent~\(1\). To obtain the two lower bounds, we
will use Lemma~\ref{w:reversebound} from Section~\ref{w:capjoint}.
It requires \(\tau_2(R+h)<\tau_2(\mathcal D)\) and \eqref{w:caploweq}, which
follow here from \eqref{w:one} and Proposition~\ref{w:oneprice},
respectively. Finally we shrink the set while retaining all
three inequalities to control its proper subsets.

\begin{corollary}[Choosing the set \(I\)]\label{w:chooseI}
Under \eqref{w:one} there exists an inclusion-minimal
\(I\subseteq L\) satisfying
\begin{equation}\label{w:chosen}
 v_1(I)<\alpha,\qquad v_2(I)>v_2(h),\qquad v_3(I)>v_3(L+h)-f_3 .
\end{equation}
Every proper subset \(F\subsetneq I\) satisfies
\begin{equation}\label{w:chosenproper}
 v_2(F)<v_2(g)-\eta,\qquad
 v_2(F)<\beta\ \text{ if }v_3(g)>v_3(h)\text{ or }v_3(F)>v_3(L+h)-f_3 .
\end{equation}
\end{corollary}

\begin{proof}
Take \(J\subseteq L\) maximal under \(v_1(J)<\alpha\), possible
since \(d>0\) gives \(\alpha>0\).
Proposition~\ref{w:oneprice} verifies \eqref{w:caploweq}, so
Lemma~\ref{w:reversebound} gives \(v_3(J)>v_3(L+g)-f_3,\ v_2(J)>v_2(h)\).
If \(v_3(g)>v_3(h)\), then \(v_3(J)>v_3(L+h)-f_3\) follows. If \(v_3(g)<v_3(h)\), then
\(v_2(R+g)<f_2\), so \eqref{w:reverseprice} gives \(v_2(J)>v_2(g)\).
Since \(v_1(J)<\alpha<v_1(h)\), \eqref{w:onevY} implies
\(v_3(J)>v_3(L+h)-f_3\) in this case as well. Thus \(J\) satisfies
\eqref{w:chosen}, and we may shrink \(J\) to a minimal such \(I\).

Let \(F\subsetneq I\). Equality \(v_3(F)=v_3(L+h)-f_3\)
would give \(v_3(L-F+h)=v_3(R)\), impossible by genericity.
If \(v_3(F)>v_3(L+h)-f_3\), minimality gives \(v_2(F)<v_2(h)\),
since \(v_1(F)<\alpha\) and \(v_2(F)\ne v_2(h)\).
Now \(v_3(L-F+h)<f_3\), and Lemma~\ref{w:prelim}
gives \(v_2(F)<\beta\). If \(v_3(F)<v_3(L+h)-f_3\), use
\eqref{w:onevbeta} for \(v_3(g)>v_3(h)\), and \eqref{w:onevY}
for \(v_3(g)<v_3(h)\) since then \(v_2(R+g)<f_2\).
In all cases the first bound follows as well, since
\(\beta<v_2(h)<v_2(g)-\eta\).
\end{proof}

Since \(v_2(I)>v_2(h)>0\), this \(I\) is nonempty.
We will distinguish a singleton from a larger set, whose
proper subsets can be transferred separately. In both cases
we will split \(L+R\) into \(P,V\) and try to give a bundle
\(U\) to agent~\(3\). The next lemma explains how to verify
her EFX inequality toward \(P\). If it fails, we can start
with a subset of \(P\) and use enlargement. In the special
case at the end of the statement this would give a bundle
containing \(L\) but below agent~\(1\)'s floor.

\begin{lemma}[The third agent's EFX inequality after a split]\label{w:crossmove}
Let \(\{\ell,j\}=\{1,2\}\). Suppose
\(P,V\) split \(L+R\), with \(v_{\ell}(V)>\tau_\ell(\mathcal D)\).
Let \(U\) be disjoint from \(P\), high for agent~\(3\) and low
in \(\ell\). If \(\tau_3(P)>v_3(U)\), then \(v_j(P)>v_j(\mathcal D)\)
and the conclusions of Lemma~\ref{w:move} apply at \(P\)
for agents~\(j\) and \(3\) with \(\ell\) third. In particular, if
\(\ell=1\) and \(P\subseteq L+E\) for some \(E\subseteq R\)
with \(v_1(E)<v_1(R+g)-f_1+\delta\), then \(\tau_3(P)\le v_3(U)\).
\end{lemma}

\begin{proof}
Suppose \(\tau_3(P)>v_3(U)\) and choose \(A\subseteq P\)
minimal above \(v_3(U)\) for agent~\(3\).
By Lemma~\ref{w:crossedLT}, applied to \(P,V\) and to
\(A,L+R-A\) in the appropriate order, we have
\[
 v_3(\mathcal D)<f_3,\qquad v_j(P),v_j(A)>v_j(\mathcal D).
\]
Also \(v_{\ell}(A)\le v_{\ell}(P)<f_\ell\) by the total on \(L+R\).
The hypotheses \eqref{w:movehyp} now hold at \(A\) for agents~\(j\) and \(3\)
with \(\ell\) third, since
\[
\begin{aligned}
 v_j(M-A)&<v_j(L+R)<2f_j,& v_3(M-A)&<2f_3,\\
 v_{\ell}(M-A)&\ge v_{\ell}(\mathcal D+V)>2f_\ell .
\end{aligned}
\]
Here \(v_i(\mathcal D)>f_i\) for \(i=1,2\).
The bundle \(U\) is low in \(\ell\) and
\(v_3(U)>f_3,\ v_3(U)\ge\tau_3(A)\), so a trigger exists by
Lemma~\ref{w:terminalcase}.
Thus Lemma~\ref{w:move} applies at \(A\), hence also to every
enlargement of \(P\) whose complement still has \(\ell\)-value
more than \(2f_\ell\). This includes \(P\) itself since
\(v_{\ell}(M-P)=v_{\ell}(\mathcal D+V)>2f_\ell\).
In the stated particular case, enlarge to \(L+E\), using
\[
 v_1(M-L-E)=f_1+v_1(R+g)+\delta-v_1(E)>2f_1.
\]
This would give \(v_1(L+E)<f_1\), impossible.
\end{proof}

\subsubsection{Giving the one removed good to agent 2 or agent 3}\label{w:single}

Suppose \(I\) from Corollary~\ref{w:chooseI} consists of one
good. After giving \(Z=L-I+h\) to agent~\(1\), we have two
natural ways to distribute the remaining goods,
\[
 (Z,\mathcal D-h+I,R)\qquad\text{and}\qquad (Z,\mathcal D-h,R+I).
\]
Both proposals meet the floors and hence must violate EFX.
We use the first failure to find a subset \(U\) of
\(\mathcal D-h+I\) and the second to find a subset \(V\) of \(R+I\).
Here we relate their values. In Section~\ref{w:singleend}
we use the relation to obtain a contradiction. Throughout,
\eqref{w:one} implies
\begin{equation}\label{w:oneLambda}
 f_2-v_2(R)>v_2(h),\qquad f_2-v_2(R)>\eta .
\end{equation}
Indeed if \(v_2(R+g)>f_2\) then \(v_3(g)>v_3(h)\) and \(\eta<v_2(h)\) by
Lemma~\ref{w:onev}.
For this singleton \(I\), write
\begin{equation}\label{w:singleton}
 v_1(I)<\alpha,\qquad v_2(I)>v_2(h),\qquad v_3(I)>v_3(L+h)-f_3,\qquad
 C=L-I,\qquad Z=C+h .
\end{equation}
Thus \(v_1(Z)=f_1+v_1(h)-v_1(I)>\tau_1(\mathcal D)\), and \(Z\) is low for agents~\(2\) and \(3\).
Consider \((Z,\mathcal D-h+I,R)\). All floors are met, and
agent~\(2\) values both other bundles below her floor.
Agent~\(1\) satisfies EFX toward \(R\) and toward
\(\mathcal D-h+I\), since \(v_1(I)<v_1(g)\) makes \(I\) cheapest there and
\(\tau_1(\mathcal D-h+I)=v_1(\mathcal D-h)<f_1\).
Also \(v_3(Z)<f_3\). Thus only agent~\(3\)'s comparison with
\(\mathcal D-h+I\) can preclude a complete feasible allocation, so
\(\tau_3(\mathcal D-h+I)>f_3\). Since \(v_3(\mathcal D-h)<f_3\), the
deletion attaining this value must keep \(I\). Hence there exists
a nonempty \(D_0\subseteq\mathcal D-h\) with
\(v_3(\mathcal D-h-D_0+I)>f_3\). For every such \(D_0\),
\begin{equation}\label{w:singleC}
 v_3(I)>f_3-v_3(\mathcal D-h)+v_3(D_0)>v_3(h) .
\end{equation}

Now add \(I\) to \(R\) instead. Some deletion of \(R+I\)
must be worth more than \(Z\) to agent~\(1\) or more than
\(\mathcal D-h\) to agent~\(2\). We shrink this deletion until
neither agent would strongly envy its recipient. The next
lemma shows that the resulting bundle falls below agent~\(3\)'s
floor.

\begin{lemma}[Trimming \(R+I\)]\label{w:singleV}
There is a proper subset \(V\subsetneq R+I\) minimal under
\begin{equation}\label{w:singleVtest}
 v_1(V)>v_1(Z)\qquad\text{or}\qquad v_2(V)>\tau_2(\mathcal D) .
\end{equation}
Every such \(V\) is \(R-E+I\) for some nonempty \(E\subseteq R\)
with \(v_3(E)>v_3(I)\).
\end{lemma}

\begin{proof}
In \((Z,\mathcal D-h,R+I)\), agent~\(3\) prefers her own bundle,
and agents~\(1\) and \(2\) do not envy each other. All three
floors are met. Thus agent~\(1\) or agent~\(2\) must strongly
envy agent~\(3\), giving a proper subset of \(R+I\) satisfying
\eqref{w:singleVtest}.
Choose such a subset minimal by inclusion.
Since \(R\) is low for agents~\(1\) and \(2\), the chosen subset \(V\)
contains \(I\), so \(V=R-E+I\) for a nonempty \(E\subseteq R\).
Minimality gives \(\tau_1(V)\le v_1(Z),\ \tau_2(V)\le \tau_2(\mathcal D)\).
Suppose \(v_3(V)>f_3\). Then \((Z,\mathcal D-h,V)\) is feasible.
We treat the two possible envy edges in \eqref{w:singleVtest}
separately.

\smallskip\noindent\emph{Agent~\(1\) envies agent~\(3\).}
Here \(v_1(V)>v_1(Z)\). By
\eqref{w:envyprices}, \(v_2(V)<f_2\) and
\[
 v_1(Z)+v_1(\mathcal D-h+E)=v_1(M-V)<2v_1(Z) .
\]
Thus \(Z,\mathcal D-h+E,V\) is a complete feasible allocation unless
\(\tau_3(\mathcal D-h+E)>v_3(V)\). Take \(A\subseteq \mathcal D-h+E\) minimal
above \(v_3(V)\) for agent~\(3\). If \(v_2(A)>f_2\), then \(Z,A,V\)
is feasible with agent~\(1\) envying agent~\(3\) and agent~\(3\) envying agent~\(2\).
Hence \(v_2(A)<f_2\), so \(A\) omits a good of \(\mathcal D-h\).
Also \(v_1(E)<2v_1(I)-v_1(h)-(f_1-v_1(R))<v_1(I)<v_1(g)\) by \(v_1(V)>v_1(Z)\).
It follows that \(v_1(A)<f_1\), so \(A\) is private in \(\mathcal D+R\),
impossible.

\smallskip\noindent\emph{Agent~\(2\) envies agent~\(3\).}
Here \(v_2(V)>\tau_2(\mathcal D)\), so \(v_1(V)<f_1\) by \eqref{w:envyprices}.
Here \(v_2(E)<v_2(I)-(f_2-v_2(R))-\eta\). We must have \(v_1(E)<v_1(I)+\delta\).
Indeed otherwise \(C+E,\mathcal D,V\) is a complete feasible allocation since
\(v_1(C+E)\ge \tau_1(\mathcal D)\), \(v_2(C+E)<f_2,\ v_3(C+E)<f_3\), and
\(\tau_2(V)\le \tau_2(\mathcal D)\). The \(v_3\)-bound uses \(v_3(E)<v_3(I)\)
from \(v_3(V)>f_3\). Thus \(v_1(E)<v_1(g)\).

We claim \(\tau_1(\mathcal D-h+E)>v_1(Z)\). Otherwise, if
\(v_3(\mathcal D-h+E)>f_3\), both \(\mathcal D-h+E\) and \(V\)
are above the floors of agents~\(2,3\), and each is compatible
with \(Z\) for agent~\(1\). Lemma~\ref{w:capexception}
would bound each strictly below the other for agent~\(2\).
If \(v_3(\mathcal D-h+E)<f_3\), the allocation
\((Z,\mathcal D-h+E,V)\) would already be complete and feasible.
This proves the claim.

Choose \(P\subseteq\mathcal D-h+E\) minimal above \(v_1(Z)\)
for agent~\(1\). Omitting any good of \(\mathcal D-h\) would lose at
least \(v_1(g)>v_1(E)\), so \(P\) contains \(\mathcal D-h\).
Thus \(v_2(P)\ge \tau_2(\mathcal D)\)
and \(v_3(P)<f_3\) by the same argument using
Lemma~\ref{w:capexception} at \(P,V\).
Now \(Z,P,V\) is feasible with agent~\(1\) envying agent~\(2\), while
agent~\(2\) envies agent~\(3\) or witnesses toward \(V\ne L\) since
\(v_2(V)>\tau_2(\mathcal D)>v_2(Z)\), impossible.

This proves \(v_3(V)<f_3\), that is \(v_3(E)>v_3(I)\).
\end{proof}

Fix \(V=R-E+I\) as in Lemma~\ref{w:singleV} and put
\(P=C+E\). Thus \(P,V\) split \(L+R\). We will need the
following comparison with a private bundle, first for \(\mathcal D-h-D_0+I\)
and later after one replacement.

\begin{lemma}\label{w:singleoutside}
If \(U\) is private and disjoint from \(P\), then
\(\tau_3(P)\le v_3(U)\).
\end{lemma}

\begin{proof}
If \(v_1(V)>v_1(Z)>\tau_1(\mathcal D)\), then \(v_1(E)<2v_1(I)-v_1(h)-(f_1-v_1(R))<v_1(R+g)-f_1+\delta\).
Thus Lemma~\ref{w:crossmove} with \(\ell=1\) gives the claim.
Suppose \(v_2(V)>\tau_2(\mathcal D)\), so \(v_2(E)<v_2(I)-(f_2-v_2(R))-\eta<v_2(I)\).
If \(\tau_3(P)>v_3(U)\), then by Lemma~\ref{w:crossmove} with
\(\ell=2\), the conclusions of Lemma~\ref{w:move} apply at
\(P\) and \(v_1(P)>v_1(\mathcal D)\). Since \(v_2(M-P)=v_2(\mathcal D+V)>2f_2\),
we obtain disjoint \(2\)-low bundles
\(W,W'\subseteq \mathcal D+V\) with
\[
 v_1(W)>v_1(P)>v_1(\mathcal D),\qquad v_3(W')>v_3(P)>f_3 .
\]
In particular \(v_1(W')<v_1(V)<f_1\), the latter inequality by
\(v_1(P)>v_1(\mathcal D)\) and the total on \(L+R\).
If \(I\cap W'=\varnothing\), then \(W'\) is private in \(\mathcal D+R\).
Otherwise \(I\subseteq W'\) since \(I\) is a singleton. Replace \(I\)
in \(W'\) by \(E\). The value to agent~\(2\) decreases since
\(v_2(E)<v_2(I)\), and the value to agent~\(3\) increases by
\(v_3(E)-v_3(I)>0\).
Now \(W\) and the new bundle are disjoint subsets of \(\mathcal D+R\),
so the latter has value to agent~\(1\) less than \(v_1(R)<f_1\) since
\(v_1(W)>v_1(\mathcal D)\). This again yields a private bundle in \(\mathcal D+R\).
Both contradictions prove the lemma.
\end{proof}

Return to \(U=\mathcal D-h-D_0+I\) from \eqref{w:singleC}.
It is below agent~\(1\)'s floor since \(v_1(D_0)\ge v_1(g)>v_1(I)\).
As \(U\) contains \(I\subseteq L\), the exclusion of private
bundles in \(\mathcal D+R\) does not directly apply.
To use that exclusion, we replace \(I\) by \(E\) from
Lemma~\ref{w:singleV}. This raises the value to agent~\(3\). The other
two values then determine how to allocate \(P\) and the
remaining goods to agents~\(1\) and \(2\) if \(U\) were private.

\begin{lemma}[Excluding private subsets of \(\mathcal D-h+I\)]\label{w:singleNonprivate}
For every nonempty \(D_0\subseteq \mathcal D-h\), if \(U=\mathcal D-h-D_0+I\)
is high for agent~\(3\), then \(v_2(U)>f_2\).
\end{lemma}

\begin{proof}
Suppose \(v_2(U)<f_2\), or \(v_2(D_0)>v_2(I)+\eta\).
Then \(v_1(U)<f_1\) since \(v_1(I)<v_1(g)\), so \(U\) is private.
Define
\[
 F=\mathcal D-h-D_0+E,\qquad Q=R-E+D_0 .
\]
We have \(v_3(F)>v_3(U)>f_3\) by \(v_3(E)>v_3(I)\), so \(v_3(Q)<f_3\)
by \(F+Q=\mathcal D-h+R\).

If \(v_1(V)>v_1(Z)\), then \(v_1(E)<2v_1(I)-v_1(h)-(f_1-v_1(R))<v_1(I)\), so
\(v_1(F)<f_1,\ v_1(P)<f_1\), and \(v_1(Q)>v_1(V)>\tau_1(\mathcal D)\) by \(v_1(D_0)>v_1(I)\).
Since \(F\) is not private in \(\mathcal D+R\), it is high for agent~\(2\),
so \(v_2(E)>v_2(D_0)-\eta>v_2(I)\). Thus
\[
 v_2(P)>f_2,\qquad v_2(Q)<v_2(R)+\eta<f_2,\qquad v_2(Q+h)<\tau_2(\mathcal D) ,
\]
using \eqref{w:oneLambda}.

If \(v_2(V)>\tau_2(\mathcal D)\), then \(v_2(E)<v_2(I)-(f_2-v_2(R))-\eta\).
Thus \(v_2(F)<f_2,\ v_2(P)<f_2,\ v_2(Q)>\tau_2(\mathcal D)\).
By absence of private bundles in \(\mathcal D+R\), \(v_1(F)>f_1\), giving
\(v_1(E)>G+v_1(D_0)\), whence \(v_1(Q)<f_1\) and \(v_1(P)>\tau_1(\mathcal D)\)
by \(v_1(D_0)\ge v_1(g)>v_1(I)+\delta\).

Thus if \(v_1(V)>v_1(Z)\), give \(Q\) to agent~\(1\)
and \(P\) to agent~\(2\). If \(v_2(V)>\tau_2(\mathcal D)\), give \(P\)
to agent~\(1\) and \(Q\) to agent~\(2\). The two conditions
cannot both hold, as they force opposite inequalities for
\(v_2(E)\) relative to \(v_2(I)\). In either assignment agents~\(1\)
and \(2\) receive values above \(\tau_1(\mathcal D)\) and \(f_2\), respectively,
and each values the other's bundle below her own floor. We decide where
to place \(h\) according to agent~\(3\)'s value for \(P\).
If \(v_3(P)<f_3\), assign them accordingly and give agent~\(3\) the
remaining bundle \(U+h\). This is a complete feasible allocation, since
\[
 \tau_1(U+h)=v_1(\mathcal D-D_0)\le \tau_1(\mathcal D),\qquad \tau_2(U+h)=v_2(U)<f_2 .
\]
Here \(I\) is cheapest for agent~\(1\) and \(h\) for agent~\(2\)
on \(U+h\).

If \(v_3(P)>f_3\), use \(P,Q+h,U\), with \(U\) for agent~\(3\)
and agents~\(1\) and \(2\) in the same roles. By
Lemma~\ref{w:crossedLT}, \(v_3(\mathcal D)<f_3\). Thus \(v_3(Q+h)<f_3\)
since \(F+Q+h=\mathcal D+R\). Also \(\tau_3(P)\le v_3(U)\)
by Lemma~\ref{w:singleoutside}.
For \(v_1(V)>v_1(Z)\), the crossed bound gives \(v_2(P)>v_2(\mathcal D)\),
so agent~\(2\) on \(P\) covers \(Q+h\) in full by \(v_2(Q+h)<\tau_2(\mathcal D)\).
For \(v_2(V)>\tau_2(\mathcal D)\), the crossed bound gives \(v_1(P)>v_1(\mathcal D)\),
so agent~\(1\) on \(P\) covers \(Q+h\) in full since \(v_1(F)>f_1\)
implies \(v_1(Q+h)<v_1(\mathcal D)\).
The remaining comparisons follow from \(U\) being private and
the proved bounds on \(P,Q\). Thus this too is a complete feasible allocation,
a contradiction.
\end{proof}

\subsubsection{Why the two ways to assign a single good cannot both fail}\label{w:singleend}

Continue to assume that \(I\) is a singleton. We will prove
Proposition~\ref{w:singlenone} by showing that the two failed
placements of \(I\) are incompatible. They gave us
\(U\subseteq\mathcal D-h+I\) and \(V\subseteq R+I\).
We will compare disjoint bundles obtained by exchanging
\(I\) for \(E\) in \(U\). To make the comparison effective
we first shrink \(U\) as far as possible while keeping
\(v_3(U)>f_3\), so that Lemma~\ref{w:sharedtrigger} applies.

For the rest of Section~\ref{w:singleend}, take \(D_0\subseteq\mathcal D-h\) maximal
under \(v_3(\mathcal D-h-D_0+I)>f_3\), possible with \(D_0\ne\varnothing\)
by \eqref{w:singleC} and the allocation preceding it. Write
\begin{equation}\label{w:singleUparam}
 U=\mathcal D-h-D_0+I,\qquad P_0=Z+D_0,\qquad v_2(U)=f_2+\xi .
\end{equation}
Thus \(\xi>0\) by Lemma~\ref{w:singleNonprivate}, and
\(v_1(U)<f_1\). Removing \(I\) leaves a subset of \(\mathcal D-h\),
and removing a good of \(\mathcal D-h-D_0\) would enlarge \(D_0\).
Thus either removal takes the value to agent~\(3\) below \(f_3\).
This makes \(U\) minimal \(3\)-high. The next two lemmas hold
for \emph{every} such maximal \(D_0\), a fact we will use when
we vary the removal.

\begin{lemma}[A trigger for every maximal removal]\label{w:singleactive}
The bundle \(U\) satisfies \eqref{w:movehyp} for agents~\(2\) and \(3\)
with agent~\(1\) third and has a trigger. In fact \(v_3(P_0)<f_3\),
and there is \(V_0\subseteq P_0\) with
\begin{equation}\label{w:singleVzero}
 v_1(V_0)<f_1,\quad v_2(V_0)>v_2(U),\quad
 v_2(P_0-V_0)<v_2(h)+\eta-2\xi .
\end{equation}
Consequently \(2\xi<v_2(h)+\eta\), and for every \(W\supseteq U\),
\begin{equation}\label{w:singleinterval}
 v_1(W)<v_1(R+g)+\delta\quad\Longrightarrow\quad v_1(W)<f_1 .
\end{equation}
\end{lemma}

\begin{proof}
Apply Lemma~\ref{w:sharedtrigger} to the present \(I,Z,U\).
Indeed \(Z=L-I+h\) is high only for agent~\(1\), and
\(U\subseteq\mathcal D-h+I\) is minimal \(3\)-high, high for agent~\(2\)
and low for agent~\(1\). The exterior bundle in that lemma is exactly
\[
 (\mathcal D+L)-U=(L-I+h)+D_0=P_0 .
\]
Its conclusion therefore supplies \eqref{w:movehyp},
\(v_3(P_0)<f_3\), a trigger \(V_0\) as in
\eqref{w:singleVzero}, and the enlargement implication
\eqref{w:singleinterval}. Finally
\(0\le v_2(P_0-V_0)<v_2(h)+\eta-2\xi\), which gives the claimed
upper bound on \(2\xi\).
\end{proof}

We now relate the trigger \(V_0\subseteq Z+D_0\) to the
earlier bundle \(V=R-E+I\). There are several comparisons
in the proof. We first determine which of agents~\(1\) and
\(2\) values \(V\) above her original receipt. This improves
the upper bound on the goods omitted from \(V_0\) enough to locate them inside
\(C\). Finally we use those omitted goods to identify two
specific goods of \(\mathcal D\) for the concluding exchanges.

\begin{lemma}[Consequences for the two omitted goods]\label{w:singletrigger}
For \(V=R-E+I\) and \(P=C+E\) as fixed after
Lemma~\ref{w:singleV}, we have
\begin{equation}\label{w:singletriggerprice}
 v_2(V)=f_2+\sigma>\tau_2(\mathcal D),\qquad v_1(P)>\tau_1(\mathcal D),\qquad v_2(P)<f_2,\qquad v_3(\mathcal D)<f_3 .
\end{equation}
Moreover \(g\in D_0\) and \(2\xi>\sigma+\eta\).
There is a subset \(J\subseteq C\) with
\begin{equation}\label{w:singleJ}
\begin{aligned}
 V_0&=C-J+h+D_0,\qquad
 v_2(J)<v_2(h)+\eta-2\xi<\beta,\\
 v_1(J)&>v_1(h)+v_1(D_0)-v_1(I)>v_1(h),\qquad
 v_3(J)>f_3-v_3(\mathcal D-g)+\min_{k\in \mathcal D-g}v_3(k)>v_3(g) .
\end{aligned}
\end{equation}
In particular, the good \(k\) in \(\mathcal D-g\) that agent~\(3\) values least
belongs to \(\mathcal D-g-h\) and satisfies \(v_3(k)<v_3(h)\).
\end{lemma}

\begin{proof}
\emph{Exclude the first inequality in \eqref{w:singleVtest}.}
Write \(F=\mathcal D-h-D_0+E,\ Q=R-E+D_0\). Again \(v_3(F)>v_3(U)>f_3\).
First suppose \(v_1(V)>v_1(Z)\). Then \(v_1(E)<2v_1(I)-v_1(h)-(f_1-v_1(R))<v_1(I)\),
so \(v_1(F)<f_1\) and \(v_2(F)>f_2\) by the absence of private bundles
in \(\mathcal D+R\). Thus \(v_2(E)>v_2(I)-\xi\), giving
\(v_2(V)<v_2(R)+\xi<f_2\) by \(2\xi<v_2(h)+\eta\)
and \eqref{w:oneLambda}.

Use Lemma~\ref{w:capexception} at \(F\) shared by agents~\(2\) and \(3\) with agent~\(1\)
on \(V\), comparing with \(V_0\). These three bundles are disjoint,
\(V\) is low for agents~\(2\) and \(3\), and \(V_0\) is low for agent~\(1\).
It follows that
\[
 v_2(F)>v_2(V_0)>v_2(U),\qquad v_2(E)>v_2(I) .
\]
Now apply the lemma at \(U\) with agent~\(1\) on \(R-E+h\).
This bundle is high for agent~\(1\) since \(v_1(h)>v_1(I)\), and low for agents~\(2\) and \(3\)
by \(f_2-v_2(R)>v_2(h),\ v_3(E)>v_3(I)>v_3(h)\).
If \(h\notin V_0\), the same bound applied to \(V_0\)
contradicts \(v_2(V_0)>v_2(U)\). If \(h\in V_0\), apply the
bound to \(V_0-h+E\), which is disjoint from both \(U\) and
\(R-E+h\). Its value to agent~\(1\)
is still below \(f_1\) by \(v_1(E)<v_1(h)\), and its value to agent~\(2\) is
even higher since \(v_2(E)>v_2(I)>v_2(h)\). Thus \(v_1(V)>v_1(Z)\)
is impossible.

\smallskip\noindent
\emph{Use the second inequality to bound \(\xi\) from below.}
We must have \(v_2(V)=f_2+\sigma>\tau_2(\mathcal D)\), so
\(v_2(E)=v_2(I)-(f_2-v_2(R))-\sigma\) and \(v_2(P)<f_2\).
Then \(v_2(F)=v_2(R)+\xi-\sigma<f_2\), hence \(v_1(F)>f_1\)
as \(v_3(F)>f_3\). Thus \(v_1(E)>G+v_1(D_0)\), giving \(v_1(P)>\tau_1(\mathcal D)\)
by \(v_1(D_0)\ge v_1(g)>v_1(I)+\delta\), and \(v_1(Q)<f_1\).
The split \(P,V\) of \(L+R\) above \(\tau_1(\mathcal D),\tau_2(\mathcal D)\) forces \(v_3(\mathcal D)<f_3\)
by Lemma~\ref{w:crossedLT}. At \(U\) shared by agents~\(2\) and \(3\)
use Lemma~\ref{w:capexception} with agent~\(1\) on \(Z\), comparing with \(Q\).
We obtain
\[
 f_2+\sigma+\eta-\xi=v_2(Q)<v_2(U),\qquad 2\xi>\sigma+\eta>2\eta .
\]
Here \(v_2(D_0)=v_2(I)+\eta-\xi\).

\smallskip\noindent
\emph{Identify \(J\), the part omitted from \(P_0\).}
Every good of \(h+D_0\) is worth at least \(v_2(h)\) to agent~\(2\).

Since \(v_2(P_0-V_0)<v_2(h)+\eta-2\xi<v_2(h)\) by
\eqref{w:singleVzero}, \(V_0\) contains \(h\) and all of \(D_0\).
Thus \(J=P_0-V_0\) lies in \(C\), and \(v_1(V_0)<f_1\) gives
the \(v_1\)-bound in \eqref{w:singleJ}. We have
\(v_2(J)<v_2(h)\) and \(2v_2(J)<v_2(g)+f_2-v_2(R)\), since \(v_2(g),f_2-v_2(R)>v_2(h)\).
Proposition~\ref{w:oneprice} supplies \eqref{w:caploweq},
so Lemma~\ref{w:Cthreshold} gives the \(v_3\)-bound in
\eqref{w:singleJ}.

\smallskip\noindent
\emph{Locate \(g\) and the least valuable good of \(\mathcal D-g\)
for agent~\(3\).}

If \(g\notin D_0\), consider \(U-g+J\).
Its value to agent~\(1\) exceeds \(f_1\) since
\[
 v_1(U-g+J)=f_1-G-v_1(D_0)+v_1(I)-v_1(g)+v_1(J)>f_1+\delta ,
\]
and \(v_3(U-g+J)>f_3\) by \(v_3(J)>v_3(g)\). Its value to agent~\(2\) is below
\(f_2\), since \(v_2(J)<v_2(h)+\eta-2\xi\) and \(v_2(g)>v_2(h)+\eta\).
The disjoint bundle \(R+h\) is high for agents~\(1\) and \(3\) and low for agent~\(2\).
Agent~\(2\) on \(V_0-h+g\) covers both in full, and this bundle
is low for agents~\(1\) and \(3\), since \(v_1(g)<v_1(h)\) and
\[
 v_3(V_0-h+g)=v_3(P_0)-v_3(J)-v_3(h)+v_3(g)<f_3 .
\]
This contradicts Lemma~\ref{w:capexception} in both directions, so
\(g\in D_0\).

Finally \(\mathcal D-g-h+J\) is high for agent~\(1\) and low for agent~\(2\) by
\eqref{w:singleJ}. If it is high for agent~\(3\), compare \(\mathcal D-g-h+J,R+h\)
for agents~\(1\) and \(3\) by Lemma~\ref{w:capexception} in both directions with agent~\(2\)
on \(L-J+g\), which is high for agent~\(2\) and low for agents~\(1\) and \(3\).
Thus \(v_3(\mathcal D-g-h+J)<f_3\), giving \(v_3(J)<f_3-v_3(\mathcal D-g-h)\).
Combined with \eqref{w:singleJ}, this implies
\(\min_{k\in \mathcal D-g} v_3(k)<v_3(h)\), attained in \(\mathcal D-g-h\).
\end{proof}

We use \(g\in D_0\) and the good \(k\) in two different
ways, depending on the sign of \(v_2(R+g)-f_2\).
If \(R+g\) is above the second floor, we show that only
\(g\) can be removed from \(\mathcal D-h\), although \(k\) can
also be removed. In the longer case, \(R+g\) is below that
floor. We derive bounds on \(v_1(k)\) and \(v_2(k)\) and
use them to construct a complete feasible allocation.
Genericity rules out equality, since \(R+g\ne L\).

\begin{proposition}[Exclusion of a singleton]\label{w:singlenone}
Under \eqref{w:one}, no singleton \(I\subseteq L\) satisfies
\eqref{w:chosen}.
\end{proposition}

\begin{proof}
Keep the notation from Lemma~\ref{w:singletrigger}, and let
\(k\) be the good in \(\mathcal D-g\) that agent~\(3\) values least. Thus \(k\in \mathcal D-g-h\)
and \(v_3(k)<v_3(h)\).

\medskip
\noindent\emph{The case \(v_2(R+g)>f_2\).}
Here \(v_3(g)>v_3(h)\). For every maximal \(D_0\) as above, \(g\in D_0\).
If \(D_1=D_0-g\) is nonempty, then
\[
 v_1(P_0-g)=v_1(Z+D_1)>f_1+v_1(g)>v_1(R+g),\qquad
 v_2(P_0-g)=f_2+v_2(h)+\eta-\xi-v_2(g)<f_2 .
\]
Also \(v_3(P_0-g)<f_3\).
The bundles \(U,R+g\) are disjoint and high for agents~\(2\) and \(3\),
since \(v_2(R+g)>f_2\). Thus Lemma~\ref{w:capexception} in both directions
with agent~\(1\) on \(P_0-g\) gives a contradiction.
Consequently every maximal \(D_0\) equals \(\{g\}\).
But \(v_3(\mathcal D-g-h+I)>f_3\), and replacing the removal of \(g\)
by that of \(k\) increases the value to agent~\(3\) by
\(v_3(g)-v_3(k)>0\). Starting with \(\{k\}\) and extending the
removal by inclusion gives a maximal \(D_0\) containing \(k\),
a contradiction.

\medskip
\noindent\emph{A bound for the case \(v_2(R+g)<f_2\).}
Put \(z=v_1(g)+G-v_1(I)>0\), so \(v_1(Z)=\tau_1(\mathcal D)+z\). We claim \(z<d\).
Otherwise \(v_1(Z)\ge v_1(R+g)\).
Choose a minimal \(2\)-high subset \(W\subseteq \mathcal D-g-h+I\),
possible by \(v_2(I)>f_2-v_2(R)+\eta>v_2(g)\) and \(v_2(\mathcal D-g-h)=\tau_2(\mathcal D)-v_2(g)\).
Every deletion of \(W\) has value to agent~\(3\) below \(f_3\).
Indeed any \(3\)-high deletion would have to contain \(I\)
by \(v_3(\mathcal D-g-h)<f_3\), hence have form \(\mathcal D-h-D'_0+I\) with
\(g\in D'_0\). This contradicts Lemma~\ref{w:singleNonprivate}
since the deletion is not high for agent~\(2\).
Therefore \((Z,W,R+g)\) is feasible. Indeed
\(v_1(W)\le v_1(\mathcal D-g-h+I)<f_1\) and \(v_2(R+g)<f_2\), and
agent~\(3\) satisfies EFX toward \(W\) by the deletion bound.
Moreover agent~\(1\) witnesses toward \(R+g\), since
\(v_1(Z)\ge v_1(R+g)>f_1>v_1(W)\).
This contradicts \eqref{w:floors} because \(R+g\ne L\).
We have proved \(z<d\).

For any \(F\subseteq R\) with \(v_3(F)<v_3(h)\), we have
\(v_1(F)<v_1(R+h)-f_1\) by \eqref{w:oneT}. In fact
\begin{equation}\label{w:singleF}
 v_3(F)<v_3(h)\quad\Longrightarrow\quad v_1(F)<z .
\end{equation}
Indeed \(U\subseteq \mathcal D-g-h+I+F\) since \(g\in D_0\), and
\[
 v_1(\mathcal D-g-h+I+F)=f_1-z+v_1(F)<v_1(R+h)-z=v_1(R+I)+\delta<v_1(R+g)+\delta .
\]
Thus \eqref{w:singleinterval} gives \(v_1(\mathcal D-g-h+I+F)<f_1\), as claimed.

\medskip
\noindent\emph{The values of \(k\) to agents~\(1\) and \(2\).}
We must have \(v_1(k)>v_1(J)\). If \(v_1(k)<v_1(J)\), then
\(\mathcal D-g-k+J\) is high for agents~\(1\) and \(3\) by \eqref{w:singleJ}, and low
for agent~\(2\) by \(v_2(J)<v_2(h)<v_2(k)\). Hence \(\mathcal D-g-k+J,R+g\) contradict
Lemma~\ref{w:capexception} in both directions with agent~\(2\) on \(L-J+k\).
Indeed this last bundle is high for agent~\(2\), low for agent~\(1\), and low
for agent~\(3\) by \(v_3(J)>v_3(k)\), while \(v_2(R+g)<f_2\).
Consequently
\[
 v_1(k)>v_1(J)>v_1(h)+v_1(D_0)-v_1(I)>v_1(D_0),\qquad k\notin D_0 .
\]
Moreover \(v_1(D_0)\ge v_1(g)\), so \(v_1(k)>v_1(h)+v_1(g)-v_1(I)=v_1(g)+\delta+z>f_1-v_1(R)+2z\)
by \(z<d=v_1(R+g)-f_1-\delta\).

Put \(U'=U-k+J\). It is high for agent~\(3\) and low for agents~\(1\) and \(2\).
For agent~\(2\), use \(v_2(k)>v_2(h)\) and \eqref{w:singleJ} to get
\[
 v_2(U')=f_2+\xi-v_2(k)+v_2(J)<f_2+\eta-\xi<f_2 .
\]
Take \(F\subseteq R\) maximal under \(v_3(F)<v_3(k)\).
Thus \(R-F+k\) is minimal \(3\)-high, and \(v_1(F)<z\)
by \eqref{w:singleF}. Consider the complete allocation
\[
 R-F+k,\qquad V_0+F,\qquad U' .
\]
The first bundle has value to agent~\(1\) above \(f_1+z\), since \(v_1(k)>f_1-v_1(R)+2z\),
and the second below \(f_1+z\). Agent~\(3\) satisfies
EFX toward the first bundle by its minimality, and toward
the second since \(v_3(V_0+F)=v_3(P_0)-v_3(J)+v_3(F)<f_3\).
As \(U'\) is private and \(v_2(V_0)>v_2(U)>f_2\), the
only possible failure is \(\tau_2(R-F+k)>v_2(V_0+F)\).
In particular
\[
\begin{aligned}
 v_2(R)+v_2(k)&\ge v_2(R-F+k)>v_2(V_0+F)>f_2+\xi,\\
 v_2(k)&>f_2-v_2(R)+\xi>v_2(g)+\xi .
\end{aligned}
\]

\medskip
\noindent\emph{The last exchange.}
Write \(D_1=D_0-g\) and set
\[
 Z_0=U-k+h,\qquad W=Z_0-I+E,\qquad Q=R-E+D_1+k .
\]
Then \(Z_0\) is private since \(v_1(k)>v_1(h)\), \(v_2(k)>v_2(g)+\xi\)
and \(v_3(k)<v_3(h)\). The bundle \(W\) has even lower value to agent~\(2\)
and higher value to agent~\(3\) by \(v_2(E)<v_2(I)\) and \(v_3(E)>v_3(I)\).
Since \(W\subseteq \mathcal D+R\), it must be high for agent~\(1\).
We have \(W+Q=\mathcal D-g+R\), so
\[
 v_1(Q)<\tau_1(\mathcal D),\qquad v_3(Q)<f_3,\qquad
 v_2(Q)=f_2+\sigma+v_2(k)-v_2(g)-\xi+\eta>f_2 .
\]
The last identity uses \(v_2(D_1)=v_2(I)+\eta-\xi-v_2(g)\).

The intended receipts are now \(P,Q,Z_0\) for agents
\(1,2,3\), respectively. They cover all of \(M\) except \(g\).
If \(v_3(P)<f_3\), give \(g\) to agent~\(3\).
Both \(P,Q\) are below her floor. Agents~\(1\) and \(2\) do
not envy each other since \(v_1(Q)<\tau_1(\mathcal D)\) and \(v_2(Q)>f_2\),
whereas \(v_1(P)>\tau_1(\mathcal D),\ v_2(P)<f_2\) by
\eqref{w:singletriggerprice}. Both agents also satisfy
EFX toward agent~\(3\), since
\[
 \tau_1(Z_0+g)=v_1(\mathcal D-D_1-k)\le \tau_1(\mathcal D),\qquad
 \tau_2(Z_0+g)=v_2(U-k+g)=f_2+\xi-v_2(k)+v_2(g)<f_2 .
\]
Here \(I\) is cheapest for agent~\(1\), and \(h\) cheapest for agent~\(2\),
on \(Z_0+g\). Thus all EFX inequalities hold, a contradiction.

If \(v_3(P)>f_3\), Lemma~\ref{w:crossedLT} at the split \(P,V\)
gives \(v_1(P)>v_1(\mathcal D)\). Since \(W+(Q+g)=\mathcal D+R\), \(v_1(W)>f_1\)
and \(v_3(W)>f_3\), we have \(v_1(Q+g)<v_1(\mathcal D)\) and \(v_3(Q+g)<f_3\)
using \(v_3(\mathcal D)<f_3\). Also \(\tau_3(P)\le v_3(Z_0)\) by
Lemma~\ref{w:singleoutside}, since \(Z_0\) is private
and disjoint from \(P\). Agent~\(2\) prefers \(Q+g\) to
both other bundles, and agent~\(1\) prefers \(P\) to
\(Q+g\) and to the private bundle \(Z_0\).
Thus \((P,Q+g,Z_0)\) is a complete feasible allocation.
This final contradiction excludes the singleton.
\end{proof}

\subsubsection{Splitting the removed goods between agents 2 and 3}\label{w:multiple}

We now put aside the singleton argument and return to
\eqref{w:one} and Corollary~\ref{w:chooseI}. The minimal set
\(I\) from the corollary is nonempty, and
Proposition~\ref{w:singlenone} gives \(|I|\ge 2\). This lets
us split \(I\) by giving a good \(f\) of \(I\) to agent~\(2\)
and the rest to agent~\(3\). Choosing \(f\) cheapest for
agent~\(3\) will ensure that she satisfies EFX. We will see
that the only possible obstruction to this allocation is
agent~\(1\)'s strong envy of \(R+I-f\). A deletion witnessing
this envy will supply the goods used in Section~\ref{w:multipleend}.

Write
\[
 v_1(I)<\alpha,\qquad v_2(I)>v_2(h),\qquad Z=L-I+h .
\]
We have \(v_1(Z)=f_1+v_1(h)-v_1(I)>f_1+2\delta+G\), \(v_2(Z)<f_2,\ v_3(Z)<f_3\).
By \eqref{w:chosenproper}, for every proper \(F\subsetneq I\),
\begin{equation}\label{w:multipleB}
 v_2(F)<f_2-v_2(R),\qquad
 v_3(F)>v_3(L+h)-f_3\quad\Longrightarrow\quad v_2(F)<\beta .
\end{equation}
Indeed when \(v_2(R+g)<f_2\) the first bound follows from
\(v_2(F)<v_2(g)-\eta\), and when \(v_2(R+g)>f_2\) we have \(v_3(g)>v_3(h)\)
and \(v_2(F)<\beta<v_2(h)<f_2-v_2(R)\).

We first need to translate a lower bound for agent~\(1\)
into two lower bounds for agent~\(3\). The threshold \(G\)
is exactly what \(\mathcal D-h\) lacks to meet the first floor.
The threshold \(v_3(L+h)-f_3\) in the conclusion will bring the
sharper second bound of \eqref{w:multipleB} into play.

\begin{lemma}[Proper subsets of \(I\)]\label{w:multipleproper}
For every proper \(F\subsetneq I\),
\begin{equation}\label{w:multiplelarge}
 v_1(F)>G\quad\Longrightarrow\quad
 \bigl(\tau_3(\mathcal D-h+F)>f_3\ \text{and}\ v_3(F)>v_3(L+h)-f_3\bigr).
\end{equation}
\end{lemma}

\begin{proof}
For the first bound it suffices to take \(F\) minimal
above \(G\) for agent~\(1\), since \(\tau_3\) is monotone.
Deleting a good of \(F\) now brings agent~\(1\)'s value for
\(\mathcal D-h+F\) below \(f_1\) by minimality and genericity.
Deleting a good of \(\mathcal D-h\) also does so, since each such
good is worth at least \(v_1(g)\) to agent~\(1\)
and \(v_1(F)<v_1(g)\). Thus \(\tau_1(\mathcal D-h+F)<f_1\).
If \(\tau_3(\mathcal D-h+F)\le f_3\), then \((Z,\mathcal D-h+F,R)\)
is feasible. Agent~\(1\) must envy agent~\(2\), since otherwise she
witnesses toward \(\mathcal D-h+F\ne L\). By \eqref{w:envyprices},
\[
 v_3(\mathcal D-h+F)<f_3,\qquad f_1+v_1(R+h)-v_1(F)=v_1(L+R+h-F)<2f_1 .
\]
Thus \(v_1(F)>v_1(R+h)-f_1\), giving \(v_1(R+I-F)<f_1\) since \(v_1(I)<v_1(h)\).
Also \(v_2(R+I-F)<f_2\) by \eqref{w:multipleB}, as
\(F\ne\varnothing\). Consequently \(Z,\mathcal D-h+F,R+I-F\)
is a complete feasible allocation. This contradiction proves the first
bound, which passes to larger sets.

Now suppose \(v_1(F)>G,\ v_3(F)<v_3(L+h)-f_3\).
Choose \(F_0\subseteq F\) minimal with \(v_3(\mathcal D-h+F_0)>f_3\).
Then \(\tau_3(\mathcal D-h+F_0)<f_3\), since deleting a good from \(\mathcal D-h\)
removes more than \(v_3(\mathcal D)-f_3\) for agent~\(3\), and \(v_3(F_0)<v_3(h)\).
The first implication just proved gives \(v_1(F_0)<G\).
Thus \(Z,\mathcal D-h+F_0,R\) is feasible with agent~\(3\) envying agent~\(2\).
By \eqref{w:envyprices}, \(v_3(L+R+h-F_0)<2f_3\), giving
\(v_3(F_0)>v_3(L+h)-f_3\), a contradiction.
\end{proof}

Choose \(f\in I\) cheapest for agent~\(3\). In the complete
allocation \((Z,\mathcal D-h+f,R+I-f)\) all floors are met.
We have \(v_2(R+I-f)<f_2\) by
\eqref{w:multipleB}, and \(\tau_1(\mathcal D-h+f)=v_1(\mathcal D-h)<f_1\).
Also \(v_3(\mathcal D-h+f)<v_3(R+I-f)\), since \(v_3(\mathcal D-h)<f_3\) and
\(I-f\) contains a good worth at least \(v_3(f)\) for agent~\(3\).
As \(Z\) is below both other floors, the only possible
obstruction is \(\tau_1(R+I-f)>v_1(Z)\).
Choose \(W\subseteq R+I-f\) minimal above \(v_1(Z)\) for agent~\(1\). Necessarily \(W\) uses goods from \(I-f\), because
\(v_1(R)<f_1<v_1(Z)\).
Write
\begin{equation}\label{w:multipleW}
 W=R-E+J,\qquad \varnothing\ne J\subseteq I-f,\quad E\subseteq R .
\end{equation}
Then \(v_2(W)<f_2\), and \(v_1(J)>v_1(h)-v_1(I)+f_1-v_1(R)>G\). Also
\begin{equation}\label{w:multipleE}
 v_1(E)<v_1(J)-(f_1-v_1(R))-v_1(h)+v_1(I)< v_1(R+g)-f_1-3\delta-G .
\end{equation}
By Lemma~\ref{w:multipleproper}, \(v_3(I-f)\ge v_3(J)>v_3(L+h)-f_3\).
Thus \(v_2(I-f)<\beta\) by \eqref{w:multipleB}. Put \(U_0=Z+f\).
Since \(U_0=L-(I-f)+h\), the last two bounds give
\(v_2(U_0)>f_2+v_2(h)-\beta=\tau_2(\mathcal D)\) and
\(v_3(U_0)=v_3(L)-v_3(I-f)+v_3(h)<f_3\). In summary,
\begin{equation}\label{w:multipleU}
 v_1(U_0)>v_1(Z),\qquad v_2(U_0)>\tau_2(\mathcal D),\qquad v_3(U_0)<f_3 .
\end{equation}

The replacement of \(E\) by \(J\) in \(R\) made the result
\(W\) attractive to agent~\(1\). We need to know that this same
replacement hurts agent~\(3\). Otherwise \(W\) is above both
of their floors. We show that the remaining goods then split
into \(U_0\) and a complement more valuable to agent~\(2\).
This is precisely the situation for the comparison with a
compatible subset from Section~\ref{a:subsets}.

\begin{lemma}[Agent \(3\)'s value for \(W\)]\label{w:multipletrigger}
The bundle \(W\) is low for agent~\(3\), so \(v_3(E)>v_3(J)\).
\end{lemma}

\begin{proof}
Suppose \(v_3(W)>f_3\). We first prove
\begin{equation}\label{w:multiplecomparison}
 v_2(\mathcal D-h+I-f-J+E)>v_2(U_0).
\end{equation}
In terms of \(I,f,J,E\), this is equivalent to
\[
 2v_2(I-f)-v_2(J)+v_2(E)>\beta .
\]
If \(\tau_3(\mathcal D-h+f)\le v_3(W)\), then \(Z,\mathcal D-h+f,W\) is feasible
with agent~\(1\) envying agent~\(3\). By \eqref{w:envyprices},
\(v_2(M-W)>2v_2(\mathcal D-h+f)\), which gives
\(v_2(J)-v_2(E)+2v_2(f)<\beta\). It follows that
\(2v_2(I-f)-v_2(J)+v_2(E)>2v_2(I)-\beta>\beta\).

If instead \(\tau_3(\mathcal D-h+f)>v_3(W)\), some \(k'\in \mathcal D-h\) satisfies
\(v_3(\mathcal D-h-k'+f)>v_3(W)\), since \(v_3(\mathcal D-h)<f_3\). Thus
\[
 v_3(E)>v_3(h)+v_3(k')-(v_3(\mathcal D)-f_3)+v_3(J)-v_3(f)\ge v_3(h)+v_3(k')-(v_3(\mathcal D)-f_3) ,
\]
using the choice of \(f\) and \(J\ne\varnothing\).
Then \(\mathcal D-h-k'+E\) is high for agent~\(3\), and low for agent~\(1\) by
\eqref{w:multipleE} and \(v_1(k')\ge v_1(g)\). Since it lies in
\(\mathcal D+R\), it must be high for agent~\(2\). Thus
\(v_2(E)>v_2(k')-\eta>\beta\), giving \eqref{w:multiplecomparison}
also in this case since \(J\subseteq I-f\).

We now have precisely the data for the compatible-subset
comparison of Lemma~\ref{key:comparison}. Use \(W\) as the
fixed bundle, with agents~\(1\) and \(3\) as the two possible
holders and agent~\(2\) as the third agent. Both holders value
\(W\) strictly above their floors, so the fixed bundle is
nonexceptional and restrictions \textup{(a)} and \textup{(b)}
of Section~\ref{a:fixed} hold. Put
\[
 P=U_0,\qquad Q=M-W-U_0=\mathcal D-h+(I-f-J)+E .
\]
Since \(v_2(W)<f_2\), the threshold for agent~\(2\) is
\(\max\{f_2,\tau_2(W)\}=f_2\). Equations
\eqref{w:multipleU} and~\eqref{w:multiplecomparison} give
\[
 v_2(Q)>v_2(P)>\tau_2(\mathcal D)>f_2,\qquad v_2(Q)>\tau_2(P).
\]
The subset \(\mathcal D-h\) of \(Q\) is compatible with \(W\).
Indeed \(v_2(\mathcal D-h)=\tau_2(\mathcal D)>f_2>v_2(W)\), and \(\mathcal D-h\) lies
below both holders' floors. Thus Lemma~\ref{key:comparison}
forces
\[
 v_1(U_0)<\max\{f_1,\tau_1(W)\}\le v_1(Z)<v_1(U_0).
\]
The middle inequality holds because \(W\) was chosen minimal
above \(v_1(Z)\) for agent~\(1\). This contradiction proves
\(v_3(W)<f_3\), since \(W\ne R\).
\end{proof}

\subsubsection{Replacing a good of \texorpdfstring{\(\mathcal D-h\)}{D-h} to give agent 3 a new bundle}\label{w:multipleend}

Keep \(W=R-E+J\) from \eqref{w:multipleW}. We will use \(J\)
to change agent~\(3\)'s bundle. Specifically, we replace a
good \(k\) of \(\mathcal D-h\) by goods \(F\subseteq J\), giving
\(\mathcal D-h-k+F\) to agent~\(3\).
To minimize what she needs in return, take \(k\) cheapest
in \(\mathcal D-h\) for her. Her shortfall after removing it is
\[
 \theta=f_3-v_3(\mathcal D-h-k)=v_3(h)+v_3(k)-(v_3(\mathcal D)-f_3)>\max\{v_3(h),v_3(k)\} .
\]
The last inequality uses \(v_3(h)>v_3(\mathcal D)-f_3\) and \(v_3(k)>v_3(\mathcal D)-f_3\).
The bound \(v_3(J)>v_3(L+h)-f_3\) alone would not justify the
exchange. We strengthen it by making two minimal choices,
first for agent~\(1\), then for agent~\(3\). This also gives
control over individual goods of \(F\) and over proper subsets
of \(F\), needed when \(h\) must be added to the third bundle.

\begin{lemma}[Choosing the goods to exchange for \(k\)]\label{w:multitheta}
For every \(B\subseteq J\) with \(v_1(B)>G\), there exists
a nonempty \(F\subseteq B\) such that
\[
 v_3(F)>\theta,\qquad v_3(z)>v_3(k)\quad(z\in F),\qquad
 v_1(F')<G\quad(F'\subsetneq F).
\]
In particular,
\begin{equation}\label{w:multithetaeq}
 B\subseteq J,\quad v_1(B)>G\quad\Longrightarrow\quad v_3(B)>\theta .
\end{equation}
\end{lemma}

\begin{proof}
\emph{Two successive minimal choices.}
Take \(C\subseteq B\) inclusion-minimal with \(v_1(C)>G\).
Every proper subset of \(C\) has value to agent~\(1\) strictly below \(G\),
since equality for a set \(C'\) would give
\(v_1(\mathcal D-h+C')=f_1\) and hence \(\mathcal D-h+C'=L\), which is
impossible. Since \(C\subseteq J\subsetneq I\), the first
implication in \eqref{w:multiplelarge} gives
\(\tau_3(\mathcal D-h+C)>f_3\).
Choose \(F\subseteq C\) inclusion-minimal with \(v_3(\mathcal D-h+F)>f_3\).
This is possible, and \(F\ne\varnothing\) since \(v_3(\mathcal D-h)<f_3\).
The first choice already gives the required bound on all proper
subsets of \(F\) for agent~\(1\).

\medskip\noindent
\emph{A deletion from \(\mathcal D-h\) must leave the bundle above \(f_3\).}
By minimality of \(F\), no deletion from \(F\) can do so.
Suppose no deletion from \(\mathcal D-h\) can do so either.
Then \(U=\mathcal D-h+F\) is minimal \(3\)-high. By
\eqref{w:multiplelarge}, \(v_1(F)<G\), so \(F\subsetneq C\)
and \(v_1(U)<f_1\). Moreover \(v_2(U)\ge \tau_2(\mathcal D)>f_2\).
Since \(Z=L-I+h\) is high only for agent~\(1\), we can apply
Lemma~\ref{w:sharedtrigger} to \(I,Z,U\). It implies that
every enlargement \(U'\supseteq U\) with
\(v_1(U')<v_1(R+g)+\delta\) has \(v_1(U')<f_1\).

Add the goods of \(C-F\) to \(U\) one at a time. The final
bundle has value to agent~\(1\) \(v_1(\mathcal D-h+C)=f_1-G+v_1(C)>f_1\).
No intermediate bundle equals \(L\), since each contains
\(\mathcal D-h\). The first good \(z\) that raises the value past
\(f_1\) must therefore raise it from strictly below \(f_1\) to
at least \(v_1(R+g)+\delta\). Hence
\[
 v_1(z)>v_1(R+g)-f_1+\delta>G.
\]
For the second inequality, \(v_1(J)>v_1(h)-v_1(I)+f_1-v_1(R)\) and
\(v_1(J),v_1(I)<v_1(g)-\delta\) imply \(2(v_1(g)-\delta)>v_1(h)+f_1-v_1(R)\).
Using \(v_1(h)=v_1(g)+\delta+G\) gives \(v_1(R+g)-f_1-3\delta>G\).
But \(\{z\}\subsetneq C\), as \(C\) also contains the nonempty
set \(F\) and \(z\notin F\). This contradicts the minimality
of \(C\).

\medskip\noindent
\emph{The two bounds for agent~\(3\).}
We have proved that \(v_3(\mathcal D-h-b+F)>f_3\) for some
\(b\in\mathcal D-h\). Since \(k\) is cheapest there for agent~\(3\),
\[
 v_3(F)>f_3-v_3(\mathcal D-h)+v_3(b)
       \ge f_3-v_3(\mathcal D-h)+v_3(k)=\theta .
\]
On the other hand, for every \(z\in F\), minimality gives
\(v_3(\mathcal D-h+F-z)\le f_3\), or \(v_3(F-z)\le f_3-v_3(\mathcal D-h)\).
Subtracting yields \(v_3(z)>v_3(k)\), as required.
\end{proof}

We can now choose what to exchange for \(k\). Since \(v_1(J)>G\),
Lemma~\ref{w:multipletrigger} and \eqref{w:multithetaeq} give
\(v_3(E)>v_3(J)>\theta\). If \(v_3(E)>v_3(h)+v_3(k)\), take \(F=J\).
In the remaining case,
\begin{equation}\label{w:multitight}
 v_3(\mathcal D)>f_3,\qquad \theta<v_3(J)<v_3(E)<v_3(h)+v_3(k).
\end{equation}
The last inequality is strict because \(E\subseteq R\)
whereas \(h,k\) are distinct goods of \(\mathcal D\).
The sign of \(v_3(\mathcal D)-f_3\) follows from \(\theta=v_3(h)+v_3(k)-(v_3(\mathcal D)-f_3)\).
Apply Lemma~\ref{w:multitheta} with \(B=J\) to obtain
\(F\subseteq J\) with \(v_3(F)>\theta\) and
\begin{equation}\label{w:multitightF}
 v_3(z)>v_3(k)\quad(z\in F),\qquad v_1(F')<G\quad(F'\subsetneq F).
\end{equation}
These extra conclusions are needed only under \eqref{w:multitight}.

In both cases \(v_1(J-F)<G\). This is immediate if \(F=J\).
Otherwise \eqref{w:multitight} gives
\(v_3(J-F)<v_3(h)+v_3(k)-\theta=v_3(\mathcal D)-f_3<v_3(h)<\theta\), so
\eqref{w:multithetaeq} gives \(v_1(J-F)\le G\).
Equality would force \(\mathcal D-h+(J-F)=L\) as above.
Since \(v_2(F)\le v_2(I-f)<\beta\), we obtain
\begin{equation}\label{w:multiF}
 v_1(E)<v_1(F)-(f_1-v_1(R))-2\delta,\qquad v_1(R-E+F)>\tau_1(\mathcal D),\qquad v_2(F)<\beta .
\end{equation}
Indeed \(v_1(E)<v_1(J)-(f_1-v_1(R))-v_1(h)+v_1(I)\), \(v_1(J)<v_1(F)+G\),
\(v_1(I)<v_1(g)-\delta\) and \(v_1(h)=v_1(g)+\delta+G\).

It remains to distribute \(L-F\), \(R\), \(k\), and \(h\)
between agents~\(1\) and \(2\), possibly placing \(h\) with agent~\(3\).
We intend to move \(E\) from \(R\) to \(L-F\) and replace it
by \(k\) in \(R\). If agent~\(2\) values \(E\) above \(k\),
she will meet her floor with \(L-F+E\) and will value even
\(R-E+k+h\) below that floor.

\begin{lemma}[Agent \(2\)'s value for \(E\)]\label{w:multik}
We have \(v_2(E)>v_2(k)\).
\end{lemma}

\begin{proof}
The bundle \(V=\mathcal D-h-k+E\) is high for agent~\(3\) by \(v_3(E)>\theta\),
and low for agent~\(1\) by \(v_1(E)<v_1(g)\). Hence it is high for agent~\(2\)
by absence of private bundles in \(\mathcal D+R\), so \(v_2(E)>v_2(k)-\eta\).
Of \(h,k\) let \(j\) be the dearer for agent~\(1\) and \(\ell\)
the other. Then \(R-E+j\) is low for agent~\(3\) since
\(v_3(E)>\max\{v_3(h),v_3(k)\}\), and low for agent~\(2\) by
\(v_2(E)>v_2(k)-\eta,\ f_2-v_2(R)>\max\{v_2(h),\eta\}\).
It is high for agent~\(1\), with
\[
 v_1(R-E+j)>v_1(L-F+\ell)
\]
by \eqref{w:multiF}, \(v_1(j)>v_1(\ell)\ge v_1(g)\), and \(v_1(F)<v_1(g)\).
Apply Lemma~\ref{w:capexception} at \(V\) for agents~\(2\) and \(3\) with agent~\(1\)
on \(R-E+j\), comparing with \(L-F+\ell\). We obtain
\[
 \tau_2(\mathcal D)-v_2(k)+v_2(E)=v_2(V)>v_2(L-F+\ell)\ge f_2+v_2(h)-v_2(F)>\tau_2(\mathcal D) ,
\]
proving the lemma.
\end{proof}

All inequalities needed for the exchange are now in place.
We first try adding \(h\) to \(R-E+k\) for agent~\(1\).
When this could cause strong envy from agent~\(3\), we give
\(h\) to agent~\(3\) instead. If agent~\(2\) then strongly
envies her, trimming the third bundle produces a feasible
partial allocation whose envy edge contradicts the first
values of \(E\) and \(F\).

\begin{proposition}[Exclusion of the last case]\label{w:oneexcluded}
Case~\textup{(iii)} of Proposition~\ref{w:classification} is impossible.
\end{proposition}

\begin{proof}
Put
\[
 P=L-F+E,\qquad Q=R-E+k,\qquad U=\mathcal D-h-k+F .
\]
These are pairwise disjoint with \(M=P+Q+U+h\).
The bundle \(U\) is private since \(v_3(F)>\theta,\ v_1(F)<v_1(g)\)
and \(v_2(F)<\beta\), with \(v_1(k)\ge v_1(g),\ v_2(k)>v_2(h)\).
By Lemma~\ref{w:multik},
\[
 v_2(P)>f_2+v_2(h)-v_2(F)>\tau_2(\mathcal D),\qquad v_2(Q+h)<f_2
\]
using \(v_2(R+h)<f_2\). Also \(v_1(P)<f_1\) by \eqref{w:multiF},
and \(v_1(Q)>v_1(W)>v_1(Z)\) by \(v_1(k)\ge v_1(g)>v_1(J)\).
The bundles \(P,R-E+F\) split \(L+R\), with
\(v_1(R-E+F)>\tau_1(\mathcal D)\) by \eqref{w:multiF}. Lemma~\ref{w:crossmove}
therefore gives \(\tau_3(P)\le v_3(U)\) since \(P\subseteq L+E\)
and \(v_1(E)<v_1(R+g)-f_1+\delta\) by \eqref{w:multipleE}.

If \(v_3(E)>v_3(h)+v_3(k)\), then \(v_3(Q+h)<f_3\).
In \((Q+h,P,U)\), neither agent~\(1\) nor agent~\(2\) envies anyone,
since \(U\) is private and \(v_1(P)<f_1,\ v_2(Q+h)<f_2\).
Agent~\(3\) satisfies EFX toward \(P\) by the preceding
bound and prefers \(U\) to \(Q+h\). This would be a completion.
Thus \eqref{w:multitight} holds. In
particular \(v_3(\mathcal D)>f_3\), and \(v_3(P)<f_3\) by the mirror of
Lemma~\ref{w:crossedLT}, since \(v_1(R-E+F)>\tau_1(\mathcal D)\).
Also \(v_3(Q)<f_3\) since \(v_3(E)>v_3(k)\).

Consider \(Q,P,U+h\). We have
\[
 \tau_1(U+h)=v_1(\mathcal D-k)+\tau_1(F)\le \tau_1(\mathcal D)+\tau_1(F)
 <\tau_1(\mathcal D)+G<v_1(Z)<v_1(Q) .
\]
Here \(F\ne\varnothing\), and every good in \(F\) has value to agent~\(1\)
less than every good of \(\mathcal D\). We used \eqref{w:multitightF}
for \(\tau_1(F)<G\). Both \(P,Q\) lie below the third floor,
and agent~\(2\) values \(Q\) below her floor. Therefore
the only possible failure of EFX in \((Q,P,U+h)\) is
\(\tau_2(U+h)>v_2(P)\).

Choose \(Y_0\subsetneq U+h\) minimal above \(v_2(P)\) for agent~\(2\).
We claim \(Y_0=\mathcal D-k+F'\) for a nonempty proper subset
\(F'\subsetneq F\). Since \(v_2(\mathcal D-k)\le \tau_2(\mathcal D)<v_2(P)\),
\(Y_0\) must contain some good of \(F\). Omitting any good
of \(\mathcal D-k\) would leave value at most
\(v_2(\mathcal D-k)-v_2(h)+v_2(F)<\tau_2(\mathcal D)\), because \(v_2(F)<\beta<v_2(h)\).
Thus \(Y_0\) contains all of \(\mathcal D-k\) and its strict
inclusion in \(U+h\) forces \(F'\subsetneq F\).
This is already impossible if \(F\) is a singleton.
Otherwise \(v_3(Y_0)>f_3\) by \(v_3(\mathcal D)>f_3\) and \eqref{w:multitightF},
since \(v_3(F')>v_3(k)\). Hence \((Q,P,Y_0)\) is feasible.
In detail, agent~\(1\) still satisfies EFX toward \(Y_0\) by
\(Y_0\subseteq U+h\). Agent~\(2\) satisfies EFX toward \(Y_0\)
by the minimality of \(Y_0\), and agent~\(3\) values both
\(P\) and \(Q\) below her floor.

By construction agent~\(2\) envies agent~\(3\). Thus, for the
remaining agent~\(1\), \eqref{w:envyprices} gives
\(v_1(M-Y_0)>2v_1(Q)\). But \(M-Y_0=Q+P+(F-F')\), and
\[
 v_1(P)+v_1(F-F')< f_1+G < v_1(Z)<v_1(Q).
\]
Indeed \(v_1(P)<f_1\), the proper subset \(F-F'\) of \(F\)
has value to agent~\(1\) below \(G\) by \eqref{w:multitightF}, and
\(v_1(Z)>f_1+2\delta+G\). Consequently
\(v_1(M-Y_0)<2v_1(Q)\), a contradiction. This excludes
\(|I|\ge 2\). Proposition~\ref{w:singlenone} excludes
\(|I|=1\), and \(v_2(I)>v_2(h)\) excludes the empty set.
Thus the set required by Corollary~\ref{w:chooseI} cannot exist.
\end{proof}

\subsection{Why a witness always guarantees a completion}\label{w:conclusion}

We now conclude the proof of Theorem~\ref{thm:three}(i) by
showing that the preceding contradictions exhaust all possible
counterexamples, including those with ties or zero floors.
Each case was considered at the same fixed floors, with
any relabeling applied to the valuations and floors together.
The case-specific inequalities were used only under their own
hypotheses.

\begin{proof}[Proof of Theorem~\ref{thm:three}\textup{(i)}]
Suppose a feasible allocation satisfies \eqref{eqn:wtest}
in some order and no completion exists. By
Proposition~\ref{w:normalize}, there is a generic counterexample
with maximal positive floors, fixed bundles \(L,R\), and an
envy-free witness. This witness leaves at least one good
unallocated. Corollaries~\ref{w:feasiblespare} and~\ref{w:efspare}
allow us to choose any such good and obtain an envy-free witness
leaving just that good unallocated.

Apply Proposition~\ref{w:dichotomy} to this instance.
Alternative~\textup{(a)} gives a private bundle in \(\mathcal D\),
contrary to Proposition~\ref{w:privateexcluded}.
Alternative~\textup{(b)} gives two distinct omissions \(g,h\)
and the two witnesses of Section~\ref{w:opnotation}. Thus
Proposition~\ref{w:classification} applies.

In case~\textup{(i)}, Proposition~\ref{w:capexcluded} rules out
the comparisons in \eqref{w:capcase}. In case~\textup{(ii)},
Proposition~\ref{w:bothexcluded} rules out two large deletion
values. Finally, Proposition~\ref{w:oneexcluded} excludes the
remaining mixed cases in~\textup{(iii)}. This exhausts the
alternatives and contradicts the existence of the reduced
counterexample. By the direction of the reduction in
Proposition~\ref{w:normalize}, this also rules out the original
counterexample, even with ties or zero floors.
\end{proof}

\subsection{Giving agent \(i\) the remaining goods in decreasing order of value to agent \(j\)}\label{w:ordered}

To prove Theorem~\ref{thm:three}(ii), we will show that if
there were no completion, we could give all unallocated goods
to agent~\(i\), one at a time, while preserving feasibility.
This would itself give a completion.

We return to the allocation \(X\), the unallocated goods \(U\)
and the order \((i,j,k)\) in \eqref{eqn:close}. We use the floors
in the hypothesis of part~(ii). We no longer assume maximality
or fix bundles \(L,R\). The key is to give agent~\(i\) the
remaining goods in nonincreasing order of their values to
agent~\(j\).
Agent~\(k\) already satisfies EFX toward the proposed final
bundle. For \(j\), we can choose the order of the additions
so that each new good is a cheapest good in the enlarged bundle.
It therefore suffices to exclude ordinary envy from \(j\) to \(i\)
just before each addition. We use part~(i) for this purpose.

\begin{proof}[Proof of Theorem~\ref{thm:three}\textup{(ii)}]
Suppose part~(ii) fails. By Lemma~\ref{w:generic} we may take
a generic counterexample. Write \(X\) for the given feasible
allocation, \(U\) for the unused goods and \((i,j,k)\) for
the order satisfying \eqref{eqn:close}.

\emph{Why the envy bound applies.}
There is no completion, so part~(i) excludes a witness in
\emph{any} order at the given floors. A witness after raising
any floor would still be one at the original floors because
lowering a floor weakens both feasibility and the witness inequality.
Thus the hypothesis on floors in Lemma~\ref{w:envy} holds.
We can use the lemma at each feasible intermediate allocation,
even though these allocations need not satisfy part~(ii) anew.

\emph{Preserving feasibility after each addition.}
Give the goods of \(U\) to agent~\(i\) in nonincreasing order
of their values to \(j\). Suppose the current allocation is
feasible, as it is initially. Let \(X_i'\) be the current bundle
of \(i\), and \(U'\subseteq U\) the remaining goods.
The other two bundles are still \(X_j,X_k\).
If \(j\) envied \(i\), agent~\(k\) would be the isolated agent
at this edge. Equation~\eqref{w:envyprices} would imply
\[
 \begin{aligned}
 2v_k(X_k)&<v_k(M-X_i')\\
           &=v_k(X_k)+v_k(X_j+U')\\
           &\le v_k(X_k)+v_k(X_j+U)\le 2v_k(X_k),
 \end{aligned}
\]
where the last inequality uses \eqref{eqn:close}. Consequently
\(v_j(X_j)\ge v_j(X_i')\).

If \(U'\ne\varnothing\), let \(g\) be the next good. It is
worth no more to \(j\) than any original good of \(X_i\) by
\eqref{eqn:close}, and no more than any good added so far by
the order of assignment. Thus \(g\) is a cheapest good in
\(X_i'+g\) for \(j\), also when \(X_i'\) is empty. It follows that
\[
 \begin{aligned}
 \tau_j(X_i'+g)&=v_j(X_i')\le v_j(X_j),\\
 \tau_k(X_i'+g)&\le\tau_k(X_i+U)\le v_k(X_k).
 \end{aligned}
\]
The second line uses monotonicity of the deletion value and
the other comparison in \eqref{eqn:close}. These are the only
two EFX inequalities that could have become harder to satisfy.
Agent~\(i\)'s utility weakly increases, and no floor is lost.
This completes the induction.

After the last addition the allocation is complete and feasible,
contradicting the choice of the instance. This also covers an
initially empty \(U\), for which no addition is needed.
Lemma~\ref{w:generic} therefore rules out a failure of part~(ii)
for arbitrary nonnegative additive valuations.
\end{proof}

\section{Restrictions on the helpers after reserving a bundle}
\label{append:common-four}

Appendices~\ref{append:common-four}--\ref{append:exchange}
provide the technical arguments underlying the four-agent
proof in Sections~\ref{sec:claim1} and~\ref{sec:claim2}.

Appendix~\ref{append:links} proves Lemma~\ref{lem:links},
which establishes the properties of the critical bundle
needed for Claim~\ref{claim:existence}.
Appendices~\ref{append:marks} and~\ref{append:exchange}
prove Lemmas~\ref{lem:marks} and~\ref{lem:exchange},
respectively. The former allows us to select a suitable
mark, and the latter constructs the exchange at this mark
that leads to the proof of Claim~\ref{claim:vacancy}.

The present appendix develops the technical tools used
throughout these three proofs. Part~I contains the results
needed for both claims, while Part~II develops additional
tools for Claim~\ref{claim:vacancy}.
All four appendices use Theorem~\ref{thm:three} only through
its statement and can therefore be read independently of
Appendices~\ref{append:common-three} and~\ref{append:three}.

Both claims require us to allocate goods among the three helpers while leaving a particular bundle free.
In proving these claims, we often start with a partial
allocation to only two helpers and investigate how to
redistribute the goods among all three helpers.

Our main observation is that the existence of such a partial allocation can impose strong restrictions on how the helpers value certain bundles.
Interestingly, even when the requirements on the partial allocation involve only the two holders, we can sometimes derive nontrivial inequalities concerning the valuations of the third remaining helper.
These inequalities will help us identify which redistributions of goods are possible and which would lead to a contradiction.

For example, suppose two helpers hold bundles \(P_1,P_2\)
and some goods remain unallocated. Under suitable conditions,
we can show that the third helper values both bundles below
her utility floor. In other situations, she may be able to
replace one of the two holders. We can then determine which
bundle has a unique possible holder and, in some cases,
identify that holder even after the other goods are
redistributed.

The main source of these restrictions is the counterexample
assumption of Section~\ref{sec:main}. Recall that no high
bundle \(S\) can be a vacancy by
Proposition~\ref{prop:linked}(iv).
Thus, the three helpers cannot divide \(M-S\) in EFX while
meeting the floors \(f_i=\tau_i(S)\).
By Theorem~\ref{thm:three}(i), even a partial allocation
satisfying the witness condition is impossible.
Consequently, when we extend a partial allocation to
two helpers by assigning a bundle to the third,
we can exploit the nonexistence of witnesses to
derive additional inequalities concerning the
helpers' valuations.
For example, if the resulting allocation is feasible
and the third helper envies neither of the other two,
then she must value both of their bundles strictly
below her utility floor.
Otherwise, she would witness toward her preferred
bundle of the two.

Throughout this appendix, \(M\) denotes the full set of goods
in the generic four-agent instance of Section~\ref{sec:main}.

Part~I (Sections~\ref{sec:transfer}--\ref{sec:omission})
studies how the critical value, the presence of free bundles,
and the number of unused goods restrict who can hold each
bundle and how the remaining helper values the occupied
bundles. Readers following the proof of
Claim~\ref{claim:existence} may proceed directly from
Part~I to Appendix~\ref{append:links}.

Part~II (Sections~\ref{sec:envybounds}--\ref{sec:enlarge})
studies how these restrictions affect the redistribution
of goods. We first investigate how fixing one bundle
restricts the helpers' values for the remaining goods.
We then determine which goods can be transferred between
bundles and how these transfers affect the possible holders.
Finally, we specialize these results to the setting of
Claim~\ref{claim:vacancy}, preparing for the exchanges in
Appendices~\ref{append:marks} and~\ref{append:exchange}.
\subsection*{Part I. Restrictions shared by both claims}
\addcontentsline{toc}{subsection}{\textbf{Part I. Restrictions shared by both claims}}
\subsection{Transfers and the critical value}\label{sec:transfer}

A bundle is \emph{clean for agent~\(4\)} if none of its deletions
is high, and \emph{dirty for agent~\(4\)} otherwise. A helper can
\emph{cut} a set at \(p_i\) if she can partition it into two bundles
each worth at least \(p_i\) to her.

We first consider a situation in which two helpers accept only
the same bundle of a partition. Our goal is to redistribute
goods so that either both helpers can be seated or one of them
can be seated at a smaller bundle.

Observe that if a helper \(i\) accepts only one bundle \(V\)
of a partition, then
\[
    \tau_i(V)>\max_{G\ne V}v_i(G).
\]
Indeed, let \(U\) be her favorite bundle among those other
than \(V\). If \(v_i(U)\ge\tau_i(V)\), then she would also
accept \(U\), a contradiction.

The following lemma establishes a redistribution property
under a weaker assumption.

\begin{lemma}\label{core:transfer}
Consider a partition \(M=V+U+J+S\) with \(V\ne\varnothing\).
Fix two distinct helpers \(a,b\) and suppose that for each
\(i\in\{a,b\}\),
\[
    p_i=\tau_i(V)\ge
    \max\{\tau_i(U),\tau_i(J),\tau_i(S)\}.
\]
Then at least one of the following holds.
\begin{enumerate}[label=\textup{(\roman*)},nosep]
    \item There exist a good \(g\in V\) and a helper
    \(i\in\{a,b\}\) such that, after moving \(g\) from \(V\)
    to \(U\), helper \(i\) accepts \(V-g\) and
    \(v_i(V-g)=p_i\).

    \item The goods in \(V+U\) can be repartitioned into two
    bundles such that both \(a\) and \(b\) can be seated,
    with each helper \(i\in\{a,b\}\) receiving a bundle
    worth at least \(p_i\) to her.
\end{enumerate}
\end{lemma}

\begin{proof}
For each \(i\in\{a,b\}\), let \(g_i\) be her cheapest good
in \(V\). By definition, \(v_i(V-g_i)=\tau_i(V)=p_i\).

Consider moving \(g_i\) from \(V\) to \(U\). If helper \(i\)
accepts \(V-g_i\) in the resulting partition, then
\textup{(i)} holds. Otherwise, since
\(p_i\ge\max\{\tau_i(J),\tau_i(S)\}\), we must have
\(\tau_i(U+g_i)>p_i\).
Thus, both \(V-g_i\) and \(U+g_i\) are worth at least
\(p_i\) to helper \(i\).

If \textup{(i)} fails for both helpers, then each
\(i\in\{a,b\}\) can cut \(V+U\) at \(p_i\).
By Proposition~\ref{prop:absorb}(i), there exists a complete
EFX allocation of \(V+U\) between \(a\) and \(b\) in which
each helper \(i\) receives a bundle worth at least \(p_i\).
Since \(p_i\ge\max\{\tau_i(J),\tau_i(S)\}\), both helpers
also cover \(J\) and \(S\) on deletion. Hence both are seated,
proving \textup{(ii)}.
\end{proof}

We next establish several consequences of the definition of
the critical value \(K\). We first extend the impossibility
of leaving one or two high bundles free to an arbitrary number
of free bundles. We then examine the implications of this
property for the three-agent completion problem when a high
bundle is set aside, and for the division of the remaining
goods when two high bundles are set aside.

\begin{proposition}[The critical value $K$]\label{main:price}
Under the counterexample assumption, the following properties
hold.
\begin{enumerate}[label=\textup{(\roman*)}]
    \item For every \(1\le r\le4\), there is no partition of
    \(M\) into four bundles in which \(4-r\) helpers are seated
    and all \(r\) free bundles are high.

    \item For any high bundle \(S\), consider the three-agent
    instance on \(M-S\) with utility floors \(f_i=\tau_i(S)\).
    There exists neither a complete feasible allocation nor
    a witness. Moreover, each floor \(f_i\) is positive and
    unattainable, i.e., \(v_i(A)\ne f_i\) for every
    \(A\subseteq M-S\).

    \item Suppose \(M=S+J+T+L\), where \(S,J\) are high
and \(v_4(T)=K\). For each helper \(i\), let
\(p_i=\max\{\tau_i(S),\tau_i(J)\}\).
Then the following properties hold.
\begin{enumerate}[label=\textup{(\alph*)},nosep]
    \item The bundle \(L\) is clean for agent~\(4\).

    \item At most one helper \(i\) can cut \(T+L\)
    at \(p_i\).

    \item Every helper \(i\) satisfying
    \(\tau_i(L)\ge p_i\) can cut \(T+L\) at \(p_i\).

    \item If a helper \(b\) is seated at \(L\) and
    satisfies \(\tau_b(L)\ge p_b\), then every other
    helper \(i\) satisfies
    \(
        \max\{v_i(T),\tau_i(L)\}<p_i.
    \)
    In particular, each such helper accepts her favorite
    bundle among \(S\) and \(J\).
\end{enumerate}

\end{enumerate}
\end{proposition}

\begin{proof}
\textup{(i)}
The cases \(r=1\) and \(r=2\) follow directly from
Proposition~\ref{prop:linked}(iv) and
Proposition~\ref{prop:linked}(iii), respectively.

Suppose the assertion fails for \(r=3\). Among all such
partitions, choose one minimizing the cardinality of the sole
occupied bundle \(V\). Denote the three high bundles by
\(U,J,S\) and the two unseated helpers by \(a,b\).

By the case \(r=2\), neither \(a\) nor \(b\) can accept any
of \(U,J,S\). Since every helper accepts her favorite bundle,
both \(a\) and \(b\) accept only \(V\). By the observation
preceding Lemma~\ref{core:transfer}, for each \(i\in\{a,b\}\),
\[
    \tau_i(V)>\max\{v_i(U),v_i(J),v_i(S)\}.
\]
We can therefore apply Lemma~\ref{core:transfer}.
If \textup{(i)} of that lemma holds, one of \(a,b\) can be
seated at a smaller bundle \(V-g\), while \(U+g,J,S\) remain
high, contradicting the minimality of \(|V|\).
If \textup{(ii)} holds, both \(a,b\) can be seated while
\(J,S\) remain free, contradicting the case \(r=2\).

Finally, if \(M\) could be partitioned into four high bundles,
seating any helper at her favorite bundle would contradict
the case \(r=3\). This proves the case \(r=4\).

\medskip
\noindent\textup{(ii)}
Fix a high bundle \(S\).
A complete feasible allocation of \(M-S\) with utility floors
\(f_i=\tau_i(S)\) would make \(S\) a vacancy, contradicting
part~\textup{(i)}. By Theorem~\ref{thm:three}(i), the existence
of a witness would also imply a complete feasible allocation.
Hence no witness exists.

If \(S\) were a singleton, all three floors would be zero,
and the partial allocation consisting of three empty bundles
would be a witness. Thus, \(|S|\ge2\).
For each helper \(i\), the floor \(f_i=\tau_i(S)\) is therefore
the value of a nonempty subset of \(S\), and hence is positive.
Since every bundle \(A\subseteq M-S\) is disjoint from \(S\),
genericity implies that \(v_i(A)\ne f_i\).

\medskip
\noindent\textup{(iii)}
Consider the partition \(M=S+J+T+L\) specified in the statement.

\begin{enumerate}[label=\textup{(\alph*)}]
    \item Suppose \(L\) is dirty for agent~\(4\). Then there
    exists a good \(h\in L\) such that \(L-h\) is high.
    Since \(v_4(T)=K\) and \(v_4(h)>0\), the bundle \(T+h\)
    is also high. Thus, \(S,J,T+h,L-h\) form a partition
    into four high bundles, contradicting part~\textup{(i)}
    with \(r=4\).

    \item Suppose two distinct helpers \(a,b\) can each cut
    \(T+L\) at their respective thresholds \(p_a,p_b\).
    By Proposition~\ref{prop:absorb}(i), they can divide
    \(T+L\) in mutual EFX while each receiving a bundle
    worth at least her threshold. By the definition of
    \(p_i\), both helpers cover \(S\) and \(J\) on deletion.
    Thus, \(S\) and \(J\) are jointly-vacant, contradicting
    part~\textup{(i)} with \(r=2\).

    \item Fix a helper \(i\) satisfying \(\tau_i(L)\ge p_i\).
    Since \(p_i>0\) by part~\textup{(ii)}, \(L\) is nonempty.
    Let \(h\) be a cheapest good in \(L\) for helper \(i\).
    Then
    \[
        v_i(L-h)=\tau_i(L)\ge p_i
        =\max\{\tau_i(S),\tau_i(J)\}.
    \]
    If \(v_i(L-h)\ge\tau_i(T+h)\), helper \(i\) can be
    seated at \(L-h\), leaving the three high bundles
    \(S,J,T+h\) free. This contradicts part~\textup{(i)}
    with \(r=3\). Hence
    \[
        v_i(T+h)\ge\tau_i(T+h)>v_i(L-h)\ge p_i.
    \]
    Therefore, \((T+h,L-h)\) is a cut of \(T+L\) at
    \(p_i\) for helper \(i\).

    \item Suppose helper \(b\) is seated at \(L\) and
    satisfies \(\tau_b(L)\ge p_b\).
    By \textup{(c)}, helper \(b\) can cut \(T+L\) at \(p_b\).
    By \textup{(b)}, no other helper can cut \(T+L\) at
    her respective threshold. Applying \textup{(c)} again,
    we obtain \(\tau_i(L)<p_i\) for every helper \(i\ne b\).

    Now fix any helper \(i\ne b\). If \(v_i(T)\ge p_i\),
    then helper \(i\) covers \(S,J,L\) on deletion and
    can therefore be seated at \(T\) while \(b\) remains
    seated at \(L\). This would leave the two high bundles
    \(S,J\) free, contradicting part~\textup{(i)} with \(r=2\).
    We conclude that
    \[
        \max\{v_i(T),\tau_i(L)\}<p_i.
    \]

    Finally, \(i\)'s preferred bundle among \(S,J\) is worth at
    least \(p_i\) to her. It therefore covers \(T,L\) on deletion
    and the other high bundle in full. Hence \(i\) accepts it.
\end{enumerate}
\end{proof}

\subsection{Comparing bundles when no witness exists}
\label{sec:commoncut}

Set aside \(S\subseteq M\) and consider the three helpers on \(M-S\).
We assume that valuations are generic, that no complete feasible
allocation exists, and that each floor \(f_\ell\) is positive and
\emph{unattainable}, i.e., \(v_\ell(D)\ne f_\ell\) for every
\(D\subseteq M-S\). These assumptions hold for a high \(S\) with
\(f_\ell=\tau_\ell(S)\) by Proposition~\ref{main:price}(ii).
We allow more general floors because Appendix~\ref{append:links}
also considers full coverage, with \(f_\ell=v_\ell(S)\).

By Theorem~\ref{thm:three}(i), no feasible partial allocation is a
witness. We first record what this implies for a helper who envies
neither of the others.

\begin{observation}\label{c:noenvy}
If a helper envies nobody in a feasible allocation, she values
each of the other two bundles strictly below her floor.
\end{observation}
\begin{proof}
Let \(i\) be this helper, and let \(X_j\) be her preferred bundle
among the other two. If \(v_i(X_j)\ge f_i\), then
\[
 v_i(X_i)\ge v_i(X_j)\ge\max\{f_i,\tau_i(X_k)\}.
\]
Thus \(i\) witnesses toward \(X_j\), a contradiction.
\end{proof}

Suppose either of two helpers could meet her floor by receiving
the same bundle \(\widehat T\subseteq M-S\). We want to give the
third helper a bundle \(W\) that works with either choice of holder.
Which comparisons must we check?

The bundle \(\widehat T\) need not be the critical bundle \(T\).
Write
\[
 V=(M-S)-\widehat T,\qquad s_\ell=v_\ell(\widehat T),\qquad
 d_\ell=\max\{f_\ell,\tau_\ell(\widehat T)\}.
\]
Thus \(s_\ell\) is the value of \(\widehat T\) to helper \(\ell\).
If another helper holds \(\widehat T\), then \(\ell\) needs utility
at least \(d_\ell\) to meet her floor and cover \(\widehat T\)
on deletion.

\begin{definition}[Endpoints, lightness and compatibility]\label{c:compatible}
Fix two helpers \(i,j\) with \(s_i\ge f_i\) and \(s_j\ge f_j\).
We call them the \emph{endpoints} at \(\widehat T\) and denote
the remaining helper by \(k\). A bundle \(W\subseteq V\) is
\emph{light} if \(\tau_i(W)\le s_i\) and \(\tau_j(W)\le s_j\).
It is \emph{compatible} with \(\widehat T\) if it is light and
\(v_k(W)\ge d_k\).
\end{definition}

Lightness ensures that either endpoint holding \(\widehat T\)
covers \(W\) on deletion. Compatibility also ensures that \(k\)
meets her floor and covers \(\widehat T\) on deletion upon
receiving \(W\).

Can we give the remaining endpoint a bundle that she prefers to
\(\widehat T\)? If so, she would witness toward \(\widehat T\)
provided the allocation were feasible. By choosing a minimal
such bundle, we can ensure that only \(k\)'s EFX comparison
can fail. The offending deletion then gives \(k\) a better
compatible bundle.

\begin{lemma}[Comparison with a fixed bundle]\label{c:cap}
Let \(W\) be compatible with \(\widehat T\) and let
\(Z\subseteq V-W\). If \(v_i(Z)\ge s_i\) or \(v_j(Z)\ge s_j\),
there exists a proper subset \(W'\subsetneq Z\) compatible with
\(\widehat T\) such that \(v_k(W')>v_k(W)\).
In particular, if \(\tau_k(Z)\le v_k(W)\), then
\begin{equation}\label{c:bound}
 v_i(Z)<s_i\qquad\text{and}\qquad v_j(Z)<s_j .
\end{equation}
\end{lemma}
\begin{proof}
Suppose at least one endpoint weakly prefers \(Z\) to \(\widehat T\).
Choose \(H\subseteq Z\) inclusion-minimal subject to
\(v_i(H)\ge s_i\) or \(v_j(H)\ge s_j\). Interchange the endpoints
if necessary so that \(v_i(H)\ge s_i\). Every proper subset of \(H\)
is worth strictly less than \(\widehat T\) to both endpoints.

Give \(H,\widehat T,W\) to \(i,j,k\), respectively. Helper \(j\)
covers \(H\) on deletion by minimality and \(W\) on deletion by
lightness. Helper \(i\) satisfies
\[
 v_i(H)\ge v_i(\widehat T)\ge\max\{f_i,\tau_i(W)\}.
\]
Helper \(k\) meets her floor and covers \(\widehat T\) on deletion.
If she also covered \(H\) on deletion, the allocation would be
feasible and \(i\) would witness toward \(\widehat T\).
Consequently \(\tau_k(H)>v_k(W)\).

Take a deletion \(W'\) of \(H\) attaining \(\tau_k(H)\).
Both endpoints value \(W'\) below \(\widehat T\), so it is light.
Since \(v_k(W')>v_k(W)\ge d_k\), it is compatible.
As \(W'\subsetneq Z\), its value to \(k\) is at most \(\tau_k(Z)\).
This proves the last assertion as well.
\end{proof}

What if we know only that one of two disjoint bundles contains
a compatible subset? Maximizing the value of that subset to \(k\)
rules out the improvement in Lemma~\ref{c:cap}.

\begin{lemma}[Choosing a compatible subset]\label{c:subset}
Let \(P,Q\subseteq V\) be disjoint with \(v_k(P)\ge v_k(Q)\).
If either contains a subset compatible with \(\widehat T\), then
there is a compatible \(W\subseteq P\) with \(v_k(W)\ge v_k(Q)\).
Moreover, \(v_i(Q)<s_i\) and \(v_j(Q)<s_j\).
\end{lemma}
\begin{proof}
Choose a compatible subset \(W\) of \(P\) or \(Q\) maximizing
\(v_k(W)\), breaking ties in favor of \(P\).
Let \(D\) be the other bundle. If either endpoint valued \(D\)
at least as much as \(\widehat T\), Lemma~\ref{c:cap} would give
a better compatible subset in \(D\). Hence both endpoints strictly
prefer \(\widehat T\) to \(D\), so \(D\) is light.

If \(W\subseteq Q\), then \(D=P\) and
\(v_k(P)\ge v_k(Q)\ge v_k(W)\ge d_k\). Thus \(P\) itself
would be compatible, contrary to our choice. Hence \(W\subseteq P\)
and \(D=Q\). If \(v_k(Q)>v_k(W)\), then \(Q\) itself would be
a better compatible subset.
\end{proof}

\subsection{Unused goods and the omission property}\label{sec:omission}

Suppose two helpers divide some of the goods outside \(S\) and a
second reserved bundle \(T\). Leaving a good \(g\) unused gives us
a new option. We could add \(g\) to \(T\) without changing either
receipt. We study the case in which at least one holder would
then strongly envy \(T+g\), whichever good we choose.

\begin{definition}[Omission property]\label{c:omission}
Under the assumptions of Section~\ref{sec:commoncut}, let
\(T\subseteq M-S\). The \emph{omission property} holds if for every
\(g\in M\setminus(S\cup T)\) the following is true.
Whenever two helpers receive disjoint subsets of
\(M\setminus(S\cup T\cup\{g\})\), meet their floors, and satisfy
mutual EFX, at least one of them strongly envies \(T+g\).
\end{definition}

We impose this as a separate hypothesis. For example, suppose \(S\)
is high, \(v_4(T)=K\), and \(f_\ell=\tau_\ell(S)\). If both helpers
covered \(T+g\) on deletion, they could absorb all the other unused
goods by Proposition~\ref{prop:absorb}(ii), still covering \(S\) and
\(T+g\) on deletion. These two high bundles would be jointly-vacant,
contradicting Proposition~\ref{prop:linked}(iii). In other applications
we will verify the omission property directly, even when \(T\) is not
the critical bundle.

\begin{definition}[Possible holders and unused goods]\label{c:shareddef}
Given two disjoint bundles \(\widehat T,B\) in \(M\setminus(S\cup T)\),
a helper can \emph{take} one of them if she meets her floor and covers
the other on deletion upon receiving it. A bundle is \emph{shared}
if at least two helpers can take it. Goods in
\(M\setminus(S\cup T)\) outside the two bundles are \emph{unused}.
\end{definition}

With one unused good, we can identify which helper must strongly
envy \(T+g\) when all three helpers can take a bundle. With two
unused goods, we can sometimes rule out a third possible recipient
altogether. With three, we can even exclude certain partitions
before deciding who receives the two bundles.

Throughout this appendix, a partition \((A,B)\) is \emph{balanced}
for \(i\)
if \(v_i(A)\ge\tau_i(B)\) and \(v_i(B)\ge\tau_i(A)\).
Maximizing the smaller of the two values to \(i\) gives a balanced
partition. Otherwise, moving a cheapest good from the more valuable
bundle to the other would strictly increase the smaller value,
by positivity.

\begin{lemma}[Unused goods]\label{core:unused}
Suppose that the omission property holds, and let
\(R=M\setminus(S\cup T)\).
In \textup{(i)} and \textup{(ii)}, suppose that two helpers
hold disjoint bundles in \(R\), meet their respective utility
floors, and satisfy mutual EFX.

\begin{enumerate}[label=\textup{(\roman*)}]

\item \emph{At least one unused good.}
Suppose that at least one good in \(R\) remains unused
and that the remaining helper can take at least one of
the two bundles.
Then exactly one of the two bundles is shared.
Denote the shared bundle by \(\widehat{T}\) and the other
bundle by \(B\).
Let \(k\) be the unique helper who can take \(B\).
The other two helpers \(i,j\) can both take \(\widehat{T}\).
In particular, \(v_\ell(B)<d_\ell=\max\{f_\ell,\tau_\ell(\widehat T)\}\)
for \(\ell=i,j\), since neither helper can take \(B\).
For every unused good \(g\), helper \(k\) strongly envies
\(T+g\), i.e.,
\begin{equation}\label{core:sole}
    \tau_k(T+g)>v_k(B).
\end{equation}

\item \emph{At least two unused goods.}
Suppose that at least two goods in \(R\) remain unused
and that both holders strictly prefer their own bundles
to \(T\).
Then the remaining helper values both bundles strictly
below her utility floor.

\item \emph{At least three unused goods.}
Fix two distinct helpers \(i,j\), and let
\[
    m_\ell=\max\{f_\ell,v_\ell(T)\}
    \qquad(\ell=i,j).
\]
For any \(\widehat{T}\subseteq R\) with
\(|R-\widehat{T}|\ge 3\), neither of the following
is possible.
\begin{enumerate}[label=\textup{(\alph*)}]
    \item A complete envy-free allocation of \(\widehat{T}\)
    between \(i\) and \(j\) in which each helper
    \(\ell\in\{i,j\}\) receives a bundle worth at
    least \(m_\ell\) to her.

    \item A partition of \(\widehat{T}\) into two
    bundles each worth at least \(m_i\) to \(i\),
    with \(v_j(\widehat{T})\ge 2m_j\).
\end{enumerate}

\end{enumerate}
\end{lemma}

\begin{proof}
\textup{(i)}
By the pigeonhole principle, at least one bundle is shared.
Suppose that both bundles are shared.
Then any two helpers can take the two bundles in some order,
since each helper can take at least one bundle and each
bundle has at least two possible holders.

For each helper \(r\), let \(p_r\) be the minimum value she
assigns to a bundle she can take.
Fix an unused good \(g\).
By the omission property at \(g\), we have
\(v_r(T+g)>p_r\) for some helper \(r\).
Choose an inclusion-minimal subset \(A\subseteq T+g\)
such that \(v_r(A)>p_r\) for at least one helper \(r\),
and let \(\ell\) be such a helper.
By minimality, \(\tau_r(A)\le p_r\) for every helper \(r\).

Give \(A\) to \(\ell\) and assign the original two bundles
to the other two helpers in an order in which each can take
her bundle. Both helpers cover \(A\) on deletion by minimality.
Let \(C\) be a bundle that \(\ell\) can take with
\(v_\ell(C)=p_\ell\), and let \(D\) be the other bundle.
Since
\[
    v_\ell(A)>p_\ell=v_\ell(C)
    \ge\max\{f_\ell,\tau_\ell(D)\},
\]
the resulting allocation is feasible and \(\ell\) witnesses
toward \(C\), a contradiction.

Thus, exactly one bundle, say \(\widehat{T}\), is shared.
Let \(k\) be the unique helper who can take \(B\).
Both other helpers \(i,j\) can take \(\widehat{T}\),
so \(B\) is compatible with \(\widehat{T}\).
If \(v_k(B)\ge\tau_k(T+g)\) for some unused good \(g\),
then \eqref{c:bound} with \(W=B\) and \(Z=T+g\)
implies that both \(i\) and \(j\) strictly prefer
\(\widehat{T}\) to \(T+g\).
Assigning \(B\) to \(k\) and \(\widehat{T}\) to either
\(i\) or \(j\) would therefore violate the omission property
at \(g\). This proves \eqref{core:sole}.

The bounds on \(v_i(B)\) and \(v_j(B)\) follow from the definition
of taking \(B\) against \(\widehat T\).

\textup{(ii)}
Suppose that the remaining helper values at least one
bundle at or above her floor.
She can then take her preferred bundle \(\widehat{T}\).
Thus, the other bundle \(B\), held by \(k\), is compatible
with \(\widehat{T}\).

Choose two unused goods \(g,h\) with \(v_k(h)>v_k(g)\).
Since \(v_k(B)>v_k(T)\), we have
\(v_k(B+h)>v_k(T+g)\).
Applying Lemma~\ref{c:subset} with \(P=B+h\) and \(Q=T+g\),
we obtain a compatible subset \(W\subseteq B+h\) with
\(v_k(W)\ge v_k(T+g)\), and both endpoints strictly prefer
\(\widehat{T}\) to \(T+g\).
Assigning \(W\) to \(k\) and \(\widehat{T}\) to either
endpoint violates the omission property at \(g\).

\textup{(iii)}
Suppose that (a) or (b) holds and that at least three
goods in \(R-\widehat{T}\) remain unused.
In case (a), let \(\widehat T=D+L\) be the given envy-free
division, with \(D\) assigned to \(i\) and \(L\) to \(j\).
In case (b), let \(j\) choose her preferred bundle \(L\)
from the given cut and assign the other bundle \(D\) to \(i\).
In either case, both helpers meet their respective thresholds
\(m_i,m_j\), and \(j\) does not envy \(i\).

Choose three unused goods \(u,v,w\), labeled so that
\(v\) is \(j\)'s favorite among the three and
\(v_i(u)>v_i(w)\).
Consider assigning \(D+u,L+v\) to \(i,j\), respectively.
Both helpers cover \(T+w\) in full, and \(j\) still has
no envy.
By the omission property at \(w\), \(i\) must strongly envy \(j\).
Thus,
\[
    v_i(L+v)>v_i(D+u)\ge m_i+v_i(u),
\]
giving a cut of \(\widehat{T}+u+v\) at \(m_i+v_i(u)\)
for \(i\).

We next show that
\begin{equation}\label{core:threebound}
    v_j(\widehat{T}+u+v)>2m_j+v_j(u+w).
\end{equation}
In case (b), this follows from
\(v_j(\widehat{T})\ge2m_j\) and \(v_j(v)>v_j(w)\).
In case (a), since \(v_i(D)\ge v_i(L)\), the preceding
inequality gives \(v_i(v)>v_i(u)>v_i(w)\).
Let \(t,r\) denote \(u,w\) in the order
\(v_j(t)>v_j(r)\).
With \(i,j\) holding \(D+v,L+t\), respectively, both
cover \(T+r\) in full and \(i\) has no envy.
The omission property at \(r\) therefore gives
\[
    v_j(D+v)>v_j(L+t)\ge m_j+v_j(w).
\]
Adding \(v_j(L+u)\ge m_j+v_j(u)\) yields
\eqref{core:threebound}.

Now partition \(\widehat{T}+u+v\) so as to maximize
the smaller of the two values to \(i\).
The resulting partition is balanced for \(i\), and both
bundles are worth at least \(m_i+v_i(u)\) to her.
If \(j\)'s preferred bundle is worth at least
\(m_j+v_j(w)\) to her, let her choose it.
Both helpers satisfy mutual EFX and cover \(T+w\) in full,
contradicting the omission property at \(w\).

Otherwise, by \eqref{core:threebound}, both bundles are worth
more than \(m_j+v_j(u)\) to \(j\), implying \(v_j(w)>v_j(u)\).
Give \(j\) the bundle containing \(u\), replacing \(u\)
by \(w\).
Her new bundle is worth more than \(m_j+v_j(w)\) to her,
so she does not envy \(i\).
Since \(v_i(w)<v_i(u)\), the replacement preserves
\(i\)'s EFX comparison.
Both helpers now cover \(T+u\) in full and satisfy mutual
EFX, contradicting the omission property at \(u\).
\end{proof}

\begin{overview}
\guidehead{Where to continue}
Readers following Claim~\ref{claim:existence} may now proceed
directly to Appendix~\ref{append:links}. There we verify the
omission property both for floors
\(\tau_i(S)\) and for floors \(v_i(S)\) when full coverage is
required. This is why we allowed an arbitrary \(T\) in
Definition~\ref{c:omission}.
\end{overview}

\subsection*{Part II. Additional restrictions for Claim~\ref{claim:vacancy}}
\addcontentsline{toc}{subsection}{\textbf{Part II. Additional restrictions for Claim~\ref{claim:vacancy}}}

Part~I identifies the possible holders of a given pair of bundles.
For Lemmas~\ref{lem:marks} and~\ref{lem:exchange}, we often keep
the shared bundle fixed and vary the other bundle. Can the unique
helper who can take the other bundle change? We answer this by
bounding how much each helper values \emph{all} the goods outside
the shared bundle.

\subsection{Envy and bounds on the remaining goods}\label{sec:envybounds}

We retain the assumptions of Section~\ref{sec:commoncut}. The
comparisons here do not require the omission property.
Suppose \(x\) envies \(z\) in a feasible allocation. Both can meet
their floors with \(X_z\). If we keep \(X_z\) fixed, what can the
third helper \(y\) receive from the remaining goods?

First we show that \(x\to z\) is the only envy edge. We then
use the freedom to let either \(x\) or \(z\) hold \(X_z\) to bound
how much they value the remaining goods. The key is to find a
partition of those goods into two light bundles, each worth at
least \(f_y\) to \(y\).

In the envy graph of \(X\), there is an edge \(x\to z\) if
\(v_x(X_z)>v_x(X_x)\). A \emph{source} is a helper with no incoming
edge. If a source holds \(P\) and \(h\) is unused, choose
\(W\subseteq P+h\) inclusion-minimal subject to
\(v_a(W)>v_a(X_a)\) for at least one helper \(a\).
We call \(W\) a \emph{minimal improvement} in \(P+h\).
We minimize over all three helpers before choosing the recipient.
Such a set exists because the source strictly prefers \(P+h\) to \(P\).
It contains \(h\), since nobody envies the source. Minimality gives
\[
             \tau_a(W)\le v_a(X_a)\qquad\text{for every helper }a.
\]
Thus, when a helper receives \(W\), the others can still satisfy
EFX toward her even if their utilities remain unchanged.

\begin{lemma}[Exchanges at a source]\label{c:source}
Let \(X\) be a feasible allocation.
\begin{enumerate}[label=\textup{(\roman*)},nosep]
\item The envy graph of \(X\) is acyclic.
\item Let \(P\) be a source's bundle, \(h\) an unused good, and
\(W\) a minimal improvement in \(P+h\). No other helper reachable
from the source by a directed path strictly prefers \(W\) to her
own bundle.
\item Suppose \(x\to z\) in \(X\), and let \(y\) be the remaining
helper. In any feasible allocation \(Y\) with \(Y_z=X_z\) and
\(\tau_x(Y_y)\le v_x(X_x)\), the edge \(x\to z\) persists.
\end{enumerate}
\end{lemma}

\begin{proof}
\textup{(i)} If there were a directed cycle, give each helper on
the cycle the old bundle of her successor. Every participant strictly
improves, and the collection of bundles is unchanged, so the allocation
remains feasible. Each participant now witnesses toward her former
bundle. Indeed, its value to her meets her floor and covers every other
old bundle on deletion. This is impossible.

\smallskip
\noindent\textup{(ii)} Suppose that the last helper on a path of
positive length from the source strictly prefers \(W\) to her own
bundle. Give \(W\) to that helper and give each preceding helper on
the path the old bundle of her successor. The source releases \(P\),
so the new bundles are disjoint. All helpers on the path strictly
improve, and each old utility covers \(W\) on deletion. Hence the
new allocation is feasible. The second helper on the path now
witnesses toward her former bundle, which the source holds. Her old
utility covers the third bundle on deletion, whether it is \(W\) or
an old bundle. This again contradicts the absence of witnesses.

\smallskip
\noindent\textup{(iii)} If the edge disappeared, then
\[
 v_x(Y_x)\ge v_x(Y_z)=v_x(X_z)>v_x(X_x)
        \ge\max\{f_x,\tau_x(Y_y)\}.
\]
Thus \(x\) would witness toward \(Y_z\).
\end{proof}

If a source prefers \(W\) to her own bundle, we can give it to her
while keeping every old envy edge. We exploit this by maximizing total
utility subject to retaining at least two edges. The case that needs
an exchange is when each of two sources wants the improvement formed
from the other source's bundle.

\begin{lemma}\label{c:oneedge}
Every feasible allocation has at most one envy edge.
\end{lemma}

\begin{proof}
Suppose otherwise. Among the feasible allocations with at least two
envy edges, choose one maximizing the sum of the three helpers'
utilities. There is an unused good \(h\), since there is no completion.

For any source holding \(P\), let \(W\) be a minimal improvement
in \(P+h\). If the source prefers \(W\) to \(P\), give her \(W\)
and leave both other bundles unchanged. This preserves feasibility
by minimality. All outgoing edges of the source persist by
Lemma~\ref{c:source}(iii), and the edge relation between the other
two helpers is unchanged. Since no old edge entered the source,
the new allocation still has at least two edges and has greater
total utility, a contradiction. Thus \(W\) must improve another helper.
If there were only one source, she would reach every other helper
in the acyclic graph, contradicting Lemma~\ref{c:source}(ii).

There must therefore be two sources, whom we call \(1,2\) for
this proof. Both envy helper~\(3\), since these are the only
two possible edges. For each \(i\in\{1,2\}\), write
\[
    P_i=X_i=D_i+E_i,\qquad W_i=D_i+h,
\]
where \(W_i\) is a minimal improvement in \(P_i+h\).
It cannot improve helper~\(3\) by Lemma~\ref{c:source}(ii),
so it improves only the other source \(j\).
For distinct \(i,j\in\{1,2\}\) we have
\[
 v_i(P_i)>v_i(W_i),\qquad
 v_i(W_j)>v_i(P_i)\ge v_i(P_j).
\]
The first inequality is strict by genericity, and the last holds
since \(j\) is a source. Cancelling the common goods in the comparisons
of \(P_i\) with \(W_i\) and of \(W_j\) with \(P_j\) gives
\[
                  v_i(E_i)>v_i(h)>v_i(E_j).
\]

Consider \(Y_i=D_j+E_i\) for each source \(i\). Replacing \(h\)
in \(W_j\) by \(E_i\) increases the value to \(i\) and decreases
the value to \(j\). Thus
\[
 v_i(Y_i)>v_i(W_j)>v_i(P_i),\qquad
 v_j(Y_i)<v_j(W_j)<v_j(P_j).
\]
Since \(Y_1+Y_2=P_1+P_2\) and helper~\(3\) envies neither
source, \(v_3(Y_1)+v_3(Y_2)\le 2v_3(X_3)\).
Choose \(i\) with \(v_3(Y_i)\le v_3(X_3)\).
Give \(Y_i=D_j+E_i\) to \(i\), \(W_i=D_i+h\) to \(j\),
and leave \(X_3\) with helper~\(3\).

These bundles are disjoint and both sources improve. At their old
utilities, \(j\) and \(3\) cover \(Y_i\) in full, while \(i\) and
\(3\) cover \(W_i\) on deletion by minimality. The allocation is
therefore feasible, and both edges to helper~\(3\) persist by
Lemma~\ref{c:source}(iii). This contradicts maximality.
\end{proof}

Suppose \(j\) holds \(\widehat T\) and meets her floor. Among the
remaining goods, consider two disjoint bundles \(G,L\) that \(j\)
covers on deletion. They form a \emph{common cut} if each of the
other helpers \(i,k\) can meet her floor and cover \(\widehat T\)
on deletion with either bundle. We first rule out a common cut.
Then, when \(k\) can take either bundle, we give a condition that
identifies which one falls short for \(i\).

\begin{lemma}[Two alternatives to a fixed bundle]\label{core:cut}
Let \(i,j,k\) be distinct helpers and let \(\widehat T,G,L\)
be pairwise disjoint bundles in \(M-S\). They need not exhaust
\(M-S\). With \(d_\ell=\max\{f_\ell,\tau_\ell(\widehat T)\}\),
suppose that
\begin{equation}\label{core:cuthyp}
    v_j(\widehat{T})\ge
    \max\{f_j,\tau_j(G),\tau_j(L)\},
    \qquad
    \min\{v_k(G),v_k(L)\}\ge d_k.
\end{equation}
Then the following statements hold.
\begin{enumerate}[label=\textup{(\roman*)},nosep]
    \item \(\min\{v_i(G),v_i(L)\}<d_i\).

    \item If, in addition, \(v_i(\widehat{T})\ge f_i\)
    and \(v_k(L)\ge\tau_k(G)\), then \(v_i(G)<d_i\).
\end{enumerate}
\end{lemma}

\begin{proof}
\textup{(i)} Suppose \(v_i(G),v_i(L)\ge d_i\).
Temporarily take \(G\) as the fixed bundle, with endpoints \(i,k\).
Each meets her floor with \(G\) and covers \(\widehat T\) on
deletion. By \eqref{core:cuthyp}, helper \(j\) meets her floor
with \(\widehat T\) and covers \(G\) on deletion. Thus
\(\widehat T\) is compatible with \(G\).
Since \(v_j(\widehat T)\ge\tau_j(L)\), Lemma~\ref{c:cap} gives
\(v_i(L)<v_i(G)\). Interchanging \(G,L\) in the same argument
gives \(v_i(G)<v_i(L)\), a contradiction.

\smallskip
\noindent\textup{(ii)} Assume the additional hypotheses and suppose
\(v_i(G)\ge d_i\). By part~\textup{(i)}, \(v_i(L)<d_i\).
Give \(G,\widehat T,L\) to \(i,j,k\), respectively.
Helper \(i\) prefers \(G\) to \(L\) and covers \(\widehat T\)
on deletion. Helper \(j\) covers both other bundles on deletion
by \eqref{core:cuthyp}. Helper \(k\) covers both on deletion
since \(v_k(L)\ge\max\{d_k,\tau_k(G)\}\).
All three meet their floors, so this allocation is feasible.

Now \(v_i(\widehat T)\ge f_i\) and \(v_k(G)\ge f_k\).
By Observation~\ref{c:noenvy}, each of \(i,k\) must envy some helper.
This contradicts Lemma~\ref{c:oneedge}.
\end{proof}

Now let \(i,j\) be the endpoints at \(\widehat T\), with \(k\)
the remaining helper, and use \(V,s_\ell,d_\ell\) as in
Section~\ref{sec:commoncut}. We would like to apply
Lemma~\ref{core:cut}(ii) twice, once with each endpoint holding
\(\widehat T\). The next lemma shows that we can do so even if
we initially know only that one alternative contains a compatible
subset.

\begin{lemma}[One-sided comparison with a compatible subset]\label{c:comparison}
Let \(P,Q\subseteq V\) be disjoint with \(v_k(P),v_k(Q)\ge d_k\).
Suppose at least one of \(P,Q\) contains a subset compatible with
\(\widehat T\). If \(v_k(Q)\ge\tau_k(P)\), then
\[
                  v_i(P)<d_i,\qquad v_j(P)<d_j.
\]
\end{lemma}

\begin{proof}
First find a compatible \(W\subseteq Q\) worth at least
\(\min\{v_k(P),v_k(Q)\}\) to \(k\). If \(v_k(Q)\ge v_k(P)\),
Lemma~\ref{c:subset} gives such a \(W\) directly. Otherwise the
same lemma gives \(v_i(Q)<s_i\) and \(v_j(Q)<s_j\), so \(Q\)
itself is light and we can take \(W=Q\).

Since both \(v_k(P)\) and \(v_k(Q)\) are at least \(\tau_k(P)\),
we have \(v_k(W)\ge\tau_k(P)\). Lemma~\ref{c:cap} now gives
\(v_i(P)<s_i\) and \(v_j(P)<s_j\). Thus both \(P\) and \(W\)
are light, and each is worth at least \(d_k\) to \(k\).
Apply Lemma~\ref{core:cut}(ii) with \(G=P\) and \(L=W\).
With \(j\) holding \(\widehat T\) we obtain \(v_i(P)<d_i\).
With \(i\) holding \(\widehat T\) we obtain \(v_j(P)<d_j\).
\end{proof}

Suppose \(k\) can divide \(V\) into two bundles each worth at
least \(d_k\) to her, one of them light. We can maximize the smaller
value to find a partition in which each bundle covers the other
on deletion for \(k\). We can then apply Lemma~\ref{c:comparison}
in both directions to bound the value of all of \(V\) to the endpoints.

\begin{lemma}[A light bundle]\label{core:light}
Let \(i,j\) be the endpoints at \(\widehat{T}\), and let
\(k\) be the remaining helper. Suppose \(L\subseteq V\)
is light and
\(\min\{v_k(L),v_k(V-L)\}\ge d_k\).
Then the following statements hold.

\begin{enumerate}[label=\textup{(\roman*)}]
    \item There exists a partition \(V=P+Q\) into two
    light bundles that is balanced for \(k\) and satisfies
    \[
        \min\{v_k(P),v_k(Q)\}
        \ge \min\{v_k(L),v_k(V-L)\}.
    \]
    In any such partition, each endpoint
    \(\ell\in\{i,j\}\) satisfies
    \(\max\{v_\ell(P),v_\ell(Q)\}<d_\ell\).
    In particular,
    \begin{equation}\label{core:totals}
        v_i(V)<2d_i,\qquad v_j(V)<2d_j.
    \end{equation}

    \item For any \(G\subseteq V-L\) satisfying
    \(v_k(L)\ge\tau_k(G)\), we have
    \(v_i(G)<s_i\) and \(v_j(G)<s_j\).
    If, in addition, \(v_k(G)\ge d_k\), then
    \begin{equation}\label{core:lightbound}
        v_i(G)<d_i,\qquad v_j(G)<d_j.
    \end{equation}
\end{enumerate}
\end{lemma}

\begin{proof}
\textup{(i)} Among partitions of \(V\) into two bundles each worth
at least \(d_k\) to \(k\), at least one of which is light, choose
one maximizing the smaller value to \(k\). The partition \(L,V-L\)
is admissible, so the required lower bound on the smaller value
holds. Name the chosen bundles \(P,Q\) so that \(v_k(P)>v_k(Q)\).
Strict inequality follows from genericity since both bundles are
nonempty and disjoint.

At least one of \(P,Q\) is compatible. Lemma~\ref{c:subset} gives
\(v_i(Q)<s_i\), \(v_j(Q)<s_j\), and a compatible \(W\subseteq P\)
with \(v_k(W)\ge v_k(Q)\). Thus \(Q\) is light, and genericity
gives \(v_k(W)>v_k(Q)\).
No proper subset of \(P\) can be compatible and worth more than
\(Q\) to \(k\). Indeed, if \(H\) were such a subset, then
\(H,Q+(P-H)\) would be an admissible partition with a strictly
larger minimum, since \(H\) is light and \(v_k(P-H)>0\).
Hence \(W=P\), so \(P\) is light as well.

If some deletion of \(P\) were worth more than \(Q\) to \(k\),
it would itself be compatible, since every subset of a light
bundle is light. This is impossible by the preceding argument.
Thus \(v_k(Q)\ge\tau_k(P)\), while \(v_k(P)\ge\tau_k(Q)\)
holds by the choice of names. This proves the existence of a
balanced partition.

In any partition as in part~\textup{(i)}, both bundles are
compatible and each covers the other on deletion for \(k\).
Applying Lemma~\ref{c:comparison} in both directions gives
\(v_\ell(P),v_\ell(Q)<d_\ell\) for each \(\ell=i,j\).
Adding the two inequalities gives \eqref{core:totals}.

\smallskip
\noindent\textup{(ii)} The bundle \(L\) is compatible. With
\(W=L\) and \(Z=G\), Lemma~\ref{c:cap} gives \(v_i(G)<s_i\)
and \(v_j(G)<s_j\). If \(v_k(G)\ge d_k\), apply
Lemma~\ref{c:comparison} with \(P=G\) and \(Q=L\) to obtain
\eqref{core:lightbound}.
\end{proof}

We can now obtain the promised bounds at an envy edge. The key
is to keep the bundles of \(y,z\) fixed and give \(x\) the best
bundle she can receive while still envying \(z\).
A minimal improvement formed from \(x\)'s bundle must then
benefit \(y\). This produces the light bundle needed for
Lemma~\ref{core:light}.

\begin{lemma}[Bounds at an envy edge]\label{c:envy}
Suppose \(x\) envies \(z\) in a feasible allocation \(X\). Let
\(B=X_z\) and let \(y\) be the remaining helper. Then
\begin{equation}\label{c:envyprices}
\begin{aligned}
 v_y(B)&<f_y, & v_y((M-S)-B)&>2v_y(X_y),\\
 v_\ell((M-S)-B)&<2\max\{f_\ell,\tau_\ell(B)\}
     &&(\ell=x,z).
\end{aligned}
\end{equation}
\end{lemma}

\begin{proof}
By Lemma~\ref{c:oneedge}, \(y\) envies nobody. Thus
\(v_y(B)<f_y\) by Observation~\ref{c:noenvy}.
Take \(\widehat T=B\) with endpoints \(x,z\), so
\(V=(M-S)-B\) and \(d_y=f_y\).

Among feasible allocations retaining the edge \(x\to z\) and
keeping \(X_y,B\) with \(y,z\), respectively, maximize the utility
of \(x\). Write \(P\) for her resulting bundle.
There is an unused good \(h\), since there is no completion.
By Lemma~\ref{c:oneedge}, \(x\) is a source in this allocation.
Choose a minimal improvement \(W\) in \(P+h\).

Helper \(z\) cannot improve by taking \(W\), by
Lemma~\ref{c:source}(ii). Neither can \(x\), since giving her
\(W\) in that case would preserve feasibility by minimality and
retain the edge by Lemma~\ref{c:source}(iii), contradicting our
choice of \(P\). Thus \(v_y(W)>v_y(X_y)\). Since \(V-W\)
contains \(X_y\), we obtain
\[
    v_y(V)\ge v_y(W)+v_y(X_y)>2v_y(X_y).
\]
Finally, minimality gives \(\tau_x(W)\le v_x(P)<v_x(B)\)
and \(\tau_z(W)\le v_z(B)\). Hence \(W\) is light, and
both \(W\) and \(V-W\) are worth at least \(d_y=f_y\) to \(y\).
Lemma~\ref{core:light}(i) with \(L=W\) gives the remaining
bounds in \eqref{c:envyprices}.
\end{proof}

\subsection{Identifying a helper from the shared bundle}\label{sec:sharedtotals}

Return to the setting of Lemma~\ref{core:unused}(i), including
the omission property. The pair \(\widehat T,B\) determines a
unique helper \(k\) who can take \(B\). We show that even if
\(B\) changes, the shared bundle \(\widehat T\) alone identifies
\(k\), provided the hypotheses of that lemma continue to hold.
The distinguishing feature is that only \(k\) values the goods
outside \(\widehat T\) at more than twice her threshold.

\begin{lemma}[Values outside a shared bundle]\label{c:sharedtotals}
Under the hypotheses of Lemma~\ref{core:unused}(i), use its
notation \(\widehat T,B,i,j,k\), and put
\(R=M\setminus(S\cup T)\).
With \(s_\ell,d_\ell,V\) as in Section~\ref{sec:commoncut} for
the fixed bundle \(\widehat T\), we have
\begin{equation}\label{core:identity}
\begin{aligned}
    v_\ell(B)&<d_\ell,\qquad v_\ell(V)<2d_\ell
        &&(\ell=i,j),\\
    v_k(V)&>2v_k(B)\ge 2d_k.
\end{aligned}
\end{equation}
In particular, with \(S,T\) and the floors fixed, the identity
of \(k\) depends only on \(\widehat T\).

Finally, let \(F=R-\widehat{T}\) denote the set of
goods outside \(S\), \(T\), and \(\widehat{T}\).
Thus, \(V=F+T\).
If \(H\subsetneq F\) is inclusion-minimal subject to
\(v_i(H)\ge d_i\) or \(v_j(H)\ge d_j\), then
\begin{equation}\label{core:proper}
    v_k(H)<d_k.
\end{equation}
Moreover, if \(v_k(\widehat{T})\ge f_k\), then
\begin{equation}\label{core:properall}
    \tau_i(F)<d_i,\qquad \tau_j(F)<d_j.
\end{equation}
\end{lemma}

\begin{proof}
The inequalities \(v_i(B)<d_i\) and \(v_j(B)<d_j\) follow from
Lemma~\ref{core:unused}(i). Fix any unused good \(g\).
By \eqref{core:sole},
\[
    v_k(V-B)\ge v_k(T+g)>v_k(B)\ge d_k.
\]
In particular, \(v_k(V)>2v_k(B)\).
Since \(B\) is compatible with \(\widehat T\), it is light.
Applying Lemma~\ref{core:light} with \(L=B\) gives
the remaining bounds in \eqref{core:identity}.
Thus, \(k\) is the unique helper \(\ell\) satisfying
\(v_\ell(V)>2d_\ell\).

For \(H\) as in \eqref{core:proper}, minimality ensures
that both \(i\) and \(j\) can take \(\widehat{T}\)
against \(H\), while at least one of them can take \(H\).
Since \(H\subsetneq F\), at least one good remains unused.
Suppose \(v_k(H)\ge d_k\), so that \(k\) can also take \(H\).
Give \(H\) to \(k\) and \(\widehat T\) to one of the endpoints.
The remaining helper can take \(\widehat T\), yet both bundles are
shared. This contradicts Lemma~\ref{core:unused}(i) and proves
\eqref{core:proper}.

Finally, suppose that \(v_k(\widehat{T})\ge f_k\).
If either inequality in \eqref{core:properall} failed,
some deletion of \(F\) would contain a minimal subset
\(H\) as above.
Since \(\tau_k(H)\le v_k(H)<d_k<s_k\),
helper \(k\) can take \(\widehat{T}\) against \(H\).
Now give \(H\) to an endpoint who can take it and
\(\widehat T\) to the other endpoint. Since \(k\) can take
\(\widehat T\), the hypotheses of Lemma~\ref{core:unused}(i)
again hold, with at least one unused good. We have just proved
\eqref{core:identity} for every such pair. Since \(V\) and all
thresholds \(d_\ell\) are unchanged, the unique helper who can
take \(H\) must be \(k\). This contradicts \eqref{core:proper}.

\end{proof}

\subsection{Balancing while keeping some goods fixed}\label{sec:balancefixed}

In Lemma~\ref{core:light} we could repartition all the goods
outside the fixed bundle. In the exchanges below we must
sometimes keep \(U\) on one side
and \(V\) on the other. Starting from \(U,V+E\), we can transfer
only goods in \(E\). Our aim is to make the first bundle cover
the second on deletion without moving any good of \(V\).

Let \(r\) be the amount by which agent \(i\) values \(V+E\)
more than \(U\). Moving a good worth at least \(r\) from the
larger bundle to the smaller cannot narrow this gap.
If every good in \(V\) is this valuable,
keeping \(V\) fixed does not obstruct the desired comparison.
The same condition on \(U\) gives the reverse comparison as well.

\begin{lemma}[Balancing with fixed goods]\label{core:fixedcut}
Fix an agent \(i\) and let \(U,V,E\) be pairwise disjoint
bundles. Suppose that \(v_i(U)<\tau_i(V+E)\), and let
\[
    r=v_i(V+E)-v_i(U).
\]
Assume that \(v_i(g)\ge r\) for every \(g\in V\).

Choose \(Z\subseteq E\) minimizing
\(\lvert 2v_i(Z)-r\rvert\), and let
\(A=U+Z\) and \(B=(V+E)-Z\).
Then
\[
    0<v_i(Z)\le v_i(Z)+\tau_i(Z)<r,
\]
and
\[
    v_i(A)>\tau_i(B)
    \qquad\text{and}\qquad
    v_i(B)>v_i(U).
\]
If, in addition, \(v_i(g)\ge r\) for every \(g\in U\),
then \(A\) and \(B\) are balanced for agent \(i\).
\end{lemma}

\begin{proof}
Since \(v_i(U)<\tau_i(V+E)\), there exists a good
\(g\in V+E\) such that \(v_i(V+E-g)>v_i(U)\).
Equivalently, \(v_i(g)<r\). By assumption, every good in
\(V\) is worth at least \(r\), so \(g\in E\).

By the choice of \(Z\) and the positivity of item values,
\[
    |2v_i(Z)-r|
    \le |2v_i(g)-r|<r.
\]
It follows that \(0<v_i(Z)<r\). In particular,
\(v_i(B)=v_i(V+E)-v_i(Z)>v_i(U)\).

The resulting gap
\(\delta=|v_i(A)-v_i(B)|=|2v_i(Z)-r|<r\)
is the smallest possible over all redistributions of \(E\).
Suppose that deleting \(g\) from one bundle leaves it worth
more than the other. Then \(0<v_i(g)<\delta\), so \(g\)
cannot be a fixed good worth at least \(r\). Nor can it belong
to \(E\), since moving it to the other bundle would reduce the
gap to \(|\delta-2v_i(g)|<\delta\).

Both bundles are nonempty, so genericity excludes equality
after any deletion. Every good in \(B\) belongs to \(E\) or
\(V\), hence \(v_i(A)>\tau_i(B)\). If every good in \(U\)
is also worth at least \(r\), the same argument gives
\(v_i(B)>\tau_i(A)\).

Finally, take a cheapest good \(p\) in \(Z\) for agent \(i\).
The same argument applies to \(p\), since it is movable. Thus
\[
    v_i(U)+\tau_i(Z)
    =v_i(A-p)
    <v_i(B)
    =v_i(U)+r-v_i(Z).
\]
Rearranging yields \(v_i(Z)+\tau_i(Z)<r\), as desired.
\end{proof}

\subsection{Splitting the unused goods at an envy edge}
\label{comb:spares}

Suppose \(i\) envies \(x\) in a feasible partial allocation \(X\)
of \(M-S\). We might try to reduce this envy by giving \(i\) some
of the unused goods \(U\). Which subsets \(H\subseteq U\) would
the third helper \(j\) value highly enough to put \(X_i+H\) above
her floor? We use the assumptions of Section~\ref{sec:commoncut}
and do not require the omission property.

The answer has a simple form. There is a nonempty set \(E\) of
goods that \(H\) must contain, and \(E\) alone suffices. The key
is that whenever \(j\) values \(X_i+H\) above her floor, she prefers
it even to \(X_j+(U-H)\). Lemma~\ref{comb:gap} explains why such
a comparison forces a set of required goods. In applying it, think
of \(u,\xi,v\) as \(v_j(X_i),f_j,v_j(X_j)\), respectively.

\begin{lemma}[A threshold for subsets]\label{comb:gap}
Let \(w\) be a positive additive valuation on a finite
set \(Z\), and let \(u<\xi<v\).
Suppose that \(u+w(Z)>\xi\) and that, for every
\(H\subseteq Z\),
\[
    u+w(H)>\xi
    \quad\Longrightarrow\quad
    u+w(H)>v+w(Z-H).
\]
Define \(\sigma=u+w(Z)-v\) and
\(E=\{z\in Z:2w(z)>\sigma\}\).
Then \(\sigma>0\), \(E\ne\varnothing\), and
\(2w(Z-E)<\sigma\).
Moreover, for every partition \(Z=H+G\),
\[
    u+w(H)>\xi
    \quad\Longleftrightarrow\quad
    2w(G)<\sigma
    \quad\Longleftrightarrow\quad
    E\subseteq H.
\]
\end{lemma}

\begin{proof}
Taking \(H=Z\) gives \(\sigma>0\). Fix a partition \(Z=H+G\).
If \(u+w(H)>\xi\), the hypothesis gives
\(2w(G)<\sigma\).
Otherwise, \(w(G)\ge\sigma+v-\xi>\sigma\).
Thus, no subset of \(Z\) has value in
\([\sigma/2,\sigma]\).

Every good outside \(E\) is worth less than \(\sigma/2\).
Hence \(w(Z-E)<\sigma/2\), since otherwise, adding these
goods one at a time, the first partial sum reaching
\(\sigma/2\) would lie in \([\sigma/2,\sigma]\).
Consequently, \(2w(G)<\sigma\) if and only if
\(G\cap E=\varnothing\), or equivalently, \(E\subseteq H\).
Finally, \(E\ne\varnothing\) since \(w(Z)>\sigma\).
\end{proof}

With \(X_x\) fixed, giving \(H\) to \(i\) changes the bundle that
\(j\) must cover. We compare it with the most \(j\) could obtain
by adding the remaining goods to her own bundle.

\begin{lemma}[The required subset at an envy edge]
\label{comb:split}
Let \(X\) be a feasible partial allocation with envy edge \(i\to x\),
remaining helper \(j\), and unused goods \(U\). Define
\[
    d_\ell=\max\{f_\ell,\tau_\ell(X_x)\},\quad
    \sigma=v_j(X_i+U)-v_j(X_j),\quad
    E=\{z\in U:2v_j(z)>\sigma\}.
\]
Then \(\sigma>0\), \(E\ne\varnothing\), and
\(2v_j(U-E)<\sigma\).

For every partition \(U=H+G\), let \(P=X_i+H\) and
\(Q=X_j+G\). Then
\[
    v_j(P)>f_j
    \quad\Longleftrightarrow\quad
    E\subseteq H.
\]
Moreover, the following properties hold.
\begin{enumerate}[label=\textup{(\roman*)}]
    \item If \(E\subseteq H\), then
    \begin{equation}\label{comb:yes}
        \tau_j(P)>v_j(Q),\qquad
        v_\ell(Q)<d_\ell\quad(\ell=x,i).
    \end{equation}

    \item If \(E\nsubseteq H\), then
    \begin{equation}\label{comb:no}
        \tau_x(Q)>v_x(X_x),\qquad
        v_x(P)<f_x,\qquad
        v_i(P)<v_i(X_x).
    \end{equation}
    In particular, assigning \(H\) to \(i\) and leaving
    \(G\) unused preserves feasibility and the envy
    edge \(i\to x\).
\end{enumerate}

Finally, let \(p\) be the cheapest good in \(X_i\)
according to \(j\). Then
\begin{equation}\label{comb:delete}
    v_j(X_i-p+E)>v_j(X_j+U-E),\qquad
    v_j(e)>\sigma+v_j(X_j)-f_j\quad(e\in E).
\end{equation}
\end{lemma}

\begin{proof}
Let \(V=(M-S)-X_x=X_i+X_j+U\). By Lemma~\ref{c:oneedge}
and Observation~\ref{c:noenvy}, \(v_j(X_i),v_j(X_x)<f_j\).
Apply Lemma~\ref{c:envy} to \(i\to x\). Since \(v_j(V)>2v_j(X_j)\)
and \(v_i(V)<2d_i\le 2v_i(X_i)\), we have
\[
    v_j(X_i+U)>v_j(X_j),\qquad v_i(X_j+U)<v_i(X_i).
\]

Fix a partition \(U=H+G\).
Suppose first that \(v_j(P)>f_j\).
With \(X_x\) as the fixed bundle and \(x,i\) as its
endpoints, \(X_j\) is compatible with \(X_x\) by
feasibility and the envy edge \(i\to x\).
Moreover, \(d_j=f_j\).
Thus, both \(P\) and \(Q\) meet the threshold \(d_j\),
and \(Q\) contains the compatible subset \(X_j\).
Since \(v_i(P)\ge d_i\), Lemma~\ref{c:comparison}
implies \(\tau_j(P)>v_j(Q)\) by contraposition.
In particular \(v_j(P)>v_j(Q)\ge\tau_j(Q)\). Interchanging
\(P\) and \(Q\) in the same lemma gives the other bounds
in \eqref{comb:yes}.

We have proved that \(v_j(P)>f_j\) implies \(v_j(P)>v_j(Q)\).
Since \(v_j(X_i)<f_j<v_j(X_j)\), Lemma~\ref{comb:gap} with
\(Z=U\), \(w=v_j\) and \((u,\xi,v)=(v_j(X_i),f_j,v_j(X_j))\)
now gives the assertions about \(\sigma,E\) and the equivalence
\(v_j(P)>f_j\) if and only if \(E\subseteq H\).

Now suppose that \(E\nsubseteq H\).
By unattainability, \(v_j(P)<f_j<v_j(Q)\).
Hence \(v_j(Q)>v_j(V)/2\).
If we gave \(G\) to \(j\) alone, the edge \(i\to x\) would
persist. Feasibility would then imply \(v_j(V)>2v_j(Q)\)
by \eqref{c:envyprices}, a contradiction.
Since \(v_i(Q)\le v_i(X_j+U)<v_i(X_i)\),
only \(x\) can strongly envy \(Q\).
Thus, \(\tau_x(Q)>v_x(X_x)\), which together with
\(v_x(V)<2d_x\le2v_x(X_x)\) gives \(v_x(P)<v_x(X_x)\).

Instead give \(H\) to \(i\) alone. Neither \(x\) nor \(j\)
envies \(P\), since \(v_x(P)<v_x(X_x)\) and \(v_j(P)<f_j\).
The allocation is therefore feasible. Helper \(i\) must still
envy \(x\), since otherwise \(v_i(P)\ge v_i(X_x)>v_i(X_i)\)
would imply that \(i\) witnesses toward \(X_x\).
Observation~\ref{c:noenvy} now gives \(v_x(P)<f_x\), proving
\eqref{comb:no}.

Finally, for every \(e\in E\), taking \(H=U-e\) gives
\(v_j(X_i+U-e)<f_j\), or equivalently,
\(v_j(e)>\sigma+v_j(X_j)-f_j\).
Applying \eqref{comb:yes} with \(H=E\), we obtain
\(\tau_j(X_i+E)>v_j(X_j+U-E)\).
The deletion attaining \(\tau_j(X_i+E)\) cannot remove
any \(e\in E\), since \(v_j(X_i+U-e)<f_j\).
It must therefore remove \(p\), proving
\eqref{comb:delete}.
\end{proof}

\subsection{Comparisons at a shared bundle}\label{sec:shared}

This is the first step that uses Proposition~\ref{prop:physical}.
We return to the critical bundle \(T\) and consider any high
bundle \(S\) satisfying \textup{(a)} and \textup{(b)} of
Claim~\ref{claim:existence}. Both inactive helpers may be able to take
the same bundle. We study how changing the spare good or transferring
goods from \(T\) affects the possible holders of the other bundle.

In some exchanges we keep the critical bundle \(T\) fixed but
replace \(S\) by a different high bundle. When doing so we must
recompute the floors. In particular, the identity of the active
helper need not be preserved. The following observation records
what can still be used. This is where we need the activity bound
proved using Part~I.

\begin{observation}\label{c:changed}
Let \(A\) be high. Consider the helpers on \(M-A\) at floors
\(f_\ell'=\tau_\ell(A)\).
\begin{enumerate}[label=\textup{(\roman*)},nosep]
\item The assumptions of Section~\ref{sec:commoncut} hold with
\(A\) in place of \(S\). If \(A\) is disjoint from the critical
bundle \(T\), the omission property of Definition~\ref{c:omission}
also holds.
\item If \(A\) and \(T\) are jointly-vacant, at most one helper
\(\ell\) satisfies \(v_\ell(T)>f_\ell'\).
\end{enumerate}
\end{observation}
\begin{proof}
Proposition~\ref{main:price}(ii) gives the assumptions in
\textup{(i)} for every high \(A\). When \(A\cap T=\varnothing\),
the omission property follows by the argument after
Definition~\ref{c:omission}, since \(A\) and \(T+g\) are both
high for every \(g\in M\setminus(A\cup T)\).
For \textup{(ii)}, apply Lemma~\ref{lem:links}(iii) to \(A,T\).
\end{proof}

We now return to \(S,T\) and the unique active
helper~\(1\) as in Proposition~\ref{prop:physical}.
Consider the three helpers on \(M-S\) with utility floors
\(f_\ell=\tau_\ell(S)\).
The assumptions of Section~\ref{sec:commoncut} hold by
Proposition~\ref{main:price}(ii), and the omission property
holds by Proposition~\ref{prop:physical}(i).

Throughout this subsection, fix a partition
\(M\setminus(S\cup T)=P_1+P_2+h\), where \(h\) is a
spare good.
Suppose that helper~\(1\) can take \(P_1\) against \(P_2\)
and strictly prefers \(P_1\) to \(T\), while both inactive
helpers can take \(P_2\) against \(P_1\).
Thus, \(P_2\) is a shared bundle with the two inactive
helpers as its endpoints. We denote them by \(i,j\) in either order.
We impose no additional EFX requirements toward \(S+h\).

Let \(F=P_1+h\).
Following the notation of Section~\ref{sec:commoncut},
with \(P_2\) as the fixed bundle, write
\[
    s_\ell=v_\ell(P_2),\qquad
    d_\ell=\max\{f_\ell,\tau_\ell(P_2)\}
    \quad(\ell=1,2,3).
\]
By genericity and unattainability, \(v_1(P_1)>d_1\)
and \(s_\ell>d_\ell\) for each endpoint \(\ell\).
Applying Lemma~\ref{c:sharedtotals} with
\(\widehat{T}=P_2\), \(B=P_1\), and \(h\) unused, we obtain
\begin{equation}\label{shared:totals}
    v_\ell(F+T)<2d_\ell,\qquad v_\ell(P_1)<d_\ell
    \quad(\ell=i,j).
\end{equation}

Keeping \(P_2\) fixed, we may choose any good \(z\in F\)
as the new spare good, leaving \(F-z\) as the other bundle.
The next two lemmas show that at most one helper can take
\(F-z\) against \(P_2\), and identify which helper must
strongly envy \(T+z\) in each case.
The third lemma investigates how these valuation bounds
are affected by transferring goods from \(T\).

We first consider the case in which the active helper
can still take \(F-z\) against \(P_2\).

\begin{lemma}[The active helper's deletion bound]
\label{main:activecheck}
Let \(z\in F\) and \(H=F-z\).
If \(v_1(H)>d_1\), then
\begin{equation}\label{s:acap}
    v_i(H)<d_i,\qquad v_j(H)<d_j,\qquad
    v_1(H)<\tau_1(T+z).
\end{equation}
Consequently, for every \(z\in F\),
\[
    v_1(F-z)<\max\{d_1,v_1(T+z)\}.
\]
If \(p\) is the cheapest good in \(F\) according to helper~\(1\), then
\[
    \tau_1(T+p)>v_1(F-p)\ge v_1(P_1).
\]
\end{lemma}

\begin{proof}
Suppose that \(v_1(H)>d_1\).
Observe that every subset \(W\subseteq H\) compatible
with \(P_2\) satisfies \(v_1(W)<\tau_1(T+z)\),
by applying \eqref{core:sole} to \(P_2,W\) with \(z\)
unused.

If \(v_1(P_2)>f_1\), the two endpoint bounds in
\eqref{s:acap} follow directly from \eqref{core:properall}.

Otherwise, \(v_1(P_2)<f_1\) and \(d_1=f_1\).
Since \(v_1(T)>f_1\) and both endpoints value \(T\)
below their respective floors, \(T\) is compatible
with \(P_2\).
If \(v_1(H)\ge v_1(T+z)\), Lemma~\ref{c:subset}
applied to \(H,T+z\) gives a compatible subset
\(W\subseteq H\) with \(v_1(W)\ge v_1(T+z)\),
contradicting the above observation.
Thus, \(v_1(H)<v_1(T+z)\).
Applying Lemma~\ref{c:comparison} to \(H,T+z\),
using the compatible subset \(T\) of \(T+z\),
gives both endpoint bounds.

In either case, \(H\) is compatible with \(P_2\).
Taking \(W=H\) in the above observation proves
the last inequality in \eqref{s:acap}.
The remaining assertions follow from \(v_1(F-z)\ne d_1\)
and \(v_1(F-p)\ge v_1(F-h)=v_1(P_1)>d_1\).
\end{proof}

We next consider the case in which an inactive helper
\(i\) can take \(F-z\), and show that the other endpoint
\(j\), upon receiving \(P_2\), must strongly envy \(T+z\).

\begin{lemma}[The endpoints' deletion bounds]
\label{main:endpointcheck}
For either endpoint \(i\), we have
\begin{equation}\label{s:capbounds}
    \tau_i(F)<s_i,\qquad
    \max\{\tau_i(F),\tau_i(P_2)\}>v_i(S).
\end{equation}
Moreover, if \(H=F-z\) for some \(z\in F\) and
\(v_i(H)>d_i\), then
\begin{equation}\label{s:sidecaps}
    \max\{v_1(P_2),v_1(H)\}<f_1,\qquad
    v_j(H)<f_j,\qquad
    \tau_j(T+z)>s_j.
\end{equation}
\end{lemma}

\begin{proof}
Suppose that \(v_i(H)>d_i\).
By \eqref{core:properall}, we must have
\(v_1(P_2)<f_1\), so \(d_1=f_1\).
Lemma~\ref{main:activecheck} and unattainability then
give \(v_1(H)<f_1\).

As in the preceding proof, \(T\) is compatible with
\(P_2\). Since \(v_1(T)>\tau_1(H)\),
Lemma~\ref{c:cap} gives \(v_i(H)<s_i\) and \(v_j(H)<s_j\).

Thus, assigning \(T,H,P_2\) to helpers \(1,i,j\),
respectively, gives a feasible partial allocation.
Since \(j\) has no envy, the absence of a witness
implies \(v_j(H)<f_j\).
Moreover, since \(H+(T+z)=F+T\), \eqref{shared:totals}
gives \(v_i(T+z)<d_i<v_i(H)\).
Applying the omission property at \(z\) to helpers \(i,j\)
holding \(H,P_2\), respectively, yields
\(\tau_j(T+z)>s_j\).
This proves \eqref{s:sidecaps}.

We have shown that every deletion \(H\) of \(F\)
satisfies \(v_i(H)<s_i\), since \(d_i<s_i\).
Hence \(\tau_i(F)<s_i\) for either endpoint \(i\).
Consequently, \(F,P_2\) form a support for helper~\(1\)
and either endpoint.
Assigning \(P_2\) to \(j\) and applying the support bound
\eqref{eqn:support} to the remaining helper \(i\)
gives the second inequality in \eqref{s:capbounds}.
\end{proof}

Finally, we investigate how much of \(T\) can be added
to a bundle \(H\subsetneq F\) while preserving \(i\)
as its only possible holder.

\begin{lemma}[Adding goods from \(T\)]
\label{main:addfromT}
Let \(i\) be either endpoint and let \(H\subsetneq F\)
satisfy \(v_i(H)>d_i\).
Then
\begin{equation}\label{s:addbound}
    v_i(H+Z)<s_i,\qquad
    v_j(H+Z)<f_j,\qquad
    v_1(H+Z)<f_1
\end{equation}
for every \(Z\subseteq T\) satisfying
\begin{equation}\label{s:smallz}
    v_1(Z)<v_1(T)-f_1.
\end{equation}
\end{lemma}

\begin{proof}
Choose any \(z\in F-H\).
Since \(v_i(F-z)\ge v_i(H)>d_i\),
Lemma~\ref{main:endpointcheck} gives
\(v_1(P_2)<f_1\) and \(v_1(H)\le v_1(F-z)<f_1\).

Let \(G=H+Z\) and \(L=(T-Z)+(F-H)\).
By \eqref{s:smallz}, \(v_1(T-Z)>f_1>v_1(H)\).
Together with \(v_1(F)>v_1(T)\), this gives
\[
    v_1(G)<v_1(T)<v_1(F)<v_1(L).
\]

The subset \(T-Z\) of \(L\) is compatible with \(P_2\),
since \(v_1(T-Z)>f_1=d_1\) and both endpoints value
\(T\) below their respective floors.
If \(v_1(G)>f_1\), Lemma~\ref{c:comparison} applied
to \(G,L\) gives \(v_i(G)<d_i\), contradicting
\(v_i(G)\ge v_i(H)>d_i\).
Thus, \(v_1(G)<f_1\).

Applying Lemma~\ref{c:cap} with \(W=T-Z\) gives
\(v_i(G)<s_i\) and \(v_j(G)<s_j\).
Consequently, assigning \(T-Z,G,P_2\) to helpers
\(1,i,j\), respectively, gives a feasible partial
allocation in which \(j\) has no envy.
The absence of a witness implies \(v_j(G)<f_j\),
completing the proof.
\end{proof}

\subsection{Enlarging a shared bundle}\label{sec:enlarge}

In Lemma~\ref{main:addfromT} we added goods from \(T\) to a
subset of \(P_1+h\). What happens if we instead add those goods
and \(h\) to the shared bundle \(P_2\)? In Appendix~\ref{append:marks}
we need to know whether this enlarged bundle could meet helper~\(1\)'s
floor or be high for agent~\(4\).

We will answer both questions by finding a subset of the remaining
goods that an endpoint prefers to the enlarged bundle, but that
helper~\(1\) values below her floor. This leaves enough for
helper~\(1\) to take the rest. We state the three-helper result
first and defer its proof until after the application.

Write \(\Omega=M-S\). For the general result only, number the two
possible holders of \(A\subseteq\Omega\) as \(1,2\) and the remaining
helper as \(3\), relabeling valuations and floors accordingly. Put
\(Y=\Omega-A\) and, for \(i=1,2\), write
\[
    s_i=v_i(A),\qquad p_i=\max\{f_i,\tau_i(A)\}.
\]

\begin{definition}[Trigger]\label{c:trigger}
For \(i\in\{1,2\}\), a \emph{trigger for \(A\) and helper \(i\)}
is a bundle \(W\subseteq Y\) such that
\(v_i(W)>s_i\) and \(v_3(W)<f_3\).
We say that \(A\) has a trigger if such a bundle exists for at
least one of the two helpers.
\end{definition}

When \(A\) grows to \(C\), a trigger may lose goods to \(C\).
Even if it remains intact, the endpoint who preferred it to \(A\)
may now prefer \(C\). The next lemma shows that if the remaining
goods are worth more than twice helper~\(3\)'s floor to her, then
each endpoint has a trigger for \(C\), and we can choose the two
triggers disjointly.

\begin{lemma}[Enlargement]\label{c:move}
Suppose the valuations are generic, the floors are positive and
unattainable on \(\Omega\), and no complete feasible allocation
of \(\Omega\) exists. Suppose \(A\) has a trigger and satisfies
\begin{equation}\label{c:movehyp}
    v_3(A)<f_3,\qquad s_i\ge f_i,\qquad v_i(Y)<2p_i
    \quad (i=1,2).
\end{equation}
Let \(A\subseteq C\subseteq\Omega\) and put \(\Gamma=\Omega-C\).
If \(v_3(\Gamma)>2f_3\), then \(v_3(C)<f_3\) and there exist
disjoint \(U',V'\subseteq\Gamma\) such that
\[
 v_1(U')>v_1(C),\qquad v_2(V')>v_2(C),\qquad
 v_3(U'),v_3(V')<f_3 .
\]
\proofat{pr:c-move}
\end{lemma}

\subsubsection{Application to the shared bundle}
We return to the notation and hypotheses of Section~\ref{sec:shared}.
Helper~\(1\) is active, and the inactive helpers \(i,j\) are the
endpoints at \(P_2\). Recall that \(F=P_1+h\) and \(M-S=F+P_2+T\).
We use the preceding lemma with \(A=P_2\), so the third helper
in that lemma will be the active helper here.

\begin{lemma}[Enlarging the shared bundle]\label{comb:enlarge}
Suppose \(\tau_i(F)>d_i\) for at least one endpoint \(i\).
For every \(Z\subseteq T\) with \(v_1(T-Z)>f_1\), we have
\[
    v_1(P_2+Z+h)<f_1
    \qquad\text{and}\qquad
    v_4(P_2+Z+h)<K.
\]
\end{lemma}

\begin{proof}
We first find a trigger for \(P_2\). Choose \(z\in F\) such that
\(H=F-z\) satisfies \(v_i(H)>d_i\),
and let \(j\) be the other endpoint. By \eqref{s:capbounds}
and \eqref{s:sidecaps},
\[
 v_1(P_2),v_1(H)<f_1,\qquad v_j(H)<f_j,\qquad
 \tau_j(T+z)>s_j,\qquad v_i(H)\le\tau_i(F)<s_i .
\]
Choose \(J\subseteq T+z\) inclusion-minimal with \(v_j(J)>s_j\).
If \(v_1(J)\ge f_1\), give \(J,H,P_2\) to \(1,i,j\), respectively.
Helper~\(1\) prefers \(J\) to both other bundles. Helper \(i\) covers
\(P_2\) on deletion and prefers \(H\) to \(J\), since
\eqref{shared:totals} gives \(v_i(T+z)=v_i(F+T)-v_i(H)<d_i\).
Helper \(j\) covers \(J\) on deletion by minimality and prefers
\(P_2\) to \(H\). This is a feasible partial allocation, yet
\(i\) envies \(j\) and \(j\) envies helper~1, contradicting
Lemma~\ref{c:oneedge}. Thus \(v_1(J)<f_1\).

Apply Lemma~\ref{c:move} with helpers \((i,j,1)\) playing
roles \((1,2,3)\), respectively, and with \(A=P_2\), \(Y=F+T\).
The bundle \(J\) is a trigger for \(P_2\) and helper \(j\).
The endpoint totals in \eqref{c:movehyp} follow from
\eqref{shared:totals}. Put \(C=P_2+Z+h\). Its complement
\(\Gamma=P_1+(T-Z)\) in \(M-S\) is worth more than \(2f_1\)
to helper~\(1\), since both \(P_1\) and \(T-Z\) exceed her floor.
Thus \(v_1(C)<f_1\), and there is a set \(U\subseteq\Gamma\)
with \(v_i(U)>v_i(C)\) and \(v_1(U)<f_1\).

Give \(U\) to \(i\) and \(\Gamma-U\) to helper~\(1\).
By \eqref{shared:totals}, \(v_i(\Gamma)<2d_i\).
Since \(v_i(U)>v_i(C)\ge s_i\ge d_i\), helper \(i\) prefers \(U\)
to both \(C\) and \(\Gamma-U\). Helper~\(1\) values \(\Gamma-U\)
above her floor and both \(U,C\) below it. Both helpers cover
\(S\) on deletion, so \(S,C\) are jointly-vacant. Since \(S\) is
high, Proposition~\ref{main:price}(i) gives \(v_4(C)\le K\).
Genericity rules out equality with \(v_4(T)=K\) because \(h\in C-T\).
\end{proof}

\subsubsection{Proof of Lemma~\ref{c:move}}\label{pr:c-move}

We resume the numbering of Lemma~\ref{c:move}. The endpoints are
\(1,2\), and we seek alternatives to \(C\) that helper~\(3\)
values below \(f_3\). The first task is to keep a trigger for
\(A\) outside \(C\). The harder task is to show that the best
remaining alternatives are worth more to the endpoints than \(C\).
We do this by considering what would happen if both endpoints
preferred \(C\) to their best alternatives.

\begin{proof}
Theorem~\ref{thm:three}(i) rules out every witness. We use
\(s_i\ge p_i\) for \(i=1,2\) throughout. By unattainability,
every proper subset of a bundle minimal above \(f_3\) for
helper~\(3\) is worth strictly less than \(f_3\) to her.

\medskip\noindent\emph{Step 1. Preserve triggers for the original bundle.}
If \(W\) is a trigger for \(A\) and helper~1, every \(D\subseteq Y-W\)
with \(v_3(D)>f_3\) satisfies
\begin{equation}\label{c:oppositetrigger}
 \tau_2(D)>s_2 .
\end{equation}
Indeed, \(v_1(D)<2p_1-v_1(W)<p_1\) since \(s_1\ge p_1\).
If \(\tau_2(D)\le s_2\), then \(D\) is light relative to \(A\)
and is compatible with \(A\) since \(v_3(D)>f_3>v_3(A)\).
As \(\tau_3(W)<f_3<v_3(D)\), Lemma~\ref{c:cap} at \(A\)
with helper~3 receiving \(D\) gives \(v_1(W)<s_1\), a contradiction.

This gives a way to protect a trigger when a good is removed.
Before each removal, find two disjoint triggers. At least one
will survive, and we can use it to find another disjoint pair.

Specifically, remove the goods of \(C-A\) from \(Y\) one at a time.
At each stage the remainder \(Y'\) contains \(\Gamma\), so
\(v_3(Y')>2f_3\). Given a trigger \(W\subseteq Y'\) for \(A\)
and helper~1, we have \(v_3(Y'-W)>f_3\).
Choose \(D\subseteq Y'-W\) inclusion-minimal with \(v_3(D)>f_3\).
A deletion of \(D\) attaining \(\tau_2(D)\) is a disjoint trigger
for \(A\) and helper~2 by \eqref{c:oppositetrigger}. The same argument
applies with the two helpers interchanged. Starting with the given
trigger and repeating this argument after each removal gives
triggers for both endpoints in \(\Gamma\). Hence
\[
 \alpha=\max_{\substack{W\subseteq\Gamma\\v_3(W)<f_3}} v_1(W)>s_1,
 \qquad
 \beta=\max_{\substack{W\subseteq\Gamma\\v_3(W)<f_3}} v_2(W)>s_2 .
\]
Denote the maximizing sets by \(U,V\), respectively.
Since we maximize separately, \(U\) and \(V\) may overlap.
For every \(D\subseteq\Gamma\) inclusion-minimal with \(v_3(D)>f_3\),
every deletion is worth less than \(f_3\) to helper~\(3\), so
\begin{equation}\label{c:maxdeletions}
 \tau_1(D)\le\alpha,\qquad \tau_2(D)\le\beta .
\end{equation}

\medskip\noindent\emph{Step 2. Bound the values of subsets of \(C\).}
Choose any \(D\subseteq\Gamma-U\) inclusion-minimal with \(v_3(D)>f_3\).
This is possible since \(v_3(\Gamma)>2f_3\) and \(v_3(U)<f_3\).
We use \(D\) as a fixed bundle to compare \(U\) with subsets of
\(C\). For every \(X\subseteq C\) we claim
\begin{equation}\label{c:minside}
 \left.\begin{aligned}
 v_1(X)&\ge p_1\\
 \tau_1(X)&\le\alpha
 \end{aligned}\right\}
 \quad\Longrightarrow\quad
 v_3(X)<f_3,\qquad v_2(X)<\tau_2(D)\le\beta .
\end{equation}
To see this, first note that \(\tau_2(D)>s_2\) by
\eqref{c:oppositetrigger} applied to \(U\).
The totals in \eqref{c:movehyp} give \(v_1(D)<p_1\) since
\(v_1(U)>s_1\), and \(v_2(U)<p_2\) since \(v_2(D)>s_2\).
Use Lemma~\ref{c:comparison} with fixed bundle \(D\), possible
holders \(2,3\), and helper~1 comparing \(X\) with \(U\).
Both holders meet their floors with \(D\). They prefer \(D\)
to \(U\), since \(v_2(U)<p_2\le s_2<v_2(D)\) and
\(v_3(U)<f_3<v_3(D)\). Thus \(U\) is light relative to \(D\).
Both \(v_1(X)\) and \(v_1(U)\) are at least
\(p_1\ge\max\{f_1,\tau_1(D)\}\), and
\(v_1(U)=\alpha\ge\tau_1(X)\). Since \(\tau_3(D)<f_3\) and
\(\tau_2(D)>s_2\ge f_2\), this proves \eqref{c:minside}.

Suppose \(v_1(C)>\alpha\) or \(v_2(C)>\beta\). Both must hold.
For instance, if \(v_1(C)>\alpha\) but \(v_2(C)\le\beta\),
then \(v_2(C)\ge s_2\ge p_2\), and \eqref{c:minside} with
the helpers interchanged gives \(v_1(C)<\alpha\).
We now assume both inequalities and derive a contradiction in Step~5.

Choose \(Z_1,Z_2\subseteq C\) inclusion-minimal subject to
\(v_1(Z_1)>\alpha\) and \(v_2(Z_2)>\beta\), respectively. Then
\begin{equation}\label{c:Zminor}
 v_3(Z_1),v_3(Z_2)<f_3,\qquad v_2(Z_1)<p_2,\qquad v_1(Z_2)<p_1 .
\end{equation}
For instance, \(\tau_1(Z_1)\le\alpha\) by minimality, so
\eqref{c:minside} gives \(v_3(Z_1)<f_3\) and \(v_2(Z_1)<\beta\).
If \(v_2(Z_1)\ge p_2\), the same implication with the helpers
interchanged would give \(v_1(Z_1)<\alpha\). The bounds on \(Z_2\)
follow by symmetry.

\medskip\noindent\emph{Step 3. Identify the complements of the maximizing sets.}
Put \(A_1=\Gamma-V\) and \(A_2=\Gamma-U\). We show that each
is inclusion-minimal above \(f_3\) for helper~3. This will allow
us to allocate the entire complement to her in Step~4.
Choose \(D\subseteq\Gamma-V\) minimal with \(v_3(D)>f_3\).
Then \(\tau_1(D)>s_1\) by \eqref{c:oppositetrigger} with the helpers
interchanged. Suppose \(v_3(\Gamma-D)>f_3\), and choose
\(D'\subseteq\Gamma-D\) minimal with \(v_3(D')>f_3\).
A deletion of \(D\) attaining \(\tau_1(D)\) is a trigger for \(A\)
and helper~1, so \eqref{c:oppositetrigger} gives \(\tau_2(D')>s_2\).

Now \(D\) meets the floors of helpers~1 and~3. By \eqref{c:Zminor},
they both prefer \(D\) to \(Z_2\). By \eqref{c:maxdeletions},
\(v_2(Z_2)>\beta\ge\max\{\tau_2(D),\tau_2(D')\}\).
Thus \(Z_2\) is compatible with \(D\), and Lemma~\ref{c:cap}
gives \(v_3(D')<v_3(D)\). Interchanging \(D,D'\) and using
\(Z_1\) for helper~1 gives \(v_3(D)<v_3(D')\), a contradiction.
Therefore \(v_3(\Gamma-D)<f_3\) by unattainability.
Since \(\Gamma-D\) contains \(V\), maximality of \(v_2(V)\)
and positivity force \(V=\Gamma-D\), proving the assertion for
\(A_1\). The other assertion follows by symmetry.

\medskip\noindent\emph{Step 4. Obtain two allocations with envy.}
Give \(Z_1,V,A_1\) to helpers \(1,2,3\), respectively. We show that
the allocation is feasible and that helper~1 envies helper~3.
This will allow us to apply Lemma~\ref{comb:split} to the unused
goods \(F_1=C-Z_1\).

Since \(A_1+V=\Gamma\subseteq Y\), the total bounds in
\eqref{c:movehyp} and \(v_1(A_1)>s_1\), \(v_2(V)=\beta>s_2\)
give \(v_1(V)<p_1\) and \(v_2(A_1)<p_2\).
Thus helper~1 prefers \(Z_1\) to \(V\) and covers \(A_1\) on
deletion by \eqref{c:maxdeletions}. Helper~2 prefers \(V\) to
both other bundles by \eqref{c:Zminor}, and helper~3 values
both \(Z_1\) and \(V\) below her floor. This proves feasibility.

Since \(v_1(A_1)>s_1\ge f_1\), Observation~\ref{c:noenvy} forces
helper~1 to envy \(A_1\). We also need a bound on the
value of \(V\) together with the unused goods. By
\eqref{c:envyprices} and \eqref{c:maxdeletions},
\(v_1(C+V)<2\max\{f_1,\tau_1(A_1)\}\le 2\alpha\).
Subtracting \(v_1(Z_1)>\alpha\) gives \(v_1(V+F_1)<\alpha\).
Symmetrically, \(U,Z_2,A_2\) is feasible with envy edge \(2\to3\),
unused goods \(F_2=C-Z_2\), and \(v_2(U+F_2)<\beta\).
In this allocation \(v_1(A_2)<p_1\), since \(v_1(U)>s_1\)
and \(U+A_2=\Gamma\subseteq Y\).

\medskip\noindent\emph{Step 5. Exchange two unused goods.}
In each allocation from Step~4, Lemma~\ref{comb:split} identifies
goods that must go to the envying helper if her bundle is to meet
the remaining helper's floor. We use one such good from each
allocation. We will show that we can substitute one for the other
in a bundle preferred by helper~3, contradicting Lemma~\ref{c:cap}.

Apply Lemma~\ref{comb:split} to \(Z_1,V,A_1\) with envy edge
\(1\to3\) and to \(U,Z_2,A_2\) with envy edge \(2\to3\).
Choose \(x\in E_1\subseteq F_1\) and \(y\in E_2\subseteq F_2\)
from the respective nonempty sets given by the lemma. Interchange
helpers~1 and~2 and the corresponding notation if necessary so
that \(v_3(x)\ge v_3(y)\).

In the second allocation, take \(G=\{y\}\) and \(H=F_2-y\).
Since \(E_2\nsubseteq H\), the equivalence in
Lemma~\ref{comb:split}, unattainability and \eqref{comb:no} give
\[
 v_1(C-y)=v_1(Z_2+H)<f_1,\qquad
 \tau_3(U+y)>v_3(A_2).
\]
But \(v_1(C-x)\ge v_1(Z_1)>f_1\), so \(v_1(x)<v_1(y)\).
In particular, \(x\ne y\). Substituting \(x\) for \(y\) decreases
the value to helper~1 without decreasing the value to helper~3.

Choose \(W\subseteq U+y\) inclusion-minimal with
\(v_3(W)>v_3(A_2)\). Necessarily \(y\in W\), since \(v_3(U)<f_3\).
We first show that \(v_1(W)<p_1\). Otherwise give \(W,Z_2,A_2\)
to helpers \(1,2,3\). The bundles are disjoint since \(y\in F_2\)
and \(A_2=\Gamma-U\). Helper~1 prefers \(W\) to both \(Z_2\)
and \(A_2\), each worth less than \(p_1\) by Steps~2 and~4.
Helper~2 still covers \(A_2\) on deletion and prefers \(Z_2\) to
\(W\), since \(v_2(W)\le v_2(U+F_2)<\beta\).
Helper~3 covers \(W\) on deletion by minimality and prefers
\(A_2\) to \(Z_2\). Thus the allocation is feasible, yet it has
the two edges \(2\to3\) and \(3\to1\), contrary to
Lemma~\ref{c:oneedge}.

We can now replace \(y\) by \(x\) in \(W\). Its value remains
below \(p_1\) for helper~1 and above \(v_3(A_2)\) for helper~3.
The bundle \(W-y+x\) is disjoint from \(A_2\) and \(Z_1\)
because \(W-y\subseteq U\) and \(x\in F_1=C-Z_1\).
With \(A_2\) fixed and endpoints \(2,3\), the bundle \(Z_1\)
is compatible by \eqref{c:Zminor} and
\(v_1(Z_1)>\alpha\ge\max\{f_1,\tau_1(A_2)\}\).
Since \(\tau_1(W-y+x)<p_1<v_1(Z_1)\), Lemma~\ref{c:cap}
gives \(v_3(W-y+x)<v_3(A_2)\), a contradiction.

\medskip\noindent\emph{Step 6. Choose disjoint alternatives to the enlarged bundle.}
We have ruled out both \(v_1(C)>\alpha\) and \(v_2(C)>\beta\).
Equality is impossible in either comparison. Indeed, \(U\) and
\(V\) are nonempty since \(\alpha>s_1\) and \(\beta>s_2\), and
both are disjoint from \(C\). Genericity therefore gives
\[
 v_1(C)<\alpha=v_1(U),\qquad v_2(C)<\beta=v_2(V).
\]

To obtain two disjoint triggers for \(C\), take \(U'=U\) and choose
\(D\subseteq\Gamma-U\) inclusion-minimal with \(v_3(D)>f_3\). Such a set exists
since \(v_3(\Gamma)>2f_3\) and \(v_3(U)<f_3\). As
\(v_1(C)\ge s_1\ge p_1\) and \(\tau_1(C)\le v_1(C)<\alpha\),
we may apply \eqref{c:minside} with \(X=C\) to obtain
\[
 v_3(C)<f_3,\qquad v_2(C)<\tau_2(D).
\]
Choose \(V'\) to be a deletion of \(D\) attaining \(\tau_2(D)\). Then
\(V'\subseteq\Gamma-U'\) and
\(v_2(V')=\tau_2(D)>v_2(C)\ge f_2\).
Minimality and unattainability give \(v_3(V')<f_3\). Thus \(U',V'\) have all the
required properties.
\end{proof}

\section{Proof of Lemma~\ref{lem:links}}\label{append:links}

We work under the counterexample assumption, with \(T\) the unique
bundle worth \(K\) to agent~\(4\). A bundle is \emph{high} if its
value to agent~\(4\) exceeds \(K\). Throughout, minimality of a high
bundle means inclusion-minimality. Recall that
\(\Phi(X)=\sum_{i=1}^3\max\{0,\tau_i(X)-v_i(T)\}\).
We prove the three assertions using Part~I of Appendix~\ref{append:common-four}.
\begin{enumerate}[label=\textup{(\roman*)}]
\item There is a \emph{full-coverage assignment}. The three
      helpers can divide \(M-T\) in EFX with each covering \(T\)
      in full.
\item If a helper holds a minimal high bundle \(S_0\) in a
      full-coverage assignment, a different occupied bundle
      properly contains a minimal high bundle \(S_1\) with
      \(\Phi(S_1)<\Phi(S_0)\).
\item Whenever a high bundle \(S\) and \(T\) are jointly-vacant,
      at most one helper \(i\) satisfies \(v_i(T)>\tau_i(S)\).
\end{enumerate}

We first ask whether the third helper can join two seated helpers
when a minimal high bundle \(S_0\) and \(T\) are free. If she can,
we obtain \textup{(ii)} and the bound in \textup{(iii)} for this
case. Otherwise we can prescribe the two holders and use the
argument in Section~\ref{core:active} to finish \textup{(iii)}.
We then choose \(S_0\) of minimum potential and use the same
argument with the roles of the free bundles reversed to prove \textup{(i)}.

\subsection{Prescribing the two holders of a vacant-pair}
\label{core:threshold}\label{core:find}

Fix an ordered pair of free bundles \((A,B)\). A \emph{realization}
consists of a partition \(M=P+Q+A+B\) and two helpers seated at
\(P,Q\). Both the division of \(P+Q\) and the identities of the
holders may vary. Under the \emph{ordinary convention}, each
holder \(i\) covers every other bundle on deletion. That is, her own
bundle is worth at least \(\tau_i(X)\) to her for every other
bundle \(X\). Under the
\emph{stronger convention}, as long as \(A\) is free, each holder
must also cover \(A\) in full, receiving at least \(v_i(A)\).
Thus a vacancy at \(A\) under this
convention requires all three helpers to cover \(A\) in full.

A realization is \emph{direct} if the third helper can take \(A\)
or \(B\) without changing the partition or displacing either holder.
She must cover \(P,Q\) on deletion. If she takes \(B\), she must
cover \(A\) according to the chosen convention. If she takes \(A\),
she need only cover \(B\) on deletion. Having \emph{no direct
realization} rules out both choices in every realization.

\emph{Absorbing unused goods.}
Suppose \(a,b\) hold \(P,Q\) in mutual EFX. They can absorb a
disjoint set \(W\) of goods while preserving mutual EFX and
without decreasing either utility. Try giving all of \(W\) to
one holder or the other. If both trials fail, only the unchanged
holder can have failed a deletion test in each trial. Thus
\(v_a(Q+W)>v_a(P)\) and \(v_b(P+W)>v_b(Q)\).
Let \(a\) partition \(P+Q+W\) to maximize the smaller value to
her. Both parts are worth at least \(v_a(P)\), as the cut
\((P,Q+W)\) shows, and the partition is balanced for \(a\)
by Section~\ref{sec:omission}. Let \(b\) choose first. She gets
at least \(\tfrac12 v_b(P+Q+W)>v_b(Q)\), and \(a\) can take
the other part.

In particular, shrinking either free bundle preserves joint-vacancy
under either convention. The holders absorb the released goods
and the requirements on the free bundles only weaken.
To see that \(K>0\), use the ordinary convention. Reserve two
distinct singletons and let two helpers absorb all other goods
starting from empty bundles.
Both singletons have deletion value zero and positive value to
agent~\(4\).

\begin{lemma}\label{core:prescribe}
Fix either convention. Suppose that \((A,B)\) is a vacant-pair
with no direct realization. For any prescribed pair of helpers
there is a realization in which these two helpers are seated and
each strictly prefers her own bundle to both \(A\) and \(B\).
Moreover, in every realization with occupied bundles \(P,Q\)
and missing helper \(d\),
\[
        \max\{\tau_d(P),\tau_d(Q)\}>\max\{v_d(A),v_d(B)\}.
\]
\end{lemma}

\begin{proof}
Set \(m_i=\max\{v_i(A),v_i(B)\}\). A \emph{strong} seat for
\(i\) is one she accepts and values above \(m_i\).

Offer \(d\) her preferred free bundle. Its value \(m_d\) suffices
even to cover the other free bundle in full. Since she cannot
join the two holders, some deletion of \(P\) or \(Q\) must be worth
more than \(m_d\) to her. This proves the displayed inequality.
Her preferred occupied bundle therefore gives her a strong seat.
In fact, any occupied bundle she can take gives her a strong seat,
since it either contains this deletion or must cover it.
The argument applies again whenever the missing helper changes.

Suppose \(a\) has a strong seat at \(P\), \(b\) holds \(Q\),
and \(d\) is missing. We show how to give strong seats to
\(a\) and \(d\). First try seating \(d\) at \(Q\) in place of
\(b\). If this fails, \(d\) can take \(P\). Let her replace
\(a\) there, keeping \(b\) at \(Q\). Now \(a\) is missing, so
try seating \(a\) at \(Q\). Either successful trial gives the
two desired strong seats.

If both trials fail, each of \(a,d\) has been the missing helper
and has failed to take \(Q\). For each \(i\in\{a,d\}\), the
inequality for a missing helper gives
\(\max\{\tau_i(P),\tau_i(Q)\}>m_i\). If \(\tau_i(P)\le m_i\),
then \(v_i(Q)\ge\tau_i(Q)>m_i\), so \(i\) could take \(Q\).
Thus \(\tau_i(P)>m_i\). Now \(v_i(Q)\ge\tau_i(P)\) would again
allow \(i\) to take \(Q\), even under the stronger convention.
We conclude that
\[
       \tau_i(P)>\max\{m_i,v_i(Q)\}\qquad(i=a,d).
\]

Apply Lemma~\ref{core:transfer} to \(a,d\) with \(V=P\), \(U=Q\)
and the other bundles \(A,B\). Indeed, \(\tau_i(P)\) exceeds
\(\tau_i(Q),\tau_i(A),\tau_i(B)\) for both helpers.
In case~\textup{(ii)} both receive
at least their respective \(\tau_i(P)>m_i\), so both seats are
strong even under the stronger convention. In case~\textup{(i)} a
good moves from \(P\) to \(Q\), and one of \(a,d\) takes the
reduced \(P\) at her old deletion value \(\tau_i(P)>m_i\).
Helper \(b\) remains seated at the enlarged \(Q\), since her own
value rises and the opposing bundle shrinks. We are back in the
same situation with one desired helper in a strong seat and the
other missing. Every repetition reduces \(|P|\) by one, so the
process terminates.

Starting from any realization, let the missing helper replace
the holder of her preferred occupied bundle. This gives one
strong seat. The preceding argument gives two. If these are not
yet the prescribed helpers, exactly one of them belongs to the
prescribed pair. Use her as \(a\), the other prescribed helper
as \(d\), and apply the same argument once more.
\end{proof}

\subsection{Decreasing the potential}\label{sec:lowerpotential}

We now use the ordinary convention. If the third helper can join
the other two, we will find a new minimal high bundle for which
two contributions to the potential strictly decrease and the third
is zero.

\begin{lemma}\label{core:arrow}
Let \(S_0\) be minimal high. Fix a direct realization of
\((S_0,T)\). The third helper takes \(S_0\), and at least one of
the two previously occupied bundles has a high deletion. Denote
such a bundle by \(P\), the other by \(Q\), and the holder of
\(Q\) by \(b\). For every minimal high \(S_1\subsetneq P\),
\begin{align}
  \tau_i(S_0)&>\max\{v_i(T),v_i(S_1)\}
       &&\text{for each helper }i\ne b,\label{core:arrow1}\\
  v_b(T)&>\tau_b(S_1).\label{core:arrow2}
\end{align}
In particular, \(\Phi(S_1)<\Phi(S_0)\).
\end{lemma}

\begin{proof}
If the third helper took \(T\), the high bundle \(S_0\) would
be a vacancy, contrary to Proposition~\ref{main:price}\textup{(i)}.
She therefore takes \(S_0\). Agent~\(4\) must reject \(T\), or
we would have a complete EFX allocation. Some occupied bundle
thus has a deletion worth more than \(K\) to agent~\(4\).
Minimality rules out \(S_0\), so we may name the other two bundles
\(P,Q\) as above. A high deletion of \(P\) contains a minimal
high bundle.

Fix any minimal high \(S_1\subsetneq P\). Write \(W=P-S_1\)
and \(L=Q+W\). First give \(W\) to \(b\), obtaining the partition
\[
                       S_0,\quad S_1,\quad T,\quad L .
\]
Helper \(b\) accepts \(L\), since her bundle grew and \(P\)
shrank. Agent~\(4\) accepts \(T\), since \(S_0,S_1\) have no
high deletion by minimality and \(L\) has none by
Proposition~\ref{main:price}\textup{(iii)(a)}. Thus the other
two helpers cannot be assigned \(S_0,S_1\) in either order with
both accepting their receipts. Otherwise we could complete the
EFX allocation.

Put \(p_i=\max\{\tau_i(S_0),\tau_i(S_1)\}\).
By Proposition~\ref{main:price}\textup{(iii)(b)}, at most one
helper can cut \(T+L\) into two parts both worth at least \(p_i\)
to her. To see that \(b\) can, send all of \(W\) to \(T\)
instead of \(Q\). In the partition
\[
                     S_0,\quad S_1,\quad T+W,\quad Q ,
\]
the first three bundles are high because \(W\ne\varnothing\).
By Proposition~\ref{main:price}\textup{(i)} with \(r=3\),
\(b\) cannot be seated at \(Q\). She still covers \(S_0,S_1\)
on deletion, so she must strongly envy \(T+W\). Hence
\[
 v_b(T+W)\ge\tau_b(T+W)>v_b(Q)
 \ge\max\{\tau_b(S_0),\tau_b(P)\}\ge p_b .
\]
This proves that \((T+W,Q)\) is the required cut for \(b\).
Deleting a cheapest good of \(S_1\) for \(b\) from \(P\) gives
\(\tau_b(P)\ge\tau_b(S_1)+v_b(W)\).
Subtracting \(v_b(W)\) from the resulting strict comparison
gives~\eqref{core:arrow2}.

Return to the partition with \(b\) at \(L\).
For \(i\ne b\), Proposition~\ref{main:price}\textup{(iii)(c)}
gives \(\tau_i(L)<p_i\), since otherwise \(i\) too could cut
\(T+L\) at her threshold. If \(v_i(T)\ge p_i\), then \(i\)
could take \(T\) alongside \(b\) at \(L\), leaving two high
bundles free, contrary to Proposition~\ref{main:price}\textup{(i)}.
Thus
\[
        \max\{v_i(T),\tau_i(L)\}<p_i \qquad(i\ne b).
\]
Each of these helpers accepts her favorite of \(S_0,S_1\),
since it is worth at least \(p_i\). The original holder of
\(S_0\) prefers it to \(S_1\), since she covered \(P\) on
deletion, \(v_i(S_1)\le\tau_i(P)\), and ties are excluded.
The other helper must also prefer \(S_0\), or we could assign
them different bundles. Since both accept \(S_0\), neither
accepts \(S_1\).

If \(\tau_i(S_0)\le v_i(S_1)\), then \(v_i(S_1)\ge p_i\),
so \(S_1\) would pass all three deletion tests. Consequently
\(\tau_i(S_0)>v_i(S_1)\ge\tau_i(S_1)\), and
\(p_i=\tau_i(S_0)>v_i(T)\). This proves~\eqref{core:arrow1}.
For both helpers \(i\ne b\), the old contribution to \(\Phi(S_0)\)
is positive and strictly decreases. By~\eqref{core:arrow2} the
new contribution of \(b\) is zero. Hence \(\Phi(S_1)<\Phi(S_0)\).
\end{proof}

\emph{Proof of \textup{(ii)}.}
In the given full-coverage assignment, release the holder of
\(S_0\). She can take it back without moving any goods, giving
a direct realization of \((S_0,T)\). Lemma~\ref{core:arrow}
therefore gives \(S_1\subsetneq P\) with \(\Phi(S_1)<\Phi(S_0)\),
where \(P\) is a different occupied bundle in the \emph{same}
assignment. Moreover, \eqref{core:arrow1} proves \textup{(iii)}
for any minimal high \(S_0\) admitting a direct realization.

\subsection{At most one active helper}\label{core:active}

The following argument will be used twice. The first free bundle
\(A\) sets each helper's utility floor and the second bundle
\(B\) is the one we try to enlarge. Fix one of the two conventions
of Section~\ref{core:threshold} and a pair \((A,B)\) of nonempty
bundles jointly-vacant under that convention. Write
\[
 f_i=\begin{cases}
        \tau_i(A) & \text{under the ordinary convention},\\
        v_i(A) & \text{when full coverage of \(A\) is required},
      \end{cases}
 \qquad y_i=v_i(B),\qquad R=M\setminus(A\cup B).
\]
A helper \(i\) is \emph{active} if \(y_i>f_i\). Thus \(B\)
alone would meet her floor, although she might fail a deletion
test against another bundle. Genericity and \(B\ne\varnothing\)
exclude equality.

\begin{proposition}\label{core:twoactive}
Suppose that the following three conditions hold under the
same convention.
\begin{enumerate}[label=\textup{(\roman*)},nosep]
\item \(A\) is not a vacancy.
\item The pair \((A,B)\) has no direct realization.
\item For every \(g\in R\), the bundles \(A,B+g\) are not
      jointly-vacant.
\end{enumerate}
Then at most one helper is active.
\end{proposition}

\begin{proof}
Suppose helpers \(1,2\) are both active. We first derive the
restrictions on partial allocations that follow from the three
hypotheses.

\emph{Condition \textup{(i)} rules out witnesses.}
On \(M-A\), a partial allocation to the three helpers is feasible
if it is EFX and each helper meets her floor \(f_i\). A complete
feasible allocation would make \(A\) a vacancy under the chosen
convention, contradicting \textup{(i)}.

To use Section~\ref{sec:commoncut}, we check that the floors are
positive and unattainable. The only possible exception is a
singleton \(A\) under the ordinary convention. In that case raise
each zero floor temporarily to
\(0<\varepsilon_i<\min_{g\in M-A}v_i(g)\). These floors are
positive and unattainable, and a complete feasible allocation is
still impossible. Choose three distinct goods in \(M-A\), which
has at least four goods. Assign one to each helper, letting helper
\(1\) choose first. This partial allocation is feasible since
singletons have deletion value zero. Helper \(1\) envies nobody
but values both other bundles above \(\varepsilon_1\), contrary
to Observation~\ref{c:noenvy}.

In all remaining cases \(f_i\) is the value of a nonempty subset
of \(A\), so it is positive and unattainable on \(M-A\) by
genericity. Section~\ref{sec:commoncut} thus excludes witnesses
even in partial allocations. By Observation~\ref{c:noenvy},
a helper who envies nobody in a feasible triple must value
\emph{both} other bundles strictly below her floor.

\emph{Condition \textup{(ii)} lets us choose the holders.}
Call a partition \(R=P_1+P_2\) a \emph{support} if helpers
\(1,2\) satisfy mutual EFX at \(P_1,P_2\), respectively, and
\[
             v_1(P_1)>y_1,\qquad v_2(P_2)>y_2 .
\]
Both helpers are active, so these inequalities also guarantee
their floors. Thus every support realizes the joint-vacancy of
\(A,B\). Lemma~\ref{core:prescribe} gives a support by letting us
prescribe \(1,2\) as the holders. Its assertion about the missing
helper gives, for \emph{every} support,
\[
  \max\{\tau_3(P_1),\tau_3(P_2)\}>\max\{v_3(A),v_3(B)\}.
\]

\emph{Condition \textup{(iii)} gives the omission property.}
Fix \(g\in R\). Suppose two helpers hold disjoint bundles in
\(R-g\), meet their floors and satisfy mutual EFX. If both
covered \(B+g\) on deletion, they could absorb all remaining
goods of \(R-g\) as in Section~\ref{core:threshold}. They
would still meet their floors and cover \(B+g\) on deletion.
This would leave \(A,B+g\) jointly-vacant. Hence at least one
of the two helpers must strongly envy \(B+g\).
This is precisely Definition~\ref{c:omission} with \(A,B\)
in the roles of the two reserved bundles.

We can now use Lemma~\ref{core:unused}. When comparing two
disjoint bundles in \(R\), we say that a helper can \emph{take}
one if it meets her floor and covers the other on deletion.
A bundle is \emph{shared} if at least two helpers can take it.
As in Definition~\ref{c:shareddef}, only goods of \(R\) outside
the two bundles count as unused.

\emph{Two consequences for an arbitrary support.}
Fix any support with \(\tau_3(P_1)\ge\tau_3(P_2)\).
Before minimizing over supports, we prove the following two facts.
\begin{itemize}[nosep]
\item[\textup{(a)}] \(\tau_2(P_2)<y_2\).
\item[\textup{(b)}] For some \(t\in P_1\), the pair
\((P_1-t,P_2+t)\) is a support and \(\tau_1(P_1-t)>y_1\).
\end{itemize}
Choose \(p\in P_1\) and write \(J=P_1-p\) so that
\(v_3(J)=\tau_3(P_1)\).
Give \(J\) to helper~\(3\) and leave \(P_2\) with helper~\(2\).
Helper~\(3\) meets her floor, prefers \(J\) to \(B\), and covers
\(P_2\) on deletion by the choice of \(J\). Helper~\(2\) prefers
\(P_2\) to \(B\) and also to \(J\), since
\(v_2(P_2)\ge\tau_2(P_1)\ge v_2(J)\) and the two bundles are
distinct. In particular, these two holders satisfy mutual EFX.

If helper \(1\) could take \(B\) alongside these holders,
\((B,P_2,J)\) would be feasible with \(p\) unused. Helper \(2\)
would envy nobody while valuing \(B\) at \(y_2>f_2\), contrary to
Observation~\ref{c:noenvy}. Indeed, she would witness toward her
preferred bundle among \(B,J\). Since \(B\) meets the floor of
helper \(1\), her rejection implies
\[
               \max\{\tau_1(J),\tau_1(P_2)\}>y_1>f_1 .
\]
Her favorite of \(J,P_2\) therefore meets her floor and covers
the other on deletion.

\emph{One unused good forces a unique shared bundle.}
With \(p\) unused, Lemma~\ref{core:unused}\textup{(i)} gives
exactly one shared bundle \(H\) among \(J,P_2\). Write \(G\)
for the other. Each bundle already has a holder, so helper~\(1\)
can take \(H\) and cannot take \(G\). Thus
\[
                   v_1(G)<\max\{f_1,\tau_1(H)\}.
\]
If \(\tau_1(H)\le y_1\), then \(v_1(G)<y_1\) as well, so
\(B\) would pass both deletion tests for helper~\(1\). It follows
that \(\tau_1(H)>y_1>f_1\). Substituting back gives
\[
                 \tau_1(H)>\max\{y_1,v_1(G)\}.
\]

\emph{Two unused goods rule out \(H=P_2\).}
Suppose \(H=P_2\) and take \(u\in P_2\) such that
\(L=P_2-u\) attains \(\tau_1(P_2)\). Then
\[
   v_1(L)>\max\{y_1,v_1(J)\},\qquad
   v_3(J)\ge\tau_3(P_2)\ge v_3(L).
\]
Helpers \(1,3\) on \(L,J\) are envy-free, meet their floors,
and both prefer their bundles to \(B\). With \(p,u\) unused,
Lemma~\ref{core:unused}\textup{(ii)} gives
\(v_2(L),v_2(J)<f_2\). We can therefore give \(B\) to
helper~\(2\), since \(y_2>f_2\). In the feasible triple
\((L,B,J)\), helper~\(1\) envies nobody but values \(B\)
above \(f_1\). This again contradicts Observation~\ref{c:noenvy}.

\emph{Choosing which good to move.}
We have proved that \(H=J\). This time choose \(q\in J\)
so that \(L=J-q\) attains \(\tau_1(J)\). We know that
\[
       P_1=L+p+q,\qquad v_1(L)>\max\{y_1,v_1(P_2)\}.
\]
The goods \(p,q\) were chosen using different valuations.
Now order them using only helper~\(1\)'s valuation. Write
\(\{p,q\}=\{t,w\}\) with \(v_1(t)<v_1(w)\), and put
\(Q_0=L+w=P_1-t\). Adding the more valuable good to \(L\)
lets us add the cheaper one to either rival bundle and still
retain both strict comparisons.
\[
       v_1(Q_0)>v_1(B+t),\qquad v_1(Q_0)>v_1(P_2+t).
\]
We use the first comparison now and save the second for the
change of support.

Leave \(t\) unused and assign \(Q_0,P_2\) to helpers \(1,2\).
Both meet their floors and satisfy mutual EFX, since \(Q_0\)
is a deletion of \(P_1\) and helper~\(1\) prefers \(Q_0\) to
\(P_2\). Helper~\(1\) even covers \(B+t\) in full. The omission
property at \(t\) therefore forces helper~\(2\) to fail the
deletion test against \(B+t\). Since \(L+t=P_1-w\) is also
a deletion of \(P_1\), we obtain
\[
       v_2(B+t)\ge\tau_2(B+t)>v_2(P_2)>v_2(L+t).
\]
Subtracting \(v_2(t)\) from the two ends yields \(v_2(L)<y_2\).

\emph{Three unused goods prove \textup{(a)}.}
If \(\tau_2(P_2)>y_2\), let \(e\) be a cheapest good of \(P_2\)
for helper~\(2\). Give \(L\) to helper~\(1\) and \(P_2-e\) to
helper~\(2\). They are envy-free, since
\[
   v_1(L)>v_1(P_2)\ge v_1(P_2-e),\qquad
   v_2(P_2-e)>y_2>v_2(L).
\]
Each helper receives more than \(y_i>f_i\), yet \(p,q,e\) are
unused. This contradicts Lemma~\ref{core:unused}\textup{(iii)(a)}
applied to \(L+(P_2-e)\). Genericity excludes equality since
\(B\) is nonempty and disjoint from \(P_2\).
Thus \(\tau_2(P_2)<y_2\).

\emph{Moving \(t\) proves \textup{(b)}.}
The pair \((Q_0,P_2+t)\) is a support. Helper \(1\) prefers
\(Q_0\) to \(P_2+t\) and to \(B\) by the two strict comparisons
above. Helper \(2\) already prefers \(P_2\) to \(B\) and to
\(Q_0\), a deletion of \(P_1\). Moreover, deleting \(w\) from
\(Q_0=P_1-t\) leaves \(L\), so
\(\tau_1(P_1-t)\ge v_1(L)>y_1\).

\emph{Minimizing over supports.}
Now choose a support minimizing
\(D_*=\max\{\tau_3(P_1),\tau_3(P_2)\}\).
By symmetry assume \(D_*=\tau_3(P_1)\). Use \textup{(b)} to
move \(t\) from \(P_1\) to \(P_2\). Since \(P_1-t\) is nonempty,
\[
        \tau_3(P_1-t)<v_3(P_1-t)\le\tau_3(P_1)=D_* .
\]
By minimality, the new maximum is at least \(D_*\), so it comes
from \(P_2+t\). Applying \textup{(a)} to the new support with
the helpers interchanged gives \(\tau_1(P_1-t)<y_1\),
contradicting \textup{(b)}.
\end{proof}

\subsection{Full coverage at the critical value}\label{step:links}

We first finish \textup{(iii)} under the ordinary convention.
We then use the stronger convention to prove \textup{(i)}.

\begin{lemma}\label{core:linked}
If \(S\) is high and \(S,T\) are jointly-vacant, at most one
helper \(i\) satisfies \(v_i(T)>\tau_i(S)\).
\end{lemma}

\begin{proof}
First suppose \(S=S_0\) is minimal high. If \((S_0,T)\) has a
direct realization, \eqref{core:arrow1} in Lemma~\ref{core:arrow}
gives two helpers with \(\tau_i(S_0)>v_i(T)\).
Otherwise apply Proposition~\ref{core:twoactive} with
\((A,B)=(S_0,T)\). Indeed, \(S_0\) cannot be a vacancy, and
\(S_0,T+g\) cannot be jointly-vacant for any outside good \(g\),
since both are high. These are the cases \(r=1,2\) of
Proposition~\ref{main:price}\textup{(i)}. Thus at most one
helper satisfies \(v_i(T)>\tau_i(S_0)\).

For arbitrary high \(S\), choose a minimal high \(S_0\subseteq S\).
By absorption in Section~\ref{core:threshold}, \(S_0,T\) remain
jointly-vacant. Since \(\tau_i(S_0)\le\tau_i(S)\), each helper
with \(v_i(T)>\tau_i(S)\) also satisfies \(v_i(T)>\tau_i(S_0)\).
This proves \textup{(iii)}.
\end{proof}

\begin{lemma}\label{core:equality}
A full-coverage assignment exists. The maximum value of a vacancy
to agent~\(4\) is \(K\).
\end{lemma}

\begin{proof}
\emph{First seat two helpers who cover \(T\) in full.}
Among all minimal high bundles jointly-vacant with \(T\), choose
\(S_0\) minimizing \(\Phi(S_0)\). Such candidates exist. In a
pair attaining \(K>0\), the less valuable bundle to agent~\(4\)
is \(T\) by genericity, and the other is high. Shrink the latter
to a minimal high subset using Section~\ref{core:threshold}.

If \((S_0,T)\) had a direct realization, Lemma~\ref{core:arrow}
would give a minimal high \(S_1\subsetneq P\) with
\(\Phi(S_1)<\Phi(S_0)\). Return to the original partition with
\(S_0,P,Q\) occupied and \(T\) free. Release the holder of \(P\).
The other two helpers remain seated, so \(P,T\) are jointly-vacant.
Shrinking \(P\) to \(S_1\) shows that \(S_1,T\) are jointly-vacant,
contradicting minimality of the potential.

Lemma~\ref{core:prescribe} therefore gives a realization in which
both holders strictly prefer their receipts to \(T\). This lets
us switch to the stronger convention with \(T\) first.

\emph{Enlarge the other free bundle.}
Choose an inclusion-maximal \(U\supseteq S_0\) such that \(T,U\)
are jointly-vacant with both holders covering \(T\) in full.
We can start with \(U=S_0\). In choosing \(U\) we allow both
the holders and their bundles to change. Thus no outside good
\(g\) can be added to \(U\) in any realization under this convention.

\smallskip
\noindent\begin{minipage}{\linewidth}
\emph{Reverse the roles of the free bundles.}
In the first application of Proposition~\ref{core:twoactive} the
helpers must cover \(S_0\) on deletion. Now they must cover \(T\)
in full, and \(U\) is the other free bundle. The two settings are
summarized below.
\begin{center}
\begin{tabular}{@{}lcccc@{}}
\toprule
Convention & \((A,B)\) & Available goods & Floor \(f_i\) & Activity test \\
\midrule
Ordinary & \((S_0,T)\) & \(M-S_0\) & \(\tau_i(S_0)\) & \(v_i(T)>\tau_i(S_0)\) \\
Full coverage of \(T\) & \((T,U)\) & \(M-T\) & \(v_i(T)\) & \(v_i(U)>v_i(T)\) \\
\bottomrule
\end{tabular}
\end{center}
\end{minipage}
\par\smallskip
Suppose no full-coverage assignment exists. Then \(T\) is not a
vacancy under the stronger convention. This is precisely
condition \textup{(i)} of Proposition~\ref{core:twoactive} for
the second row. Indeed, a complete feasible allocation on \(M-T\)
with floors \(v_i(T)\) would give full coverage. Thus
Section~\ref{sec:commoncut} again rules out witnesses, now on
\(M-T\).

Maximality of \(U\) gives condition \textup{(iii)}. In particular,
if two helpers hold disjoint bundles in \(M-(T+U)\), meet their
floors and satisfy mutual EFX while leaving some \(g\in M-(T+U)\)
unused, at least one must
strongly envy \(U+g\). Otherwise they could absorb the remaining
goods outside \(T,U+g\) while still covering \(T\) in full,
contradicting maximality.

If \((T,U)\) had no direct realization under the stronger
convention, condition \textup{(ii)} would also hold.
Proposition~\ref{core:twoactive} would then allow at most one
active helper in the second row.

But Lemma~\ref{core:linked} and genericity give at least two
helpers with \(\tau_i(S_0)>v_i(T)\), since \(T\) is nonempty
and disjoint from \(S_0\). For each of them,
\[
              v_i(U)\ge v_i(S_0)\ge\tau_i(S_0)>v_i(T).
\]
Thus at least two helpers are active in the second row.
A direct realization must therefore exist. The third helper
cannot take \(T\), since this would leave the high bundle \(U\)
as a vacancy, contrary to Proposition~\ref{main:price}\textup{(i)}.
She must take \(U\) while covering \(T\) in full. This gives a
full-coverage assignment, a contradiction. This proves
Lemma~\ref{lem:links}\textup{(i)}.
Since \(v_4(T)=K\) and no high bundle is a vacancy, the
maximum is \(K\).
\end{proof}

\section{Proof of Lemma~\ref{lem:marks}}
\label{append:marks}

In Section~\ref{sec:vary}, we introduced marks to allow
the bundles \(P_1,P_2\), the spare good \(h\), and the identity
of the second holder to vary. Our goal is to select a low mark
that maximizes the utility of the active helper. This mark
will serve as the starting point for the exchange in
Appendix~\ref{append:exchange}. The present appendix proves
Lemma~\ref{lem:marks}, which establishes the properties of
marks needed for this selection.

Recall from Appendix~\ref{append:common-four} that the number
of unused goods can substantially restrict the valuations
of the helpers. In particular, by Lemma~\ref{core:unused}(ii),
if two helpers meet their floors, satisfy mutual EFX, and
strictly prefer their respective bundles to \(T\), then
leaving at least two goods unused forces the remaining
helper to value both occupied bundles below her floor.
Lemma~\ref{lem:marks}(i) extends this conclusion to marks,
where only one good \(h\) remains unused but both holders
are additionally required to cover \(S+h\) on deletion.

The proof of Lemma~\ref{lem:marks}(i) occupies
Sections~\ref{s:chapter}--\ref{s:last}.
Suppose for a contradiction that agent~\(3\) values
at least one of \(P_1,P_2\) above her floor.
She can then take her preferred bundle of the two.
By Lemma~\ref{core:unused}(i), this forces \(P_2\) to be
shared by agents~\(2\) and \(3\).
We use the restrictions on shared bundles developed in
Part~II of Appendix~\ref{append:common-four} to investigate
how these two helpers value the remaining goods.
In particular, we show that they have distinct cheapest
goods in \(P_2\). By examining the exchanges involving
these two goods, we eventually rule out the possibility
that \(P_2\) is shared by these helpers.

Having established how the remaining helper values the
two occupied bundles, we turn to the cross values of
the two holders. Section~\ref{core:crosschapter} shows
that if \(v_2(P_1)>f_2\), then \(v_1(P_2)>f_1\).
Section~\ref{core:oppchapter} establishes the converse.
Together, these results prove Lemma~\ref{lem:marks}(ii),
which states that at every mark, the two cross values
are either both above or both below their respective
utility floors.

To exclude the former possibility, we impose an additional
maximality condition on the mark.
In Section~\ref{core:highchapter}, we fix the identity of
the second holder and consider a mark that is Pareto maximal
with respect to the utilities of the two holders. We show
that the two cross values cannot both exceed their respective
floors at such a mark. Consequently, every such mark is low,
proving Lemma~\ref{lem:marks}(iii). As shown in
Lemma~\ref{lem:selection}, this allows us to select a low
mark while maximizing the utility of the active helper
over all marks.

\subsection{A bundle available to two agents}\label{s:chapter}

We work in the setting of Proposition~\ref{prop:physical}.
We will show that two helpers' comparisons of \(P_1\) and \(P_2\)
with the other bundles already force the third helper to value
both \(P_1\) and \(P_2\) below her floor. Fix \(S,T\) and consider
the helpers on \(M-S\) with
\[
 f_i=\tau_i(S)\qquad (i\in\{1,2,3\}).
\]
We number the helpers so that \(v_1(T)>f_1,\ v_2(T)<f_2,\ v_3(T)<f_3\).
We may interchange agents~\(2\) and \(3\) along with their floors.

We first prove Lemma~\ref{lem:marks}(i).
Recall that for a fixed choice of agent~\(2\), a partition
\(M\setminus(S\cup T)=P_1+P_2+h\), with \(h\) a single good,
defines a mark precisely when
\begin{equation}\label{s:pair}
\begin{aligned}
 v_1(P_1)&>\max\{v_1(T),v_1(S),f_1+v_1(h),\tau_1(P_2)\},\\
 v_2(P_2)&>\max\{v_2(S),f_2+v_2(h),\tau_2(P_1)\}.
\end{aligned}
\end{equation}
Our goal is to show that these inequalities imply
\(v_3(P_1)<f_3\) and \(v_3(P_2)<f_3\).

We argue by contradiction and complete the proof in
Section~\ref{s:end}. Suppose that at least one of \(P_1,P_2\)
meets agent~\(3\)'s floor. She can then take whichever of
the two she prefers. By \eqref{s:pair},
agents~\(1\) and \(2\) can take \(P_1\) and \(P_2\), respectively.
Since \(h\) is unused, Lemma~\ref{core:unused}(i) implies that
exactly one of the two bundles is shared. If \(P_1\) were shared,
agent~\(2\) would be the sole possible holder of \(P_2\) and,
by the same lemma, would strongly envy \(T+h\). But agent~\(2\)
is inactive, so \eqref{s:pair} gives
\(v_2(P_2)>f_2+v_2(h)>v_2(T+h)\).
Thus \(P_2\) is shared and only agent~\(1\) can take \(P_1\).
It follows that agent~\(3\), like agent~\(2\), can take \(P_2\)
against \(P_1\).

We first use the comparisons of Section~\ref{sec:shared} to study
transfers from \(T\). In the partition \(P_1,P_2,S+h,T\),
\eqref{s:pair} ensures that agents~\(1\) and \(2\) can be seated
at \(P_1\) and \(P_2\), respectively. In Section~\ref{s:real},
we temporarily assume that agent~\(3\) can also be seated at
\(S+h\). Under this \emph{realization hypothesis}, giving \(T\)
to agent~\(4\) leaves only her EFX comparisons to check. She
strongly envies \(S+h\), since deleting \(h\) leaves the high
bundle \(S\). We will move a good of \(S\) to \(P_1\) while
keeping all three helpers seated. Since a complete EFX allocation
is impossible, some occupied bundle must still have a high deletion.

We use this argument to prove Lemma~\ref{s:deletions},
which gives \(\tau_i(P_2)>\max\{v_i(S),\tau_i(P_1+h)\}\)
for each \(i\in\{2,3\}\). From Section~\ref{s:trim} onward,
these bounds are all we need from the realization hypothesis.
Proposition~\ref{s:nonexist} shows that they are incompatible
with \eqref{s:pair} when agents~\(2\) and \(3\) share \(P_2\).
Finally, in Section~\ref{s:end} we show that if agent~\(3\)
cannot be seated at \(S+h\), we can either obtain a realization
by interchanging agents~\(2\) and \(3\) or derive the same
bounds directly.

\subsubsection{Local comparisons}\label{s:local}

We refer to the assumptions of Section~\ref{sec:shared} as
our \emph{local hypotheses}.
For a split \(M\setminus(S\cup T)=P_1+P_2+h\), agent~\(1\) can
take \(P_1\) against \(P_2\) and prefers \(P_1\) to \(T\).
Both agents~\(2\) and \(3\) can take \(P_2\) against \(P_1\).
At this stage we impose no EFX requirements toward \(S+h\).
The next two lemmas specify which additional inequalities
from \eqref{s:pair} they require.

We call agents~\(2\) and \(3\) the endpoints of \(P_2\) and write
\[
 F=P_1+h,\qquad s_i=v_i(P_2),\qquad d_i=\max\{f_i,\tau_i(P_2)\}.
\]
Thus \(d_i\) is the utility agent~\(i\) needs to meet her floor
and cover \(P_2\) on deletion. We have \(v_1(P_1)>d_1\) and
\(s_i>d_i\) for both endpoints. By \eqref{shared:totals},
\begin{equation}\label{s:basic}
 v_i(F+T)<2d_i,\qquad v_i(P_1)<d_i\quad(i\in\{2,3\}).
\end{equation}

We use the omission property and the support bound of
Proposition~\ref{prop:physical}(i)--(ii). By
Proposition~\ref{main:price}(ii), there is neither a complete
feasible allocation nor a witness on \(M-S\) at the given floors.
Unless otherwise specified, we list bundles in the order of
agents~\(1,2,3\) and use the floors \(f_i=\tau_i(S)\).

Agent~\(1\) prefers \(P_1\) to \(T\), yet she strongly envies
\(T+h\) by Lemma~\ref{core:unused}(i). To eliminate this strong
envy, we transfer a subset \(Z\) of \(T\) to \(P_1\), leaving
\(h\) with \(T-Z\). The transfer must be large enough for
agent~\(1\) to cover \(T-Z+h\) on deletion with \(P_1+Z\),
yet small enough that \(v_1(T-Z)>f_1\). This is precisely the
condition \eqref{s:smallz} on \(Z\) in Lemma~\ref{main:addfromT}.
It will allow us to use the same \(Z\) in exchanges involving
deletions of \(F\).

\begin{lemma}\label{s:keep}
Under the local hypotheses, suppose \(v_1(P_1)>f_1+v_1(h)\).
Let \(r=v_1(T+h)-v_1(P_1)\) and let \(p\) be the cheapest
good in \(F\) for agent~\(1\). Then
\begin{equation}\label{s:r}
 0<r<\min\{v_1(h),v_1(T)-f_1\},\qquad 2v_1(p)>2v_1(h)-r .
\end{equation}
Moreover, there exists a nonempty \(Z\subsetneq T\) such that,
with \(T'=T-Z\),
\begin{align}
 v_1(Z)+\tau_1(Z)&<r,\qquad v_1(T')>f_1+\tau_1(Z),\label{s:zsmall}\\
 v_1(P_1+Z)&>\tau_1(T'+h),\qquad v_1(T'+h)>v_1(P_1),\label{s:zcover}\\
 v_i(T'+h)&<d_i\qquad(i\in\{2,3\}).\label{s:zopposite}
\end{align}
\end{lemma}

\begin{proof}
By Lemma~\ref{core:unused}(i), \(v_1(P_1)<\tau_1(T+h)\), so \(r>0\).
Since \(v_1(P_1)>v_1(T)\), we have \(r<v_1(h)\), while
\(v_1(P_1)>f_1+v_1(h)\) gives \(r<v_1(T)-f_1\).
By Lemma~\ref{main:activecheck},
\(v_1(T+p)\ge\tau_1(T+p)>v_1(F-p)\). Rearranging gives
\(2v_1(p)>v_1(F)-v_1(T)=2v_1(h)-r\), proving \eqref{s:r}.
In particular, every good in \(F\) is worth more to agent~\(1\)
than \(v_1(h)-r=v_1(P_1)-v_1(T)\).

Choose \(Z\subseteq T\) to minimize the gap in value to agent~\(1\)
between \(P_1+Z\) and \(T-Z+h\), namely \(\lvert 2v_1(Z)-r\rvert\).
Since \(v_1(P_1)<\tau_1(T+h)\) and \(v_1(h)>r\),
Lemma~\ref{core:fixedcut} applies with \(U=P_1\), \(V=\{h\}\)
and \(E=T\). It gives \eqref{s:zcover} and
\(0<v_1(Z)\le v_1(Z)+\tau_1(Z)<r\).
Thus \(Z\ne\varnothing\), and \(r<v_1(T)-f_1\) implies
\(v_1(T-Z)>f_1+\tau_1(Z)\). This proves \eqref{s:zsmall}
and ensures that \(Z\ne T\).

Finally, fix \(P_2\) and apply Lemma~\ref{c:comparison} with
\(P=T'+h\), \(Q=P_1+Z\) and \(k=1\).
By \eqref{s:zcover}, agent~\(1\) values both bundles at least
as much as \(P_1\) and covers \(P\) on deletion with \(Q\).
Moreover, \(Q\) contains \(P_1\), which is compatible with \(P_2\)
since \(v_1(P_1)>d_1\) and both endpoints cover \(P_1\) on
deletion when holding \(P_2\). The lemma therefore gives
\(v_i(T'+h)<d_i\) for both endpoints, proving \eqref{s:zopposite}.
\end{proof}

\subsubsection{How one endpoint's deletion bound restricts the other}\label{s:crosssec}

To rule out a deletion of \(F\) that agent~\(2\) could take
against \(P_2\), we first show that its existence would put
every deletion of \(P_2\) below agent~\(3\)'s floor.
Only agent~\(2\) needs the extra margin above her floor at \(P_2\)
in this argument. When both endpoints have this margin, we can
interchange them.

\begin{lemma}\label{s:cross}
In the local setting suppose \(v_1(P_1)>f_1+v_1(h)\) and \(v_2(P_2)>f_2+v_2(h)\).
Then
\[
 \tau_2(F)>d_2\quad\Longrightarrow\quad \tau_3(P_2)<f_3 .
\]
\end{lemma}

\begin{proof}
Suppose \(\tau_2(F)>d_2\) and \(\tau_3(P_2)>f_3\).
Let \(z\) be cheapest in \(F\) for agent~\(2\) and \(e\) cheapest in
\(P_2\) for agent~\(3\).  By \eqref{s:basic}, \(z\in P_1\). Put
\[
 W=P_1-z,\qquad Q=W+h,\qquad H=P_2-e,\qquad g=v_2(Q)>d_2.
\]
By \eqref{s:sidecaps} we have \(v_1(P_2)<f_1\).
Agents~\(1\) and \(3\) holding \(P_1\) and \(H\), respectively,
prefer their own bundles to \(T\) and to each other's bundles,
since \(v_3(P_1)<d_3=v_3(H)\). With \(h,e\) unused,
Lemma~\ref{core:unused}(ii) gives \(v_2(H)<f_2\).
It follows that
\begin{equation}\label{s:crossb}
 v_2(e)>v_2(h)>v_2(z),\qquad \tau_2(H+z)\le\tau_2(P_2)<g,
\end{equation}
since \(v_2(e)=s_2-v_2(H)>v_2(h)\) and replacing \(e\) by the
cheaper good \(z\) cannot increase the maximum deletion value.

We now transfer goods from \(T\) to \(Q\) to bound the value of
\(z\) to agent~\(3\). Take \(Z,T'\) from Lemma~\ref{s:keep}.
Since \(v_1(T')>f_1\) and \(v_2(Q)>d_2\), Lemma~\ref{main:addfromT}
gives
\begin{equation}\label{s:crossk}
 v_2(Q+Z)<s_2,\qquad v_3(Q+Z)<f_3,\qquad v_1(Q+Z)<f_1 .
\end{equation}
Consider the allocation \(T'+z,Q+Z,P_2\). Agent~\(1\) prefers
her bundle to both others. Agent~\(2\) covers \(P_2\) on deletion
and \(T'+z\) in full, since \eqref{s:basic} gives
\(v_2(T+z)<2d_2-g<d_2\). Agent~\(3\) prefers \(P_2\) to \(Q+Z\)
by \eqref{s:crossk}. Thus \(\tau_3(T'+z)>s_3\), since otherwise
we would have a complete feasible allocation.
As \(v_3(T'+h)<d_3=v_3(H)\), this implies
\begin{equation}\label{s:crossc}
 v_3(z)>v_3(e+h),\qquad v_3(Q+e)<v_3(P_1)<v_3(H).
\end{equation}

Exchange \(z\) and \(e\) between \(P_1\) and \(P_2\), giving
\(W+e,H+z\) to agents~\(2\) and \(3\), respectively.
Agent~\(3\) covers \(W+e\) and \(T+h\) in full by
\eqref{s:crossc} and \(v_3(T)<f_3<v_3(H)\).
Agent~\(2\) covers \(H+z\) on deletion by \eqref{s:crossb}.
By the omission property at \(h\), agent~\(2\) must strongly
envy \(T+h\). Hence
\[
 g+v_2(e)-v_2(h)<v_2(T+h)<d_2+v_2(Z)
\]
by \eqref{s:zopposite}. Subtracting \(g>d_2\) gives
\(v_2(e)-v_2(h)<v_2(Z)\). In particular
\begin{equation}\label{s:crossz}
 v_2(H+Z)>s_2-v_2(h)>f_2,\qquad v_2(Z)<v_2(e),
\end{equation}
where the second bound uses \(v_2(Q+Z)<s_2\) and \(g>v_2(H)\).

Lemma~\ref{comb:enlarge} gives \(v_1(P_2+Z+h)<f_1\), since
\(v_1(T')>f_1\). In particular \(v_1(H+Z)<f_1\).
Consider \(T',Q+e,H+Z\), leaving \(z\) unused.
Since \(g>v_2(H)\), \eqref{s:crossz} gives
\(v_2(Q+e)>s_2>v_2(H+Z)>f_2>v_2(T')\),
so agent~\(2\) would witness toward \(H+Z\) if this allocation
were feasible. Agent~\(3\) prefers \(H+Z\) to both other bundles
by \eqref{s:crossc} and \(v_3(H)>f_3>v_3(T)\).
Thus \(\tau_1(Q+e)>v_1(T')\). The deletion giving this inequality
cannot remove \(e\), since \(v_1(Q)<f_1\). It must remove a good
of \(Q\subseteq F\), so for \(p\) cheapest in \(F\) for agent~\(1\),
we have \(v_1(Q+e)>v_1(T')+v_1(p)\). Hence
\[
\begin{aligned}
 v_1(H+z)&=v_1(P_2+Z+h)+v_1(P_1)-v_1(Z)-v_1(Q+e)\\
       &<f_1+v_1(P_1)-v_1(T)-v_1(p)<f_1 ,
\end{aligned}
\]
using \(v_1(p)>v_1(P_1)-v_1(T)\) from \eqref{s:r}.

Finally consider \(T'+e,Q+Z,H+z\). Agent~\(1\) covers both
other bundles in full. Agent~\(2\) covers \(H+z\) on deletion
by \eqref{s:crossb}, and
\[
 v_2(T'+e)=v_2(T'+h)+v_2(e)-v_2(h)<d_2+v_2(Z)<v_2(Q+Z)
\]
by \eqref{s:zopposite} and \eqref{s:crossz}.
Agent~\(3\) covers \(Q+Z\) in full by \eqref{s:crossk} and
\(T'+e\) in full by \eqref{s:crossc} and \(v_3(T)<f_3<v_3(H)\).
This gives a complete feasible allocation, a contradiction.
\end{proof}

\subsubsection{When agent~\(3\) can hold \(S+h\)}\label{s:real}

Suppose agents~\(1\), \(2\), and \(3\) can be seated at
\(P_1,P_2,S+h\), respectively, with \(T\) free and each helper
preferring her bundle to \(T\). Write \(X_3=S+h\). We call such a split
\emph{realized} at \(T\).
In particular \eqref{s:pair} holds, since \(S\) and \(S-x+h\)
for each \(x\in S\) are deletions of \(X_3\). We shall rule out
such a realization when agents~\(2\) and \(3\) share \(P_2\)
against \(P_1\).

Recall that a bundle is high if agent~\(4\) values it above
\(K=v_4(T)\), and clean if it has no high deletion. In proving
Proposition~\ref{s:external}, we will reserve several different
high bundles in place of \(S\), recomputing the floors each time.

When we reserve a high bundle \(\widehat{T}\) in place of \(S\),
Proposition~\ref{main:price}(ii) rules out both a complete feasible
allocation and a witness on \(M-\widehat{T}\) at floors
\(\tau_\ell(\widehat{T})\), even if \(\widehat{T}\) intersects \(T\).
When \(\widehat{T}\) is disjoint from \(T\), we can also use
Observation~\ref{c:changed}(i) to apply the omission property and
Lemma~\ref{core:unused}. If, in addition, \(\widehat{T}\) and \(T\)
are jointly-vacant, part~\textup{(ii)} of that observation gives
at most one active helper, that is, at most one \(\ell\) with
\(v_\ell(T)>\tau_\ell(\widehat{T})\).

We will also use the fact that two helpers in mutual EFX cannot
both cover two disjoint high bundles of unallocated goods on
deletion. Indeed, by Proposition~\ref{prop:absorb}(ii), they could
absorb any other unused goods while preserving mutual EFX and
weakly increasing their utilities. This would make the two high
bundles jointly-vacant, contrary to Proposition~\ref{prop:linked}(iii).

For the two endpoints set
\[
 g_i=\tau_i(F),\qquad r_i=\max\{v_i(S),\tau_i(P_2)\}.
\]
Our first goal is to prove \(\tau_2(F)<d_2\). Suppose instead
that \(\tau_2(F)>d_2\). Then agent~\(2\) prefers her best deletion
of \(F\) to every deletion of \(P_2\), while Lemma~\ref{s:cross}
gives \(\tau_3(P_2)<f_3\). By \eqref{s:capbounds}, each endpoint
prefers some deletion of \(F\) or \(P_2\) to \(S\). It follows
that for both endpoints the best deletion of \(F\) is worth more
than \(S\) and every deletion of \(P_2\). The next proposition
rules out this configuration.

\begin{proposition}\label{s:external}
In a realized split with \(P_2\) shared by agents~\(2\) and \(3\)
against \(P_1\), we cannot have
\begin{equation}\label{s:outside}
 g_i>r_i\quad(i\in\{2,3\}),\qquad
 \tau_j(P_2)<v_j(S)\quad\text{for at least one }j\in\{2,3\}.
\end{equation}
\end{proposition}

Assume \eqref{s:outside} until we complete the proof of
Proposition~\ref{s:external} in Section~\ref{s:dsecond}.
First, \(S\) is minimal high. Indeed, if we reserved a proper high
subset of \(S\), agents~\(1\) and \(2\) could still hold \(P_1,P_2\)
in mutual EFX, meet the new floors and prefer their bundles to
\(T\). With \(h\) and at least one good of \(S\) unused,
Lemma~\ref{core:unused}(ii) would put \(s_3\) below the new floor,
which is at most \(f_3<s_3\).

Also \(F\) is clean. Otherwise let \(J\) be a minimal high proper
subset of \(F\) and put \(L=P_2+(F-J)\). For both endpoints,
\[
 \tau_i(L)\ge s_i>\max\{\tau_i(S),\tau_i(J)\}
\]
by \eqref{s:capbounds}. By Proposition~\ref{main:price}(iii)(c),
both endpoints could cut \(T+L\) at their respective thresholds
against \(S,J\), contrary to part~\textup{(iii)(b)} of the same
proposition. In particular \(v_4(P_1)<K\).

Let \(z_i\) be cheapest in \(F\) for endpoint \(i\), and
\(H_i=F-z_i\).  By \eqref{s:basic}, \eqref{s:sidecaps} and
\eqref{s:outside},
\begin{equation}\label{s:outsidez}
\begin{aligned}
 &s_i>g_i=v_i(H_i)>r_i\ge d_i,\qquad v_i(T+z_i)<d_i,\\
 &v_1(P_2),v_1(H_i)<f_1,\qquad v_1(z_i)>2v_1(h).
\end{aligned}
\end{equation}
Here \(s_i>g_i\) by \eqref{s:capbounds}, and the last inequality
follows from \(v_1(F)>f_1+2v_1(h)\) and \(v_1(H_i)<f_1\).
In particular \(z_i\in P_1\). Giving \(T+z_i\) to agent~\(1\) and
\(H_i\) to \(i\) leaves \(S,P_2\) free. Indeed, both agents prefer
their own bundles to each other's and cover \(S,P_2\) on deletion
by \eqref{s:outsidez}. Thus \(v_4(P_2)<K\) by
Proposition~\ref{prop:linked}(iii) and \(P_2\ne T\).

We next balance \(F+T\) for agent~\(1\) so that agent~\(4\)
can choose either part while agent~\(1\) receives the other.
If the endpoints can occupy \(S,P_2\), agent~\(4\) must strongly
envy one of these two bundles even after choosing her favorite
part of \(F+T\).

\begin{lemma}\label{s:dbalance}
Let \(W,J\) partition \(F+T\), both worth at least \(d_1\) to
agent~\(1\), and suppose one contains a subset compatible with
\(P_2\) for endpoints \(2,3\). If each covers the deletions of the
other for agent~\(1\), then
\[
 v_i(W),v_i(J)<d_i\quad(i\in\{2,3\}),\qquad
 v_4(W),v_4(J)<\max\{\tau_4(P_2),\tau_4(S)\}<K .
\]
\end{lemma}

\begin{proof}
The first assertion follows from Lemma~\ref{c:comparison} in both directions.
Choose \(j\) as in \eqref{s:outside}. Give \(S\) to \(j\) and
\(P_2\) to the other endpoint \(i\). Both cover \(W,J\) in full
since \(v_j(S)>d_j\) and \(s_i>d_i\). They satisfy mutual EFX
since \(v_j(S)>\tau_j(P_2)\) and \(s_i>v_i(S)\).
Give agent~\(4\) her favorite of \(W,J\) and agent~\(1\) the other.
Agent~\(1\) meets \(d_1\) and covers agent~\(4\)'s bundle on
deletion by hypothesis. To preclude a complete EFX allocation,
agent~\(4\) must strongly envy \(P_2\) or \(S\). The final bound
follows from \(v_4(P_2)<K\) and minimality of \(S\).
\end{proof}

Let \(p\) be cheapest in \(F\) for agent~\(1\).
By Lemma~\ref{main:activecheck}, \(\tau_1(T+p)>v_1(F-p)\).
Use Lemma~\ref{core:fixedcut} with \(U=F-p,\ V=\{p\},\ E=T\).
The initial gap is less than \(v_1(p)\), since \(v_1(F-p)>v_1(T)\),
and \(p\) is cheapest in \(F\). This yields
\[
 W=F-p+Z,\qquad J=T-Z+p,\qquad
 v_1(W),v_1(J)>v_1(F-p)\ge v_1(P_1)
\]
with mutual coverage on deletion for agent~\(1\). The subset
\(F-p\subseteq W\) is compatible with \(P_2\) by
Lemma~\ref{main:activecheck} and \(v_1(F-p)\ge v_1(P_1)>d_1\).
Thus Lemma~\ref{s:dbalance} applies.
Since \(v_1(J)>v_1(T)\) and \(v_1(J)>f_1+v_1(h)\), we have
\begin{equation}\label{s:dz}
 0<v_1(Z)<v_1(p)\le v_1(h),\qquad v_1(T-Z)>f_1.
\end{equation}
Thus Lemma~\ref{main:addfromT} applies at \(H_i,Z\).  For \(i,j\) the endpoints
in either order we obtain
\begin{equation}\label{s:dcz}
 g_i+v_i(Z)<s_i,\qquad v_j(H_i+Z)<f_j,\qquad v_1(H_i+Z)<f_1 .
\end{equation}

\subsubsection{Ordering the fourth agent's deletion values}\label{s:dordersec}

\begin{lemma}\label{s:dorder}
Under \eqref{s:outside}, we have
\[
                 \tau_4(S)>v_4(P_2)+v_4(h)+v_4(p).
\]
\end{lemma}
\begin{proof}
By \eqref{s:outside}, \eqref{s:dz} and Lemma~\ref{comb:enlarge},
\(v_4(P_2+Z+h)<v_4(T)\). Thus Lemma~\ref{s:dbalance} gives
\[
 \max\{\tau_4(P_2),\tau_4(S)\}>v_4(T-Z+p)>v_4(P_2)+v_4(h)+v_4(p).
\]
Only \(\tau_4(S)\) can attain this maximum. The right-hand
side counts \(v_4(h)\) twice when \(p=h\).
\end{proof}

\subsubsection{Replacing the reserved bundle}\label{s:dreplace}

We use the bound on \(\tau_4(S)\) to free one good of \(S\)
while keeping the reserved bundle high. Let \(e\) be cheapest
in \(S\) for agent~\(4\). Lemmas~\ref{s:dbalance}
and~\ref{s:dorder} give
\[
 v_4(T-Z+p)< v_4(S-e).
\]
Adding \(v_4(Z)\) shows that \(\widehat{T}=S-e+Z\) is high.
We compare it with \(U'=S-e+h\). By \eqref{s:dcz},
\eqref{s:outsidez} and \eqref{s:dz},
\begin{equation}\label{s:dt}
 v_i(\widehat{T})<v_i(S)+v_i(Z)<s_i\quad(i\in\{2,3\}),\qquad
 v_1(\widehat{T})\le f_1+v_1(Z)<v_1(P_1).
\end{equation}

Put \(W_0=P_1+Z,\ J_0=T-Z+h\).  We have
\[
 v_1(J_0)\ge v_1(J)>v_1(F-p)=\tau_1(F),\qquad
 v_1(J_0)>\tau_1(W_0).
\]
Indeed, if \(p\ne h\), replacing \(h\) by \(p\) in \(W\) cannot
increase its deletion value, and \(J,W\) are balanced for
agent~\(1\). At the original floors, \(W_0\) contains the subset
\(P_1\) compatible with \(P_2\). Since \(v_1(J_0)>v_1(P_1)>d_1\),
Lemma~\ref{c:comparison} gives the first inequality below.
Comparing it with \(v_i(P_1+h)=v_i(F)>d_i\) gives the second,
which in turn gives the third.
\begin{equation}\label{s:dh}
 v_i(P_1+Z)<d_i,\qquad v_i(Z)<v_i(h),\qquad v_i(U')>v_i(\widehat{T})
 \quad(i\in\{2,3\}).
\end{equation}

Since \(\widehat{T}\) contains the nonempty subset \(Z\) of \(T\),
we use only Proposition~\ref{main:price}(ii) to obtain the
assumptions of Section~\ref{sec:commoncut} at the new floors
\(\tau_\ell(\widehat{T})\). Put
\[
 d'_\ell=\max\{\tau_\ell(\widehat{T}),\tau_\ell(P_2)\},\qquad
 \ell\in\{1,2,3\}.
\]
Both endpoints meet their new floors at \(P_2\) by \eqref{s:dt}.
The goods outside \(\widehat{T}\) and \(P_2\) form
\(J_0+(P_1+e)\). By \eqref{s:dt} and \(v_1(P_2)<f_1\), we have
\(v_1(J_0)>v_1(P_1)>d'_1\). Since \(v_i(P_1)<s_i\) for both
endpoints, \(P_1\) remains compatible with \(P_2\).
Apply Lemma~\ref{core:light}(i) to \(P_1\) and
Lemma~\ref{c:comparison} to \(J_0,P_1+e\) in both directions.
For each endpoint \(i\) we obtain
\begin{align}
 v_i(J_0)+v_i(P_1+e)&<2d'_i,\label{s:dtot}\\
 v_1(J_0)>\tau_1(P_1+e)&\ \Longrightarrow\ v_i(P_1+e)<d'_i,\label{s:d1}\\
 v_1(P_1+e)>\tau_1(J_0)&\ \Longrightarrow\ v_i(J_0)<d'_i.\label{s:d2}
\end{align}
We now use these bounds to move \(e\) from \(S+h\) to \(P_1\)
in the original realization at \(T\). Since \(S\) is minimal
high, deleting \(h\) from \(U'=S-e+h\) leaves a bundle of value
below \(K\) to agent~\(4\). We will show that \(U'\) still has
a high deletion, which must therefore retain \(h\).

\begin{lemma}\label{s:dirtyu}
We have \(v_i(P_1+e)<s_i\) for each endpoint.  The bundles
\(P_1+e,P_2,U'\) admit a realization at \(T\) with agent~\(1\) on \(P_1+e\),
and \(U'\) has a high deletion.
\end{lemma}

\begin{proof}
We first prove the stronger bound
\begin{equation}\label{s:d3}
                       v_i(P_1+e)<d'_i<s_i\qquad(i\in\{2,3\}).
\end{equation}
The upper bound follows from \eqref{s:dt}. If the first inequality
fails for either endpoint, \eqref{s:d1} gives
\(\tau_1(P_1+e)>v_1(J_0)\). Since \(v_1(J_0)>\tau_1(P_1+h)\),
we must have \(v_1(e)>v_1(h)\). Also
\(v_1(P_1+e)>v_1(J_0)>\tau_1(J_0)\), so \eqref{s:d2} gives
\(v_i(J_0)<d'_i\) for both endpoints.

Put \(L_0=T-Z+e\). Then \(v_1(L_0)>v_1(J_0)>\tau_1(F)\)
and \(v_i(L_0)<r_i\) for both endpoints. Indeed, if
\(d'_i=\tau_i(P_2)\), use \(v_i(L_0)+v_i(F)<2d'_i\) from
\eqref{s:dtot} and \(v_i(F)>r_i\). Otherwise \(d'_i=\tau_i(\widehat{T})\),
so
\[
 v_i(L_0)=v_i(J_0)+v_i(e)-v_i(h)<v_i(S)+v_i(Z)-v_i(h)<v_i(S)
\]
by \eqref{s:dh}. Assign \(L_0,F,P_2\) to \(1,i,j\), respectively,
with \(\widehat{T}\) reserved. Agent~\(1\) covers \(F\) on deletion
and \(P_2,\widehat{T}\) in full. Agent~\(j\) covers \(F\) on
deletion by \eqref{s:capbounds} and \(\widehat{T},L_0\) in full.
Agent~\(i\) covers \(P_2\) on deletion and \(L_0\) in full.
Since Proposition~\ref{main:price}(ii) rules out a complete
feasible allocation, agent~\(i\) must fall short of her new floor
for either choice of \(i\). Thus
\(v_i(S)<v_i(F)<\tau_i(\widehat{T})\), forcing
\(v_i(e)<v_i(Z)\). It follows that
\[
       v_i(P_1+e)<v_i(P_1+Z)<d_i\le r_i<v_i(F)<d'_i
\]
for both endpoints, a contradiction.

We next show that \(v_i(e)<v_i(h)\) for both endpoints.
If \(d'_i=\tau_i(P_2)\), this
follows from \eqref{s:d3} and \(v_i(F)>r_i\). Otherwise
\(v_i(P_1+e)<v_i(\widehat{T})\) gives
\[
 2v_i(e)<v_i(S)-v_i(P_1)+v_i(Z)<2v_i(h)
\]
by \eqref{s:outsidez} and \eqref{s:dh}.
Thus \(v_i(U')>\max\{v_i(S),v_i(\widehat{T})\}\). Choose \(j\) with
\(\tau_j(P_2)<v_j(S)\) as in \eqref{s:outside}. With \(U'\),
agent~\(j\) covers \(P_2\) on deletion and \(P_1+e,T\) in full,
since \(v_j(U')>d'_j\) and \(v_j(U')>v_j(S)>v_j(T)\).
Agent~\(2\) prefers \(P_2\) to \(U'\) since \(U'\) is a deletion
of \(S+h\) in the original realization.

If \(j=2\), let agent~\(3\) choose her favorite of \(P_2,U'\)
and give the other to agent~\(2\). Her choice is worth at least
\(s_3>d'_3\) to agent~\(3\), so she covers \(P_1+e\) in full by
\eqref{s:d3}. If \(j=3\), give \(U'\) to agent~\(3\) and \(P_2\)
to agent~\(2\). In either case each endpoint \(i\) values her
bundle above both \(d'_i\) and \(v_i(T)\). Give agent~\(1\)
the bundle \(P_1+e\). She covers all other bundles in full since
\(v_1(P_2)<f_1\) and \(v_1(P_1)>\max\{v_1(T),\tau_1(S+h)\}\).

Suppose \(U'\) is clean. In the new realization, agent~\(4\)
would strongly envy some occupied bundle if she received \(T\).
Since \(v_4(P_2),v_4(P_1)<K\), a deletion \(L=P_1+e-q\) must
be high for some \(q\in P_1\).

Put \(G=J_0+q\), so \(M=L+\widehat{T}+P_2+G\).
Both endpoints value \(L\) below their respective \(d'_i\).
If each valued \(G\) above \(d'_i\), both could cut \(P_2+G\)
at these thresholds. By Proposition~\ref{prop:absorb}(i),
they could then divide \(P_2+G\) in mutual EFX while covering
both high bundles \(L,\widehat{T}\) on deletion, a contradiction.

Give \(P_2\) to an endpoint \(i\) with \(v_i(G)<d'_i\).
Give agent~\(1\) her favorite of \(L,G\). She prefers it to both
\(P_2\) and \(\widehat{T}\) since \(v_1(G)>v_1(P_1)\).
She must choose \(L\), or two high bundles would remain free.
If the remaining endpoint valued \(G\) above her threshold,
she could receive \(G\), covering \(L\) in full and
\(P_2,\widehat{T}\) on deletion. This would leave the high
bundle \(\widehat{T}\) vacant. Hence \(v_i(G)<d'_i\) for both
endpoints, and \(v_i(T+q)<v_i(G)\) by \eqref{s:dh}.
The same holders of \(P_2,U'\) as before now cover \(L,T+q\)
in full, leaving two high bundles free, a contradiction.
\end{proof}

\subsubsection{A second change of the reserved bundle}\label{s:dsecond}

\begin{proof}[Completion of the proof of Proposition~\ref{s:external}]
By Lemma~\ref{s:dirtyu} and minimality of \(S\), a high deletion of
\(U'\) has the form
\[
 J_1=S-e-t+h,\qquad t\in S-e .
\]
Then \(v_4(t)<v_4(h)\) since \(v_4(S-e)<K\).
As \(J_1\) is disjoint from \(T\), Observation~\ref{c:changed}(i)
gives the omission property with \(J_1\) reserved. Agents~\(1\)
and \(2\) holding \(P_1,P_2\) in mutual EFX meet the new floors
since \(J_1\subseteq S+h\). Both prefer their bundles to \(T\),
and \(e,t\) are unused. Thus Lemma~\ref{core:unused}(ii) gives
\[
 s_3<\tau_3(J_1),\qquad v_3(t)<v_3(h),
\]
where the last inequality follows from \(s_3>v_3(S)\).
In particular, in the realization of Lemma~\ref{s:dirtyu} we may
give \(U'\) to agent~\(3\) and \(P_2\) to agent~\(2\), since
\(v_3(U')>s_3>v_3(P_1+e)\).

To identify the active helper at \(J_1\), recall that in the
original realization agents~\(1\) and \(2\) leave \(T,S+h\)
jointly-vacant. Since \(J_1\subseteq S+h\),
Proposition~\ref{prop:linked}(i) gives joint-vacancy of \(T,J_1\).
We claim that agent~\(1\) is active at \(J_1\).
Otherwise \(\tau_1(J_1)>v_1(T)>f_1\).  Deleting \(h\) from \(J_1\)
would give a subset of a deletion of \(S\), so a cheapest good in
\(J_1\) lies in \(S-e-t\).  Therefore
\[
 \tau_1(J_1)\le f_1+v_1(h)-v_1(e+t),\qquad v_1(e+t)<v_1(h).
\]
In the original realization of Section~\ref{s:real}, agent~\(3\)
held \(S+h=J_1+e+t\). Deleting a cheapest good of \(J_1\) for
agent~\(1\) leaves both \(e\) and \(t\) in that bundle. Hence
\[
 v_1(P_1)>\tau_1(S+h)\ge \tau_1(J_1)+v_1(e+t)>v_1(T+e+t).
\]
Let agent~\(2\) add her favorite of \(e,t\) to \(P_2\),
and add the other good to \(T\). Keep agent~\(1\)
on \(P_1\). Agent~\(2\) prefers her enlarged bundle to the enlarged \(T\),
and agent~\(1\) covers the enlarged \(P_2\) even in full since
\(v_1(P_2)<f_1\) and \(v_1(P_1)>f_1+v_1(h)\).
The two holders still cover all other bundles on deletion,
leaving the high bundles \(J_1\) and a strict enlargement of \(T\)
free. This contradiction proves the claim.

By Observation~\ref{c:changed}(ii) with \(A=J_1\), agent~\(2\)
is therefore inactive at \(J_1\). Applying the same deletion
argument for agent~\(2\) gives
\[
 s_2>\tau_2(S+h)\ge \tau_2(J_1)+v_2(e+t)>v_2(T+e+t).
\]
Now give \(P_1+e,P_2\) to agents~\(1\) and \(2\), respectively.
They satisfy mutual EFX by Lemma~\ref{s:dirtyu} and cover \(J_1\)
on deletion. Since agent~\(2\) covers \(T+t\) in full, agent~\(1\)
must strongly envy \(T+t\), forcing \(v_1(t)>v_1(e)\).
Exchanging \(e\) and \(t\), agent~\(1\) holding \(P_1+t\) covers
\(T+e\) in full and still covers \(P_2,J_1\) on deletion.
Thus agent~\(2\) holding \(P_2\) must strongly envy \(P_1+t\),
or \(J_1,T+e\) would be jointly-vacant. Since \(v_2(P_1)<s_2\),
the deletion she prefers to \(P_2\) must retain \(t\). Hence
\[
 v_2(t)>s_2-\tau_2(P_1)>v_2(h),
\]
the last step using \(\tau_2(P_1)+v_2(h)\le g_2<s_2\).
In particular \(z_2\) is cheapest in \(P_1\) for agent~\(2\) and
\begin{equation}\label{s:dH}
 H=P_1-z_2+t,\qquad v_2(H)>s_2,\qquad v_3(H)<s_3 .
\end{equation}
Indeed \(v_3(t)<v_3(h)\) and \(v_3(P_1-z_2+h)\le g_3<s_3\).

To exploit the difference between the endpoints' values of \(H\),
we now replace \(t\) in \(S\) by goods from \(T\).
Take \(Z_1\) from Lemma~\ref{s:keep}, and put \(L=T-Z_1+h\).
We have \(v_1(Z_1)<\min\{v_1(h),v_1(T)-f_1\}\), \(v_1(L)>v_1(P_1)\),
\(v_1(P_1+Z_1)>\tau_1(L)\), and \(v_i(L)<d_i\) for both endpoints.
Also \(v_2(P_1+Z_1)<v_2(H_2+Z_1)<s_2\) by \(v_2(z_2)<v_2(h)\)
and Lemma~\ref{main:addfromT}. Thus agent~\(1\) on \(P_1+Z_1\) and agent~\(2\)
on \(P_2\) leave \(S,L\) free. This gives \(v_4(L)<K\) since
\(L\ne T\).
Consequently \(v_4(Z_1)>v_4(h)>v_4(t)\), and \(\widehat{T}_1=S-t+Z_1\) is high.

By Lemma~\ref{main:addfromT} at \(H_i,Z_1\),
\[
 v_i(\widehat{T}_1)<v_i(S)+v_i(Z_1)<s_i,\qquad
 v_1(\widehat{T}_1)\le f_1+v_1(Z_1)<v_1(P_1).
\]
Again the reserved bundle \(\widehat{T}_1\) intersects \(T\),
so we use Proposition~\ref{main:price}(ii) alone to obtain the
assumptions of Section~\ref{sec:commoncut} at the new floors.
Both endpoints meet these floors at \(P_2\), and \(P_1\) is
light by \eqref{s:basic}. The disjoint bundles \(P_1,L\) are
both worth more than \(\max\{\tau_1(\widehat{T}_1),\tau_1(P_2)\}\)
to agent~\(1\). Define
\(d''_i=\max\{\tau_i(\widehat{T}_1),\tau_i(P_2)\}\).
By Lemma~\ref{core:light}(i),
\begin{equation}\label{s:dend}
 v_i(P_1+t)+v_i(L)<2d''_i\qquad (i\in\{2,3\}).
\end{equation}

Consider \(L,H,P_2\) at the floors of \(\widehat{T}_1\), with
\(H\) as in \eqref{s:dH} and \(z_2\) unused. Both endpoints
meet their floors and prefer their own bundles to both others
by \eqref{s:dH} and \(v_i(L)<d_i<s_i\). Since \(s_2>v_2(L)\),
agent~\(2\) would witness toward \(P_2\) if the allocation were
feasible. As \(v_1(L)>v_1(P_1)\), agent~\(1\) meets her floor
and covers \(P_2\) in full. Thus \(\tau_1(H)>v_1(L)\), giving
\(v_1(t)>v_1(z_2)>2v_1(h)\) by \eqref{s:outsidez}.
For \(W_1=T-Z_1+t\), we obtain
\[
 v_1(W_1)>v_1(P_1)+v_1(h)=v_1(F),\qquad v_3(W_1)<v_3(L)<s_3 .
\]
In addition
\[
 v_2(Z_1)<s_2-g_2\le s_2-\tau_2(P_1)<v_2(t).
\]
Thus \(v_2(\widehat{T}_1)<v_2(S)\), giving \(d''_2\le r_2<v_2(F)\).
By \eqref{s:dend},
\[
 v_2(W_1)+v_2(F)=v_2(P_1+t)+v_2(L)<2d''_2<2v_2(F).
\]
Finally give \(W_1,F,P_2\) to agents~\(1\), \(2\), and \(3\), respectively.
Agent~\(1\) covers \(F,P_2,\widehat{T}_1\) in full.
Agent~\(2\) covers \(W_1,\widehat{T}_1\) in full and \(P_2\)
on deletion by the last display and \(v_2(F)>r_2\).
Agent~\(3\) covers \(W_1,\widehat{T}_1\) in full and \(F\)
on deletion by \eqref{s:capbounds}. This gives a complete feasible
allocation on \(M-\widehat{T}_1\), contrary to
Proposition~\ref{main:price}(ii).
\end{proof}

\begin{corollary}\label{s:externalb}
In a realized split with \(P_2\) shared by agents~\(2\) and \(3\)
against \(P_1\),
\[
 \tau_2(F)<d_2,\qquad \tau_2(P_2)>v_2(S).
\]
\end{corollary}

\begin{proof}
Suppose \(g_2>d_2\). Then \(g_2>\tau_2(P_2)\), and
\(\tau_3(P_2)<f_3<v_3(S)\) by Lemma~\ref{s:cross}.
Thus \(\max\{g_i,\tau_i(P_2)\}>v_i(S)\) in \eqref{s:capbounds}
forces \(g_i>r_i\) for both endpoints, contrary to
Proposition~\ref{s:external}. Hence \(\tau_2(F)<d_2\), and
\eqref{s:capbounds} forces \(\tau_2(P_2)>v_2(S)\).
\end{proof}

\subsection{How the two endpoints value \texorpdfstring{\(P_1+h\)}{P1+h}}\label{s:prices}

We return to the original reserved bundle \(S\) and write
\(F=P_1+h\), \(s_i=v_i(P_2)\), \(d_i=\max\{f_i,\tau_i(P_2)\}\)
as before. When agents~\(2\) and \(3\) share \(P_2\) in a realized
split, Corollary~\ref{s:externalb} bounds the value agent~\(2\)
assigns to each deletion of \(F\). We obtain the same bounds
for agent~\(3\), then show that
both endpoints value even the full bundle \(F\) below their floors.

We will repeatedly use Lemma~\ref{core:cut}(i) for three disjoint
bundles.  Suppose one helper meets her floor with a fixed bundle
and covers both alternatives on deletion.  If a second helper can
take either alternative against the fixed bundle, then the third
helper can take at most one of them against it.

\subsubsection{The deletion bounds for agent~\(3\)}\label{s:nested}

We cannot simply interchange agents~\(2\) and \(3\) in
Corollary~\ref{s:externalb}. The mark guarantees
\(s_2>f_2+v_2(h)\), but gives no such margin for agent~\(3\)
at \(P_2\). Instead, if \(\tau_3(F)>d_3\), we will construct
a support for agents~\(1\) and \(3\) in which agent~\(2\)
values both bundles below \(f_2\), contradicting the support bound.

\begin{lemma}\label{s:deletions}
In a realized split with \(P_2\) shared by agents~\(2\) and \(3\)
against \(P_1\),
\begin{equation}\label{s:dominance}
 \tau_i(P_2)>v_i(S),\qquad \tau_i(F)<\tau_i(P_2)\qquad(i\in\{2,3\}).
\end{equation}
\end{lemma}

\begin{proof}
By Corollary~\ref{s:externalb}, \(d_2=\tau_2(P_2)>v_2(S)\) and
\(\tau_2(F)<d_2\).
Suppose \(\tau_3(F)>d_3\).  Take \(z\) cheapest in \(F\) for agent~\(3\)
and \(e\) cheapest in \(P_2\) for agent~\(2\). Write
\[
 P_1=W+z,\qquad Q_0=W+h,\qquad H=P_2-e,\qquad g=v_3(Q_0).
\]
Here \(z\in P_1\) and \(v_3(z)<v_3(h)\) since \(v_3(P_1)<d_3<g\).
By Lemma~\ref{main:endpointcheck}, \(g<s_3\) and \(v_1(P_2)<f_1\).
Give \(P_1,H\) to agents~\(1\) and \(2\), respectively.  Each prefers
her own bundle to the other's and to \(T\), since
\(v_1(H)<f_1\) and \(v_2(P_1)<d_2=v_2(H)\).
With \(h,e\) unused, Lemma~\ref{core:unused}(ii) gives \(v_3(H)<f_3\).

Now add \(h\) to \(P_1\).  Agent~\(2\) can still take \(H\) since
\(\tau_2(F)<v_2(H)\), and agent~\(3\) can take \(F\) against \(H\).
The good \(e\) remains unused.
Hence \(F\) is shared by agents~\(1\) and \(3\) and Lemma~\ref{c:sharedtotals} gives
\begin{equation}\label{s:cnew}
 v_3(P_2+T)<2\max\{f_3,\tau_3(F)\}=2g .
\end{equation}
We next divide \(T\) so that we can add one part to \(Q_0=F-z\)
without reaching the floor of agent~\(1\) or agent~\(2\), and
give the rest to agent~\(1\) with \(z\).  Take \(Z,T'=T-Z\) from
Lemma~\ref{s:keep} and put \(\widehat{S}=T'+h\).
Thus \(v_1(Z)<v_1(h),\ v_1(T')>f_1,\ v_1(\widehat{S})>v_1(P_1)\) and \(v_i(\widehat{S})<d_i\)
for both endpoints.  By Lemma~\ref{main:addfromT},
\begin{equation}\label{s:ckz}
 v_3(Q_0+Z)<s_3,\qquad v_1(Q_0+Z)<f_1,\qquad v_2(Q_0+Z)<f_2.
\end{equation}
Consider the allocation \(T'+z,P_2,Q_0+Z\).
Agent~\(1\) prefers her bundle to both others.
Agent~\(3\) covers \(P_2\) on deletion and \(T'+z\) in full, since
\(v_3(T+z)=v_3(F+T)-g<d_3\) by \eqref{s:basic}.
By \eqref{s:ckz}, agent~\(2\) prefers \(P_2\) to \(Q_0+Z\).
To exclude a complete feasible allocation, she must therefore
strongly envy \(T'+z\).
Using \(v_2(\widehat{S})<d_2=v_2(H)\), we get
\begin{equation}\label{s:cbz}
 \tau_2(T'+z)>s_2,\qquad v_2(z)>v_2(e+h).
\end{equation}

\begin{appclaim}\label{s:chz}
We have \(\tau_3(H+z)<g\).
\end{appclaim}
Otherwise \(v_3(H-v+z)>g\) for some \(v\in H\), since \(v_3(H)<f_3\).
Both \(v_3(H),v_3(H-v+e)\) are at most \(d_3<g\).
It follows that \(v_3(v),v_3(e)<v_3(z)\).
Of the two goods \(v,e\), let \(t\) be the one agent~\(1\) prefers
and \(\ell\) the other.  Give \(H-v+h\) to agent~\(3\) and \(P_1+t\)
to agent~\(1\), leaving \(\ell\) unused.
Since \(v_3(h)>v_3(z)\) and \(t\) is cheapest in \(P_1+t\) for agent~\(3\),
\[
 v_3(H-v+h)>g>v_3(P_1)=\tau_3(P_1+t),\qquad v_3(T+\ell)<v_3(T+z)<d_3 .
\]
Agent~\(1\) prefers \(P_1+t\) to \(T+\ell\) and also to \(H-v+h\),
since Lemma~\ref{comb:enlarge} with \(Z=\varnothing\) gives
\(v_1(H-v+h)\le v_1(P_2+h)<f_1\). This contradicts the omission property at \(\ell\), proving the claim.

Now give \(H+z\) to agent~\(2\) and \(Q_0\) to agent~\(3\).
Agent~\(2\) covers \(Q_0,T+e\) in full by
\eqref{s:ckz}, \eqref{s:cbz} and \(v_2(H)>f_2\).  In view of the claim,
the omission property at \(e\) forces agent~\(3\) to strongly
envy \(T+e\).  We deduce
\begin{equation}\label{s:cshift}
 v_3(W+e+Z)>g,\qquad v_3(e)-v_3(h)<v_3(Z).
\end{equation}
The first bound follows from \(v_3(T+e)>g>v_3(\widehat{S})\), so \(v_3(e+Z)>v_3(h)\).
If \(v_3(e)-v_3(h)\ge v_3(Z)\), then
\[
 v_3(W+e)\ge g+v_3(Z)>v_3(T+h).
\]
Replacing \(h\) by \(e\) in \(Q_0\) would therefore let agent~\(3\)
cover \(H+z\) on deletion and \(T+h\) in full.  Agent~\(2\)
would still prefer \(H+z\) to \(W+e\) and \(T+h\), since
\(v_2(W+e)<v_2(P_1)\) and \(v_2(H+z)>s_2>f_2+v_2(h)\).
This would violate the omission property at \(h\).

Consider \(T'+e,H+z,Q_0+Z\).  Agent~\(3\) covers \(H+z\) on deletion
and \(T'+e\) in full since \(v_3(T'+e)<d_3+v_3(Z)\) by \eqref{s:cshift}.
Agent~\(2\) prefers \(H+z\) to both other bundles by \eqref{s:ckz}
and \eqref{s:cbz}.  Since \(v_1(Q_0+Z)<f_1<v_1(T'+e)\),
agent~\(1\) must strongly envy \(H+z\).  Deleting \(z\) leaves
\(H\), worth less than \(f_1\) to her.  With \(u\) cheapest in \(H\) for
agent~\(1\), and \(V=H-u\), we have
\begin{equation}\label{s:cvu}
 v_1(V+z)>v_1(T'+e),\qquad v_1(u)<v_1(z),\qquad 2v_1(e)<v_1(z).
\end{equation}
Indeed \(v_1(V+u+e)=v_1(P_2)<f_1<v_1(T')\), so the first inequality
gives \(v_1(z)>v_1(u)+2v_1(e)\).

Exchange \(e\) and \(h\) between the first and third bundles to obtain
\(\widehat{S},H+z,W+e+Z\).  By \eqref{s:cshift} and Claim~\ref{s:chz},
agent~\(3\) covers \(\widehat{S}\) in full and \(H+z\) on deletion.
Agent~\(2\) covers \(\widehat{S}\) and \(W+e+Z\) in full,
since \(v_2(z)>v_2(e+Z)\) follows from \(v_2(T'+z)>s_2\) and
\(v_2(T)<f_2<v_2(H)\).
Also \(v_1(z)=v_1(F)-v_1(Q_0)>2v_1(h)>2v_1(Z)\).
Together with \(2v_1(e)<v_1(z)\) this gives \(v_1(W+e+Z)<v_1(P_1)\).
Thus agent~\(1\) again strongly envies \(H+z\), giving
\begin{equation}\label{s:cvs}
 v_1(V+z)>v_1(\widehat{S})>v_1(P_1).
\end{equation}
We can therefore give \(V+z\) to agent~\(1\) and \(Q_0\) to agent~\(3\).
Both prefer their bundles to \(T\) and satisfy mutual EFX by
\eqref{s:ckz}, \eqref{s:cvs} and Claim~\ref{s:chz}.
With \(e,u\) unused, Lemma~\ref{core:unused}(ii) yields
\begin{equation}\label{s:cbu}
 v_2(V+z)<f_2,\qquad v_2(u)>v_2(z)
\end{equation}
since \(v_2(V+u)=d_2>f_2\).

We next use \eqref{s:cbz} to find a bundle that agent~\(2\)
prefers to \(P_2\) but covers on deletion when she holds \(P_2\).
Choose \(\widehat{T}\subsetneq T'+z\) inclusion-minimal with
\(v_2(\widehat{T})>s_2\).  Such a proper subset exists by
\eqref{s:cbz}, and \(v_2(T')<f_2\), so
\[
 \widehat{T}=I+z,\qquad T'=I+J,\qquad J\ne\varnothing .
\]
Then \(v_1(\widehat{T})<f_1\).  Otherwise \(\widehat{T},P_2,Q_0\) is a feasible partial allocation,
since \(v_1(P_2),v_1(Q_0)<f_1\), \(v_2(Q_0)<f_2\), agent~\(2\) covers \(\widehat{T}\) on
deletion by minimality, and \(v_3(\widehat{T})\le v_3(T+z)<d_3<g\).
Yet agent~\(2\) envies \(\widehat{T}\) and agent~\(3\) envies \(P_2\),
contrary to Lemma~\ref{c:oneedge}.

Let \(E=W+Z+J\).  We obtain
\begin{equation}\label{s:cE}
 v_1(E)=v_1(P_1)+v_1(T)-v_1(\widehat{T})>v_1(P_1),\quad
 v_2(E)<d_2,\quad v_3(E)>s_3 .
\end{equation}
Indeed \(v_2(E)<d_2\) follows from \(v_2(F+T)<2d_2\) and
\(v_2(\widehat{T})>s_2\).  Consider \(E,\widehat{T},P_2\).  Since
\(v_3(\widehat{T})<d_3\) and \(v_1(P_2),v_1(\widehat{T})<f_1\),
this allocation is feasible unless agent~\(3\) strongly envies \(E\).
If it were feasible, agent~\(2\) would witness toward \(P_2\), as
\(v_2(\widehat{T})>s_2>d_2>v_2(E)\).  Thus \(v_3(E)>s_3\).
Choose \(L\subseteq E\) inclusion-minimal with \(v_3(L)>s_3\).
Then \(v_1(L)<f_1\).  Otherwise \(L,\widehat{T},P_2\)
would give the same witness, as agent~\(3\) covers \(L\) on deletion
by minimality.

We want to replace \(z\) by \(u\) in \(\widehat T\).  This raises
agent~\(2\)'s value by \eqref{s:cbu} and lowers agent~\(1\)'s by
\eqref{s:cvu}.  To bound agent~\(3\)'s value, we claim that
\begin{equation}\label{s:cuj}
 v_3(u)<v_3(J+h).
\end{equation}
In fact \eqref{s:ckz} and \eqref{s:cE} give \(v_3(J)>v_3(h)\).
If \(v_3(u)>v_3(J+h)>2v_3(h)\), then
\[
 v_3(W+u)>g+v_3(h)>v_3(T+e).
\]
For the second inequality use \(v_3(T)<2g-s_3\) from \eqref{s:cnew}
and \(v_3(e)-v_3(h)<v_3(Z)<s_3-g\) from
\eqref{s:cshift} and \eqref{s:ckz}.
Also \(v_3(V+z+h)<v_3(H)<f_3\) since \(v_3(z)<v_3(h)\).
For agent~\(1\), \eqref{s:cvu} and \eqref{s:cvs} give
\(v_1(W+u)<v_1(P_1)<v_1(V+z+h)\).
Moreover, \(v_1(V+z)>v_1(T'+e)\) and \(v_1(h)>v_1(Z)\), so
\(v_1(V+z+h)>v_1(T+e)\). Thus agents~\(1\) and \(3\) holding
\(V+z+h\) and \(W+u\), respectively, violate the omission property at \(e\).

Set \(\widehat{T}'=I+u,\ P_2'=V+z+e\).  Then
\[
 v_1(\widehat{T}')<v_1(\widehat{T})<f_1,\qquad v_3(\widehat{T}')<v_3(\widehat{S})<d_3,\qquad v_2(\widehat{T}')>v_2(\widehat{T})>s_2
\]
by \eqref{s:cvu}, \eqref{s:cuj} and \eqref{s:cbu}.
We prove, first for \(G=P_2'\) and then for \(G=P_2'+h\), that
\begin{equation}\label{s:ctwice}
 v_2(G)<f_2,\qquad v_3(G)<f_3.
\end{equation}
In either step \(v_1(G)>v_1(P_1)\) by \eqref{s:cvs}.
For \(G=P_2'\) we have \(v_2(G)<s_2\) by \eqref{s:cbu}, and in
the second step the same bound follows from the first step
and \(s_2>f_2+v_2(h)\).  If \(v_3(G)>d_3\), use Lemma~\ref{core:cut}
with agent~\(2\) at \(\widehat{T}'\) and alternatives \(G,E\).  Indeed all three
sets are disjoint.  Agent~\(2\) prefers \(\widehat{T}'\) to both
alternatives, while agents~\(1\) and \(3\) each meet their floors
with either alternative and prefer both to \(\widehat{T}'\) by
\eqref{s:cE} and the bounds above.  Thus \(v_3(G)<d_3\).
Now \(G,\widehat{T}',L\) form an envy-free feasible partial allocation.
Agent~\(1\) values both other bundles below \(f_1\), agent~\(2\)
values both below \(s_2\) because \(L\subseteq E\), and agent~\(3\)
values both below \(d_3<v_3(L)\).  By Observation~\ref{c:noenvy},
each values the other two bundles below her floor.  This proves
\eqref{s:ctwice} in each step.

In particular \(s_3+v_3(z+h)-v_3(u)=v_3(P_2'+h)<f_3\), so
\(v_3(u)>v_3(z+h)\) and \(v_3(W+u)>g\).
Since \(v_1(W+u)<v_1(P_1)\), agent~\(1\) on \(V+z\) and agent~\(3\) on
\(W+u\) now meet the hypotheses of Lemma~\ref{core:unused}(ii) by
\eqref{s:cvs} and \eqref{s:ctwice}.  With \(e,h\) unused, this gives
\(v_2(W+u)<f_2\).  Give \(e,h\) to agent~\(1\).
The bundles \(P_2'+h,W+u\) now exhaust \(M\setminus(S\cup T)\),
and both holders still prefer their own bundle to the other's
and to \(T\).  This is a support for agents~\(1\) and \(3\), yet
agent~\(2\) values both bundles below \(f_2\), contradicting the
support bound.

Hence \(\tau_3(F)<d_3\).  By \eqref{s:capbounds},
\(\tau_3(P_2)>v_3(S)\), which completes the proof.
\end{proof}

\subsubsection{Removing one good of the shared bundle}\label{s:trim}

From here until we exclude realized splits, we use only the local
hypotheses of Section~\ref{s:local} and the inequalities
\eqref{s:pair} and \eqref{s:dominance}.  In particular, we no
longer need to assume that agent~\(3\) can hold \(S+h\) in a
realization at \(T\).

Let \(i,j\) denote the endpoints in either order.  Let \(e_i\) be
cheapest for \(i\) in \(P_2\), and put \(H_i=P_2-e_i\).
By \eqref{s:dominance}, agent~\(i\) still meets her floor and
covers \(F\) on deletion with \(H_i\).  Leaving both \(e_i\) and
\(h\) unused will tell us how \(j\) values \(H_i\).

\begin{lemma}\label{s:both}
We have
\begin{equation}\label{s:trimbounds}
 v_j(H_i),v_j(P_1)<f_j,\qquad e_i\ne e_j,\qquad \tau_i(H_i)<f_i .
\end{equation}
At most one endpoint \(j\) satisfies \(v_j(F)>f_j\).  If \(j\)
satisfies this inequality, then \(F\) is shared by agents~\(1\) and \(j\)
opposite \(i\) at \(H_i\), and
\begin{equation}\label{s:swapbounds}
 \tau_i(T+e_i)>v_i(H_i),\qquad
 v_j(P_2+T)<2\max\{f_j,\tau_j(F)\}<2v_j(H_j).
\end{equation}
\end{lemma}

\begin{proof}
Give \(P_1,H_i\) to agents~\(1\) and \(i\), respectively.  Each
prefers her bundle to \(T\) and to the other's bundle.
Indeed \(v_1(P_1)>\tau_1(P_2)\) and
\(v_i(P_1)<d_i=v_i(H_i)\).  With \(h,e_i\) unused, Lemma~\ref{core:unused}(ii)
gives \(v_j(H_i),v_j(P_1)<f_j\).  Since \(v_j(H_j)>f_j\), we have \(e_i\ne e_j\).
Applying this in the other order gives \(v_i(P_1)<f_i\).

If \(v_i(H_i-t)>f_i\) for some \(t\in H_i\), then \(P_1,H_i-t\)
are envy-free for agents~\(1\) and \(i\), since \(v_i(P_1)<f_i\) and
\(v_1(P_1)>v_1(H_i)\). Both prefer their bundles to \(T\), leaving \(h,e_i,t\)
unused, contrary to Lemma~\ref{core:unused}(iii)(a). This proves
\eqref{s:trimbounds}.

If \(v_j(F)>f_j\), the pair \(F,H_i\) with \(e_i\) unused has
\(F\) shared by agents~\(1\) and \(j\) and \(H_i\) held by \(i\).  Indeed
\(v_j(H_i)<f_j\) and \(\tau_i(F)<v_i(H_i)\).  By Lemmas~\ref{core:unused}(i) and~\ref{c:sharedtotals}
we get \eqref{s:swapbounds}.  In particular
\(v_i(P_2+T)>2v_i(H_i)\) since \(v_i(T+e_i)>v_i(H_i)\), whereas
\(v_j(P_2+T)<2v_j(H_j)\).  If \(v_i(F)>f_i\) as well, exchanging
\(i\) and \(j\) would reverse both inequalities.
\end{proof}

\subsubsection{When one endpoint meets her floor with \(F\)}\label{s:pivot}

By Lemma~\ref{s:both}, at most one endpoint can meet her floor
with \(F\). We now rule out this possibility. For the endpoints
\(i,j\) in either order, write
\begin{equation}\label{s:uv}
 \begin{gathered}
 e=e_i,\qquad d=e_j,\qquad P_2=L+e+d,\qquad H=L+d,\qquad Q=L+e,\\
 u=v_i(H)>v_i(S),\qquad v=v_j(Q)>v_j(S).
 \end{gathered}
\end{equation}
In particular
\[
 v_i(Q),v_i(P_1)<f_i,\qquad v_j(H),v_j(P_1)<f_j,\qquad
 \tau_i(F)<u,\qquad \tau_j(F)<v .
\]
To prove Proposition~\ref{s:low}, suppose for a contradiction
that \(v_j(F)>f_j\), so \(v_i(F)<f_i\). We have yet to determine
which endpoint is agent~\(2\).
Set \(\lambda=\max\{f_j,\tau_j(F)\}\) and \(q=\tau_1(F)\).
Then
\begin{equation}\label{s:swap2}
 v_j(T+d)<\lambda<\min\{v_j(F),v\},\qquad
 v_1(P_2+T)<2q .
\end{equation}
Indeed \(v_j(T+d)=v_j(P_2+T)-v\) and we have the shared bundle \(F\)
in \eqref{s:swapbounds}.  Its threshold for agent~\(1\) is \(q\) since
\(q\ge v_1(P_1)>f_1\), giving the last bound by Lemma~\ref{c:sharedtotals}.

We would like to move \(d\) from \(P_2\) to \(P_1\), leaving
\(j\) at \(Q=P_2-d\). If \(j\) values \(d\) less than \(h\),
then \(\tau_j(P_1+d)\le\tau_j(F)<v_j(Q)\), so she covers
\(P_1+d\) on deletion. To prove \(v_j(d)<v_j(h)\), we first
balance \(H\) and \(T+e\) for \(i\). We then use the same
partition to show that \(i\) can take a deletion of \(P_1+d\)
against \(Q\). This will leave two goods unused and allow us
to apply Lemma~\ref{core:unused}(ii) to agent~\(1\).

\begin{lemma}\label{s:pivot1}
Suppose \(v_j(F)>f_j\). Then
\begin{equation}\label{s:yv}
 \tau_j(T+h)>v,\qquad v_j(h)>v_j(d).
\end{equation}
Moreover, there exists a nonempty proper subset \(Z\subsetneq T\)
such that, with \(T'=T-Z\) and \(\widehat S=T'+e\),
\begin{align}
 v_i(\widehat S)&>\tau_i(H+Z)=u+\tau_i(Z),\qquad v_i(Z)<v_i(e),\label{s:hp1}\\
 v_1(H+Z),v_1(\widehat S)&<q,\qquad v_j(H+Z),v_j(\widehat S)<\lambda,\label{s:hp2}\\
 \tau_1(T'+d)&>v_1(F),\qquad
 v_1(d)>\max\{v_1(e)+v_1(F)-q,v_1(h+Z)\}.\label{s:hp3}
\end{align}
\end{lemma}

\begin{proof}
Agent~\(i\) holding \(H\) strongly envies \(T+e\) by
\eqref{s:swapbounds}.  We can balance these bundles for \(i\)
by moving goods only from \(T\).  Indeed, Lemma~\ref{core:fixedcut}
applies to \(H,\{e\},T\) since \(v_i(T+e)-u<v_i(e)\) and
\(e\) is cheapest in \(P_2\).
This gives \(Z\subseteq T\) with \(0<v_i(Z)<v_i(e)\) such that
\(H+Z\) and \(\widehat S=T-Z+e\) are balanced for \(i\) and both
worth more than \(u\) to her. Since \(u\ge v_i(d)>v_i(e)\),
\(T'=T-Z\) is nonempty. A cheapest good in \(H+Z\) for \(i\)
lies in \(Z\), so balance and genericity give \eqref{s:hp1}.

Fix \(F\) with endpoints \(1,j\). By Lemma~\ref{s:both}, \(H\)
is compatible with \(F\). Both bundles of the balanced pair are
worth more than \(H\) to \(i\), and \(H+Z\) contains \(H\).
Applying Lemma~\ref{c:comparison} in both directions gives
\eqref{s:hp2}.

Exchange \(d,e\) between the balanced bundles and put
\(\widehat{T}=T'+d\).  Give \(F,\widehat{T},Q+Z\) to agents
\(1,i,j\), respectively.  Since \(v_i(d)>v_i(e)\), this exchange
raises agent~\(i\)'s value for her bundle above
\(v_i(\widehat{S})>u\) and weakly lowers her deletion value for
the other bundle.  Thus she covers \(F\) in full and \(Q+Z\)
on deletion by \eqref{s:hp1}.
Agent~\(j\) covers \(F\) on deletion and \(\widehat{T}\) in full by
\eqref{s:swap2}.  If \(v_1(d)<v_1(e)\), then \(v_1(\widehat{T})<v_1(\widehat{S})<q\).
Thus agent~\(1\) must strongly envy \(Q+Z\), or the allocation
would be feasible and complete.  In particular,
\(v_1(Q+Z)>v_1(F)>v_1(\widehat{T})\).  But then agents~\(1\)
and \(j\) can each take either \(F\) or \(Q+Z\) against
\(\widehat{T}\), since \(v_j(\widehat{T})<\lambda<\min\{v_j(F),v\}\).
This contradicts Lemma~\ref{core:cut} with \(i\) holding \(\widehat{T}\).
Hence \(v_1(d)>v_1(e)\), giving \(v_1(Q+Z)<v_1(H+Z)<q\).
Agent~\(1\) must therefore strongly envy \(\widehat T=T'+d\).
To obtain the two bounds on \(v_1(d)\) in \eqref{s:hp3}, compare
\(v_1(T'+d)>v_1(F)\) first with \(v_1(T'+e)<q\) and then with
\(v_1(F)>v_1(T+h)=v_1(T'+Z+h)\).

Give \(P_1+d\) to agent~\(1\) and \(Q\) to agent~\(j\), leaving \(h\)
unused.  Agent~\(1\) covers \(T+h\) and \(Q\) in full by \eqref{s:hp3}
and \eqref{s:pair}.  By the omission property, agent~\(j\) must
strongly envy \(P_1+d\) or \(T+h\).
Suppose \(v_j(d)>v_j(h)\).  Then \(v_j(T+h)<\lambda\), so \(j\) strongly envies
\(P_1+d\). Since \(v_j(P_1+d)-v<v_j(d)\) and \(d\) is cheapest in
\(P_2\), Lemma~\ref{core:fixedcut} applied to \(Q,\{d\},P_1\) gives
the balanced bundles
\[
 P_1-\widehat{T}_0+d,\qquad Q+\widehat{T}_0,\qquad
 v_j(P_1-\widehat{T}_0+d),v_j(Q+\widehat{T}_0)>v,
\]
with \(\widehat{T}_0\subseteq P_1\) nonempty and \(v_j(\widehat{T}_0)<v_j(d)\) by
\(v_j(P_1)<v\).

Order \(\widehat{T}_0,\{h\}\) as \(R_1,R_2\) so that \(i\) prefers
\(R_1\).  Give \(i\) the bundle \(H+R_1\) and \(j\) the bundle
\(P_1-\widehat{T}_0+e\).  Both cover \(T+R_2\) in full.  For \(i\) this
uses \(u>v_i(T)\), and for \(j\) it uses \(v_j(e)>v_j(d)\) and
\(v_j(T+R_2)<v_j(T+d)<v\). Agent \(j\) covers \(H+R_1\) on deletion.
If \(R_1=\{h\}\), that deletion value is \(v_j(H)<f_j\) since
\(h\) is cheaper than every good of \(H\).  If \(R_1=\widehat{T}_0\),
exchange \(d,e\) in the balanced bundles just constructed. This
increases the value of \(j\)'s own bundle to her and cannot
increase the value of the best deletion of the other bundle to her.
Thus \(i\) must strongly envy \(P_1-\widehat{T}_0+e\), by the omission
property at any good of \(R_2\).  Hence both bundles are worth at least
\(v_i(H+R_1)\), and
\[
 v_j(H+R_1)+v_j(P_1-\widehat{T}_0+e)=v_j(P_2)+v_j(P_1-\widehat{T}_0)+v_j(R_1)>2v
\]
since \(v_j(P_2)=v+v_j(d)\) and \(v_j(P_1-\widehat{T}_0+d)>v\).
Repartition their union to maximize the smaller value for \(i\)
and let \(j\) choose first.  The partition is balanced for \(i\),
who receives at least \(v_i(H+R_1)\), and \(j\) receives more than
\(v\).  Thus they satisfy mutual EFX and still cover \(T+R_2\)
in full, contradicting the omission property again.
This proves \(v_j(h)>v_j(d)\).  Now
\(\tau_j(P_1+d)\le\tau_j(F)<v\), so \(j\) must strongly envy \(T+h\),
proving \eqref{s:yv}.
\end{proof}

Fix \(Z,T',\widehat S\) as in Lemma~\ref{s:pivot1} and put
\(W=L+h+Z\). Then
\begin{equation}\label{s:hp4}
 \begin{aligned}
 v_1(W)&<v_1(H)<v_1(P_1),\\
 v_j(W)&=v+v_j(T+h)-v_j(\widehat{S})>v_j(T+h)>v,\\
 v_j(\widehat{S})&=v_j(P_2+T)-v_j(H+Z)>v_j(P_2)+v_j(T)-\lambda .
 \end{aligned}
\end{equation}
The first line uses \(v_1(d)>v_1(h+Z)\), the second uses
\(v_j(\widehat{S})<\lambda<v\) and \eqref{s:yv}, and the last
uses \(v_j(H+Z)<\lambda\).

\begin{lemma}\label{s:pivot2}
In this case \(i=2,\ j=3\), and
\begin{equation}\label{s:hp5}
 \begin{gathered}
 v_i(d)>v_i(h),\qquad \tau_i(P_1+d)>v_i(\widehat{S}),\qquad v_j(\widehat{S})<f_j,\\
 v_1(W),v_1(\widehat{S}),v_1(Q+h)<f_1,\qquad v_1(Z)>v_1(e).
 \end{gathered}
\end{equation}
\end{lemma}

\begin{proof}
We first note that \(v_j(\widehat{S})<f_j\) would imply \(j=3\), since
\eqref{s:hp4} and \(v_j(T+h)>v>\lambda\) would give
\[
 v_j(P_2)<f_j+v_j(h)
\]
which rules out \(j=2\) by \eqref{s:pair}.  We would then have \(i=2\), so
\(v_i(Q)<f_i\) gives \(v_i(d)>v_i(h)\).

Suppose \(v_i(h)>v_i(d)\).  Thus \(v_j(\widehat{S})>f_j\).  By \eqref{s:hp4},
\[
 v_j(\widehat{S})>v+v_j(d)+v_j(T)-\lambda>\lambda+v_j(d)-v_j(h)
\]
since \(v_j(T+h)>v>\lambda\).  As \(v_j(P_1)<f_j\) and
\(\tau_j(P_1)+v_j(h)\le\lambda\), it follows that
\(v_j(\widehat{S})>\tau_j(P_1+d)\).  Keep agent~\(1\) on \(P_1+d\) and consider \(\widehat{S},W\).
Agent \(1\) covers both in full by \eqref{s:hp2}--\eqref{s:hp4}.
Agent \(i\) can take either against \(P_1+d\), since
\(v_i(W)>v_i(H+Z)>u,\ v_i(\widehat{S})>u\) and \(v_i(P_1+d)<v_i(F)<f_i\).
So can \(j\), by the bound just shown and \(v_j(W)>v\).
This violates Lemma~\ref{core:cut}.

Thus \(v_i(d)>v_i(h)\). Give \(P_1+d,\widehat{S},W\) to agents
\(1,i,j\), respectively. Agent~\(i\)
covers \(W\) on deletion by \eqref{s:hp1}, since replacing \(d\)
by \(h\) in \(H+Z\) lowers its \(i\)-value.
Agent~\(j\) covers \(\widehat{S}\) in full and \(P_1+d\) on deletion by
\eqref{s:hp4} and \(v_j(d)<v_j(h)\).  Agent~\(1\) still prefers her
bundle to both others.  Thus \(\tau_i(P_1+d)>v_i(\widehat{S})\),
or we would have a complete feasible allocation.
If \(v_1(\widehat{S})>v_1(P_1)\), apply Lemma~\ref{core:cut} with \(j\)
holding \(W\) and alternatives \(P_1+d,\widehat{S}\).
Indeed, agent~\(1\) would prefer both alternatives to \(W\),
and \(v_i(P_1+d)>v_i(\widehat{S})>\tau_i(W)\).
It follows that \(v_1(\widehat{S})<v_1(P_1)\).
Removing \(d\) from the first bundle now gives a feasible partial
allocation \(P_1,\widehat{S},W\), since \(v_i(P_1)<f_i\).
Agents~\(1\) and \(j\) envy nobody, so \(v_j(\widehat{S})<f_j\)
and \(v_1(\widehat{S}),v_1(W)<f_1\).  This identifies \(i,j\) as claimed,
and \(v_1(\widehat{S})<f_1<v_1(T)\) gives \(v_1(Z)>v_1(e)\), hence
\(v_1(Q+h)<v_1(W)<f_1\).
\end{proof}

\subsubsection{A second pair of unused goods}\label{s:pivot3}

Still assuming \(v_j(F)>f_j\), we now know that \(i=2\) and
\(j=3\) by Lemma~\ref{s:pivot2}. Give \(Q\) to \(j\) and
the best deletion of \(P_1+d\) to \(i\). Let \(t\) be cheapest
in \(P_1\) for \(i\) and write
\[
 P_{1,0}=P_1-t,\qquad I=P_{1,0}+d,\qquad G_0=T'+t.
\]
Since \(\tau_i(P_1+d)>v_i(\widehat{S})>f_i>v_i(P_1)\), deleting \(d\)
cannot maximize the remaining value for \(i\).  Hence
\(\tau_i(P_1+d)=v_i(I)\).  In particular, by \(v_i(F)<f_i\),
\begin{equation}\label{s:ict}
 v_i(I)>v_i(\widehat{S})>u,\qquad v_i(d)-v_i(t+h)=v_i(I)-v_i(F)>v_i(I)-f_i>0 .
\end{equation}
At \(I,Q\) agents \(i,j\) prefer their bundles to \(T\) and cover
each other on deletion since \(v_i(Q)<f_i\) and
\(v_j(I)\le\tau_j(P_1+d)\le\tau_j(F)<v\).
By Lemma~\ref{core:unused}(ii), with \(t,h\) unused,
\begin{equation}\label{s:act}
 v_1(I),v_1(Q)<f_1,\qquad v_1(t)>v_1(d)+v_1(P_1)-f_1>v_1(d+h).
\end{equation}
Thus \(T,I,Q\) in the order \(1,i,j\) give a feasible partial allocation.
As \(v_j(I)<v\) and \(v_j(T)<f_j\), agent~\(j\) envies nobody,
so \(v_j(I)<f_j\).

Adding the unused good \(t\) to \(T'\) makes \(G_0\) more valuable
than \(F\) to agent~\(1\), while \(j\) still prefers \(T+h\) to \(G_0\).
More precisely,
\begin{equation}\label{s:g0}
 v_j(G_0)<v_j(T+h),\qquad v_1(G_0)>v_1(F)+v_1(h).
\end{equation}
The latter follows from \eqref{s:hp3} and \eqref{s:act}.
Suppose \(v_j(t)>v_j(e)+v_j(T+h)-v\).  Give \(j\) the bundle \(L+t\)
and \(i\) the bundle \(I+e\).  Then
\(v_j(L+t)>v_j(T+h)>v\), and \(j\) covers \(I+e\) on deletion since
\(I+e\) replaces \(t\) by the cheaper \(e\) in \(P_1+d\).
Also \(v_i(I+e)>s_i\) and \(v_i(L+t)<u\) by \eqref{s:ict}.
This violates the omission property at \(h\), since \(s_i>f_i+v_i(h)\).
Therefore
\[
 v_j(G_0)=v_j(\widehat{S})+v_j(t)-v_j(e)\le v_j(\widehat{S})+v_j(T+h)-v<v_j(T+h).
\]

We will use \(G_0\) to obtain a bundle that \(i\) envies at
\(I\) but covers on deletion. The next lemma ensures that
we can remove at least one good from \(G_0\) in doing so.

\begin{lemma}\label{s:trigger0}
We have \(\tau_i(G_0)>v_i(I)\).
\end{lemma}

\begin{proof}
Suppose \(i\) at \(I\) covers \(G_0\) on deletion.
Giving \(G_0,I,W\) to agents \(1,i,j\), respectively, then yields
a feasible partial allocation by
\eqref{s:hp4}, \eqref{s:hp5}, \eqref{s:ict}, \eqref{s:act} and
\eqref{s:g0}.  In particular \(v_j(W)>v_j(T+h)>v_j(G_0)\) and
\(v_i(I)>v_i(\widehat{S})>\tau_i(W)\).  Since \(j\) has no envy,
\(v_j(G_0)<f_j\).

If \(v_j(Z+t)>v_j(d)\), consider \(G_0,I+h,Q+Z\) in the same order.
Agent~\(1\) prefers \(G_0\) to \(I+h\) by \eqref{s:act} and \eqref{s:g0},
and to \(Q+Z\) by \(v_1(Q+Z)<v_1(H+Z)<q\).
Agent \(i\) covers \(G_0\) on deletion by assumption and \(Q+Z\)
on deletion since \(\tau_i(Q+Z)\le\tau_i(H+Z)<v_i(\widehat{S})\).
For \(j\), replacement of \(t\) by \(d\) in \(F\) gives
\[
 \tau_j(I+h)\le \lambda+\max\{0,v_j(d)-v_j(t)\}<v+v_j(Z).
\]
Indeed a deletion removing \(d\) has value at most \(\tau_j(F)\),
and any other deletion changes the old value by \(v_j(d)-v_j(t)\).
Together with \(v_j(G_0)<f_j\) this yields a complete feasible allocation.

Hence \(v_j(Z+t)<v_j(d)\).  In particular \(v_j(T+t)<\lambda\) by
\eqref{s:swap2} and \(v_j(Z)<v_j(h)\) by \eqref{s:yv}.
Exchange \(Z\) and \(h\) to obtain \(G_0,I+Z,Q+h\).
Since \(e\) is cheapest in \(Q\) for \(i\),
\[
 \tau_i(Q+h)=\max\{v_i(Q),v_i(L+h)\}<u .
\]
Also \(v_j(I+Z)<v_j(Q+h)\) since \(v_j(I)<f_j\), and \(v_1(Q+h)<f_1\).
Thus \(v_1(I+Z)>v_1(G_0)\), or this would be a complete feasible
allocation.  If \(v_i(G_0)>u\), then agents~\(1\) and \(i\) could
each take either \(I+Z\) or \(G_0\) against \(Q+h\), contradicting
Lemma~\ref{core:cut} with \(j\) holding \(Q+h\).

It remains that \(v_i(G_0)<u\).  Give \(I,Q+h\) to agents \(i,j\),
respectively, leaving \(t\) unused.  They meet their floors and
satisfy mutual EFX, and \(j\) covers \(T+t\) in full since
\(v_j(T+t)<\lambda\).  By the omission property, \(i\) must
strongly envy \(T+t\).
Thus \(v_i(T+t)>v_i(I)>v_i(\widehat{S})\), giving \(v_i(t+Z)>v_i(e)\).
Give \(G_0,H+Z,F-t+e\) to agents~\(1\), \(i\), and \(j\), respectively.
As \(v_j(t)<v_j(d)<v_j(e)\), agent~\(j\) prefers \(F-t+e\) to \(F\)
and hence to both other bundles by \(v_j(G_0)<f_j\) and \(v_j(H+Z)<\lambda\).
For agent~\(i\) we have \(v_i(G_0)<u\) and
\[
 v_i(F-t+e)<v_i(F+Z)<v_i(H+Z).
\]
Agent~\(1\) covers both other bundles in full by \eqref{s:g0},
\(v_1(H+Z)<q\) and \(v_1(t)>v_1(d)>v_1(e)\).
This complete feasible allocation gives the desired contradiction.
\end{proof}

We conclude that
\begin{equation}\label{s:t}
 v_i(t)>v_i(e),\qquad v_i(t+h)<v_i(d),\qquad v_i(Q+h)<v_i(L+t+h)<f_i .
\end{equation}
The first comparison follows from \(v_i(G_0)>v_i(I)>v_i(\widehat S)\),
and the second from \eqref{s:ict}. For the last, cancel \(d\)
in \(v_i(I)>u=v_i(L+d)\) to get \(v_i(P_1-t)>v_i(L)\). Thus
\(v_i(L+t+h)<v_i(F)<f_i\).

Starting from \(G_0\), repeatedly remove a cheapest good for
\(i\) while some deletion is worth more to her than \(I\).
Each reduced bundle is still worth more than \(I\), so it must
contain \(t\) since \(v_i(T')<f_i\).  Denote the
nonempty set of removed goods by \(U_0\), write \(G\) for
the remaining bundle, and put
\[
 G=T'-U_0+t,\qquad R_0=Z+U_0,\qquad
 V=P_{1,0}+R_0,\qquad D_0=T'-U_0+d .
\]
The new values satisfy
\begin{equation}\label{s:pr1}
 \begin{aligned}
 v_i(D_0)&>v_i(G)>v_i(I)>\tau_i(G),\\
 v_i(U_0)&<v_i(t)-v_i(e),\qquad v_i(R_0)<v_i(t),\qquad v_i(V+h)<f_i,\\
 v_1(G)&>v_1(D_0+h),\qquad v_j(D_0)<\lambda .
 \end{aligned}
\end{equation}
Indeed \(v_i(G)>v_i(\widehat{S})\) gives the bound on \(v_i(U_0)\), and
\(v_i(Z)<v_i(e)\) gives that on \(v_i(R_0)\).  Thus \(v_i(V+h)<v_i(F)\).
Use \eqref{s:act} and \eqref{s:swap2} for the last line.

\subsubsection{Whether \(G\) meets agent~\(1\)'s floor}\label{s:prcases}

If agent~\(1\) can meet her floor with \(G\), we can keep the
envy edge from \(i\) to agent~\(1\) while varying \(j\)'s bundle.
Lemma~\ref{c:envy} then bounds each of these bundles in
terms of the same set of goods, \((M-S)-G\). If \(v_1(G)<f_1\),
we use the complementary bundle \(V\) in \(P_1+T\), which
agent~\(1\) then prefers to \(P_1\).

\begin{lemma}\label{s:prhigh}
Under the assumptions of Section~\ref{s:pivot}, \(v_1(G)<f_1\).
\end{lemma}

\begin{proof}
Suppose \(v_1(G)>f_1\).  Give \(G,I,Q+h\) to agents~\(1\), \(i\), and \(j\), respectively.
Agent~\(1\) covers both other bundles in full by \eqref{s:act} and
\eqref{s:hp5}, and \(i\) covers \(G\) on deletion and \(Q+h\)
in full by \eqref{s:pr1} and \eqref{s:t}.  Agent \(j\) covers
\(I\) in full and also \(G\), since
\(v_j(G)<v_j(G_0)<v_j(T+h)<v_j(Q+h)\).
Here \(i\) envies \(G\) and \(j\) has no envy.  Thus \(v_j(G)<f_j\).

We can repeat with \(Q+J\) in place of \(Q+h\) for either
\(J=Z\) or \(J=U_0\).  Indeed
\[
 \tau_i(Q+Z)\le\tau_i(H+Z)<v_i(\widehat{S}),\qquad
 v_i(Q+U_0)<v_i(L+t)<u
\]
by \eqref{s:hp1} and \eqref{s:pr1}.  To see the comparison for agent~\(1\),
suppose \(v_1(Q+J)>v_1(G)\).  Since \(Q+J,D_0\) are disjoint
subsets of \(P_2+T\),
\[
 v_1(Q+J)+v_1(D_0)\le v_1(P_2+T)<2q
\]
by \eqref{s:swap2}.  In view of \(v_1(Q+J)>v_1(G)>v_1(D_0)\),
this gives \(v_1(D_0)<q<v_1(F)\).
Keep \(i\) at \(D_0\) with alternatives \(Q+J,F\).  Agent~\(i\)
covers both on deletion by the preceding bounds and \(v_i(F)<f_i\).
Agents~\(1\) and \(j\) can each take either alternative against \(D_0\), using
\(v_j(D_0)<\lambda<\min\{v_j(F),v\}\).
Lemma~\ref{core:cut} gives a contradiction.
Thus \(v_1(Q+J)<v_1(G)\).  Since \(j\) values both \(I\) and
\(G\) below \(f_j\), both assignments are feasible.

In each allocation, \(i\) envies \(G\) held by agent~\(1\), so
\eqref{c:envyprices} bounds the value of \(j\)'s bundle strictly
below half her value of \((M-S)-G\).
Adding the bounds at \(Q+h\) and \(Q+U_0\)
gives
\[
 v_j(Q+h)+v_j(Q+U_0)<v_j((M-S)-G),\qquad v_j(I+Z)>v,
\]
where \((M-S)-G=I+Q+h+Z+U_0\).
Since \(v_j(H+Z)<\lambda<v\), we have \(v_j(e)>v_j(d+Z)\), so
\(v_j(P_1+e)>v_j(I+Z)>v\).

We claim \(v_1(Q+h+U_0)<v_1(G)\).  Otherwise
\(v_1(L+h+R_0)>v_1(G)\) by \(v_1(Z)>v_1(e)\).
Consider Lemma~\ref{core:cut} with \(i\) at \(D_0\) and
alternatives \(L+h+R_0,P_1+e\).  Agent~\(i\) covers the first in
full by \(v_i(R_0)<v_i(t)\) and \(v_i(t+h)<v_i(d)\), and covers the
second on deletion since
\(\tau_i(P_1+e)\le\tau_i(P_1+d)=v_i(I)\).
Agent~\(j\) values both bundles above \(v\) by \(v_j(L+h+R_0)>v_j(W)\)
and the bound on \(v_j(P_1+e)\).
Finally \(v_1(L+h+R_0)>v_1(G)>v_1(D_0+h)\), and
\[
 v_1(L+h+R_0)+v_1(D_0)=v_1(H+h+T)<2v_1(P_1)+v_1(h).
\]
Thus \(v_1(D_0)<v_1(P_1)\), so agent~\(1\) too can take either
alternative against \(D_0\).  This contradiction proves the claim.

Now \(G,I,Q+h+U_0\) in the order \(1,i,j\) again give a feasible
partial allocation, since \(v_i(Q+h+U_0)<v_i(L+t+h)<u\).
Adding the bounds from \eqref{c:envyprices} at
\(Q+h+U_0\) and \(Q+Z\) contradicts
\[
 v_j(Q+h+U_0)+v_j(Q+Z)=v_j((M-S)-G)+v-v_j(I)>v_j((M-S)-G).
\]
\end{proof}

\begin{proposition}\label{s:low}
For both endpoints \(i\in\{2,3\}\) we have \(v_i(F)<f_i\).
\end{proposition}

\begin{proof}
Under \(v_j(F)>f_j\), we have reached \(v_1(G)<f_1\) by
Lemma~\ref{s:prhigh}.  Since \(V,G\) repartition \(P_1+T\),
\(v_1(V)>v_1(P_1)\). If \(v_j(G+h)>v\), then \(v_j(V)<v\) by
\(v_j(F+T)<2v\).  Keep agent~\(1\) at \(V\) with alternatives \(P_2,G+h\).
She covers both on deletion, since \(v_1(G+h)<f_1+v_1(h)<v_1(P_1)\)
and \(v_1(P_1)>\tau_1(P_2)\).  Both \(i,j\) can take either against
\(V\) by \(v_i(G)>u,\ v_i(V)<f_i\) and the bounds on \(j\).
This contradicts Lemma~\ref{core:cut}, giving \(v_j(G+h)<v\).
Now give \(V,G+h,P_2\) to agents \(1,i,j\), respectively.
Agent~\(i\) covers \(V\) in full and \(P_2\) on deletion, while
\(j\) prefers \(P_2\) to \(G+h\).  Thus \(\tau_j(V)>s_j\), or this
allocation would be feasible and complete.

This forces \(v_1(Q+t)<f_1\).  Otherwise keep \(i\) at \(D_0\)
with alternatives \(Q+t,V\).  Here
\(\tau_i(Q+t)=\max\{v_i(Q),v_i(L+t)\}<u\) and \(v_i(V)<f_i\).
Agents~\(1\) and \(j\) could each take either alternative against
\(D_0\), since \(v_1(D_0)<v_1(G)<f_1\) and
\(v_j(D_0)<\lambda<v<\min\{v_j(Q+t),v_j(V)\}\).
This contradicts Lemma~\ref{core:cut}.

With \(p\) cheapest in \(F\) for agent~\(1\), all goods of \(I+h\)
are worth at least \(v_1(p)\) since \(v_1(d)>v_1(h)\).  By \eqref{s:r}
and \eqref{s:act},
\[
 \tau_1(I+h)\le v_1(I)+v_1(h)-v_1(p)<v_1(T),
\]
using \(v_1(h)-v_1(p)<v_1(T)-f_1\).
Give \(I+h\) to agent~\(i\) and \(Q+t\) to agent~\(j\).
Agent~\(i\) covers \(Q+t\) on deletion, and both holders meet their
floors and prefer their bundles to \(T\).  Thus \(j\) must strongly
envy \(I+h\).  Otherwise this pair would be a support, even though
agent~\(1\) values every deletion of either bundle below \(v_1(T)\).
In particular \(v_j(t)<v_j(d)\), since otherwise replacing \(t\) by
\(d\) in \(F\) gives \(\tau_j(I+h)\le\tau_j(F)<v\).

In fact \(v_i(Q+t)<v_i(I)\).  Otherwise \(v_i(Q+t)>u\), so
\(v_i(e)>v_i(h)\) by \(v_i(d)>v_i(t+h)\).  As \(t\) was cheapest in
\(P_1\) for \(i\) and \(v_i(t)>v_i(e)\), this makes \(h\) cheapest
in \(I+h\).  Exchange the holders.  Agent~\(i\) now covers
\(I+h\) on deletion since \(\tau_i(I+h)=v_i(I)\), and agent~\(j\)
prefers \(I+h\) to \(Q+t\) by the strong envy just proved.
This again violates the support bound.

It follows that
\[
 \tau_i(Q+t+h)=\max\{v_i(Q+t),v_i(Q+h),v_i(L+t+h)\}<v_i(I)
\]
by \eqref{s:t}, since \(e\) is cheapest in \(Q\) for \(i\).
Thus moving \(h\) to the second bundle gives a support
\(I,Q+t+h\) for \(i,j\), since \(v_j(I)<f_j\).
As \(v_1(I)<f_1\), the support bound forces
\(\tau_1(Q+t+h)>v_1(T)\).  Keep \(i\) at \(D_0\) once more,
with alternatives \(V,Q+t+h\).  Agent~\(i\) covers both on
deletion by \(v_i(D_0)>v_i(I)\).  Agents~\(1\) and \(j\) now
meet their floors with either alternative and prefer both to
\(D_0\), since \(v_1(D_0)<f_1\) and \(v_j(D_0)<\lambda<v\).
This contradicts Lemma~\ref{core:cut} and excludes \(v_j(F)>f_j\).
\end{proof}

\subsection{Two choices for the unused good}\label{s:exchangechapter}

By Proposition~\ref{s:low}, both endpoints value \(F=P_1+h\)
below their floors. We can therefore give \(h\) to agent~\(1\)
and leave a good of \(P_2\) unused instead. We retain the
hypotheses of Section~\ref{s:trim} and allow either ordering
of the endpoints \(i,j\). Recall from \eqref{s:uv} that their
cheapest goods \(e,d\) in \(P_2\) are distinct. We have
\begin{equation}\label{s:base}
 \begin{gathered}
 M-S=P_1+h+P_2+T,\quad F=P_1+h,\quad P_2=L+e+d,\quad H=L+d,\quad Q=L+e,\\
 v_i(H)=u>v_i(S),\qquad v_j(Q)=v>v_j(S),\\
 v_i(F),v_i(Q),v_i(T)<f_i,\qquad v_j(F),v_j(H),v_j(T)<f_j.
 \end{gathered}
\end{equation}
With agent~\(1\) at \(F\), we can give \(H=P_2-e\) to \(i\)
or \(Q=P_2-d\) to \(j\). In each assignment the holders prefer
their own bundles to each other's. Leaving \(e\) unused forces
agent~\(1\) or \(i\) to strongly envy \(T+e\). Likewise, leaving
\(d\) unused forces agent~\(1\) or \(j\) to strongly envy \(T+d\).

Agent~\(1\) holds the same bundle \(F\) in both assignments.
We show here that she strongly envies at least one of \(T+e,T+d\).
Section~\ref{s:kchapter} rules out strong envy of both, and
Section~\ref{s:last} rules out strong envy of exactly one.
This will exclude a shared \(P_2\) under \eqref{s:dominance}.

\subsubsection{Moving an endpoint's cheapest good to \texorpdfstring{\(P_1\)}{P1}}\label{s:lead}

We will also need to reverse the roles of \(h\) and the unused
good. For instance, keeping \(j\) at \(Q\), we can give \(P_1+d\)
to agent~\(1\) and leave \(h\) unused. To apply omission at \(h\),
we need to show that \(j\) at \(Q\) covers \(P_1+d\) on deletion.
By symmetry the same argument will apply to \(i\) at \(H\)
and \(P_1+e\).

Suppose \(\tau_j(P_1+d)>v\). Since \(v_j(P_1)<f_j\), we can choose
\(t\in P_1\) with \(v_j(P_1-t+d)>v\). Put
\[
 I=P_1-t+d,\qquad J=P_1-t+e.
\]
Thus \(v_j(J)>v_j(I)>v\) and \(v_j(d)>v_j(t+h)\), since \(v_j(F)<f_j\).
Giving \(H,J\) to \(i,j\) leaves \(h,t\) unused outside \(S,T\).
We shall show that agent~\(j\) at \(J\) strongly envies \(T+h\).
We first bound the values of bundles obtained by removing goods from
\(P_1\) and adding \(d\) or \(e\).

\begin{lemma}\label{s:qd1}
Retain the standing assumptions of Section~\ref{s:local}, in
particular the omission property and the absence of a witness at
the given floors. Assume \eqref{s:base}, the stated orders of \(d,e\),
and \(v_j(T+h)>f_j\). Then every \(W\subseteq P_1\) missing at least
two goods of \(P_1\) satisfies
\[
                   v_i(W+d)<f_i,\qquad v_j(W+e)<f_j .
\]
Moreover, under the same hypotheses, \(P_1-t+d\) cannot meet both
floors for any \(t\in P_1\). Neither assertion requires
\(\tau_j(P_1+d)>v\), and both hold with the endpoint roles interchanged.
\end{lemma}

\begin{proof}
Suppose the displayed bounds fail and choose an inclusion-minimal
\(W\) violating at least one of them. If \(v_i(W+d)<f_i\), then
\(v_j(W+e)>f_j\). Giving \(H,W+e\) to \(i,j\) is envy-free and
meets both floors, since \(v_i(W+e)<v_i(W+d)\) and \(v_j(H)<f_j\).
This leaves \(h\) and at least two goods of \(P_1\) unused, contrary
to Lemma~\ref{core:unused}(iii)(a). Thus \(v_i(W+d)>f_i\).
Minimality gives \(\tau_j(W+d)<f_j\). Deleting \(d\) leaves a subset
of \(P_1\), and for each \(a\in W\) we have
\(v_j(W-a+d)<v_j(W-a+e)<f_j\).

Set \(D_1=W+d\). Agents~\(i,j\) at \(D_1,Q\) meet their floors,
satisfy mutual EFX and prefer their own bundles to \(T\). Since
at least two goods remain unused, Lemma~\ref{core:unused}(ii) gives
\(v_1(D_1),v_1(Q)<f_1\). Since \(v_1(T)>f_1\) and both endpoints
value \(T\) below their floors, we may give \(T\) to agent~\(1\).
In this feasible allocation, agent~\(j\) cannot envy \(D_1\), since
\[
 v_j((M-S)-D_1)\ge v_j(Q+T+h)>2f_j,\qquad \tau_j(D_1)<f_j
\]
would then contradict Lemma~\ref{c:envy}. As \(v_i(Q)<f_i\),
the pair \(D_1,Q\) is envy-free with at least three goods unused,
again contradicting Lemma~\ref{core:unused}(iii)(a).

Now set \(D_1=P_1-t+d\) for any \(t\in P_1\). The bounds just proved
give \(\tau_j(D_1)<f_j\) by the same deletion argument. If \(D_1\)
met both floors, the unused goods \(h,t\) would again allow us to
assign \(T,D_1,Q\) to \(1,i,j\). The preceding inequality rules out
envy of \(D_1\) by \(j\), and \(v_j(T)<f_j\). Thus \(j\) envies
nobody despite \(v_j(D_1)>f_j\), contrary to Observation~\ref{c:noenvy}.
\end{proof}

\begin{lemma}\label{s:lowlead}
Under \(\tau_j(P_1+d)>v\), with \(t,I,J\) as above, we have
\begin{equation}\label{s:qdstrong}
 \tau_j(T+h)>v_j(J)>v_j(I)>v,\qquad v_j(H+h)>v_j(J).
\end{equation}
Also
\begin{equation}\label{s:qdprice}
 v_i(J)<v_i(I)<f_i,\quad \tau_j(I),\tau_j(J)<f_j,\quad
 v_1(H),v_1(J),v_1(H+h)<f_1 .
\end{equation}
Finally, the goods outside \(H+h\) in \(M-S\) satisfy
\begin{equation}\label{s:qetot}
 v_j(P_1+e+T)<2f_j,\qquad
 v_i(P_1+e+T)<2\max\{f_i,\tau_i(H+h)\}.
\end{equation}
\end{lemma}

\begin{proof}
First we show that \(v_i(J)<f_i\). Suppose instead that \(v_i(J)>f_i\).
The identities
\[
 H+J=(L+d)+(P_1-t+e)=(P_1-t)+P_2=(L+e)+(P_1-t+d)=Q+I
\]
give two partitions of the same set of goods. Agent~\(i\) values both
\(H,J\) above her floor, and agent~\(j\) values both \(Q,I\) above hers.
Thus \(v_j((P_1-t)+P_2)>2f_j\).
If both agents value \(T+h\) below their floors, Proposition~\ref{prop:absorb}(i)
on \((P_1-t)+P_2\) yields an EFX allocation meeting both floors.
Both agents then cover \(T+h\) in full, contradicting
Proposition~\ref{prop:physical}(i) at \(h\), even with \(t\) unused.
If \(v_j(T+h)>f_j\), the bundle \(I\) reaches
both floors in violation of Lemma~\ref{s:qd1}. If
\(v_i(T+h)>f_i\), apply that lemma in reverse to \(J\).
Hence \(v_i(J)<f_i\), so assigning \(H,J\) to \(i,j\) is envy-free. The unused
goods \(h,t\) give \(v_1(H),v_1(J)<f_1\) by Lemma~\ref{core:unused}(ii).

We next show that \(j\) at \(J\) strongly envies at least one of
\(T+h,T+t\). Write \(\{p,r\}=\{h,t\}\), choosing \(p=h\) if
\(\tau_j(T+h)>v_j(J)\) and \(p=t\) otherwise. In the latter case,
give \(H+t,J\) to \(i,j\). Since
\(\tau_j(H+t)=\tau_j(H+h)=v_j(H)<f_j\), the omission property at
\(h\) forces \(\tau_i(T+h)>v_i(H+t)\), hence \(v_i(h)>v_i(t)\).
With \(H+h\) instead, agent~\(i\) covers \(T+t\) in full, so the
omission property at \(t\) forces \(\tau_j(T+t)>v_j(J)\).
In either case \(\tau_j(T+p)>v_j(J)\). Since \(v_j(T)<v\), we get
\[
  v_j(T+p)>v_j(J)>v+v_j(e)-v_j(d),\qquad v_j(H+p)>v .
\]

We claim \(v_1(H+p)<f_1\). Otherwise \(H+p\) is shared by agents~\(1\) and \(i\)
against \(j\) at \(J\), leaving \(r\) unused. When \(p=t\)
this contradicts \eqref{core:sole} at \(h\), since \(v_j(J)\ge\tau_j(T+h)\). When \(p=h\)
the same \(H+h\) is shared by \(i,j\) against agent~\(1\) at \(P_1\),
since \(v_1(H+h)<f_1+v_1(h)<v_1(P_1)\). The sole holder would
be \(j\) in the first pair and \(1\) in the second, contrary to
Lemma~\ref{c:sharedtotals}.

Now \(T,H+p,J\) is feasible in the order \(1,i,j\). Since
\(v_j(H+p)>v>f_j\) and \(v_j(T)<f_j\), Observation~\ref{c:noenvy}
forces \(j\) to envy \(H+p\). Since \(\tau_j(H+p)=v_j(H)<f_j\),
\eqref{c:envyprices} gives \(v_j(J+T+r)<2f_j\). In particular,
\(v_j(T+r)<f_j\).

If \(r=h\), take \(Z\) from Lemma~\ref{s:keep} at the
\emph{original} shared bundle \(P_2\). Put \(V=T-Z+h\).
Then
\[
 v_1(V)>v_1(P_1)>v_1(T)>v_1(J+Z),\quad v_i(V)<u,\quad v_j(V)<f_j,
\]
where we used \(v_1(Z)<v_1(T)-f_1\), \eqref{s:zopposite} and
\(v_j(T+h)<f_j\) since \(r=h\). Thus \(V\) is light opposite \(H+t\).
Lemma~\ref{c:cap} with agent~\(1\) on \(V\) gives \(v_i(J+Z)<v_i(H+t)\).
Thus \(V,H+t,J+Z\) is a complete feasible allocation, since
\(v_j(J+Z)>f_j>\tau_j(H+t)\). This excludes \(r=h\).
Hence \(p=h\) and \(r=t\), proving \eqref{s:qdstrong}. Applying
\eqref{c:envyprices} to the edge \(j\to i\) gives \eqref{s:qetot},
since \((M-S)-(H+h)=J+T+t=P_1+e+T\).
Lemma~\ref{s:qd1} now gives \(v_i(I)<f_i\), since \(v_j(I)>v\). Deleting \(d\) from
\(I\) or \(e\) from \(J\) leaves \(P_1-t\), while any other deletion
leaves at least two goods of \(P_1\) missing. The same lemma thus
gives the two bounds on deletion values for \(j\) in \eqref{s:qdprice}.
\end{proof}

\begin{proposition}\label{s:qe}
The two bounds
\begin{equation}\label{s:Qbound}
 \tau_j(P_1+d)<v,\qquad \tau_i(P_1+e)<u
\end{equation}
hold in either ordering of the endpoints.
\end{proposition}

\begin{proof}
Continue with the contrary assumption \(\tau_j(P_1+d)>v\).
Since \(P_1+e=J+t\) and \(v_j(J)>f_j\), \eqref{s:qetot} gives
\(v_j(T+t)<f_j\). Also \(v_j(H+h)>v=v_j(Q)\) by
\eqref{s:qdstrong}, so \(v_j(h)>v_j(e)-v_j(d)\).
To control the exchange in the opposite direction, we first show
\begin{equation}\label{s:qeqq}
 \tau_i(P_1+e)<u+v_i(h).
\end{equation}
This is immediate if \(\tau_i(P_1+e)<u\), or if \(v_i(e)<v_i(h)\)
since then \(v_i(P_1+e)<v_i(F)<f_i\).
Otherwise \(\tau_i(P_1+e)>u\) and \(v_i(h)<v_i(e)\).
Applying Lemma~\ref{s:lowlead} with the endpoints interchanged
gives \(\tau_i(T+h)>u\). Now use \eqref{s:qetot} in the original
order. Since \(h\) is cheapest in \(H+h\) for \(i\), we have
\(\tau_i(H+h)=u\), and hence
\(v_i(P_1+e)<2u-v_i(T)<u+v_i(h)\).

With \(i,j\) at \(H+h,J\), agent~\(j\) covers \(T+t\) in full.
The omission property at \(t\) therefore gives
\(\tau_i(T+t)>v_i(H+h)\). Choose an inclusion-minimal
\(\widehat{S}\subseteq T+t\) with \(v_i(\widehat{S})>v_i(H+h)\).
It contains \(t\) because \(v_i(T)<u\). Write
\[
 \widehat{S}=T-Z+t,\qquad W=P_1-t+Z .
\]
As \(v_j(\widehat{S})<f_j\), if \(v_1(\widehat{S})>f_1\) then
\(\widehat{S},H+h,J\) would be feasible in the order \(1,i,j\)
by \eqref{s:qdprice} and minimality. But \(i\) would envy
\(\widehat{S}\) and \(j\) would envy \(H+h\), contrary to
Lemma~\ref{c:oneedge}. Thus \(v_1(\widehat{S})<f_1\). Comparing
\(\widehat{S}\) with \(T\) for agents~\(1\) and \(i\) gives
\[
 v_1(Z)>v_1(t),\quad v_1(W)>v_1(P_1),\quad v_i(Z)<v_i(t),\quad v_i(W)<f_i .
\]
Consider \(W,\widehat{S}+h,P_2\) in the order \(1,i,j\).  Here
\(v_1(\widehat{S}+h)<f_1+v_1(h)<v_1(P_1)\), and \(i\) covers \(P_2\) on deletion
and \(W\) in full.  Also \(v_j(\widehat{S}+h)<f_j+v_j(h)<s_j\) since
\(v_j(h)<v_j(d)\).  Hence only strong envy of \(W\) by \(j\) can prevent a complete
feasible allocation. In particular,
\begin{equation}\label{s:qew}
 v_j(W)>s_j,\qquad v_j(Z)>v_j(d+h+t)>v_j(e),\qquad v_j(\widehat{S}+h)<v-v_j(d).
\end{equation}
For the middle bounds, compare \(W\) with \(F\) using
\(v_j(F)<f_j<v\), \(s_j=v+v_j(d)\) and \(v_j(h)>v_j(e)-v_j(d)\).
The last bound follows from \(W+\widehat{S}+h=F+T\) and
\(v_j(F+T)<2v\) in \eqref{s:basic}.

If \(v_1(P_2)>f_1\), keep \(i\) at \(\widehat{S}\) and use Lemma~\ref{core:cut}
on \(W,P_2\).  Agents~\(1\) and \(j\) value \(\widehat{S}\) below their floors,
and agent~\(i\) covers both alternatives on deletion since
\(v_i(\widehat{S})>u\). Thus \(v_1(P_2)<f_1\).

We also have \(v_1(I)<f_1\). Indeed, if \(v_1(I)>f_1\), then
\(I,\widehat{S},Q\) would be feasible in the order \(1,i,j\), since
\(v_1(\widehat{S}),v_1(Q)<f_1\), \(v_i(I),v_i(Q)<f_i\), and
\(j\) covers \(\widehat{S}\) in full and \(I\) on deletion.
But \(j\) would envy \(I\), which is impossible by
Lemma~\ref{c:envy} since \(\tau_j(I)<f_j\) by \eqref{s:qdprice}
and \(v_j((M-S)-I)=v+v_j(T+h+t)>2v\).
It follows that
\begin{equation}\label{s:qet}
 v_1(t)>v_1(d)+v_1(P_1)-f_1>v_1(d+h).
\end{equation}

We claim \(v_i(t)<v_i(d+h)\). Otherwise give \(L+t\) to \(i\)
and \(I+e\) to \(j\), omitting \(h\). Agent~\(i\) values \(L+t\)
above \(u+v_i(h)\) and so covers \(T+h\) in full. She also covers
\(I+e\) on deletion.  Deleting \(e\)
or \(d\) leaves \(I\) or \(J\), each below \(f_i\).
For a deletion of \(r\in P_1-t\) we get
\[
 v_i(I+e-r)=v_i(P_1+e-r)+v_i(d)-v_i(t)
            \le \tau_i(P_1+e)+v_i(d)-v_i(t)<u
\]
by \eqref{s:qeqq}. By \eqref{s:base}, \(v_j(T)<f_j<v=v_j(L+e)\).
Since \(d\) is cheapest in \(P_2\) for \(j\), the comparison at the
start of Section~\ref{s:lead} gives \(v_j(e)>v_j(d)>v_j(t+h)\).
Thus \(v_j(L+t)<v\). Also \(v_j(I)>v\) by \eqref{s:qdstrong}, so
\(v_j(T+h)<v+v_j(e)<v_j(I+e)\).
This violates the omission property at \(h\).

Finally set \(D_0=T-Z+d+h\).  Then
\[
 \begin{aligned}
 v_i(D_0)&>v_i(\widehat{S})>u+v_i(h)>\max\{v_i(L+Z),\tau_i(P_1+e)\},\\
 v_1(D_0)&<f_1,\qquad v_j(D_0)<v<v_j(L+Z).
 \end{aligned}
\]
Indeed \(v_i(Z)<v_i(t)<v_i(d+h)\), and we use \eqref{s:qeqq},
\eqref{s:qet} and \eqref{s:qew}, respectively.
Lemma~\ref{core:cut} with \(i\) at \(D_0\) and alternatives
\(P_1+e,L+Z\) now shows \(v_1(L+Z)<f_1\), since \(v_j(P_1+e)>v_j(J)>v\).
But then \(P_1+e,D_0,L+Z\) is a complete feasible allocation in
the order \(1,i,j\). To see that \(j\) also covers \(P_1+e\) in full,
observe that
\[
 v_j(L+Z)>v_j(L+d+h+t)=v_j(H+h)+v_j(t)>v_j(J)+v_j(t)=v_j(P_1+e)
\]
by \eqref{s:qew} and the original envy of \(H+h\).
This proves the first bound in \eqref{s:Qbound}. Interchanging the
endpoints gives the second.
\end{proof}

\subsubsection{Strong envy of at least one of \(T+e\) and \(T+d\)}\label{s:small}

We return to the two assignments in which agent~\(1\) holds \(F\).
Since \(v_1(T)<v_1(F)\), a deletion of \(T+e\) or \(T+d\) that
she prefers to \(F\) must retain the added good. Write
\[
 m=v_1(T)-\tau_1(T),\qquad \Delta=v_1(F)-\tau_1(T),\qquad
 r=v_1(T+h)-v_1(P_1).
\]
Thus for \(a\in\{e,d\}\), agent~\(1\) at \(F\) strongly envies
\(T+a\) precisely when \(v_1(a)>\Delta\). We have
\begin{equation}\label{s:del}
 \begin{gathered}
 v_1(P_1)<\tau_1(T)+v_1(h),\qquad
 v_1(T)>f_1+m,\qquad m<v_1(h),\qquad \Delta<2v_1(h),\\
 2v_1(p)>\Delta\quad(p\in F),\qquad
 0<r<\min\{v_1(T)-f_1,v_1(h)\}.
 \end{gathered}
\end{equation}
For the first inequality, recall from Lemma~\ref{core:unused}(i)
that agent~\(1\) at \(P_1\) strongly envies \(T+h\). Since
\(v_1(P_1)>v_1(T)\), her preferred deletion retains \(h\). Use
\(v_1(P_1)>f_1+v_1(h)\) and \(v_1(P_1)>v_1(T)\) for the next three.
For \(p\) cheapest in \(F\) for agent~\(1\), Lemma~\ref{main:activecheck} gives
\(\tau_1(T+p)>v_1(F-p)\ge v_1(P_1)>v_1(T)\).  This again requires
deleting a good of \(T\), giving \(2v_1(p)>\Delta\), hence the
same for every good of \(F\).  The bounds on \(r\) are \eqref{s:r}.

Suppose for a contradiction that agent~\(1\) at \(F\) covers
both bundles on deletion, so that
\begin{equation}\label{s:smallassume}
 \tau_1(T+d),\tau_1(T+e)<v_1(F).
\end{equation}
In particular \(v_1(d),v_1(e)<\Delta\).
Applying the omission property at \(e\) to agents~\(1\) and \(i\) on \(F,H\)
and at \(d\) to agents~\(1\) and \(j\) on \(F,Q\) gives
\begin{equation}\label{s:somit}
 \tau_i(T+e)>u,\qquad \tau_j(T+d)>v.
\end{equation}

We also record a consequence for any endpoint \(i\) covering
\(T+h\) on deletion from \(H\).
\begin{equation}\label{s:saccept}
 \tau_i(T+h)<u\quad\Longrightarrow\quad
 v_j(P_1+e)<f_j .
\end{equation}
In fact \(i\) covers \(P_1+e\) on deletion by \eqref{s:Qbound}.
If \(v_j(P_1+e)>f_j\), agent~\(j\) can take \(P_1+e\) against
\(H\) since \(v_j(H)<f_j\). By the omission property at \(h\),
she must then strongly envy \(T+h\). Keep \(i\) at \(H\) and
consider the alternatives \(P_1+e,T+h\). Both agents~\(1\) and
\(j\) can take either against \(H\), by
\(v_1(H)<v_1(P_1)<v_1(T+h)\) and \(v_j(T+h)>v_j(P_1+e)\).
This contradicts Lemma~\ref{core:cut}.

\begin{lemma}\label{s:lowcross}
Assume \eqref{s:smallassume}. There exists \(I\subseteq T\)
with \(v_i(I+e)>u>\tau_i(I+e)\). Every such \(I\) satisfies
\(v_j(I+e)<f_j\). Moreover, \(v_1(H),v_1(Q)<f_1\).
\end{lemma}

\begin{proof}
By \eqref{s:somit}, some proper subset of \(T+e\) is worth more
than \(u\) to \(i\). Any inclusion-minimal such subset contains
\(e\), since \(v_i(T)<u\), and each deletion is worth less than
\(u=v_i(H)\) by minimality and genericity. This proves existence.

Now take any \(I\) satisfying the two inequalities and write
\(\widehat T=I+e\), \(Z=T-I\). The deletion bound makes
\(\widehat T\) inclusion-minimal, and \(Z\ne\varnothing\) since
\(\tau_i(T+e)>u\). Suppose \(v_j(\widehat T)>f_j\).
Assigning \(F,H,\widehat{T}\) to \(1,i,j\) is feasible, since
\(v_1(H)<v_1(P_1),\ v_1(\widehat{T})<v_1(F)\) by \eqref{s:smallassume},
\(v_i(F)<f_i,\ \tau_i(\widehat{T})<u\), and \(v_j(H),v_j(F)<f_j\).
Here \(i\) envies \(\widehat{T}\), and agent~\(1\) envies nobody.
Since \((M-S)-\widehat{T}=F+H+Z\), Observation~\ref{c:noenvy} and
Lemma~\ref{c:envy} give
\begin{equation}\label{s:scross}
 v_1(H),v_1(\widehat{T})<f_1,\qquad v_1(H+Z)>v_1(F),\qquad v_i(F+Z)<u.
\end{equation}
In particular \(v_1(Z)>v_1(F)-f_1>2v_1(h)\).

If \(v_j(H+h)>f_j\), use Lemma~\ref{core:cut} with agent~\(1\) at
\(P_1\) and alternatives \(H+h,\widehat{T}\).  Indeed agent~\(1\) covers both
in full by \eqref{s:scross} and \(v_1(P_1)>f_1+v_1(h)\), and both
endpoints value \(P_1\) below their floors. Hence \(v_j(H+h)<f_j\).
Now \(P_1,H+h,\widehat{T}\) is feasible in the same order.
Agent~\(i\) must still envy \(\widehat{T}\) by Observation~\ref{c:noenvy},
since \(v_i(\widehat{T})>f_i\) and \(v_i(P_1)<f_i\).
Also \(i\) at \(H\) must strongly envy \(T+h\). Otherwise
\eqref{s:saccept} gives \(v_j(P_1+e)<f_j\), and agents~\(1\) and
\(i\) at \(P_1+e,H+h\) form a support by \eqref{s:Qbound}. Agent~\(j\)
would value both bundles below her floor, contrary to the support bound.
We have proved
\begin{equation}\label{s:sshift}
 v_i(\widehat{T})>u+v_i(h),\qquad v_i(e)>v_i(h+Z),\qquad v_i(I)>v_i(P_1).
\end{equation}
For the second inequality use \(u>v_i(T)\).  For the third use
\(v_i(I+Z+h)>u>v_i(F+Z)\).

Replace \(F\) in the original triple \(F,H,\widehat{T}\) by \(P_1+Z\),
leaving \(h\) unused.  Agent~\(i\) covers \(P_1+Z\) in full by
\eqref{s:scross}. If \(j\) covered it on deletion, the allocation
would remain feasible and \(i\) would still envy \(\widehat{T}\).
By \eqref{c:envyprices} we would have
\(2v_1(P_1+Z)<v_1((M-S)-\widehat{T})\), whereas
\((M-S)-\widehat{T}=(P_1+Z)+(H+h)\) and \(v_1(P_1+Z)>v_1(H+h)\).
Thus \(v_j(P_1+Z)>v_j(\widehat{T})\).  Also \(v_j(Z)<v_j(e)\) by \(v_j(T)<v_j(\widehat{T})\).

Since \(j\) prefers \(e\) to \(Z\), replacing \(Z\) by \(e\) in
\(P_1+Z\) gives her a bundle she prefers to \(\widehat{T}\). To
divide the remaining goods between \(1\) and \(i\), set
\(V=P_1+e,\ E=L+h+Z,\ G=I+d\). We have
\begin{equation}\label{s:sveg}
 \begin{aligned}
 v_j(V)&>v_j(\widehat{T})>\max\{f_j,v_j(G)\},\\
 v_i(G)&>\max\{u,v_i(V)\},\qquad v_i(E)<f_i,\\
 v_1(E)&>\tau_1(T)+v_1(h)>v_1(P_1)>v_1(G).
 \end{aligned}
\end{equation}
For \(i\), use \eqref{s:sshift}, \(v_i(d)>v_i(e)\) and
\(v_i(Q)<f_i\). For agent~\(1\), use \(v_1(d)<\Delta\) and
\eqref{s:scross} to get
\[
 \begin{aligned}
 v_1(E)&=v_1(H+Z)+v_1(h)-v_1(d)>v_1(F)+v_1(h)-\Delta,\\
 v_1(G)&=v_1(T)-v_1(Z)+v_1(d)<v_1(T)-v_1(F)+f_1+\Delta=f_1+m .
 \end{aligned}
\]
If \(v_j(E)>f_j\), then \(v_j(Z)>v_j(d)\) by \(v_j(H+h)<f_j\).
In that event \(v_j(G)<v_j(T)<f_j\) and Lemma~\ref{core:cut}
applies with \(i\) at \(G\) and alternatives \(E,V\)
by \eqref{s:sveg}.  Thus \(v_j(E)<f_j\).  As \(v_j(Q)>f_j\),
we get \(v_j(h+Z)<v_j(e)\).

Now \(E,G,V\) in the order \(1,i,j\) would give a complete feasible
allocation unless \(\tau_1(V)>v_1(E)\), by \eqref{s:sveg} and
\(v_j(E)<f_j\). Choose \(q_0\in V\) with \(v_1(V-q_0)>v_1(E)\).
Then \(q_0\in P_1\) since \(v_1(E)>v_1(P_1)\), and
\begin{equation}\label{s:sq}
 v_1(V-q_0)>v_1(E)>\tau_1(V-q_0),\qquad v_1(q_0)<v_1(e)<\Delta .
\end{equation}
Indeed, removing \(e\) from \(V-q_0\) leaves a subset of \(P_1\).
Removing another good of \(P_1\) leaves a value below \(v_1(P_1)\)
as any two such goods are worth more than \(\Delta\) by \eqref{s:del}.

Give agent~\(1\) the bundle \(F-q_0+Z\) against \(i,j\) on \(H,\widehat{T}\),
respectively.  We have
\[
 v_1(F-q_0+Z)>v_1(H+q_0),\qquad v_1(F-q_0+Z)>v_1(F)
\]
because \(v_1(F)-v_1(H)\) and \(v_1(Z)\) both exceed \(2v_1(h)>v_1(q_0)\).
Agent~\(i\) covers the new bundle in full by \eqref{s:scross}.
If \(j\) covered it on deletion, \eqref{c:envyprices} for the envy
of \(i\) toward \(\widehat{T}\) would again require agent~\(1\)
to value her bundle at less than half the value of
\((M-S)-\widehat{T}=(F-q_0+Z)+(H+q_0)\), contradicting the first
inequality.
As \(v_j(e)>v_j(h+Z)\), we get
\[
 v_j(V-q_0)>v_j(F-q_0+Z)>v_j(\widehat{T}).
\]
The allocation \(E,G,V-q_0\) in the order \(1,i,j\) is now feasible
by \eqref{s:sveg}, \eqref{s:sq} and \(v_j(E)<f_j\).
Agent~\(i\) envies nobody, so \(v_i(V-q_0)<f_i\).
Thus agents~\(1\) and \(i\) on \(V-q_0,H\) cover each other in full, prefer
their bundles to \(T\), and leave \(h,q_0\) unused.  Yet
\(v_j(V-q_0)>f_j\), contrary to Lemma~\ref{core:unused}(ii).
This proves \(v_j(I+e)<f_j\).

Finally \(F,I+d,Q\) in the order \(1,i,j\) give an envy-free
partial triple.  Indeed \(v_1(I+d)<v_1(F)\) by \eqref{s:smallassume},
\(v_1(Q)<v_1(P_1)\), \(v_i(I+d)>u\), and \(v_j(I+d)<v_j(I+e)<f_j\).
Thus \(v_1(Q)<f_1\) and the reverse orientation gives \(v_1(H)<f_1\).
\end{proof}

\subsubsection{Where the spare good lies in both rankings}\label{s:order}

\begin{lemma}\label{s:loworder}
Under \eqref{s:smallassume} we have
\begin{equation}\label{s:ord}
 v_i(h)<v_i(e),\qquad v_j(h)<v_j(d),\qquad
 \tau_i(T+h)>u,\qquad \tau_j(T+h)>v .
\end{equation}
\end{lemma}

\begin{proof}
We first prove the implication
\begin{equation}\label{s:ordimp}
 v_j(h)>v_j(d)\quad\Longrightarrow\quad v_i(L+h)>v_i(S).
\end{equation}
Suppose \(v_j(h)>v_j(d)\). First apply Lemma~\ref{s:lowcross}
with the endpoints interchanged. It gives \(I\subseteq T\) with
\(v_j(I+d)>v\) and \(v_i(I+e)<v_i(I+d)<f_i\).
Hence there exists \(Z\subseteq T\), for instance \(T-I\), with
\[
 v_i(T-Z+e)<f_i,\qquad v_j(T-Z+d)>v .
\]
Choose \(Z\) inclusion-minimal subject to both inequalities.
By \eqref{s:somit}, \(Z\ne\varnothing\). For each proper subset
\(Z'\subsetneq Z\) we have
\begin{equation}\label{s:ordproper}
 v_i(T-Z'+e)>u,\qquad v_i(Z')<v_i(e).
\end{equation}
For \(Z'=\varnothing\) this follows from \eqref{s:somit}.
Otherwise \(v_i(T-Z'+e)>f_i\) by minimality, and
\(v_j(T-Z'+e)>v_j(T-Z'+d)>v\). If \(v_i(T-Z'+e)<u\), assigning
\(F,H,T-Z'+e\) to \(1,i,j\) would be feasible. Indeed, agent~\(1\)
covers \(T-Z'+e\) in full by \eqref{s:smallassume} since
\(Z'\ne\varnothing\), and \(v_j(F),v_j(H)<f_j\). But \(i\) would
envy nobody while valuing \(T-Z'+e\) above her floor, contrary to
Observation~\ref{c:noenvy}. This proves the first bound, which gives
the second since \(v_i(T)<u\).

Put \(V=T-Z+e,\ G=T-Z+d,\ \widehat{T}=T-Z+h\).
Assigning \(F,H,V\) to \(1,i,j\) is envy-free, since
\(v_1(V)<v_1(F)\) by \eqref{s:smallassume}, \(v_i(V)<f_i\), and
\(v_j(V)>v_j(G)>v\).  Thus \(v_1(V)<f_1\).
Since \(v_j(Z)<v_j(d)<v_j(h)\) by \(v_j(G)>v>v_j(T)\), we have
\[
 v_j(\widehat{T})>v,\qquad v_j(P_1+Z)<v_j(F)<f_j,\qquad
 v_1(\widehat{T})<f_1+v_1(h)<v_1(P_1).
\]
If \(v_i(\widehat{T})>f_i\), use Lemma~\ref{core:cut} with agent~\(1\) at \(P_1\)
and alternatives \(\widehat{T},P_2\).  Hence \(v_i(\widehat{T})<f_i\).
Assigning \(P_1,H,\widehat{T}\) to \(1,i,j\) is then feasible and
agent~\(1\) envies nobody, so \(v_1(\widehat{T})<f_1\).

To determine the size of \(Z\), give \(Z\) to agent~\(1\) and
restore \(P_2\) to \(i\). In the resulting allocation
\(P_1+Z,P_2,\widehat{T}\), agent~\(j\) covers \(P_2\) on deletion
since \(v_j(\widehat{T})>v\). Thus only strong envy of \(P_1+Z\)
by \(i\) can prevent a complete feasible allocation. In particular,
\[
 v_i(P_1+Z)>s_i=u+v_i(e).
\]
If \(Z\) had at least two goods, take any \(t\in Z\).
Then \(v_i(P_1+t)<s_i\) by \eqref{s:ordproper} for \(\{t\}\).
Replacing \(P_1+Z\) by \(P_1+t\) therefore gives a feasible partial
allocation in which \(i\) envies nobody. Thus \(v_i(P_1+t)<f_i\).
Since \(v_i(Z-t)<v_i(e)\) by \eqref{s:ordproper}, this contradicts
the last display.
Hence \(Z=\{t\}\).

Now \(F,H+t,V\) in the order \(1,i,j\) would give a complete feasible
allocation unless
\(\tau_1(H+t)>v_1(F)\).  Indeed \(v_i(F),v_i(V)<f_i\) and
\(\tau_j(H+t)=v_j(H)<f_j\) by \(v_j(t)<v_j(d)\).
Thus
\[
 v_1(t)>v_1(F)-f_1>2v_1(h)>v_1(d),\qquad v_1(G)<v_1(T),\qquad v_1(Q+t)>f_1 .
\]
For the last bound use \(v_1(Q+t)=v_1(H+t)+v_1(e)-v_1(d)\).

If \(v_i(G)>f_i\), consider agent~\(1\) on \(P_1\) with alternatives
\(G,Q+h\), which she covers in full by \(v_1(Q)<f_1\).
If \(v_i(Q+h)>f_i\), use Lemma~\ref{core:cut}.
Otherwise the triple \(P_1,G,Q+h\) in the order \(1,i,j\) gives a
witness by \(j\) toward \(G\), since
\[
 v_j(Q+h)>v_j(T+h)>v_j(G)>v .
\]
Therefore \(v_i(G)<f_i\).
Using \(v_i(T+e)>u\) from \eqref{s:somit} gives
\[
 v_i(t)>u-f_i+v_i(d)-v_i(e),\qquad v_i(Q+t)>u .
\]
If \(v_i(P_1+d)>f_i\), then agents~\(1\) and \(i\) could both take either \(Q+t\)
or \(P_1+d\) against \(j\) on \(\widehat{T}\), since
\(v_j(P_1+d)<v_j(F)<f_j\) and \(\tau_j(Q+t)=v<v_j(\widehat{T})\).
This contradicts Lemma~\ref{core:cut}, proving \(v_i(P_1+d)<f_i\).

Finally, agents~\(1\) and \(j\) at \(P_1+d,Q+h\) each prefer
their own bundle to the other's and to \(T\), so these bundles
form a support. Since \(v_i(P_1+d)<f_i\), the support bound gives
\(\tau_i(Q+h)>v_i(S)\). But
\[
 \tau_i(Q+h)=\max\{v_i(Q),v_i(L+h)\},\qquad v_i(Q)<f_i .
\]
This proves \eqref{s:ordimp}.

Since \(v_i(L+e)<f_i<v_i(S)\), the conclusion of
\eqref{s:ordimp} implies \(v_i(h)>v_i(e)\).
Applying \eqref{s:ordimp} with the endpoints interchanged would then
give \(v_j(L+h)>v_j(S)\) as well. Yet agents~\(1\) and \(i\) at
\(P_1,L+h\) would each prefer their own bundle to the other's and
to \(T\), leaving \(d,e\) unused,
since \(v_1(L+h)<f_1+v_1(h)<v_1(P_1)\) and \(v_i(P_1)<f_i\).
This violates Lemma~\ref{core:unused}(ii).  Hence \(v_j(h)<v_j(d)\), and
\(v_i(h)<v_i(e)\) by symmetry.

If \(i\) at \(H\) covered \(T+h\) on deletion,
\eqref{s:saccept} would give \(v_j(P_1+e)<f_j\).
Agents~\(1\) and \(i\) at \(P_1+e,H+h\) form a support by
\eqref{s:Qbound} and \(v_1(H+h)<f_1+v_1(h)<v_1(P_1)\).
But \(\tau_j(H+h)=v_j(H)<f_j\) since \(v_j(h)<v_j(d)\).
This contradicts the support bound.  Thus
\(\tau_i(T+h)>u\), with the symmetric assertion for \(j\).
\end{proof}

\subsubsection{Keeping a subset of \(T+h\)}\label{s:retain}

Under \eqref{s:smallassume} we have obtained
\eqref{s:ord}, with \(v_1(H),v_1(Q)<f_1\).
Again assign \(P_1+d,Q+h\) to agents~\(1\) and \(j\). These bundles
form a support, since \(v_1(Q+h)<v_1(P_1)\) and
\(\tau_j(P_1+d)<v\) by \eqref{s:Qbound}.  As \(v_i(h)<v_i(e)\),
\(\tau_i(Q+h)=v_i(Q)<f_i\).  The support bound therefore gives
\begin{equation}\label{s:opposite}
 \tau_i(P_1+d)>v_i(S).
\end{equation}
Thus the same bundle \(P_1+d\) that \(j\) covers on deletion
from \(Q\) by \eqref{s:Qbound} contains a proper subset that
\(i\) prefers to \(S\). We next find a subset of \(T+h\) that
\(j\) prefers to \(Q\) and that agent~\(1\) can use in the exchange.

\begin{lemma}\label{s:lowt}
Assume \eqref{s:smallassume}. For every \(Z\subseteq T\) with
\(v_j(T-Z+h)>v\), we have \(\tau_1(T-Z+h)>v_1(P_1)\).
\end{lemma}

\begin{proof}
Write \(\widehat{T}=T-Z+h\) and suppose \(v_j(\widehat{T})>v\).
If \(v_1(\widehat{T})>v_1(P_1)\), then agent~\(1\) values both
\(P_1,\widehat{T}\) above \(d_1\), and \(P_1\) is light opposite
\(P_2\). Were \(\tau_1(\widehat{T})\le v_1(P_1)\),
Lemma~\ref{core:light}(ii) would give \(v_j(\widehat{T})<d_j=v\),
a contradiction.

In the remaining case \(v_1(\widehat{T})<v_1(P_1)\), we must have \(v_i(\widehat{T})<f_i\)
by Lemma~\ref{core:cut} with agent~\(1\) on \(P_1\) and alternatives \(\widehat{T},P_2\).
Giving \(P_1,H,\widehat{T}\) to \(1,i,j\) is then feasible and
agent~\(1\) envies nobody, so \(v_1(\widehat{T})<f_1\).
Thus every set \(Z\) with \(v_j(\widehat{T})>v\) satisfies one of
the two inequalities
\[
 v_1(Z)<r\qquad\text{or}\qquad v_1(Z)>v_1(T+h)-f_1>2r .
\]
Here \(r=v_1(T+h)-v_1(P_1)\) satisfies \eqref{s:del}.  Suppose the
second range occurs, and choose \(Z\) minimal in that range
subject to \(v_j(\widehat{T})>v\). For each proper subset
\(Z'\subsetneq Z\), we still have \(v_j(T-Z'+h)>v\), so
\(v_1(Z')<r\). Thus \(Z=\{t\}\), since otherwise partitioning \(Z\)
into two proper subsets would give \(v_1(Z)<2r\).

Put
\[
 \widehat{S}=T-t,\qquad \widehat{T}=\widehat{S}+h,\qquad V=\widehat{S}+e,\qquad U=L+t.
\]
We have \(v_1(\widehat{T})<f_1,\ v_i(\widehat{T})<f_i\) and \(v_j(t)<v_j(h)\), the last
by \(v_j(\widehat{T})>v>v_j(T)\). Thus \(v_j(P_1+t)<f_j\).
Consider \(P_1+t,P_2,\widehat{T}\) in the order \(1,i,j\).
Agent~\(j\) covers \(P_2\) on deletion since
\(v_j(\widehat{T})>v\). As before, only strong envy of \(P_1+t\)
by \(i\) can prevent a complete feasible allocation. Hence
\begin{equation}\label{s:tlarge}
 v_i(P_1+t)>s_i,\qquad v_i(t)>v_i(e+h),\qquad v_i(V+h)<f_i
\end{equation}
using \(v_i(F)<f_i<u\) and \(v_i(T)<f_i\).
Also \(v_j(V)>v_j(\widehat{T})>v\) by \(v_j(e)>v_j(h)\).
Thus \(F,H,V\) give an envy-free partial triple in the same order,
using \(v_1(V)<v_1(F)\) by \eqref{s:smallassume}.  In particular
\(v_1(V)<f_1\).
If \(v_1(H+h)>f_1\), Lemma~\ref{core:cut} applies with \(j\) at
\(V\) and alternatives \(P_1+t,H+h\), since
\(\tau_j(H+h)=v_j(H)<f_j\) and \(v_i(V)<f_i\).
Consequently \(v_1(H+h)<f_1\).

Now \(F,H+t,V\) in the order \(1,i,j\) would give a complete feasible
allocation unless
\(\tau_1(H+t)>v_1(F)\), since \(\tau_j(H+t)=v_j(H)<f_j\).
This gives
\begin{equation}\label{s:tA}
 \begin{aligned}
 v_1(t)&>v_1(F)-f_1+v_1(h)>3v_1(h),\\
 v_1(U)&>v_1(F)-v_1(d)>\tau_1(T)>f_1,\qquad v_1(U+h)>v_1(P_1),
 \end{aligned}
\end{equation}
by \eqref{s:del} and \(v_1(d)<\Delta\).

Agent~\(j\) at \(V\) covers \(P_1+d\) in full and \(U+h\)
on deletion, since
\[
 v_j(P_1+d)<f_j+v_j(d)-v_j(h)<v+v_j(e)-v_j(h)<v_j(V),
 \qquad \tau_j(U+h)=v_j(L+h)<v .
\]
Here \(v_j(t)<v_j(h)<v_j(d)\) makes \(t\) cheapest in \(U+h\).
By \eqref{s:opposite}, \(v_i(P_1+d)>f_i\).  If \(v_i(U+h)>f_i\),
apply Lemma~\ref{core:cut} with \(j\) on \(V\) and alternatives
\(P_1+d,U+h\), using \(v_1(V)<f_1\) and \(v_i(V)<f_i\).
Thus \(v_i(U+h)<f_i\), giving \(v_i(d)>v_i(t)\) by comparison
with \(v_i(H)=u\).

Consider the complete allocation \(U+h,P_1+d,V\) in the order
\(1,i,j\). Since \(i\) covers both other bundles in full and
\(v_1(V)<f_1\), agent~\(1\) must strongly envy \(P_1+d\).
As \(v_1(U+h)>v_1(P_1)\), a cheapest good in \(P_1+d\) for
agent~\(1\) must lie in \(P_1\). Denote it by \(q\) and set
\(I=P_1-q+d\). We obtain
\begin{equation}\label{s:tI}
 v_1(I)>v_1(U+h)>v_1(P_1)>\tau_1(I),\qquad v_1(q)<v_1(d)<2v_1(h).
\end{equation}
Indeed any two \(P_1\) goods are worth more to agent~\(1\) than \(\Delta>v_1(d)\),
and removing \(d\) from \(I\) also leaves a value below \(v_1(P_1)\).

By \eqref{s:tA} and \eqref{s:tI}, \(v_1(P_1-q+t)>v_1(F)\).
To bound the value of \(q\) to \(i\), consider \(P_1-q+t,P_2,\widehat{T}\)
in the order \(1,i,j\), with \(q\) unused.
Here \(v_j(P_1-q+t)<f_j\) and
\(v<v_j(\widehat{T})<s_j\), the upper bound by \(v_j(T)<v,\ v_j(h)<v_j(d)\).
Thus if \(i\) covered \(P_1-q+t\) on deletion, the allocation would
be feasible with \(j\) envying \(P_2\). Lemma~\ref{c:envy} would give
\(2v_1(P_1-q+t)<v_1((M-S)-P_2)=v_1(F+T)\), impossible.
Consequently
\[
 v_i(I)>v_i(P_1-q+t)>s_i,\qquad v_i(q)<v_i(t)-v_i(e),\qquad v_i(V+q)<f_i
\]
by \(v_i(d)>v_i(t)\) and \(v_i(P_1),v_i(T)<f_i\).

Finally give \(U+h,I,V+q\) to agents~\(1\), \(i\), and \(j\), respectively.
Agent~\(i\) covers both other bundles in full, and \(j\) covers \(I\)
in full and \(U+h\) on deletion by the preceding comparisons.
Agent~\(1\) covers \(I\) on deletion by \eqref{s:tI}. Removing
\(q\) from \(V+q\) leaves \(V\), which she values below \(f_1\).
Removing \(e\) leaves \(\widehat{S}+q\), worth less to her than \(T\) since
\(v_1(q)<v_1(t)\).  Removing any good of \(\widehat{S}\) leaves a value to agent~\(1\)
at most
\[
 \tau_1(T)-v_1(t)+v_1(e+q)<\tau_1(T)+v_1(h)<v_1(U+h)
\]
by \eqref{s:tA} and \(v_1(e),v_1(q)<2v_1(h)\).
This gives a complete feasible allocation, a contradiction.
\end{proof}

\begin{proposition}\label{s:large}
At least one of \(\tau_1(T+d),\tau_1(T+e)\) exceeds \(v_1(F)\).
\end{proposition}

\begin{proof}
Under \eqref{s:smallassume}, choose a minimal \(\widehat{T}\subseteq T+h\)
with \(v_j(\widehat{T})>v\).  By \eqref{s:ord}, write \(\widehat{T}=T-Z+h\) for
nonempty \(Z\subseteq T\).  Then
\[
 v_j(\widehat{T})>v>\tau_j(\widehat{T}),\qquad v_1(\widehat{T})>v_1(P_1),\qquad v_1(Z)<r<v_1(h)
\]
by Lemma~\ref{s:lowt}.  By \eqref{s:opposite}, for \(s\) cheapest in
\(P_1\) for \(i\), the bundle \(I=P_1-s+d\) satisfies
\[
 v_i(I)>v_i(S),\qquad v_i(d)>v_i(s+h),\qquad \tau_i(Q+s)<f_i .
\]
Indeed \(v_i(F)<f_i\), and
\(v_i(L+s)<u-v_i(h)<v_i(T)<f_i\) by \eqref{s:ord}.
The deletion value of \(Q+s\) is the maximum of \(v_i(L+s),v_i(Q)\).

If \(v_i(\widehat{T})>f_i\), use Lemma~\ref{core:cut} with \(j\) at \(Q\)
and alternatives \(\widehat{T},P_1+d\). Both agents~\(1\) and \(i\)
value \(Q\) below their floors, and \(j\) covers both alternatives
on deletion by minimality and \eqref{s:Qbound}. Hence
\(v_i(\widehat{T})<f_i\).
As \(v_j(I)\le \tau_j(P_1+d)<v\), the pair \(i,j\) on \(I,Q\)
leaves \(s,h\) unused and gives \(v_1(I)<f_1\) by Lemma~\ref{core:unused}(ii).
We can now give \(\widehat{T},I,Q\) to \(1,i,j\). Agents~\(1\)
and \(i\) each value the other two bundles below their floors, and
\(j\) covers \(\widehat{T}\) on deletion and \(I\) in full.
Agent~\(j\) envies \(\widehat{T}\), so Lemma~\ref{c:envy} gives
\[
 v_j((M-S)-\widehat{T})=v+v_j(P_1+d+Z)<2v
\]
since \(\tau_j(\widehat{T})<v\).

If \(v_1(Q+s)>f_1\), keep \(i\) on \(I\) with alternatives
\(Q+s,\widehat{T}\), leaving \(Z\) unused. As shown above, \(i\)
covers both alternatives on deletion. Agents~\(1\) and \(j\) can
both take either against \(I\) since \(v_1(I)<f_1,\ v_j(I)<v\).
Lemma~\ref{core:cut} thus gives \(v_1(Q+s)<f_1\).

We can therefore assign \(Z\) to \(i\) and \(s\) to \(j\), obtaining
the complete feasible allocation \(\widehat{T},I+Z,Q+s\) in the
order \(1,i,j\). Indeed \(v_1(I+Z)<f_1+v_1(h)<v_1(P_1)\) and
the bound on \(v_j(P_1+d+Z)\) gives \(v_j(I+Z)<v\).
Agent~\(i\) still covers \(\widehat{T},Q+s\) on deletion, and \(j\)
covers \(\widehat{T}\) on deletion by minimality. This excludes
\eqref{s:smallassume}.
\end{proof}

\subsection{Ruling out strong envy of both \(T+e\) and \(T+d\)}\label{s:kchapter}

By Proposition~\ref{s:large}, agent~\(1\) at \(F\) strongly envies
at least one of \(T+e,T+d\). From now on, order the endpoints
in \eqref{s:base} so that \(v_1(d)>v_1(e)\). Replacing \(e\)
by \(d\) cannot decrease the maximum deletion value for agent~\(1\).
Hence
\begin{equation}\label{s:kbase}
 \tau_1(T+d)>v_1(F),\qquad v_1(d)>\Delta>v_1(h).
\end{equation}
Here \(\Delta=v_1(F)-\tau_1(T)>v_1(h)\) since \(v_1(P_1)>v_1(T)\).
Our goal is to show that agent~\(1\) at \(F\) covers \(T+e\)
on deletion. We first derive bounds that will also be useful
in Section~\ref{s:last}, whichever way she ranks \(F\) and
the best deletion of \(T+e\).

Recall that agent~\(1\) prefers \(P_1\) to both \(H\) and \(Q\),
since each is a deletion of \(P_2\). The omission property gives
\begin{equation}\label{s:krej}
 \tau_j(T+h)>v,\qquad
 \max\{\tau_i(T+h),\tau_i(T+e)\}>u.
\end{equation}
For the first inequality, give \(P_1+d\) to agent~\(1\) and \(Q\)
to \(j\), leaving \(h\) unused.  They cover each other on deletion
by \eqref{s:Qbound}, and \(v_1(P_1+d)>v_1(T+h)\).  For the second,
if \(\tau_1(T+e)>v_1(F)\), then \(v_1(e)>\Delta\) and the same
argument with \(P_1+e,H\) gives \(\tau_i(T+h)>u\).  Otherwise give
\(F\) to agent~\(1\) and \(H\) to \(i\).  With \(e\) unused,
agent~\(1\) covers \(T+e\) on deletion, so \(\tau_i(T+e)>u\).

We shall show that \(v_i(Q+h)<f_i\).  To see why this comparison
matters, replace \(d\) by \(h\) in \(P_2\).  Agent~\(j\) still
prefers the resulting bundle \(Q+h\) to \(P_1\), and agent~\(1\)
at \(P_1\) still covers it on deletion, since
\begin{equation}\label{s:kadel}
 \tau_1(Q+h)\le\tau_1(P_2)<v_1(P_1)
\end{equation}
by \(v_1(h)<v_1(d)\).  Thus if \(Q+h\) met the floor of \(i\),
the same two endpoints could share it with \(d\) unused.
To study this possibility, give \(d\) to agent~\(1\) and define
\[
 U=Q+h,\qquad q=\tau_i(P_1+d),\qquad
 \ell=\max\{f_i,\tau_i(U)\}=\max\{f_i,v_i(L+h)\}.
\]
For the last equality, \(v_i(Q)<f_i\) and \(e\) is cheapest in \(Q\)
for \(i\).  Agents~\(1\) and \(j\) on \(P_1+d,U\) form a support by
\eqref{s:kadel} and \eqref{s:Qbound}.  The support bound for the
missing agent \(i\) gives
\begin{equation}\label{s:ql}
 \max\{q,\ell\}>v_i(S).
\end{equation}
The two numbers differ by genericity, since their maximum
is positive and the bundles defining them are disjoint.

If \(v_i(U)<f_i\), then \(\ell=f_i\) and \eqref{s:ql} forces
\(q>v_i(S)\). Thus ruling out a second shared bundle will give
\(i\) a deletion of \(P_1+d\) that she prefers to \(S\).
We first study the case \(q>\ell\). We then show that if
\(i\) and \(j\) could share \(U\), we would have \(q<\ell\),
and derive a contradiction in that case.

\subsubsection{Consequences of a large deletion in \texorpdfstring{\(P_1+d\)}{P1+d}}\label{s:kbounds}

When \(q>\ell\), agent~\(i\) can take her preferred deletion
of \(P_1+d\) against \(U\). Since \(v_i(P_1)<f_i\), this
deletion must retain \(d\). Let \(t\) be cheapest in \(P_1\)
for \(i\), and put
\[
 P_{1,0}=P_1-t,\qquad I=P_{1,0}+d .
\]

\begin{lemma}\label{s:kfirst}
If \(q>\ell\), then
\begin{equation}\label{s:kb}
 \begin{gathered}
 q=v_i(I)>v_i(S),\qquad v_i(d)>v_i(t+h),\qquad \tau_i(I)<f_i,\\
 v_j(I)<f_j,\qquad v_1(I),v_1(Q+h)<f_1,\qquad v_1(t)>v_1(d)+v_1(P_1)-f_1,\\
 \tau_1(I+h)<v_1(T).
 \end{gathered}
\end{equation}
\end{lemma}

\begin{proof}
By \eqref{s:ql}, \(q>v_i(S)\).  Since \(v_i(P_1)<f_i\), the deletion
of \(P_1+d\) giving \(q\) is \(I\), so \(v_i(d)>v_i(t+h)\)
by \(v_i(F)<f_i\).
Agents~\(i\) and \(j\) on \(I,Q\) each prefer their own bundle to
the other bundle and to \(T\), by
\(v_i(Q)<f_i\) and \(v_j(I)\le\tau_j(P_1+d)<v\).
With \(t,h\) unused, Lemma~\ref{core:unused}(ii) gives \(v_1(I),v_1(Q)<f_1\).
We can therefore give \(T\) to agent~\(1\).  Agent~\(j\) envies
nobody, so \(v_j(I)<f_j\) by Observation~\ref{c:noenvy}.
If agent~\(i\) valued some deletion of \(I\) above \(f_i\), it would
give an envy-free pair with \(Q\), leaving three unused goods
and violating Lemma~\ref{core:unused}(iii)(a).

If \(v_1(U)>f_1\), then \(U\) is shared by agents~\(1\) and \(j\) opposite \(i\)
at \(I\), leaving \(t\) unused, since \(v_i(I)=q>\ell\).
The complementary bound from Lemma~\ref{c:sharedtotals} would imply
\[
 v_1(P_1+d+T)<2\max\{f_1,\tau_1(U)\}<2v_1(P_1)
\]
by \eqref{s:kadel}. But \(v_1(d)>v_1(h)>v_1(P_1)-v_1(T)\), impossible.
Thus \(v_1(U)<f_1\).  The bound on \(v_1(t)\) follows from \(v_1(I)<f_1\).
Finally \(v_1(I+h)<f_1+v_1(h)<v_1(P_1)\), while each good of \(I+h\)
is worth more to agent~\(1\) than \(v_1(P_1)-v_1(T)\), by \eqref{s:r} and
\(v_1(d)>v_1(h)\). This proves the last bound.
\end{proof}

\begin{lemma}\label{s:kadded}
Suppose \(q>\ell,\ \tau_i(Q+t)<q\) and
\(v_j(t)>\min\{v_j(d),v_j(h)\}\).  Then
\begin{equation}\label{s:kadd}
 \begin{gathered}
 \tau_1(Q+t)>v_1(T),\qquad \tau_i(T+h)>q,\\
 v_1(I+h)<f_1,\qquad v_j(I+h)<f_j,\qquad v_1(t)>v_1(d)+2v_1(h).
 \end{gathered}
\end{equation}
\end{lemma}

\begin{proof}
We move \(t\) from \(P_1+d\) to \(Q\), giving \(I+h\) to \(i\)
and \(Q+t\) to \(j\).  To see that \(\tau_j(I+h)<v\), suppose
first that \(v_j(t)>v_j(d)\).  Replacing \(t\) by \(d\) in \(F\)
gives \(v_j(I+h)<v_j(F)<f_j\).
If \(v_j(t)>v_j(h)\), replace \(t\) by \(h\) in \(P_1+d\), using
\eqref{s:Qbound}.  Since \(\tau_i(Q+t)<q\), the two agents form
a support.  By \eqref{s:kb} only a deletion of \(Q+t\) can exceed
\(v_1(T)\) as required by the support bound.
If \(i\) at \(I\) covered \(T+h\) on deletion, we could apply
Lemma~\ref{core:cut} with \(i\) there and alternatives \(Q+t,T+h\).
Both agents~\(1\) and \(j\) could take either, since each values
\(I\) below her floor, \(v_1(Q+t)>v_1(T)\), and \(v_j(T+h)>v\)
by \eqref{s:krej}. Thus
\(\tau_i(T+h)>q\).

Now give \(T,I+h,Q\) to agents~\(1,i,j\), respectively, leaving
\(t\) unused.  This allocation is feasible by \eqref{s:kb} and
\(\tau_j(I+h)<v\).  If agent~\(1\) envied \(I+h\), then
Lemma~\ref{c:envy} would require
\[
 v_1((M-S)-(I+h))<2\max\{f_1,\tau_1(I+h)\}<2v_1(T),
\]
contrary to \(v_1(Q+t)>v_1(T)\).  Agent~\(j\) cannot envy \(I+h\)
either.  If \(v_j(t)>v_j(h)\)
then \(v_j((M-S)-(I+h))=v+v_j(T+t)>2v\) by \eqref{s:krej},
contrary to Lemma~\ref{c:envy} if she envied \(I+h\).
If \(v_j(t)>v_j(d)\), we have
\(v_j(I+h)<v_j(F)<f_j\) directly.
Neither agent envies anyone, so both value \(I+h\) below their
respective floors by Observation~\ref{c:noenvy}.  The bound on \(v_1(t)\) follows from
\(v_1(I+h)<f_1\) and \(v_1(P_1)>f_1+v_1(h)\).
\end{proof}

\begin{lemma}\label{s:kupper}
If \(q>\ell\) and \(v_i(L+t)<f_i\), then \(v_j(t)<v_j(e+h)\).
\end{lemma}

\begin{proof}
Suppose \(v_j(t)>v_j(e+h)\). Since
\(\tau_i(Q+t)=\max\{v_i(Q),v_i(L+t)\}<f_i\), we have
\eqref{s:kadd} by Lemma~\ref{s:kadded}.
Replacing \(e\) by \(t\) in \(Q\) now gives \(j\) a gain of more
than \(v_j(h)\).  Put \(D_0=L+t,\ G=I+e\).  Then
\[
 v_j(D_0)>v+v_j(h),\qquad \tau_j(G)\le\tau_j(P_1+d)<v,
\]
where the second bound follows by replacing \(t\) with \(e\) in
\(P_1+d\).  Agents~\(i\) and \(j\) on \(I,D_0\) each prefer
their own bundle to the other bundle and to \(T\)
since \(v_i(D_0)<f_i,\ v_j(I)<f_j\). With \(e,h\) unused,
Lemma~\ref{core:unused}(ii) gives \(v_1(D_0)<f_1\).
If \(v_1(G)>f_1\), keep \(j\) on \(D_0\) with alternatives \(G,T+h\).
She covers both on deletion since \(v_j(T+h)<v+v_j(h)\), and
both agents~\(1\) and \(i\) can take either alternative since \(v_i(T+h)>q\).
Thus Lemma~\ref{core:cut} gives \(v_1(G)<f_1\).

It follows that \(T,G,D_0\) form a feasible allocation for agents~\(1,i,j\),
respectively, with only \(h\) unused.  Agent~\(j\)
cannot envy \(G\), since \(v_j((M-S)-G)=v_j(D_0+T+h)>2v\)
and \(\tau_j(G)<v\), contradicting Lemma~\ref{c:envy} if she did.
Thus \(v_j(G)<f_j\).  Add \(h\) to \(G\).  Agent~\(j\) covers \(G+h\)
in full since \(v_j(D_0)>v+v_j(h)\).  For agent~\(1\), deleting \(e\)
leaves \(I+h\), valued below \(f_1\) by \eqref{s:kadd}.  Any
other deletion removes a good worth more to her than
\(v_1(P_1)-v_1(T)\) from a bundle worth less than
\(f_1+v_1(h)<v_1(P_1)\).  Thus she covers \(G+h\) on deletion.
This gives a complete feasible allocation, a contradiction.
\end{proof}

\subsubsection{If the second bundle is shared}\label{s:ksharesec}

\begin{lemma}\label{s:kshare}
If \(v_i(U)>f_i\), then \(q<\ell=v_i(L+h)\) and \(\ell>v_i(S)\).
\end{lemma}

\begin{proof}
Suppose \(v_i(U)>f_i\).  Then \(i\) and \(j\) can both take \(U\)
against agent~\(1\) on \(P_1\) with \(d\) unused, by \eqref{s:kadel}
and \(v_i(P_1)<f_i,\ v_j(P_1)<f_j\). Thus
\begin{equation}\label{s:kutot}
 v_i(P_1+d+T)<2\ell,\qquad v_i(U)>q,
\end{equation}
by Lemma~\ref{c:sharedtotals} and the first bound of \eqref{s:capbounds}
applied locally with \(U\) replacing \(P_2\) and \(d\) replacing
\(h\).  No additional margin for agent~\(1\) on \(d\) is needed there.

Suppose \(q>\ell\).  Then \eqref{s:kb} holds, and subtracting
\(v_i(I)=q\) from the first bound in \eqref{s:kutot} gives
\(v_i(T+t)<\ell\).  Give \(T+t,I,U\) to agents~\(1,i,j\),
respectively.  Agent~\(1\) covers both other bundles in full,
\(i\) covers \(T+t\) in full and \(U\) on deletion, and \(j\)
covers \(I\) in full.  Since the allocation is complete,
agent~\(j\) must strongly envy \(T+t\).  As \(v_j(T)<v\), we get
\begin{equation}\label{s:kury}
 \tau_j(T+t)>v+v_j(h),\qquad v_j(t)>v_j(h).
\end{equation}

We claim \(v_i(L+t)<f_i\). By \eqref{s:kb}, \(v_i(L+t)<u-v_i(h)\).
If \(v_i(L+t)\ge f_i\), then \(v_i(t)>v_i(e)\) since \(v_i(Q)<f_i\),
and \(v_i(T+h)<u\) since \(v_i(T)<f_i\).
Thus \eqref{s:krej} forces \(\tau_i(T+e)>u\), giving
\[
 q>\ell>v_i(T+t)>v_i(T+e)>u.
\]
But \(\tau_i(Q+t)=\max\{v_i(Q),v_i(L+t)\}<u<q\).
Together with \eqref{s:kury}, Lemma~\ref{s:kadded} then gives
\(\tau_i(T+h)>q>u\), a contradiction.

We now have \(\tau_i(Q+t)<f_i<q\). By \eqref{s:kury} and
Lemmas~\ref{s:kadded} and~\ref{s:kupper}, we obtain
\(v_1(t)>v_1(d)+2v_1(h)\) and \(v_j(t)<v_j(e+h)\).

Choose a subset \(\widehat{S}\subsetneq T+t\) minimal with
\(v_j(\widehat{S})>v+v_j(h)\), possible by \eqref{s:kury}.  Write
\(\widehat{S}=T-Z+t\), since \(v_j(T)<v\).  Minimality ensures
that \(j\) at \(U\) covers \(\widehat{S}\) on deletion.
If \(v_1(\widehat{S})>f_1\), the allocation
\(\widehat{S},I,U\) to \(1,i,j\), respectively, is feasible since
\(v_i(\widehat{S})<\ell<q\),
\(v_1(I),v_1(U)<f_1\), and \(v_j(I)<f_j\).  But \(i\) envies \(U\)
by \eqref{s:kutot} and \(j\) envies \(\widehat{S}\), contrary to
Lemma~\ref{c:oneedge}.  Thus \(v_1(\widehat{S})<f_1\).

The exchange of \(t\) for \(Z\) therefore benefits agent~\(1\)
at \(P_1\).  Put \(\widehat{T}=P_1-t+Z\). We have
\[
 v_1(\widehat{T})>v_1(P_1),\qquad v_1(\widehat{S}+h)<v_1(P_1),\qquad v_j(\widehat{T})<f_j
\]
since \(v_1(\widehat{S})<f_1<v_1(T)\), \(v_1(P_1)>f_1+v_1(h)\) and \(v_j(Z)<v_j(t)\).
Give \(\widehat{T},P_2,\widehat{S}+h\) to agents~\(1,i,j\),
respectively.  Agents~\(1\) and \(j\) meet their floors and satisfy
EFX by these bounds and \(v_j(\widehat{S}+h)>v\).  If \(i\) strongly envies \(\widehat{S}+h\),
then \(v_i(\widehat{S}+h)>s_i\) and
\(v_i(\widehat{T})+v_i(\widehat{S}+h)=v_i(F+T)<2u\) by \eqref{s:basic}.
Therefore \(v_i(\widehat{T})<u\) and \(i,j\) could both take either
\(P_2\) or \(\widehat{S}+h\) against agent~\(1\) on \(\widehat{T}\),
contrary to Lemma~\ref{core:cut}.  Thus \(i\) must strongly envy
\(\widehat{T}\), and
\[
 v_i(\widehat{T})>s_i,\qquad v_i(Z)>v_i(e+h+t),
\]
using \(v_i(F)<f_i<u\).

Finally replace \(t\) in \(\widehat{S}\) by \(e+h\), putting
\(V=T-Z+e+h\).
Then \(v_j(V)>v_j(\widehat{S})>v+v_j(h)\) since \(v_j(t)<v_j(e+h)\), whereas
\(v_1(V)<v_1(\widehat{S})<f_1\) and \(v_i(V)<f_i\) by the bounds on \(v_1(t)\)
and \(v_i(Z)\).  Agent \(j\) at \(V\) covers \(\widehat{T}\) in full and
\(H+t\) on deletion since
\[
 \tau_j(H+t)=\max\{v_j(H),v_j(L+t)\}<v+v_j(h).
\]
Here \(v_j(L+t)<v+v_j(h)\) follows again from \(v_j(t)<v_j(e+h)\).
But agents~\(1\) and \(i\) can take either \(\widehat{T}\) or \(H+t\) against \(V\),
since \(v_1(H+t)>v_1(Q+t)>v_1(T)\) by \eqref{s:kadd} and
\(v_1(d)>v_1(e)\).  This violates Lemma~\ref{core:cut} and proves
\(q<\ell\).  By \eqref{s:ql}, \(\ell>v_i(S)>f_i\), so
\(\ell=v_i(L+h)\).
\end{proof}

\subsubsection{A good of \(T\) changing the comparison with \texorpdfstring{\(P_1\)}{P1}}\label{s:ksingle}

To exchange a single good of \(T\) for \(h\), we first allow
ourselves to remove a whole set \(Z\) from \(T+h\).  If the
resulting bundle is still worth more than \(Q\) to \(j\) but
less than \(P_1\) to agent~\(1\), one good of \(Z\) suffices.
The argument uses \eqref{s:base}, \eqref{s:del} and the local
hypotheses, so it will apply again when \(v_i(U)<f_i\).

\begin{lemma}\label{s:single}
Suppose \(Z\subseteq T\) satisfies
\[
 v_j(T-Z+h)>v,\qquad v_1(T-Z+h)<v_1(P_1).
\]
Then there exists \(y\in Z\) such that, with
\(\widehat{T}=T-y+h,\ W=P_{1,0}+y\),
\begin{equation}\label{s:y}
 \begin{gathered}
 v_j(\widehat{T})>v,\qquad v_j(y)<v_j(h),\qquad v_1(\widehat{T})<f_1,\qquad v_i(\widehat{T})<f_i,\\
 v_i(W)>s_i,\qquad v_i(y)>v_i(e+h+t),\qquad v_i(\widehat{T}+e)<f_i .
 \end{gathered}
\end{equation}
\end{lemma}

\begin{proof}
For any such \(Z\), put \(\widehat{T}'=T-Z+h\).
If \(v_i(\widehat{T}')>f_i\), Lemma~\ref{core:cut} applies with agent~\(1\) on \(P_1\)
and alternatives \(\widehat{T}',P_2\).  Thus \(v_i(\widehat{T}')<f_i\).
Now \(P_1,H,\widehat{T}'\) form a feasible allocation for agents
\(1,i,j\), respectively.  Agent~\(1\) envies nobody since
\(v_1(H),v_1(\widehat{T}')<v_1(P_1)\).  Thus
\(v_1(\widehat{T}')<f_1\) by Observation~\ref{c:noenvy}.
It follows that every subset \(Z'\subseteq Z\) satisfies
\[
 v_1(Z')<r\qquad\text{or}\qquad v_1(Z')>v_1(T+h)-f_1>2r ,
\]
Indeed \(v_j(T-Z'+h)>v\), so the preceding argument applies
whenever \(v_1(T-Z'+h)<v_1(P_1)\). The bound
\(v_1(T+h)-f_1>2r\) follows from \eqref{s:del}, since both
\(v_1(T)-f_1\) and \(v_1(h)\) exceed \(r\).
Choose a minimal subset of \(Z\) in the second range, which is
possible since \(Z\) itself lies there.  If it contained two or
more goods, we could partition it into two nonempty proper subsets,
each worth less than \(r\) to agent~\(1\), a contradiction.
It is therefore a singleton \(\{y\}\).  This gives the
first line of \eqref{s:y}, with \(v_j(y)<v_j(h)\) by \(v_j(T)<v\).

Return \(y\) to the allocation by giving \(P_1+y,P_2,\widehat{T}\)
to agents~\(1,i,j\), respectively.  Agent~\(1\) covers \(P_2\)
on deletion and \(\widehat{T}\) in full.  Agent~\(j\) covers
\(P_1+y\) in full since \(v_j(P_1+y)<v_j(F)<f_j\), and \(P_2\)
on deletion since \(v_j(\widehat{T})>v\).  As \(v_i(\widehat{T})<f_i\),
agent~\(i\) must strongly envy \(P_1+y\).  A deletion worth more
than \(P_2\) to \(i\) must retain \(y\), since \(v_i(P_1)<f_i\).
As \(t\) is cheapest in \(P_1\) for \(i\),
we get \(v_i(W)>s_i\).  The rest follows from
\(v_i(P_{1,0})=v_i(F)-v_i(t+h)<f_i-v_i(t+h)\) and \(v_i(T)<f_i\).
\end{proof}

\begin{lemma}\label{s:kget}
If \(v_i(U)>f_i\), write \(B_0=P_1+d,\ D_0=L+h\).
Then
\begin{equation}\label{s:kg}
 v_i(B_0)<f_i,\quad v_j(B_0),v_j(D_0)<f_j,\quad
 v_i(h)>v_i(e),\qquad v_j(h)<v_j(e).
\end{equation}
Moreover \eqref{s:y} holds for some \(y\in T\).
\end{lemma}

\begin{proof}
By Lemma~\ref{s:kshare}, \(\ell=v_i(D_0)>v_i(S)\), \(q<\ell\).
As \(v_i(Q)<f_i\), we get \(v_i(h)>v_i(e)\).
Also \(v_1(D_0)<v_1(H)<v_1(P_1)\) since \(v_1(h)<v_1(d)\).
Give \(P_1,D_0\) to agents~\(1\) and \(i\), leaving \(d,e\)
unused.  Each prefers her own bundle to the other bundle and to \(T\).
Thus \(v_j(D_0)<f_j\) by Lemma~\ref{core:unused}(ii), so \(v_j(h)<v_j(e)\).

At \(B_0,D_0\) agents~\(1\) and \(i\) cover each other on deletion,
and agent~\(1\) covers \(T+e\) in full since \(v_1(d)>v_1(e)\).
Thus \(\tau_i(T+e)>\ell\) by the omission property at \(e\).
If \(v_j(B_0)>f_j\), then \(B_0\) is shared by agents~\(1\) and \(j\) against
\(i\) at \(D_0\), with \(e\) unused.  By Lemma~\ref{c:sharedtotals},
\[
 v_j(Q+h+T)<2\max\{f_j,\tau_j(B_0)\}<2v
\]
using \eqref{s:Qbound}, contrary to \(v_j(T+h)>v\).
If \(v_i(B_0)>f_i\), then \(B_0\) is shared by agents~\(1\) and \(i\) against
\(j\) at \(Q\), with \(h\) unused.  Lemma~\ref{c:sharedtotals} requires
\(v_i(Q+h+T)<2\max\{f_i,q\}<2\ell\), whereas
\(Q+h=D_0+e\) and \(v_i(T+e)>\ell\).  This proves \eqref{s:kg}.

To apply Lemma~\ref{s:single}, choose \(\widehat{T}'=T-Z+h\)
minimal with \(v_j(\widehat{T}')>v\), so \(Z\ne\varnothing\)
by \eqref{s:krej}.  We first claim \(v_i(\widehat{T}')<f_i\).
Suppose instead that \(v_i(\widehat{T}')>f_i\). Give
\(B_0,\widehat{T}',Q\) to agents \(1,i,j\), respectively.
Agent~\(1\) prefers \(B_0\) to both other bundles since
\(v_1(B_0)>v_1(T+h)\) and \(v_1(Q)<v_1(P_1)\).
Agent~\(i\) values both other bundles below her floor, and \(j\)
covers \(\widehat{T}'\) on deletion by minimality and \(B_0\)
in full by \eqref{s:kg}. Hence the allocation is feasible.
As agent~\(1\) envies nobody, Observation~\ref{c:noenvy} gives
\(v_1(\widehat{T}')<f_1\). But then with agent~\(1\) at \(P_1\),
both \(i\) and \(j\) can take either \(\widehat T'\) or \(P_2\),
contrary to Lemma~\ref{core:cut}.

If \(v_1(\widehat{T}')>v_1(P_1)\), then \(v_1(T-Z)>f_1\) since \(v_1(P_1)>f_1+v_1(h)\).
Take \(V'=T-Z+e\). By \eqref{s:kg},
\[
 v_i(V')<v_i(\widehat{T}')<f_i,\qquad v_j(V')>v_j(\widehat{T}')>v,\qquad f_1<v_1(V')<v_1(B_0),
\]
the last comparison using \(v_1(e)<v_1(d)\).
Thus \(B_0,D_0,V'\) form a feasible allocation for \(1,i,j\),
respectively, by \eqref{s:kg}. Agent~\(1\) again envies nobody,
yet \(v_1(V')>f_1\), contrary to Observation~\ref{c:noenvy}.
Hence \(v_1(\widehat T')<v_1(P_1)\), and Lemma~\ref{s:single}
supplies \(y\).
\end{proof}

\subsubsection{Excluding the second shared bundle}\label{s:kend}

\begin{proposition}\label{s:kfinish}
We have \(v_i(Q+h)<f_i\).
\end{proposition}

\begin{proof}
Suppose \(v_i(U)>f_i\), and take \(B_0,D_0,y,\widehat{T},W\) from
Lemma~\ref{s:kget} and \eqref{s:y}.  Write \(V=T-y+e\).  We have
\(v_j(P_1+y)<f_j,\ v_j(L+y)<f_j\), since \(v_j(y)<v_j(h)\).
Give \(B_0,D_0,V\) to agents~\(1,i,j\), respectively, leaving
\(y\) unused.  This partial allocation is envy-free.  Indeed \(v_i(V)<f_i\), \(v_j(V)>v_j(\widehat{T})>v\),
\(v_1(V)<v_1(B_0)\), and the other comparisons follow from
\eqref{s:kg}.  In particular \(v_1(V)<f_1\).

Note that
\[
 \tau_j(H+h)=\max\{v_j(H),v_j(L+h)\}<f_j ,
\]
since \(d\) is cheapest in \(H\) for \(j\).
Agent \(j\) at \(V\) thus covers \(H+h\) on deletion and \(P_1+y\)
in full.  If \(v_1(H+h)>f_1\), Lemma~\ref{core:cut} applies there,
since both alternatives are above floor for \(i\) by \eqref{s:y}.
Therefore \(v_1(H+h)<f_1\).
We now put \(y\) back in two different ways.  First give
\(P_1+y,H+h,V\) to agents~\(1,i,j\), respectively.
Agent~\(1\) covers both other bundles in full, and \(i\) covers
\(V\) in full.  By the comparisons for \(j\) above, \(i\) must
strongly envy \(P_1+y\).

Next give \(B_0,L+y,V+h\) to the same agents in that order.
Here \(v_i(L+y)>\ell\) by \(v_i(y)>v_i(h)\) and \(v_i(V+h)<f_i\)
by \eqref{s:y}.  Agents~\(i\) and \(j\) each cover both other
bundles in full by \eqref{s:kg}, and
\(v_1(V+h)<f_1+v_1(h)<v_1(P_1)\).  Thus agent~\(1\) must
strongly envy \(L+y\).
We have proved
\begin{equation}\label{s:kbig}
 v_i(P_1+y)>u+v_i(h),\qquad v_1(L+y)>v_1(P_1+d).
\end{equation}

To obtain a good of \(P_1\) that we can exchange for \(y\),
give \(P_1+e\) to agent~\(1\) and \(H+h\) to \(i\).
This is an envy-free support since
\(v_1(H+h)<f_1\) and \(v_i(P_1+e)<v_i(B_0)<f_i\).
The support bound for \(j\) forces \(\tau_j(P_1+e)>v_j(S)\)
as \(\tau_j(H+h)<f_j\).  For \(z\) cheapest in \(P_1\) for
\(j\), put \(J=P_1-z+e\).  We have
\begin{equation}\label{s:kz}
 v_j(J)>v_j(S),\qquad v_j(e)>v_j(z+h),\qquad v_j(L+z)<f_j,\qquad v_1(J)<f_1.
\end{equation}
Indeed \(v_j(P_1)<v_j(F)<f_j\) gives the first two bounds.
Thus \(v_j(L+z)<v-v_j(h)<v_j(T)<f_j\) by \eqref{s:krej}.
Agents~\(i\) and \(j\) on \(H,J\) cover each other in full by
\(v_i(J)<v_i(B_0)<f_i,\ v_j(H)<f_j\).
With \(z,h\) unused, Lemma~\ref{core:unused}(ii) gives \(v_1(J)<f_1\).

We claim \(v_1(L+z)<v_1(P_1+d)\).
Otherwise give agent~\(1\) the bundle \(L+z\).  Of \(d,h\), add
the one that \(j\) values more to her bundle \(J\), and denote the
unused good by \(g\).  Agent~\(j\) covers both \(L+z\) and \(T+g\)
in full by \eqref{s:kz} and \(v_j(J)>v_j(T)\).  Agent~\(1\)
covers both the enlarged \(J\) and \(T+g\) in full since
\(v_1(J)<f_1<v_1(T)<v_1(P_1)\) and \(v_1(h)<v_1(d)\).
This contradicts the omission property at \(g\).  In particular
\(v_1(y)>v_1(z)\) by \eqref{s:kbig}, so \(v_1(P_1-z+y)>v_1(P_1)\).

We next prove \(v_1(H+z)<f_1\).
Suppose otherwise.  Agent \(j\) at \(V\) covers \(H+z\) on deletion
by \(\max\{v_j(H),v_j(L+z)\}<f_j\) and \(P_1-z+y\) even in full.
If \(v_i(P_1-z+y)>f_i\), Lemma~\ref{core:cut} applies with
agents~\(1\) and \(i\) choosing between these two alternatives.  Thus
\(v_i(P_1-z+y)<f_i\) and \(v_i(z)>v_i(h)\) by \eqref{s:kbig}.
Now \(v_i(L+z)>\ell\), and \(i,j\) on \(L+z,J\) give an
envy-free pair with \(d,h\) unused by \eqref{s:kz}.
Thus \(v_1(L+z)<f_1\) by Lemma~\ref{core:unused}(ii).  Consequently
\[
 v_1(P_1-z+y)=v_1(P_1)+v_1(L+y)-v_1(L+z)>v_1(P_1+d)>v_1(H+z)
\]
by \eqref{s:kbig}.  Now \(P_1-z+y,H+z,V+h\) give a complete
feasible allocation to agents~\(1,i,j\), respectively, since
\(v_1(V+h)<v_1(P_1)\), \(v_i(V+h)<f_i\), and \(j\) covers
\(H+z\) on deletion.  Hence \(v_1(H+z)<f_1\) as claimed.

Give \(P_1,H+h\) to agents~\(1,i\), respectively, leaving \(e\)
unused.  They cover each other in full, and \(v_i(H+h)>v_i(T+e)\)
since \(v_i(h)>v_i(e)\).  By the omission property, agent~\(1\)
must strongly envy \(T+e\), so \(v_1(e)>v_1(P_1)-v_1(T)\).
Together with \eqref{s:r} this implies that every good of \(J+h\)
is worth more to agent~\(1\) than \(v_1(P_1)-v_1(T)\).  As \(v_1(J+h)<f_1+v_1(h)<v_1(P_1)\),
it follows that \(\tau_1(J+h)<v_1(T)\).

Consider \(i,j\) on \(H+z,J+h\).  Agent \(j\) covers \(H+z\)
on deletion as in the previous comparisons.
Since \(v_1(H+z)<f_1\) and \(\tau_1(J+h)<v_1(T)\), the pair
cannot form a support.  Thus \(i\) must strongly envy \(J+h\).  Hence
\[
 v_i(z)<v_i(h),\qquad v_i(J+h)>f_i ,
\]
using \(v_i(J)<f_i\) and \(v_i(H+z)=u+v_i(z)\).
Now give \(H+h,J\) to agents~\(i,j\), respectively, leaving
\(z\) unused.  Since \(v_i(H+h)>v_i(T+z)\) and \(\tau_j(H+h)<f_j\),
the omission property forces \(j\) to strongly envy \(T+z\),
giving \(v_j(T+z)>v_j(J)>f_j\).

Finally give the same agents \(H+h,J\) and agent~\(1\) the
bundle \(T\).  This partial allocation is feasible.
Agent \(j\) cannot envy \(H+h\), since
\(v_j((M-S)-(H+h))=v_j(J+T+z)>2f_j\) and \(\tau_j(H+h)<f_j\),
by Lemma~\ref{c:envy}.  Thus \(v_j(H+h)<f_j\), giving
\(v_j(d+h)<v_j(e)\) since \(v_j(Q)>f_j\).  Therefore
\[
 v_j(F+d)<f_j+v_j(d)<v+v_j(e)-v_j(h)<v_j(V),\qquad
 v_i(F+d)>v_i(J+h)>f_i .
\]
Agent~\(j\) at \(V\) covers both \(F+d,L+y\) in full.
Agents~\(1\) and \(i\) can each take either alternative against
\(V\) by \eqref{s:kbig}, \(v_i(L+y)>\ell,\ v_1(V)<f_1,\ v_i(V)<f_i\).
This violates Lemma~\ref{core:cut}.
\end{proof}

\begin{corollary}\label{s:rest}
With the ordering \(v_1(d)>v_1(e)\), we have
\[
 q=v_i(I)>v_i(S),\qquad v_i(d)>\max\{v_i(t+h),v_i(e+h)\},
 \qquad v_i(Q+h)<f_i,
\]
and all conclusions of Lemma~\ref{s:kfirst}.  Also
\begin{equation}\label{s:itotal}
 v_i(Q+T+h)<2q .
\end{equation}
\end{corollary}

\begin{proof}
Now \(\ell=f_i\), so \eqref{s:ql} gives \(q>\ell\).
Since \(v_i(Q+h)<f_i<v_i(H)\), cancelling \(v_i(L)\) gives
\(v_i(d)>v_i(e+h)\).
Finally \(P_1+d\) is shared by agents~\(1\) and \(i\) opposite \(j\) at \(Q\)
with \(h\) unused, by \eqref{s:Qbound}, \(v_1(Q)<f_1\) and
\(v_i(Q)<f_i\).  Here \(\max\{f_i,\tau_i(P_1+d)\}=q\), so
Lemma~\ref{c:sharedtotals} gives \eqref{s:itotal}.
\end{proof}

\subsubsection{Minimal subsets of \(T+h\)}\label{s:yminal}

By Corollary~\ref{s:rest}, \(q>\ell\), so \(i\) can hold \(I\)
while \(j\) holds \(Q\). Since \(j\) at \(Q\) strongly envies
\(T+h\), we can choose a proper subset of \(T+h\) that she
prefers to \(Q\) but covers on deletion. We next show that
when \(i\) at \(I\) covers \(Q+t\) on deletion, a minimal such
subset satisfies the hypotheses of Lemma~\ref{s:single}.

\begin{lemma}\label{s:mj}
Suppose \(\tau_i(Q+t)<q\).  Let \(\widehat{T}'=T-Z+h\) be any minimal
subset of \(T+h\) with \(v_j(\widehat{T}')>v\).
Such a subset exists, and \(Z\ne\varnothing\).  Then
\begin{equation}\label{s:mjbound}
 v_1(\widehat{T}')<f_1,\qquad v_i(\widehat{T}')<f_i,\qquad
 v_i(P_1+Z)>s_i,\qquad v_i(Z)>v_i(e+h).
\end{equation}
\end{lemma}

\begin{proof}
Since \(\tau_j(T+h)>v>v_j(T)\) by \eqref{s:krej}, a minimal
subset exists, contains \(h\), and omits at least one good of \(T\).
Suppose \(v_1(\widehat{T}')>f_1\).  If \(v_i(\widehat{T}')>f_i\),
apply Lemma~\ref{core:cut} with \(j\) on \(Q\) and alternatives
\(P_1+d,\widehat{T}'\).  Agents~\(1\) and \(i\) could take either
since \(v_1(Q)<f_1,\ v_i(Q)<f_i\) and
\(v_i(P_1+d)>q\).  Agent \(j\) covers both on deletion by
\eqref{s:Qbound} and minimality.  Thus \(v_i(\widehat{T}')<f_i\).

Now \(\widehat{T}',I,Q\) form a feasible partial allocation for
agents~\(1,i,j\), respectively, by \eqref{s:kb} and minimality,
with \(j\) envying \(\widehat{T}'\).
By minimality, \(\tau_j(\widehat T')\le v\). Lemma~\ref{c:envy}
therefore gives \(v_j((M-S)-\widehat T')<2v\). Subtracting
\(v_j(Q)=v\) yields \(v_j(I+t+Z)<v\).

We must have \(v_1(\widehat T')>v_1(P_1)\). Otherwise
\(P_1,H,\widehat T'\) would be feasible for \(1,i,j\), respectively,
since \(v_i(\widehat T')<f_i\), \(v_j(H)<f_j\) and
\(v_1(H)<v_1(P_1)\). Agent~\(1\) would envy nobody despite
\(v_1(\widehat T')>f_1\), contrary to Observation~\ref{c:noenvy}.
It follows that \(v_1(Z)<r<v_1(h)\), so
\(v_1(I+Z)<f_1+v_1(h)<v_1(P_1)<v_1(\widehat T')\).

If \(v_1(Q+t)>f_1\), apply Lemma~\ref{core:cut} with \(i\) at \(I\)
and alternatives \(\widehat{T}',Q+t\).  Agent~\(i\) covers both
on deletion by \(v_i(\widehat{T}')<f_i\) and the hypothesis,
and agents~\(1\) and \(j\) each value \(I\) below their floors.
Hence \(v_1(Q+t)<f_1\).

Give the remaining goods \(Z\) to \(i\) and \(t\) to \(j\).
In the complete allocation \(\widehat T',I+Z,Q+t\), agent~\(1\)
prefers her bundle to both others. Agent~\(i\) covers \(\widehat T'\)
in full and \(Q+t\) on deletion since
\(\tau_i(Q+t)<q=v_i(I)\le v_i(I+Z)\).
Agent~\(j\) covers \(\widehat T'\) on deletion by minimality and
\(I+Z\) in full since \(v_j(I+Z)<v\).
This complete feasible allocation is impossible, proving
\(v_1(\widehat T')<f_1\).

Now \(v_i(\widehat{T}')<f_i\) by Lemma~\ref{core:cut} with agent~\(1\) at \(P_1\)
and alternatives \(P_2,\widehat{T}'\).  Since \(v_j(Z)<v_j(h)\) by
\(v_j(\widehat{T}')>v>v_j(T)\), we have \(v_j(P_1+Z)<v_j(F)<f_j\).
Now give \(P_1+Z,P_2,\widehat{T}'\) to agents~\(1,i,j\),
respectively.  This allocation is complete, and the only possible
violation of EFX is that \(i\) strongly envies \(P_1+Z\). Thus
\(v_i(P_1+Z)>s_i=u+v_i(e)\), giving \(v_i(Z)>v_i(e+h)\)
by \(v_i(P_1+h)<f_i<u\).
\end{proof}

\subsubsection{Exchanging a good of \(T\) for \(h\)}\label{s:esec}

It remains to show that agent~\(1\) at \(F\) covers \(T+e\)
on deletion.  Suppose instead that
\begin{equation}\label{s:eassume}
 \tau_1(T+e)>v_1(F).
\end{equation}
Thus \(v_1(d)>v_1(e)>\Delta>v_1(h)\).  With agents~\(1\) and \(i\) on \(P_1+e,H\)
the omission property at \(h\) forces \(\tau_i(T+h)>u\), using
\(v_1(e)>v_1(h)\) and \eqref{s:Qbound}.  By Corollary~\ref{s:rest},
\[
 v_i(L+t)<u-v_i(h)<v_i(T)<f_i,\qquad
 \tau_i(Q+t)=\max\{v_i(Q),v_i(L+t)\}<f_i .
\]
In particular \(v_j(t)<v_j(e+h)\) by Lemma~\ref{s:kupper}.
By Lemma~\ref{s:mj} followed by Lemma~\ref{s:single}, we have \(y\in T\)
as in \eqref{s:y}.  Write
\[
 \widehat{S}=T-y,\qquad \widehat{T}=\widehat{S}+h,\qquad W=P_{1,0}+y,\qquad R_1=\widehat{S}+t .
\]
Collecting the comparisons,
\begin{equation}\label{s:ey}
 \begin{gathered}
 v_j(\widehat{T})>v,\quad v_1(\widehat{T})<f_1,\quad v_i(\widehat{T})<f_i,\quad v_j(y)<v_j(h),
 \quad v_j(W)<f_j,\\
 v_i(W)>s_i,\quad v_i(y)>v_i(e+h+t),\quad v_i(R_1+h),v_i(\widehat{T}+e)<f_i,\\
 v_1(P_2)<f_1,\qquad v_1(H+h)<f_1 .
 \end{gathered}
\end{equation}
Here \(v_j(W)<v_j(F)<f_j\) and \(v_i(R_1+h)<v_i(T)\).  To see the last
line, suppose \(v_1(P_2)>f_1\).  Both agents~\(1\) and \(i\) could take either \(P_1+y\)
or \(P_2\) against \(j\) on \(\widehat{T}\), since \(v_j(P_1+y)<f_j\)
and \(v_j(\widehat{T})>v=\tau_j(P_2)\).  Hence \(v_1(P_2)<f_1\)
by Lemma~\ref{core:cut},
and \(v_1(H+h)<f_1\) by \(v_1(e)>v_1(h)\).

\begin{lemma}\label{s:esmall}
Under \eqref{s:eassume}, \(v_1(y)>v_1(t)\).
\end{lemma}

\begin{proof}
Suppose \(v_1(y)<v_1(t)\).  Exchanging \(y\) in \(T\) for \(t\)
in \(P_1\) then benefits agent~\(1\) at \(T\) and leaves the
other bundle \(W\) worth more than \(P_2\) to \(i\).
We have \(v_1(R_1)>v_1(T)\) and \(v_1(W)<v_1(P_1)\), with
\(\tau_1(W)<v_1(T)\).  Indeed every
good of \(P_1\) is worth more than \(v_1(P_1)-v_1(T)\) by \eqref{s:r},
and \(v_1(y)>v_1(T+h)-f_1>v_1(h)\) by \(v_1(\widehat{T})<f_1\).

Give \(R_1,W,P_2\) to agents~\(1\), \(i\), and \(j\), respectively.  By \eqref{s:ey},
agent~\(i\) would witness toward \(P_2\) unless \(j\) strongly
envied \(R_1\).  Thus \(\tau_j(R_1)>s_j\).
Replace \(P_2\) by \(Q+h\) in this allocation.  If
\(v_j(R_1)<v_j(Q+h)\), agent~\(j\) would witness toward \(R_1\),
since
\(v_1(Q+h)<f_1,\ v_i(Q+h)<f_i\) and \(v_j(W)<f_j\).
It follows that
\[
 v_j(R_1)>v+v_j(h),\qquad v_j(t)>v_j(h+y).
\]
Thus Lemma~\ref{s:kadded} applies and \(v_j(y)<v_j(e)\), since
\(v_j(t)<v_j(e+h)\).  In particular
\[
 q<v_i(T+h)<u+v_i(h).
\]

We claim \(v_i(W)>v_i(T+h)\).  This is where we need the original
margin \(v_2(P_2)>f_2+v_2(h)\) in \eqref{s:pair}.
If \(i=2\), then \(v_i(W)>s_i>f_i+v_i(h)>v_i(T+h)\).
If \(j=2\), then \(v_j(P_2)>f_j+v_j(h)\) and \(v_j(H)<f_j\)
give \(v_j(h)<v_j(e)\).  Therefore
\(\tau_j(H+h)=\max\{v_j(H),v_j(L+h)\}<v\).
We first show \(v_1(\widehat{S}+e)<v_1(P_1+y)\).
Otherwise \(v_1(y)<v_1(e)\), so
\[
 v_1(W+h)=v_1(I+h)+v_1(y)-v_1(d)<f_1,\qquad
 v_j(W+h)<v_j(F)<f_j
\]
by \eqref{s:kadd} and \(v_j(y)<v_j(t)\).
Keep \(i\) on \(W+h\) with alternatives \(\widehat{S}+d,Q+t\).
She covers \(Q+t\) on deletion and \(\widehat{S}+d\) in full since
\[
 v_i(\widehat{S}+d)=v_i(T)+q-v_i(W)<v_i(W+h)
\]
by \(q<v_i(T+h)\) and \(v_i(W)>u>v_i(T)\).
Both alternatives meet the floor of agent~\(1\) by
\(v_1(\widehat{S}+d)>v_1(\widehat{S}+e)>v_1(P_1+y)\) and \eqref{s:kadd}.
They also meet the floor of \(j\), since
\[
 v_j(\widehat{S}+d)=v_j(\widehat{T})+v_j(d)-v_j(h)>v_j(P_2)-v_j(h)>f_j .
\]
This violates Lemma~\ref{core:cut} and proves \(v_1(\widehat{S}+e)<v_1(P_1+y)\).

Now \(v_j(\widehat{S}+e)>v_j(\widehat{T})>v\), whereas \(v_i(\widehat{S}+e)<v_i(\widehat{T}+e)<f_i\).
Give \(P_1+y,H+h,\widehat{S}+e\) to agents~\(1,i,j\),
respectively.  By \eqref{s:ey}, \(\tau_j(H+h)<v\), and
\(v_j(P_1+y)<f_j\), the only possible violation of EFX is
that \(i\) strongly envies \(P_1+y\).  Thus \(v_i(W)>u+v_i(h)>v_i(T+h)\) since \(t\)
is cheapest in \(P_1\) for \(i\) and \(v_i(P_1)<f_i\).
In either case \(v_i(W)=q+v_i(y)-v_i(d)>q\), so \(v_i(y)>v_i(d)\).

Put \(G=\widehat{T}+d\). Then \(v_i(G)<v_i(T+h)<v_i(W)\) and \(v_j(G)>s_j\).
If \(v_1(G)>v_1(T)\), apply Lemma~\ref{core:cut} with \(i\) at \(W\)
and alternatives \(G,Q+t\), using
\(v_1(Q+t)>v_1(T)>\tau_1(W)\) by \eqref{s:kadd},
\(\tau_i(Q+t)<f_i\), and \(v_j(W)<f_j\).  Thus \(v_1(G)<v_1(T)\).

We next show \(v_i(L+y)>q\).  Otherwise
\(\tau_i(Q+y)=\max\{v_i(Q),v_i(L+y)\}<q\).
If \(v_1(Q+y)>f_1\), take \(i\) on \(I\) with alternatives \(R_1,Q+y\).
Since \(v_i(R_1)<f_i\), \(v_j(R_1)>s_j\) and \(v_1(R_1)>v_1(T)\),
this contradicts Lemma~\ref{core:cut}.  Hence \(v_1(Q+y)<f_1\).
But
\[
 v_i(G)=v_i(T+h)+u-v_i(L+y)>u,\qquad v_i(Q+y)>u
\]
by \(v_i(T+h)>q\) and \(v_i(y)>v_i(d)\). Now \(i,j\) can both
take either \(G\) or \(Q+y\) against agent~\(1\) on \(P_1\), as
\(v_1(G)<v_1(T)<v_1(P_1)\) and both endpoints value \(P_1\)
below their floors.  Lemma~\ref{core:cut} gives the desired contradiction.

Finally \(j\) at \(\widehat{T}\) covers \(P_1+d\) on deletion and \(L+y\)
in full by \(v_j(y)<v_j(e)\).  Both alternatives meet the floor of \(i\),
so Lemma~\ref{core:cut} gives \(v_1(L+y)<f_1\).
Now add \(e\) to \(\widehat{T}\) and give
\(P_1+d,L+y,\widehat{T}+e\) to agents~\(1,i,j\), respectively.
Agent~\(1\) prefers \(P_1+d\) to \(\widehat{T}+e\) by \(v_1(\widehat{T})<f_1<v_1(P_1)\) and \(v_1(e)<v_1(d)\).
Agent \(i\) covers \(P_1+d\) on deletion since \(v_i(L+y)>q\),
and \(\widehat{T}+e\) in full by \eqref{s:ey}.  Agent \(j\) still covers
\(P_1+d\) on deletion and \(L+y\) in full.  This gives a complete
feasible allocation, a contradiction.
\end{proof}

\begin{proposition}\label{s:elarge}
We have \(\tau_1(T+e)<v_1(F)\).
\end{proposition}

\begin{proof}
Continue under \eqref{s:eassume}, so \(v_1(y)>v_1(t)\) by
Lemma~\ref{s:esmall}.  Thus \(v_1(W)>v_1(P_1)\).
Suppose \(v_j(t)<\min\{v_j(d),v_j(h)\}\).
Then \(\tau_j(H+t)=v_j(H)<f_j\), and we can keep \(j\)
on \(\widehat{T}\) with alternatives \(W,H+t\) whenever \(v_1(H+t)>f_1\).
Indeed \(v_i(W)>s_i,\ v_i(H+t)>u\), and agents~\(1\) and \(i\)
each value \(\widehat{T}\) below their floors.  By Lemma~\ref{core:cut} \(v_1(H+t)<f_1\), hence
\(v_1(Q+t)<f_1\) by \(v_1(e)<v_1(d)\).
Give \(I+h,Q+t\) to agents~\(i,j\), respectively.  Since
\(\tau_i(Q+t)<f_i\), \(\tau_1(I+h)<v_1(T)\), and \(v_1(Q+t)<f_1\),
the support bound forces \(j\) to strongly envy \(I+h\).
Exchange \(d\) and \(e\) between the two bundles, interchange
the holders, and put
\(J=P_{1,0}+e+h\).  Then \(v_j(J)>v_j(I+h)>v+v_j(t)\),
and \(\tau_1(J)\le\tau_1(I+h)<v_1(T)\).
But assigning \(H+t,J\) to \(i,j\), respectively, now violates
the same support bound.
Indeed \(j\) covers \(H+t\) on deletion and \(\tau_i(J)<u\).
Deleting \(h\) gives \(P_{1,0}+e\) below \(u\) by \eqref{s:Qbound},
deleting \(e\) gives \(F-t\) below \(f_i\), and deleting
any good of \(P_{1,0}\) leaves a value below \(f_i\) by
\(\tau_i(I)<f_i\) and \(v_i(e+h)<v_i(d)\).

Hence \(v_j(t)>\min\{v_j(d),v_j(h)\}\), and Lemma~\ref{s:kadded} gives
\[
 \tau_1(Q+t)>v_1(T),\qquad v_1(I+h)<f_1,\qquad v_j(I+h)<f_j .
\]
Thus \(v_1(y)>v_1(t)>v_1(P_1+d+h)-f_1\), so \(v_1(\widehat{T}+e)<v_1(\widehat{T}+d)<f_1\).
In fact we have
\begin{equation}\label{s:te}
 2v_j(e)<v_j(t)<v_j(e+h).
\end{equation}
Only the first inequality remains to prove. If \(v_j(t)\le 2v_j(e)\),
keep \(j\) on \(\widehat{T}+e\).  She covers \(W\) in full and
\(H+t\) on deletion since
\[
 \tau_j(H+t)=\max\{v_j(H),v_j(L+t)\}\le v+v_j(e)<v_j(\widehat{T}+e).
\]
Lemma~\ref{core:cut} applies with alternatives \(W,H+t\),
using \(v_1(H+t)>v_1(Q+t)>v_1(T)\) and \(v_i(\widehat{T}+e)<f_i\).
This proves \eqref{s:te}.

In particular \(v_j(h)>v_j(e)\) and \(v_j(L+t)>v+v_j(e)\).
Consider \(i\) on \(I+h\) and \(j\) on \(L+t\), omitting \(e\).
Agent~\(j\) covers \(I+h\) and \(T+e\) in full by \(v_j(I+h)<f_j\)
and \(v_j(T)<v\), while \(v_i(L+t)<f_i\).  The omission property
at \(e\) therefore forces \(i\) to strongly envy \(T+e\), giving
\begin{equation}\label{s:ei}
 v_i(T+e)>q+v_i(h).
\end{equation}
If \(v_j(h)\ge 2v_j(e)\), then \(j\) on \(L+h\) covers
\(T+e\) in full and \(P_1+d\) on deletion since \(v_j(L+h)\ge v+v_j(e)\).
But agents~\(1\) and \(i\) can take either alternative by \eqref{s:ei},
\(v_1(Q+h)<f_1,\ v_i(Q+h)<f_i\) and \(v_i(P_1+d)>q\).
This contradicts Lemma~\ref{core:cut}.  Hence \(v_j(h)<2v_j(e)\).

Since \(v_i(W)=q+v_i(y)-v_i(d)>u+v_i(e)\), \eqref{s:ei} implies
\[
 v_i(y)-v_i(d)>u+v_i(e)-q>u-v_i(T)+v_i(h)>v_i(h).
\]
In particular \(v_i(\widehat{T}+d)<f_i\) and \(v_i(L+y)>u\).
Now \(j\) at \(\widehat{T}+e\) covers \(P_1+d\) on deletion and \(L+y\)
in full, since \(v_j(L+y)<v_j(L+h)<v+v_j(e)\).
By Lemma~\ref{core:cut} with these alternatives, \(v_1(L+y)<f_1\).
Leave \(d\) unused and give \(P_1,L+y,\widehat{T}+e\) to agents
\(1,i,j\), respectively.  This allocation is feasible since
\(v_1(\widehat{T}+e)<f_1,\ v_i(\widehat{T}+e)<f_i\) and both
endpoints value \(P_1\) below their floors.  Agent~\(j\) envies
nobody, so \(v_j(L+y)<f_j\) by Observation~\ref{c:noenvy}.

Finally move \(e\) from \(\widehat{T}+e\) to \(P_1\) and give
the unused good \(d\) to \(j\).  Agent~\(1\) values both \(L+y\)
and \(\widehat{T}+d\) below \(f_1\).  Agent~\(i\) covers
\(P_1+e\) on deletion by \eqref{s:Qbound} and \(\widehat{T}+d\)
in full.  Agent~\(j\) values \(\widehat{T}+d\) above \(v\) and
covers both other bundles in full, since
\(v_j(P_1+e)<v_j(F)<f_j\) by \(v_j(e)<v_j(h)\).
This complete feasible allocation excludes \eqref{s:eassume}.
\end{proof}

\subsection{Ruling out strong envy of \(T+d\) alone}\label{s:last}

With the endpoints ordered so that \(v_1(d)>v_1(e)\),
Propositions~\ref{s:large} and~\ref{s:elarge} leave only the case
\begin{equation}\label{s:nbase}
 \tau_1(T+e)<v_1(F)<\tau_1(T+d).
\end{equation}
With \(F,H\) assigned to \(1,i\), respectively, agent~\(1\) now
covers \(T+e\) on deletion. By omission at \(e\), we have
\(\tau_i(T+e)>u\). We also have \(\tau_j(T+h)>v\) by \eqref{s:krej}.

Recall that \(t\) is cheapest in \(P_1\) for \(i\), and \(e,d\)
are cheapest in \(P_2\) for \(i,j\), respectively. By
Corollary~\ref{s:rest}, we can give \(I=P_1-t+d\) to \(i\)
and \(Q+h=P_2-d+h\) to \(j\). This leaves exactly \(T+t\)
for agent~\(1\). We will study which subsets of \(T+t\)
she can receive while both endpoints cover her bundle on deletion.

We collect the bounds from \eqref{s:base}, \eqref{s:Qbound},
\eqref{s:del}, \eqref{s:kb} and Corollary~\ref{s:rest}, and
introduce \(D_0,G_0,J\) for the exchanges below.
\begin{equation}\label{s:nsummary}
 \begin{gathered}
 P_2=L+e+d,\quad H=L+d,\quad Q=L+e,\quad F=P_1+h,\quad P_{1,0}=P_1-t,\\
 I=P_{1,0}+d,\qquad D_0=L+t,\qquad G_0=I+e,\qquad J=P_{1,0}+e,\\
 u=v_i(H)>v_i(S),\quad v=v_j(Q)>v_j(S),\quad q=v_i(I)>v_i(S),\\
 v_i(T),v_i(F),v_i(Q+h),\tau_i(I)<f_i,\qquad
 v_j(T),v_j(F),v_j(H),v_j(I)<f_j,\\
 \tau_i(P_1+e)<u,\qquad \tau_j(P_1+d)<v,\qquad
 v_i(d)>\max\{v_i(t+h),v_i(e+h)\},\\
 v_1(I),v_1(Q+h)<f_1,\quad v_1(t)>v_1(d+h),\quad \tau_1(I+h)<v_1(T),\\
 v_1(e)<\Delta<v_1(d),\qquad v_1(h)<\Delta<2v_1(h).
 \end{gathered}
\end{equation}
We have \(v_i(D_0+h)<u\) and \(v_i(G_0)=q+v_i(e)>u\), the latter since
\(v_i(T+e)>u\) and \(q>v_i(T)\).

\subsubsection{Comparing \(I+h\) with \(H\) for agent~\(i\)}\label{s:gap}

We will need \(i\) at \(I\) to cover \(Q+t\) on deletion.
Deleting \(t\) leaves \(Q\), worth less than \(f_i\) to \(i\).
Deleting her cheapest good in \(Q\) leaves \(D_0=L+t\).
Thus we need \(v_i(D_0)<q\). Since \(v_i(D_0+h)<u\), it
suffices to show that \(i\) prefers \(I+h\) to \(H\).

\begin{lemma}\label{s:highlarge}
We have \(u<q+v_i(h)\).
\end{lemma}

\begin{proof}
Suppose \(u>q+v_i(h)\). Then \(v_i(e)>v_i(h)\) by \(q+v_i(e)>u\).
Move \(e\) from \(P_2\) to \(P_1\), leaving \(h\) unused.
At \(H\), agent~\(i\) covers \(T+h\) in full and \(P_1+e\)
on deletion. Since \(v_1(H)<v_1(P_1)\), the omission property forces
agent~\(1\) at \(P_1+e\) to strongly envy \(T+h\).
Also \(v_j(P_1+e)<f_j\). Otherwise agents~\(1\) and \(j\) could
each take either \(T+h\) or \(P_1+e\) against \(i\) at \(H\), since
\(v_j(H)<f_j<v_j(T+h)\), contrary to Lemma~\ref{core:cut}.
Thus
\begin{equation}\label{s:gape}
 v_1(e)<v_1(h),\quad f_1+v_1(e)<v_1(T),\quad
 v_1(G_0)<v_1(T),\quad v_j(P_1+e)<f_j
\end{equation}
by \(f_1+v_1(h)<v_1(P_1)\), \(v_1(P_1+e)<v_1(T+h)\) and \(v_1(I)<f_1\).

We next exchange \(t\) and \(d\) between \(P_1+e\) and \(H\).
For the resulting bundle \(D_0\) we claim
\begin{equation}\label{s:gapD}
 \begin{gathered}
 v_1(D_0)<\tau_1(T+h),\qquad \tau_i(D_0)<f_i,\\
 v_j(D_0)>f_j\quad\Longrightarrow\quad v_1(D_0)<f_1,\ v_i(D_0)<f_i .
 \end{gathered}
\end{equation}
If \(v_1(D_0)>\tau_1(T+h)\), give \(D_0,G_0\) to agents~\(1,i\),
respectively, leaving \(h\) unused. They prefer their own bundles by \eqref{s:gape},
\(\tau_1(T+h)>v_1(P_1)>v_1(T)\) and \(v_i(G_0)>u>v_i(D_0)\).
Also \(v_i(G_0)>u>v_i(T+h)\).  This violates the omission property.
Removing \(t\) from \(D_0\) leaves \(L\), worth less than \(f_i\) to \(i\).
Every other good is worth more to \(i\) than \(e\), so deleting it leaves
less than \(v_i(T)<f_i\) by \(v_i(D_0)<u<v_i(T+e)\).
Thus \(\tau_i(D_0)<f_i\).
If \(v_j(D_0)>f_j\), give \(I,D_0\) to \(i,j\), respectively.
Since \(v_j(I)<f_j\), the unused \(e,h\) give \(v_1(D_0)<f_1\)
by Lemma~\ref{core:unused}(ii). Add agent~\(1\) on \(T\).
If \(i\) envied \(j\), Lemma~\ref{c:envy} would give
\(v_i((M-S)-D_0)<2f_i\), whereas
\[
 v_i((M-S)-D_0)=q+v_i(T+e+h)>2q
\]
by \(v_i(T+e)>u>q\). Thus \(i\) envies nobody, so \(v_i(D_0)<f_i\)
by Observation~\ref{c:noenvy}.

Next we establish
\begin{equation}\label{s:gapL}
 v_j(L+h)>v_j(S),\qquad v_j(d)<v_j(h),\qquad v_j(t)<v_j(h).
\end{equation}
If agent~\(1\) on \(P_1+e\) covers \(H+h\) on deletion, this gives
a support with \(i\) on \(H+h\).
The support bound gives the first inequality since \(v_j(P_1+e)<f_j\) and
\(\tau_j(H+h)=\max\{v_j(H),v_j(L+h)\}\).
Otherwise
\[
 v_1(D_0)>v_1(H+h)>v_1(P_1+e)
\]
by \(v_1(t)>v_1(d+h)\).  In this case \(v_1(I+h)>f_1\). Indeed
\(v_1(I+h)<f_1\) would imply \(v_1(t)>v_1(d)+2v_1(h)\), giving
\(v_1(D_0)>v_1(H+h)+v_1(h)>v_1(F)\) in violation of \eqref{s:gapD}.

Consider \(T,I+h,Q\) in the order \(1,i,j\). Agents~\(1\) and \(i\)
meet their floors and satisfy EFX by \eqref{s:nsummary}.
If \(j\) covered \(I+h\) on deletion, the allocation would be feasible.
Then agent~\(1\) could not envy \(i\). Indeed,
\(v_1((M-S)-(I+h))=v_1(Q+t+T)>2v_1(T)\) by \(v_1(D_0)>v_1(P_1+e)\),
contrary to Lemma~\ref{c:envy} since \(\tau_1(I+h)<v_1(T)\).
But agent~\(1\) would then envy nobody despite \(v_1(I+h)>f_1\),
contrary to Observation~\ref{c:noenvy}. Thus \(j\) strongly envies
\(I+h\), so \(v_j(I+h)>v\).
Also \(v_j(D_0)<f_j\) by \eqref{s:gapD} and \(v_1(D_0)>f_1\).
If \(v_j(T+e)>f_j\), keep agent~\(1\) on \(D_0\) with alternatives
\(I+h,T+e\).  Both \(i,j\) can take either by
\(\tau_i(D_0)<f_i\) and \(v_j(D_0)<f_j\).
Agent~\(1\) covers \(I+h\) on deletion and \(T+e\) in full,
contradicting Lemma~\ref{core:cut}. Hence \(v_j(T+e)<f_j\), giving
\(v_j(h)>v_j(e)\) since \(v_j(T+h)>v\).
This also proves \(v_j(L+h)>v_j(S)\).

Since \(v_j(H)<f_j\), we have \(v_j(h)>v_j(d)\).
If \(v_j(t)>v_j(h)\), then \(v_j(D_0)>f_j\), so
\(v_1(D_0)<f_1,\ v_i(D_0)<f_i\) by \eqref{s:gapD}.
Thus \(\tau_i(Q+t)=\max\{v_i(Q),v_i(D_0)\}<f_i\), and
Lemma~\ref{s:kadded} gives \(\tau_1(Q+t)>v_1(T)\).
Yet \(v_1(Q+t)=v_1(D_0)+v_1(e)<v_1(T)\) by \eqref{s:gape}.
This proves \eqref{s:gapL}.

Now \(T+t,I,Q+h\) in the order \(1,i,j\) would give a complete
feasible allocation unless \(\tau_i(T+t)>q\), since
\(v_j(T+t)<v+v_j(h)\) and \(v_1(I),v_1(Q+h)<f_1\).
Choose a minimal subset \(\widehat{S}\subsetneq T+t\) with \(v_i(\widehat{S})>q\).
It contains \(t\) since \(v_i(T)<q\). Write
\[
 \widehat{S}=T'+t,\quad Z=T-T',\quad \widehat{T}=P_{1,0}+Z,\quad G=T'+d.
\]
Replacing \(t\) in \(\widehat{S}\) by \(d\) gives \(G\), while
\(\widehat{T}\) contains the goods of \(T\) outside \(\widehat{S}\).
We have
\begin{equation}\label{s:gapST}
 \begin{gathered}
 v_i(Z)<v_i(t),\quad v_i(\widehat{T}+h)<f_i,\quad v_i(G)>q+v_i(h),\\
 v_1(G)<v_1(\widehat{S}),\quad v_j(\widehat{S})<v+v_j(h).
 \end{gathered}
\end{equation}
Indeed \(v_i(\widehat{S})>q>v_i(T)\) gives \(v_i(Z)<v_i(t)\),
so \(v_i(\widehat{T}+h)<v_i(F)\). The remaining bounds follow from
\(v_i(d)-v_i(t)>v_i(h)\), \(v_1(t)>v_1(d)\) and \eqref{s:gapL}.

\medskip
\noindent\emph{Case \(v_1(\widehat{S})<f_1\).}
Then \(v_1(\widehat{T})=v_1(P_1+T)-v_1(\widehat{S})>v_1(T+h)\).
Consider \(\widehat{T},\widehat{S}+e,H+h\) in the order \(1,i,j\).
Agent~\(1\) covers both other bundles in full, since
\(v_1(\widehat{S}+e)<v_1(T)\) and \(v_1(H+h)<v_1(D_0)<\tau_1(T+h)\)
by \(v_1(t)>v_1(d+h)\) and \eqref{s:gapD}.
Agent~\(i\) covers \(\widehat{T}\) in full and \(H+h\) on deletion since
\(v_i(\widehat{S}+e)>q+v_i(e)>u\) and \(v_i(h)<v_i(e)\).
If \(j\) strongly envies \(\widehat{S}+e\), then
\[
 v_j(\widehat{T})+v_j(\widehat{S}+e)=v_j(P_1+e)+v_j(T)<2f_j
\]
by \eqref{s:gape}, giving \(v_j(\widehat{T})<f_j\).
Thus both endpoints could take either \(H+h\) or \(\widehat{S}+e\)
against agent~\(1\) at \(\widehat{T}\), since \(v_j(H+h)>f_j\) by \eqref{s:gapL}.
This contradicts Lemma~\ref{core:cut}. Hence \(j\) must strongly envy
\(\widehat{T}\) to prevent a complete feasible allocation. This gives
\begin{equation}\label{s:gapjT}
 v_j(\widehat{T})>v_j(H+h)>f_j+v_j(d),\qquad v_j(G+e)<f_j.
\end{equation}
Indeed \(v_j(\widehat{S}+e)<f_j-v_j(d)\), so
\(v_j(G+e)=v_j(\widehat{S}+e)+v_j(d)-v_j(t)<f_j\).

Keep \(i\) on \(G+e\), covering \(D_0+h,\widehat{T}\) in full since
\(v_i(G+e)>q+v_i(e)>u\).  Also \(v_1(G+e)<f_1\) by
\(v_1(t)>v_1(d+h)>v_1(d+e)\). If \(v_1(D_0+h)>f_1\), agents~\(1\)
and \(j\) could each take either \(D_0+h\) or \(\widehat{T}\) against \(G+e\)
by \(v_j(D_0+h)>f_j\) and \eqref{s:gapjT}. Lemma~\ref{core:cut} therefore gives
\begin{equation}\label{s:gaplow}
 v_1(Q+t)<v_1(D_0+h)<f_1
\end{equation}
by \(v_1(e)<v_1(h)\).

If \(v_i(D_0)>q\), then \(v_i(t)>v_i(e)\) by \(v_i(Q)<f_i\).
Thus \(e\) is cheapest in \(G_0\) for \(i\), and
\(\tau_i(G_0)=q\).  Consider \(i,j\) on \(G_0,D_0+h\).
Agent~\(i\) covers the other bundle in full by \(v_i(G_0)>u>v_i(D_0+h)\).
If \(j\) strongly envies \(G_0\), exchange their bundles. Then
\(v_i(D_0+h)>q=\tau_i(G_0)\) and \(j\) prefers \(G_0\).
In either order we have a support whose two values to agent~\(1\) are
below \(v_1(T)\), contradicting the support bound by
\eqref{s:gape} and \eqref{s:gaplow}.

Thus \(v_i(D_0)<q\) and \(\tau_i(Q+t)<q\).
At \(I+h,Q+t\) the agents \(i,j\) violate the support bound
unless \(j\) strongly envies \(I+h\), by \eqref{s:gaplow} and
\(\tau_1(I+h)<v_1(T)\). In fact \(v_i(Q+t)<q\).
Otherwise \(v_i(t)>v_i(h)\) by \(v_i(Q+h)<f_i\), so \(h\) is cheapest
in \(I+h\) for \(i\), with \(\tau_i(I+h)=q\).
Exchanging their bundles would again give a support violating the bound.
It follows that
\[
 \tau_i(Q+t+h)=\max\{v_i(Q+t),v_i(Q+h)\}<q
\]
since \(h\) has \(i\)-value less than every good of \(Q\).

Now keep \(i\) on \(G\). If \(v_1(Q+t+h)>f_1\), then agents~\(1\) and \(j\)
can take either \(Q+t+h\) or \(\widehat{T}\) against \(G\) by
\(v_1(G)<f_1,\ v_j(G)<f_j\), \eqref{s:gapjT} and \(v_j(Q+t+h)>v\).
Agent~\(i\) covers both alternatives on deletion by \eqref{s:gapST}
and the last display. Thus \(v_1(Q+t+h)<f_1\) by Lemma~\ref{core:cut}.
But \(i,j\) on \(I,Q+t+h\) now give a support with both values
below the floor of agent~\(1\), since \(v_j(I)<f_j\).
This excludes the first case.

\medskip
\noindent\emph{Case \(v_1(\widehat{S})>f_1\).}
The bundles \(\widehat{S},I,Q+h\) in the order \(1,i,j\) give a feasible
partial allocation by \eqref{s:nsummary} and \eqref{s:gapST}. Indeed,
agent~\(i\) envies \(\widehat{S}\) but covers it on deletion by minimality.
Since \((M-S)-\widehat{S}=I+Q+h+Z\), Lemma~\ref{c:envy} gives
\[
 v_j(\widehat{S})<f_j,\qquad v_i(Q+h+Z)<q,\qquad v_j(I+Z)>v+v_j(h).
\]
As \(q<u\), the second bound gives \(v_i(Z)<v_i(d)-v_i(e)\), so
\(v_i(G)>v_i(T+e)>u\).  Also
\[
 v_j(I)=v_j(P_1+e)+v_j(d)-v_j(e+t)<f_j+v_j(d)-v_j(e+t).
\]
Thus \(v_j(Z)>v_j(e)\) by \(v_j(I+Z)>v+v_j(h)\) and \(v_j(h)>v_j(d)\),
giving \(v_j(G)<v_j(T)<f_j\) since \(v_j(e)>v_j(d)\).

Giving \(Z\) to \(j\) would complete the allocation, and
\(v_i(Q+h+Z)<q\). Thus agent~\(1\) must strongly envy \(Q+h+Z\).
Substituting \(\widehat{S}=T-Z+t\) into \(v_1(Q+h+Z)>v_1(\widehat{S})\) gives
\[
 \begin{aligned}
 2v_1(Z)&>v_1(T)-v_1(D_0)+2v_1(t)-v_1(e+h)\\
      &>2v_1(t)-3v_1(h)
 \end{aligned}
\]
by \(v_1(D_0)<v_1(T+h)\) and \(v_1(e)<v_1(h)\).
As \(v_1(t)>v_1(d+h)\), this yields
\(v_1(G)<v_1(T)+v_1(h)/2<v_1(F)\).
Now \(F,G,Q+Z\) in the order \(1,i,j\) would be a complete feasible allocation
unless agent~\(1\) strongly envied \(Q+Z\), since \(v_i(G)>u>q>v_i(Q+Z)\)
and \(v_j(G),v_j(F)<f_j\).
It follows that
\[
 v_1(Q+t)>v_1(F)+v_1(t)-v_1(Z)=v_1(F)+v_1(\widehat{S})-v_1(T)>v_1(\widehat{S}).
\]
But \(v_1(Q+t)=v_1(D_0)+v_1(e)<v_1(T+h)+v_1(e)<v_1(F)+v_1(e)\)
by \eqref{s:gapD}. Thus \(v_1(\widehat{S})-v_1(T)<v_1(e)<v_1(h)\).
Consequently \(v_1(\widehat{T}+h)>v_1(P_1)\) and \(v_1(G)<v_1(T)\) by
\(v_1(t)>v_1(d+h)\).

Keep \(i\) on \(G\) with alternatives \(Q+t,\widehat{T}+h\).
She covers \(\widehat{T}+h\) in full by \eqref{s:gapST} and \(Q+t\)
on deletion since \(\max\{v_i(Q),v_i(D_0)\}<u\).
Agents~\(1\) and \(j\) can each take either alternative against \(G\).
Indeed \(v_1(Q+t)>v_1(\widehat{S})>v_1(G)\) and
\[
 v_j(\widehat{T}+h)=v_j(I+Z)+v_j(h)-v_j(d)>v
\]
by \eqref{s:gapL}. Lemma~\ref{core:cut} excludes this second case
and finishes the proof.
\end{proof}

\subsubsection{Subsets of \(T+t\) that \(i\) prefers to \(I\)}\label{s:nsets}

By Lemma~\ref{s:highlarge} we now have
\begin{equation}\label{s:ngap}
 u<q+v_i(h),\qquad v_i(D_0)<u-v_i(h)<q,\qquad
 \tau_i(Q+t)<q,\qquad v_i(J+h)<q .
\end{equation}
The last two inequalities follow from \(\tau_i(Q+t)=\max\{v_i(Q),v_i(D_0)\}\)
and \(v_i(d)>v_i(e+h)\), respectively. In particular Lemma~\ref{s:mj} applies.

Any subset of \(T+t\) that \(i\) prefers to \(I\) or that
\(j\) prefers to \(Q\) must contain \(t\). We first bound how
much \(j\) can lose when we replace \(t\) by \(e\).

\begin{lemma}\label{s:highkt}
We have \(2v_j(t)<2v_j(e)+v_j(h)\).
\end{lemma}

\begin{proof}
Suppose \(2v_j(t)\ge 2v_j(e)+v_j(h)\), so that
\[
 v_j(D_0)\ge v+v_j(h)/2,\qquad v_j(t)>v_j(e)>v_j(d).
\]
By \eqref{s:ngap} and Lemma~\ref{s:kadded}, \(v_1(I+h)<f_1\) and
\(v_j(I+h)<f_j\).
We have \(\tau_1(G_0)<v_1(T)\).
Indeed \(v_1(G_0)=v_1(I+h)-v_1(h)+v_1(e)<f_1+v_1(h)<v_1(P_1)\)
by \(v_1(e)<2v_1(h)\).  Removing \(e\) leaves \(I\), and removing
any other good lowers the value by more than \(v_1(P_1)-v_1(T)\).
In addition
\[
 \tau_j(G_0)\le\tau_j(P_1+d)<v
\]
by replacing \(t\) with \(e\).
Since \(v_i(G_0)>u>v_i(D_0+h)\), the pair \(i,j\) on
\(G_0,D_0+h\) gives a support.  Therefore
\(\tau_1(D_0+h)>v_1(T)\).

At \(I,D_0\) agents~\(i,j\) each prefer their own bundle by
\eqref{s:ngap} and \(v_j(I)<f_j\). With \(e,h\) unused
we obtain \(v_1(D_0)<f_1\) by Lemma~\ref{core:unused}(ii).
Now \(T,G_0,D_0\) in the order \(1,i,j\) give a feasible partial allocation.
Neither agent~\(1\) nor \(j\) can envy \(G_0\). Indeed, the inequalities
\[
 v_1(D_0+h+T)>2v_1(T),\qquad v_j(D_0+T+h)>2v
\]
would contradict the respective bounds in Lemma~\ref{c:envy},
since \(\tau_1(G_0)<v_1(T)\) and \(\tau_j(G_0)<v\).
Hence \(v_1(G_0)<f_1,\ v_j(G_0)<f_j\) by Observation~\ref{c:noenvy}.

It remains to give the unused good \(h\) to \(i\).
For agent~\(1\), deleting \(e\) leaves \(I+h\) below \(f_1\).
Any other deletion removes a good dearer than \(v_1(P_1)-v_1(T)\)
from a bundle worth less than \(f_1+v_1(h)<v_1(P_1)\).
For \(j\), removing \(e\) or \(h\) leaves \(I+h\) or \(G_0\),
respectively, both below \(f_j\). Any other deletion leaves a bundle worth at most
\[
 \tau_j(P_1+d)+v_j(e+h)-v_j(t)
 <v+v_j(e+h)-v_j(t)\le v+v_j(t)-v_j(e)=v_j(D_0).
\]
This gives a complete feasible allocation, a contradiction.
\end{proof}

With \(i\) at \(I\) and \(j\) at \(Q+h\), we aim to show that
\(j\) strongly envies every subset of \(T+t\) that \(i\) prefers
to \(I\). We begin with the case \(\tau_i(T+t)>q\) and show
that each such subset meets agent~\(1\)'s floor.

\begin{lemma}\label{s:highks}
Suppose \(\tau_i(T+t)>q\).  Then every subset \(\widehat{S}\) of
\(T+t\) with \(v_i(\widehat{S})>q\) satisfies \(v_1(\widehat{S})>f_1\).
\end{lemma}

\begin{proof}
Suppose \(v_1(\widehat{S})<f_1\).  Necessarily \(\widehat{S}=T'+t\) with \(T'\subseteq T\),
since \(v_i(T)<q\).  Set
\[
 Z=T-T',\qquad \widehat{T}=P_{1,0}+Z,\qquad G=T'+d .
\]
Then
\begin{equation}\label{s:nsg}
 \begin{gathered}
 v_1(\widehat{T})>v_1(P_1),\qquad v_1(\widehat{S}+h)<v_1(P_1),\qquad v_1(G)<f_1,\\
 v_i(Z)<v_i(t),\qquad v_i(\widehat{T}+h)<f_i,\qquad
 v_i(G)>v_i(\widehat{S}+h)>q+v_i(h)>u .
 \end{gathered}
\end{equation}
Here we use \(v_1(\widehat{T})=v_1(P_1+T)-v_1(\widehat{S})\),
\(v_1(t)>v_1(d)\) and \(v_i(d)>v_i(t+h)\).
Consider \(\widehat{T},\widehat{S}+h,P_2\) in the order \(1,i,j\).
The first two agents meet their floors and cover \(P_2\) on deletion
by \eqref{s:nsg}, and each prefers her own bundle to the other's.
If \(j\) strongly envies \(\widehat{S}+h\), then
\(v_j(\widehat{T})<v\) since \(v_j(\widehat{T}+\widehat{S}+h)=v_j(F+T)<2v\) by \eqref{s:basic}.
Both endpoints could then take either \(P_2\) or \(\widehat{S}+h\) against
agent~\(1\) at \(\widehat{T}\), contrary to Lemma~\ref{core:cut}.
To rule out a complete feasible allocation, \(j\) must therefore
strongly envy \(\widehat{T}\), giving
\begin{equation}\label{s:nsj}
 v_j(\widehat{T})>s_j,\qquad v_j(\widehat{S}+h)<v-v_j(d),\qquad v_j(G)<v
\end{equation}
since \(s_j=v+v_j(d)\) and \(G=T'+d\).

Keep \(i\) at \(G\).  She covers \(\widehat{T}\) in full and \(Q+t\)
on deletion by \eqref{s:ngap}.  Both agents~\(1\) and \(j\) can take \(\widehat{T}\)
against \(G\), and can also take \(Q+t\) if \(v_1(Q+t)>f_1\),
using \eqref{s:nsg} and \eqref{s:nsj}. Thus \(v_1(Q+t)<f_1\)
by Lemma~\ref{core:cut}. With \(\tau_1(I+h)<v_1(T)\) by \eqref{s:kb},
neither assignment of \(I+h,Q+t\) to \(i,j\) can give a support.
It follows that
\begin{equation}\label{s:nsk}
 \tau_j(I+h)>v_j(Q+t),\qquad v_j(t)<\min\{v_j(d),v_j(h)\},\qquad
 v_i(Q+t)<v_i(I+h).
\end{equation}
Indeed, \(i\) at \(I+h\) covers \(Q+t\) on deletion by \eqref{s:ngap},
so \(j\) at \(Q+t\) must strongly envy \(I+h\).
The second assertion follows from Lemma~\ref{s:kadded} since
\(v_1(Q+t)<f_1\). If \(v_i(Q+t)>v_i(I+h)\), exchanging the two
bundles would give a support.

Consider \(F,G,Q+Z\) in the order \(1,i,j\).
Only strong envy of \(Q+Z\) by agent~\(1\) can prevent a
complete feasible allocation, since
\(v_i(Q+Z)<v_i(Q+t)<v_i(G)\) and \(v_j(G)<v\).
In particular
\[
 v_1(L+Z)>v_1(F)-v_1(e)>\tau_1(T)>f_1 .
\]

To compare \(Z\) with \(e\) for \(j\), we first show that
\(v_j(J)<v_j(T+h)\). Suppose instead that \(v_j(J)>v_j(T+h)\).
We have \(\tau_j(H+t)=v_j(H)<f_j\) by \eqref{s:nsk}, and
\(v_i(H+t)>v_i(T+t)>q>v_i(J+h)\) by hypothesis and \eqref{s:ngap}.
If \(v_1(H+t)<v_1(T)\), the support \(H+t,J+h\) for \(i,j\)
contradicts the support bound. Indeed
\(\tau_1(J+h)\le\tau_1(I+h)<v_1(T)\) by replacing \(d\) by \(e\).
Hence \(v_1(H+t)>v_1(T)\).
At \(H+t,J\) the same two agents leave \(h\) unused. Since
\(v_j(J)>v_j(T+h)\), the omission property forces \(i\)
to strongly envy \(T+h\).
Now agents~\(1\) and \(i\) can take either \(H+t\) or \(T+h\) against \(j\)
on \(J\), since \(v_1(J)<v_1(I)<f_1\) and \(v_i(J)<q\).
This proves \(v_j(J)<v_j(T+h)\) by Lemma~\ref{core:cut}.

If \(v_j(Z)<v_j(e)\), then
\[
 v_j(P_1+e)>v_j(J)>v_j(\widehat{T})>v,\qquad v_j(L+Z+h)>v.
\]
The last inequality uses \(v_j(Z)>v_j(e)-v_j(h)\), since
\(v_j(J)<v_j(T+h)\) and \(v_j(\widehat{T})>v>v_j(T)\).
Keep \(i\) at \(G\) with alternatives \(P_1+e,L+Z+h\).
She covers \(P_1+e\) on deletion by \eqref{s:Qbound} and
\(L+Z+h\) in full since \(v_i(Z)<v_i(t)\) and \(v_i(D_0+h)<u\).
Both agents~\(1\) and \(j\) can take either alternative against \(G\)
by \(v_1(L+Z)>f_1\), \(v_1(G)<f_1\) and \(v_j(G)<v\).
This contradicts Lemma~\ref{core:cut}.

Thus \(v_j(Z)>v_j(e)\), giving \(v_j(L+Z)>v\). Also
\(v_j(F+e)>v_j(I+h)>v\) by \(v_j(e)>v_j(d)\) and \eqref{s:nsk}.
Move \(h\) from \(L+Z+h\) to \(P_1+e\), giving the alternatives
\(F+e,L+Z\). Agents~\(1\) and \(j\) can again take either against
\(G\), and \(i\) covers \(L+Z\) in full. For \(F+e\), we claim
\[
 \tau_i(F+e)=\max\{v_i(F),v_i(P_1+e),v_i(J+h)\}<v_i(G).
\]
Indeed \(t\) is cheapest in \(P_1\) for \(i\), and \(v_i(F),v_i(J+h)<q\).
Also \(v_i(Q+t)<q+v_i(h)<v_i(\widehat{S})+v_i(h)\) by \eqref{s:nsk}, giving
\(v_i(T')>v_i(Q)-v_i(h)\). Hence
\[
 v_i(G)>u+v_i(e)-v_i(h)>v_i(P_1+e)
\]
by \(v_i(F)<u\). This contradicts Lemma~\ref{core:cut}.
\end{proof}

\subsubsection{How the other endpoint values a minimal subset of \(T+t\)}\label{s:kisec}

Now take such a subset minimal for \(i\). If we give it to
agent~\(1\), then \(i\) envies her but covers her bundle on
deletion. If the subset fell below \(j\)'s floor, the resulting
partial allocation would be feasible, allowing us to apply
Lemma~\ref{c:envy} to this envy edge.

\begin{lemma}\label{s:highki}
If \(\tau_i(T+t)>q\), every subset \(\widehat{S}\subseteq T+t\)
minimal with \(v_i(\widehat{S})>q\) satisfies \(v_j(\widehat{S})>f_j\).
\end{lemma}

\begin{proof}
Suppose instead that \(v_j(\widehat{S})<f_j\).
Write \(\widehat{S}=T'+t,\ Z=T-T',\ \widehat{T}=P_{1,0}+Z,\ G=T'+d\).
We have
\begin{equation}\label{s:kig}
 v_i(Z)<v_i(t),\qquad v_i(\widehat{T}+h)<f_i,\qquad v_i(G)>q+v_i(h)>u,
\end{equation}
by \(v_i(T)<q,\ v_i(d)>v_i(t+h)\) and \eqref{s:ngap}.
By Lemma~\ref{s:highks}, \(v_1(\widehat{S})>f_1\).
Thus \(\widehat{S},I,Q+h\) in the order \(1,i,j\) give a feasible partial
allocation by \eqref{s:nsummary}. Agent~\(i\) envies \(\widehat{S}\)
but covers it on deletion by minimality. In Lemma~\ref{c:envy}
we have \(\max\{f_i,\tau_i(\widehat S)\}\le q=v_i(I)\).
Thus \(i\) values \(I+Q+h+Z\) below \(2q\), while \(j\) values
it above \(2v_j(Q+h)\). Subtracting the respective holders'
values gives
\begin{equation}\label{s:kitot}
 v_i(Q+h+Z)<q,\qquad v_j(I+Z)>v+v_j(h).
\end{equation}

We first prove
\begin{equation}\label{s:kibase}
 v_1(\widehat{S})>v_1(T),\qquad v_i(\widehat{S})>u .
\end{equation}
Suppose \(v_1(\widehat{S})<v_1(T)\).  Then \(v_1(\widehat{T})>v_1(P_1)\) since
\(\widehat{T}+\widehat{S}=P_1+T\). Consider \(\widehat{T},\widehat{S},Q+h\)
in the order \(1,i,j\). Unless \(j\) strongly envied \(\widehat{T}\),
agent~\(1\) would envy nobody while valuing \(\widehat{S}\) above her floor, since
\(v_i(\widehat{T}),v_i(Q+h)<f_i\), \(v_j(\widehat{S})<f_j\) and \(v_1(Q+h)<f_1\).
Thus \(v_j(\widehat{T})>v\), so \(v_j(Z)>v_j(d)\) by \(v_j(I)<f_j\).
It follows that \(v_j(G)<f_j\).

Consider \(F,G,Q+Z\) in the same order.
Here \(v_1(G)<v_1(\widehat{S})<v_1(T)\), and \(v_i(G)>q>v_i(Q+Z)\)
by \eqref{s:kitot}. Thus agent~\(1\) must strongly envy \(Q+Z\)
to prevent a complete feasible allocation. This gives
\[
 v_1(Q+t)-v_1(\widehat{S})=v_1(Q+Z)-v_1(T)>0 .
\]
But now agents~\(1\) and \(j\) can take either \(Q+t\) or \(\widehat{T}\) against
\(i\) at \(G\), and \(i\) covers both on deletion by \eqref{s:ngap}
and \eqref{s:kig}. This contradicts Lemma~\ref{core:cut}, proving
\(v_1(\widehat{S})>v_1(T)\).

Next suppose \(v_i(\widehat{S})<u\). Consider \(\widehat{S},I+h,Q\)
in the order \(1,i,j\). Agent~\(1\) covers \(I+h\) on deletion by
\(\tau_1(I+h)<v_1(T)\). Agent~\(i\) envies nobody yet values
\(\widehat{S}\) above her floor since \(v_i(I+h)>u>v_i(\widehat{S})>q\).
By Observation~\ref{c:noenvy} this allocation cannot be feasible,
so \(j\) strongly envies \(I+h\).
For \(V=J+h\) this gives
\[
 v_j(V)>v,\qquad v_i(V)<q,\qquad \tau_1(V)<v_1(T)
\]
by \(v_j(e)>v_j(d)\), \eqref{s:ngap} and replacement of \(d\)
by \(e\) in \(I+h\) for agent~\(1\).
In the triple \(\widehat{S},H,V\) in the same order, \(j\) covers both
other bundles in full and \(i\) again envies nobody despite
\(v_i(\widehat{S})>f_i\). Thus agent~\(1\) must strongly envy \(H\).
Now agents~\(1\) and \(i\) can both take
either \(\widehat{S}\) or \(H\) against \(j\) at \(V\), since
\(v_1(H)>v_1(\widehat{S})>\tau_1(V)\) and \(v_i(V)<q<v_i(\widehat{S})\).
This contradicts Lemma~\ref{core:cut} and proves \eqref{s:kibase}.

Return to the feasible partial allocation with \(X_1=\widehat{S}\),
\(X_i=I\), \(X_j=B_0=Q+h\) and unused goods \(U=Z\).
Since \(i\) envies agent~\(1\), apply Lemma~\ref{comb:split} with \(x=1\).
Put
\[
 \sigma=v_j(I+Z)-v_j(B_0),\qquad E=\{z\in Z:2v_j(z)>\sigma\}.
\]
The lemma gives \(\sigma>0\), \(E\ne\varnothing\) and \(v_j(Z-E)<\sigma/2\).
For each \(z\in E\), take \(G=\{z\}\) and \(H=Z-z\) in the notation
of the lemma. Since \(E\nsubseteq H\), \eqref{comb:no} gives
\(\tau_1(B_0+z)>v_1(\widehat{S})\), while \(v_1(B_0)<f_1\)
by \eqref{s:nsummary}. Moreover, \eqref{comb:delete} gives
\(v_j(z)>\sigma+v_j(B_0)-f_j>\sigma+v_j(h)\) since \(v_j(Q)=v>f_j\).
Thus
\begin{equation}\label{s:kiz}
 v_j(z)>\sigma+v_j(h),\qquad v_1(z)>v_1(\widehat{S})-f_1
 \qquad(z\in E).
\end{equation}
In fact \(\tau_1(Q+z)>v_1(\widehat{S})\) even after removing \(h\)
from \(B_0+z\). To see this, replace \(B_0\) by \(Q+z\) in the original
partial allocation. Agent~\(i\) covers \(Q+z\) in full by \eqref{s:kitot},
and by \eqref{s:kiz},
\[
 v_j(Q+z)>v_j(B_0)+\sigma
 >\tfrac12 v_j((M-S)-\widehat{S}),
\]
since \(v_j((M-S)-\widehat{S})=2v_j(B_0)+\sigma\).
If agent~\(1\) covered \(Q+z\) on deletion, the allocation would remain
feasible with the envy edge \(i\to 1\), contradicting \eqref{c:envyprices}.

Now \(v_1(t)>v_1(Z)\) by \eqref{s:kibase}. Choosing any \(z\in E\)
therefore gives \(v_1(Q+t)>v_1(Q+z)>v_1(T)\).
If \(i\) at \(I\) covered \(T+h\) on deletion, she would cover both
\(T+h\) and \(Q+t\) on deletion by \eqref{s:ngap}.
Agents~\(1\) and \(j\) could each take either against \(I\), since
\(v_j(T+h)>v\) and both value \(I\) below their floors.
This would contradict Lemma~\ref{core:cut}.
Hence
\begin{equation}\label{s:kiq}
 \tau_i(T+h)>q,\qquad q<u+v_i(h).
\end{equation}
The second inequality uses \(v_i(T)<u\).

Set \(\delta=v_1(\widehat{S})-v_1(T)>0\), so \(v_1(\widehat{T})=v_1(P_1)-\delta\).
We claim
\begin{equation}\label{s:kid}
 2\delta>v_1(F)-v_1(T).
\end{equation}
Suppose the reverse weak inequality holds.  Then
\(v_1(\widehat{T}+h)>v_1(\widehat{S})\), equality being excluded by the different
subsets, and \(\delta<v_1(h)\) since \(v_1(F)<v_1(T)+2v_1(h)\).
Thus \(v_1(\widehat{T}+h)>v_1(P_1)\).
Consider \(\widehat{T}+h,\widehat{S},P_2\) in the order \(1,i,j\).
Agent~\(1\) covers \(\widehat{S}\) in full and \(P_2\) on deletion.
Agent~\(i\) covers \(P_2\) on deletion by \eqref{s:kibase}
and \(\widehat{T}+h\) in full by \eqref{s:kig}. Since \(v_j(\widehat{S})<f_j\),
agent~\(j\) must strongly envy \(\widehat{T}+h\).
Thus \(v_j(\widehat{T}+h)>v+v_j(d)\).
By \(v_j(F+T)<2v\) we get \(v_j(\widehat{S})<v-v_j(d)\), so \(v_j(G)<v\).
Also
\[
 v_j(\widehat{T})>v+v_j(d)-v_j(h),\qquad v_j(\widehat{T})>v+v_j(h)-v_j(d)
\]
by the preceding inequality and \eqref{s:kitot}, respectively.
In particular \(v_j(\widehat{T})>v\).

Apply Lemma~\ref{core:cut} with \(i\) on \(G\) and alternatives
\(Q+t,\widehat{T}\). Agent~\(i\) covers both on deletion by \eqref{s:kig}
and \eqref{s:ngap}.  Both alternatives exceed \(v>v_j(G)\)
for \(j\). For agent~\(1\), we have
\[
 v_1(Q+t)>v_1(T)>v_1(G),\qquad v_1(\widehat{T})>f_1
\]
since \(v_1(t)>v_1(d+h)\), \(\delta<v_1(h)\) and \(v_1(P_1)>f_1+v_1(h)\).
Also
\[
 v_1(\widehat{T})-v_1(G)=v_1(P_1)-v_1(T)-2\delta+v_1(t)-v_1(d)>0
\]
by \(2\delta\le v_1(F)-v_1(T)\).
This contradiction proves \eqref{s:kid}.

Finally, split the unused goods \(Z\) so that \(j\) receives all of \(E\).
Put \(R_1=Z-E,\ J_1=P_{1,0}+E+e\). Then
\begin{equation}\label{s:kiJ}
 v_j(J_1)>v_j(H+h+R_1),\qquad v_i(J_1)<q,\qquad \tau_1(J_1)<v_1(\widehat{S}).
\end{equation}
For the first inequality, \(v_j(I+Z)=v+v_j(h)+\sigma\) gives
\[
 v_j(J_1)>v+v_j(h)+v_j(e)-v_j(d)+\sigma/2>v_j(H+h+R_1),
\]
since \(v_j(H)<f_j,\ v_j(e)>v_j(d)\) and \(v_j(R_1)<\sigma/2\).
For the second use
\[
 v_i(e+h+Z)<q-v_i(L)<v_i(d+h)
\]
by \eqref{s:kitot} and \eqref{s:kiq}, giving
\(v_i(J_1)\le q-v_i(d)+v_i(e+Z)<q\).
For the last bound, every good in \(P_{1,0}\) is worth more to agent~\(1\) than
\(\Delta/2\) by \eqref{s:del}. Every \(z\in E\) also satisfies
\[
 v_1(z)>v_1(\widehat{S})-f_1>\delta+m>\Delta/2
\]
by \eqref{s:kiz}, \(v_1(T)>f_1+m\) and
\(2\delta>v_1(F)-v_1(T)=\Delta-m\).
Deleting \(e\) from \(J_1\) leaves a subset of \(\widehat{T}\).
Any other deletion gives a value below \(v_1(\widehat{T})+\Delta/2\)
since \(v_1(e)<\Delta\).  Thus
\(\tau_1(J_1)<v_1(\widehat{T})+v_1(h)<v_1(\widehat{S})\) by \eqref{s:kid}.

Consider \(\widehat{S},H+h+R_1,J_1\) in the order \(1,i,j\).
Agent~\(i\) covers \(\widehat{S}\) on deletion and \(J_1\) in full since
\(v_i(H+h+R_1)>q\) by \eqref{s:kiq}. Agent~\(j\) values
\(\widehat{S}\) below her floor and covers \(H+h+R_1\) in full.
By \eqref{s:kiJ}, agent~\(1\) must strongly envy \(H+h+R_1\)
to prevent a complete feasible allocation. But then agents~\(1\)
and \(i\) can both take either \(\widehat{S}\) or \(H+h+R_1\)
against \(j\) at \(J_1\), contradicting Lemma~\ref{core:cut}.
\end{proof}

\subsubsection{Choosing a subset of \(T+t\) for agent~\(1\)}\label{s:kjsec}

When \(\tau_i(T+t)>q\), the preceding two lemmas show that
a subset minimal for \(i\) also meets the floors of agents~\(1\)
and \(j\). If we give it to agent~\(1\), then \(i\) envies her.
Since \(j\) values the subset above her floor, Lemma~\ref{c:envy}
rules out this envy edge in a feasible allocation. We use this
to show that \(j\) must strongly envy the subset.

\begin{lemma}\label{s:highkj}
We have \(\tau_j(T+t)>v+v_j(h)\).  In fact
\begin{equation}\label{s:kju}
 U'\subseteq T+t,\quad v_i(U')>q
 \quad\Longrightarrow\quad \tau_j(U')>v+v_j(h).
\end{equation}
\end{lemma}

\begin{proof}
If \(\tau_i(T+t)<q\), consider \(T+t,I,Q+h\) in the order \(1,i,j\).
By \eqref{s:nsummary}, only strong envy of \(T+t\) by \(j\) can
prevent a complete feasible allocation. This proves the first
assertion as well as \eqref{s:kju}, since no proper subset of
\(T+t\) reaches \(q\) for \(i\).

Now suppose \(\tau_i(T+t)>q\). Take any \(U'\) in \eqref{s:kju} and choose a minimal
\(U''\subseteq U'\) with \(v_i(U'')>q\).
Then \(v_1(U'')>f_1\) by Lemma~\ref{s:highks}, and \(v_j(U'')>f_j\)
by Lemma~\ref{s:highki}. In \(U'',I,Q+h\) in the order \(1,i,j\),
agent~\(1\) covers both other bundles in full and \(i\) covers
\(U''\) on deletion by minimality. If \(j\) also covered \(U''\)
on deletion, the allocation would be feasible. Since \(i\) envies
\(U''\), Lemma~\ref{c:envy} would give \(v_j(U'')<f_j\),
a contradiction. Thus \(\tau_j(U')\ge\tau_j(U'')>v+v_j(h)\),
including when \(U'=T+t\).
\end{proof}

By \(v_j(T)<v\) we get \(v_j(t)>v_j(h)\).
In view of \eqref{s:ngap} we may invoke Lemma~\ref{s:kadded}, giving
\begin{equation}\label{s:kjcost}
 v_1(Q+t)>v_1(T),\qquad v_1(I+h)<f_1,\qquad
 v_j(I+h)<f_j,\qquad v_1(t)>v_1(d)+2v_1(h).
\end{equation}

\begin{proposition}[Exclusion of the last order]\label{s:nonexist}
The local hypotheses of Section~\ref{s:local}, the numerical
conditions \eqref{s:pair}, and the deletion inequalities
\eqref{s:dominance} cannot hold simultaneously.
\end{proposition}

\begin{proof}
Under these hypotheses, Proposition~\ref{s:low} gives \eqref{s:base}.
Order the endpoints so that \(v_1(d)>v_1(e)\). Propositions~\ref{s:large}
and~\ref{s:elarge} then give \eqref{s:nbase}, so the preceding bounds apply.

We now choose \(\widehat{S}\subseteq T+t\) by \(j\)'s valuation.
Although \(j\) holds \(Q+h\), we use the lower threshold
\(v=v_j(Q)=\tau_j(P_2)\), so that \(j\) could also cover \(P_2\)
on deletion if she received \(\widehat{S}\). Choose \(\widehat{S}\)
minimal with \(v_j(\widehat{S})>v\). By Lemma~\ref{s:highkj}
it is a proper subset of \(T+t\). Minimality gives
\(\tau_j(\widehat{S})<v\), so \eqref{s:kju} forces
\(v_i(\widehat{S})<q\). Thus both endpoints cover \(\widehat{S}\)
on deletion, and we need only check agent~\(1\)'s floor to give
her this bundle. Write
\[
 \widehat{S}=T'+t,\qquad Z=T-T',\qquad \widehat{T}=P_{1,0}+Z,\qquad W=T'+e .
\]
Then \(v_j(\widehat{T})<f_j\), since \(v_j(Z)<v_j(t)\).
By Lemma~\ref{s:highkt} we have
\begin{equation}\label{s:kjw}
 \tau_j(H+t)=\max\{v_j(H),v+v_j(t)-v_j(e)\}
       <v+\tfrac12 v_j(h)<v_j(W+h).
\end{equation}
For the last comparison use \(v_j(W+h)=v_j(\widehat{S})+v_j(e+h)-v_j(t)\).

We claim \(v_1(\widehat{S})>f_1\).  Otherwise \(v_1(\widehat{T})>v_1(P_1)\)
and \(v_1(\widehat{S}+h)<v_1(P_1)\).
Consider \(\widehat{T},P_2,\widehat{S}+h\) in the order \(1,i,j\).
Agent~\(1\) covers \(P_2\) on deletion and \(\widehat{S}+h\) in full,
while \(j\) covers \(P_2\) on deletion and \(\widehat{T}\) in full.
If \(i\) strongly envies \(\widehat{S}+h\), then \(v_i(\widehat{T})<u\)
since \(v_i(\widehat{T}+\widehat{S}+h)=v_i(F+T)<2u\).  Both endpoints could
take either \(P_2\) or \(\widehat{S}+h\) against agent~\(1\) at \(\widehat{T}\),
contrary to Lemma~\ref{core:cut}. Hence \(i\) must strongly envy
\(\widehat{T}\), giving \(v_i(\widehat{T})>u+v_i(e)\).
As \(v_i(F)<f_i\), this implies \(v_i(Z)>v_i(e+t+h)\).
Now keep \(j\) on \(W+h\).
She covers \(\widehat{T}\) and \(H+t\) on deletion by \eqref{s:kjw}.
Both agents~\(1\) and \(i\) can take either alternative since
\[
 \begin{aligned}
 v_i(W+h)&<v_i(T)<f_i,\\
 v_1(W+h)&<v_1(\widehat{S})<f_1,\qquad v_1(H+t)>v_1(Q+t)>v_1(T).
 \end{aligned}
\]
These comparisons use \eqref{s:kjcost} and \(v_1(d)>v_1(e)\).
This contradicts Lemma~\ref{core:cut} and proves the claim.

The bundles \(\widehat{S},I,Q+h\) in the order \(1,i,j\) give a feasible
partial allocation since
\(v_i(\widehat{S})<q,\ \tau_j(\widehat{S})<v\) and \eqref{s:nsummary} holds.
By Observation~\ref{c:noenvy}, \(j\) must envy \(\widehat{S}\) since
\(v_j(\widehat{S})>v>f_j\) and \(v_j(I)<f_j\).
As \((M-S)-\widehat{S}=I+Z+Q+h\), Lemma~\ref{c:envy} gives
\[
 v_j(\widehat{S})>v+v_j(h),\qquad v_i(\widehat{S})<f_i,\qquad v_j(I+Z)<v+v_j(h).
\]
Giving \(Z\) to \(i\) would yield a complete feasible allocation unless
agent~\(1\) strongly envied \(I+Z\). Thus \(v_1(I+Z)>v_1(\widehat{S})\), or
\begin{equation}\label{s:kjZ}
 v_1(Z)>v_1(t)-\tfrac12\bigl(v_1(d)+v_1(P_1)-v_1(T)\bigr)>2v_1(h)
\end{equation}
by \eqref{s:kjcost} and \(v_1(d)>v_1(P_1)-v_1(T)\).
Also \(v_j(Z)<v_j(t)-v_j(h)\) since \(v_j(\widehat{S})>v+v_j(h)\).
Consequently
\begin{equation}\label{s:kjval}
 v_j(\widehat{T}+h)<f_j,\qquad v_j(W)>v+\tfrac12v_j(h),\qquad v_1(W)<v_1(T).
\end{equation}
Here \(v_j(W)=v_j(\widehat{S})+v_j(e)-v_j(t)\), so the second inequality uses
Lemma~\ref{s:highkt}. The third uses \eqref{s:kjZ} and \(v_1(e)<2v_1(h)\).

We will complete the allocation by returning \(P_2\) to \(i\)
and giving \(j\) a subset of \(T+h\) that she prefers to \(Q\).
To determine which goods of \(T\) we can give to agent~\(1\)
along with \(P_1\), choose \(U'=T-R_1+h\) minimal with
\(v_j(U')>v\), as in Lemma~\ref{s:mj}. In particular \(v_j(R_1)<v_j(h)\).
Every good of \(\widehat{S}\) has \(j\)-value more than \(v_j(h)\), since
\(v_j(\widehat{S})>v+v_j(h)\) and \(\tau_j(\widehat{S})<v\).
It follows that \(R_1\subseteq Z\).  By \eqref{s:mjbound},
\(v_i(R_1)>v_i(e+h)\), hence \(v_i(W)<v_i(T)<f_i\).

We next prove
\begin{equation}\label{s:kjfinal}
 v_1(\widehat{S})>v_1(\widehat{T}+h),\qquad v_i(\widehat{T}+h)<u .
\end{equation}
We have \(v_1(\widehat{T}+h)+v_1(\widehat{S})=v_1(F+T)>2v_1(P_1)\) by \(v_1(T+h)>v_1(P_1)\).
If \(v_1(\widehat{T}+h)>v_1(\widehat{S})\), then \(v_1(\widehat{T}+h)>v_1(P_1)\).
The bundles \(\widehat{T}+h,P_2,\widehat{S}\) in the order \(1,i,j\) would give
a complete feasible allocation unless \(i\) strongly envied \(\widehat{T}+h\),
since \(v_i(\widehat{S})<f_i,\ v_j(\widehat{T}+h)<f_j\)
and \(v_j(\widehat{S})>v\).
But then \(v_i(\widehat{T}+h)>s_i\).  Keep \(j\) on \(W\) with alternatives
\(\widehat{T}+h,H+t\).  She covers both on deletion by
\eqref{s:kjw} and \eqref{s:kjval}.
Both agents~\(1\) and \(i\) can take either against \(W\), since
\(v_1(H+t)>v_1(Q+t)>v_1(T)>v_1(W)\) and \(v_i(W)<f_i\).
This contradicts Lemma~\ref{core:cut}, proving \(v_1(\widehat{S})>v_1(\widehat{T}+h)\).

Thus \(v_1(\widehat{S})>v_1(P_1)\).  If \(v_i(\widehat{T}+h)>u\), consider \(\widehat{S},\widehat{T}+h,P_2\)
in the same order. Agents~\(1\) and \(i\) each prefer their own bundle
to the other's and cover \(P_2\) on deletion. Agent~\(j\) covers
\(\widehat{T}+h\) in full and \(\widehat{S}\) on deletion by
\(\tau_j(\widehat{S})<v\). This would give a complete feasible allocation.
Hence \(v_i(\widehat{T}+h)<u\), proving \eqref{s:kjfinal}.

Giving some of \(R_1\) back to \(j\) preserves her preference
for the resulting bundle over \(Q\). We keep just enough goods
in \(P_1+R_2\) to ensure that \(i\) values \(j\)'s bundle below
\(q\). Choose \(R_2\subseteq R_1\) minimal with \(v_i(T-R_2+h)<q\).
This is possible since \(v_i(T)<q\) and \(v_i(R_1)>v_i(h)\).
Put \(V=T-R_2+h\). Then \(v_j(V)\ge v_j(U')>v\).
By minimality, every proper subset \(R_3\) of \(R_2\) satisfies
\(v_i(R_3)<v_i(h)\), since \(v_i(T-R_3+h)>q>v_i(T)\). Thus
\[
 \tau_i(P_1+R_2)<u.
\]
Indeed, deleting a good of \(R_2\) leaves a value below
\(v_i(P_1+h)<f_i\). Deleting a good of \(P_1\) leaves a value
at most \(v_i(P_1-t+Z)=v_i(\widehat{T})<u\), since \(t\) is cheapest
in \(P_1\), \(R_2\subseteq Z\), and \eqref{s:kjfinal} holds.
This also covers \(R_2=\varnothing\).

If \(v_1(V)>f_1\), apply Lemma~\ref{core:cut} at \(i\) on \(I\)
with alternatives \(V,Q+t\).  Indeed \(v_i(V)<q\) and
\(\tau_i(Q+t)<q\), while \(v_1(I),v_j(I)\) are below floor
and \(v_1(Q+t)>v_1(T)\). Thus \(v_1(V)<f_1\).
It follows that \(v_i(V)<f_i\) by Lemma~\ref{core:cut} with
agent~\(1\) on \(P_1\) and alternatives \(P_2,V\).

Finally give \(P_1+R_2,P_2,V\) to agents~\(1\), \(i\), and \(j\), respectively.
Agent~\(1\) covers \(P_2\) on deletion and \(V\) in full.
Agent~\(i\) covers \(P_1+R_2\) on deletion by the last displayed
bound and \(V\) in full. Agent~\(j\) covers \(P_2\) on deletion
since \(v_j(V)>v\). She also covers \(P_1+R_2\) in full since
\(v_j(R_2)\le v_j(R_1)<v_j(h)\) and \(v_j(P_1+h)<f_j\).
This complete feasible allocation is the final contradiction.
\end{proof}

\subsubsection{Removing the realization hypothesis}\label{s:end}

\begin{proof}[Proof of Lemma~\ref{lem:marks}(i)]
Fix a numerical split as in \eqref{s:pair}.
If agent~\(3\) reaches her floor on either \(P_2\) or \(P_1\), she can
take a favorite of those two bundles.  As explained at the start
of Section~\ref{s:chapter}, Lemma~\ref{core:unused}(i) then gives the
local hypotheses with \(P_2\) shared by agents~\(2\) and \(3\).  In particular
\[
 v_i(P_1)<d_i=\max\{f_i,\tau_i(P_2)\}\qquad (i\in\{2,3\}).
\]
In a realized split with this shared bundle, Lemma~\ref{s:deletions}
would give \eqref{s:dominance}, which is impossible by
Proposition~\ref{s:nonexist}.  This holds in either naming of the two
endpoints, with the corresponding margin in \eqref{s:pair}.

Suppose first that agent~\(3\) at \(S+h\) covers \(P_2\) on deletion.
She also covers \(P_1\) in full since \(v_3(S+h)>d_3\).
For the other two agents we have
\[
 \tau_i(S+h)=\max\{v_i(S),f_i+v_i(h)\}\qquad(i\in\{1,2\}),
\]
so \(P_1,P_2,S+h\) in the order \(1,2,3\) give the excluded realization.
Here all holders prefer their own bundles to \(T\).

Suppose instead that agent~\(3\) at \(S+h\) strongly envies \(P_2\) but
agent~\(2\) there covers \(P_2\) on deletion.  Then
\[
 v_3(P_2)>\tau_3(P_2)>v_3(S+h)>\max\{v_3(S),f_3+v_3(h)\}.
\]
Thus agent~\(3\) can hold \(P_2\) with the required margin, while
\(v_2(S+h)>d_2>v_2(P_1)\).  This gives the same excluded realization
after exchanging the endpoint names.

The only remaining possibility is
\(\tau_i(P_2)>v_i(S+h)\) for both \(i\in\{2,3\}\).  In particular
\(s_i>f_i+v_i(h)\) and \(d_i=\tau_i(P_2)>v_i(S)\) for each endpoint.
Apply Lemma~\ref{s:cross} in both orders. Since each endpoint values
some deletion of \(P_2\) above her floor, the lemma forces
\(\tau_i(F)<d_i\) for both \(i\in\{2,3\}\). These are exactly
\eqref{s:dominance}, so Proposition~\ref{s:nonexist} again gives a
contradiction.  Hence \(v_3(P_2),v_3(P_1)<f_3\), as claimed.
\end{proof}

\subsection{The two cross values}\label{core:crosschapter}

We now turn to Lemma~\ref{lem:marks}(ii). Keep \(S,T\) and
the active helper~\(1\) fixed, and consider an arbitrary mark
with either inactive helper as agent~\(2\).
By Lemma~\ref{lem:marks}(i), the remaining
helper values both \(P_1\) and \(P_2\) below her floor. Since
\(v_2(P_2)>f_2+v_2(h)>v_2(T+h)\), the omission property at \(h\)
forces agent~\(1\) to strongly envy \(T+h\). Thus
\begin{equation}\label{h:third}
 v_3(P_2),v_3(P_1)<f_3,\qquad v_2(P_2)>v_2(T+h),\qquad \tau_1(T+h)>v_1(P_1).
\end{equation}
Suppose agent~\(2\) meets her floor with \(P_1\). We want to
show that agent~\(1\) then meets hers with \(P_2\). Consider
giving \(h\) to either holder. If the other holder still covered
the enlarged bundle on deletion, we would have a support.
By \eqref{h:third}, the deletion that agent~\(3\) prefers to
\(S\) would have to come from the enlarged bundle and retain
\(h\). We use this observation to rule out both supports.

\begin{proposition}\label{core:cross}
At every mark, \(v_2(P_1)>f_2\) implies
\begin{equation}\label{core:rejectboth}
          \tau_1(P_2+h)>v_1(P_1),\qquad \tau_2(P_1+h)>v_2(P_2).
\end{equation}
In particular \(v_1(P_2)>f_1\) in this case.
\end{proposition}

The first inequality in \eqref{core:rejectboth} suffices for
this direction of Lemma~\ref{lem:marks}(ii). We will use the
second in Section~\ref{core:oppchapter} in its contrapositive
form. At any mark where agent~\(2\) covers \(P_1+h\) on
deletion, we must have \(v_2(P_1)<f_2\). This will let us
check a cross value after changing the spare good.
Section~\ref{core:highchapter} uses both inequalities.

Assume \(v_2(P_1)>f_2\) throughout this subsection. Unless otherwise
specified, we list bundles in the order of agents~\(1,2,3\).
By \eqref{h:third}, we can choose \(\widehat S\subseteq T+h\)
minimal with \(v_1(\widehat S)>v_1(P_1)\). Every such choice satisfies
\begin{equation}\label{core:triggerlow}
 \widehat S=T-Z+h,\quad \varnothing\ne Z\subsetneq T,\qquad
 v_3(\widehat S)<f_3,\qquad v_1(Z)<\min\{v_1(h),v_1(T)-f_1\}.
\end{equation}
Indeed, \(\widehat S\) contains \(h\) since \(v_1(P_1)>v_1(T)\),
contains at least one good of \(T\) since \(v_1(P_1)>v_1(h)\),
and is a proper subset of \(T+h\) by \eqref{h:third}.
The two bounds on \(v_1(Z)\)
follow from \(v_1(P_1)>\max\{v_1(T),f_1+v_1(h)\}\). If \(v_3(\widehat S)>f_3\),
then \(P_1,P_2,\widehat S\) is feasible by minimality, \eqref{eqn:numerical}
and \eqref{h:third}. But agent~\(1\) envies \(\widehat S\), and
agent~\(2\) must also envy someone by Observation~\ref{c:noenvy},
since \(v_2(P_1)>f_2\). This contradicts Lemma~\ref{c:oneedge}
and proves \eqref{core:triggerlow}.

\subsubsection{Sharing the first bundle after a replacement}

Replacing a cheapest good of \(P_2\) for agent~\(3\) by \(h\)
may allow her to meet her floor. We will use the following
restriction on the possible holders of \(P_1\) twice.

\begin{lemma}\label{core:qshare}
Let \(p\) be cheapest for agent~\(3\) in \(P_2\), and put
\(J=P_2-p+h\). If \(v_3(J)>f_3\), then agents~\(1\) and \(2\) cannot
both take \(P_1\) opposite agent~\(3\) at \(J\).
\end{lemma}

\begin{proof}
Suppose both can take \(P_1\). Then \(v_3(p)<v_3(h)\) by
\(v_3(P_2)<f_3\), so agent~\(3\) values \(p\) less than every good
of \(J\). Set \(d_i=\max\{f_i,\tau_i(P_1)\}\) for \(i=1,2\).
Since \(v_3(P_1)<f_3\), agent~\(3\) can take \(J\). Applying
Lemmas~\ref{core:unused}(i) and~\ref{c:sharedtotals} to \(P_1,J\)
with \(p\) unused gives
\begin{equation}\label{core:qbounds}
\begin{aligned}
 \tau_3(T+p)&>v_3(J),& v_3(P_2+T+h)&>2v_3(J),\\
 v_i(J)&<d_i,& v_i(P_2+T+h)&<2d_i\quad (i=1,2).
\end{aligned}
\end{equation}
Here \(d_i<v_i(P_1)\). In particular \(v_1(P_2)<v_1(P_1)\) since
\(v_1(T+h)>v_1(P_1)\).

First, \(v_1(p)<v_1(h)\). Otherwise choose \(\widehat S\) as in
\eqref{core:triggerlow}. Agent~\(1\) prefers \(\widehat S-h+p\)
to \(P_1\), while agent~\(3\) values it below \(f_3\).
Choose \(W\subseteq\widehat S-h+p\) minimal such that
\(v_i(W)>v_i(P_1)\) for some \(i\in\{1,2\}\).
Give \(W\) to such an agent~\(i\), \(P_1\) to the other endpoint,
and \(J\) to agent~\(3\). By minimality, the holder of \(P_1\)
covers \(W\) on deletion. Both endpoints prefer \(P_1\) to \(J\)
by \eqref{core:qbounds}, and agent~\(3\) values both other bundles
below her floor. Thus the allocation is feasible and agent~\(i\)
witnesses toward \(P_1\), a contradiction.

\smallskip
\noindent\emph{Balancing the remaining goods for agent~\(3\).}
By \eqref{core:qbounds}, \(v_3(J)<\tau_3(T+p)\), and the gap
\(v_3(T+p)-v_3(J)\) is below \(v_3(p)\) since \(v_3(T)<f_3<v_3(J)\).
Since agent~\(3\) values every good of \(J\) more than \(p\),
we can balance \(J,T+p\) for her by moving goods only from \(T\).
Indeed, Lemma~\ref{core:fixedcut} applied to \(J,\{p\},T\) gives
\[
        L=J+Z,\qquad \widehat T=T'+p,\qquad T'=T-Z,\qquad
        0<v_3(Z)<v_3(p).
\]
Here \(Z\) denotes the goods moved in this partition.
Agent~\(3\) prefers both bundles to \(J\), so each is worth more
than \(f_3\) to her. With agents~\(1\) and \(2\) as endpoints,
\(J\subseteq L\) is compatible with \(P_1\) by \eqref{core:qbounds}
and \(v_3(P_1)<f_3\).
Applying Lemma~\ref{c:comparison} to \(L,\widehat T\) in both
directions gives
\begin{equation}\label{core:qbalanced}
                       v_i(L),v_i(\widehat T)<d_i\qquad(i=1,2).
\end{equation}

Now exchange \(h\) in \(L\) for \(p\) in \(\widehat T\), giving
the complete allocation \(P_1,P_2+Z,T'+h\).
Agent~\(3\) covers \(P_1\) in full, and
\[
          \tau_3(P_2+Z)\le\tau_3(L)<v_3(\widehat T)<v_3(T'+h)
\]
by balance and \(v_3(p)<v_3(h)\).
Agent~\(2\) covers \(P_1\) on deletion and \(T'+h\) in full.
Since \(v_1(p)<v_1(h)\), we also have
\(v_1(P_2+Z)<v_1(L)<v_1(P_1)\).
Since no complete feasible allocation exists, agent~\(1\) must
strongly envy \(T'+h\). Thus \(\tau_1(T'+h)>v_1(P_1)\), which
implies \(v_1(T')>f_1\).
Take \(q\) cheapest in \(P_1\) for agent~\(1\) and put \(P_{1,0}=P_1-q\).
By \eqref{core:qbalanced}, \(d_1>v_1(\widehat T)>f_1\), so
\begin{equation}\label{core:q0}
      v_1(P_{1,0})=d_1>v_1(T'+p)>f_1,\qquad v_1(h)>v_1(p+q).
\end{equation}
The last inequality follows by \(v_1(T'+h)>v_1(P_{1,0}+q)\).

We claim
\begin{equation}\label{core:q0b}
                       v_2(P_{1,0}),v_2(L),v_2(\widehat T)<f_2 .
\end{equation}
If \(v_2(P_{1,0})>f_2\) and \(v_2(P_{1,0})>\tau_2(J)\), then
agents~\(2\) and \(3\) holding \(P_{1,0},J\) satisfy mutual EFX
and both prefer their bundles to \(T\). With \(p,q\) unused,
Lemma~\ref{core:unused}(ii) contradicts \(v_1(P_{1,0})>f_1\).
Thus \(v_2(P_{1,0})>f_2\)
would give \(v_2(L)\ge v_2(J)>v_2(P_{1,0})\). So any failure of
\eqref{core:q0b} implies
\(\max\{v_2(L),v_2(\widehat T)\}>\max\{f_2,v_2(P_{1,0})\}\).
In that case, give agent~\(2\) her preferred bundle among
\(L,\widehat T\), agent~\(3\) the other, and agent~\(1\) the
bundle \(P_{1,0}\). Agent~\(3\) covers agent~\(2\)'s bundle on
deletion by balance, and she covers \(P_{1,0}\) in full since
\(v_3(P_1)<f_3<v_3(J)<\min\{v_3(L),v_3(\widehat T)\}\).
By \eqref{core:qbalanced} and \eqref{core:q0}, agent~\(1\)
envies nobody but values \(\widehat T\) above her floor,
contrary to Observation~\ref{c:noenvy}.
This proves \eqref{core:q0b}.

\smallskip
\noindent\emph{Exchanging goods in the two bundles.}
Put
\[
               G=P_{1,0}+h,\qquad E=P_2-p+q,\qquad I=T'+q .
\]
Then \(v_1(G)>v_1(P_1)+v_1(p)\) by \eqref{core:q0},
\(v_2(G)<f_2+v_2(h)<v_2(P_2)\) by \eqref{core:q0b},
\(v_1(I)<v_1(G)\) and \(v_1(E+Z)<v_1(L)<v_1(P_{1,0})\).
Whenever \(v_3(q)<v_3(h)\), we have
\(\tau_3(E+Z)\le\tau_3(L)<v_3(\widehat T)\), and we claim
\begin{equation}\label{core:qextra}
 v_2(E+Z)<f_2,\qquad v_2(q+Z)<v_2(p),\qquad v_2(T+q)<v_2(\widehat T)<f_2 .
\end{equation}
If \(v_2(E+Z)>f_2\), the partial triple \(P_{1,0},E+Z,\widehat T\)
is feasible. In fact agent~\(2\) covers \(P_{1,0},\widehat T\) in full by
\eqref{core:q0b}, and agent~\(3\) covers \(P_{1,0}\) in full and
\(E+Z\) on deletion. But agent~\(1\) again envies nobody and
values \(\widehat T\) above her floor. This gives the first inequality, and the
others follow by subtraction using \(v_2(P_2)>f_2\).

Suppose first that \(v_3(q)>v_3(p)\). Then replacing \(p\) in
\(\widehat T\) by \(q\) improves the bundle for agent~\(3\).
To give her the resulting bundle \(I\), we first show that
\(v_2(I)<v_2(P_2+Z)\).
If \(v_2(q)<v_2(p)\), then \(v_2(I)<v_2(\widehat T)<f_2\).
If \(v_2(q)>v_2(p)\), then agents~\(1\) and \(2\) holding \(G,E\)
meet their floors and do not envy each other, since
\(v_1(E)<v_1(G)\) and \(v_2(E)>v_2(P_2)>v_2(G)\).
Also \(v_1(G)>v_1(T+p)\). The omission property at \(p\) forces
\[
            v_2(E)<v_2(T+p)=v_2(\widehat T)+v_2(Z)<f_2+v_2(Z).
\]
Thus \(v_2(q)-v_2(p)<v_2(Z)\) and \(v_2(I)<f_2+v_2(Z)\), as required.
In the complete allocation \(G,P_2+Z,I\), agents~\(1\) and \(2\)
both meet their floors and envy nobody, since also
\(v_1(P_2+Z)<v_1(L)<v_1(P_{1,0})\).
As \(v_3(I)>v_3(\widehat T)>\tau_3(P_2+Z)\), agent~\(3\) must
strongly envy \(G\). Hence \(\tau_3(G)>v_3(I)>f_3\), forcing \(v_3(q)<v_3(h)\) since
\(v_3(P_1)<f_3\). By \eqref{core:qextra}, agent~\(2\) at \(P_2\) covers
\(G\) and \(T+q\) in full. By the omission property at \(q\),
agent~\(1\) at \(G\) must strongly envy \(T+q\).
Thus agents~\(1\) and \(3\) each meet their floor on either of
\(G,T+q\) and prefer both bundles to \(P_2\). For agent~\(1\) use
\(v_1(G)>v_1(P_1)>v_1(P_2)\), and for agent~\(3\) use \(v_3(T+q)\ge v_3(I)>f_3\)
and \(v_3(G)>f_3>v_3(P_2)\). This violates Lemma~\ref{core:cut}
with agent~\(2\) fixed at \(P_2\).

It remains to consider \(v_3(q)<v_3(p)\). Since \(v_3(p)<v_3(h)\),
\eqref{core:qextra} again holds. As before, agent~\(1\) at \(G\)
must strongly envy \(T+q\).
Since \(q\) is worth less to agent~\(1\) than every good of \(G\),
\[
              v_1(T)>v_1(G)-v_1(q)>\tau_1(G)\ge v_1(P_{1,0}).
\]
Moreover \eqref{core:qbounds} gives
\[
 v_1(P_2+q)<2v_1(P_{1,0})-v_1(T)-v_1(h)+v_1(q)<v_1(T).
\]
Thus \(G,P_2+q\) form a support for agents~\(1\) and \(2\).
The support bound \eqref{eqn:support} gives
\(\tau_3(G)>v_3(S)\), since \(\tau_3(P_2+q)=v_3(P_2)<f_3\).
We can therefore replace agent~\(1\) by agent~\(3\) at \(G\)
and still have a support. But agent~\(1\) with \(T\) covers
both bundles on deletion, contradicting the same bound.
\end{proof}

\subsubsection{Sharing the replacement}

\begin{lemma}\label{core:jshare}
At every mark with \(v_2(P_1)>f_2\), we have
\(\tau_1(P_2+h)>v_1(P_1)\) and \(v_1(P_2)>f_1\).
\end{lemma}
\begin{proof}
Suppose \(\tau_1(P_2+h)<v_1(P_1)\). Then \(P_1,P_2+h\)
form a support for agents~\(1\) and \(2\).
Since \(v_3(P_1)<f_3\), the support bound gives \(\tau_3(P_2+h)>v_3(S)\).
Let \(p\) be cheapest for agent~\(3\) in \(P_2\). Then
\[
 J=P_2-p+h,\qquad v_3(J)>v_3(S),\qquad v_3(p)<v_3(h)
\]
because \(v_3(P_2)<f_3\). Agent~\(1\) at \(P_1\) covers \(J\)
in full. By Lemma~\ref{core:qshare} agent~\(2\) cannot
take \(P_1\) against \(J\). Hence \(\tau_2(J)>v_2(P_1)>f_2\),
so agents~\(2\) and \(3\) can both take \(J\) opposite agent~\(1\) at \(P_1\),
with spare \(p\).

We have \(\tau_3(J)<f_3\). Otherwise give agent~\(1\) the bundle \(P_1\)
and agent~\(3\) her most valuable deletion of \(J\). With \(p\) and
the deleted good unused, Lemma~\ref{core:unused}(ii) contradicts
\(v_2(P_1)>f_2\).

Apply Lemma~\ref{main:endpointcheck} with \(J\) as the shared bundle,
\(F=P_1+p\), and \(d_2=\tau_2(J),\ d_3=f_3\).
Its hypotheses hold since \(v_1(P_1)>v_1(T)\) and both inactive
helpers can take \(J\) against \(P_1\).
By \eqref{s:capbounds}, \(v_3(J)>\tau_3(F)>v_3(S)\).
Since \(v_3(P_1)<f_3\), a most valuable deletion of \(F\) for
agent~\(3\) must retain \(p\). Thus if \(q\) is cheapest for her
in \(P_1\), then \(v_3(q)<v_3(p)\). Applying \eqref{s:sidecaps}
to \(H=F-q\) with \((i,j)=(3,2)\) gives
\begin{equation}\label{core:j1}
 \begin{gathered}
 I=P_1-q+p,\qquad v_3(J)>v_3(I)>v_3(S),\\
 v_1(I),v_1(J)<f_1,\qquad v_2(I)<f_2 .
 \end{gathered}
\end{equation}
Since \(v_2(I)<f_2<v_2(P_1)\), we have \(v_2(q)>v_2(p)\).

Choose \(\widehat S=T-Z+h\) as in \eqref{core:triggerlow}.
We can add the goods of \(Z\) to \(I\) while keeping it below
the floors of agents~\(1\) and \(2\). Indeed, \(v_1(T-Z)>f_1\),
\(I\subsetneq F=P_1+p\), and \(v_3(I)>d_3\). Thus
Lemma~\ref{main:addfromT} at the shared bundle \(J\), with
\(H=I\) and \(i=3\), gives
\begin{equation}\label{core:j2}
              v_3(I+Z)<v_3(J),\qquad v_1(I+Z)<f_1,\qquad v_2(I+Z)<f_2.
\end{equation}
Consequently
\begin{align}
 v_3(T+p)&=v_3(\widehat S)+v_3(Z)+v_3(p)-v_3(h)\notag\\
       &<f_3+v_3(J)-v_3(I)+v_3(p)-v_3(h)
        =f_3+v_3(P_2)-v_3(I)<f_3 .\label{core:j3}
\end{align}

Write \(E=P_2-p+q\) and consider the complete allocation
\(\widehat S,E,I+Z\).
Agent~\(2\) prefers \(E\) to \(P_2\) and covers \(\widehat S,I+Z\) in
full by \eqref{h:third} and \eqref{core:j2}. Agent~\(3\)
covers \(\widehat S,E\) in full by \eqref{core:triggerlow} and
\(v_3(E)<v_3(P_2)<f_3\).
Agent~\(1\) covers \(I+Z\) in full, so \(\tau_1(E)>v_1(\widehat S)\).
The deletion of \(E\) she prefers to \(\widehat S\) cannot remove \(q\) since
\(v_1(P_2-p)\le\tau_1(P_2)<v_1(P_1)\). Thus for some \(u\in P_2-p\),
\[
                    v_1(E-u)>v_1(\widehat S)>v_1(P_1),\qquad v_1(u)<v_1(q).
\]
Put \(L=P_1-q+u\). We have \(v_3(L)>v_3(I)>f_3\) since \(v_3(u)>v_3(p)\),
and \(v_1(L)<v_1(P_1)\). Hence agents~\(1\) and \(3\) at \(E-u,L\) satisfy
Lemma~\ref{core:unused}(ii), using \(v_3(E-u)<f_3\) and unused \(p,h\).
It gives \(v_2(L)<f_2\), so \(v_2(u)<v_2(q)\).

Finally, agents~\(1\) and \(2\) can both take \(E-u+h=J-u+q\)
against agent~\(3\) at \(L\), with \(p\) unused.
Indeed, agent~\(1\) prefers it to \(P_1\) and agent~\(2\) prefers it to
\(J\). For agent~\(3\), the cheapest good of \(J-u+q\) is \(q\),
so \(\tau_3(J-u+q)=v_3(J-u)<f_3\). Lemma~\ref{core:unused}(i)
requires agent~\(3\) at \(L\) to strongly envy \(T+p\), contradicting
\eqref{core:j3}.

Thus \(\tau_1(P_2+h)>v_1(P_1)\). Since \(v_1(P_2+h)>v_1(P_1)>f_1+v_1(h)\),
we also have \(v_1(P_2)>f_1\).
\end{proof}

\subsubsection{If the second holder covers \texorpdfstring{\(P_1+h\)}{P1+h} on deletion}

Lemma~\ref{core:jshare} settles the case in which \(h\) is
added to \(P_2\). We now add it to \(P_1\) and suppose that
agent~\(2\) still covers the enlarged bundle on deletion. Thus
\begin{equation}\label{core:acceptB}
                    v_2(P_1)>f_2,\qquad v_2(P_2)>\tau_2(P_1+h).
\end{equation}
We first show that replacing a good of \(P_1\) by \(h\) produces
a shared bundle. To rule out a similar replacement in \(P_2\),
we will maximize \(v_1(P_1)\) with \(P_2\) and the holders fixed.
This choice is local to the proof of Lemma~\ref{core:bothu}.

\begin{lemma}\label{core:baseJ}
Let \(t\) be cheapest in \(P_1\) for agent~\(3\), and \(J=P_1-t+h\).
Under \eqref{core:acceptB} the bundle \(J\) is shared by agents~\(1\) and \(3\)
against agent~\(2\) at \(P_2\), with spare \(t\), and
\begin{equation}\label{core:basej}
\begin{gathered}
 v_3(J)>v_3(S),\quad v_3(t)<v_3(h),\quad \tau_3(J)<f_3,\\
 v_2(P_2)>v_2(P_1),\quad \tau_2(T+t)>v_2(P_2),\quad v_2(t)>v_2(h),
 \quad \tau_2(J),\tau_2(P_2)<f_2,\\
             d=\tau_1(J)>v_1(P_2)>f_1,\qquad v_1(P_2+T+t)<2d .
\end{gathered}
\end{equation}
\end{lemma}
\begin{proof}
The support \(P_1+h,P_2\) forces \(v_3(J)>v_3(S)\) and \(v_3(t)<v_3(h)\)
since \(v_3(P_1),v_3(P_2)<f_3\). Also \(v_2(P_2)>\tau_2(P_1+h)\ge v_2(P_1),v_2(J)\).
Thus agents~\(2\) and \(3\) can take \(P_2,J\), respectively, leaving \(t\).
By Lemma~\ref{core:jshare}, \(v_1(P_2)>f_1\), so agent~\(1\) can take
her preferred bundle among \(P_2,J\). If she could take \(P_2\),
then \(P_2\) would be shared, and Lemma~\ref{c:sharedtotals} would give
\[
              v_1(P_1+T+h)<2\max\{f_1,\tau_1(P_2)\}<2v_1(P_1),
\]
impossible by \eqref{h:third}. Therefore \(\tau_1(J)>v_1(P_2)\).
Thus \(J\) is shared. Lemma~\ref{c:sharedtotals} gives the bound on
\(v_1(P_2+T+t)\) in \eqref{core:basej}, and Lemma~\ref{core:unused}(i)
gives \(\tau_2(T+t)>v_2(P_2)\), so
\(v_2(t)>v_2(P_2)-v_2(T)>v_2(h)\). Since \(t\) is not cheapest for
agent~\(2\) in \(P_1+h\),
\[
             \tau_2(J)=\tau_2(P_1+h)-v_2(t)<v_2(T)<f_2 .
\]

If \(\tau_3(J)>f_3\), give agent~\(2\) the bundle \(P_2\) and agent~\(3\)
her most valuable deletion of \(J\). They prefer their bundles
to \(T\) and cover one another in full, with two unused
goods, contradicting Lemma~\ref{core:unused}(ii) since \(v_1(P_2)>f_1\).
Likewise, if \(\tau_2(P_2)>f_2\), use agent~\(3\) at \(J\) and agent~\(2\)
at her most valuable deletion of \(P_2\). This time agent~\(2\) covers
\(J\) on deletion by \(\tau_2(J)<f_2\), while \(v_3(P_2)<f_3\)
and \(v_1(J)>f_1\). This proves \eqref{core:basej}.
\end{proof}

\begin{lemma}\label{core:bothu}
At any mark satisfying \eqref{core:acceptB},
\(\tau_3(P_2+h)<f_3\).
\end{lemma}
\begin{proof}
Suppose that \(\tau_3(P_2+h)>f_3\) at some mark satisfying
\eqref{core:acceptB}. Fix \(P_2\)
and the labels, and maximize \(v_1(P_1)\) among marks satisfying
\eqref{core:acceptB} and \(\tau_3(P_2+h)>f_3\) with this \(P_2\).
Use \(t,J\) from Lemma~\ref{core:baseJ} and let \(p\) be
cheapest in \(P_2\) for agent~\(3\). Then
\[
           U=P_2-p+h,\qquad v_3(U)>f_3,\qquad v_3(p)<v_3(h).
\]
By \eqref{core:basej}, each good of \(P_2\) is worth more to
agent~\(2\) than \(v_2(P_2)-f_2>v_2(h)\). Thus
\(\tau_2(U)=v_2(P_2-p)<f_2\).
In particular, agents~\(2\) and \(3\) can take \(P_1,U\), respectively,
leaving \(p\) unused.
By Lemma~\ref{core:qshare}, agent~\(1\) cannot take \(P_1\) against
\(U\), so \(\tau_1(U)>v_1(P_1)\), and agents~\(1\) and \(3\) share \(U\).
It follows that
\begin{equation}\label{core:baseu}
  \tau_1(U)>v_1(P_1),\qquad \tau_2(T+p)>v_2(P_1),\qquad
  \tau_3(U)<f_3,\qquad \tau_2(P_1)<f_2 .
\end{equation}
Here the second inequality follows by Lemma~\ref{core:unused}(i).
For the third, suppose some deletion of \(U\) is worth more than
\(f_3\) to agent~\(3\). Give it to her and \(P_1\) to agent~\(2\).
With \(p\) and the deleted good unused, Lemma~\ref{core:unused}(ii)
would imply \(v_1(P_1)<f_1\). Similarly, if a deletion of \(P_1\)
were worth more than \(f_2\) to agent~\(2\), she could receive it
opposite agent~\(3\) at \(U\), since \(\tau_2(U)<f_2\).
The same lemma would imply \(v_1(U)<f_1\), again a contradiction.

Take \(W_t\subseteq T+t\) minimal for \(v_2(W_t)>v_2(P_2)\) and
\(W_p\subseteq T+p\) minimal for \(v_2(W_p)>v_2(P_1)\).
We have
\begin{equation}\label{core:smallw}
\begin{aligned}
               v_1(W_t)&<\tau_1(J),& v_3(W_t)&<f_3,\\
               v_1(W_p)&<\tau_1(U),& v_3(W_p)&<f_3.
\end{aligned}
\end{equation}
Indeed, at \(J\) shared by agents~\(1\) and \(3\), apply Lemma~\ref{core:light}(ii)
with light bundle \(P_2\). Its lightness follows from
\(\tau_1(J)>v_1(P_2)\) and \(v_3(P_2)<f_3\). Both \(P_2,W_t\) reach
\(f_2=\max\{f_2,\tau_2(J)\}\), and \(v_2(P_2)\ge\tau_2(W_t)\)
by minimality. For the second line apply the same argument
at \(U\) with light bundle \(P_1\).

\smallskip
\noindent\emph{Two supports.}
Let \(z,w\) be cheapest for agent~\(1\) in \(P_1+h,P_2+h\),
respectively, and put \(Q_0=(P_1+h)-z,\ L=(P_2+h)-w\).
Restoring \(t\) to \(J\) and then deleting a cheapest good for
agent~\(1\) leaves her at least as much value as deleting a cheapest
good of \(J\) before restoring \(t\). The same holds for \(p,U\). Thus
\begin{equation}\label{core:bothcuts}
 \begin{aligned}
 v_1(Q_0)&\ge\tau_1(J)+v_1(t)>v_1(P_2+t),\\
 v_1(L)&\ge\tau_1(U)+v_1(p)>v_1(P_1+p).
 \end{aligned}
\end{equation}
In fact \(z,w\ne h\). If \(z=h\), then
\(v_1(P_1-t)=\tau_1(J)>v_1(P_2)\) and \(v_1(t)\ge v_1(h)\), giving
\(v_1(P_2+h)<v_1(P_1)\) contrary to Lemma~\ref{core:jshare}.
If \(w=h\), then \(v_1(P_2-p)=\tau_1(U)>v_1(P_1)\), contrary to
\eqref{eqn:numerical}.

Agent~\(3\) values \(t\) no more than \(z\) and \(p\) no more than
\(w\). Thus passing from \(J\) to \(Q_0\) and from \(U\) to \(L\)
cannot increase her maximum deletion values. In particular,
\(\tau_3(Q_0),\tau_3(L)<f_3\). Now
\[
                     Q_0,P_2+z\qquad\text{and}\qquad L,P_1+w
\]
are supports for agents~\(1\) and \(2\). For agent~\(1\) use \eqref{core:bothcuts},
\(v_1(z)\le v_1(t)\), \(v_1(w)\le v_1(p)\), and \(v_1(Q_0)>v_1(P_1)>v_1(T)\).
For agent~\(2\) use \(\tau_2(Q_0)\le\tau_2(P_1+h)<v_2(P_2)\) and
\(\tau_2(L)=v_2(P_2-w)<f_2<v_2(P_1)\).
Since \(\tau_3(Q_0),\tau_3(L)<f_3\), the support bound forces
agent~\(3\) to value a deletion of each of \(P_2+z,P_1+w\)
above \(v_3(S)\). With \(V=P_2-p+z\) and \(\widehat T=P_1-t+w\), this gives
\begin{equation}\label{core:vt}
               v_3(V),v_3(\widehat T)>v_3(S),\qquad v_3(z)>v_3(p),\quad v_3(w)>v_3(t).
\end{equation}
Indeed, \(v_3(P_2),v_3(P_1)<f_3\), so the best deletions for
agent~\(3\) must retain the added goods \(z,w\), respectively.

We next claim \(v_2(z)>v_2(h)\). Otherwise \(Q_0,P_2\) with
spare \(z\) is a new mark. Indeed, \(v_1(Q_0)>v_1(P_1)\)
and \(v_1(z)<v_1(h)\), while \(v_2(P_2)>f_2+v_2(z)\) and
\(v_2(P_2)>\tau_2(Q_0)\). The new mark still satisfies
\eqref{core:acceptB} since \(v_2(Q_0)>v_2(P_1)>f_2\) and
\(Q_0+z=P_1+h\). Also \(\tau_3(P_2+z)\ge v_3(V)>f_3\).
This contradicts maximality of \(v_1(P_1)\) at fixed \(P_2\).
Hence by replacement
\begin{equation}\label{core:klu}
                  \tau_2(Q_0)\le\tau_2(P_1)<f_2,\qquad \tau_2(L)<f_2 .
\end{equation}

\smallskip
\noindent\emph{Crossed assignments.}
We next show that \(v_1(Q_0)<v_1(T+p)\). Suppose instead that
\(v_1(Q_0)>v_1(T+p)\).
Since \(v_1(V)<v_1(P_2+t)<v_1(Q_0)\), if \(v_2(V)>f_2\) then
agents~\(2\) and \(3\) share \(V\) against agent~\(1\) at \(Q_0\), by
\eqref{core:klu} and \(\tau_3(Q_0)<f_3\). Lemma~\ref{core:unused}(i)
would force agent~\(1\) to strongly envy \(T+p\), a contradiction.
If \(v_2(V)<f_2\), consider \(Q_0,W_p,V\). Agent~\(2\) covers
\(Q_0\) on deletion and \(V\) in full, while agent~\(3\) covers
\(Q_0\) on deletion and \(W_p\) in full. Agent~\(1\) prefers
\(Q_0\) to both other bundles since \(W_p\subseteq T+p\) and
\(v_1(V)<v_1(Q_0)\). Yet she values \(V\) above \(f_1\), since
\(v_1(P_2-p)=v_1(U)-v_1(h)>v_1(P_1)-v_1(h)>f_1\).
This contradicts Observation~\ref{c:noenvy}.

Combining the bounds we get
\[
         v_1(P_2+t)<v_1(Q_0)<v_1(T+p)<v_1(P_1+p)<v_1(L).
\]
Thus \(v_1(t)<v_1(h)\) by \(L=P_2-w+h\), so \(v_1(\widehat T)>f_1\).
We also have \(v_1(L)>v_1(\widehat T)\) since \(v_1(w)\le v_1(p)\), and
\(v_1(L)>v_1(W_t)\) by \eqref{core:smallw} and \eqref{core:bothcuts}.
If \(v_2(\widehat T)<f_2\), then \(L,W_t,\widehat T\) is feasible.
Indeed, agents~\(2\) and \(3\) cover \(L\) on deletion by
\eqref{core:klu} and \(\tau_3(L)<f_3\), and they meet their
floors and cover one another in full by the choice of \(W_t\),
\eqref{core:smallw} and \eqref{core:vt}. But agent~\(1\) again
envies nobody and values \(\widehat T\) above her floor.
So \(v_2(\widehat T)>f_2\), and agents~\(2\) and \(3\) share
\(\widehat T\) against agent~\(1\) at \(L\) with spare \(t\).
By Lemma~\ref{core:unused}(i), \(v_1(T+t)>v_1(L)>v_1(T+p)\),
so \(v_1(t)>v_1(p)\).

If \(w=p\), then \(L=U\), and
\(\tau_3(\widehat T)\le\tau_3(J)<f_3\) since \(v_3(p)<v_3(h)\).
Thus agent~\(3\) can also take \(L\) against \(\widehat T\). Both
bundles would be shared with \(t\) unused, contrary to Lemma~\ref{core:unused}(i).
Otherwise \(v_1(w)<v_1(p)<v_1(t)\). Put \(G=L-p=U-w\).
Then \(v_1(G)=\tau_1(U)>v_1(P_1)\), so agent~\(1\) prefers \(G+t\)
to \(T+p\) and to \(\widehat T\), since \(v_1(\widehat T)<v_1(P_1)\).
Also \(\tau_3(G+t)\le\tau_3(U)<f_3\) by \(v_3(t)<v_3(w)\).
Hence agent~\(3\) can take \(\widehat T\) against \(G+t\).

If \(v_2(t)<v_2(w)\) then
\[
                \tau_2(G+t)=v_2(P_2-p-w+t)<v_2(P_2-p)<f_2
\]
since \(h\) is cheapest for agent~\(2\) in \(G+t\) by
\eqref{core:basej} and the bounds on the goods of \(P_2\).
This makes \(\widehat T\) shared against agent~\(1\) at \(G+t\), though
agent~\(1\) covers \(T+p\) in full, a contradiction.
If \(v_2(t)>v_2(w)\) then \(f_2<v_2(\widehat T)<v_2(P_1)\). It follows that
\[
 \tau_2(G+t)=v_2(P_2-p-w+t)<v_2(P_2-p)+v_2(P_1)-f_2<v_2(P_1).
\]
The allocation \(G+t,W_p,\widehat T\) is now feasible.
Indeed, \(v_2(W_p)>v_2(P_1)>v_2(\widehat T)\),
\(v_3(W_p)<f_3\), and \(v_1(G+t)>v_1(T+p)\ge v_1(W_p)\).
Agent~\(1\) witnesses toward her preferred bundle among
\(W_p,\widehat T\) since \(v_1(\widehat T)>f_1\).
This proves the lemma.
\end{proof}

\subsubsection{Why the second holder must strongly envy \texorpdfstring{\(P_1+h\)}{P1+h}}

\begin{proof}[Completion of the proof of Proposition~\ref{core:cross}]
Return to an arbitrary mark satisfying \eqref{core:acceptB}.
Use \(t,J,d\) of Lemma~\ref{core:baseJ}. By
Lemma~\ref{core:bothu} and \(v_3(t)<v_3(h)\),
\[
             \tau_3(P_2+t)\le\tau_3(P_2+h)<f_3,\qquad \tau_3(J)<f_3 .
\]
By the support bound, \(J,P_2+t\) cannot form a support for agents~\(1\) and \(2\).
Yet agent~\(2\) at \(P_2+t\) covers \(J\) in full and prefers her
bundle to \(T\). If \(v_1(P_2+t)<v_1(T)\), then \(v_1(t)<v_1(h)\)
by \(v_1(P_2+h)>v_1(P_1)>v_1(T)\), and
\(v_1(J)>v_1(P_1)>v_1(T)>v_1(P_2+t)\), making \(J,P_2+t\)
a support. Thus \(v_1(P_2+t)>v_1(T)\), and \(v_1(P_2+T+t)<2d\)
gives \(d>v_1(T)\). In particular, \(v_1(J)>v_1(T)\), so the
only way to avoid a support is to have \(\tau_1(P_2+t)>v_1(J)\).
Since \(v_1(P_2)<d<v_1(J)\), the best deletion of \(P_2+t\)
for agent~\(1\) retains \(t\). Let \(w\) be cheapest for her
in \(P_2\). Then
\[
           G=P_2-w+t,\qquad v_1(G)>v_1(J),\qquad d>v_1(T+w).
\]
The last inequality follows from \(2d>v_1(G)+v_1(T+w)\).

Put \(L=P_2-w+h\). Then
\begin{equation}\label{core:lastB}
        v_1(L)>\max\{v_1(P_1),d\},\qquad
        \tau_2(L)<f_2,\qquad v_3(L),v_3(G)<f_3 .
\end{equation}
Indeed if \(v_1(t)<v_1(h)\), we have \(v_1(w)<v_1(t)\)
by \(v_1(G)>v_1(P_2)\). Thus \(v_1(L)=\tau_1(P_2+h)>v_1(P_1)\)
and \(v_1(L)>v_1(G)>d\).
If \(v_1(t)>v_1(h)\) we have \(v_1(P_2)<d<v_1(J)<v_1(P_1)\), so
again \(v_1(w)<v_1(h)\), since \(\tau_1(P_2+h)>v_1(P_1)\)
by Lemma~\ref{core:jshare}. Hence \(v_1(L)>v_1(P_1)>d\).
For agent~\(2\), \(h\) is cheapest in \(L\) by \eqref{core:basej},
so \(\tau_2(L)=v_2(P_2-w)<f_2\). The bounds for agent~\(3\)
follow because \(L,G\) are deletions of \(P_2+h,P_2+t\), respectively.

Agents~\(1\) and \(3\) holding \(G,J\), respectively, leave \(w\)
unused and do not envy each other. Since agent~\(1\) covers
\(T+w\) in full, the omission property at \(w\) gives
\(\tau_3(T+w)>v_3(J)\). Take \(W\subseteq T+w\)
minimal with \(v_3(W)>v_3(J)\). We claim \(v_2(W)<f_2\).
Otherwise choose \(H\subseteq G\) minimal with \(v_1(H)>v_1(J)\).
Give agent~\(2\) her preferred bundle among \(W,H\). She meets
her floor and covers \(J\) on deletion since \(\tau_2(J)<f_2\).
If she receives \(W\), give \(H\) to agent~\(1\) and \(J\) to
agent~\(3\). If she receives \(H\), give \(W\) to agent~\(3\)
and \(J\) to agent~\(1\). In either case, the holder of \(J\)
covers agent~\(2\)'s bundle on deletion by minimality and the
other bundle in full by \(v_1(W)<d\) and \(v_3(H)<f_3\).
The same bounds show that the remaining agent prefers \(J\)
to agent~\(2\)'s bundle. She therefore witnesses toward \(J\),
a contradiction.

Finally, give agents~\(1,2,3\) the bundles \(L,P_1,W\), respectively.
Agent~\(2\) covers \(W\) in full and \(L\) on deletion by
\(v_2(P_1)>f_2>v_2(W)\) and \eqref{core:lastB}.
Agent~\(3\) covers both other bundles in full, as does agent~\(1\)
since \(v_1(W)<d\). Yet agent~\(1\) values \(P_1\) above her floor,
contrary to Observation~\ref{c:noenvy}. This excludes
\eqref{core:acceptB} and proves the second inequality in
\eqref{core:rejectboth}. Lemma~\ref{core:jshare} gives the first
inequality and the bound on \(v_1(P_2)\).
\end{proof}

\subsection{When just the first cross value is high}
\label{core:oppchapter}

Proposition~\ref{core:cross} rules out a mark at which only
agent~\(2\) values the other holder's bundle above her floor.
We now rule out the reverse situation. The two holders play
different roles here, since only agent~\(1\) is active.

\begin{proposition}\label{core:opposite}
Every mark satisfying \(v_2(P_1)<f_2\) satisfies \(v_1(P_2)<f_1\).
\end{proposition}

Suppose there is a counterexample. Among all marks with
\(v_1(P_2)>f_1\) and \(v_2(P_1)<f_2\), choose one maximizing
\(v_1(P_1)\), allowing either inactive helper to be the second
holder. We will use new marks in two ways. Lemma~\ref{lem:marks}(i)
applies to every new mark and bounds the missing helper's values.
To contradict maximality, an improvement for agent~\(1\) must
also preserve the two cross inequalities. In particular, if
agent~\(3\) replaces agent~\(2\) as the second holder, we must
check \(v_1(P_2')>f_1\) and \(v_3(P_1')<f_3\) for the new bundles.

\subsubsection{Two deletions of the first enlarged bundle}

Since \(v_2(P_1)<f_2\), adding \(h\) to \(P_1\) gives a support
for agents~\(1\) and \(2\). By Lemma~\ref{lem:marks}(i), agent~\(3\)
values both \(P_1\) and \(P_2\) below \(f_3\). The support bound
therefore forces her to prefer some deletion of \(P_1+h\) to \(S\),
and that deletion must retain \(h\). Let \(t\) be cheapest in
\(P_1\) for agent~\(3\) and put \(J=P_1-t+h\).

We will show that agents~\(1\) and \(3\) share \(J\) against
agent~\(2\) at \(P_2\). To compare \(J\) with \(P_2\) for
agent~\(1\), let \(e\) be her cheapest good in \(J\). Deleting
\(e\) from \(J\) gives her most valuable deletion \(G\), while
deleting \(e\) from \(P_1+h\) leaves \(Q_0\). Write
\begin{equation}\label{core:apletters}
\begin{gathered}
 G=J-e,\qquad Q_0=G+t,\qquad P_1+h=G+t+e,\\
 g=v_1(G)-v_1(P_2),\qquad x=v_1(G)-v_1(T),\\
 \varepsilon=v_1(e),\quad \xi=v_1(t),\quad \eta=v_1(h),
 \qquad \beta=v_2(P_2)-f_2 .
\end{gathered}
\end{equation}

\begin{lemma}\label{core:apstart}
The bundle \(J\) is shared by agents~\(1\) and \(3\) against agent~\(2\) at \(P_2\).
We have
\begin{equation}\label{core:apone}
\begin{gathered}
 v_3(J)>v_3(S),\qquad v_3(t)<v_3(h),\qquad \tau_3(J)<f_3,\\
 v_2(J)<f_2,\qquad \tau_2(P_2)<f_2,\qquad v_2(t)>\beta>v_2(h),\\
 g>0,\quad 2v_1(G)>v_1(P_2+T+t),\quad 2f_3>v_3(P_2+T+t),\\
                  v_1(J)>v_1(T),\qquad g>\xi-x .
\end{gathered}
\end{equation}
There is an inclusion-minimal subset \(W=T-Z+t\) of \(T+t\) with
\(v_2(W)>v_2(P_2)\). For any such \(W\),
\begin{equation}\label{core:aptwo}
             v_1(W)<v_1(G),\qquad v_3(W)<f_3,\qquad v_2(Z)<v_2(t).
\end{equation}
\end{lemma}
\begin{proof}
In the support above, \(v_2(P_2)>f_2+v_2(h)>v_2(P_1+h)\).
By the choice of \(t\), we have \(v_3(J)>v_3(S)>v_3(P_1)\),
so \(v_3(t)<v_3(h)\).

We can now argue as in Lemma~\ref{core:baseJ}. Agents~\(2\) and \(3\)
can take \(P_2\) and \(J\), respectively, leaving \(t\) unused.
Since \(v_1(P_2)>f_1\), agent~\(1\) can take her preferred bundle.
If she could take \(P_2\), this bundle would be shared and
Lemma~\ref{c:sharedtotals} would give
\(v_1(P_1+T+h)<2\max\{f_1,\tau_1(P_2)\}<2v_1(P_1)\),
contrary to \eqref{h:third}. Thus \(J\) is shared and
\(v_1(G)=\tau_1(J)>v_1(P_2)\).
Lemma~\ref{core:unused}(i) gives \(\tau_2(T+t)>v_2(P_2)\).
Since \(v_2(T)<f_2\), we get \(v_2(t)>\beta>v_2(h)\) and hence
\(v_2(J)<v_2(P_1)<f_2\).

If agent~\(3\) still met her floor after deleting a good from \(J\),
let her keep the remaining bundle and give \(P_2\) to agent~\(2\).
Likewise, if agent~\(2\) still met her floor after deleting a good
from \(P_2\), let her keep the remaining bundle and give \(J\) to
agent~\(3\). In either case both agents prefer their own bundles to
\(T\) and to each other's bundles, since \(v_3(P_2)<f_3\) and
\(v_2(J)<f_2\). With \(t\) and the deleted good unused,
Lemma~\ref{core:unused}(ii) contradicts the fact that agent~\(1\)
values the unchanged bundle above \(f_1\).

Applying Lemma~\ref{c:sharedtotals} to \(J\) gives the two bounds
on \(P_2+T+t\) in \eqref{core:apone}. Rearranging the first yields
\(g>\xi-x\). If \(v_1(J)<v_1(T)\), then \(T,P_2,J\) would be a witness
since \(v_1(T)>v_1(J)>v_1(P_2)>f_1\). This proves \eqref{core:apone}.

Since \(\tau_2(T+t)>v_2(P_2)\), choose \(W\subseteq T+t\) minimal
with \(v_2(W)>v_2(P_2)\). It contains \(t\) because \(v_2(T)<v_2(P_2)\),
so \(W=T-Z+t\) with \(v_2(Z)<v_2(t)\).
With \(J\) fixed, \(P_2\) is light since
\(v_1(P_2)<v_1(G)\) and \(v_3(P_2)<f_3\).
Both \(P_2\) and \(W\) exceed \(f_2\) for agent~\(2\), and
\(v_2(P_2)\ge\tau_2(W)\) by minimality. Thus Lemma~\ref{core:light}(ii)
applies to \(W\).
This proves \eqref{core:aptwo}.
\end{proof}

Fix such \(W\) and \(Z\). Removing \(t\) from \(P_1+h\) gave
agent~\(3\) a bundle she could take. We now try adding \(t\) to
\(P_2\) and removing her cheapest good \(p\) in \(P_2\). We will
also consider \(e\) and \(h\) in place of \(t\). Write
\begin{equation}\label{core:apv}
       V=P_2-p+t,\qquad V_e=P_2-p+e,\qquad U=P_2-p+h,\qquad
       \pi=v_1(p).
\end{equation}
The two cases depend on whether \(V\) meets agent~\(3\)'s floor.
If \(v_3(V)<f_3\), we will show that \(V_e\) does meet her floor
and use a balanced partition of \(V_e+T+p\) to construct a complete
feasible allocation. If \(v_3(V)>f_3\), then \eqref{core:apone}
gives \(v_3(T+p)<f_3\). In this case, whenever we apply omission
at \(p\) to agents~\(1\) and \(3\), agent~\(1\) must be the one
who strongly envies \(T+p\). We use this restriction to compare
the original mark with new marks in which agent~\(3\) is the
second holder.

We first record bounds that apply in both cases.
Since \(\tau_2(P_2)<f_2\), every good in \(P_2\) is worth more to
agent~\(2\) than \(\beta\). In particular, \(v_2(h)<\beta\) implies
\(\tau_2(P_2+h)=v_2(P_2)\).

\begin{lemma}\label{core:apcheap}
If \(e=h\), then \(\xi<\varepsilon=\eta\).
If \(e\ne h\), then \(v_2(e)>\beta\). Thus
\(v_2(e)\ge v_2(h)\) and \(v_2(Q_0)<f_2\) in both cases.
Whenever \(\varepsilon<\xi\) we have
\[
        v_1(Q_0)>v_1(P_1),\qquad v_3(V_e)>v_3(S),\qquad v_3(e)>v_3(p).
\]
\end{lemma}
\begin{proof}
Suppose \(e=h\) and \(\xi>\eta\). Now \(G=P_1-t\), and
\(v_1(T+t)>v_1(G+h)\) by \(v_1(T+h)>v_1(P_1)\) and \(\xi>\eta\).
The total for agent~\(1\) in \eqref{core:apone} gives \(v_1(G)>v_1(P_2+h)\).
Thus \(P_1,P_2+h\) is a support, forcing \(v_3(P_2+h)>f_3\).
But \(G,W,P_2+h\) would then be feasible by \(v_2(G)<f_2\),
\(\tau_2(P_2+h)=v_2(P_2)<v_2(W)\), \(v_3(G)<f_3\) and
\eqref{core:aptwo}. Agent~\(1\) would envy nobody yet value \(P_2+h\)
above her floor, contrary to Observation~\ref{c:noenvy}.

If \(e\ne h\), then \(\varepsilon<\eta\). Suppose \(v_2(e)<\beta\).
Then \(Q_0,P_2\) with spare \(e\) is a mark, since \(v_1(Q_0)>v_1(P_1)\),
\(v_2(P_2)>f_2+v_2(e)\), and \(v_2(Q_0)<f_2+v_2(h)<v_2(P_2)\).
As \(v_2(P_2)>v_2(P_1+h)=v_2(Q_0+e)\), Proposition~\ref{core:cross}
forces \(v_2(Q_0)<f_2\). Since \(v_1(P_2)>f_1\) still holds, this new
mark contradicts maximality of \(v_1(P_1)\).
Thus \(v_2(e)>\beta\). The assertions on \(v_2(e),v_2(Q_0)\)
follow in either case from \(Q_0=(P_1+h)-e\).

If \(\varepsilon<\xi\), then \(e\ne h\), so \(v_1(Q_0)>v_1(P_1)\).
Also \(v_1(Q_0)>v_1(P_2+e)\) since \(g>0\) and \(\xi>\varepsilon\).
Hence \(Q_0,P_2+e\) is a support for agents~\(1\) and \(2\).
By the choice of \(t\) and \eqref{core:apone},
\(\tau_3(Q_0)=v_3(G)<f_3\). As \(v_3(P_2)<f_3\), the support bound
forces \(v_3(V_e)>v_3(S)\) and thus \(v_3(e)>v_3(p)\).
\end{proof}

\subsubsection{When \(V\) falls below agent~\(3\)'s floor}
\label{core:aplow}

Suppose \(v_3(V)<f_3\). Let \(u\) be a cheapest good in \(P_2\)
for agent~\(1\), write \(w=v_1(u)\), and put \(D_0=P_2-u+t\).
Thus \(V\) and \(D_0\) are the best deletions of \(P_2+t\) that
retain \(t\) for agents~\(3\) and \(1\), respectively.

Since \(\tau_3(P_2+t)=\max\{v_3(P_2),v_3(V)\}<f_3\) and
\(\tau_3(J)<f_3\), the support bound rules out \(J,P_2+t\) as a
support for agents~\(1\) and \(2\). Yet \(v_1(J)>v_1(T)\) and
\(v_2(P_2+t)>f_2>v_2(J)\). Thus agent~\(1\) must strongly envy
\(P_2+t\). Since \(v_1(J)>v_1(P_2)\), this means
\[
                        v_1(D_0)>v_1(J).
\]
Since \(v_1(J)=v_1(P_2)+g+\varepsilon\) and \(g>\xi-x\),
we get
\begin{equation}\label{core:aplarge}
 \xi>g+\varepsilon+w,\quad x>\varepsilon+w,\quad
 v_1(T+e+u)<v_1(G),\qquad v_3(D_0)<f_3 .
\end{equation}
Here \(\varepsilon<\xi\), so Lemma~\ref{core:apcheap} gives
\(e\ne h,\ v_2(e)>\beta,\ v_3(V_e)>v_3(S)\) and \(v_3(e)>v_3(p)\).

Exchanging \(t\) and \(e\) between \(J\) and \(V\) therefore
gives \(Q_0,V_e\), with \(V_e\) now above agent~\(3\)'s floor.
The unused good is still \(p\). We next identify which holder
strongly envies \(T+p\).

\begin{lemma}\label{core:apreject}
When agents~\(1\) and \(3\) hold \(Q_0\) and \(V_e\), respectively,
agent~\(3\) must strongly envy \(T+p\). More precisely,
\begin{equation}\label{core:aprejecteq}
       v_1(Q_0)>v_1(T+p),\qquad \tau_3(T+p)>v_3(V_e),\qquad v_3(Q_0)<f_3.
\end{equation}
\end{lemma}
\begin{proof}
Suppose \(v_1(Q_0)<v_1(T+p)\). Then
\[
          \pi>x+\xi>\xi+\varepsilon,\qquad
          \pi>\eta-\varepsilon ,
\]
the last inequality by \(v_1(Q_0)=v_1(P_1)+\eta-\varepsilon\)
and \(v_1(P_1)>v_1(T)\).
To exploit the large value of \(p\) to agent~\(1\), put \(F=G+p\)
and combine \(t,e\) with \(P_2-p\). The pair \(F,V+e\) is a support
for agents~\(1\) and \(3\).
Indeed \(v_1(F)>v_1(G)>v_1(T)\) and \(v_1(V+e)<v_1(P_2)<v_1(G)\).
Also \(v_3(V+e)\ge v_3(V_e)>f_3\) and \(\tau_3(F)<f_3\) since
\(F\) replaces \(e\) in \(J\) by the cheaper \(p\).

We first rule out a deletion of \(V+e\) that agent~\(2\) prefers to
\(S\). Suppose \(\tau_2(V+e)>v_2(S)\). Then \(v_2(V+e)\)
exceeds \(v_2(S)\) and \(f_2+\beta=v_2(P_2)\), since every good
of \(V+e\) is worth more to agent~\(2\) than \(\beta\). Thus
\(v_2(p)<v_2(t+e)\). With \(O=P_1-t-e+p\) we get \(v_2(O)<v_2(P_1)<f_2\)
and \(v_1(O)>v_1(P_1)\). Also \(\tau_1(V+e)<v_1(P_1)\).
Indeed, deleting a good of \(P_2-p\) leaves less than the
corresponding deletion of \(P_2\) by \(\pi>\xi+\varepsilon\),
and \(\tau_1(P_2)<v_1(P_1)\). Removing \(t\) or \(e\) leaves
at most \(v_1(P_2)-\pi+\xi<v_1(P_1)\), by
\(v_1(P_1)=v_1(P_2)+g+\xi+\varepsilon-\eta\) and
\(\pi>\eta-\varepsilon\). Thus \(O,V+e\) form a mark for
agents~\(1\) and \(2\) with \(h\) omitted. This contradicts
Lemma~\ref{lem:marks}(i) since \(v_3(V+e)>f_3\).

The support \(F,V+e\) now forces \(v_2(\widehat T)>v_2(S)\) for some
\(\widehat T=F-r\), \(r\in G\), as \(v_2(G)<f_2\). Comparing \(\widehat T\)
to \(P_1\) gives
\[
             v_2(p)>v_2(r)+v_2(t+e)-v_2(h)>v_2(e).
\]
Replacing \(p\) by \(e\) therefore gives
\(\tau_2(V_e)\le\tau_2(P_2)<f_2\). Also
\(v_3(\widehat T)\le\tau_3(F)<f_3\). Thus agents~\(2\) and \(3\) can
take \(\widehat T\) and \(V_e\), respectively, and both prefer their
bundles to \(T\). With \(t,r\) unused, Lemma~\ref{core:unused}(ii)
gives \(v_1(\widehat T)<f_1\).

Keep \(\widehat T\) for agent~\(2\) and put \(H=P_2-p+r\).
Since \(H+\widehat T=P_2+G\), we have
\(v_1(H)>v_1(G)+v_1(P_2)-f_1>v_1(G)\). Also \(\pi>\xi>w\),
so \(p\ne u\) and \(u\in H\). Give agent~\(1\) the bundle \(H-u+t\).
Let agent~\(2\) add her preferred good among \(u,e\) to \(\widehat T\)
and put the other good with \(T\). To see that agent~\(2\) envies
neither bundle, note that
\begin{align*}
 v_2(H-u+t)&=v_2(P_2)-v_2(p)+v_2(r+t)-v_2(u)\\
          &<v_2(P_2)+v_2(h)-v_2(e)-v_2(u)<f_2 ,
\end{align*}
since \(v_2(e),v_2(u)>\beta>v_2(h)\). She also prefers her enlarged
bundle to the enlarged \(T\) since \(v_2(\widehat T)>f_2>v_2(T)\).
For agent~\(1\), \eqref{core:aplarge} gives
\(v_1(H-u+t)>v_1(T+e+t)\). This exceeds her value for either of
the other bundles since \(v_1(\widehat T)<f_1<v_1(T)\) and
\(w,\varepsilon<\xi\). This contradicts the omission property
at the good added to \(T\).

Thus \(v_1(Q_0)>v_1(T+p)\). At \(Q_0,V_e\) with spare \(p\),
agent~\(1\) covers \(V_e\) in full and agent~\(3\) covers \(Q_0\)
on deletion since \(\tau_3(Q_0)=v_3(G)<f_3\). The omission property
at \(p\) therefore gives \(\tau_3(T+p)>v_3(V_e)\).
Finally, if \(v_3(Q_0)>f_3\), then
agents~\(1\) and \(3\) share \(Q_0\) against agent~\(2\) at \(P_2\) with spare \(e\),
using \(v_2(Q_0)<f_2\). Lemma~\ref{c:sharedtotals} would give
\[
       2f_3>v_3(P_2+T+e)=v_3(V_e)+v_3(T+p)>2f_3.
\]
This proves the lemma.
\end{proof}

\begin{lemma}\label{core:apvecaps}
Still assuming \(v_3(V)<f_3\), we have
\begin{equation}\label{core:apvecapeq}
      v_2(V_e)<f_2,\qquad v_2(p)>v_2(e)+\beta,\qquad v_1(V_e)<f_1,\qquad
      \pi>\varepsilon .
\end{equation}
Furthermore, for every \(\widehat S\subseteq T+e\),
\begin{equation}\label{core:aps}
                v_3(\widehat S)>f_3\quad\Longrightarrow\quad \tau_2(\widehat S)>v_2(P_2).
\end{equation}
\end{lemma}
\begin{proof}
We first prove \(v_2(V_e)<f_2\), distinguishing the two possible
comparisons of \(v_1(V_e)\) with \(f_1\).
If \(v_1(V_e)<f_1\), then agents~\(1\) and \(3\) at \(G,V_e\) prefer their
own bundles to \(T\) and each other's bundles, with \(t,p\)
unused. Lemma~\ref{core:unused}(ii) gives \(v_2(V_e)<f_2\).
Now suppose \(v_1(V_e)>f_1\) and \(v_2(V_e)>f_2\). Both agents~\(2\) and \(3\)
can take \(V_e\) opposite agent~\(1\) at \(Q_0\), using
\eqref{core:aprejecteq}, \(v_2(Q_0)<f_2\) and \(v_1(Q_0)>v_1(P_2+e)\).
Since \(v_1(V_e)>f_1\), Lemma~\ref{c:sharedtotals} gives
\[
       \tau_i(Q_0+p)<\max\{f_i,\tau_i(V_e)\}\qquad(i=2,3).
\]
In particular \(Q_0+p,V_e\) is a support for agents~\(1\) and \(2\).
By the support bound, agent~\(3\) prefers a deletion of one of
these bundles to \(S\). The displayed inequality then forces
\(\tau_3(V_e)>v_3(S)\).
Every good of \(V_e\) is worth more to agent~\(3\) than \(p\), giving
\(v_3(V_e)>f_3+v_3(p)\). Also \(v_1(Q_0)>v_1(P_2+e)>f_1+\pi\)
by \(v_1(V_e)>f_1\). So \(Q_0,V_e\) form a mark for agents~\(1\) and \(3\)
with spare \(p\), contrary to \(v_2(V_e)>f_2\) by
Lemma~\ref{lem:marks}(i). This proves \(v_2(V_e)<f_2\),
or equivalently \(v_2(p)>v_2(e)+\beta\).

To prove \eqref{core:aps}, suppose \(v_3(\widehat S)>f_3\) but
\(\tau_2(\widehat S)\le v_2(P_2)\). Then \(G,P_2,\widehat S\) would
be a witness for agent~\(1\). Indeed, she values \(G\) above both
\(P_2\) and \(T+e\) by \eqref{core:apone} and \eqref{core:aplarge},
and \(v_1(P_2)>f_1\). The other two agents satisfy EFX since
\(v_2(G)<f_2\) and \(v_3(G),v_3(P_2)<f_3\).

Now \(v_3(T+e)>v_3(T+p)>f_3\), so \eqref{core:aps} allows us to
choose \(\widehat S\subseteq T+e\) minimal with
\(v_2(\widehat S)>v_2(P_2)\). It contains \(e\) since \(v_2(T)<f_2\).
By minimality, \(\tau_2(\widehat S)\le v_2(P_2)\), so
\(v_3(\widehat S)<f_3\) by \eqref{core:aps}.
Replacing \(e\) by \(p\) increases agent~\(2\)'s value and decreases
agent~\(3\)'s. Thus \(\widehat S'=\widehat S-e+p\) still satisfies
\(v_3(\widehat S')<f_3\) and \(v_2(\widehat S')>v_2(P_2)\), and
\(e\) is now available for \(V_e\). The allocation
\(Q_0,\widehat S',V_e\) is feasible since \(v_1(Q_0)\) exceeds both
\(v_1(T+p)\) and \(v_1(P_2+e)\), and
\(v_2(Q_0),v_2(V_e)<f_2,\ v_3(Q_0)<f_3\).
Agent~\(1\) envies nobody, so Observation~\ref{c:noenvy} gives
\(v_1(V_e)<f_1\), implying
\(\pi>\varepsilon\).
\end{proof}

\begin{lemma}\label{core:apfinish}
The case \(v_3(V)<f_3\) is impossible.
\end{lemma}
\begin{proof}
We first divide \(V_e+T+p\) so that agent~\(3\) can receive either
bundle. Apply Lemma~\ref{core:fixedcut} to \(V_e,\{p\},T\) for this
agent. By \eqref{core:aprejecteq}, \(\tau_3(T+p)>v_3(V_e)\), and
the gap \(v_3(T+p)-v_3(V_e)\) is less than \(v_3(p)\) since
\(v_3(T)<f_3<v_3(V_e)\). Every good of \(V_e\) is worth more to her
than \(p\) by the choice of \(p\) and \(v_3(e)>v_3(p)\).
The lemma gives two balanced bundles
\[
          I=V_e+Z',\qquad \widehat T=T-Z'+p,\qquad 0<v_3(Z')<v_3(p)
\]
both strictly above \(v_3(V_e)\). Since \(v_3(T+e)>f_3\),
\eqref{core:aps} gives
\(v_2(I+\widehat T)=v_2(P_2+T+e)>2v_2(P_2)\).
Give agent~\(2\) her preferred bundle among \(I,\widehat T\),
agent~\(3\) the other, and agent~\(1\) the bundle \(Q_0\).
Agent~\(2\) receives more than \(v_2(P_2)\), and agent~\(3\) satisfies
EFX by balance. Both cover \(Q_0\) in full. Since
\(v_1(Q_0)>v_1(T+p)\ge v_1(\widehat T)\), the only obstruction to
a complete feasible allocation is that agent~\(1\) strongly envies
\(I\). In particular \(v_1(I)>v_1(Q_0)\), so
\begin{equation}\label{core:apz}
                    v_1(Z')>g+\xi+\pi-\varepsilon.
\end{equation}
Since \(v_3(\widehat T-p+e)>v_3(\widehat T)>f_3\), \eqref{core:aps} gives
\(v_2(\widehat T-p+e)>v_2(P_2)\). Hence \(v_2(Z')<v_2(e)\), and
\(v_2(\widehat T)>v_2(P_2)\) by \eqref{core:apvecapeq}.

Thus replacing \(e\) by \(Z'\) in \(P_1\) benefits agent~\(1\) and
lowers the value of this bundle to agents~\(2\) and \(3\).
Now assign \(\widehat T\) to agent~\(2\) and consider the complete
allocation \(P_1-e+Z',\widehat T,V_e+h\).
Agent~\(1\) prefers her new bundle to \(P_1\) by \eqref{core:apz} and
\(\pi,\xi>\varepsilon\). She covers \(V_e+h\) in full
by \eqref{core:apvecapeq} and \(v_1(P_1)>f_1+\eta\).
Also \(v_1(\widehat T)=v_1(T)+\pi-v_1(Z')<v_1(T)\).
Agent~\(2\) values the first bundle below \(f_2\) and the last below
\(f_2+v_2(h)<v_2(P_2)\). Agent~\(3\) values the first bundle below
\(f_3\) since \(v_3(Z')<v_3(p)<v_3(e)\).
Thus agent~\(3\) must strongly envy \(\widehat T\). Using the balance
of \(I,\widehat T\), we obtain
\[
           v_3(V_e+h)<\tau_3(\widehat T)\le v_3(I)=v_3(V_e+Z').
\]
In particular \(v_3(Z')>v_3(h)\), and since
\(v_3(\widehat T)>f_3+v_3(h)>v_3(T+h)\),
\begin{equation}\label{core:applarge}
                    v_3(p)>v_3(Z'+h)>2v_3(h).
\end{equation}

Since \(p\) is cheapest in \(P_2\) for agent~\(3\), \eqref{core:applarge}
implies \(\tau_3(P_2+h)=v_3(P_2)<f_3\). Thus \(P_1,P_2+h\) cannot be
a support for agents~\(1\) and \(2\). As agent~\(2\) covers \(P_1\)
in full, agent~\(1\) must strongly envy \(P_2+h\), giving
\[
            v_1(P_1)<\tau_1(P_2+h)=\max\{v_1(P_2),v_1(P_2-u+h)\}.
\]
Even if \(v_1(P_2)>v_1(P_1)\), the identity
\(v_1(P_1)=v_1(P_2)+g+\xi+\varepsilon-\eta\) implies
\(\eta>g+\xi+\varepsilon>w\), so in every case
\(v_1(P_2-u+h)>v_1(P_1)\). Consequently \(v_1(P_2-u)>f_1\), and
\(u\ne p\) since \(v_1(P_2-p)<v_1(V_e)<f_1\).
We get \(2\eta>g+\xi+\varepsilon+w\) and \(\eta>w\)
by \eqref{core:aplarge}. Combining \(v_1(P_2-u+h)>v_1(P_1)\)
with \(v_1(D_0)>v_1(J)\) gives
\[
       2v_1(D_0)=v_1(P_2-u+h)+v_1(D_0)+\xi-\eta
             >v_1(P_1)+v_1(J)+\xi-\eta=2v_1(P_1).
\]

We can therefore form a new mark by exchanging \(t\) and \(u\)
between \(P_1\) and \(P_2\), giving \(D_0\) to agent~\(1\) and
\(L=P_1-t+u\) to agent~\(3\). Indeed, \(w<\eta\) gives
\(v_1(L)<v_1(J)<v_1(D_0)\), and
\[
            v_3(L)=v_3(J)+v_3(u)-v_3(h)>v_3(J)+v_3(h)>
                        \max\{v_3(S),f_3+v_3(h)\}
\]
by \(v_3(u)>v_3(p)\) and \eqref{core:applarge}. Since \(v_3(D_0)<f_3\),
the pair \(D_0,L\) is a mark with \(h\) omitted.
Lemma~\ref{lem:marks}(i) gives \(v_2(D_0),v_2(L)<f_2\).

To complete the allocation, give \(\widehat T=T-Z'+p\) to agent~\(2\)
and replace \(p\) in \(D_0\) by \(h+Z'\). In order \(1,2,3\) this gives
\[
                       D_0-p+h+Z',\qquad \widehat T,\qquad L .
\]
These bundles partition \(M-S\). By \eqref{core:apz},
\[
      v_1(D_0-p+h+Z')>v_1(G)+2\xi+\eta-w-\varepsilon>v_1(Q_0).
\]
Thus agent~\(1\) covers both other bundles in full by
\(v_1(\widehat T)<v_1(T)\) and \(v_1(L)<v_1(J)<v_1(Q_0)\).
For agent~\(2\), \(v_2(L)<f_2\) and
\(v_2(D_0-p+h+Z')<v_2(D_0)<f_2\), since
\(v_2(Z')<v_2(e)\) and \(v_2(p)>v_2(e)+\beta>v_2(e+h)\).
Agent~\(3\) covers \(\widehat T\) in full since
\(v_3(\widehat T)<f_3+v_3(p)-v_3(h)<v_3(L)\)
by \(v_3(Z')>v_3(h)\) and \(v_3(u)>v_3(p)\).
She also values the first bundle below \(f_3\). Indeed,
\[
       v_3(D_0-p+h+Z')<v_3(P_2)-v_3(u)+v_3(t+h)<v_3(P_2)
\]
by \(v_3(Z')<v_3(p)\), \(v_3(t)<v_3(h)\) and
\eqref{core:applarge}. This is a complete feasible allocation.
\end{proof}

\subsubsection{When \(V\) exceeds agent~\(3\)'s floor}

By Lemma~\ref{core:apfinish}, \(v_3(V)>f_3\). Recall that
\(V=P_2-p+t\) and \(p\) is cheapest for agent~\(3\) in \(P_2\).
We have \(v_3(p)<v_3(t)<v_3(h)\), and \(v_3(e)>v_3(t)\) since
\(e\in P_1-t+h\). Consequently
\begin{equation}\label{core:apthree}
       v_3(U)>v_3(V)>f_3,\qquad v_3(V_e)>v_3(V),\qquad v_3(T+p)<f_3 .
\end{equation}
For the last bound subtract \(v_3(V)\) from \(v_3(P_2+T+t)<2f_3\).
Now both \(V\) and \(V_e\) meet agent~\(3\)'s floor. We can
therefore let agent~\(1\) choose between \(J=G+e\) and
\(Q_0=G+t\), leaving the other good of \(\{t,e\}\) for agent~\(3\).
Set
\[
                z=\max\{\xi,\varepsilon\},\qquad
                k=\min\{\xi,\varepsilon\}.
\]
We claim
\begin{equation}\label{core:apfour}
        \pi>x+z,\qquad \pi>\eta-k,\qquad
        g+\pi>\xi+z,\qquad v_1(V+e)<v_1(G).
\end{equation}
Leave \(p\) unused. Give agent~\(1\) the bundle \(G\) together with
the good she prefers among \(t,e\), and agent~\(3\) the bundle
\(P_2-p\) with the other good. If \(\xi<\varepsilon\), the resulting
pair is \(J,V\), with \(v_1(J)>v_1(P_2+t)\) by \(g>0\) and
\(\tau_3(J)<f_3\). If \(\varepsilon<\xi\), the pair is \(Q_0,V_e\),
with \(v_1(Q_0)>v_1(P_2+e)\) and \(\tau_3(Q_0)=v_3(G)<f_3\).
In either case agent~\(3\) covers \(T+p\) in full, so the omission
property forces agent~\(1\) to strongly envy \(T+p\).
Her own bundle is worth \(v_1(G)+z=v_1(P_1)+\eta-k\) to her.
Hence \(\pi>x+z\) and \(\pi>\eta-k\).
Adding \(g>\xi-x\) to the first bound gives \(g+\pi>\xi+z\),
and thus \(v_1(V+e)<v_1(G)\).

\begin{lemma}\label{core:apvg}
We have \(v_2(V)<f_2\).
\end{lemma}
\begin{proof}
If \(x>0\), give \(G\) to agent~\(1\) and \(V\) to agent~\(3\).
Both prefer their own bundles to \(T\) and to each other's bundles
since \(v_1(G)>v_1(V)\) and \(v_3(G)<f_3\). With \(e,p\) unused,
Lemma~\ref{core:unused}(ii) gives \(v_2(V)<f_2\).

If \(x<0\), agent~\(1\) prefers \(T\) to \(G\). We will instead
consider assigning \(T,V,J\) to the three agents. To ensure EFX
for agent~\(3\), we first show \(\tau_3(V)<v_3(J)\).
Otherwise for some \(r\in P_2-p\), \(v_3(V-r)>v_3(J)\).
Indeed removing \(t\) does not suffice since \(v_3(P_2)<f_3\).
We then have
\[
 v_3(p+r)<v_3(t),\qquad v_3(T+p+r)<f_3
\]
by \(v_3(J)>f_3>v_3(P_2)\) and \(v_3(P_2+T+t)<2f_3\).
Give \(V-r\) to agent~\(3\). Of \(p,r\), add the good preferred
by agent~\(1\) to her bundle \(J\) and the other to \(T\).
Agent~\(1\) covers both bundles in full since \(v_1(J)>v_1(T),v_1(V)\).
Agent~\(3\) covers the enlarged \(T\) in full. She values every good
of \(J\) above \(t\), and \(t\) above both \(p\) and \(r\). Thus the
best deletion of the enlarged \(J\) for her is \(J\) itself, which she
values below \(V-r\). This contradicts the omission property at
the good added to \(T\), proving the bound.

If \(v_2(V)>f_2\), then \(T,V,J\) is feasible using
\(v_1(T)>v_1(G)=\tau_1(J)>v_1(V)\), \(v_2(J)<f_2\) and
\(\tau_3(V)<v_3(J)\). But agent~\(1\) envies agent~\(3\) by
\eqref{core:apone}. Agent~\(3\) must also envy someone by
Observation~\ref{c:noenvy}, since \(v_3(V)>f_3\).
These two envy edges contradict Lemma~\ref{c:oneedge}.
\end{proof}

Recall that \(W=T-Z+t\) is worth more than \(P_2\) to agent~\(2\).
Giving \(W\) to agent~\(2\) frees \(Z\) for either of the other
agents. We compare the two ways of using \(Z\) below.

\begin{lemma}\label{core:apreturn}
For \(\widehat T=P_2-p+Z\) and \(D_1=P_1-t+Z\), with \(Z\) from
\eqref{core:aptwo}, we have
\begin{equation}\label{core:apfive}
     v_2(\widehat T),v_2(D_1),v_2(U)<f_2,\qquad v_3(\widehat T)<v_3(J),\quad v_3(D_1)<v_3(U).
\end{equation}
Also
\begin{equation}\label{core:apsix}
                  v_1(Z)>\xi\ \Longrightarrow\ v_1(P_2+h)>v_1(D_1).
\end{equation}
For \(x<0\) we have
\begin{equation}\label{core:apseven}
 \begin{gathered}
   v_1(P_2)-f_1>-x,\qquad \eta<\xi+\varepsilon+x,\qquad
   2\eta>g+\xi+\varepsilon-x>2\xi+\varepsilon-2x,\\
             x>-\varepsilon/4,\qquad g<\xi+\varepsilon+3x .
 \end{gathered}
\end{equation}
\end{lemma}
\begin{proof}
For agent~\(2\), replacing \(t\) in \(V\) by \(Z\) or by \(h\)
lowers its value, already below \(f_2\) by Lemma~\ref{core:apvg}.
Replacing \(t\) in \(P_1\) by \(Z\) likewise gives \(v_2(D_1)<f_2\).

Suppose \(v_3(\widehat T)>v_3(J)\).
If \(v_1(\widehat T)>v_1(J)\), both agents~\(1\) and \(3\) could take either \(J\) or
\(\widehat T\) against agent~\(2\) at \(W\), by \eqref{core:aptwo} and
the bounds for agent~\(2\). This violates Lemma~\ref{core:cut}.
Otherwise \(J,W,\widehat T\) is feasible with agent~\(3\) witnessing toward
\(J\), since \(v_1(W)<v_1(G)\) and \(v_3(W)<f_3\). Thus \(v_3(\widehat T)<v_3(J)\).
Finally
\[
        v_3(D_1)-v_3(U)=v_3(\widehat T)-v_3(J)+2\bigl(v_3(P_1)-v_3(V)\bigr)<0 .
\]

If \(v_1(Z)>\xi\), consider the complete allocation \(D_1,W,P_2+h\).
Agent~\(1\) has \(v_1(D_1)>v_1(P_1)>v_1(T)>v_1(W)\).
Agent~\(2\) covers \(D_1\) in full and \(P_2+h\) on deletion since
\(v_2(W)>v_2(P_2)=\tau_2(P_2+h)\). Agent~\(3\) covers both other
bundles in full by \eqref{core:aptwo}, \eqref{core:apthree} and
\eqref{core:apfive}. Thus agent~\(1\) must strongly envy \(P_2+h\),
which implies \(v_1(P_2+h)>v_1(D_1)\).

If \(x<0\), then \(v_1(Z)>\xi-x>\xi\) by
\eqref{core:aptwo}. Hence \(v_1(P_2+h)>v_1(D_1)>v_1(P_1)-x\).
Using \(v_1(P_1)>f_1+\eta\) gives \(v_1(P_2)-f_1>-x\), and using
\(v_1(P_1)=v_1(P_2)+g+\xi+\varepsilon-\eta\) gives the lower
bound on \(2\eta\). The upper bound on \(\eta\) follows
from \(v_1(P_1)>v_1(T)\). Comparing both bounds and using
\(g>\xi-x\) yields the last line of \eqref{core:apseven}.
\end{proof}

\subsubsection{Locating a deletion that agent 2 prefers to \(S\)}

We now give \(G+p\) to agent~\(1\) and \(V+e\) to agent~\(3\),
using every good outside \(S,T\). We will show that this gives
a support and use the support bound to find a good \(r\) whose
removal from \(V+e\) leaves a bundle that agent~\(2\) prefers
to \(S\).

\begin{lemma}\label{core:apdel}
Put \(F=G+p\). Then
\begin{equation}\label{core:apeight}
              \tau_2(F)<f_2,\qquad \tau_2(V+e)>v_2(S).
\end{equation}
Also \(e\ne h,\ v_2(e)>\beta,\ \varepsilon<\eta\), and
\begin{equation}\label{core:apnine}
           \pi<\xi+\varepsilon,\qquad x<k,\qquad
           g>\xi-\varepsilon,\qquad v_3(V)>v_3(S).
\end{equation}
\end{lemma}
\begin{proof}
We first show that \(F,V+e\) is a support for agents~\(1\) and \(3\).
Indeed, \(v_1(F)-v_1(T)=\pi+x>0\). This is immediate for \(x>0\),
and for \(x<0\) it follows from
\(\pi+x>z+2x\ge\varepsilon+2x>0\)
by \eqref{core:apfour} and \eqref{core:apseven}.
Also \(v_1(G)>v_1(V+e)\), \(v_3(V+e)>f_3\), and
\(\tau_3(F)=v_3(G)<f_3\), since \(p\) is worth less to agent~\(3\)
than every good of \(G\).

If \(\tau_2(F)>f_2\), then \(v_2(F-r)>f_2\) for some
\(r\in G\) since \(v_2(G)<f_2\). Comparing with \(v_2(P_1)<f_2\),
\[
       v_2(p)>v_2(r)+v_2(t+e)-v_2(h)>\max\{v_2(r)+\beta,v_2(e)\}.
\]
This uses \(v_2(t)>\beta>v_2(h)\) and \(v_2(e)\ge v_2(h)\),
including when \(e=h\). It follows that
\(\tau_2(V_e)\le\tau_2(P_2)<f_2\).
Thus agent~\(2\) can take \(F-r\) and agent~\(3\) can take \(V_e\),
since \(v_3(F-r)<f_3\). Both prefer their own bundles to \(T\).
With \(t,r\) unused, Lemma~\ref{core:unused}(ii) gives \(v_1(F-r)<f_1\).

Keep \(F-r\) for agent~\(2\), but now give \(H'=P_2-p+r\) to
agent~\(1\). We have
\[
       v_1(H')>v_1(P_2)+v_1(G)-f_1>v_1(T),\quad
       v_2(H')<f_2,\quad v_3(H')>v_3(V)>f_3.
\]
For the first comparison use \(H'+(F-r)=P_2+G\) and, if \(x<0\),
\(v_1(P_2)-f_1>-x\) from \eqref{core:apseven}.
The other two follow from \(v_2(p)>v_2(r)+\beta\) and
\(v_3(r)>v_3(t)\). Thus agents~\(1\) and \(2\) prefer their
own bundles to \(T\) and to each other's bundles. With \(t,e\)
unused, Lemma~\ref{core:unused}(ii) contradicts \(v_3(H')>f_3\).
This proves \(\tau_2(F)<f_2\), so the support bound forces
\(\tau_2(V+e)>v_2(S)\).

In particular \(e\ne h\). Otherwise \(h\) would be the cheapest
good of \(V+e\) for agent~\(2\), giving
\(\tau_2(V+e)=v_2(V)<f_2\). Hence \(v_2(e)>\beta\) by
Lemma~\ref{core:apcheap}, and \(\varepsilon<\eta\).

To bound \(\pi\), suppose \(\pi>\xi+\varepsilon\) and
put \(O=P_1-t-e+p\). We have \(v_1(O)>v_1(P_1)\).
Every deletion of \(V+e\) is worth less to agent~\(1\) than \(v_1(P_1)\).
Indeed, deleting a good of \(P_2-p\) leaves less than the
corresponding deletion of \(P_2\) by \(\pi>\xi+\varepsilon\),
and \(\tau_1(P_2)<v_1(P_1)\). Removing \(t\) or \(e\) gives
at most \(v_1(P_2)-\pi+z<v_1(P_1)\) by \(\pi>\eta-k\) and
\(v_1(P_1)=v_1(P_2)+g+\xi+\varepsilon-\eta\).
Further \(v_2(O)<f_2\) since \(O=F-h\), and \(v_2(V+e)\)
exceeds both \(v_2(S)\) and \(f_2+v_2(h)\) by \eqref{core:apeight}
since every item is worth more to agent~\(2\) than \(\beta\).
This makes \(O,V+e\) a mark for agents~\(1\) and \(2\) with spare \(h\),
contrary to \(v_3(V+e)>f_3\) by Lemma~\ref{lem:marks}(i).

We have proved \(\pi<\xi+\varepsilon\). Now
\(\pi>x+z\) gives \(x<k\), whence \(g>\xi-x>\xi-\varepsilon\).
In particular \(v_1(J)>v_1(P_2+t)\), so \(J,P_2+t\) is a support
for agents~\(1\) and \(2\) by \eqref{core:apone}. Thus \(v_3(V)>v_3(S)\)
since \(\tau_3(J),v_3(P_2)<f_3\).
\end{proof}

\begin{lemma}\label{core:apD}
Every deletion \(D_2=V+e-r\) with \(v_2(D_2)>f_2\)
has \(v_3(D_2)<f_3\).
\end{lemma}
\begin{proof}
If \(x>0\), agent~\(1\) prefers \(G\) to \(T\). Assign \(G,D_2\)
to agents~\(1\) and \(2\), leaving \(p,r\) unused. Since
\(v_1(G)>v_1(V+e)\) and \(v_2(G)<f_2\), Lemma~\ref{core:unused}(ii)
gives \(v_3(D_2)<f_3\).

Suppose then that \(x<0\) and \(v_3(D_2)>f_3\). We have
\(r\ne e\) by \(v_2(V)<f_2\). Since \(\tau_2(F)<f_2\) and
\(\tau_3(F)<f_3\), agents~\(2\) and \(3\) share \(D_2\) against
agent~\(1\) at \(F\) with spare \(r\).
By Lemma~\ref{core:unused}(i), agent~\(1\) strongly envies \(T+r\), giving
\[
          v_1(r)>\pi+x>\varepsilon+2x.
\]
For \(H=G+r\) it follows that
\begin{equation}\label{core:apten}
                    v_1(H)>\max\{v_1(P_1),f_1+\pi,v_1(D_2)\}.
\end{equation}
Indeed \(\xi+\varepsilon-\eta<\varepsilon/2+x
<\varepsilon+2x\) by \eqref{core:apseven},
\(v_1(G)+x>f_1\) by the same bounds, and \(v_1(D_2)<v_1(G)\).

We can therefore replace \(p\) by \(r\) in \(F\) while keeping
agent~\(1\) above \(v_1(P_1)\). To see how the other agents value
this replacement, apply Lemma~\ref{main:endpointcheck} with \(D_2\)
shared, agent~\(1\) holding \(F\), and \(r\) unused. We have
\(v_1(F)>v_1(T)\), and the complement of \(D_2\) in
\(M\setminus(S\cup T)\) is \(F+r\). The lemma gives
\[
             \tau_2(F+r)<v_2(D_2),\qquad \tau_3(F+r)<v_3(D_2).
\]
Thus \(F+r,D_2\) form a support for agents~\(1\) and \(2\), forcing
\(v_3(D_2)>v_3(S)\). If \(\tau_3(D_2)<f_3\), the same support
gives \(\tau_3(F+r)=v_3(H)>v_3(S)\), since \(p\) is cheapest
in \(F+r\) for agent~\(3\). But then \(H,D_2\) with spare \(p\)
are both shared. Agent~\(1\) can take \(H\), agent~\(2\) can
take \(D_2\), and agent~\(3\) can take either by \(v_3(H)<v_3(D_2)\)
and \(\tau_3(D_2)<f_3\). This violates Lemma~\ref{core:unused}(i).

Thus \(\tau_3(D_2)>f_3\), giving \(v_3(D_2)>f_3+v_3(p)\)
since every good of \(D_2\) is worth more to agent~\(3\) than \(p\).
But then \(H,D_2\) are a mark for agents~\(1\) and \(3\) with spare
\(p\) by \eqref{core:apten} and \(v_3(H)<v_3(D_2)\).
This contradicts \(v_2(D_2)>f_2\) by Lemma~\ref{lem:marks}(i).
\end{proof}

Since \(V_e=V+e-t\) and \(v_3(V_e)>f_3\) by \eqref{core:apthree},
Lemma~\ref{core:apD} gives \(v_2(V_e)<f_2\). We also have
\(v_2(V)<f_2\), so neither \(t\) nor \(e\) can be the good deleted
in \eqref{core:apeight}. Fix \(r\in P_2-p\) with
\begin{equation}\label{core:apchoice}
     D_2=V+e-r,\qquad v_2(D_2)>v_2(S),\qquad v_3(D_2)<f_3,\qquad H=G+r .
\end{equation}
Then
\begin{equation}\label{core:apprices}
\begin{gathered}
 v_2(p)>\max\{v_2(t),v_2(e)\}+\beta,\qquad v_2(r)<\min\{v_2(t),v_2(e)\},\\
 v_2(H)<v_2(P_1)<f_2,\qquad v_3(r)>v_3(e),\qquad v_3(H)>v_3(J).
\end{gathered}
\end{equation}
Indeed, comparing \(V,V_e\) with \(P_2\) and \(D_2\) gives the
first line since \(v_2(V),v_2(V_e)<f_2<v_2(D_2)\).
The bound on \(v_2(H)\) follows from \(v_2(h)<v_2(e),v_2(t)\).
Finally, \(v_3(D_2)<f_3<v_3(V)\) gives \(v_3(r)>v_3(e)\), so
agent~\(3\) prefers \(H=G+r\) to \(J=G+e\).
Thus agents~\(1\) and \(3\) share \(H\) opposite agent~\(2\) at \(D_2\)
with spare \(p\), by \(v_1(H)>v_1(G)>v_1(D_2)\) and the
preceding bounds.

\subsubsection{Replacing \(p\) by \(h\) in the second bundle}

We would like agent~\(3\) to replace agent~\(2\) as the second
holder, taking \(U=P_2-p+h\). For such a mark to contradict
maximality, we need \(v_1(U)>f_1\). This requires controlling
how much agent~\(1\) values the good \(p\) removed from \(P_2\).

\begin{lemma}\label{core:apu}
If \(\pi>\xi\), then
\begin{equation}\label{core:apeleven}
              2\eta>g+\varepsilon-\xi+2\pi,\qquad
              v_1(P_2)-f_1>2\pi-2\xi .
\end{equation}
In all cases \(v_1(U)>f_1\), and
\begin{equation}\label{core:aptwelve}
                  \eta<\xi+\varepsilon+\min\{0,x\}.
\end{equation}
\end{lemma}
\begin{proof}
Suppose \(\pi>\xi\). Replacing \(t\) by \(p\) in \(P_1\) gives
\(L=P_1-t+p\) with \(v_1(L)>v_1(P_1)\). We first show
\(\tau_2(L)<f_2\). Otherwise \(v_2(L-s)>f_2\) for some
\(s\in P_1-t\), since \(v_2(L-p)<f_2\).
Agent~\(2\) at \(L-s\) and agent~\(3\) at \(U\) prefer their
bundles to \(T\) and to one another's bundles, since
\(v_3(L)<v_3(P_1)<f_3\) and \(v_2(U)<f_2\). With \(t,s\) unused,
Lemma~\ref{core:unused}(ii) gives \(v_1(L-s),v_1(U)<f_1\).
If \(v_1(W)>f_1\), both agents~\(1\) and \(2\) could take either \(L\)
or \(W\) against agent~\(3\) at \(U\). The alternatives are
disjoint, \(v_2(W)>v_2(P_2)\), and \(v_3(W)<f_3\) by
\eqref{core:aptwo}. This violates Lemma~\ref{core:cut}.
Thus \(v_1(W)<f_1\), giving \(v_1(Z)>v_1(T)-f_1+\xi\).
Hence \(v_1(D_1)>v_1(T+h)\), using \(v_1(P_1)>f_1+\eta\), and
\eqref{core:apsix} gives \(v_1(P_2)>v_1(T)\).

Keep \(L-s\) for agent~\(2\) and use \(s\) to replace \(p\) in
\(P_2\). For the resulting bundle \(H'=P_2-p+s\), we have
\[
 v_1(H')>v_1(P_2)+v_1(P_1)-\xi-f_1>v_1(T),\qquad
 v_2(H')<f_2,\qquad v_3(H')>v_3(V)>f_3 .
\]
For agent~\(2\), \(v_2(L-s)>f_2>v_2(P_1)\) gives
\(v_2(p)>v_2(t+s)\), and \(v_2(t)>\beta\). Agent~\(3\) prefers
\(H'\) to \(V\) since \(v_3(s)>v_3(t)\).
For agent~\(1\), the first inequality follows from \(v_1(L-s)<f_1\).
To prove the second, note that \(v_1(P_2)>v_1(T)\)
implies \(x>g>\xi-x\), and \(x<\varepsilon\) by
\eqref{core:apnine}. Thus \(x+\varepsilon>2x>\xi\), so
\[
 v_1(P_1)-f_1>\max\{\eta,v_1(P_1)-v_1(T)\}
       =\max\{\eta,x+\xi+\varepsilon-\eta\}>\xi .
\]
Thus agents~\(1\) and \(2\) at \(H',L-s\) prefer their own bundles
to \(T\) and to each other's bundles. With \(t,h\) unused,
Lemma~\ref{core:unused}(ii) contradicts \(v_3(H')>f_3\).
This proves \(\tau_2(L)<f_2\).

Since \(\tau_2(U+t)=v_2(V)<f_2\), the support bound rules out
\(L,U+t\) as a support for agents~\(1\) and \(3\).
Agent~\(3\) at \(U+t\) covers \(L\) in full, so agent~\(1\) must
strongly envy \(U+t\). In particular \(v_1(L)<v_1(U+t)\). Substituting
\(v_1(L)=v_1(P_1)+\pi-\xi\), \(v_1(U+t)=v_1(P_2)-\pi+\eta+\xi\)
and \(v_1(P_1)=v_1(P_2)+g+\xi+\varepsilon-\eta>f_1+\eta\) gives
both inequalities of \eqref{core:apeleven}.

When \(\pi>\xi\), we have \(\eta>\pi\) by
\eqref{core:apeleven} and \(g+\varepsilon>\xi\).
When \(\pi\le\xi\), we have \(x<0\) by \eqref{core:apfour}
and \(\eta>\xi\) by \eqref{core:apseven}. In either case
\(v_1(U)=v_1(P_2)+\eta-\pi>f_1\).

For \(x<0\) the remaining bound \eqref{core:aptwelve}
is in \eqref{core:apseven}. For \(x>0\) we have
\(\pi>\xi\) and
\[
                 v_1(G)-f_1>2\pi-2\xi+g>\pi
\]
by \eqref{core:apeleven} and \(g+\pi>\xi+z\).
If \(v_1(G)>v_1(S)\), then \(G,V+e\) form a mark for agents~\(1\) and \(3\)
with spare \(p\). Indeed \(v_1(G)>v_1(T),v_1(V+e)\),
\(v_3(V)>v_3(S)\), \(v_3(e)>v_3(p)\) and \(v_3(G)<f_3\).
By Lemma~\ref{lem:marks}(i), this contradicts \(v_2(V+e)\ge v_2(D_2)>f_2\).
Hence \(v_1(G)<v_1(S)<v_1(P_1)\), which gives \(\eta<\xi+\varepsilon\).
\end{proof}

\subsubsection{A deletion of \(H\) that agent 3 prefers to \(S\)}

We next use \(r\) from \eqref{core:apchoice} to improve
agent~\(1\)'s bundle. The key is to show that she prefers \(r\)
to each of \(t,e\), whereas agent~\(2\) prefers either good to \(r\).

\begin{lemma}\label{core:apsecond}
With the choice in \eqref{core:apchoice}, there exists
\(s\in G\) with \(M_0=H-s\) satisfying
\begin{equation}\label{core:apM}
 v_3(M_0)>v_3(S),\quad v_1(M_0),v_1(P_2-r+e),v_1(P_2-r+t)<f_1,\quad v_1(r)>z.
\end{equation}
Furthermore
\begin{equation}\label{core:apthirteen}
 \begin{gathered}
 v_3(P_1-t+r)<f_3,\qquad v_3(h)>v_3(e)+v_3(s)>v_3(e+t),\\
                       v_3(h)-v_3(r)>v_3(J)-f_3 .
 \end{gathered}
\end{equation}
\end{lemma}
\begin{proof}
Our aim is to add the spare good \(p\) to \(D_2\) and obtain a
support for agents~\(1\) and \(2\). We first show \(v_1(H)>v_1(T)\)
and \(v_1(H)>v_1(D_2+p)\), the latter equivalent to
\(g+2v_1(r)>\xi+\varepsilon\).
If \(v_1(r)>\varepsilon\), then \(x+v_1(r)>0\), using
\eqref{core:apseven} when \(x<0\). The second comparison follows
from \(g>\xi-\varepsilon\) in \eqref{core:apnine}.
Otherwise \(r\) is cheapest in \(H\) for agent~\(1\), since
\(e\) was cheapest in \(J=G+e\). Thus \(\tau_1(H)=v_1(G)\).
The total bound of Lemma~\ref{c:sharedtotals} at \(H\) shared
by agents~\(1\) and \(3\) gives \(v_1(D_2+p+T)<2v_1(G)\), or
\[
                        g+x+v_1(r)>\xi+\varepsilon .
\]
If \(x<0\), this gives \(g+2v_1(r)>\xi+\varepsilon\)
and also \(v_1(r)>-4x\) by \eqref{core:apseven}, proving
\(v_1(H)>v_1(T)\). For \(x>0\) the latter is immediate.
If \(g+2v_1(r)<\xi+\varepsilon\), then \(x>v_1(r)\)
and \(g+2x>\xi+\varepsilon\). But \(x>0\) implies
\(\pi>x+z\ge x+\xi\). Thus
\[
       2\eta>g+\varepsilon-\xi+2\pi
              >g+2x+\xi+\varepsilon>2\xi+2\varepsilon
\]
by \eqref{core:apeleven}, contrary to \eqref{core:aptwelve}.
Genericity rules out equality since \(H\) and \(D_2+p\) are
disjoint nonempty bundles.

Now \(H,D_2+p\) are a support for agents~\(1\) and \(2\), since
\(v_2(H)<f_2<v_2(D_2)\). We have \(\tau_3(D_2+p)=v_3(D_2)<f_3\),
as \(p\) is worth less to agent~\(3\) than every good of \(D_2\).
The support bound therefore gives a deletion \(M_0=H-s\) with
\(v_3(M_0)>v_3(S)\). Here \(s\in G\) since \(v_3(G)<f_3\).

Give \(M_0\) to agent~\(3\) and \(P_2-r+e\) to agent~\(2\),
leaving \(t,s\) unused. Each prefers her own bundle to \(T\)
and to the other's bundle. Indeed, \eqref{core:apprices} gives
\(v_2(M_0)<f_2\),
\(v_2(P_2-r+e)>v_2(P_2)\) and \(v_3(P_2-r+e)<v_3(P_2)<f_3\).
The same comparisons hold if agent~\(2\) receives \(P_2-r+t\)
instead, now leaving \(e,s\) unused. Lemma~\ref{core:unused}(ii) gives the bounds for agent~\(1\) in
\eqref{core:apM}, including \(v_1(r)>\max\{\xi,\varepsilon\}\)
since \(v_1(P_2)>f_1\).

We can now exchange \(t\) and \(r\) in the original mark.
Since \(v_1(r)>v_1(t)\) and \(v_2(r)<v_2(t)\), each holder's value
increases and her maximum deletion value for the other bundle
weakly decreases. Thus \(P_1-t+r,P_2-r+t\) form a mark for
agents~\(1\) and \(2\) with \(h\) omitted.
Although both holders gain, \(v_1(P_2-r+t)<f_1\) by
\eqref{core:apM}, so this mark lies outside the class over which
we maximized \(v_1(P_1)\). We use Lemma~\ref{lem:marks}(i)
instead to obtain \(v_3(P_1-t+r)<f_3\).
Comparing this bundle with \(M_0=G+r-s\) gives
\(v_3(h)>v_3(e)+v_3(s)\). In particular \(s\ne h\), and
\(v_3(s)>v_3(t)\) since \(s\in G\). Comparing it with \(J=P_1-t+h\)
gives \(v_3(h)-v_3(r)>v_3(J)-f_3\), completing \eqref{core:apthirteen}.
\end{proof}

\begin{proof}[Completion of the proof of Proposition~\ref{core:opposite}]
We now try to improve agent~\(1\)'s bundle while preserving
the cross inequalities, with agent~\(3\) as the second holder.
Let \(d\) be the cheaper of \(t,e\) for agent~\(1\), so
\(v_1(d)=k=\min\{\xi,\varepsilon\}\).
Suppose first that \(\pi>k\). Give \(p\) to agent~\(1\) in place of \(d\)
and \(U=P_2-p+h\) to agent~\(3\), leaving \(d\) unused.
For \(O'=P_1-d+p\) we have \(v_1(O')>v_1(P_1)\), \(v_3(O')<v_3(P_1)<f_3\)
and \(v_3(U)>\max\{v_3(S),f_3+v_3(d)\}\), using
\(v_3(U)=v_3(V)+v_3(h)-v_3(t)\) and \eqref{core:apthirteen}.
Moreover
\[
         v_1(O')-v_1(U)=g+z+2\pi-2\eta
          >3z-\xi-2\varepsilon+|x|>0 .
\]
Indeed \(g>\xi-x,\ \pi>x+z\), and
\(\eta<\xi+\varepsilon+\min\{0,x\}\). Also
\(3z\ge\xi+2\varepsilon\), and \(x\ne0\) by genericity.
Thus \(O',U\) are a mark for agents~\(1\) and \(3\) with \(d\) omitted
since \(v_1(O')>v_1(P_1)>f_1+\eta>f_1+k\).
By Lemma~\ref{core:apu}, \(v_1(U)>f_1\). Since \(v_3(O')<f_3\),
this mark has the required cross values but improves on \(v_1(P_1)\),
a contradiction.

Hence \(\pi<k\), so \(x<0\) by \eqref{core:apfour}.
This time give \(r\) to agent~\(1\) in place of \(e\) and leave
\(p\) unused. The bundles for agents~\(1\) and \(3\) are
\[
                 O=P_1-e+r,\qquad I=P_2-p-r+e+h.
\]
Then \(v_1(O)>v_1(P_1)\) by \eqref{core:apM},
\(v_3(O)<v_3(P_1-t+r)<f_3\), and
\(v_1(I)<f_1+\eta<v_1(P_1)\) by \(v_1(P_2-r+e)<f_1\).
Also
\[
         v_3(I)=v_3(V)+v_3(h)-v_3(r)+v_3(e)-v_3(t)>v_3(V)>v_3(S).
\]
Thus agents~\(1\) and \(3\) can take \(O\) and \(I\), respectively.
Since \(v_3(T+p)<f_3\), the omission property forces agent~\(1\)
to strongly envy \(T+p\).
This gives \(v_1(r)<\varepsilon+\pi+v_1(T)-v_1(P_1)\) and
\[
 \begin{aligned}
 v_1(I)&> v_1(P_2)+\eta-2\pi+v_1(P_1)-v_1(T)\\
     &= v_1(P_2)+x+\xi+\varepsilon-2\pi>f_1
 \end{aligned}
\]
by \eqref{core:apseven} and \(\pi<k\).
If \(v_3(I)>f_3+v_3(p)\), this would give a mark \(O,I\)
for agents~\(1\) and \(3\) with spare \(p\), since \(v_1(O)>v_1(P_1)>f_1+\pi\).
Again \(v_1(I)>f_1,\ v_3(O)<f_3\) would contradict maximality.
Thus \(v_3(I)<f_3+v_3(p)\). Combining the formula for \(v_3(I)\)
with \eqref{core:apthirteen} yields
\[
           (v_3(V)-f_3)+(v_3(J)-f_3)<v_3(I)-f_3<v_3(p).
\]

This bound lets us keep \(p\) unused and divide \(V+J\) so that
both holders cover \(T+p\) in full. Give \(M_0=H-s\) to agent~\(3\)
and its complement \(D_2+s\) in \(V+J\) to agent~\(1\).
Agent~\(1\) covers \(M_0\) and \(T+p\) in full since \(v_1(M_0)<f_1\) and
\begin{align*}
 v_1(D_2+s)&=v_1(V+J)-v_1(M_0)\\
         &>v_1(P_2)-\pi+\xi+v_1(G)+\varepsilon-f_1>v_1(T+p)
\end{align*}
by \(v_1(P_2)-f_1>-x\) and \(2\pi<\xi+\varepsilon\).
Agent~\(3\) at \(M_0\) covers \(T+p\) in full. Since
\(v_3(M_0)>f_3\), the bound on the sum of the two excesses gives
\[
            v_3(D_2+s)=v_3(V)+v_3(J)-v_3(M_0)<f_3+v_3(p).
\]
Every good of \(D_2+s\) is worth more to agent~\(3\) than \(p\).
Thus she covers \(D_2+s\) on deletion as well, contradicting
the omission property at \(p\). This finishes the proof.
\end{proof}

\subsection{When both cross values are high}\label{core:highchapter}

Propositions~\ref{core:cross} and~\ref{core:opposite} show that
the two cross values are either both below or both above the
respective floors. To prove Lemma~\ref{lem:marks}(iii), we
exclude the latter possibility at a Pareto maximal mark.

In Section~\ref{core:oppchapter} we maximized \(v_1(P_1)\)
over counterexamples with either second holder. We now compare
\emph{all} marks with the same two holders. Any new mark that
increases one holder's utility without decreasing the other's
contradicts Pareto maximality, regardless of its cross values.

\begin{proposition}[Cross values at a Pareto maximum]\label{core:high}
Fix the roles of agents~\(1,2,3\) and choose a mark Pareto maximal for
\((v_1(P_1),v_2(P_2))\) among all marks with these roles.
Then \(v_1(P_2)<f_1,\ v_2(P_1)<f_2\).
\end{proposition}

Suppose \(v_1(P_2)>f_1\) and \(v_2(P_1)>f_2\). We first show
that exactly one holder envies the other. We then distinguish
whether the envying holder is active or inactive. Write
\begin{equation}\label{core:hbdata}
\begin{aligned}
  \alpha&=v_1(P_1),& u&=\alpha-f_1,&\eta&=v_1(h),& r&=v_1(P_2+h)-\alpha,\\
  \beta&=v_2(P_2),& v&=\beta-f_2,&\theta&=v_2(h),& s&=v_2(P_1+h)-\beta .
\end{aligned}
\end{equation}
Here \(u,v\) are the amounts by which the holders exceed their
floors, so \(\eta<u\) and \(\theta<v\). The quantities \(r,s\)
measure how much each would gain by taking the other's bundle
together with \(h\). Proposition~\ref{core:cross} gives
\begin{equation}\label{core:hbhigh}
 \begin{aligned}
 \tau_1(P_2+h)&>\alpha,& r&>0,& v_1(P_2)&>f_1+r,\\
 \tau_2(P_1+h)&>\beta,& s&>0,& v_2(P_1)&>f_2+s .
 \end{aligned}
\end{equation}

\subsubsection{Exchanges at a Pareto maximum}\label{core:hbexchange}

Both holders already prefer their own bundles to \(S\) and \(T\).
An exchange that makes neither holder worse off preserves these
comparisons. To check that it gives a mark, we need only verify
mutual EFX and that each holder receives more than her floor plus
her value for the unused good. These conditions are symmetric.
Thus in Sections~\ref{core:hbexchange}--\ref{core:hbother} we may
interchange the labels \(1,P_1,f_1,\alpha,u,\eta,r\) and
\(2,P_2,f_2,\beta,v,\theta,s\). The two holders remain fixed.

\begin{lemma}\label{core:hbsets}
The following statements hold for every \(p\in P_2\) and also
with the holders' labels interchanged.
\begin{enumerate}[label=\textup{(\alph*)}]
\item If \(v_2(p)<\theta\) and \(v_1(p)<u\), then
\[
          \tau_1(P_2-p+h)>\alpha,\qquad v_1(p)<r,\qquad v_2(p)>s.
\]
\item If \(v_1(p)<\min\{\eta,r\}\), some \(U\subseteq P_2\)
containing \(p\) satisfies \(v_1(U)<r\) and \(v_2(U)>\theta\).
\end{enumerate}
\end{lemma}
\begin{proof}
First there is no \(p\in P_2\) with
\[
           v_1(p)<\min\{u,r\},\qquad v_2(p)<\min\{\theta,s\}.
\]
Indeed, \(P_2-p+h,P_1\) partition \(M\setminus(S\cup T\cup\{p\})\).
For agent~\(1\) each part is worth at least \(\alpha\), and for
agent~\(2\) their union is worth more than \(2\beta\).
Let agent~\(1\) partition these goods to maximize the smaller of
her two values, and let agent~\(2\) choose her preferred part.
The partition is balanced for agent~\(1\), so the two holders are
mutually EFX. Agent~\(1\) receives at least \(\alpha\) and agent~\(2\)
more than \(\beta\). Since \(v_1(p)<u\) and \(v_2(p)<\theta<v\),
this gives a mark with \(p\) unused, contradicting Pareto maximality.

In (a), replacing \(p\) by \(h\) in \(P_2\) would increase
agent~\(2\)'s utility while leaving agent~\(1\)'s unchanged.
With \(p\) unused, this would give a mark unless
\(\tau_1(P_2-p+h)>\alpha\).
It follows that \(v_1(p)<r\), so the preceding argument rules
out \(v_2(p)<s\). Equality would give
\(v_2(P_1+h)=v_2(P_2)+v_2(p)\), contrary to the rational
independence assumed in Section~\ref{sec:main}.

In (b) start with \(U=\{p\}\). If \(v_2(U)<\theta\), then
\(v_2(p)>s\) by (a). While \(v_2(U)<\theta\) and \(v_1(U)<r\),
consider assigning the bundles
\[
                      P_1+U-p,\qquad P_2-U+h
\]
to agents~\(1\) and \(2\), respectively, leaving \(p\) unused.
Agent~\(1\) receives at least \(\alpha\) and agent~\(2\) more than
\(\beta\), so each receives more than her floor plus her value for
\(p\). Also
\(v_2(P_1+U-p)=\beta+s-\theta+v_2(U)-v_2(p)<\beta\).
Thus agent~\(1\) must strongly envy \(P_2-U+h\), or we would
obtain a mark contradicting Pareto maximality. Removing \(h\)
leaves \(P_2-U\), worth at most \(\tau_1(P_2)<\alpha\) to her.
Hence some \(z\in P_2-U\) satisfies
\(v_1(P_2-U+h-z)>\alpha\), giving \(v_1(U+z)<r\).
Replacing \(U\) by \(U+z\) preserves this bound. Since \(P_2\)
is finite and \(v_2(U)\ne v_2(h)\), we must eventually have
\(v_2(U)>\theta\).
\end{proof}

We now show that exactly one holder envies the other. If each
envied the other, exchanging \(P_1\) and \(P_2\) would improve
both utilities and give another mark with \(h\) unused.
If neither envies the other, then
\(r<\eta\) and \(s<\theta\). By \eqref{core:hbhigh}, some
deletion of \(P_2+h\) is worth more than \(\alpha\) to agent~\(1\).
It must remove a good \(p\in P_2\) with \(v_1(p)<r\).
By Lemma~\ref{core:hbsets}(b), take \(U\subseteq P_2\)
with \(v_1(U)<r,\ v_2(U)>\theta\). Likewise take \(V\subseteq P_1\)
with \(v_2(V)<s,\ v_1(V)>\eta\). Now
\[
               v_1(P_2-U+V)>\alpha,\qquad v_2(P_1-V+U)>\beta .
\]
Since \(v_1(P_2+P_1)<2\alpha\) and \(v_2(P_2+P_1)<2\beta\),
each holder prefers her new bundle to the other. This gives
a mark with \(h\) unused that improves both utilities, a contradiction.

Until the end of Section~\ref{core:hbother}, call the envying
holder agent~\(1\), whether she is active or inactive. Thus
\begin{equation}\label{core:hbenvy}
         v_1(P_2)=\alpha+k,\qquad k>0,\qquad r=\eta+k,
         \qquad 0<s<\theta .
\end{equation}

\begin{lemma}\label{core:hbminimal}
For every \(q\in P_1\) with \(v_2(q)<s\), we have \(v_1(q)>u+k\).
There is at least one such \(q\). Furthermore
\[
        v_1(p)>u+k\quad(p\in P_2),\qquad \tau_1(P_2)<f_1 .
\]
\end{lemma}
\begin{proof}
Since agent~\(2\) strongly envies \(P_1+h\), there is a \(q\in P_1\)
with \(v_2(q)<s\), as \(v_2(P_1)<\beta\). Fix any such \(q\).
If \(v_1(q)<\eta\), Lemma~\ref{core:hbsets}(a) with the labels
interchanged would give \(v_1(q)>r>\eta\), a contradiction.
Thus \(v_1(q)>\eta\). Give \(P_2\) to agent~\(1\) and
\(P_1-q+h\) to agent~\(2\), leaving \(q\) unused. Both gain
utility and each prefers her bundle to the other.
As \(v_2(q)<s<v\), Pareto maximality forces
\(v_1(P_2)<f_1+v_1(q)\). Hence \(v_1(q)>u+k>r\).

There is no \(U\subseteq P_2\) with \(v_1(U)<v_1(q)\)
and \(v_2(U)>\theta\). Otherwise give \(P_2-U+q,P_1-q+U\)
to agents~\(1\) and \(2\), respectively, keeping \(h\) unused.
Agent~\(1\) receives more than \(v_1(P_2)\) and values the other
bundle below \(\alpha\). Agent~\(2\) receives more than \(\beta\)
since \(v_2(P_1)=\beta+s-\theta\) and \(v_2(q)<s\), and covers
the other bundle in full since \(v_2(U)>v_2(q)\).
This contradicts Pareto maximality.

Since \(\eta<r<v_1(q)\), Lemma~\ref{core:hbsets}(b) would
produce just such a \(U\) if \(v_1(p)<\eta\) for any \(p\in P_2\).
Hence \(v_1(p)>\eta\) for all \(p\in P_2\). In fact \(v_1(p)>u\).
Otherwise \(v_1(p)<v_1(q)\) so \(v_2(p)<\theta\), and
Lemma~\ref{core:hbsets}(a) forces
\(\tau_1(P_2-p+h)>\alpha\).
The deletion cannot remove \(h\), and must remove another
good \(z\) of \(P_2\) with
\(v_1(z)<\eta+k-v_1(p)<\eta\), since \(v_1(p)>k\) by
\(\tau_1(P_2)<\alpha\). This is impossible.

For \(p\in P_2\), the equality \(v_1(p)=u+k\) would mean
\(v_1(P_2-p)=f_1\), impossible. Suppose \(v_1(p)<u+k\)
for some \(p\in P_2\).
Then \(v_1(p)<v_1(q)\) and \(v_2(p)<\theta\).
For any nonempty \(E\subseteq P_2\) with \(v_2(E)<v_2(q)\)
we have \(v_1(E)<v_1(q)\). Indeed if \(v_1(E)>v_1(q)\) then
\(P_1-q+E,P_2-E+q\) improve both utilities with \(h\) unused.
Agent~\(2\) prefers her bundle to the other, and agent~\(1\)
covers \(P_2-E+q\) on deletion. Removing \(q\) leaves
\(P_2-E\) of value below \(\alpha\). Removing any retained
good of \(P_2\) gives less than the corresponding deletion
of \(P_2\), since \(v_1(E)>v_1(q)\).

We can now enlarge \(E\) while preserving \(v_1(E)<v_1(q)\).
Start with \(E=\{p\}\). Whenever \(p\in E\subseteq P_2\)
and \(v_1(E)<v_1(q)\), consider the bundles
\[
                P_2-E+q,\qquad P_1-q+h+E-p
\]
with \(p\) omitted. The first is worth more to agent~\(1\) than \(v_1(P_2)\)
and the second is worth more to agent~\(2\) than \(\beta\).
Each receives more than her floor plus her value for \(p\),
since \(v_1(p)<u+k\) and \(v_2(p)<\theta\).
Also \(v_1(P_1-q+h+E-p)<\alpha\), since \(v_1(p)>u>\eta\).
Thus agent~\(2\) must strongly envy \(P_2-E+q\).
Since \(v_2(P_2-E)<\beta\), some \(z\in P_2-E\) must satisfy
\(v_2(P_2-E+q-z)>\beta\).
Then \(v_2(E+z)<v_2(q)\), so \(v_1(E+z)<v_1(q)\) by the preceding
paragraph. We could therefore enlarge \(E\) indefinitely,
contrary to the finiteness of \(P_2\). Consequently \(v_1(p)>u+k\)
for every \(p\in P_2\), which proves the deletion bound.
\end{proof}

\begin{corollary}\label{core:hblowdelete}
For nonempty \(V\subseteq P_1\) with \(v_2(V)<s\), put
\(Q_0=P_1-V+h\). Then
\[
         |V|\le 2,\qquad \tau_3(Q_0)<f_3,\qquad
         |V|=2\ \Longrightarrow\ v_3(Q_0)<f_3 .
\]
\end{corollary}
\begin{proof}
By Lemma~\ref{core:hbminimal}, \(v_1(P_2)>\alpha>v_1(Q_0)\).
Also \(v_2(Q_0)>\beta\). Assign \(P_2,Q_0\) to agents~\(1\)
and \(2\), respectively. Each prefers her bundle to the other and
to \(T\). The unused goods are precisely those of \(V\), so
Lemma~\ref{core:unused}(iii)(a) gives \(|V|\le 2\), and part~(ii)
gives \(v_3(Q_0)<f_3\) if \(|V|=2\).
If agent~\(3\) valued a deletion of \(Q_0\) above \(f_3\), we
could give her that deletion and leave \(P_2\) with agent~\(1\),
since \(v_3(P_2)<f_3\). With at least two goods now unused,
Lemma~\ref{core:unused}(ii) would imply \(v_2(P_2)<f_2\),
a contradiction.
\end{proof}

\subsubsection{Adding the unused good to the envying holder's bundle}\label{core:hbother}

If the holders exchange bundles and agent~\(2\) also receives
\(h\), she prefers \(P_1+h\) to \(P_2\) by \eqref{core:hbhigh}.
The next lemma gives the remaining comparison needed for
\(P_2,P_1+h\) to form a support.

\begin{lemma}\label{core:hbtiny}
If agent~\(1\) envies agent~\(2\), then \(v_1(P_2)>\tau_1(P_1+h)\).
\end{lemma}
\begin{proof}
Suppose \(v_1(P_2)<\tau_1(P_1+h)\). Let \(t\) be cheapest in
\(P_1+h\) for agent~\(1\), and \(q\) cheapest there for agent~\(2\).
Then \(v_1(t)<\eta-k\), \(v_2(q)<s<\theta\), and both goods
belong to \(P_1\). We must have \(v_2(t)>v\), since otherwise
Lemma~\ref{core:hbsets}(a) with the labels interchanged
would give \(v_1(t)>r\).
Thus \(t\ne q\). For every \(p\in P_2\), \(v_2(p)>v_2(t)\).
Indeed \(v_1(p)>u+k>v_1(t)\), so otherwise exchanging \(p,t\)
would improve both utilities without increasing either holder's
value for any corresponding deletion of the other bundle.
In particular \(\tau_2(P_2)<f_2\).

Put \(L=P_1-t+h\). Then \(L,P_2+t\) form a support for agents~\(1\) and \(2\)
since \(v_1(L)>v_1(P_2)=\tau_1(P_2+t)\) and \(v_2(L)<\beta\).
If agent~\(3\) meets her floor on a deletion of \(L\), she can
hold it opposite agent~\(2\) at \(P_2\), leaving both \(t\) and the
deleted good unused. This violates Lemma~\ref{core:unused}(ii)
since \(v_1(P_2)>f_1\). Thus \(\tau_3(L)<f_3\), and the support
bound forces \(\tau_3(P_2+t)>v_3(S)\). For \(p\) cheapest in \(P_2\)
for agent~\(3\), we get
\[
                  V=P_2-p+t,\qquad v_3(V)>v_3(S),\qquad v_3(p)<v_3(t).
\]

We have \(v_1(p)>v_1(q)\). Otherwise \(P_2-p+q,P_1-q+p\)
would give a mark improving both utilities, with each holder
preferring her bundle to the other. In fact \(v_1(P_2-p+q)>v_1(P_2)>\alpha\),
while \(v_2(P_1-q+p)>\beta\) since \(v_2(p)>\theta\) and \(v_2(q)<s\).
Now put \(M_0=P_1-q-t+p\). We have
\begin{align*}
 v_1(M_0)&>\alpha-v_1(t)>f_1,\\
 v_2(M_0)&>v_2(P_1-q)>\beta-\theta>f_2,\\
 v_3(M_0)&<v_3(P_1)<f_3,\qquad \tau_1(V)<f_1,\qquad \tau_2(V)<f_2.
\end{align*}
For the last two deletion bounds use Lemma~\ref{core:hbminimal}
and \(\tau_2(P_2)<f_2\), replacing \(p\) by the cheaper \(t\).
Give agent~\(3\) the bundle \(V\) and give \(M_0\) to whichever of
agents~\(1\) and \(2\) is inactive. Both holders prefer their
bundles to \(T\) and satisfy mutual EFX, with \(q,h\) unused.
Yet the remaining helper values \(M_0\) above her floor,
contradicting Lemma~\ref{core:unused}(ii).
\end{proof}

\subsubsection{When the active holder envies the other}

We now use the fact that the active holder values \(T\) above
her floor. Restore the original labels, so that \(v_1(T)>f_1\)
and \(v_2(T)<f_2\). Suppose first that agent~\(1\) envies agent~\(2\).
Lemma~\ref{core:hbtiny} gives \(v_1(P_2)>\tau_1(P_1+h)\), so
\(P_2,P_1+h\) form a support for agents~\(1\) and \(2\).
Since \(v_3(P_2),v_3(P_1)<f_3\), the support bound gives
\(v_3(J)>v_3(S)\) for \(J=P_1-t+h\) with some \(t\in P_1\).
We must have \(\tau_2(J)>\beta\). Otherwise agents~\(1\) and \(2\)
would share \(P_2\) opposite agent~\(3\) at \(J\), with \(t\)
unused. Since \(\tau_1(P_2)<f_1\), Lemma~\ref{c:sharedtotals}
would give \(v_1(P_1+T+h)<2f_1\), although both \(P_1\)
and \(T\) are worth more than \(f_1\) to agent~\(1\).

Since \(v_2(P_1)<\beta\), a deletion of \(J\) worth more than
\(\beta\) to agent~\(2\) must remove another good of \(P_1\).
Write \(q\) and \(z\) for the two goods removed from \(P_1+h\),
in increasing order of value to agent~\(2\). Then
\[
                      v_2(q)<v_2(z),\qquad v_2(q+z)<s .
\]
Put \(Q_0=P_1-q+h\). We have
\(v_2(Q_0)>\beta+v_2(z)\), \(v_1(Q_0)<\alpha\), and
\(\tau_3(Q_0)<f_3\) by Corollary~\ref{core:hblowdelete}.
Also \(v_1(q)>u+k>\eta\), so \(q\) is not cheapest in \(P_1+h\)
for agent~\(1\). Therefore
\[
            \tau_1(Q_0)=\tau_1(P_1+h)-v_1(q)<v_1(P_2)-v_1(q)<f_1 .
\]
Now \(P_2+q,Q_0\) form a support for agents~\(1\) and \(2\) since
\(v_2(Q_0)>\beta+v_2(q)\). For \(p\) cheapest in \(P_2\)
for agent~\(3\), this gives
\[
                V=P_2-p+q,\qquad v_3(V)>v_3(S),\qquad v_3(p)<v_3(q).
\]

We claim that \(v_2(V)<f_2\). Suppose instead that \(v_2(V)>f_2\)
and assign \(T,Q_0,V\) to agents~\(1,2,3\), respectively.
Agent~\(2\) covers both other bundles in full, since
\(v_2(V)<\beta+v_2(q)<v_2(Q_0)\). Agent~\(3\) covers \(T\)
in full and \(Q_0\) on deletion. Since \(\tau_1(Q_0)<f_1\),
the allocation would be feasible unless \(\tau_1(V)>v_1(T)\).
Feasibility would give a witness by agent~\(2\) toward \(V\),
as \(v_2(V)>f_2>v_2(T)\). Thus \(\tau_1(V)>v_1(T)\), so
agents~\(1\) and \(3\) can both take \(V\) opposite agent~\(2\)
at \(Q_0\), with \(p\) unused. By Lemma~\ref{core:unused}(i),
agent~\(2\) must strongly envy \(T+p\).
Yet \(v_2(V)>f_2\) gives \(v_2(p)<v+v_2(q)\), so
\(v_2(T+p)<\beta+v_2(q)<v_2(Q_0)\). This proves the claim.

Put \(M_0=P_1-q-z+p\). Since \(v_3(p)<v_3(q)\), we have
\(v_3(M_0)<v_3(P_1)<f_3\). Moreover,
\[
       v_2(M_0)=\beta+s-\theta-v_2(q+z)+v_2(p)>\beta
\]
since \(v_2(q+z)<s\) and \(v_2(p)>v+v_2(q)>\theta\), the latter
by \(v_2(V)<f_2\). Assigning \(M_0,V\) to agents~\(2\)
and \(3\) leaves \(z,h\) unused, and each holder prefers her
bundle to the other and to \(T\).
Lemma~\ref{core:unused}(ii) gives \(v_1(M_0)<f_1\).
Now give \(V+z\) to agent~\(1\) and leave \(M_0\) with agent~\(2\).
The only unused good is \(h\), and
\begin{align*}
 v_1(V+z)&=v_1(P_1+P_2)-v_1(M_0)>v_1(P_2)+u>v_1(T+h),\\
 v_2(V+z)&<f_2+v_2(z)<\beta,\qquad v_2(T+h)<\beta .
\end{align*}
Here \(v_2(z)<s<\theta<v\). Each holder meets her floor and
covers both the other bundle and \(T+h\) in full. This
contradicts the omission property at \(h\).

\subsubsection{When the inactive holder envies the other}

It remains to consider the case in which agent~\(2\) envies
agent~\(1\). With the original labels and the notation of
\eqref{core:hbdata}, write
\begin{equation}\label{core:blue}
 v_2(P_1)=\beta+k>\beta,\qquad v_1(P_2)=\alpha-x<\alpha,\qquad
                       r=\eta-x>0 .
\end{equation}
Lemmas~\ref{core:hbminimal} and \ref{core:hbtiny}, applied
with the holder labels interchanged, give
\begin{equation}\label{core:blueprices}
   \tau_2(P_1)<f_2,\qquad v_2(P_1)>\tau_2(P_2+h),\qquad
   v_2(p)>v+k\quad\text{if }p\in P_2,\ v_1(p)<r .
\end{equation}

\begin{lemma}\label{core:bluetwo}
Let \(d\) be cheapest in \(P_2\) for agent~\(3\), and put \(J=P_2-d+h\).
Then \(v_3(J)>v_3(S)\) and \(\tau_1(J)>\alpha\). In particular
there are at least two goods in \(P_2\). If \(p,e\) are its
cheapest and next cheapest goods for agent~\(1\), then
\begin{equation}\label{core:bluepe}
       v_1(p)<v_1(e),\qquad v_1(p+e)<r,\qquad v_2(p),v_2(e)>v+k .
\end{equation}
For \(Q_0=P_2-p+h\) and \(L=Q_0-e\),
\begin{equation}\label{core:bluek}
 v_1(Q_0)>\alpha+v_1(e),\qquad v_1(L)>\alpha,\qquad
                 \tau_2(Q_0)<f_2,\qquad \tau_3(Q_0)<f_3 .
\end{equation}
\end{lemma}
\begin{proof}
By \eqref{core:hbhigh} and \eqref{core:blueprices}, \(P_2+h,P_1\)
form a support for agents~\(1\) and \(2\), giving \(v_3(J)>v_3(S)\) and
\(v_3(d)<v_3(h)\). In the pair \(P_1,J\), agents~\(2\) and \(3\)
can take their respective bundles by \(v_2(P_1)>\tau_2(P_2+h)\)
and \(v_3(P_1)<f_3\). Thus agent~\(1\) cannot take \(P_1\) by
Lemma~\ref{core:qshare}. We obtain \(\tau_1(J)>\alpha\).
Removing \(h\) from \(J\) leaves a bundle worth less than
\(\alpha\) to agent~\(1\), so there is a good \(z\in P_2-d\)
with \(v_1(P_2-d-z+h)>\alpha\). Hence \(v_1(d+z)<r\).
The two cheapest goods \(p,e\) satisfy the same bound, giving
\eqref{core:bluepe} by \eqref{core:blueprices}. The
bounds for agent~\(1\) in \eqref{core:bluek} follow. For agent~\(2\)
we have \(v_2(p)>v+k>\theta\), so
\[
        \tau_2(Q_0)=\tau_2(P_2+h)-v_2(p)<v_2(P_1)-v_2(p)<f_2 .
\]
For agent~\(3\) use Corollary~\ref{core:hblowdelete} with the
labels interchanged and \(V=\{p\}\).
\end{proof}

The bundles \(Q_0,P_1+p\) form a support for agents~\(1\) and \(2\).
Indeed \(v_1(Q_0)>\alpha+v_1(e)>v_1(P_1+p)\), and agent~\(2\) covers
\(Q_0\) on deletion. Thus for \(t\) cheapest in \(P_1\) for agent~\(3\),
\begin{equation}\label{core:blueD}
                 D_0=P_1-t+p,\qquad v_3(D_0)>v_3(S),\qquad v_3(t)<v_3(p).
\end{equation}

\begin{lemma}\label{core:bluem}
Let \(M_0=P_2-p+t\). We have
\begin{equation}\label{core:bluemprice}
\begin{aligned}
 v_2(D_0)&<f_2,& v_2(t)&>v_2(p)+v+k,& v_2(M_0)&>\beta,\\
 v_3(M_0)&<f_3,& v_1(p)&<v_1(t)<\eta,& f_1&<v_1(D_0)<\alpha,\\
 \tau_1(M_0)&<\alpha,& \tau_2(M_0)&<f_2,& v_1(M_0)&>\alpha.
\end{aligned}
\end{equation}
Furthermore
\begin{equation}\label{core:bluegap}
                     v_1(T+h)<\alpha+v_1(t)-v_1(p).
\end{equation}
\end{lemma}

\begin{proof}
Suppose \(v_2(D_0)>f_2\). If \(v_1(t)>v_1(p)\), then assigning
\(L,D_0\) to agents~\(1\) and \(3\) gives each a bundle she prefers
to the other bundle and to \(T\), since \(v_1(L)>\alpha\),
\(v_1(D_0)<\alpha\) and \(v_3(L)<f_3\). They leave \(t,e\)
unused, violating Lemma~\ref{core:unused}(ii) by \(v_2(D_0)>f_2\).
If \(v_1(t)<v_1(p)\), then agents~\(2\) and \(3\) share \(D_0\) opposite
agent~\(1\) at \(Q_0\) by \eqref{core:bluek}, since
\(v_1(Q_0)>\alpha+v_1(p)>v_1(D_0)\). But agent~\(1\) covers \(T+t\)
in full, contrary to Lemma~\ref{core:unused}(i).
This proves \(v_2(D_0)<f_2\), whence \(v_2(t)>v_2(p)+v+k\)
and \(v_2(M_0)>\beta\). We have \(v_3(M_0)<v_3(P_2)<f_3\).
If \(v_1(t)<v_1(p)\), then \(v_1(D_0)>\alpha>v_1(M_0)\).
Since \(v_2(M_0)>\beta>v_2(D_0)\), the mark \(D_0,M_0\)
with \(h\) unused would improve both utilities.
Thus \(v_1(t)>v_1(p)\).

Put \(\widehat T=M_0-e\). If \(v_2(\widehat T)>f_2\), then
agents~\(2\) and \(3\) at \(\widehat T,D_0\) prefer their
bundles to one another's and to \(T\), with \(e,h\)
unused. Lemma~\ref{core:unused}(ii) gives \(v_1(\widehat T),v_1(D_0)<f_1\),
whereas \(v_1(\widehat T+D_0)=v_1(P_2-e)+\alpha>2f_1\) by
\(v_1(P_2)>f_1+r\) and \(v_1(e)<r\). Hence \(v_2(\widehat T)<f_2\).
Subtracting \(v_2(\widehat T)\) from \(v_2(P_2+P_1)\) gives
\(v_2(D_0+e)>v_2(P_1)+v\). Thus \(v_1(\widehat T)<\alpha\).
Otherwise \(\widehat T,D_0+e\) would improve both utilities
with \(h\) unused. Each holder would prefer her own bundle
by \(v_1(P_2+P_1)<2\alpha\) and \(v_2(\widehat T)<f_2\).

Since \(e\) is cheapest in \(P_2-p\) for agent~\(1\), this gives
\(\tau_1(M_0)=\max\{v_1(P_2-p),v_1(\widehat T)\}<\alpha\).
As \(\widehat T=P_2-p-e+t\) and \(v_1(P_2)=\alpha-x\), we get
\(v_1(t)<x+v_1(p+e)<x+r=\eta\) by \eqref{core:bluepe}.
Together with \(v_1(p)<v_1(t)\) and \(\eta<u\), this gives
\(f_1<v_1(D_0)<\alpha\).

To bound the value of \(M_0\) in full, choose \(W\subseteq T+h\)
minimal with \(v_1(W)>\alpha\). Such a bundle exists by
\eqref{h:third}, and \(v_3(W)<f_3\) by \eqref{core:triggerlow}.
Give \(W,M_0,D_0\) to agents~\(1,2,3\), respectively.
Agent~\(2\) covers both other bundles in full since
\(v_2(W)\le v_2(T+h)<\beta\) and \(v_2(D_0)<f_2\).
Agent~\(3\) also covers both in full by \(v_3(W),v_3(M_0)<f_3\).
Agent~\(1\) covers \(D_0\) in full and \(M_0\) on deletion.
The allocation is therefore feasible. Since \(v_1(D_0)>f_1\),
Observation~\ref{c:noenvy} forces agent~\(1\) to envy agent~\(2\),
so \(v_1(M_0)>v_1(W)>\alpha\). The same observation gives
\(v_2(W)<f_2\) since agent~\(2\) envies nobody.

If any deletion of \(M_0\) were worth more than \(f_2\) to
agent~\(2\), we could give her that deletion instead. She
would still prefer her bundle to both \(W\) and \(D_0\).
The allocation would remain feasible, but agent~\(1\) would
now envy nobody since \(\tau_1(M_0)<\alpha<v_1(W)\).
This contradicts Observation~\ref{c:noenvy} as \(v_1(D_0)>f_1\),
proving \(\tau_2(M_0)<f_2\).

Return to the allocation \((W,M_0,D_0)\) before the deletion.
Apply Lemma~\ref{c:envy} to the edge \(1\to 2\) in this
allocation. Since \((M-S)-M_0=D_0+T+h\), we obtain
\[
 v_1(D_0)+v_1(T+h)<2\max\{f_1,\tau_1(M_0)\}<2\alpha .
\]
Substituting \(v_1(D_0)=\alpha-v_1(t)+v_1(p)\) gives
\eqref{core:bluegap}.
\end{proof}

\begin{proof}[Completion of the proof of Proposition~\ref{core:high}]
We first show that the cheapest goods in \(P_2\) for agents~\(3\)
and \(1\) are distinct. If \(d=p\), then \(v_3(h)>v_3(p)\).
Put \(J_0=P_1-t+h\). Then \(v_3(J_0)>v_3(D_0)>f_3\).
By \eqref{core:bluemprice}, \(v_1(t)<\eta\), so \(v_1(J_0)>\alpha\).
Also \(v_2(J_0)<\beta\) since \(v_2(P_1-t)<f_2\).
Now agents~\(1\) and \(3\) share \(J_0\) opposite agent~\(2\) at \(M_0\)
with \(p\) unused, by \eqref{core:bluemprice}.
Lemma~\ref{core:unused}(i) gives
\(v_1(M_0)<\max\{f_1,\tau_1(J_0)\}\), so \(v_1(J_0)>v_1(M_0)\).
Thus \(J_0,P_2+t\) form a support for agents~\(1\) and \(2\), since
\(\tau_1(P_2+t)=v_1(M_0)\) by \(v_1(t)>v_1(p)\).
But \(t\) is worth less to agent~\(3\) than her cheapest good
\(p\) in \(P_2\), so \(\tau_3(P_2+t)=v_3(P_2)<f_3\).
Also \(\tau_3(J_0)<f_3\). Otherwise we could give agent~\(3\)
a deletion of \(J_0\) worth more than \(f_3\) to her and give
agent~\(2\) the bundle \(P_2\). With \(t\) and the deleted good
unused, this would contradict Lemma~\ref{core:unused}(ii)
since \(v_1(P_2)>f_1\). Thus both deletion values are below
\(f_3\), contrary to the support bound. Hence \(d\ne p\).

Recall \(J=P_2-d+h\) with \(v_3(J)>v_3(S)\) and \(\tau_1(J)>\alpha\).
In particular \(v_1(d)<r\), so \(v_2(d)>v+k\) by
\eqref{core:blueprices}. Agent~\(1\) prefers \(J\) to \(P_1\),
and \(v_2(J)<\beta\). Thus agents~\(1\) and \(3\) share \(J\) opposite
agent~\(2\) at \(P_1\), with \(d\) unused. By Lemma~\ref{core:unused}(i)
and Corollary~\ref{core:hblowdelete} with the labels
interchanged,
\[
                    v_2(T+d)>v_2(P_1),\qquad \tau_3(J)<f_3.
\]
The good \(p\) is cheapest for agent~\(1\) in \(J\), since
\(d\ne p\) and \(v_1(p)<r<\eta\).
Put \(H=J-p+t=M_0-d+h\). Then
\begin{equation}\label{core:blueH}
       v_1(H)=\tau_1(J)+v_1(t)>v_1(T+d),\qquad
       \tau_3(H)<f_3,\qquad \tau_2(H)<f_2 .
\end{equation}
For the first bound, \eqref{core:bluegap} and \(v_1(d)<\eta\)
give \(v_1(T+d)<v_1(T+h)<\alpha+v_1(t)-v_1(p)\),
and \(\alpha<\tau_1(J)\).
For agent~\(3\), replace \(p\) by the cheaper \(t\) in \(J\).
For agent~\(2\), replace \(d\) by the cheaper \(h\) in \(M_0\)
and use \eqref{core:bluemprice}.

Consider the complete allocation \(H,T+d,D_0\) to agents~\(1,2,3\),
respectively. Agent~\(1\) prefers \(H\) to both other bundles
by \eqref{core:blueH} and \(v_1(D_0)<\alpha\).
Agent~\(2\) covers \(H\) on deletion and \(D_0\) in full since
\(v_2(T+d)>v_2(P_1)>f_2>v_2(D_0)\) and \(\tau_2(H)<f_2\).
All three agents meet their floors, and agent~\(3\) covers \(H\)
on deletion. Since no complete feasible allocation exists,
she must strongly envy \(T+d\). In particular,
\(v_3(T+d)>v_3(D_0)>f_3\).

To remove this envy, we repartition the goods outside \(J\)
in \(M-S\) before exchanging \(p\) and \(t\).
Apply Lemma~\ref{core:light}(i) at \(J\) with endpoints \(1,3\)
and light bundle \(P_1\). Indeed, \(v_1(P_1)<\tau_1(J)\),
\(v_3(P_1)<f_3\), and
\(v_2(T+d)>v_2(P_1)>\max\{f_2,\tau_2(J)\}\).
This gives a partition \(U,\widehat T'\) of \(P_1+T+d\)
balanced for agent~\(2\). Each part is worth at least \(v_2(P_1)\)
to agent~\(2\), less than \(\tau_1(J)\) to agent~\(1\), and less
than \(f_3\) to agent~\(3\). Let \(U\) be the part containing \(t\).
Since \(v_3(T+d)>f_3>v_3(\widehat T')\), subtracting
\(v_3(\widehat T')\) from \(v_3(P_1+T+d)\) gives
\(v_3(U)>v_3(P_1)\).

Exchange \(t\) in \(U\) for \(p\) in \(J\), and give
agents~\(1,2,3\), respectively, the bundles
\[
                           H,\qquad \widehat T',\qquad U-t+p .
\]
Agent~\(1\) prefers \(H\) to both other bundles since
\(v_1(H)>\tau_1(J)>\alpha\) and \(v_1(p)<v_1(t)\).
Agent~\(2\) receives at least \(v_2(P_1)>f_2\) and covers \(H\)
on deletion by \eqref{core:blueH}. She also covers \(U-t+p\)
on deletion, since \(v_2(p)<v_2(t)\) and balance gives
\(\tau_2(U-t+p)\le\tau_2(U)\le v_2(\widehat T')\).
Finally, \(v_3(U)>v_3(P_1)\) gives
\(v_3(U-t+p)>v_3(P_1-t+p)=v_3(D_0)>f_3\).
Thus agent~\(3\) covers \(\widehat T'\) in full and \(H\) on
deletion. This complete feasible allocation rules out the last
case and proves the proposition.
\end{proof}

\subsubsection{Combining the three assertions}\label{step:marks}
\begin{proof}[Completion of the proof of Lemma~\ref{lem:marks}]
Part~(i) was established in Section~\ref{s:end}.
It remains to prove parts~(ii) and~(iii).
Fix either inactive helper as agent~\(2\).

For (ii), Proposition~\ref{main:price}(ii) rules out equality
of either cross value with the corresponding floor. If
\(v_2(P_1)>f_2\), then \(v_1(P_2)>f_1\) by
Proposition~\ref{core:cross}. If \(v_2(P_1)<f_2\), then
\(v_1(P_2)<f_1\) by Proposition~\ref{core:opposite}.
Thus the two cross values are either both above or both below
their respective floors.

Finally, Proposition~\ref{core:high} shows that every Pareto
maximal mark for this choice of agent~\(2\) is low, proving (iii).
\end{proof}

\section{Proof of Lemma~\ref{lem:exchange}}
\label{append:exchange}

In Section~\ref{sec:vary}, we used the results of
Appendix~\ref{append:marks} to select a low mark that maximizes
the utility of the active helper. The present appendix proves
Lemma~\ref{lem:exchange}, which describes an exchange at this
mark. Our goal is to construct a feasible partial allocation
of \(M-S\) to which we can apply Theorem~\ref{thm:three}(ii).
As shown in Section~\ref{sec:complete}, completing this
allocation leaves \(S\) free.

Recall that agent~\(3\) values both \(P_1\) and \(P_2\) below
her floor. Let \(t\) be the cheapest good in \(P_1\) for
agent~\(3\). Replacing \(t\) by the spare good \(h\) gives
a bundle \(J=P_1-t+h\) that she prefers even to \(S\)
by \eqref{eqn:J}.
Giving \(T,P_2+t,J\) to agents~\(1,2,3\), respectively,
allocates all of \(M-S\) and meets all three floors.
By Proposition~\ref{main:price}(ii), at least one helper
must therefore strongly envy another.

To identify which comparison fails, we first consider a
different use of \(h\). By the omission property of
Section~\ref{sec:omission}, agent~\(1\) at \(P_1\) strongly
envies \(T+h\), since agent~\(2\) at \(P_2\) covers \(T+h\)
in full. Choose \(I+h\subseteq T+h\) inclusion-minimal among
the bundles that agent~\(1\) prefers to \(P_1\).
If \(I+h\) met agent~\(3\)'s floor, giving it to her while
the other two helpers kept their bundles would yield a feasible
partial allocation in which agent~\(1\) envies agent~\(3\).
Section~\ref{core:redchapter} rules out this possibility
by applying the results of Appendix~\ref{append:common-four}
to this envy edge. In particular, Lemma~\ref{comb:split}
restricts how we can divide the unused goods \(T-I\)
between agents~\(1\) and \(2\).

Section~\ref{l:first} shows that agent~\(1\) values \(J\)
below her floor and hence prefers \(T\) to \(J\).
In Section~\ref{l:middle} we show that replacing
\(h\) by \(t\) in \(I+h\) gives a bundle that agent~\(2\)
prefers to \(P_2\). A minimal subset of \(I+t\) that she
still prefers to \(P_2\) must contain \(t\), since she values
all of \(T\) below her floor. Writing this subset as \(T-U+t\),
we have \(v_2(U)<v_2(t)\).

In Section~\ref{l:final} we return to the allocation
\(T,P_2+t,J\) and show that the only violation of EFX is
agent~\(1\)'s strong envy of \(P_2+t\). Since she prefers
\(T\) to \(P_2\), any deletion of \(P_2+t\) that she prefers
to \(T\) must retain \(t\). Section~\ref{l:pair} shows that
we can choose \(e\in P_2\) so that agent~\(1\) prefers
\(P_2-e+t\) to \(T\) and agent~\(2\) values it below her floor.

Both candidate bundles \(P_2-e+t\) and \(T-U+t\) require \(t\).
We give \(P_2-e+t\) to agent~\(1\). Sections~\ref{l:displace}
and~\ref{l:cheapest} show how to exchange \(e\) for a good
\(z\in P_1-t\) from agent~\(3\)'s bundle \(J\). Agent~\(2\)
then receives \(T-U+z\), leaving precisely \(U\) unallocated.
We also show that \(t\) is the cheapest good in \(P_2-e+t\)
for agent~\(2\). Thus \(v_2(U)<v_2(t)\) ensures that she values
every unused good less than every good in agent~\(1\)'s bundle,
as required by Theorem~\ref{thm:three}(ii).
Section~\ref{step:exchange} verifies
all the conclusions of Lemma~\ref{lem:exchange}.

\subsection{A minimal improvement at the selected mark}
\label{core:redchapter}

\subsubsection{How agent~\(3\) values an improvement for agent~\(1\)}

Fix the low mark chosen after Lemma~\ref{lem:selection}.
We will repeatedly use two restrictions on exchanges that
produce another mark, even when the second holder changes.
First, no such exchange can increase agent~\(1\)'s utility,
since \(v_1(P_1)\) is maximal over all marks. Second, an
exchange that preserves \(P_1\) cannot leave a spare good
that agent~\(1\) values less than \(h\). Indeed, by
\eqref{eqn:reddata}, both possible second holders value
\(P_1\) below their respective floors. Lemma~\ref{lem:marks}(ii)
therefore implies that every mark with this \(P_1\) is low,
and we chose \(h\) to minimize \(v_1(h)\) among all low marks
attaining the maximum.

We consider the three helpers on \(M-S\) with utility floors
\(f_i=\tau_i(S)\). Unless otherwise indicated, we list their
bundles in the order \(1,2,3\). In this subsection we use
\(U,e,z\) as local notation. We choose the set \(U\) and
the goods \(e,z\) of Lemma~\ref{lem:exchange} in
Sections~\ref{l:pair}--\ref{l:cheapest}.

By Proposition~\ref{main:price}(ii), any complete allocation
of \(M-S\) that meets all three floors must violate EFX.
Thus, once we verify all but one of the EFX comparisons for
such an allocation, we know which helper strongly envies whom.
The same proposition rules out a witness in any feasible
partial allocation. For allocations to two helpers, we will
frequently use the omission property and the support bound
of Proposition~\ref{prop:physical}.

By \eqref{eqn:reddata}, agent~\(1\) prefers some deletion of
\(T+h\) to \(P_1\). Starting with such a deletion, we can
continue removing goods as long as this preference is preserved.
In Section~\ref{sec:envybounds}, minimality meant that no proper
subset improved any helper's utility. Here we test minimality
for agent~\(1\) alone. She prefers the resulting bundle \(W\)
to \(P_1\) and, by genericity, \(P_1\) to every deletion of \(W\).

\begin{proposition}[Minimal improvements for agent~\(1\)]\label{core:red}
For every \(W\subseteq T+h\) that is inclusion-minimal subject
to \(v_1(W)>v_1(P_1)\), we have \(v_3(W)<f_3\).
\end{proposition}

We first record two consequences of \eqref{eqn:reddata} that
do not depend on \(W\). Replacing agent~\(3\)'s cheapest
good in either \(P_1\) or \(P_2\) by \(h\) gives her a
bundle she prefers to \(S\). For replacements in \(P_1\),
we also show how agent~\(2\)'s ability to lose a good from
\(P_2\) restricts who can take the new bundle.

\begin{lemma}\label{core:redbasic}
Let \(t,p\) be cheapest in \(P_1,P_2\), respectively, for agent~\(3\).
Then
\[
                  v_3(P_1-t+h)>v_3(S),\qquad v_3(P_2-p+h)>v_3(S).
\]
For \(t'\in P_1\), put \(J_{t'}=P_1-t'+h\).
If \(v_3(J_{t'})>f_3\) and \(\tau_2(P_2)>f_2\), then
\[
                     v_1(J_{t'})<f_1,\qquad v_2(J_{t'})<f_2,\qquad v_1(t')>2v_1(h).
\]
\end{lemma}
\begin{proof}
Both \(P_1+h,P_2\) and \(P_1,P_2+h\) are supports for agents~\(1\) and \(2\),
since \(v_1(P_2+h)<v_1(P_1)\) and \(v_2(P_1+h)<v_2(P_2)\).
Agent~\(3\) values \(P_1,P_2\) below her floor. In each case
the support bound forces her to value a deletion of the bundle
containing \(h\) above \(v_3(S)\). This deletion must keep \(h\),
so removing \(t\) and \(p\), respectively, gives the first two bounds.

Now assume \(v_3(J_{t'})>f_3\) and \(\tau_2(P_2)>f_2\).
Suppose \(v_1(J_{t'})>f_1\). Both agents~\(1\) and \(3\) can
take \(J_{t'}\) opposite agent~\(2\) at \(P_2\), with \(t'\) unused,
since \(v_1(P_2)<f_1,\ v_3(P_2)<f_3\) and \(v_2(J_{t'})<v_2(P_2)\).
Lemma~\ref{core:unused}(i) gives \(v_2(T+t')>v_2(P_2)\), so
\(v_2(t')>v_2(h)\) and \(v_2(J_{t'})<f_2\). Give agent~\(2\)
a deletion of \(P_2\) worth more than \(f_2\) to her and agent~\(3\)
the bundle \(J_{t'}\). Both prefer their bundles to \(T\) and to
each other's bundles. Since \(t'\) and the good removed from \(P_2\)
are unused, Lemma~\ref{core:unused}(ii) contradicts \(v_1(J_{t'})>f_1\).
Thus \(v_1(J_{t'})<f_1\), giving \(v_1(t')>2v_1(h)\).
The partial triple \(T,P_2,J_{t'}\) is now feasible, and agent~\(2\)
envies nobody since \(v_2(P_2)>v_2(J_{t'}),v_2(T)\).
Observation~\ref{c:noenvy} gives \(v_2(J_{t'})<f_2\).
\end{proof}

\subsubsection{Splitting the goods outside the improvement}

Fix \(W\) as in Proposition~\ref{core:red}. Since
\(v_1(T)<v_1(P_1)<\tau_1(T+h)\), every such \(W\) contains \(h\),
and minimality makes \(W\) a proper subset of \(T+h\). Write
\[
                 W=I+h,\qquad Z=T-I,\qquad \beta=v_2(P_2)-f_2 .
\]
We have
\begin{equation}\label{core:improve}
       v_1(Z)<\min\{v_1(h),v_1(T)-f_1\},\quad v_1(I)>f_1,\quad
       \tau_1(W)<v_1(P_1)<v_1(W).
\end{equation}
To prove Proposition~\ref{core:red}, suppose for the rest of this
subsection that \(v_3(W)>f_3\).
In particular \(v_3(Z)<v_3(h)\) since \(v_3(T)<f_3\).
For \(i=1,3\) put \(d_i=\max\{f_i,\tau_i(W)\}\).

The partial triple \(P_1,P_2,W\) is feasible by
\eqref{eqn:reddata}, \eqref{core:improve}, and
\(v_2(P_2)>v_2(T+h)\). Agent~\(1\) envies agent~\(3\),
so by Lemma~\ref{c:oneedge} this is the only envy edge.
Since the goods outside \(W\) in \(M-S\) are \(P_2+P_1+Z\),
\eqref{c:envyprices} gives
\begin{equation}\label{core:isolated}
  v_2(W)<f_2,\qquad v_2(P_1+Z)>v_2(P_2),\qquad
  v_i(P_2+P_1+Z)<2d_i\quad(i=1,3).
\end{equation}
Since agent~\(2\) prefers \(P_1+Z\) to \(P_2\), we can
try giving her \(P_1\) with just part of \(Z\). We will show
that a single good \(g\in Z\) suffices even after we remove
her cheapest good from \(P_1\). This frees \(P_2\) for
agent~\(3\), who can take it with her cheapest good replaced
by \(h\). Giving both removed goods to agent~\(1\) along
with \(T-g\) will yield a complete feasible allocation.

To find \(g\), we first determine which subsets of \(Z\)
bring \(P_1\) above agent~\(2\)'s floor.
With \(W\) fixed and agents~\(1,3\) as its endpoints,
we have \(d_2=\max\{f_2,\tau_2(W)\}=f_2\),
and \(P_2\) is compatible with \(W\) since \(v_2(P_2)>f_2\) and
\(v_1(P_2)<f_1,\ v_3(P_2)<f_3\).

\begin{lemma}\label{core:redsplit}
Each split \(Z=G+H\) satisfies exactly one of the two systems
\begin{align}
 &v_2(P_1+H)>f_2,\quad \tau_2(P_1+H)>v_2(P_2+G),\quad
                  v_3(P_2+G)<d_3,\label{core:splitplus}\\
 &v_2(P_1+H)<f_2,\quad \tau_3(P_2+G)>v_3(W),\quad
          v_3(P_1+H)<f_3,\quad v_1(P_1+H)<v_1(W).\label{core:splitminus}
\end{align}
\end{lemma}

\begin{proof}
Apply Lemma~\ref{comb:split} with \(x=3,\ i=1,\ j=2\)
and bundles \(W,P_1,P_2\) in that order. The two systems follow from
\eqref{comb:yes} and \eqref{comb:no}, respectively.
\end{proof}

Let \(z\) be cheapest for agent~\(2\) in \(P_1\). Then
\begin{equation}\label{core:redz}
       v_2(P_1-z+Z)>v_2(P_2),\qquad v_3(P_2+h)>v_3(P_2+Z)>v_3(W).
\end{equation}
The first bound follows from \eqref{comb:delete} and monotonicity.
For the second, \(v_2(P_1)<f_2\) gives \eqref{core:splitminus}
at \(H=\varnothing\), and \(v_3(h)>v_3(Z)\).

By Lemma~\ref{comb:split}, it suffices to identify the goods
of \(Z\) that must go to \(P_1\). We can recognize each such
good by the value agent~\(3\) assigns to it together with \(P_2\).

\begin{lemma}\label{core:redsingle}
Let \(\mathcal G\) consist of the goods \(g\in Z\) with
\(v_3(P_2+g)>d_3\). Then \(\mathcal G\ne\varnothing\), and
\eqref{core:splitplus} holds exactly when \(\mathcal G\subseteq H\).
For every \(g\in\mathcal G\),
\begin{equation}\label{core:singlered}
 v_2(P_1+Z-g)<f_2,\qquad v_2(g)>\beta+v_2(z),\qquad
                            v_3(P_2-p+g)>v_3(W),
\end{equation}
where \(p\) is cheapest for agent~\(3\) in \(P_2\).
\end{lemma}

\begin{proof}
Take \(G=\{g\}\) in Lemma~\ref{comb:split} with the same
identifications. If \(g\in E\), then
\(v_3(P_2+g)\ge\tau_3(P_2+g)>v_3(W)>d_3\).
Otherwise \(v_3(P_2+g)<d_3\). Thus \(\mathcal G=E\), giving
nonemptiness and the equivalence.
For \(g\in\mathcal G\), taking \(G=\{g\}\) in \eqref{core:splitminus}
gives the first bound in \eqref{core:singlered}. Comparing it with
\(v_2(P_1-z+Z)>v_2(P_2)\) gives the second. For the last, a deletion
of \(P_2+g\) worth more than \(v_3(W)\) to agent~\(3\) must keep \(g\),
so we may remove \(p\).
\end{proof}

\subsubsection{Comparing the cheapest goods for agent~\(2\)}

To show that \(\mathcal G\) consists of just one good, we will
compare \(P_1-z+Z\) with \(P_2+z\) at \(W\). By
\eqref{core:redz}, agent~\(2\) prefers the former to \(P_2\).
She therefore covers \(P_2+z\) on deletion if \(z\) is her
cheapest good in it. Let \(e\) be her cheapest good in \(P_2\).
We shall prove
\[
                   v_2(h)<v_2(z)<v_2(e),\qquad v_1(z)<v_1(h).
\]
We begin by comparing \(e\) with the spare good \(h\).

\begin{lemma}\label{core:redcheap}
We have \(v_2(e)>v_2(h)\).
\end{lemma}
\begin{proof}
Suppose \(v_2(e)<v_2(h)\). Take any \(g\in\mathcal G\) and
put \(U=P_2-e+h\). First replace \(e\) by \(g\) instead of \(h\)
so that agent~\(3\) can keep \(W\). In \(P_1,P_2-e+g,W\),
agents~\(1\) and \(2\) meet their floors and satisfy EFX since
\(\tau_1(W),v_1(P_2+g)<v_1(P_1)\), \(v_2(P_2-e+g)>v_2(P_2)\)
and \(v_2(P_1),v_2(W)<f_2\).
If the triple were feasible, the envy edge \(1\to 3\) would
give \(v_2((M-S)-W)>2v_2(P_2-e+g)\) by \eqref{c:envyprices}.
Yet after removing \(P_2-e+g\) from \((M-S)-W\) we have
\[
            v_2(P_1+Z-g+e)<f_2+v_2(h)<v_2(P_2)<v_2(P_2-e+g)
\]
by \eqref{core:singlered}, a contradiction.
Since \(v_3(P_1)<f_3\), agent~\(3\) must strongly envy \(P_2-e+g\),
so \(\tau_3(P_2-e+g)>v_3(W)\). Replacing \(g\) by \(h\), which
agent~\(3\) values more, gives the first inequality in
\begin{equation}\label{core:cheapc}
            \tau_3(U)>v_3(W)>v_3(P_1+e).
\end{equation}
For the second, \(v_3(P_1+e)<d_3\) by \eqref{core:isolated}, since
\(P_1+e\) is disjoint from \(P_2-e+g\) in \(P_2+P_1+Z\).

Now \(v_2(U)>v_2(P_2)\). If \(v_1(P_1)>f_1+v_1(e)\), then \(P_1,U\)
would be a mark for agents~\(1\) and \(2\) with spare \(e\), as
\(v_1(U)<v_1(P_1)\) and \(v_2(U)>f_2+v_2(e)\). This contradicts
\(v_3(U)>f_3\) by Lemma~\ref{lem:marks}(i). Thus
\begin{equation}\label{core:cheapa}
          v_1(e)>v_1(P_1)-f_1>v_1(h),\qquad v_1(U)<f_1,\qquad \tau_1(P_1)<v_1(T).
\end{equation}
For the last bound, suppose agent~\(1\) prefers a deletion of
\(P_1\) to \(T\). Give her that deletion and agent~\(3\) the bundle
\(U\). They leave \(e\) and the deleted good unused, so
Lemma~\ref{core:unused}(ii) contradicts \(v_2(U)>f_2\).

Choose \(r\in P_2-e\) such that \(L=P_2-e-r+h\) realizes
\(\tau_3(U)\). Removing \(h\) cannot suffice by
\(v_3(P_2)<f_3\). With \(e,r\) unused, agent~\(1\) at \(P_1\) and
agent~\(3\) at \(L\) give \(v_2(L)<f_2\) by Lemma~\ref{core:unused}(ii).

Now consider \(P_1+e,P_2-e,W\). Agent~\(1\) covers both rivals
in full since \(v_1(P_1+e)>v_1(T+h)\) by \eqref{core:cheapa}.
Agent~\(3\) covers \(P_1+e\) in full by \eqref{core:cheapc}.
As \(v_2(P_2-e)>f_2>v_2(W)\), agent~\(1\) would witness toward
\(W\) unless agent~\(2\) strongly envied \(P_1+e\).
The deletion that agent~\(2\) prefers to \(P_2-e\) must keep \(e\)
since \(v_2(P_1)<f_2\). We may therefore remove \(z\).
Writing \(H=P_1-z+e\), we obtain
\begin{equation}\label{core:cheapb}
 v_2(H)>v_2(P_2-e)>f_2,\qquad 2v_2(e)>v_2(P_2)-v_2(P_1)+v_2(z)>v_2(h)+v_2(z).
\end{equation}
In particular \(v_2(z)<v_2(e)\).
At \(H,L\), agents~\(2\) and \(3\) each prefer their own bundle
to \(T\) and to the other's bundle, since \(v_2(L)<f_2\) and
\(v_3(H)\le\tau_3(P_1+e)<v_3(L)\).
They leave \(r,z\) unused, so Lemma~\ref{core:unused}(ii) gives
\begin{equation}\label{core:cheaph}
      v_1(H)<f_1,\qquad v_1(z)>v_1(e)+v_1(P_1)-f_1>v_1(e+h).
\end{equation}

By \eqref{core:redz} and \eqref{core:cheapb},
\[
              v_2(H+Z)>v_2(P_2)+v_2(e)>v_2(U),\qquad v_2(I+z)<f_2 .
\]
The last bound uses \(v_2(Z)>v_2(z)\) from \eqref{core:redz}.
Also \(v_1(I+z)>v_1(W)>v_1(P_1)>v_1(H+Z),v_1(U)\) by
\eqref{core:cheaph} and \eqref{core:improve}.
If \(v_3(z)<v_3(h)\), then \(v_3(I+z)<v_3(W)<v_3(U)\).
In the complete allocation \(I+z,H+Z,U\), agents~\(1\) and \(2\)
envy nobody. Thus agent~\(3\) must strongly envy \(H+Z\), giving
\(v_3(H+Z)>v_3(U)\).
But now agents~\(2\) and \(3\) can each take either \(H+Z\) or \(U\)
against agent~\(1\) at \(I+z\), violating Lemma~\ref{core:cut}.
Therefore \(v_3(z)>v_3(h)\).

Put \(G=P_2-e+z\). We have
\[
             v_3(G)>v_3(U)>v_3(W)>v_3(P_1+e)>v_3(H+h)
\]
and \(v_2(H)>\tau_2(G)=v_2(P_2-e)\), since \(v_2(z)<v_2(e)\)
and \(e\) was cheapest in \(P_2\). If \(v_1(G)>f_1\),
both agents~\(1\) and \(3\) could take either \(W\) or \(G\) against
agent~\(2\) at \(H\), using \(v_1(H)<f_1,\ v_3(H)<v_3(W)\) and \(v_2(W)<f_2\).
This is another common cut. Thus \(v_1(G)<f_1\).

Finally use the complete triple \(T,H+h,G\). Agent~\(2\)
covers \(T\) in full and \(G\) on deletion, and agent~\(3\)
covers both rivals in full. To see that agent~\(1\) covers
\(H+h\) on deletion, write \(u=v_1(T)-f_1>0\).
By \eqref{core:cheapa}, each good of \(P_1\) is worth more to
agent~\(1\) than \(v_1(P_1)-v_1(T)>v_1(h)-u\).
Both \(e\) and \(h\) are also worth more than \(v_1(h)-u\). Hence
\[
                 \tau_1(H+h)<v_1(H)+u<f_1+u=v_1(T).
\]
Together with \(v_1(G)<f_1\), this gives a complete feasible
allocation, a contradiction.
\end{proof}

\begin{lemma}\label{core:redorder}
We have \(v_2(z)<v_2(e)\).
\end{lemma}
\begin{proof}
Suppose \(v_2(z)>v_2(e)\). Put
\[
                    R_0=P_2-e,\qquad F=P_1+e,\qquad U_0=R_0+h .
\]
By \eqref{core:redz}, \(v_2(Z)>v_2(z)>v_2(e)\). Thus agent~\(2\)
prefers \(R_0+Z\) to \(P_2\) and covers \(F,W\) on deletion,
since \(\tau_2(F)=v_2(P_1)<f_2\) and \(v_2(W)<f_2\).
Also \(v_1(R_0+Z)<v_1(P_1)<v_1(W)\).

We must have \(\tau_3(R_0+Z)>v_3(W)\). Indeed, suppose
it is smaller. If \(v_3(F)>v_3(W)\), then agents~\(1\) and \(3\) can
both take either \(F\) or \(W\) against agent~\(2\) on \(R_0+Z\),
violating Lemma~\ref{core:cut}. If \(v_3(F)<v_3(W)\), the
complete triple \(F,R_0+Z,W\) is feasible, since \(v_1(F)>\tau_1(W)\).
Consequently
\begin{equation}\label{core:redorder1}
       v_3(U_0)>v_3(W)+v_3(h)-v_3(Z)>v_3(W),\qquad v_3(F)<d_3,
\end{equation}
the last by the total in \eqref{core:isolated}.
The support \(F,U_0\) for agents~\(1\) and \(3\) now forces
\(\tau_2(U_0)>v_2(S)\), since \(v_1(U_0)<v_1(P_1)<v_1(F)\)
and \(\tau_2(F)<f_2\). By Lemma~\ref{core:redcheap},
\[
                       v_2(R_0)=\tau_2(U_0)>v_2(S).
\]

The partial triple \(F,R_0,W\) is feasible. Since
\(v_1(W)>f_1>v_1(R_0)\), agent~\(1\) would witness toward \(W\)
unless \(v_1(W)>v_1(F)\).
In particular \(v_1(e+Z)<v_1(h)\) and \(v_1(P_1)>f_1+v_1(e)\).
As a second envy edge is impossible, agent~\(2\) has no envy,
and \(v_2(F)<f_2\). Also \(v_3(F)<f_3\), or agents~\(1\) and \(3\) could take
either \(F\) or \(W\) against agent~\(2\) at \(R_0\).
The support \(F,U_0\) for agents~\(1\) and \(2\) therefore forces
\(v_3(U_0)>v_3(S)\). If \(v_3(U_0)>f_3+v_3(e)\), the pair \(P_1,U_0\)
is a mark for agents~\(1\) and \(3\) with spare \(e\) since \(v_3(P_1)<f_3\)
and \(v_1(U_0)<v_1(P_1)\). Yet \(v_2(U_0)>f_2\), contrary to
Lemma~\ref{lem:marks}(i). Hence
\begin{equation}\label{core:redorder2}
                f_3+v_3(e)>v_3(U_0)>v_3(W)+v_3(h)-v_3(Z) .
\end{equation}

Take \(t\) cheapest for agent~\(3\) in \(P_1\) and put \(J=P_1-t+h\).
As \(v_2(R_0)>f_2\), Lemma~\ref{core:redbasic} gives
\[
      v_3(J)>v_3(S),\quad v_3(t)<v_3(h),\quad v_1(J)<f_1,\quad
      v_2(J)<f_2,\quad v_1(t)>2v_1(h).
\]
Define \(V=I+t,\ Q_0=P_1-t+e+Z,\ G=J+e\). By \eqref{core:redorder2},
\[
 v_3(G)>f_3+v_3(e)>v_3(U_0)>v_3(W)+v_3(h)-v_3(Z).
\]
Thus \(v_3(Q_0)=v_3(G)-v_3(h)+v_3(Z)>v_3(W)\).
Also \(v_3(U_0)>v_3(R_0+Z)\) since \(v_3(h)>v_3(Z)\), and
\(v_3(U_0)>v_3(W)>v_3(V)\) since \(v_3(t)<v_3(h)\).
In \(V,R_0+Z,G\), agent~\(3\) covers both rivals in full.
Agent~\(1\) values \(V\) above \(P_1+h\), and \(G\) below
\(P_1\), by \(v_1(t)>2v_1(h)>v_1(e+h)\). Agent~\(2\) covers \(G\)
in full since \(v_2(G)<v_2(F)+v_2(h)<v_2(P_2)\).
Since the allocation is complete, agent~\(2\) must strongly envy \(V\).
In particular,
\(v_2(V)>v_2(R_0+Z)>v_2(P_2)\). This implies \(v_2(t)>v_2(Z)\),
since \(V=T-Z+t\) and \(v_2(T)<v_2(P_2)\).
In particular \(v_2(Q_0)<v_2(F)<f_2\). But now \(W,R_0,Q_0\)
is feasible, since \(v_1(Q_0)<v_1(P_1)\), \(v_2(W)<f_2\) and
\(v_3(Q_0)>v_3(W)>f_3>v_3(R_0)\). Agent~\(3\) witnesses toward
\(W\), proving the lemma.
\end{proof}

\begin{lemma}\label{core:redaz}
We have
\[
                v_1(z)<v_1(h),\qquad v_2(e)>v_2(z)>\beta>v_2(h).
\]
\end{lemma}
\begin{proof}
Suppose \(v_1(z)>v_1(h)\). Put
\(Q_0=P_1-z+Z,\ L=I+z,\ J_z=P_1-z+h\).
We know \(v_2(Q_0)>v_2(P_2)\) by \eqref{core:redz} and
\(v_2(L)<f_2\) since \(v_2(Z)>v_2(z)\). Also
\[
  v_1(L)>v_1(W)>v_1(P_1)>\max\{v_1(P_2+h),v_1(P_2+Z),v_1(Q_0),v_1(J_z)\}.
\]
If \(v_3(z)<v_3(h)\), then \(v_3(L)<v_3(W)<v_3(P_2+h)\).
In \(L,Q_0,P_2+h\), agent~\(1\) covers both rivals in full.
Agent~\(2\) covers \(L\) in full and \(P_2+h\) on deletion since
\(\tau_2(P_2+h)=v_2(P_2)\). As this allocation is complete,
agent~\(3\) must strongly envy \(Q_0\), so \(v_3(Q_0)>v_3(P_2+h)\).
Hence
\(v_3(J_z)>v_3(Q_0)>v_3(P_2+h)>v_3(P_2+Z)\), and \((L,P_2+Z,J_z)\)
is a complete feasible triple, since \(v_2(J_z)<f_2+v_2(h)<v_2(P_2)\).
Thus \(v_3(z)>v_3(h)\).

This gives \(v_3(Q_0)<v_3(P_1)<f_3\) and \(v_3(P_2+z)>v_3(P_2+h)>v_3(W)\).
In the complete allocation \(W,Q_0,P_2+z\), agent~\(2\) covers
\(W\) in full and \(P_2+z\) on deletion since
\(\tau_2(P_2+z)=v_2(P_2)\) by Lemma~\ref{core:redorder}.
Agent~\(3\) covers both rivals in full. Since \(v_1(Q_0)<v_1(W)\),
agent~\(1\) must strongly envy \(P_2+z\).
Thus agents~\(1\) and \(3\) could each take either \(W\) or \(P_2+z\)
against agent~\(2\) at \(Q_0\), a contradiction by Lemma~\ref{core:cut}.

Consequently \(v_1(z)<v_1(h)\) and \(v_1(P_1-z+h)>v_1(P_1)\).
If \(v_2(z)<\beta\), then \(P_1-z+h,P_2\) is a mark with
spare \(z\), since \(v_2(P_1-z+h)<f_2+v_2(h)<v_2(P_2)\)
and \(v_1(P_1)>f_1+v_1(z)\). This contradicts the maximum of \(v_1(P_1)\).
Equality \(v_2(z)=\beta\) would give \(v_2((S-a)+z)=v_2(P_2)\)
for \(a\) cheapest in \(S\) for agent~\(2\), contrary to genericity.
Together with Lemma~\ref{core:redorder} this proves the bounds.
\end{proof}

\subsubsection{Why only one good of \(Z\) can belong to \texorpdfstring{\(\mathcal G\)}{G}}

We can now show that each \(g\in\mathcal G\) is worth more
to agent~\(3\) than \(p\) and \(z\) together, where \(p\)
is her cheapest good in \(P_2\). To see why two such goods
cannot both lie in \(Z\), consider how much agent~\(3\)
gains over her floor when \(h\) replaces \(p\). Put
\[
                   U=P_2-p+h,\qquad u=v_3(U)-f_3 .
\]
Thus \(v_3(U)>v_3(S)>f_3\) by Lemma~\ref{core:redbasic}.

\begin{lemma}\label{core:onlyg}
The family \(\mathcal G\) of Lemma~\ref{core:redsingle}
consists of a single good \(g\). With \(D_0=Z-g\)
and \(V=P_2-p+g\), we have
\begin{equation}\label{core:onlygbounds}
\begin{gathered}
 v_2(P_1-z+g)>v_2(P_2+D_0),\qquad v_2(g)>\beta+v_2(z+D_0),\\
 v_3(g)>v_3(p+z),\qquad v_3(P_1+p+D_0)<d_3<v_3(W)<v_3(V)<v_3(U).
\end{gathered}
\end{equation}
Moreover, the excess \(u=v_3(U)-f_3\) satisfies
\begin{equation}\label{core:ub}
 u<\max\{v_3(p),v_3(z)\},\qquad
 u>v_3(p)\ \Longrightarrow\ v_1(p)>v_1(h).
\end{equation}
\end{lemma}

\begin{proof}
Compare \(P_2+z\) and \(P_1-z+Z\) at \(W\). The first contains
the compatible subset \(P_2\). By Lemma~\ref{core:redorder}
and \eqref{core:redz},
\(\tau_2(P_2+z)=v_2(P_2)<v_2(P_1-z+Z)\). Hence both bundles meet
\(d_2=f_2\), and Lemma~\ref{c:comparison} gives \(v_3(P_2+z)<d_3\).
Then for every \(g\in\mathcal G\), \eqref{core:singlered}
gives \(v_3(P_2-p+g)>v_3(W)>v_3(P_2+z)\), or \(v_3(g)>v_3(p+z)\).

To rule out two distinct goods in \(\mathcal G\), we first
prove \eqref{core:ub}. If \(u>v_3(p)\), then
\(v_3(U)>f_3+v_3(p)\). In that case, if \(v_1(p)<v_1(h)\),
the mark \(P_1,U\) for agents~\(1\) and \(3\) with
spare \(p\) would preserve \(P_1\) and leave a cheaper spare
good for agent~\(1\), since \(v_1(U)<v_1(P_1)\), \(v_3(U)>v_3(S)\)
and \(v_3(P_1)<f_3\). This contradicts the tie rule, proving
the implication in \eqref{core:ub}.
If \(u\) exceeded both \(v_3(p)\) and \(v_3(z)\), we would
have \(v_1(p)>v_1(h)>v_1(z)\), and \(P_1-z+p,U\) for agents~\(1\) and \(3\)
would be a mark with spare \(z\). Indeed,
\(v_1(P_1-z+p)>v_1(P_1)>f_1+v_1(z)\) and
\(v_3(P_1-z+p)<f_3+v_3(p)<v_3(U)\).
This contradicts maximality of \(v_1(P_1)\). Genericity excludes
\(u=v_3(p)\) and \(u=v_3(z)\), since \(f_3\) is the value of a
nonempty subset of \(S\) disjoint from \(U,p,z\).

For distinct \(g,g'\in\mathcal G\), we would have
\[
       u>v_3(h)-v_3(g)>v_3(g')>\max\{v_3(p),v_3(z)\}
\]
by \(v_3(P_2-p+g)>f_3\) and \(v_3(Z)<v_3(h)\). Thus \(g\) is unique.
Apply \eqref{core:splitplus} with \(H=\{g\}\).
Since \(v_2(P_1)<f_2\), any deletion of \(P_1+g\) that agent~\(2\)
prefers to \(P_2+D_0\) must keep \(g\). We may therefore remove \(z\),
giving both bounds for agent~\(2\).
The last bounds for agent~\(3\) now follow from \eqref{core:singlered},
\(v_3(g)<v_3(h)\), and the total bound
\(v_3(V)+v_3(P_1+p+D_0)<2d_3\).
\end{proof}

\begin{lemma}\label{core:redp}
We have \(v_1(p)>v_1(z)\). If \(v_2(V)>f_2\) then
\(u>v_3(p)\) and \(v_1(p)>v_1(h)\).
\end{lemma}
\begin{proof}
If \(u>v_3(p)\), then \(v_1(p)>v_1(h)>v_1(z)\) by
\eqref{core:ub} and Lemma~\ref{core:redaz}. Suppose \(u<v_3(p)\).
Every deletion of \(V\) is worth less to agent~\(3\) than \(f_3\),
since \(v_3(V)<v_3(U)=f_3+u\) and she values each good in \(V\)
above \(p\). If \(v_2(V)>f_2\), the allocation \(P_1,V,W\) is
feasible. Agent~\(1\) covers \(W\) on deletion by \eqref{core:improve}
and prefers \(P_1\) to \(V\) since \(v_1(V)<v_1(P_2+g)<v_1(P_1)\).
Also \(v_2(P_1),v_2(W)<f_2\) and \(v_3(P_1)<f_3\).
But agent~\(1\) envies \(W\) and agent~\(3\) envies \(V\),
contrary to Lemma~\ref{c:oneedge}. Thus \(v_2(V)<f_2\).

Then \(v_2(p)>\beta+v_2(g)\), so \(v_2(P_1-z+p)>v_2(P_2)\)
by \eqref{core:onlygbounds}. Consider \(W,P_1-z+p,V\).
Agent~\(2\) covers both other bundles in full since \(v_2(W),v_2(V)<f_2\).
Agent~\(1\) prefers \(W\) to \(V\). If she also covered
\(P_1-z+p\) on deletion, the allocation
would be feasible and agent~\(3\) would witness toward \(W\), since
\(v_3(P_1-z+p)<d_3<v_3(W)<v_3(V)\).
Thus \(\tau_1(P_1-z+p)>v_1(W)>v_1(P_1)\), giving \(v_1(p)>v_1(z)\).
\end{proof}

\subsubsection{Removing goods from \texorpdfstring{\(P_1+g\)}{P1+g}}

We would like to give \(P_1-z+g\) to agent~\(2\).
By \eqref{core:onlygbounds}, she prefers this bundle to \(P_2+D_0\).
We also need agents~\(1\) and \(3\), the endpoints at \(W\), to
value it below \(d_1\) and \(d_3\), respectively. We do not yet
know whether removing \(z\) suffices. We therefore allow further
deletions, always removing the good that costs agent~\(2\) the least.
The next lemma shows that we can reach both upper bounds while
keeping the bundle above the floors of agents~\(1\) and \(2\).
We will then use the restrictions on unused goods to rule out
a second deletion.

\begin{lemma}\label{core:redfold}
For some nonempty \(E\subseteq P_1\) containing \(z\),
with \(b\in E\), \(F=E-b\) and \(Q_0=P_1-E+g\), we have
\begin{equation}\label{core:redfoldbounds}
\begin{gathered}
 v_2(Q_0)>v_2(P_2+D_0+F),\qquad v_2(E)<v_2(g)-\beta-v_2(D_0),\\
           f_1<v_1(Q_0)<d_1,\qquad v_3(Q_0)<d_3 .
\end{gathered}
\end{equation}
If \(E\ne\{z\}\), then \(z\in F\).
\end{lemma}

\begin{proof}
Start with \(P_1+g\). While the remaining bundle is worth
at least \(d_i\) to some endpoint \(i\), remove a cheapest remaining
good for agent~\(2\). Let \(E'\) consist of the goods already removed.
To bound the cost of the next deletion, add every removed good
to the other bundle and compare
\[
                   P_1-E'+g \qquad\text{and}\qquad P_2+D_0+E'.
\]
The second bundle always contains \(P_2\), which is compatible
with \(W\). Initially agent~\(2\) values the first bundle above
\(d_2=f_2\) by \eqref{core:onlygbounds}. As long as this remains
true and some endpoint still values the first bundle at or above
her threshold, the contrapositive of Lemma~\ref{c:comparison} gives
\[
                \tau_2(P_1-E'+g)>v_2(P_2+D_0+E')>f_2 .
\]
Removing the cheapest good for agent~\(2\) realizes the left side,
so her value for the remaining bundle stays above \(f_2\).
The removed good cannot be \(g\), since \(v_2(P_1)<f_2\).
The first deletion is necessary since \(v_1(P_1)>d_1\), and it
removes \(z\) by \eqref{core:onlygbounds}. The process terminates
because each step removes a good of \(P_1\).

Let \(E\) be the removed set, \(b\) its last good, and \(F=E-b\).
Immediately before the last deletion we had \(E'=F\), so the
displayed inequality gives \(v_2(Q_0)>v_2(P_2+D_0+F)\).
Since \(v_2(P_1)<f_2\) and \(v_2(P_2)=f_2+\beta\), this yields
the bound on \(v_2(E)\). The two upper bounds for the endpoints
follow from the stopping rule.

It remains to show that \(Q_0\) still meets agent~\(1\)'s floor.
If \(E=\{z\}\), this follows from \(v_1(P_1)>f_1+v_1(h)\)
and \(v_1(z)<v_1(h)\). Otherwise \(z\in F\), so
\(v_2(Q_0)>v_2(P_2+h)\) by Lemma~\ref{core:redaz}.
Suppose \(v_1(Q_0)<f_1\). Then \(v_1(E)>v_1(g+h)\).
We must have \(v_1(P_2+h)>f_1\). Otherwise \(I,Q_0,P_2+h\)
is a feasible partial triple with agent~\(2\) witnessing toward
\(P_2+h\), since \(v_1(I)>f_1,\ v_2(I)<f_2,\ v_3(P_2+h)>v_3(W)>d_3\)
and \(v_3(I)<f_3\).

We can now transfer all the removed goods to \(T\) in exchange
for \(g\). Put \(L=T-g+E\). We have
\[
            v_1(L)>v_1(T+h)>v_1(P_1)>v_1(P_2+h),\qquad v_2(L)<f_2
\]
since \(v_1(E)>v_1(g+h)\) and \(v_2(E)<v_2(g)\).
If \(v_3(L)<v_3(P_2+h)\), then \((L,Q_0,P_2+h)\)
is a complete feasible triple, since \(v_3(Q_0)<d_3<v_3(P_2+h)\).
If \(v_3(L)>v_3(P_2+h)\), agents~\(1\) and \(3\) can each take either
\(L\) or \(P_2+h\) against agent~\(2\) at \(Q_0\), as
\(v_2(Q_0)>v_2(P_2+h)\) and \(v_1(Q_0)<f_1\). This violates
Lemma~\ref{core:cut}. Thus \(v_1(Q_0)>f_1\).
\end{proof}

\begin{lemma}\label{core:rede}
With the choice in Lemma~\ref{core:redfold},
\[
              v_2(V)<f_2,\qquad v_2(p)>\beta+v_2(g),\qquad E=\{z\}.
\]
\end{lemma}
\begin{proof}
Suppose \(v_2(V)>f_2\), so that \(v_2(p)<v_2(g)+\beta\)
and \(v_1(p)>v_1(h)\) by Lemma~\ref{core:redp}.
Consider \(I+p,Q_0,U\). Agent~\(1\) values \(I+p\)
above \(W\), \(Q_0\) strictly between \(f_1\) and \(v_1(P_1)\),
and \(U\) below \(f_1\). Agent~\(2\) values \(I+p\)
below \(v_2(P_2)\), since \(v_2(I)<f_2-v_2(g)\).
Also \(v_2(U)<v_2(P_2)\) by \(v_2(p)>v_2(h)\). Agent~\(3\) covers
\(I+p\) in full since \(v_3(p)<v_3(g)<v_3(h)\) and
\(v_3(U)>v_3(W)\), and covers \(Q_0\) in full by
\eqref{core:redfoldbounds}. This gives a witness by agent~\(1\)
toward \(Q_0\).

Thus \(v_2(V)<f_2\), or \(v_2(p)>\beta+v_2(g)\). It follows
that \(v_2(U)<f_2\). Put \(H_E=P_1-E+p\). Then \(v_2(H_E)>v_2(P_2)\)
by \(v_2(p)>v_2(g)\) and \eqref{core:redfoldbounds}.
Also \(v_3(H_E)<v_3(W)<v_3(V)\) by \eqref{core:onlygbounds}.
If \(\tau_1(H_E)<v_1(W)\), the triple \(W,H_E,V\)
gives a witness by agent~\(3\) toward \(W\), since \(v_1(V)<v_1(P_1)\)
and \(v_2(W),v_2(V)<f_2\). Hence \(\tau_1(H_E)>v_1(W)\).
Now give \(H_E,U\) to agents~\(2,3\), leaving all of \(E\) unused.
Each prefers her own bundle to \(T\) and to the other's bundle.
If \(|E|\ge2\), Lemma~\ref{core:unused}(ii) gives \(v_1(H_E)<f_1\),
contradicting \(\tau_1(H_E)>v_1(W)>f_1\). Thus \(E=\{z\}\).
\end{proof}

\subsubsection{Reassembling the three bundles}
Under the assumption \(v_3(W)>f_3\), we have found the good
\(g\in T-I\) needed for the proposed allocation. Give
\(P_1-z+g\) to agent~\(2\) and \(P_2-p+h\) to agent~\(3\).
This leaves \(T-g+p+z\) for agent~\(1\). We show that each
agent meets her floor and prefers her bundle to both others,
contradicting Proposition~\ref{main:price}(ii).

\begin{proof}[Completion of the proof of Proposition~\ref{core:red}]
By Lemma~\ref{core:rede} the removal process ends with
\(E=\{z\}\). Thus \(Q_0=P_1-z+g\). Recall that \(U=P_2-p+h\).
The bounds just proved give
\[
\begin{gathered}
        v_1(P_1)>v_1(Q_0)>v_1(P_1-z)>\max\{f_1,v_1(U)\},\\
        v_3(Q_0)<v_3(U),\qquad v_2(Q_0)>v_2(P_2),\qquad v_2(U)<f_2 .
\end{gathered}
\]
For \(v_1(P_1-z)>v_1(U)\) use \(v_1(p)>v_1(z)\) and \(v_1(P_2+h)<v_1(P_1)\).
Let \(L=T-g+p+z\). Thus \(Q_0,L,U\) partition \(M-S\),
and \(v_1(L)>f_1\) by \(v_1(I)>f_1\), while \(v_3(L)<f_3\) by
\(v_3(g)>v_3(p+z)\).

Suppose \(v_2(L)>f_2\). If \(v_1(L)>\tau_1(U)\), the bundles
\(Q_0,L\) are a common cut for agents~\(1\) and \(2\) against agent~\(3\)
at \(U\). Otherwise assign \(P_1-z,L,U\) to agents~\(1,2,3\).
Agents~\(2\) and \(3\) cover both rivals in full, and
\(v_1(P_1-z)>v_1(U)>v_1(L)>f_1\), so agent~\(1\) witnesses toward
\(U\). Thus \(v_2(L)<f_2\).
Consequently \(v_2(T+z)<f_2\) since \(v_2(p)>v_2(g)\).

We now have \(v_3(J_z)<f_3\) for \(J_z=P_1-z+h\).
Indeed \(v_1(J_z)>v_1(P_1)\) and \(v_2(J_z)<f_2\), by
Lemma~\ref{core:redaz}. If \(v_3(J_z)>f_3\), agents~\(1\) and \(3\)
can both take \(J_z\) opposite agent~\(2\) at \(P_2\) with \(z\) unused.
Yet agent~\(2\) covers \(T+z\) in full, contrary to
Lemma~\ref{core:unused}(i).
Now \(J_z,P_2+z\) are a support for agents~\(1\) and \(2\) since
\(v_1(P_2+z)<f_1+v_1(h)<v_1(P_1)\) and \(v_2(J_z)<f_2\).
Thus \(\tau_3(P_2+z)>v_3(S)\), which must be obtained
by removing \(p\) as \(v_3(P_2)<f_3\). This gives
\[
      u=v_3(U)-f_3>v_3(h)-v_3(z)>v_3(g)-v_3(z)>v_3(p).
\]
By \eqref{core:ub}, \(v_1(p)>v_1(h)\). Agent~\(1\) therefore
prefers \(I+p\) to \(W=I+h\).
Since \(I+p\subseteq L\), we have
\(v_1(L)>v_1(W)>v_1(Q_0)>v_1(U)\).
In \(L,Q_0,U\), agents~\(2\) and \(3\) also prefer their own bundles
to both others since \(v_2(L),v_2(U)<f_2\) and
\(v_3(L),v_3(Q_0)<v_3(U)\).
This complete feasible allocation contradicts Proposition~\ref{main:price}(ii),
proving \(v_3(W)<f_3\).
\end{proof}

\subsection{Replacing a cheapest good in the first bundle}
\label{l:first}

\subsubsection{The selected mark and its first replacement}
\label{l:setup}

In the proposed allocation \(T,P_2+t,J\), agent~\(3\) prefers
\(J=P_1-t+h\) to \(T\). We show that agent~\(1\) prefers
\(T\) to \(J\). In fact, we prove the stronger bound
\(v_1(J)<f_1\) (Proposition~\ref{l:Jlow}).

We compare two ways of modifying \(P_1\) for agent~\(3\),
replacing either her cheapest good \(t\) or her second cheapest
good \(q\) by \(h\). We show that if \(J\) met agent~\(1\)'s
floor, the second replacement would still meet agent~\(3\)'s
floor but fall below agent~\(1\)'s. The difference between
the two replacements will help us compare \(q\) with the
goods of \(P_2\) and ultimately contradict the choice of the mark.

Recall that a mark imposes conditions only on its two holders.
Let \(i\in\{2,3\}\) be the second holder and write
\(M\setminus(S\cup T)=P_1'+P_2'+v\). The inequalities
\begin{equation}
\label{l:marktest}
\begin{aligned}
 v_1(P_1')&>\max\{v_1(S),v_1(T),f_1+v_1(v),\tau_1(P_2')\},\\
 v_i(P_2')&>\max\{v_i(S),f_i+v_i(v),\tau_i(P_1')\}
\end{aligned}
\end{equation}
define a mark. By the two selection rules recalled in
Section~\ref{core:redchapter}, \(v_1(P_1')\le v_1(P_1)\), and
if \(P_1'=P_1\) then \(v_1(v)\ge v_1(h)\).

Fix a minimal improvement \(W\) as in Proposition~\ref{core:red}.
Retain the notation
\[
   W=I+h,\qquad I=T-Z,\qquad
   \delta=v_1(P_1)-v_1(T),\qquad \beta=v_2(P_2)-f_2 .
\]
Here \(Z\ne\varnothing\) since \(\tau_1(T+h)>v_1(P_1)\).
By minimality and Proposition~\ref{core:red},
\begin{equation}
\label{l:terminal}
 \tau_1(W)<v_1(P_1)<v_1(W),\qquad v_3(W)<f_3,\qquad
 v_1(I)>f_1,\qquad v_1(Z)<v_1(h)-\delta .
\end{equation}
Indeed \(v_1(W)>v_1(P_1)>f_1+v_1(h)\) gives \(v_1(I)>f_1\),
and substituting \(W=T-Z+h\) gives the bound on \(v_1(Z)\).
In particular \(0<\delta<v_1(h)\), and \(\beta>v_2(h)\).

Let \(t\) and \(p\) be the cheapest goods for agent~\(3\) in \(P_1\) and
\(P_2\), respectively. Put
\[
   L=P_1-t,\qquad J=L+h,\qquad \widetilde{J}=P_2-p+h .
\]
Lemma~\ref{core:redbasic} and \(v_3(P_2),v_3(P_1)<f_3\) give
\begin{equation}
\label{l:firstC}
 v_3(J)>v_3(S),\qquad v_3(\widetilde{J})>v_3(S),\qquad
 v_3(t),v_3(p)<v_3(h).
\end{equation}
In particular each of \(P_2,P_1\) has at least two goods, since
\(v_3(h)\le v_3(W)<f_3\).

\subsubsection{When two agents can take the replacement}
\label{l:jcommon}

Suppose for a contradiction that \(v_1(J)>f_1\). Then both
agents~\(1\) and \(3\) can take \(J\) opposite agent~\(2\)
at \(P_2\), leaving \(t\) unused. To apply the same argument
to either replacement, write, for \(r\in P_1\),
\[
 J_r=P_1-r+h,\qquad V_r=P_2-p+r,\qquad
 d_r=\max\{f_3,\tau_3(J_r)\}.
\]
Thus \(J_t=J\). Replacing \(r\) by \(h\) in \(P_1\) and \(p\) by
\(r\) in \(P_2\) gives the pair \(J_r,V_r\), leaving \(p\) unused.

\begin{lemma}\label{l:jrshared}
If \(v_1(J_r)>f_1\) and \(v_3(J_r)>f_3\), then
\begin{equation}
\label{l:jrprices}
\begin{gathered}
 v_1(J_r)>v_1(T),\quad \tau_2(T+r)>v_2(P_2),\quad
 v_2(r)>\beta,\quad v_2(J_r)<f_2,\quad \tau_2(P_2)<f_2,\\
 v_1(P_2+T+r)<2\max\{f_1,\tau_1(J_r)\},\qquad
 v_3(P_2+T+r)<2d_r .
\end{gathered}
\end{equation}
In particular \(\tau_2(P_2+h)=v_2(P_2)\).
For any inclusion-minimal \(\widehat{W}\subseteq T+r\) with
\(v_2(\widehat{W})>v_2(P_2)\), write \(\widehat{W}=T-U+r\). Then
\begin{equation}
\label{l:jrseed}
 v_2(U)<v_2(r),\qquad v_1(\widehat{W})<\max\{f_1,\tau_1(J_r)\},
 \qquad v_3(\widehat{W})<d_r .
\end{equation}
\end{lemma}

\begin{proof}
Agents~\(1\) and \(3\) can both take \(J_r\) opposite agent~\(2\)
on \(P_2\). Indeed, both value \(P_2\) below their floors, and
\(v_2(J_r)<f_2+v_2(h)<v_2(P_2)\). Since \(r\) is unused,
Lemma~\ref{core:unused}(i) implies that agent~\(2\) strongly envies
\(T+r\). Lemma~\ref{c:sharedtotals} gives the two bounds on the value
of \(P_2+T+r\).

Since \(v_2(T)<f_2\), we obtain \(v_2(r)>\beta>v_2(h)\) and hence
\(v_2(J_r)<f_2\). By Lemma~\ref{core:redbasic}, a deletion of \(P_2\)
above \(f_2\) would imply \(v_1(J_r)<f_1\). Thus
\(\tau_2(P_2)<f_2\), and agent~\(2\) values
every good of \(P_2\) above \(\beta\), so \(h\) is her cheapest good
in \(P_2+h\).
Finally, if \(v_1(J_r)<v_1(T)\), agent~\(1\) would witness toward
\(J_r\) in the partial allocation \(T,P_2,J_r\). Indeed, agents~\(2\)
and \(3\) each value both other bundles below their own floors.
This proves \eqref{l:jrprices}.

The set \(\widehat{W}\) contains \(r\) since \(v_2(T)<f_2\), and
\(v_2(r)>v_2(U)\) since \(v_2(\widehat{W})>v_2(P_2)>v_2(T)\).
Apply Lemma~\ref{core:light} with the bundle \(J_r\) shared by
agents~\(1\) and \(3\). In its complement agent~\(2\) values both
\(P_2\) and the disjoint bundle \(\widehat{W}\) above
\(\max\{f_2,\tau_2(J_r)\}=f_2\), and
\(v_2(P_2)>\tau_2(\widehat{W})\) by minimality. The bundle \(P_2\) is
light since \(v_1(P_2)<f_1\) and \(v_3(P_2)<f_3\). This gives the
remaining assertions.
\end{proof}

We now show that agents~\(1\) and \(2\) can take \(J_r\) and \(V_r\),
respectively, under either of the conditions below. Since \(p\) is
unused, Lemma~\ref{core:unused}(i) will then allow agent~\(3\) to take
at most one of the two bundles. We will identify it as \(V_r\).

\begin{lemma}\label{l:jbarrier}
Suppose \(v_1(J_r)>f_1\), \(v_3(J_r)>f_3\), and either \(r=t\),
or \(r\) is the second cheapest good of \(P_1\) for agent~\(3\)
and \(v_1(J_r-t)<f_1\). If
\[
 v_3(V_r)>d_r \qquad\text{or}\qquad
 (r=t\ \text{and}\ v_3(S)>d_r),
\]
then
\begin{equation}
\label{l:jbar}
 v_3(V_r)>d_r,\quad
 \tau_1(P_2+r)<v_1(J_r),\quad v_2(V_r)>f_2,\quad
 \tau_3(V_r)>v_3(J_r).
\end{equation}
\end{lemma}

\begin{proof}
Let \(e\) be cheapest for agent~\(1\) in \(J_r\) and \(E=J_r-e\).
We have \(v_3(r)<v_3(h)\) because \(v_3(P_1)<f_3<v_3(J_r)\).
The condition on \(r\) implies
\begin{equation}
\label{l:er}
 v_1(E)>f_1\ \Longrightarrow\ v_3(e)>v_3(r).
\end{equation}
Indeed, the only good in \(J_r\) that could be cheaper than \(r\)
for agent~\(3\) is \(t\) when \(r\ne t\), and then \(v_1(J_r-t)<f_1\).

Take \(\widehat{W}=T-U+r\) as in \eqref{l:jrseed}, which exists by
\eqref{l:jrprices}. Define \(\widehat{S}=P_1-r+U\). Thus \(v_2(\widehat{S})<f_2\).
If \(v_1(U)>v_1(r)\), then
\begin{equation}
\label{l:jsplit}
 v_1(\widehat{S})>v_1(P_1),\qquad v_1(\widehat{W})<v_1(T).
\end{equation}
We will use the triple \(\widehat{S},\widehat{W},P_2+h\), in which agent~\(2\)
covers \(P_2+h\) on deletion. Also \(v_3(P_2+h)>d_r\) since
either \(v_3(P_2+h)>v_3(V_r)>d_r\) or \(v_3(P_2+h)>v_3(S)>d_r\).

\smallskip
\noindent\emph{Agent~\(1\) covers \(P_2+r\) on deletion.}
Suppose \(\tau_1(P_2+r)>v_1(J_r)\). In particular
\(v_1(P_2+r)>v_1(J_r)>v_1(T)\), so
\[
 2v_1(r)>v_1(P_1+h)-v_1(P_2)>2v_1(h).
\]
Thus \(v_1(P_1)>v_1(J_r)\). The first total in \eqref{l:jrprices}
has left side greater than \(v_1(J_r)+v_1(T)>2f_1\), so
\(v_1(E)>f_1\) and
\[
 v_1(P_1)>v_1(J_r)>v_1(T)+2v_1(e),\qquad v_1(E)>v_1(T+e).
\]
Since \(\delta<v_1(h)\), this puts \(e\) in \(P_1-r\).
Thus agent~\(1\) with \(P_1-e\) covers \(T+e\) in full.
Both agents~\(2\) and \(3\) can take \(P_2+h\) opposite \(P_1-e\).
If agent~\(1\) covered \(P_2+h\) on deletion, Lemma~\ref{core:unused}(i)
with spare \(e\) would force her to strongly envy \(T+e\).
Consequently
\begin{equation}
\label{l:jph}
 v_1(P_2+h)>v_1(P_1-e)>f_1 .
\end{equation}

We have \(v_3(P_2-p+e)>d_r\). Under \(v_3(V_r)>d_r\) this follows
from \eqref{l:er}. In the other case \(r=t\), \(v_3(S)>d_r\).
Then \(P_1-e+h,P_2+e\) is a support for agents~\(1\) and \(2\), since
\(v_1(P_1-e+h)>v_1(P_1)>v_1(P_2+e)\) and \(v_2(P_1-e+h)<v_2(P_2)\).
For agent~\(3\), deleting \(t\) from the first bundle leaves
\(E\), her most valuable deletion, worth at most \(d_r\).
By the support bound \eqref{eqn:support}, she must value some deletion
of the second bundle above \(v_3(S)\). Deleting \(e\) leaves \(P_2\),
so deleting \(p\) must give \(v_3(P_2-p+e)>v_3(S)\).

Agents~\(1\) and \(3\) prefer \(E\) and \(P_2-p+e\), respectively,
to each other's bundles and to \(T\). Indeed,
\(v_1(E)>v_1(T+e)>v_1(P_2+e)\) and
\(v_3(P_2-p+e)>d_r\ge\max\{v_3(E),f_3\}\).
With \(p,r\) unused, Lemma~\ref{core:unused}(ii) gives
\(v_2(P_2-p+e)<f_2\). Consider the partial allocation
\[
             E,\qquad \widehat{W},\qquad P_2-p+e .
\]
Agent~\(1\) prefers \(E\) to \(\widehat W\) by \eqref{l:jrseed},
agent~\(2\) values both other bundles below \(f_2\), and agent~\(3\)
prefers \(P_2-p+e\) to \(\widehat W\) since \(v_3(\widehat W)<d_r\).
Thus the allocation is feasible and agent~\(1\) envies nobody.
Observation~\ref{c:noenvy} gives \(v_1(\widehat W)<f_1\).
Since \(\widehat W=T-U+r\) and \(v_1(T)>f_1\), we have
\(v_1(U)>v_1(r)\), proving \eqref{l:jsplit}.

If \(v_3(\widehat{S})>v_3(P_2+h)\),
both agents~\(1\) and \(3\) can take either \(\widehat{S}\) or \(P_2+h\) opposite agent~\(2\)
on \(\widehat{W}\), by \eqref{l:jph}, \(v_1(\widehat{W})<f_1\) and \(v_3(\widehat{W})<d_r\).
This violates Lemma~\ref{core:cut}. Otherwise \((\widehat{S},\widehat{W},P_2+h)\)
is a complete feasible allocation, since \(v_1(\widehat{S})>v_1(P_1)>v_1(P_2+h)\). This proves
\(\tau_1(P_2+r)<v_1(J_r)\).

In the case \(r=t\), \(v_3(S)>d_r\), the pair \(J_r,P_2+r\)
is now a support for agents~\(1\) and \(2\) since \(v_2(J_r)<f_2\).
As \(\tau_3(J_r)\le d_r\), the support bound forces
\(\tau_3(P_2+r)>v_3(S)\).
Deleting \(r\) leaves \(P_2\), so \(v_3(V_r)>v_3(S)\).
Thus we have \(v_3(V_r)>d_r\) in both cases. In particular
\[
 v_3(p)<v_3(r),\qquad v_3(T+p)<d_r ,
\]
where the second inequality follows by subtracting \(v_3(V_r)>d_r\)
from the bound on \(v_3(P_2+T+r)\) in \eqref{l:jrprices}.

\smallskip
\noindent\emph{The second replacement meets agent~\(2\)'s floor.}
Suppose \(v_2(V_r)<f_2\). Then \(v_2(\widetilde{J})<v_2(V_r)<f_2\), since
\(v_2(r)>v_2(h)\). We first show \(v_1(U)>v_1(r)\).
If \(v_1(U)<v_1(r)\), then \(v_1(\widehat{W})>v_1(T)>f_1\), so by
\eqref{l:jrseed} we have \(v_1(\widehat{W})<v_1(E)\) and \eqref{l:er}
applies. Take \(P_1+h-e\) for agent~\(1\) and \(P_2-p+e\) for agent~\(3\),
leaving \(p\) unused. Agent~\(3\) values \(P_2-p+e\) above
\(v_3(V_r)>d_r\), covers \(T+p\) in full and covers the first bundle
on deletion.
Indeed \(P_1+h-e\) is obtained from \(J_r\) by replacing \(e\)
by \(r\), which is cheaper for agent~\(3\), so its deletion value cannot
increase. Agent~\(1\) values her bundle at least as highly as \(P_1\)
and covers \(P_2-p+e\) since \(v_1(e)\le v_1(h)\). By the omission
property she must strongly envy \(T+p\). Thus
\[
 v_1(p)>\delta+v_1(h)-v_1(e),\qquad
 v_1(T-U+r)<v_1(P_1-r+h-e).
\]
The two inequalities give \(v_1(U+p)>2v_1(r)\), so \(v_1(p)>v_1(r)\).

Set \(Q=P_1-r+p\). The pair \(Q,\widetilde{J}+r\) forms a support
for agents~\(1\) and \(3\).
Indeed \(v_1(Q)>v_1(P_1)>v_1(P_2+h)>v_1(\widetilde{J}+r)\), and
\(v_3(Q)<f_3<v_3(\widetilde{J}+r)\). As \(h\) is cheapest for agent~\(2\) in \(\widetilde{J}+r\)
by \eqref{l:jrprices}, its highest deletion is worth \(v_2(V_r)<f_2\).
The support bound therefore gives \(\tau_2(Q)>v_2(S)\). But now
agents~\(1\) and \(2\) can both take either \(Q\) or \(\widehat{W}\)
opposite agent~\(3\) on \(\widetilde{J}\). Indeed,
\(v_2(\widetilde{J})<f_2\), agent~\(1\) values both \(Q\) and
\(\widehat{W}\) above \(v_1(T)>v_1(P_1)-v_1(p)>v_1(\widetilde{J})\),
and \(v_3(Q),v_3(\widehat{W})<d_r<v_3(\widetilde{J})\).
This contradicts Lemma~\ref{core:cut}, proving \(v_1(U)>v_1(r)\).

We have \eqref{l:jsplit}. Write \(F=P_2-p+U\), so that
\(v_2(F)<v_2(V_r)<f_2\). We claim \(v_3(F)<v_3(J_r)\).
If \(v_3(F)>v_3(J_r)\), consider \(J_r,\widehat{W},F\).
Agent~\(3\) prefers \(F\) to both other bundles since
\(v_3(\widehat{W})<d_r\), and agent~\(2\) values both other bundles
below \(f_2\). If \(v_1(F)>v_1(J_r)\), agents~\(1\) and \(3\)
can both take either \(J_r\) or \(F\) opposite agent~\(2\)
on \(\widehat{W}\), as \(v_1(\widehat{W})<v_1(T)<v_1(J_r)\).
Otherwise agent~\(3\) witnesses toward \(J_r\) in this partial
allocation. Both cases are impossible, proving the claim. Now
\[
 v_3(\widehat{S})-v_3(P_2+h)
 = v_3(F)-v_3(J_r)+2\bigl(v_3(P_1)-v_3(P_2)-v_3(r)\bigr)+v_3(p)<0
\]
by \(v_3(P_1)<v_3(V_r)\). Thus \((\widehat{S},\widehat{W},P_2+h)\)
is a complete feasible allocation.
This proves \(v_2(V_r)>f_2\).

\smallskip
\noindent\emph{Agent~\(3\) strongly envies \(V_r\) when she holds \(J_r\).}
If \(\tau_3(V_r)<v_3(J_r)\), then agents~\(1\) and \(3\) can take \(J_r\)
opposite \(V_r\), and agents~\(2\) and \(3\) can take \(V_r\) opposite \(J_r\).
For agent~\(1\) use \(v_1(V_r)\le\tau_1(P_2+r)<v_1(J_r)\).
For agent~\(2\) use \(v_2(J_r)<f_2\), and for agent~\(3\) use
\(v_3(V_r)>d_r\). This contradicts Lemma~\ref{core:unused}(i) since \(p\)
is unused.
\end{proof}

We now apply the preceding lemma to \(J\). We show that
agent~\(3\) still prefers \(J\) to \(S\) after losing her
cheapest good in \(J\). Removing that good and restoring \(t\)
gives the second replacement.

\begin{lemma}\label{l:Jdirty}
Under \(v_1(J)>f_1\), the cheapest good \(q\) in \(J\) for agent~\(3\)
lies in \(P_1-t\). Write
\[
 G=J-q,\qquad H=G+t=J_q .
\]
Then \(q\) is the second cheapest good for agent~\(3\) in \(P_1\) and
\begin{equation}
\label{l:jdirty}
\begin{gathered}
 v_3(G)>\max\{v_3(S),v_3(V_t)\},\qquad v_3(h)>v_3(t+q),\\
 v_1(G)<f_1,\qquad v_2(G)<f_2,\qquad v_1(t+q)>2v_1(h),\qquad
 \tau_1(J)>v_1(T).
\end{gathered}
\end{equation}
\end{lemma}

\begin{proof}
If either \(v_3(S)\) or \(v_3(V_t)\) exceeded \(d_t\), apply
Lemma~\ref{l:jbarrier} with \(r=t\). As deletion of \(t\)
from \(V_t\) is worth less than \(f_3\), there is some \(u\in P_2-p\)
with
\[
 v_3(V_t-u)>v_3(J)>d_t,\qquad v_3(p+u)<v_3(t).
\]
The total in \eqref{l:jrprices} gives \(v_3(T+p+u)<d_t\).
Order \(p,u\) as \(v,w\) so that \(v_1(v)>v_1(w)\).
Give \(J+v\) to agent~\(1\) and \(V_t-u\) to agent~\(3\), leaving
\(w\) unused. Agent~\(1\) covers both \(T+w\) and \(V_t-u\) in full,
since \(v_1(J)>v_1(T)\) and \(v_1(V_t)<v_1(J)\) by
\eqref{l:jrprices} and \eqref{l:jbar}. Agent~\(3\) covers \(T+w\)
in full and \(J+v\) on deletion because \(v_3(v)<v_3(t)\), so her
most valuable deletion leaves \(J\). This contradicts the omission
property at \(w\).

Thus \(d_t>\max\{v_3(S),v_3(V_t)\}\), and \(d_t=\tau_3(J)\).
The removed good \(q\) differs from \(h\), as \(v_3(P_1)<f_3\).
The inequality \(v_3(G)>f_3>v_3(P_1)\) gives \(v_3(h)>v_3(t+q)\).
The pair \(P_2,G\) in the order \(2,3\) with \(t,q\) unused meets
the hypotheses of Lemma~\ref{core:unused}(ii) because \(v_2(G)<v_2(J)<f_2\)
and \(v_3(P_2)<f_3\). This gives \(v_1(G)<f_1\), so
\(v_1(t+q)>v_1(P_1+h)-f_1>2v_1(h)\).

Finally \(P_2+t,J\) is a support for agents~\(2\) and \(3\) since
\(\tau_3(P_2+t)=\max\{v_3(P_2),v_3(V_t)\}<v_3(G)\).
If \(\tau_1(J)<v_1(T)\), the first total of
\eqref{l:jrprices} gives \(v_1(P_2+t)<v_1(T)\) as well.
Then neither bundle has a deletion that agent~\(1\) prefers to \(T\),
contrary to the support bound.
\end{proof}

\subsubsection{Removing the second cheapest good instead}
\label{l:jsecond}

Both \(J=G+q\) and \(H=G+t\) contain \(G\), which agent~\(3\)
prefers to \(S\). We are still assuming \(v_1(J)>f_1\).
If \(H\) also met agent~\(1\)'s floor, we could apply
Lemma~\ref{l:jrshared} twice. We show that the resulting bounds
would allow us to give \(W\) to agent~\(1\) and divide all the
remaining goods between agents~\(2\) and \(3\) in EFX.

\begin{lemma}\label{l:jsecondprice}
If \(v_1(H)>f_1\), then \(v_3(V_q)<v_3(G)\) and
\begin{equation}\label{l:tqband}
 v_1(h)-\delta < v_1(t),v_1(q) < v_1(h)+\delta .
\end{equation}
\end{lemma}

\begin{proof}
Suppose \(v_1(H)>f_1\). Since \(J,H\) both contain \(G\),
\eqref{l:jrprices} applies at \(r=t,q\). The upper bounds in
\eqref{l:tqband} follow from \(v_1(J),v_1(H)>v_1(T)\), and
the lower bounds from \(v_1(t+q)>2v_1(h)\).
The cheapest good in \(H\) for agent~\(3\) is \(t\), so \(d_q=v_3(G)\).

Suppose \(v_3(V_q)>v_3(G)\). Lemma~\ref{l:jbarrier} applies to
\(q\), since \(v_1(H-t)=v_1(G)<f_1\). Thus
\[
 \tau_1(P_2+q)<v_1(H),\qquad v_2(V_q)>f_2,\qquad \tau_3(V_q)>v_3(H).
\]
Let \(u\) be cheapest for agent~\(3\) in \(P_2-p\), and put
\(Q=V_q-u\), \(O=P_2-p-u+h\). Deleting \(q\) cannot
attain \(\tau_3(V_q)\), since \(v_3(P_2)<f_3\). Consequently
\begin{equation}
\label{l:jqo}
 v_3(p+u)<v_3(q),\qquad
 v_3(T+p+u)<v_3(G)<v_3(H)<v_3(Q)<v_3(O).
\end{equation}
Here \(v_3(Q)=\tau_3(V_q)\), and the bound on \(v_3(T+p+u)\)
uses \(v_3(P_2+T+q)<2v_3(G)\). As \(v_1(P_1)>v_1(P_2+h)>v_1(O)\),
the omission property at \(p\) using \(P_1,O\) for agents~\(1\) and \(3\)
forces \(v_1(T+p)>v_1(P_1)\), that is, \(v_1(p)>\delta\).

Let \(e\) be cheapest for agent~\(1\) in \(J\). Since
\(v_1(J-e)>v_1(T)>f_1>v_1(G)\), we have \(e\ne q\) and
\[
 v_1(e)<\delta+v_1(h)-v_1(t)<2\delta.
\]
In fact \(v_1(e)>\delta\). Otherwise \(e\in P_1-t-q\), since
\(\delta<v_1(h)\). Order \(p,u\) as \(v,w\) so that \(v_1(v)>v_1(w)\).
Give \(P_1-e+v\) to agent~\(1\) and \(O\) to agent~\(3\).
Agent~\(1\) prefers her bundle to both \(P_1\) and \(T+w\), since
\(v_1(v)\ge v_1(p)>\delta>v_1(e)\). Agent~\(3\) covers \(T+w\)
in full by \eqref{l:jqo}, and also covers \(P_1-e+v\) in full
since \(v_3(v)<v_3(q)<v_3(e)\). This violates the omission property at \(w\).
Thus \(v_1(t)<v_1(h)\), and \eqref{l:tqband} gives
\[
 f_1-v_1(G)<v_1(t+q)-2v_1(h)<\delta<v_1(p).
\]

At \(H,V_q\) with \(p\) unused, agents~\(2\) and \(3\) can both take \(V_q\)
against agent~\(1\) on \(H\). Indeed \(v_1(V_q)<v_1(H)\), \(v_2(H)<f_2\)
and \(v_3(V_q)>v_3(H)\). Also \(v_1(H)>v_1(T)\) by \eqref{l:jrprices}.
Here the shared bundle is \(V_q\), and
the complementary bundle in \(M\setminus(S\cup T)\) is \(H+p\). Its deletion
\(H+p-t=G+p\) is worth more than \(f_1\) to agent~\(1\).
By Lemma~\ref{main:endpointcheck}, a deletion worth more than
\(\max\{f_3,\tau_3(V_q)\}\) to agent~\(3\) would be worth less than
\(f_1\) to agent~\(1\). Genericity therefore gives
\[
 v_3(G+p)<\max\{f_3,\tau_3(V_q)\}=v_3(Q).
\]
It follows that agent~\(3\) at \(O\) covers \(P_1+p\) on deletion, as
\[
 \tau_3(P_1+p)=\max\{v_3(P_1),v_3(G+p)+v_3(q)-v_3(h)\}<v_3(Q).
\]
By \eqref{l:jqo} the omission property at \(u\) using \(P_1+p,O\)
therefore forces \(v_1(u)>\delta+v_1(p)>2\delta\).

If \(e\ne h\), then \(e\in P_1-t-q\). Give \(P_1-e+u\) to agent~\(1\).
She prefers it to \(P_1\) since \(v_1(u)>2\delta>v_1(e)\), and to
\(T+p\) since \(\delta+v_1(u)-v_1(p)>2\delta>v_1(e)\).
Agent~\(3\) values it below \(f_3\) since \(v_3(u)<v_3(q)<v_3(e)\).
If \(e=h\), then \(v_1(t)<\delta\) by the upper bound on \(v_1(e)\).
Give \(P_1-t+u\) to agent~\(1\) instead. She still prefers her bundle
to both \(P_1\) and \(T+p\). For agent~\(3\) its most valuable
deletion is \(P_1-t\) since \(v_3(u)<v_3(q)\).
Thus in both cases agent~\(3\) with \(O\) and agent~\(1\) with the
indicated bundle violate the omission property at \(p\).
\end{proof}

If agent~\(1\) values both \(J\) and \(H\) above \(f_1\), we will
replace whichever of \(t,q\) she values more. We state the argument
so that it also applies to \(r=t\) when \(v_1(H)<f_1\).

\begin{lemma}\label{l:jrlarge}
Let \(r\in\{t,q\}\) have \(v_1(r)>v_1(h)\) and \(v_1(J_r)>f_1\).
Suppose either \(r=t\) or \(v_1(r)>v_1(t)\). Write \(e\) for
the cheapest good for agent~\(1\) in \(J_r\). Then
\begin{equation}
\label{l:larger}
\begin{gathered}
 v_2(I+r)>v_2(P_2),\qquad v_1(P_2+h)<f_1,\\
 e\in P_1-t-q,\qquad
 v_1(J_r-e)>v_1(T),\qquad v_3(J-e)<f_3,\\
 \delta/2<v_1(e)<\delta+v_1(h)-v_1(r)<\delta.
\end{gathered}
\end{equation}
\end{lemma}

\begin{proof}
By Lemmas~\ref{l:Jdirty} and \ref{l:jsecondprice}, respectively,
\(v_3(V_r)<v_3(G)\) for the indicated choices of \(r\). Thus
\(P_2+r,J_r\) is a support in the order \(2,3\), since
\(v_2(J_r)<f_2\) and \(\tau_3(P_2+r)<v_3(G)\). As in
Lemma~\ref{l:Jdirty}, the support bound and \eqref{l:jrprices} give
\[
 v_1(E)=\tau_1(J_r)>v_1(T),\qquad E=J_r-e .
\]
The good \(e\) cannot be the other one of \(t,q\), since then
\(E=G\). Also
\(v_1(e)<\delta+v_1(h)-v_1(r)<\delta<v_1(h)\),
so \(e\in P_1-t-q\).

We have \(v_1(I+r)>v_1(W)>v_1(P_1)>v_1(J_r)\) and \(v_3(I+r)<v_3(W)<f_3\).
Thus \(v_2(I+r)>v_2(P_2)\). Otherwise agent~\(1\) would witness
toward \(J_r\) in \(I+r,P_2,J_r\), since \(v_2(J_r)<f_2\).
Choose \(\widehat{W}=T-U+r\subseteq I+r\) inclusion-minimal
with \(v_2(\widehat{W})>v_2(P_2)\).
By \eqref{l:jrseed} we have \(v_1(\widehat{W})<v_1(E)\), \(v_2(U)<v_2(r)\).

Agent~\(3\) values both \(E\) and \(J-e\) below \(f_3\).
Indeed, \(v_1(J-e)\ge v_1(E)>f_1\) by the choice of \(r\), and
agent~\(2\) values both bundles below \(f_2\) by \eqref{l:jrprices}.
If either bundle met agent~\(3\)'s floor, giving it to her and
\(P_2\) to agent~\(2\) would leave two goods unused, contrary to
Lemma~\ref{core:unused}(ii).
Now agents~\(1\) and \(2\) have a support at \(P_1-e+h,P_2+e\) since
\[
 v_1(P_1-e+h)>v_1(P_1)>v_1(P_2+e),\qquad v_2(P_1-e+h)<v_2(P_2).
\]
For agent~\(3\), the most valuable deletion of \(P_1-e+h\) is
\(J-e\), worth less than \(f_3\). Hence the support bound forces
\(v_3(V)>v_3(S)\) for \(V=P_2-p+e\), since deleting \(e\) from
\(P_2+e\) leaves \(P_2\).

We have \(v_1(P_2+e)<v_1(E)\). Indeed \eqref{l:jrprices} gives
\(v_1(P_2+T+r)<2v_1(E)\), and
\[
 v_1(E+e)-v_1(T+r)=\delta+v_1(h)-2v_1(r)<0 .
\]
Agents~\(1\) and \(3\) therefore prefer their own bundles in the
pair \(E,V\). Since \(r,p\) are unused, Lemma~\ref{core:unused}(ii)
gives \(v_2(V)<f_2\).
The partial allocation \(E,\widehat{W},V\) is now envy-free and meets
all three floors, since \(v_2(E)<f_2\) and
\(v_3(\widehat{W})\le v_3(I+r)<f_3\).
By Observation~\ref{c:noenvy}, \(v_1(\widehat W)<f_1\).
As \(\widehat W=T-U+r\) and \(v_1(T)>f_1\), this gives \(v_1(U)>v_1(r)\).

Write \(\widehat{S}=P_1-r+U\). Thus \(v_1(\widehat{S})>v_1(P_1)\), \(v_2(\widehat{S})<f_2\).
In the complete allocation \(\widehat{S},\widehat{W},P_2+h\), the
only possible violation of EFX is \(\tau_3(\widehat{S})>v_3(P_2+h)\). Indeed \(v_1(\widehat{W})<f_1\) and
\(v_1(P_2+h)<v_1(P_1)\), \(v_2(\widehat{W})>v_2(P_2)=\tau_2(P_2+h)\), and
\(v_3(\widehat{W})<f_3<v_3(P_2+h)\). If \(v_1(P_2+h)>f_1\), both agents~\(1\) and \(3\)
can then take either \(\widehat{S}\) or \(P_2+h\) against agent~\(2\) on
\(\widehat{W}\), a forbidden common cut. This proves \(v_1(P_2+h)<f_1\).

Finally \(P_2+h\) is now available to both agents~\(2\) and \(3\) opposite
agent~\(1\) on \(P_1-e\), since \(v_1(P_1-e)>v_1(T)\) and
\(v_2(P_1),v_3(P_1)\) are below the respective floors.
Lemma~\ref{core:unused}(i) forces \(v_1(T+e)>v_1(P_1-e)\), that is,
\(2v_1(e)>\delta\).
\end{proof}

\begin{lemma}\label{l:Hlow}
We have \(v_1(H)<f_1\).
\end{lemma}
\begin{proof}
Suppose \(v_1(H)>f_1\). Let \(r\) be the good in \(\{t,q\}\) more valuable to agent~\(1\).
Then \(v_1(r)>v_1(h)\) by \eqref{l:jdirty}, and
Lemma~\ref{l:jrlarge} gives \(v_1(P_2+h)<f_1\) and
\(v_2(I+r)>v_2(P_2)\), hence \(v_2(Z)<v_2(r)\).

Let \(u\) be the good in \(\{t,q\}\) more valuable to agent~\(2\)
and \(v\) the other.
Then \(v_2(P_2+u)>v_2(T+v)\) and \(v_2(G)<f_2\).
Also \(\tau_3(P_2+u)<v_3(G)\) by Lemmas~\ref{l:Jdirty}
and~\ref{l:jsecondprice}. Thus the omission property at \(v\) with
\(P_2+u,G\) for agents~\(2\) and \(3\) forces \(v_3(T+v)>v_3(G)\). In particular
\[
 v_3(P_1-u+Z)=v_3(G)+v_3(T+v)-v_3(W)>v_3(G).
\]
As \(v_2(Z)<v_2(r)\le v_2(u)\), we have \(v_2(P_1-u+Z)<f_2\).
By \eqref{l:terminal} and \eqref{l:tqband},
\(v_1(Z)<v_1(h)-\delta<v_1(u)\). Also \(v_1(P_2+h)<f_1\)
and \(v_1(u)<v_1(h)+\delta\) give
\(v_1(P_2+u)<f_1+\delta<v_1(P_1)\). Now the complete triple
\[
                W,\qquad P_2+u,\qquad P_1-u+Z
\]
is feasible. Agent~\(1\) prefers \(W\) to both other bundles.
Agent~\(2\) also covers \(W\) in full since
\(v_2(W)\le v_2(T+h)<v_2(P_2)\).
Agent~\(3\) covers \(W\) in full and \(P_2+u\) on deletion.
This contradiction proves the lemma.
\end{proof}

\subsubsection{Adding the second cheapest good to \(I\)}
\label{l:lowH}

Recall that \(G=P_1-t-q+h\). We have shown that \(H=G+t\)
falls below agent~\(1\)'s floor, whereas under our original
assumption she prefers \(J=G+q\) to \(T\). Thus she values
\(q\) more than \(t\). We next compare the same goods for
agent~\(2\), with a view to replacing \(p\) in \(P_2\) by \(q\).
Write
\[
 V=V_q=P_2-p+q,\qquad
 \alpha=v_1(P_1)-f_1>v_1(h).
\]
In particular
\begin{equation}
\label{l:qbig}
 v_1(q)>\alpha+v_1(h)>2v_1(h),\quad
 v_1(t)<v_1(h)+\delta<2v_1(h),\quad
 v_3(t)<v_3(q)<v_3(h).
\end{equation}

Since \(v_1(q)>v_1(h)\), agent~\(1\) prefers \(I+q\) even
to \(W=I+h\). Giving her \(I+q\), agent~\(2\) the bundle
\(P_2+t\), and agent~\(3\) the remaining goods \(G+Z\)
will force agent~\(2\) to strongly envy \(I+q\).

\begin{lemma}\label{l:iq}
We have
\begin{equation}
\label{l:iqprices}
 \tau_2(I+q)>v_2(P_2+t),\qquad v_2(q)>v_2(t+Z)+\beta,\qquad
 v_1(P_2+t)<f_1.
\end{equation}
\end{lemma}
\begin{proof}
Put \(F=I+q\). We have \(v_1(F)>v_1(P_1+h)>f_1+2v_1(h)>v_1(P_2+t)\)
from \(v_1(I)>f_1>v_1(H)\) and \eqref{l:qbig}. Also
\(v_3(F)<v_3(W)<f_3\) and \(\tau_3(P_2+t)<v_3(G)\).

If \(v_2(F)<v_2(P_2+t)\), consider \(F,P_2+t,G\).
The preceding bounds and \(v_1(G)<f_1\) imply that agents~\(1\)
and \(3\) satisfy EFX. Since \(v_2(G)<f_2\), agent~\(2\) would
witness toward \(F\) if \(v_2(F)>f_2\). Thus \(v_2(F)<f_2\).
Adding \(Z\) to \(G\) gives the complete allocation \(F,P_2+t,G+Z\).
Agent~\(1\) still prefers \(F\) to \(G+Z\) since \(v_1(G+Z)<f_1+v_1(h)\),
and agent~\(3\)'s own bundle has only increased. Thus agent~\(2\)
must strongly envy \(G+Z\), so \(v_2(G+Z)>v_2(P_2+t)\). In particular
\(v_2(P_1-q+Z)>v_2(P_2)\), as \(v_2(t)>v_2(h)\).

This is impossible. In \(F,P_1-q+Z,P_2+h\), agent~\(1\) covers
both other bundles in full since \(v_1(P_1-q+Z)<v_1(H)<f_1\)
and \(v_1(P_2+h)<v_1(P_1)\).
If \(v_3(P_1-q+Z)>f_3\), then agents~\(2\) and \(3\) can take either of the last
two bundles against agent~\(1\) on \(F\), a forbidden common cut.
Otherwise this is a complete feasible allocation. Agent~\(2\) covers
\(P_2+h\) on deletion since \(\tau_2(P_2+h)=v_2(P_2)\), and
agent~\(3\) values both other bundles below \(f_3\).

We have proved \(v_2(F)>v_2(P_2+t)\), hence
\(v_2(q)>v_2(t+Z)+\beta\) and \(v_2(H+Z)<f_2\).
In \(F,P_2+t,G+Z\) agent~\(2\) now values \(G+Z\) below \(f_2\).
Thus she must strongly envy \(F\), giving \(\tau_2(F)>v_2(P_2+t)\).
Finally if \(v_1(P_2+t)>f_1\), both agents~\(1\) and \(2\) can take either
\(F\) or \(P_2+t\) opposite agent~\(3\) on \(G\), since \(v_1(G)<f_1\),
\(v_2(G)<f_2\), \(v_3(F)<f_3\) and \(\tau_3(P_2+t)<v_3(G)\).
Lemma~\ref{core:cut} rules this out, proving the last bound.
\end{proof}

We now put \(q\) in \(P_2\) instead. Removing \(q\) leaves
\(P_2\) below agent~\(3\)'s floor. Of the deletions that
retain \(q\), she prefers \(V=P_2-p+q\).

\begin{lemma}\label{l:Vhigh}
We must have \(v_3(V)>v_3(G)\).
\end{lemma}
\begin{proof}
Suppose \(v_3(V)<v_3(G)\), so \(\tau_3(P_2+q)<v_3(G)\).
Give \(P_2+q\) to agent~\(2\) and \(G\) to agent~\(3\).
Since \(v_2(q)>v_2(t)\), agent~\(2\) covers \(T+t\) in full.
The omission property at \(t\) therefore gives \(v_3(T+t)>v_3(G)\).
Hence
\begin{equation}
\label{l:lowVZ}
 v_3(Z)>v_3(h)-v_3(t)>v_3(q),\qquad
 v_3(P_1-t+Z)>v_3(P_1-q+Z)>v_3(G).
\end{equation}
For the first bound subtract \(v_3(W)<f_3\) from \(v_3(T+t)>v_3(G)\)
and use \(v_3(t+q)<v_3(h)\). For the other bounds use
\(v_3(P_1-q+Z)=v_3(G)+v_3(T+t)-v_3(W)\).

Consider the complete triple \(W,P_2+q,P_1-q+Z\).
Agent~\(2\) values \(P_1-q+Z\) below \(f_2\) by \eqref{l:iqprices}
and \(W\) below \(v_2(P_2)\). By \eqref{l:lowVZ}, agent~\(3\)
covers \(W\) in full and \(P_2+q\) on deletion. Since
\(v_1(P_1-q+Z)<v_1(H)<f_1\), we must have \(\tau_1(P_2+q)>v_1(W)\).

Moreover \(v_1(t)<v_1(h)\). Otherwise Lemma~\ref{l:jrlarge} at \(t\)
gives \(v_2(I+t)>v_2(P_2)\), hence \(v_2(Z)<v_2(t)\).
Replacing \(q\) by \(t\) in the preceding exchange would give a
complete feasible allocation \(W,P_2+t,P_1-t+Z\). Indeed, agents~\(2\)
and \(3\) still satisfy EFX by \(v_2(P_1-t+Z)<f_2\),
\(\tau_3(P_2+t)<v_3(G)\) and \eqref{l:lowVZ}. Agent~\(1\) prefers
\(W\) to both other bundles by \(v_1(P_2+t)<f_1\) and
\(v_1(Z)<v_1(h)<v_1(t)\).

Let \(e\) be cheapest for agent~\(1\) in \(P_2\) and put \(F=P_2-e+q\).
Since deleting \(q\) leaves \(P_2\), we have
\begin{equation}
\label{l:veprice}
 v_1(F)=\tau_1(P_2+q)>v_1(W)>v_1(P_1),\quad
 v_1(e)<v_1(q)-\alpha-v_1(t),\quad v_1(H+e)<v_1(P_1).
\end{equation}
Here the second bound uses \(v_1(P_2+t)<f_1\), and the third
uses \(\alpha>v_1(h)\). As \(v_3(F)\le v_3(V)<v_3(G)\),
agents~\(1\) and \(3\) on \(F,G\) leave \(e,t\) unused. Thus \(v_2(F)<f_2\)
by Lemma~\ref{core:unused}(ii), so \(v_2(e)>v_2(q)+\beta\).

We now use the maximality of the mark twice, first leaving \(t\)
unused and then leaving \(e\) unused. At \(F,G+e\) with spare \(t\),
agent~\(1\) prefers \(F\) to both \(P_1\) and \(G+e\) by
\eqref{l:veprice}, and \(v_1(F)>f_1+v_1(t)\). Agent~\(3\) values
\(G+e\) above \(v_3(S)\) and covers \(F\) in full.
Thus \eqref{l:marktest} requires \(v_3(G+e)<f_3+v_3(t)\), so
\(v_3(e)<v_3(t)\). Next consider \(F,H\) with spare \(e\).
Now \(v_3(H)=v_3(G+t)>\max\{v_3(S),f_3+v_3(e)\}\), so
\eqref{l:marktest} forces \(v_1(e)>v_1(F)-f_1\). In particular,
\begin{equation}
\label{l:veforced}
 v_1(e)>v_1(h),\qquad v_2(e)>v_2(q)+\beta,\qquad v_3(e)<v_3(t).
\end{equation}

\smallskip
\noindent\emph{Distinct cheapest goods of \(P_2\).}
First suppose \(e\ne p\). Thus \(v_1(p)>v_1(e)\) and \(v_3(p)<v_3(e)\).
We claim \(v_1(p)<v_1(q+t)\). Otherwise consider the bundles
\[
 P_1-q-t+p,\qquad P_2-p+q+h,\qquad\text{with spare }t .
\]
Agent~\(1\) values the first bundle above \(v_1(P_1)>f_1+v_1(t)\)
and the second below \(v_1(P_2+h)<v_1(P_1)\). Agent~\(3\) values
the first below \(f_3\) since \(v_3(p)<v_3(t)\), and the second at
\(v_3(\widetilde{J}+q)>v_3(S)+v_3(t)\). This violates \eqref{l:marktest}.

Set \(O=P_2-p-e+h+Z\). We have
\[
 v_1(O)<f_1,\qquad v_2(O)<f_2,\qquad v_3(O)>f_3.
\]
Indeed \(v_1(p),v_1(e)>v_1(h)>v_1(Z)\).
For agent~\(2\), use \(v_2(e)>v_2(q)+\beta>v_2(Z)+\beta\)
and \(v_2(p)>v_2(h)\). For agent~\(3\), use \(v_3(\widetilde{J})>f_3\) and
\(v_3(Z)>v_3(e)\) from \eqref{l:lowVZ} and \eqref{l:veforced}.

Consider \(P_1+p,I+e,O\). Agent~\(1\) prefers \(P_1+p\) to both
other bundles, and agent~\(3\) covers \(I+e\) since
\(v_3(I+e)<v_3(W)<f_3\). Also \(\tau_3(P_1+p)=v_3(P_1)<f_3\).
Since \(v_2(I+e)>v_2(I+q)>v_2(P_2)\), the only possible violation
of EFX is \(\tau_2(P_1+p)>v_2(I+e)\). Hence
\[
 v_2(P_1-q+p+e)>v_2(P_1+p)>v_2(I+q).
\]
Exchange \(q\) and \(e\) and interchange the first two holders to
obtain \(I+q,P_1-q+p+e,O\). Agent~\(2\) now prefers her bundle to
both others, and agent~\(3\) satisfies EFX since \(v_3(I+q)<f_3\) and
\[
 \tau_3(P_1-q+p+e)=v_3(P_1-q+e)<f_3
\]
by \(v_3(p)<v_3(e)<v_3(t)<v_3(q)\). Agent~\(1\) also prefers
her own bundle to both others. Indeed, \(v_1(p)<v_1(q+t)\)
and \eqref{l:veprice} give
\(v_1(p+e)<2v_1(q)-\alpha\), whence
\(v_1(P_1-q+p+e)<f_1+v_1(q)<v_1(I+q)\). This contradiction settles
the case \(e\ne p\).

\smallskip
\noindent\emph{The same cheapest good in \(P_2\).}
We now have \(e=p\). Choose \(Q\subseteq I+q\) minimal
with \(v_2(Q)>v_2(P_2+t)\), possible by \eqref{l:iqprices}.
Write \(Q=T-U+q\), so \(Z\subseteq U\),
\(v_2(q)>v_2(U+t)+\beta\), and \(v_3(Q)<f_3\).
We claim
\[
 v_1(U)>v_1(q)-v_1(h)>v_1(e).
\]
The second inequality follows from \eqref{l:veprice}.
If \(v_1(U)<v_1(q)-v_1(h)\), then \(v_1(Q)>v_1(T+h)>v_1(P_1)\),
\(v_1(G+U)<v_1(P_1-t)\), and \(v_1(P_2+t)<f_1\).
Thus \((Q,P_2+t,G+U)\) is a complete feasible allocation.
Indeed agent~\(2\) envies agent~\(1\) but covers \(Q\) on deletion,
since minimality gives \(\tau_2(Q)<v_2(P_2+t)<v_2(Q)\).
She values \(G+U\) below \(f_2\), and agent~\(3\) covers \(P_2+t\)
on deletion by \(\tau_3(P_2+t)<v_3(G)\). This proves the claim.

Set \(\widehat{S}=T-U+e\) and \(\widehat{W}=P_2-e+U+t\). Then
\[
 v_2(\widehat{S})>v_2(P_2),\quad v_2(\widehat{W})<f_2,\quad v_1(\widehat{S})<v_1(T),\quad v_3(\widehat{S})<f_3 .
\]
For agent~\(2\) use \(v_2(e)>v_2(q)+\beta\) and the bound on \(v_2(U+t)\).
For agent~\(3\) use \(v_3(e)<v_3(t)<v_3(h)\) and \(Z\subseteq U\).
As \(v_3(P_2-e+h)>f_3>v_3(I+h)\) and \(e=p\),
\[
 v_3(\widehat{W})\ge v_3(P_2-e+Z+t)>v_3(T+t)>v_3(G)=\tau_3(J).
\]
Thus in \(J,\widehat{S},\widehat{W}\) agents~\(2\) and \(3\)
meet their floors and satisfy EFX. If \(v_1(\widehat{W})>v_1(J)\),
agents~\(1\) and \(3\) can take either \(J\) or \(\widehat{W}\)
opposite agent~\(2\) on \(\widehat{S}\), since
\(v_1(J)>v_1(T)>v_1(\widehat{S})\) and \(v_3(\widehat{S})<f_3\).
Otherwise agent~\(1\) prefers \(J\) to both other bundles, giving
a complete feasible allocation. Both outcomes are impossible.
\end{proof}

\subsubsection{A minimal improvement for the second holder}
\label{l:highV}

By Lemma~\ref{l:iq}, agent~\(2\) prefers \(I+q\) to \(P_2\).
Shrink \(I+q\) to a minimal bundle \(Q\) that she still prefers
to \(P_2\). If \(Q\) meets agent~\(1\)'s floor, we can give
it to her while agent~\(2\) keeps \(P_2\) and covers \(Q\)
on deletion. Otherwise we give \(Q\) to agent~\(2\) herself.

We use the next lemma first with \(r=q\) and later with \(r=t\).
It assumes only the setting of Section~\ref{l:setup} and the
hypotheses stated below. In particular, it is independent of
our assumption \(v_1(J)>f_1\).

\begin{lemma}\label{l:transfer}
Let \(r\in P_1\), \(J_r=P_1-r+h\), and suppose
\[
 v_1(J_r)<f_1,\qquad v_3(J_r)>f_3,\qquad
 \tau_2(P_2)<f_2,\qquad v_2(I+r)>v_2(P_2).
\]
Choose \(Q\subseteq I+r\) inclusion-minimal with \(v_2(Q)>v_2(P_2)\),
and write \(Q=T-U+r\).
\begin{enumerate}[label=\textup{(\roman*)}]
\item For every such \(Q\),
\begin{equation}
\label{l:transferbase}
\begin{gathered}
 Z\subseteq U,\quad v_3(Q)<f_3,\quad
 v_2(r)>v_2(U)+\beta,\quad v_2(J_r+U)<f_2,\\
 v_1(U)>v_1(r)-v_1(h)>v_1(h).
\end{gathered}
\end{equation}
\item If \(v_1(Q)<f_1\), then
\begin{equation}
\label{l:transferlow}
 \tau_3(P_1-r+U)>v_3(P_2+h),\qquad v_3(U)>v_3(r+p),\qquad v_1(P_2+h)<f_1 .
\end{equation}
\item If \(v_1(Q)>f_1\), then
\begin{equation}
\label{l:transferhigh}
 v_3(P_2-p+U)>v_3(J_r).
\end{equation}
More generally, every \(U'\subseteq U\) for which
\(v_3(P_2+U')>f_3\) satisfies \(v_3(P_2-p+U')>v_3(J_r)\).
There is a nonempty set
\(\mathcal E\subseteq U\) such that
\begin{equation}\label{comb:trans}
\begin{gathered}
 v_3(P_2+U')>f_3\ \Longleftrightarrow\ \mathcal E\subseteq U'
       \qquad(U'\subseteq U),\\
 v_3(P_2-p+\mathcal E)>v_3(J_r+U-\mathcal E),\\
 \tau_1(J_r+d)>v_1(Q),\qquad v_3(d)>v_3(p)\qquad(d\in\mathcal E).
\end{gathered}
\end{equation}
\end{enumerate}
\end{lemma}

\begin{proof}
Since \(v_2(T)<f_2\), the set \(Q\) contains \(r\), so
\(Z\subseteq U\). Also \(v_3(r)<v_3(h)\) by \(v_3(J_r)>f_3\),
whence \(v_3(Q)<v_3(W)<f_3\). The bounds for agent~\(2\) in
\eqref{l:transferbase} follow from \(v_2(Q)>v_2(P_2)\),
\(v_2(T),v_2(P_1)<f_2\) and \(v_2(h)<\beta\).
We have \(v_1(r)>2v_1(h)\) because \(v_1(J_r)<f_1\).
If \(v_1(U)<v_1(r)-v_1(h)\), then
\(v_1(Q)>v_1(T+h)>v_1(P_1)>v_1(J_r+U)\), so
\(Q,P_2,J_r+U\) is a complete feasible allocation. Indeed, agent~\(2\)
covers \(Q\) on deletion by minimality and values \(J_r+U\) below
\(f_2\), while agent~\(3\) values both other bundles below \(f_3\).
This contradiction proves \eqref{l:transferbase}.

If \(v_1(Q)<f_1\), then \(v_1(U)>v_1(r)\). Put \(\widehat{S}=P_1-r+U\), so
\(v_1(\widehat{S})>v_1(P_1)\) and \(v_2(\widehat{S})<f_2\).
Since \(\tau_2(P_2)<f_2\) and \(v_2(h)<\beta\), agent~\(2\)
values every good in \(P_2\) above \(h\). It follows that
\(\tau_2(P_2+h)=v_2(P_2)<v_2(Q)\). In the complete allocation
\(\widehat{S},Q,P_2+h\), we also have \(v_1(P_2+h)<v_1(P_1)\)
and \(v_3(Q)<f_3<v_3(P_2+h)\). Hence agent~\(3\) must strongly
envy \(\widehat{S}\), proving the first bound of \eqref{l:transferlow}.
In particular,
\[
 v_3(P_1-r+U)>v_3(P_2+h)>v_3(P_1+p),
\]
where the latter inequality uses \(v_3(P_2-p+h)>f_3>v_3(P_1)\).
Thus \(v_3(U)>v_3(r+p)\). If \(v_1(P_2+h)>f_1\), both agents~\(1\) and \(3\)
can take either \(\widehat{S}\) or \(P_2+h\) opposite agent~\(2\) on \(Q\),
a forbidden common cut.

Finally suppose \(v_1(Q)>f_1\). The partial allocation \(Q,P_2,J_r\)
is feasible and agent~\(2\) envies agent~\(1\). Indeed, minimality gives
\(\tau_2(Q)<v_2(P_2)<v_2(Q)\), and all other comparisons hold in full.
Apply Lemma~\ref{comb:split} with \(x=1,\ i=2,\ j=3\), bundles
\(Q,P_2,J_r\) and unused set \(U\). In the notation of that lemma, put
\[
 \sigma=v_3(P_2+U)-v_3(J_r),\qquad
 \mathcal E=\{d\in U:2v_3(d)>\sigma\}.
\]
The lemma gives \(\mathcal E\ne\varnothing\) and the equivalence
in \eqref{comb:trans} by taking \(H=U'\). Its bound \eqref{comb:delete}
gives the second line. Substituting the definition of \(\sigma\)
in that inequality gives \(\sigma>v_3(p)+2v_3(U-\mathcal E)\).
For each \(d\in\mathcal E\), take \(G=\{d\}\) and \(H=U-\{d\}\).
Since \(\mathcal E\nsubseteq H\), \eqref{comb:no} gives
\(\tau_1(J_r+d)>v_1(Q)\). Also \eqref{comb:delete} gives
\(v_3(d)>\sigma+v_3(J_r)-f_3>\sigma>v_3(p)\).
This proves \eqref{comb:trans}. Whenever \(v_3(P_2+U')>f_3\),
we now have \(\mathcal E\subseteq U'\) and hence
\(v_3(P_2-p+U')\ge v_3(P_2-p+\mathcal E)>v_3(J_r+U-\mathcal E)
\ge v_3(J_r)\). Taking \(U'=U\) gives \eqref{l:transferhigh}.
\end{proof}

We return to the assumption \(v_1(J)>f_1\). We know
\(v_1(H)<f_1\) and \(v_3(V)>v_3(G)\) from
Lemmas~\ref{l:Hlow} and~\ref{l:Vhigh}.
In particular
\begin{equation}
\label{l:Vbounds}
 v_3(p)<v_3(q),\qquad
 v_3(\widetilde{J})>v_3(G)+v_3(h)-v_3(q)>v_3(S)+v_3(t),
\end{equation}
using \eqref{l:jdirty}. We next show that agent~\(2\) agrees
with agent~\(3\) about the relative values of \(p\) and \(q\).

\begin{lemma}\label{l:pqB}
We have \(v_2(p)<v_2(q)\), so \(v_2(V)>v_2(P_2)\).
\end{lemma}
\begin{proof}
Suppose \(v_2(p)>v_2(q)\). Apply Lemma~\ref{l:transfer} to
\(r=q\), which is possible by \eqref{l:jrprices} at \(t\)
and \eqref{l:iqprices}. With \(Q,U\) from that lemma, put
\[
 E=P_2-p,\qquad \widehat{S}=T-U+p .
\]
We have
\begin{equation}
\label{l:jsub}
\begin{gathered}
 v_3(E+U)>v_3(G)=\tau_3(J),\qquad v_3(\widehat{S}+t)<f_3,\\
 v_2(\widehat{S})>v_2(P_2),\qquad v_2(E+U+h)<v_2(P_2).
\end{gathered}
\end{equation}
Indeed if \(v_1(Q)<f_1\), then \(v_3(U)>v_3(q+p)\),
so \(v_3(E+U)>v_3(V)>v_3(G)\). If \(v_1(Q)>f_1\), use
\(v_3(E+U)>v_3(H)\). Also \(v_3(p+t)<v_3(q+t)<v_3(h)\)
and \(T-U\subseteq I\). The two bounds for agent~\(2\) follow from
\(v_2(p)>v_2(q)>v_2(U)+\beta\) and \(v_2(\widehat{S})>v_2(Q)\).

We claim \(v_1(p)>v_1(U)+\delta\). Otherwise \(v_1(\widehat{S})<v_1(P_1)\).
In the complete allocation \(P_1,\widehat{S},E+U+h\), agents~\(2\)
and \(3\) prefer their own bundles to both others by \eqref{l:jsub}
and \eqref{eqn:reddata}.
Thus \(v_1(E+U+h)>v_1(P_1)>f_1+v_1(h)\), giving
\(v_1(U)>v_1(p+t)\) since \(v_1(P_2+t)<f_1\).
Now move \(t\) to \(\widehat{S}\) and \(h\) to \(P_1-t\), giving
\(J,\widehat{S}+t,E+U\). Again agent~\(2\) prefers her own bundle,
and agent~\(3\) covers \(J\) on deletion and \(\widehat{S}+t\) in full.
Since \(v_1(\widehat{S}+t)<v_1(T)<v_1(J)\), if \(v_1(E+U)>v_1(J)\)
we have a common cut with agent~\(2\) on \(\widehat{S}+t\). Otherwise
agent~\(1\) covers both other bundles in full, giving a complete
feasible allocation. This proves the claim.

It follows that \(v_1(p)>v_1(h)+\delta\) by \eqref{l:transferbase}.
We also have
\[
 2v_1(t)<2v_1(h)+\delta ,
\]
which is immediate if \(v_1(t)<v_1(h)\) and follows from
\eqref{l:larger} at \(r=t\) otherwise. Hence agent~\(1\)
strictly prefers \(P_1-t+p\) to \(P_1\), with
\[
 v_1(P_1-t+p)-f_1=\alpha+v_1(p)-v_1(t)>v_1(t).
\]
By \eqref{l:Vbounds}, agent~\(3\) values \(\widetilde{J}\) above both
\(v_3(S)\) and \(f_3+v_3(t)\). She covers \(P_1-t+p\) on deletion
because \(p\) is her cheapest good there. Since
\(v_1(\widetilde{J})<v_1(P_1)\), this contradicts \eqref{l:marktest} with
spare \(t\).
\end{proof}

\begin{proposition}\label{l:Jlow}
The first replacement \(J=P_1-t+h\) satisfies \(v_1(J)<f_1\).
\end{proposition}
\begin{proof}
Continue to suppose that \(v_1(J)>f_1\). By Lemma~\ref{l:pqB},
agent~\(2\) prefers \(V=P_2-p+q\) to \(P_2\). We can therefore
give her \(V\) and add \(p\) to \(G\) without attracting
her envy. Indeed,
\begin{equation}
\label{l:gpB}
 v_2(G+p)<f_2
\end{equation}
since \(G+p=P_1-t-q+h+p\), \(v_2(q)>v_2(p)\) and \(v_2(t)>v_2(h)\).

First suppose \(v_1(t)<v_1(h)\). If \(v_1(p)>v_1(t)\),
then \(P_1-t+p,\widetilde{J}\) with spare \(t\) again form a mark
that improves on \(P_1\) for agent~\(1\), since \(v_1(P_1)>f_1+v_1(t)\).
Indeed, \eqref{l:Vbounds} gives \(v_3(\widetilde J)>v_3(S)+v_3(t)\),
and removing \(p\) from \(P_1-t+p\) leaves agent~\(3\)'s most
valuable deletion, worth less than \(f_3\) to her.
Thus \(v_1(p)<v_1(t)\). With spare \(p\),
the bundles \(P_1,\widetilde{J}\) would now violate the tie rule in
\eqref{l:marktest} unless \(v_3(\widetilde{J})<f_3+v_3(p)\). Here
\(v_1(P_1)>f_1+v_1(p)\) and \(v_3(\widetilde{J})>v_3(S)\) by \eqref{l:firstC}.
In particular
\[
 \tau_3(V)<f_3,\qquad v_3(V)<v_3(G+p)
\]
since \(v_3(V)<v_3(\widetilde{J})<f_3+v_3(p)\) and agent~\(3\)
values every good of \(V\) above \(p\). Now agents~\(2\) and \(3\)
on \(V,G\) leave \(p,t\) unused, with \(v_2(G)<f_2\) and \(v_3(G)>f_3>\tau_3(V)\).
Thus \(v_1(V)<f_1\) by Lemma~\ref{core:unused}(ii). Also
\(v_1(G+p)<v_1(G+t)=v_1(H)<f_1\). The partial triple \(I,V,G+p\)
is a witness by agent~\(3\) toward \(V\), as \(v_3(V)>v_3(G)>f_3>v_3(I)\)
and \(v_2(I),v_2(G+p)<f_2\). This is impossible.

Thus \(v_1(t)>v_1(h)\). Take \(e\) as in
Lemma~\ref{l:jrlarge} at \(r=t\), so in particular
\(v_3(e)>v_3(q)\), \(v_1(e)<\delta\), \(v_3(J-e)<f_3\)
and \(v_1(P_2+h)<f_1\).

Suppose \(\tau_3(V)>v_3(G)\). A largest deletion removes
a good \(u\) of \(P_2-p\), since \(v_3(P_2)<f_3\). Putting
\(O=P_2-p-u+h\), we get
\[
 v_3(p+u)<v_3(q),\qquad v_3(O)>v_3(G).
\]
Then \(v_1(p)>v_1(h)\), since otherwise \(P_1,\widetilde{J}\) with
spare \(p\) would violate the tie rule. Indeed,
\(v_3(\widetilde{J})=v_3(O+u)>f_3+v_3(p)\) and
\(v_3(\widetilde{J})>v_3(S)\).
Order \(p,u\) as \(v,w\) so that \(v_1(v)>v_1(w)\). At
\[
 P_1-e+v,\qquad O+e,\qquad\text{with spare }w
\]
the first bundle improves on \(P_1\), since \(v_1(v)\ge v_1(p)>v_1(e)\).
It exceeds \(f_1+v_1(w)\) by \(v_1(P_1-e)>v_1(T)>f_1\), and
\(v_1(O+e)<v_1(P_2+h)<f_1\). Agent~\(3\) values the first bundle
below \(f_3\) since \(v_3(v)<v_3(q)<v_3(e)\). She values the second
above \(\max\{v_3(S),f_3+v_3(w)\}\) since \(v_3(O)>v_3(G)\)
and \(v_3(e)>v_3(w)\). This contradicts \eqref{l:marktest}.
Consequently
\[
 \tau_3(V)<v_3(G).
\]

As before agents~\(2\) and \(3\) on \(V,G\) with \(p,t\) unused imply
\(v_1(V)<f_1\). We also have \(v_1(G+p)<f_1\). Otherwise
agents~\(2\) and \(3\) can both take \(V\) opposite agent~\(1\) on \(G+p\)
with spare \(t\), by \eqref{l:gpB} and
\(\tau_3(G+p)=v_3(G)<v_3(V)\), since \(p\) is cheapest for agent~\(3\)
there. But Lemma~\ref{core:unused}(i) would then imply
\(v_3(G+p)<\max\{f_3,\tau_3(V)\}<v_3(G)\), which is impossible.

Consider the partial triples
\[
 T,V,G+p \qquad\text{and}\qquad T,V,H .
\]
Both partial allocations are feasible. In each, agents~\(1\) and \(2\)
value both other bundles below their respective floors. Agent~\(3\)'s
own bundle, \(G+p\) in the first allocation and \(H=G+t\) in the
second, is worth more to her than \(v_3(G)>\max\{f_3,\tau_3(V)\}\).
She also values \(T\) below \(f_3\). Since she cannot witness toward
\(V\) in either allocation, she must prefer \(V\) to both bundles.
Thus
\[
 v_3(V)>v_3(G)+\max\{v_3(p),v_3(t)\}.
\]
Put \(F=P_2-p+e\), so \(v_3(F)>v_3(V)\) and \(v_1(F)<v_1(P_2+h)<f_1\).
The bundles \(P_1-e+h,F\) with spare \(p\) satisfy all the inequalities
in \eqref{l:marktest} except possibly \(v_1(P_1-e+h)>f_1+v_1(p)\).
Indeed \(v_1(P_1-e+h)>v_1(P_1)\) and
\(\tau_3(P_1-e+h)=v_3(J-e)<f_3\). Thus
\[
 v_1(p)>\alpha+v_1(h)-v_1(e)>v_1(t)
\]
where the last inequality follows from \eqref{l:larger} and
\(\alpha>\delta\). Now use \(J-e+p,F\) with spare \(t\).
We have
\[
 v_1(J-e+p)>v_1(P_1-e+h)>\max\{v_1(P_1),f_1+v_1(t)\}.
\]
Also \(\tau_3(J-e+p)=v_3(J-e)<f_3\), since \(v_3(p)<v_3(q)\),
and \(v_3(F)>\max\{v_3(S),f_3+v_3(t)\}\).
This final improvement contradicts \eqref{l:marktest},
proving \(v_1(J)<f_1\).
\end{proof}

\subsection{The second holder's comparisons}
\label{l:middle}

\subsubsection{A good in \(Z\) that determines both agents' preferences}
\label{l:lowstart}

We now seek a bundle for agent~\(2\). Replacing \(h\) by \(t\)
in \(W=I+h\) frees \(h\) for agent~\(3\)'s bundle \(J\).
We will show that agent~\(2\) prefers the resulting bundle
\(I+t\) to \(P_2\). As in Section~\ref{l:setup}, write
\(L=P_1-t\), \(J=L+h\) and \(Z=T-I\). Put
\[
 W_t=I+t,\qquad d=v_1(W_t),\qquad \gamma=v_3(J)-f_3>0.
\]
Using \(v_1(J)<f_1\) from Proposition~\ref{l:Jlow}, we obtain
\begin{equation}
\label{l:wprices}
\begin{gathered}
 v_1(t)>2v_1(h),\quad d>v_1(P_1+h)>f_1+2v_1(h),\\
 v_3(W_t)<f_3,\qquad v_2(J)<f_2.
\end{gathered}
\end{equation}
Indeed \(v_1(J)<f_1<v_1(I)\) and \(v_1(P_1)>f_1+v_1(h)\)
give the first line, and \(v_3(t)<v_3(h)\) gives \(v_3(W_t)<f_3\).
The partial allocation \(T,P_2,J\) is envy-free and meets all floors.
Indeed, \(v_2(J)<f_2+v_2(h)<v_2(P_2)\), and in every other
comparison the agent values the other bundle below her floor.
Thus \(v_2(J)<f_2\), since otherwise agent~\(2\) would witness
toward \(J\).

For agent~\(2\) we will prove
\[
 v_2(W_t)>v_2(P_2),\qquad \tau_2(P_2)<f_2,\qquad v_2(\widetilde{J})<f_2
 \quad\text{for }\widetilde{J}=P_2-p+h .
\]
The first allows us to choose a minimal subset of \(I+t\)
that agent~\(2\) still prefers to \(P_2\). With the second,
we can apply Lemma~\ref{l:transfer} to this subset with \(r=t\).
The third ensures that whenever agent~\(2\) meets her floor
she does not envy agent~\(3\) at \(\widetilde{J}\). We will
use it in Lemma~\ref{l:ptprices} when we compare \(p\) with \(t\).

We begin by supposing that \(v_2(W_t)<v_2(P_2)\). Give
\(W_t,P_2,J\) to agents~\(1,2,3\), respectively. Only \(Z\)
remains unassigned. However we divide \(Z\) between \(P_2\)
and \(J\), both agents~\(2\) and \(3\) will prefer the bundle
containing the same good \(g\in Z\). We use \(U=Z-g\) only
in the argument leading to Proposition~\ref{l:whigh}.

\begin{lemma}\label{l:pivotal}
Suppose \(v_2(W_t)<v_2(P_2)\). Then \(v_2(W_t)<f_2\).
There is a good \(g\in Z\) such that, with \(U=Z-g\),
\begin{equation}
\label{l:pivotg}
\begin{aligned}
 v_2(J+U)&<f_2, & v_3(P_2+U)&<f_3,\\
 \tau_2(J+g)&>v_2(P_2+U), & \tau_3(P_2+g)&>v_3(J+U).
\end{aligned}
\end{equation}
Moreover
\begin{equation}
\label{l:pivotextra}
\begin{aligned}
 v_2(g)&>\beta+v_2(U), & f_2<v_2(L+Z)&<\tau_2(P_2+h),\\
 v_3(P_2-p+g)&>v_3(J+U), & v_3(L+Z)&<f_3,\\
 v_3(g)&>\gamma+f_3-v_3(P_2)+v_3(p+U), & v_3(Z)&<v_3(h)-\gamma .
\end{aligned}
\end{equation}
\end{lemma}

\begin{proof}
By \eqref{l:wprices} and the hypothesis, \(W_t,P_2,J\) is
envy-free and meets all floors. Thus \(v_2(W_t)<f_2\), since
otherwise agent~\(2\) would witness toward \(W_t\).
For every partition \(Z=G+H\), allowing empty parts, agent~\(1\)
values both \(P_2+G\) and \(J+H\) below \(f_1+v_1(h)<d\), since
\(v_1(Z)<v_1(h)\). We claim that
\begin{equation}
\label{l:zsplit}
\begin{aligned}
 v_3(P_2+G)>f_3&\ \Longrightarrow\ v_2(J+H)<f_2,\\
 v_3(P_2+G)<f_3&\ \Longrightarrow\ \tau_2(J+H)>v_2(P_2+G),\\
 v_2(J+H)<f_2&\ \Longrightarrow\ \tau_3(P_2+G)>v_3(J+H).
\end{aligned}
\end{equation}
Indeed, if \(v_3(P_2+G)>f_3\) and \(v_2(J+H)>f_2\), each of
agents~\(2\) and \(3\) could meet her floor with either bundle
while covering \(W_t\) in full, contrary to Lemma~\ref{core:cut}.
For the other two implications, consider the complete allocation
\(W_t,P_2+G,J+H\). Agents~\(2\) and \(3\) both value \(W_t\)
below their floors, so one must strongly envy the other.
If one values the other's bundle below her floor, the other
must be the one who strongly envies her.

In particular \(v_3(P_2+Z)>f_3\) and \(v_2(J+Z)>f_2\), since otherwise
\eqref{l:zsplit} at one extreme would give \(v_2(J)>v_2(P_2)\)
or \(v_3(P_2)>v_3(J)\). By \eqref{l:zsplit}, exactly one of
\(v_3(P_2+G)>f_3\) and \(v_2(J+H)>f_2\) holds. In each case the
agent who values the other bundle above her floor strictly prefers
it to her own. Apply
Lemma~\ref{comb:gap} with \((w,u,\xi,v)\) equal to
\((v_3,v_3(P_2),f_3,v_3(J))\) and \((v_2,v_2(J),f_2,v_2(P_2))\), respectively.
The resulting nonempty sets \(E_3,E_2\) satisfy, for every \(G\subseteq Z\),
\[
                E_3\subseteq G
                \quad\Longleftrightarrow\quad E_2\cap G\ne\varnothing .
\]
Taking \(G=\{e\}\) for each \(e\in E_2\) shows that
\(E_3=E_2=\{g\}\) for a single good \(g\).

Applying \eqref{l:zsplit} to the two ways of isolating \(g\)
gives \eqref{l:pivotg}. The lower bound on \(v_2(g)\) follows
from \(v_2(J)<f_2\). The deletion attaining \(\tau_3(P_2+g)\)
cannot remove \(g\), since \(v_3(P_2)<f_3\). Thus
\(v_3(P_2-p+g)>v_3(J+U)\), giving the lower bound on \(v_3(g)\).

Finally \(v_2(J+g)>v_2(P_2+U)\) gives
\(v_2(L+Z)>v_2(P_2)-v_2(h)>f_2\). Consider
\[
               W_t,\qquad L+Z,\qquad P_2+h.
\]
Agent~\(1\) covers both other bundles in full since
\(v_1(L+Z)<v_1(J)\) and \(v_1(P_2+h)<v_1(P_1)\).
Agents~\(2\) and \(3\) both meet their floors with \(P_2+h\)
and value \(W_t\) below their floors. Thus \(v_3(L+Z)<f_3\)
by Lemma~\ref{core:cut}, whence \(v_3(Z)<v_3(h)-\gamma\).
Now agent~\(3\) covers both other bundles in full, so agent~\(2\)
must strongly envy \(P_2+h\). This proves \eqref{l:pivotextra}.
\end{proof}

\subsubsection{Removing a good from the second bundle}
\label{l:lowdirty}

Still assuming \(v_2(W_t)<v_2(P_2)\), we want to balance
\(J+g\) and \(P_2\) for agent~\(2\) by moving goods out of
\(J\). For this we need to know that every good of \(P_2\)
is worth more to her than \(h\). We prove the stronger bound
\(\tau_2(P_2)<f_2\). If she could lose a good \(e\) and still
meet her floor, the next lemma would force \(e\) to be valuable
to agent~\(1\). We then use this bound to contradict omission at \(t\).

\begin{lemma}\label{l:lowe}
Let \(e\in P_2\) satisfy \(v_2(P_2-e)>f_2\), and take \(r\)
cheapest for agent~\(3\) in \(P_2-e\). Write \(O=P_2-e-r+h\). Then
\begin{equation}
\label{l:elarge}
 v_1(e)>v_1(P_1+h)-f_1-v_1(U)>v_1(h),\qquad
 v_1(I+e)>v_1(P_1+g),\qquad v_3(O)<f_3 .
\end{equation}
\end{lemma}
\begin{proof}
First we prove \(\tau_1(J+U+e)>d\).
Otherwise consider
\[
             W_t,\qquad P_2-e+g,\qquad J+U+e .
\]
Agent~\(1\) covers \(P_2-e+g\) in full since \(v_1(g)<v_1(h)\).
For agent~\(2\), replacing \(e\) by \(g\) raises the value of \(P_2\)
above \(v_2(P_2+U)\), since \(v_2(e)<\beta<v_2(g)-v_2(U)\).
She values \(J+U+e\) below \(f_2+v_2(e)<v_2(P_2)\).
As \(v_3(W_t)<f_3\), only agent~\(3\) can violate EFX, by
strongly envying \(P_2-e+g\). The deletion attaining
\(\tau_3(P_2-e+g)\) must remove \(r\), because \(v_3(P_2-e)<f_3\).
This gives
\begin{equation}
\label{l:or}
\begin{gathered}
 v_3(P_2-e-r+g)>v_3(J+U+e),\qquad v_3(e+r)<v_3(g)<v_3(h),\\
 v_3(O)>v_3(J+U+e)>v_3(T+e).
\end{gathered}
\end{equation}
Here \(v_3(e+r)<v_3(g)\) uses \(v_3(P_2)<f_3<v_3(J)\).
Assign \(P_1,O\) to agents~\(1\) and \(3\), leaving \(e,r\) unused.
Since \(v_1(O)<v_1(P_1)\) and \(v_3(P_1)<f_3\),
Lemma~\ref{core:unused}(ii) gives \(v_2(O)<f_2\).

We can now add either of the two unused goods to \(P_1\)
without causing strong envy by agent~\(3\). Indeed, for
\(v\in\{e,r\}\),
\[
 \tau_3(P_1+v)=\max\{v_3(P_1),v_3(L+v)\}<f_3
\]
by \(v_3(v)<v_3(g)\) and \eqref{l:pivotextra}.
First add \(r\) to \(P_1\). Agent~\(3\) covers \(T+e\) in full
by \eqref{l:or}, so omission at \(e\) gives
\(v_1(T+e)>v_1(P_1+r)\). Hence \(v_1(e)>v_1(r)\).
If we add \(e\) instead, agent~\(1\) covers \(T+r\) in full, so
\(v_3(T+r)>v_3(O)>v_3(T+e)\). Thus \(v_3(r)>v_3(e)\), making
\(e\) the cheapest good for agent~\(3\) in \(P_2\).
Also \(v_2(P_1+r)<f_2\). Otherwise agents~\(1\) and \(2\) could
share \(P_1+r\) opposite agent~\(3\) on \(O\), yet agent~\(3\)
covers \(T+e\) in full, contrary to Lemma~\ref{core:unused}(i).

Since \(v_2(J+g)>v_2(P_2+U)\) and \(v_2(P_1+r)<f_2\), it follows that
\[
 v_2(g)>\beta+v_2(U+r+t)-v_2(h)>v_2(U+r+t).
\]
Return to the proposed allocation, now exchanging \(r\) instead
of \(e\). In \(W_t,P_2-r+g,J+U+r\), agent~\(2\) receives more than
\(v_2(P_2+U)\), whereas \(v_2(J+U+r)<f_2+v_2(U+h)<v_2(P_2+U)\).
Agent~\(1\) covers \(P_2-r+g\) in full and \(J+U+r\) on deletion
by \(v_1(r)<v_1(e)\) and our supposition \(\tau_1(J+U+e)<d\).
Thus agent~\(3\) strongly envies \(P_2-r+g\), in which her
cheapest good is \(e\). This yields
\[
 v_3(O)>v_3(P_2-e-r+g)>v_3(J+U+r)>v_3(T+r),
\]
contrary to \(v_3(T+r)>v_3(O)\).

We have proved \(\tau_1(J+U+e)>d\). With
\(v_1(J)<f_1\) and \(d>v_1(P_1+h)\) we obtain
\(v_1(e)>v_1(P_1+h)-f_1-v_1(U)\). The other bounds for agent~\(1\)
in \eqref{l:elarge} follow since \(v_1(I)>f_1\),
\(v_1(U+g)<v_1(h)\) and \(v_1(P_1)>f_1+v_1(h)\).

Finally suppose \(v_3(O)>f_3\). Then \(v_2(O)<f_2\) by
Lemma~\ref{core:unused}(ii) applied to \(P_1,O\), and
\(v_3(e+r)<v_3(h)\). Consider the partial allocation
\[
                 I+e,\qquad P_1+g,\qquad O .
\]
Agent~\(1\) values \(O\) below \(f_1\) by \(v_1(e)>v_1(h)\),
and \(P_1+g\) above \(f_1\) but below \(I+e\).
Agent~\(2\) meets her floor since
\(v_2(J+g)>v_2(P_2)>f_2+v_2(h)\) and \(P_1+g=J+g-h+t\).
She values \(I+e\) below \(f_2\) by \(v_2(e)<v_2(g)\).
Agent~\(3\) covers \(P_1+g\) on deletion by \(v_3(P_1),v_3(L+g)<f_3\)
and \(I+e\) in full since \(v_3(I+e)<v_3(W)<f_3\).
Thus agent~\(1\) would witness toward \(P_1+g\), proving \(v_3(O)<f_3\).
\end{proof}

\begin{lemma}\label{l:lowdirtyend}
If \(v_2(W_t)<v_2(P_2)\), then \(\tau_2(P_2)<f_2\).
\end{lemma}
\begin{proof}
Suppose \(v_2(W_t)<v_2(P_2)\) but \(\tau_2(P_2)>f_2\).
Let \(e\) be cheapest for agent~\(2\) in \(P_2\), so
Lemma~\ref{l:lowe} applies. Put
\[
 H=L+e,\qquad V=T-g+e=I+U+e.
\]
Then \(v_1(V)>v_1(P_1+h)\) by \eqref{l:elarge}. The same
lemma gives \(\tau_3(P_2-e+h)<f_3\). Indeed, removing \(h\)
leaves a subset of \(P_2\), and removing any good of \(P_2-e\)
leaves a bundle worth at most \(v_3(O)<f_3\) to agent~\(3\).
Thus \(\tau_3(P_2-e+g)<f_3\) since \(v_3(g)<v_3(h)\).

In the complete allocation
\[
              V,\qquad P_2-e+g,\qquad P_1+h ,
\]
agent~\(1\) values the middle bundle below \(f_1\) since
\(v_1(g)<v_1(h)<v_1(e)\). Agent~\(2\) prefers \(P_2-e+g\)
to \(P_2\) and covers both other bundles in full, since
\(v_2(e)<v_2(g)\), \(v_2(V)<v_2(T)\) and
\(v_2(P_1+h)<v_2(P_2)\). Thus agent~\(3\) strongly envies \(V\), so
\[
 v_3(V)>v_3(P_1+h)=f_3+\gamma+v_3(t).
\]
Comparing \(V\) with \(T\) and then with \(W=I+h\)
gives
\[
 v_3(e)>v_3(g+t)+\gamma,\qquad v_3(e+U)>v_3(h+t)+\gamma.
\]
It follows that \(v_3(P_2-e+g)<f_3\) and \(v_3(P_2-e+t+h)<f_3\),
using \(v_3(P_2+U)<f_3\) for the latter.

Now exchange \(e\) for \(t\) between the first and third bundles,
leaving the second bundle unchanged. This gives
\[
             W_t+U,\qquad P_2-e+g,\qquad J+e .
\]
Agent~\(2\) values her bundle above \(v_2(P_2+U)\) since
\(v_2(e)<\beta<v_2(g)-v_2(U)\). She values \(W_t+U\) below
\(f_2+v_2(U)\) and \(J+e\) below \(v_2(P_2)\).
Agent~\(3\) covers \(W_t+U=T-g+t\) in full by \(v_3(e)>v_3(t)\)
and \(v_3(J)>v_3(T)\), and values the middle bundle below \(f_3\).
Hence agent~\(1\) must strongly envy \(J+e\), giving
\(v_1(H+h)=v_1(J+e)>v_1(W_t+U)\ge d>v_1(P_1+h)\).
We now have \(v_1(H)>v_1(P_1)\), so \(v_1(e)>v_1(t)\).

Let \(v\) be the good in \(\{t,h\}\) that agent~\(2\) prefers,
and let \(w\) be the other.
We claim
\begin{equation}
\label{l:Hdeletion}
              \tau_2(H)>v_2(P_2-e+v).
\end{equation}
If \(v_3(H)<f_3\), consider assigning \(H,P_2-e+t+h\) to
agents~\(1\) and \(2\), respectively. Agent~\(1\) covers the second
bundle in full since \(v_1(P_2-e+t+h)<v_1(P_2+h)<v_1(H)\).
Agent~\(2\) meets her floor, and agent~\(3\) values both bundles
below \(f_3\). Thus agent~\(2\) must strongly envy \(H\), or we
would have a support contradicting \eqref{eqn:support}.
This gives \eqref{l:Hdeletion} even with \(w\) added to \(P_2-e+v\).

If \(v_3(H)>f_3\), both agents~\(1\) and \(3\) can take \(H\)
opposite \(P_2-e+v\), since \(v_3(P_2-e+t+h)<f_3\).
Agent~\(2\) values \(P_2-e+v\) above \(f_2+v_2(v)>v_2(T+w)\).
If she also covered \(H\) on deletion, this would contradict
Lemma~\ref{core:unused}(i) with \(w\) unused.

As \(v_2(H)<f_2+v_2(e)\), \eqref{l:Hdeletion} implies
\(v_2(e)>v_2(v)\). Thus \(h\) is cheapest for agent~\(2\) in \(P_2+h\),
giving \(v_2(L+Z)<v_2(P_2)\) by \eqref{l:pivotextra}.
Let \(z\) be cheapest for agent~\(2\) in \(J+g\).
Subtracting \(v_2(L+Z)<v_2(P_2)\) from
\(v_2(J+g-z)>v_2(P_2+U)\) gives
\[
                v_2(z)+2v_2(U)<v_2(h).
\]
Thus \(z\in L\) by \(v_2(g)>v_2(h)\).
It is also cheapest for agent~\(2\) in \(H\), since \(v_2(e)>v_2(h)\).

Since \(v_3(p)<v_3(g)<v_3(e)\), \(p\ne e\) and \(v_2(p)>v_2(e)\).
Give \(L-z+p\) to agent~\(2\) and \(P_2-p+h+z\) to agent~\(3\),
leaving \(t\) unused. We have
\[
 v_2(L-z+p)>v_2(H-z)>v_2(P_2-e+v)>
             \max\{v_2(P_2-p+h), v_2(T+t), f_2\}.
\]
For agent~\(2\), \(z\) is cheaper than \(h\) and every good in \(P_2\),
so removing \(z\) from the second bundle leaves her most valuable
deletion. She therefore covers that bundle on deletion.
Agent~\(3\) values the first bundle below \(v_3(L+g)<f_3\)
and the second above \(f_3+v_3(z)>v_3(T+t)\), by
\eqref{l:firstC} and the choice of \(t\). This contradicts
the omission property at \(t\).
\end{proof}

\subsubsection{Balancing two bundles for agent~\(2\)}
\label{l:lowbalance}

For \(v\in P_2\) put \(\widetilde{J}_v=P_2-v+h\), so
\(\widetilde{J}_p=\widetilde{J}\). If replacing \(v\) by \(h\)
allows both agents~\(2\) and \(3\) to take the new bundle
opposite \(P_1\), the results of Appendix~\ref{append:common-four}
on shared bundles bound the value of \(Z\) to agent~\(2\).
The next lemma uses only \(\tau_2(P_2)<f_2\) from the preceding
argument. It applies regardless of how agent~\(2\) ranks
\(W_t\) and \(P_2\).

\begin{lemma}\label{l:Ushort}
Suppose \(\tau_2(P_2)<f_2\) and \(v_2(\widetilde{J}_v)>f_2,\ v_3(\widetilde{J}_v)>f_3\).
Let \(z\) be cheapest for agent~\(2\) in \(P_1\) and write \(H=P_1-z+v\).
Then
\begin{equation}
\label{l:Ufirst}
\begin{gathered}
 v_2(S)<v_2(H)<v_2(\widetilde{J}_v)<f_2+v_2(h),\qquad v_2(P_1+v+T)<2f_2,\\
 v_1(\widetilde{J}_v),v_1(H)<f_1,\qquad v_1(z)>v_1(v+h),\\
 v_2(H+Z)<v_2(\widetilde{J}_v),\quad v_3(H+Z)<f_3,\quad v_1(H+Z)<f_1,\quad v_2(Z)<v_2(h).
\end{gathered}
\end{equation}
\end{lemma}

\begin{proof}
Since \(\tau_2(P_2)<f_2\), agent~\(2\) values every good in
\(P_2\) above \(\beta>v_2(h)\). Thus
\(v_2(\widetilde{J}_v)<f_2+v_2(h)\) and
\(\tau_2(\widetilde{J}_v)=v_2(P_2-v)<f_2\).
Agents~\(2\) and \(3\) can share \(\widetilde{J}_v\) opposite
agent~\(1\) on \(P_1\), with \(v\) unused. Indeed,
\(v_1(P_1)>v_1(P_2+h)\), and both agents~\(2\) and \(3\)
value \(P_1\) below their floors.
With \(\widetilde{J}_v\) as the shared bundle,
\(d_2=\max\{f_2,\tau_2(\widetilde{J}_v)\}=f_2\).
Lemma~\ref{c:sharedtotals} gives \(v_2(P_1+v+T)<2f_2\), and
Lemma~\ref{main:endpointcheck} gives
\[
 v_2(\widetilde{J}_v)>\tau_2(P_1+v)>v_2(S).
\]
Since \(v_2(P_1)<f_2\), the deletion attaining \(\tau_2(P_1+v)\)
must remove \(z\), leaving \(H\).
The same lemma yields \(v_1(\widetilde{J}_v),v_1(H)<f_1\), so
\(v_1(z)>v_1(v)+v_1(P_1)-f_1>v_1(v+h)\).
Now \(H\subsetneq P_1+v\), \(v_2(H)>v_2(S)>d_2\), and
\(v_1(T-Z)=v_1(I)>f_1\). Thus Lemma~\ref{main:addfromT}
gives the three bounds on \(H+Z\), and
\(v_2(Z)<v_2(\widetilde{J}_v)-v_2(H)<v_2(h)\).
\end{proof}

We now prove the first comparison. Under the contrary assumption,
both agents~\(2\) and \(3\) prefer whichever bundle receives
\(g\) when we divide \(Z\) between \(P_2\) and \(J\).
We will keep \(g\) with \(J\) and move goods from \(J\) to
\(P_2\) instead.

\begin{proposition}\label{l:whigh}
We have \(v_2(W_t)>v_2(P_2)\), where \(W_t=I+t\).
\end{proposition}

\begin{proof}
Suppose \(v_2(W_t)<v_2(P_2)\). Keep \(g,U\) from
Lemma~\ref{l:pivotal}, and recall \(\tau_2(P_2)<f_2\) from
Lemma~\ref{l:lowdirtyend}. Agent~\(2\) therefore values every
good of \(P_2\) above \(\beta>v_2(h)\), so
\(\tau_2(P_2+h)=v_2(P_2)\). Throughout this proof write
\[
 I'=T-g=I+U,\qquad W_t'=I'+t=W_t+U,\qquad d'=v_1(W_t').
\]
We have
\begin{equation}
\label{l:lowB}
 f_2<v_2(L+g)<v_2(P_2),\qquad v_2(g)>v_2(t),\qquad v_2(W_t')<f_2.
\end{equation}
Indeed \(v_2(J+g)>v_2(P_2+U)\) and \(v_2(L+Z)<v_2(P_2)\) by
\eqref{l:pivotg} and \eqref{l:pivotextra}. Subtract \(v_2(h)\)
for the first lower bound, and use \(v_2(L+t)=v_2(P_1)<f_2\) for
the second. Then \(v_2(W_t')<v_2(T)<f_2\).

\smallskip
\noindent\emph{The goods that can be replaced by \(g\).}
For \(v\in P_2\) let \(R_v=P_2-v+g\). We will show that
if agent~\(3\) prefers \(R_v\) to \(J\), she must even prefer
a deletion of \(R_v\) to \(J+v\). Applying this twice will
give us two goods of \(P_2\) whose removal leads to a violation
of the omission property. Consider any \(v\) satisfying
\begin{equation}
\label{l:rg}
 v_3(R_v)>v_3(J),\qquad v_3(v)<v_3(g).
\end{equation}
This includes \(p\) by \eqref{l:pivotextra}.
For each such \(v\),
\begin{equation}
\label{l:vg}
 v_2(\widetilde{J}_v)<f_2,\qquad v_2(v)>\beta+v_2(h),\qquad v_1(v)<2v_1(h).
\end{equation}
In fact \(v_3(\widetilde{J}_v)>v_3(R_v)>v_3(J)\), since \(v_3(g)<v_3(h)\).
If \(v_2(\widetilde{J}_v)>f_2\), Lemma~\ref{l:Ushort} would give
\(v_2(Z)<v_2(h)\), contrary to \(v_2(g)>\beta\).
Since \(v_2(P_2)=f_2+\beta\), this also proves
\(v_2(v)>\beta+v_2(h)\).

To bound \(v_1(v)\), we need only consider \(v_1(v)>v_1(h)\),
which implies \(v_1(\widetilde{J}_v)<f_1\).
We have \(v_3(I'+v)<v_3(W)<f_3\), since
\(v_3(U+v)<v_3(Z)<v_3(h)\). Consider the triple
\[
                   I'+v,\qquad P_1+g,\qquad \widetilde{J}_v .
\]
Agent~\(2\) meets her floor by \eqref{l:lowB} and values
\(\widetilde{J}_v\) below \(f_2\). Agent~\(3\) covers the other
bundles on deletion by
\(v_3(I'+v)<f_3\) and \(\tau_3(P_1+g)=\max\{v_3(P_1),v_3(L+g)\}<f_3\).
If \(v_1(I'+v)>v_1(P_1+g)\), agent~\(1\) would witness toward
\(P_1+g\) unless agent~\(2\) strongly envied \(I'+v\).
But then each of agents~\(1\) and \(2\) would meet her floor
with either \(I'+v\) or \(P_1+g\) while covering
\(\widetilde{J}_v\) in full, contrary to Lemma~\ref{core:cut}.
Thus \(v_1(I'+v)<v_1(P_1+g)\). Since \(v_1(I'+h)\ge v_1(W)>v_1(P_1)\)
and \(v_1(g)<v_1(h)\), we obtain \(v_1(v)<2v_1(h)\).

We next compare \(t\) with \(p\) for agent~\(3\).
Put \(Q=L+g+p\) and consider the complete allocation
\[
                W_t,\qquad Q,\qquad \widetilde{J}+U .
\]
Agent~\(1\) covers both other bundles in full by
\(v_1(L+g)<v_1(J)<f_1\), \(v_1(p)<2v_1(h)\) and
\(v_1(\widetilde{J}+U)<f_1+2v_1(h)<d\).
Agent~\(2\) values \(Q\) above \(v_2(P_2+U)\) since
\(v_2(L+g)>v_2(P_2+U)-v_2(h)\) and \(v_2(p)>v_2(h)\).
Also \(v_2(\widetilde{J}+U)<f_2+v_2(U)\).
Since \(v_3(W_t)<f_3\), agent~\(3\) must strongly envy \(Q\), so
\[
                    \tau_3(Q)>v_3(\widetilde{J}+U).
\]
The deletion attaining \(\tau_3(Q)\) must remove a good \(u\in L\),
since \(v_3(L+p)<v_3(L+g)<f_3\). Thus \(u\) is cheaper than \(p\)
for agent~\(3\) but more expensive than \(t\). In particular
\begin{equation}
\label{l:smallc}
 v_3(t)<v_3(u)<v_3(p),\qquad v_3(W_t')<f_3 .
\end{equation}
For the last bound use \(v_3(t+U)<v_3(p+U)<v_3(Z)<v_3(h)\)
and \(v_3(W)<f_3\).

\smallskip
\noindent\emph{Balancing the bundles for agent~\(2\).}
With \(W_t'\) assigned to agent~\(1\), the remaining goods
form \(J+g\) and \(P_2\). If we balance these bundles for
agent~\(2\), agent~\(3\) can choose first. The only possible
failure of EFX will then be strong envy by agent~\(1\).
We keep \(g,h\) together and move goods from \(L\) to \(P_2\).
Apply Lemma~\ref{core:fixedcut} to \(P_2,\{g,h\},L\), using
\eqref{l:pivotg}. By \eqref{l:lowB} the gap
\(v_2(J+g)-v_2(P_2)\) is below \(v_2(h)\), and agent~\(2\) values
every good of \(P_2+g+h\) at least as highly as \(h\).
We obtain balanced bundles \(J+g-F,P_2+F\), where
\(\varnothing\ne F\subseteq L\) and
\begin{equation}
\label{l:Fgap}
 0<v_2(F)\le v_2(F)+\tau_2(F)<v_2(J+g)-v_2(P_2)<v_2(h).
\end{equation}

Agent~\(3\) values these bundles together above \(2v_3(J)\),
since \(v_3(P_2-p+g)>v_3(J)\). Give her the bundle she prefers
and agent~\(2\) the other. Both bundles are worth more than
\(v_2(P_2)\) to agent~\(2\) by \eqref{l:Fgap}, so both agents
meet their floors and satisfy mutual EFX.
Give \(W_t'\) to agent~\(1\). Agents~\(2\) and \(3\) cover
\(W_t'\) in full by \eqref{l:lowB} and \eqref{l:smallc}.
Agent~\(1\) covers \(J+g-F\) in full since
\(v_1(J+g)<f_1+v_1(h)\). She must therefore strongly envy
\(P_2+F\), giving
\begin{equation}
\label{l:Fbig}
 \tau_1(P_2+F)>d'=v_1(I'+t),\qquad v_1(F)>v_1(t).
\end{equation}
The last inequality uses \(v_1(I')>f_1>v_1(P_2)\).

\smallskip
\noindent\emph{Bounding \(v_2(R_v)\) from below.}
The goods \(F\) moved to \(P_2\) are worth less than \(h\)
to agent~\(2\) but more than \(t\) to agent~\(1\). We use
these two bounds to prove that
\begin{equation}
\label{l:Rrises}
 v_2(R_v)>f_2 \qquad\text{for every \(v\) satisfying \eqref{l:rg}.}
\end{equation}
First suppose \(v_3(F)>v_3(h)\). Then \(v_2(L-F+v)<f_2\).
Otherwise assigning \(L-F+v\) to agent~\(2\) and \(P_2-v+F\) to
agent~\(3\) would meet both floors without envy, since
\[
 v_3(P_2-v+F)>v_3(\widetilde{J}_v)>f_3>v_3(L+v),\qquad v_2(P_2-v+F)<v_2(\widetilde{J}_v)<f_2 .
\]
Here \(v_3(L+v)<v_3(L+g)\). The unused goods \(h,t\)
give \(v_1(P_2-v+F)<f_1\) by Lemma~\ref{core:unused}(ii), contrary to
\(v_1(P_2+F)>d'>f_1+2v_1(h)\) and \eqref{l:vg}. Consequently
\[
 v_2(v)<f_2-v_2(L)+v_2(F)<v_2(g)-\beta+v_2(h)<v_2(g).
\]
The middle bound follows by expanding
\(v_2(F)<v_2(J+g)-v_2(P_2)\) from \eqref{l:Fgap}.
This proves \eqref{l:Rrises} when \(v_3(F)>v_3(h)\).

Suppose instead \(v_3(F)<v_3(h)\). We first prove
\begin{equation}
\label{l:Ft}
       v_3(F)<v_3(p),\qquad v_2(t)<v_2(F).
\end{equation}
Consider the triple
\[
             I'+F,\qquad P_1-F+g+p,\qquad \widetilde{J} .
\]
By \eqref{l:Fbig}, agent~\(1\) values \(I'+F\) above \(d'\)
and the middle bundle below \(v_1(Q)<d\), since \(v_1(F)>v_1(t)\).
Also \(v_1(\widetilde{J})<f_1+v_1(h)\).
Agent~\(2\) prefers the middle bundle to \(P_2\), by
\(v_2(L+g)>v_2(P_2)-v_2(h)\),
\(v_2(p)>\beta+v_2(h)\), and \(v_2(F)<v_2(h)<\beta\).
Moreover \(v_2(\widetilde{J})<f_2\) and \(v_2(I'+F)<v_2(T)<f_2\).
Agent~\(3\) covers \(I'+F\) in full, since
\[
 v_3(I'+F)<f_3+v_3(U)<v_3(\widetilde{J})
\]
by \(v_3(W)<f_3\) and \(v_3(\widetilde{J})>v_3(P_2-p+g)>v_3(J+U)\).
Thus agent~\(3\) strongly envies the middle bundle.
Her cheapest good there is \(t\) by \eqref{l:smallc} and
\(v_3(p)<v_3(g)\), whence
\[
 v_3(\widetilde{J})<v_3(Q-F)<f_3+v_3(p)-v_3(F).
\]
This proves \(v_3(F)<v_3(p)\), so in particular \(v_3(I'+F)<f_3\)
since \(v_3(p+U)<v_3(h)\).

If \(v_2(t)>v_2(F)\), we can give \(F\) to agent~\(1\)
and replace it with \(t\) in the balanced pair.
Consider \(I'+F,P_2+t,J+g-F\).
Agent~\(1\) covers both other bundles in full by
\(v_1(I'+F)>v_1(I'+t)>v_1(P_2+t)\) and \(v_1(J+g)<d\).
Agent~\(2\) covers \(I'+F\) in full and \(J+g-F\) on deletion,
since balance gives \(\tau_2(J+g-F)<v_2(P_2+F)<v_2(P_2+t)\).
Agent~\(3\) prefers \(J+g-F\) to \(J\) since \(v_3(F)<v_3(g)\).
She satisfies EFX toward both other agents since
\(v_3(I'+F)<f_3\) and \(\tau_3(P_2+t)=v_3(P_2)<f_3\) by
\eqref{l:smallc}. This would be a complete feasible allocation,
proving \eqref{l:Ft}.

We now have
\[
 v_2(L-F+v)<f_2+\max\{v_2(t),\tau_2(F)\}.
\]
Otherwise agent~\(2\) on \(L-F+v\) and agent~\(3\) on \(\widetilde{J}_v+F\)
violate omission at \(t\). Indeed \(v_3(F)>v_3(t)\) as \(F\)
is a nonempty subset of \(L\), so agent~\(3\) covers \(T+t\)
in full and values \(L-F+v\) below \(f_3\).
Agent~\(2\) covers \(T+t\) in full, and
\(\tau_2(\widetilde{J}_v+F)=v_2(\widetilde{J}_v)+\tau_2(F)<f_2+\tau_2(F)\)
since she values every good of \(\widetilde{J}_v\) at least as
highly as \(h\) and \(v_2(h)>v_2(F)\).
Combining this bound on \(v_2(L-F+v)\) with \eqref{l:Fgap},
\[
\begin{aligned}
 v_2(g)-v_2(v)
   &>\beta-v_2(h)+\tau_2(F)-\max\{v_2(t),\tau_2(F)\}\\
   &\ge\beta-v_2(h)-v_2(t)>-\beta,
\end{aligned}
\]
where \(v_2(t)<v_2(F)<v_2(h)<\beta\) by \eqref{l:Ft}.
It follows that \(v_2(R_v)>v_2(P_2)-\beta=f_2\) in this case too.

\smallskip
\noindent\emph{Forcing two cheap deletions.}
Now \(R_v\) meets both agents' floors. Assigning it to
agent~\(3\) will bound the value of \(L+v\) to agent~\(2\).
Assigning it to agent~\(2\) will then force agent~\(3\) to
strongly envy her. For \(v\) satisfying \eqref{l:rg}, we first claim
\begin{equation}
\label{l:Lbound}
              v_2(L+v)<\max\{f_2,\tau_2(R_v)\}.
\end{equation}
Otherwise \(W_t',L+v,R_v\) would be a feasible partial allocation.
Indeed, agent~\(1\) covers both other bundles in full since
\(v_1(v)<2v_1(h)\), \(v_1(L)<f_1\), \(v_1(P_2)<f_1\), and
\(d'\ge d>f_1+2v_1(h)\). Agent~\(3\) also covers both in full
by \(v_3(L+v)<f_3\) and \eqref{l:smallc}. Agent~\(2\) values
\(W_t'\) below \(f_2\) and covers \(R_v\) on deletion.
But \(v_2(R_v)>f_2\) by \eqref{l:Rrises}. Thus agent~\(2\)
must envy agent~\(3\), or she would witness toward \(R_v\).
Lemma~\ref{c:envy} with \(x=2\), \(y=1\), \(z=3\) now gives
\[
 2d'<v_1((M-S)-R_v)=v_1(P_1+h)+v_1(I'+v)<2d',
\]
since \(v_1(v)<2v_1(h)<v_1(t)\) and \(v_1(P_1+h)<d\).
This proves \eqref{l:Lbound}.

In particular \(v_2(v)<v_2(g)\). Otherwise \(v_2(L+v)>f_2\)
by \eqref{l:lowB}, and \(\tau_2(R_v)<v_2(R_v)-\beta\le f_2\)
since agent~\(2\) values every good of \(R_v\) above \(\beta\).
Now \(v_2(R_v)>v_2(P_2)\), and \eqref{l:Lbound} gives
\(v_2(L+v)<v_2(R_v)-\beta\), so \(v_2(J+v)<v_2(R_v)\).
Consider the complete allocation \(W_t',R_v,J+v\).
Agents~\(1\) and \(2\) both prefer their bundles to the other two,
using \eqref{l:vg} and \(v_1(J)<f_1\) for the last bundle.
Agent~\(3\) covers \(W_t'\) in full and must therefore strongly
envy \(R_v\), giving
\[
                \tau_3(R_v)>v_3(J+v).
\]

Apply this first with \(v=p\). Let \(r\) be cheapest for agent~\(3\)
in \(P_2-p\). Deletion of \(g\) leaves a subset of \(P_2\), so
\(v_3(P_2-p-r+g)>v_3(J+p)\). It follows that \(v_3(r)<v_3(g)\)
and \(v_3(P_2-r+g)>v_3(J)\), so \eqref{l:rg} applies to \(r\)
as well. Since \(p\) is cheapest for agent~\(3\) in \(R_r\),
\(v_3(P_2-p-r+g)>v_3(J+r)\) too.
Since \(v_3(h)>v_3(g)\), for either \(a\in\{p,r\}\) we get
\(v_3(O)>v_3(J+a)>v_3(T+a)\), where \(O=P_2-p-r+h\).
Order \(p,r\) as \(x,y\) so that \(v_1(x)>v_1(y)\).
Give \(P_1+x\) to agent~\(1\) and \(O\) to agent~\(3\).
Agent~\(1\) covers both \(T+y\) and \(O\) in full since
\(v_1(P_1)>\max\{v_1(T),v_1(P_2+h)\}\).
Agent~\(3\) covers \(P_1+x\) on deletion by
\(v_3(P_1),v_3(L+x)<f_3\), and \(T+y\) in full. This contradicts
omission at \(y\) and proves the proposition.
\end{proof}

\subsubsection{How agent~\(2\) values deletions of her bundle}
\label{l:highdirty}

Lemma~\ref{l:lowdirtyend} gave \(\tau_2(P_2)<f_2\) under
the assumption just ruled out by Proposition~\ref{l:whigh}.
We still need this bound at the selected mark, where
\[
 v_2(I+t)>v_2(P_2),\qquad v_2(t)>v_2(Z)+\beta.
\]
If agent~\(2\) could lose a good \(e\) and still meet her floor,
then replacing \(e\) by \(t\) would improve on \(P_2\), since
\(v_2(e)<\beta<v_2(t)\). We will find a deletion of
\(P_2-e+t\) that agent~\(1\) prefers to \(W\) and then use
the two omitted goods to test for a better mark.

We record a bound that also applies later. For any
\(E\subseteq P_2\) missing at least two goods of \(P_2\),
\begin{equation}\label{l:removeC}
                     \tau_3(E+t)<f_3 .
\end{equation}
Indeed a proper subset above \(f_3\) would contain \(t\), since
\(v_3(P_2)<f_3\). Replace \(t\) by \(h\), which agent~\(3\) prefers.
Giving her the resulting bundle and agent~\(1\) the bundle \(P_1\)
yields an envy-free pair by \(v_3(P_1)<f_3\) and
\(v_1(P_1)>v_1(P_2+h)\). Both holders prefer their bundles to \(T\)
and leave at least three goods of \(P_2\) unused, contrary to
Lemma~\ref{core:unused}(iii)(a).

\begin{proposition}\label{l:Pmin}
We have \(\tau_2(P_2)<f_2\).
\end{proposition}

\begin{proof}
Suppose \(e\) is cheapest for agent~\(2\) in \(P_2\) and \(v_2(P_2-e)>f_2\).
Let \(r\) be cheapest for agent~\(1\) in \(P_2-e\). Write
\[
 Q=P_2-e+t,\quad H=L+e,\quad F=P_2-e-r,\quad \widehat{S}=F+t,\quad
 \ell=f_3-v_3(T).
\]
Then
\begin{equation}
\label{l:hdpre}
\begin{gathered}
 v_2(e),v_2(h)<\beta,\quad v_2(J+Z),v_2(H+Z)<f_2,\quad v_2(Q)>v_2(P_2+Z),\\
 v_3(Z)+\ell>v_3(h).
\end{gathered}
\end{equation}
These follow from \(v_2(P_1)<f_2\), \(v_2(t)>v_2(Z)+\beta\)
and \(v_3(W)<f_3\).

We first show that agent~\(1\) prefers \(Q-r=\widehat{S}\)
even to \(W\). Thus the same bundle \(Q\) that improves on
\(P_2\) for agent~\(2\) can lose a good and still improve on
\(P_1\) for agent~\(1\).

\begin{appclaim}\label{l:hds}
We have
\begin{equation}
\label{l:hdlarge}
\begin{gathered}
 \tau_3(\widehat{S})<f_3,\qquad v_1(\widehat{S})=\tau_1(Q)>v_1(W),\\
 v_1(H+r)<f_1,\qquad v_2(\widehat{S})<f_2,\qquad v_2(r)>v_2(t).
\end{gathered}
\end{equation}
\end{appclaim}

Taking \(E=F\) in \eqref{l:removeC} gives the first bound
in \eqref{l:hdlarge}.

To show \(\tau_1(Q)>v_1(W)\), we keep \(Q\) with agent~\(2\)
and exchange \(e\) and \(h\) between agents~\(1\) and \(3\).
This gives two complete allocations
\begin{equation}
\label{l:hdtwins}
 (W,Q,H+Z) \qquad\text{and}\qquad (I+e,Q,J+Z).
\end{equation}
In both allocations, agent~\(2\) covers both other bundles in
full by \eqref{l:hdpre} and \(v_2(I+e),v_2(W)<v_2(P_2)\).

\smallskip
\noindent\emph{Agent~\(3\) at \(J\) covers \(Q\) on deletion.}
Suppose \(\tau_3(Q)<v_3(J)\).
Giving \(Q,J\) to agents~\(2\) and \(3\) would violate omission at \(e\)
unless \(v_3(T+e)>v_3(J)\), since \(v_2(Q)>v_2(P_2)>v_2(T+e)\)
and \(v_2(J)<f_2\). Hence
\begin{equation}
\label{l:hde}
             v_3(e)>\ell+\gamma,\qquad v_3(H+Z)>v_3(J),
\end{equation}
using \(v_3(e+Z)>v_3(h)\) for the second inequality.
In the first triple of \eqref{l:hdtwins}, agent~\(3\) now
covers both rivals on deletion.

If agent~\(1\) strongly envies \(H+Z\), then \(v_1(H)>f_1\) because
\(v_1(W)>f_1+v_1(Z)\). Also \(v_1(H+Z)>v_1(P_1)\) gives
\(v_1(e)>v_1(t)-v_1(Z)>v_1(h)\), so \(v_1(Q)<v_1(P_2+Z)<v_1(P_1)\).
In this case \(v_3(H)<f_3\). Otherwise assigning \(P_2-e,H\) to
agents~\(2\) and \(3\) would leave \(t,h\) unused. Since
\(v_2(H)<f_2\) and \(v_3(P_2-e)<f_3\), Lemma~\ref{core:unused}(ii)
would give \(v_1(H)<f_1\), a contradiction.
Thus \(v_3(e)<v_3(h)\) and \(v_3(I+e)<f_3\).
But then the second allocation in \eqref{l:hdtwins} would be feasible,
since \(v_1(I+e)>v_1(W)>v_1(P_1)>\max\{v_1(J+Z),v_1(Q)\}\)
and agent~\(3\) covers \(Q\) on deletion. Hence in the first
allocation agent~\(1\) must strongly envy \(Q\), giving
\(\tau_1(Q)>v_1(W)\).

\smallskip
\noindent\emph{Agent~\(3\) at \(J\) strongly envies \(Q\).}
Suppose \(\tau_3(Q)>v_3(J)\).
Let \(u\) be cheapest for agent~\(3\) in \(P_2-e\) and
\(O=P_2-e-u+h\). Since deletion of \(t\) leaves a subset of \(P_2\),
\[
 v_3(O)>v_3(P_2-e-u+t)=\tau_3(Q)>v_3(J),\qquad v_3(e+u)<v_3(t).
\]
Order \(e,u\) as \(v,w\) so that \(v_1(v)>v_1(w)\).
Give \(P_1+v\) to agent~\(1\) and \(O\) to agent~\(3\).
Agent~\(1\) covers \(O\) and \(T+w\) in full, and agent~\(3\)
covers \(P_1+v\) on deletion since \(v_3(v)<v_3(t)\).
Thus omission at \(w\) gives
\begin{equation}
\label{l:hdw}
       v_3(J+Z)>v_3(T+w)>v_3(O)>\tau_3(Q).
\end{equation}
The first inequality uses \(v_3(w)<v_3(h)<v_3(Z)+\ell\).
If \(v_1(e)>v_1(h)\), consider the second allocation in
\eqref{l:hdtwins}. Agent~\(3\) covers \(Q\) on deletion by
\eqref{l:hdw}, and \(v_3(I+e)<v_3(W)<f_3\).
Since \(v_1(J+Z)<v_1(P_1)<v_1(W)\), agent~\(1\) must strongly
envy \(Q\), giving \(\tau_1(Q)>v_1(I+e)>v_1(W)\).

Suppose \(v_1(e)<v_1(h)\). We must have \(v_3(e)>v_3(u)\).
Otherwise \(P_1,P_2-e+h\) with spare \(e\) satisfy
\eqref{l:marktest} for agents~\(1\) and \(3\) since \(v_1(P_1)>f_1+v_1(h)\),
\(v_1(P_2+h)<v_1(P_1)\), \(v_3(P_1)<f_3\) and
\[
 v_3(P_2-e+h)=v_3(O+u)>v_3(S)+v_3(e).
\]
This contradicts Lemma~\ref{lem:marks}(i), since \(v_2(P_2-e+h)>f_2\).
Consequently \(v_3(T+e)\ge v_3(T+w)\), and \(v_3(L+Z)>v_3(T)\)
by \(v_3(Z)+\ell>v_3(h)\). Hence
\(v_3(H+Z)>v_3(T+w)>\tau_3(Q)\).
Also \(v_1(H+Z)<v_1(P_1)\) since \(v_1(e+Z)<2v_1(h)<v_1(t)\).
Thus the first triple of \eqref{l:hdtwins} gives
\(\tau_1(Q)>v_1(W)\) in this case too.

\smallskip
\noindent\emph{Concluding the claim.}
In both cases, the deletion attaining \(\tau_1(Q)\) must remove
a good of \(P_2-e\), since \(v_1(P_2)<f_1\). By the choice of \(r\),
\(v_1(\widehat{S})=\tau_1(Q)>v_1(W)\),
so \(v_1(t)>v_1(e+r)+v_1(W)-f_1\), giving \(v_1(H+r)<f_1\).
With \(e,r\) unused, agents~\(1\) and \(3\) on \(\widehat{S},J\) meet the hypotheses
of Lemma~\ref{core:unused}(ii), since \(v_1(J)<f_1\) and \(\tau_3(\widehat{S})<f_3\).
Hence \(v_2(\widehat{S})<f_2\), implying \(v_2(r)>\beta+v_2(t)-v_2(e)>v_2(t)\).
This proves Claim~\ref{l:hds}.

To use \(\widehat{S}\) in a new mark, agent~\(1\)'s surplus
\(v_1(\widehat{S})-f_1\) must exceed her value for the spare
good. Of the two goods \(e,r\) omitted from \(P_2\), we show
that only \(e\) satisfies this requirement.

\begin{appclaim}\label{l:hdm}
We have
\begin{equation}
\label{l:hdcompare}
\begin{gathered}
 v_1(e)<v_1(\widehat{S})-f_1<v_1(r),\qquad v_3(e)>v_3(r)+\gamma,\qquad v_2(F)>v_2(L),\\
 v_3(e)>\ell+\gamma,\qquad v_3(e+Z)>v_3(h).
\end{gathered}
\end{equation}
\end{appclaim}

We first prove \(v_1(e)<v_1(\widehat{S})-f_1\).
If \(\tau_3(Q)>v_3(J)\), the second allocation in \eqref{l:hdtwins} would
be feasible if \(v_1(I+e)>v_1(\widehat{S})\), by
\(v_1(J+Z)<v_1(P_1)<v_1(\widehat{S})\),
\(v_3(I+e)<f_3\) and \eqref{l:hdw}. Thus \(v_1(I+e)<v_1(\widehat{S})\),
which suffices since \(v_1(I)>f_1\).

Now suppose \(\tau_3(Q)<v_3(J)\). We first show that
\(v_1(r)>v_1(h)\). Suppose instead
\(v_1(r)<v_1(h)\). In the partial triple \(\widehat{S},I+r,J\),
\[
 v_1(\widehat{S})>v_1(W)>v_1(I+r)>f_1,\qquad v_2(I+r)>v_2(I+t)>v_2(P_2).
\]
Since \(v_1(J)<f_1\), \(v_2(\widehat{S}),v_2(J)<f_2\) and \(\tau_3(\widehat{S})<f_3\),
agent~\(1\) would witness toward \(I+r\) unless \(v_3(I+r)>v_3(J)\).
It follows that \(v_3(r)>v_3(h)\), and so
\(v_3(\widehat{S}+e)=v_3(P_2-r+t)<f_3\).
Now consider \(\widehat{S}+e,I+r,J+Z\).
Agent~\(1\) covers both other bundles in full since
\(v_1(J+Z)<v_1(P_1)\). So does agent~\(2\), since
\(v_2(\widehat{S}+e)<f_2+v_2(e)<v_2(P_2)\) and \(v_2(J+Z)<f_2\).
Thus agent~\(3\) strongly envies \(I+r\), giving
\[
 v_3(I+r)>v_3(J+Z),\qquad v_3(r)>v_3(h+Z)+\gamma
\]
by \(v_3(I+h)<f_3\). Using \eqref{l:hde} and
\(v_3(Z)+\ell>v_3(h)\), we obtain \(v_3(H+r)>f_3+v_3(h)\)
and \(v_3(H+r)>v_3(J)>v_3(S)\). But then
\(\widehat{S},H+r\) with spare \(h\) satisfy \eqref{l:marktest}
for agents~\(1\) and \(3\) and improve agent~\(1\)'s utility, since
\(v_1(\widehat{S})>v_1(W)>v_1(P_1)\), \(v_1(H+r)<f_1\)
and \(\tau_3(\widehat{S})<f_3\).
This proves \(v_1(r)>v_1(h)\).

With this bound in hand, suppose \(v_1(e)>v_1(\widehat{S})-f_1\).
Then \(v_1(I+e)>v_1(\widehat{S})=\tau_1(Q)\). The second allocation in
\eqref{l:hdtwins} forces \(v_3(I+e)>v_3(J+Z)\), since
\(v_1(J+Z)<v_1(P_1)\) and \(\tau_3(Q)<v_3(J)\).
Thus \(v_3(e)>v_3(h+Z)+\gamma\). In particular
\(v_3(H)>v_3(J)\) and \(v_3(H)>v_3(T+h)\), the latter by
\(v_3(Z)>v_3(h)-\ell\). Giving \(Q,H\) to agents~\(1\) and \(3\), we have
\(v_1(Q)=v_1(\widehat{S}+r)>v_1(W)+v_1(h)>v_1(T+h)\), \(v_1(H)<f_1\)
and \(v_3(H)>\tau_3(Q)\). This violates omission at \(h\).
Thus \(v_1(e)<v_1(\widehat{S})-f_1\) in either case.

We now keep \(\widehat{S}\) with agent~\(1\) and vary the spare
good in \eqref{l:marktest}.
\begin{itemize}
\item With \(J+r\) for agent~\(3\) and \(e\) unused, agent~\(1\)
improves on \(P_1\) and receives more than \(f_1+v_1(e)\).
She covers \(J+r\) in full, since \(v_1(H+r)<f_1\) gives
\(v_1(J+r)<f_1+v_1(h)<v_1(P_1)\).
Since \(v_3(J+r)>v_3(S)\) and \(\tau_3(\widehat{S})<f_3\), we require
\(v_3(e)>v_3(J+r)-f_3=v_3(r)+\gamma\).
\item At \(\widehat{S},J+e\) with spare \(r\), we have
\(v_3(J+e)>\max\{v_3(S),f_3+v_3(r)\}\) and \(v_1(J+e)<v_1(P_1)\)
since \(v_1(H)<f_1\). Thus \(v_1(r)>v_1(\widehat{S})-f_1\).
\item With \(H+r\) for agent~\(2\) and \(h\) unused,
\(v_2(F)<v_2(L)\) would give \(v_2(H+r)>v_2(P_2)\).
Both agents would improve while satisfying \eqref{l:marktest},
since \(v_1(H+r)<f_1\) and \(v_2(\widehat{S})<f_2\).
Thus \(v_2(F)>v_2(L)\).
\end{itemize}
Finally, if \(\tau_3(Q)<v_3(J)\), we already have
\(v_3(e)>\ell+\gamma\) by \eqref{l:hde}. Otherwise
\(v_1(e)<v_1(r)\le v_1(u)\), so \(w=e\) in \eqref{l:hdw}.
Thus \(v_3(T+e)>v_3(J)\), again giving \(v_3(e)>\ell+\gamma\).
In particular
\(v_3(e+Z)>v_3(h)\), proving Claim~\ref{l:hdm}.

\smallskip
\noindent\emph{Changing the bundle selected from \(T\).}
Since \(v_1(r)>v_1(\widehat{S})-f_1\), replacing \(h\) by
\(r\) in \(W\) gives agent~\(1\) a bundle she prefers to
\(\widehat{S}\). We will use this extra value to set aside
goods from \(I\). One of them will be worth more than \(e\)
to agent~\(2\) and more than \(h\) to agent~\(3\), leading
to a forbidden common cut.
Choose \(V\subseteq I+r\) inclusion-minimal with \(v_1(V)>v_1(\widehat{S})\).
Such a set exists by \(v_1(I)>f_1\) and \eqref{l:hdcompare}.
It contains \(r\) since \(v_1(T)<v_1(\widehat{S})\).
Write \(V=T-U+r\), where \(Z\subseteq U\). Then
\[
 v_1(U)<v_1(r),\qquad v_1(J+e+U)<v_1(P_1)<v_1(\widehat{S}),\qquad \tau_1(V)<v_1(\widehat{S}).
\]
For the middle bound use \(v_1(H+r)<f_1\) and \(v_1(P_1)>f_1+v_1(h)\).
Also \(v_3(V)<v_3(J+e)\) by \(v_3(r)<v_3(e)\) and \(v_3(T)<v_3(J)\).

We must have \(v_2(V)<v_2(P_2)\). Otherwise consider
\(\widehat{S},V,J+e+U\). Agent~\(1\) covers \(V\) on deletion
by minimality and \(J+e+U\) in full. Agent~\(3\) covers \(V\)
in full and \(\widehat{S}\) on deletion.
Since \(v_2(\widehat{S})<f_2\), agent~\(2\) must strongly envy
\(J+e+U\), giving \(v_2(J+e+U)>v_2(P_2)\). But
\[
 v_2(V)+v_2(J+e+U)
   =v_2(T+P_2+h)+v_2(L)-v_2(F)<2v_2(P_2)
\]
by \eqref{l:hdcompare} and \(v_2(T+h)<v_2(P_2)\).

Since \(v_2(t)<v_2(r)\), we have
\(v_2(T-U+t)<v_2(P_2)<v_2(W_t)\).
Thus removing \(U-Z\) from \(W_t\) reverses agent~\(2\)'s
preference between \(W_t\) and \(P_2\).
Choose \(G\subseteq U-Z\) inclusion-minimal with
\(v_2(W_t-G)<v_2(P_2)\) and put \(W_t'=W_t-G,\ U'=Z+G\).
Then \(G\ne\varnothing\).
Since \(v_1(t)>v_1(r)\) by \eqref{l:hdlarge} and \(v_1(P_2)<f_1\),
\[
 v_1(W_t')\ge v_1(T-U+t)>v_1(V)>v_1(\widehat{S}),\quad
 v_3(W_t')<f_3,\quad v_1(U')<v_1(r).
\]
In \(W_t',P_2,J+U'\), agent~\(1\) values both other bundles
below \(v_1(P_1)\), and agent~\(3\) values \(W_t'\) and \(P_2\)
below \(f_3\). Thus agent~\(2\) must strongly envy \(J+U'\),
giving \(v_2(J+U')>v_2(P_2)\).
As
\[
 v_2(W_t')+v_2(J+U')=v_2(T+P_1+h)<f_2+v_2(P_2),
\]
we have \(v_2(W_t')<f_2\). For each \(g\in G\), minimality
gives \(v_2(W_t'+g)>v_2(P_2)\), hence \(v_2(J+U'-g)<f_2\) and
\(v_2(g)>\beta\).

Fix such a \(g\) and exchange it for \(e\). In the resulting allocation
\[
            W_t',\qquad P_2-e+g,\qquad J+e+U'-g
\]
agent~\(2\) prefers her new bundle to \(P_2\) since \(v_2(g)>\beta>v_2(e)\).
She covers both other bundles in full since \(v_2(W_t')<f_2\)
and \(v_2(J+e+U'-g)<f_2+v_2(e)<v_2(P_2)\).
For agent~\(1\), removing \(g\) attains \(\tau_1(P_2-e+g)=v_1(P_2-e)\)
since \(v_1(g)\le v_1(U')<v_1(r)\), and
\(v_1(J+e+U'-g)<v_1(P_1)\).
Thus agent~\(3\) must strongly envy \(P_2-e+g\).
Since \(v_3(P_2)<f_3<v_3(J)\) and \(Z\subseteq U'-g\),
this gives \(v_3(g)>v_3(e+Z)>v_3(h)\).

Now either \(P_2+h\) or \(L+U'\) suffices for each of agents~\(2\)
and \(3\) with agent~\(1\) holding \(W_t'\). Indeed,
\[
 v_2(L+U')>v_2(P_2)-v_2(h)>f_2,\qquad v_3(L+U')>v_3(J)>f_3,
\]
and \(P_2+h\) exceeds both floors by \eqref{l:firstC}.
Both agents value \(W_t'\) below their floors, and agent~\(1\)
covers both choices in full since \(v_1(P_2+h)<v_1(P_1)\) and
\(v_1(L+U')<v_1(H+r)<f_1\).
This violates Lemma~\ref{core:cut} and proves the proposition.
\end{proof}

\subsubsection{Replacing a good of the second bundle by the spare}
\label{l:Ureplacement}

By Proposition~\ref{l:Pmin}, removing \(p\) from \(P_2\)
leaves agent~\(2\) below her floor. Adding \(h\) brings
agent~\(3\) above hers by \eqref{l:firstC}. We show that
it cannot also restore agent~\(2\)'s floor. The same argument
applies to any good whose replacement lets agent~\(3\)
meet her floor.

\begin{proposition}\label{l:Uno}
For \(v\in P_2\), let \(\widetilde{J}_v=P_2-v+h\).
If \(v_3(\widetilde{J}_v)>f_3\), then
\(v_2(\widetilde{J}_v)<f_2\). In particular \(v_2(\widetilde{J})<f_2\).
\end{proposition}
\begin{proof}
Suppose \(v_2(\widetilde{J}_v)>f_2\) and \(v_3(\widetilde{J}_v)>f_3\).
By Proposition~\ref{l:Pmin}, Lemma~\ref{l:Ushort} applies.
Write \(z\) for the cheapest good for agent~\(2\) in \(P_1\) and
\(H=P_1-z+v\), and recall \eqref{l:Ufirst}. In particular
\[
 \begin{gathered}
 v_2(z)<v_2(v)<\beta+v_2(h),\qquad v_2(Z)<v_2(h),\\
 v_1(\widetilde{J}_v)<f_1,\quad v_1(H+Z)<f_1,\quad v_1(z)>v_1(v+h),\\
 v_2(H+Z)>f_2,\qquad v_3(H+Z)<f_3,\qquad v_2(P_1+v+T)<2f_2 .
 \end{gathered}
\]
The first two comparisons on \(v\) use \(v_2(H)>f_2>v_2(P_1)\)
and \(v_2(\widetilde{J}_v)>f_2\). In particular \(v_2(I+z)<f_2\) since
\(v_2(I+z)+v_2(H+Z)=v_2(P_1+v+T)\).

\smallskip
\noindent\emph{A deletion of \(\widetilde{J}_v\) above \(f_3\).}
Suppose \(v_3(\widetilde{J}_v-r)>f_3\) for some \(r\in\widetilde{J}_v\).
Then \(r\ne h\) and
\(v_3(v+r)<v_3(h)\) since \(v_3(P_2)<f_3\).
In the complete allocation
\[
              I+z,\qquad H+Z,\qquad \widetilde{J}_v
\]
agent~\(1\) covers both other bundles in full. Agent~\(2\) covers
\(I+z\) in full and \(\widetilde{J}_v\) on deletion since
\(\tau_2(\widetilde{J}_v)=v_2(P_2-v)<f_2\).
As \(v_3(H+Z)<f_3\), only strong envy of \(I+z\) by agent~\(3\)
can prevent feasibility. Thus \(v_3(I+z)>v_3(\widetilde{J}_v)>f_3+v_3(r)\),
giving \(v_3(z)>v_3(h+r)\) since \(v_3(I+h)<f_3\). Put
\[
 Q=H+r,\qquad O=P_2-v-r+z .
\]
Then \(v_3(Q)<v_3(P_1)<f_3\) and \(v_3(O)>v_3(\widetilde{J}_v)\).
Also \(v_2(Q)>f_2+v_2(h)\) since \(v_2(r)>\beta\), and
\(v_2(O)<v_2(P_2-r)<f_2\) by \(v_2(z)<v_2(v)\).
Give \(Q,O\) to agents~\(2\) and \(3\), respectively.
Since \(v_2(Q)>v_2(T+h)\), omission at \(h\) forces
\(v_3(T+h)>v_3(O)\).

Since \(v_3(\widetilde{J}_v-r)>f_3>v_3(I+h)\), it follows that
\[
        v_3(\widetilde{J}_v-r+Z)>v_3(T+h)>v_3(O)>v_3(I+z),
\]
where \(O=\widetilde{J}_v-r-h+z\).
Now consider \(I+z,Q,\widetilde{J}_v-r+Z\).
Agent~\(3\) covers both other bundles in full.
So does agent~\(2\), since \(v_2(I+z)<f_2\)
and \(v_2(\widetilde{J}_v-r+Z)<f_2+v_2(h)\) by \(v_2(\widetilde{J}_v-r)<f_2\)
and \(v_2(Z)<v_2(h)\).
Agent~\(1\) covers \(\widetilde{J}_v-r+Z\) in full since
\(v_1(\widetilde{J}_v)<f_1<v_1(I)\) and \(v_1(z)>v_1(Z)\).
Thus \(v_1(Q)>v_1(I+z)\), giving \(v_1(r)>v_1(z)\)
since \(v_1(H)<f_1\). In particular \(v_1(O)<f_1\).

Now \(v_2(P_1-z+r)<f_2\). Otherwise assigning \(P_1-z+r\)
to agent~\(2\) and \(\widetilde{J}_v-r\) to agent~\(3\)
would leave \(z,v\) unused. Neither holder envies the other by
\(v_3(z)>v_3(h+r)\) and \(v_2(\widetilde{J}_v-r)<f_2\),
contradicting Lemma~\ref{core:unused}(ii) since
\(v_1(P_1-z+r)>v_1(P_1)\).
As \(v_2(H)>f_2\), we get \(v_2(r)<v_2(v)\).

Next consider \(I+r,H+Z,O+h\).
Agent~\(1\) values \(I+r\) above \(f_1+v_1(h)\) and covers
both other bundles in full since \(v_1(H+Z),v_1(O)<f_1\).
Agent~\(3\) values both \(I+r\) and \(H+Z\) below \(f_3\),
using \(v_3(I+r)<v_3(I+h)\). Also
\[
 \tau_2(O+h)=\max\{v_2(O),v_2(\widetilde{J}_v-r)\}<f_2
\]
since agent~\(2\) values every good of \(P_2\) more than \(h\).
She must therefore strongly envy \(I+r\).
Consequently \(v_2(I+v)>v_2(I+r)>v_2(H+Z)>f_2\).

Finally, give \(O\) to agent~\(3\) and consider \(I+v,P_1-z+r+h\)
for agents~\(1\) and \(2\). We have \(v_1(O)<f_1,\ v_2(O)<f_2\),
and agent~\(3\) values both choices below \(f_3\) by
\(v_3(v)<v_3(h)\) and \(v_3(z)>v_3(h+r)\).
Both choices meet agent~\(1\)'s floor. They also meet agent~\(2\)'s
floor since \(v_2(I+v)>f_2\) and
\[
 v_2(P_1-z+r+h)>v_2(H)>f_2
\]
by \(v_2(r)>\beta>v_2(v)-v_2(h)\). This contradicts
Lemma~\ref{core:cut} and excludes a deletion of
\(\widetilde{J}_v\) above \(f_3\).

\smallskip
\noindent\emph{All deletions of \(\widetilde{J}_v\) below \(f_3\).}
We now apply the argument of Lemma~\ref{l:Ushort} to agent~\(3\).
With \(\widetilde{J}_v\) as the shared bundle,
\(d_3=\max\{f_3,\tau_3(\widetilde{J}_v)\}=f_3\).
Lemma~\ref{main:endpointcheck} gives
\[
 v_3(\widetilde{J}_v)>\tau_3(P_1+v)=v_3(P_1-t+v)>v_3(S).
\]
In particular \(v_3(v)>v_3(t)\). Writing \(H'=P_1-t+v\),
we also have \(v_1(H')<f_1\), so \(v_1(t)>v_1(v+h)\).
Since \(H'\subsetneq P_1+v\), \(v_3(H')>v_3(S)>d_3\), and
\(v_1(T-Z)=v_1(I)>f_1\), Lemma~\ref{main:addfromT} gives
the upper bound in
\[
 v_3(P_1+Z)<v_3(H'+Z)<v_3(\widetilde{J}_v).
\]
As \(v_3(H')>f_3>v_3(P_2)\), it follows that \(v_3(Z)<v_3(h)-v_3(v)\)
and \(v_3(T+v)<v_3(W)<f_3\).

By Proposition~\ref{l:whigh}, we may choose \(Q\subseteq I+t\)
inclusion-minimal with \(v_2(Q)>v_2(P_2)\).
Write \(Q=T-U+t\) as in Lemma~\ref{l:transfer} with \(r=t\).
In particular \(Z\subseteq U\) and \(v_2(t)>v_2(U)+\beta\).
Consider \(P_2-v+t,J\) for agents~\(2\) and \(3\), with \(v\) unused.
Agent~\(3\) values \(P_2-v+t\) below \(f_3\) since \(v_3(t)<v_3(v)\).
Agent~\(2\) prefers \(P_2-v+t\) to \(\widetilde{J}_v+U\)
since \(v_2(t)>v_2(h+U)\). As \(v_2(J)<f_2\) and \(v_3(T+v)<f_3\),
omission gives \(v_2(T+v)>v_2(\widetilde{J}_v+U)\), or equivalently
\[
                v_2(T-U+v)>v_2(\widetilde{J}_v).
\]

The last inequality suggests giving \(T-U+v\) to agent~\(2\).
Consider the partial allocation
\[
                P_1+Z,\qquad T-U+v,\qquad \widetilde{J}_v .
\]
Agent~\(3\) covers both other bundles in full. Agent~\(2\) values
\(T-U+v\) above \(\widetilde J_v\) and both above \(f_2\).
Moreover \(v_2(P_1+Z)<f_2\), since \(Z\subseteq U\) and
\(v_2(P_1+Z)+v_2(T-U+v)\le v_2(P_1+v+T)<2f_2\).
If the allocation were feasible, agent~\(2\) would therefore
witness toward \(\widetilde J_v\).
Agent~\(1\) values \(\widetilde{J}_v\) below \(f_1\), so she must
strongly envy \(T-U+v\). Thus there is a good \(u\in T-U\) with
\[
               v_1(T-U-u+v)>v_1(P_1+Z).
\]
The removed item cannot be \(v\) because \(v_1(T)<v_1(P_1)\).
By minimality of \(W\), since \(u\in I\) we have
\(v_1(u)>v_1(W)-v_1(P_1)\). Adding gives
\[
 v_1(T-U+v)>v_1(P_1+Z)+v_1(W)-v_1(P_1)=v_1(T+h).
\]
Thus \(v_1(U)<v_1(v)-v_1(h)\), contrary to
\(v_1(U)>v_1(t)-v_1(h)>v_1(v)\) by \eqref{l:transferbase}.
This proves the proposition, including the case \(v=p\)
by \eqref{l:firstC}.
\end{proof}

\subsection{Why agent~\(1\) must strongly envy agent~\(2\)}
\label{l:final}

\subsubsection{Two possible violations of EFX}
\label{l:reciprocal}

We return to the proof sketch of Lemma~\ref{lem:exchange}.
Recall that \(t,p\) are agent~\(3\)'s cheapest goods in
\(P_1,P_2\), respectively, and \(W=I+h\) is a minimal
improvement over \(P_1\) for agent~\(1\), with \(Z=T-I\).
The preceding two subsections give
\begin{equation}
\label{l:recap}
 \begin{gathered}
 v_1(J)<f_1,\qquad v_2(I+t)>v_2(P_2),\qquad \tau_2(P_2)<f_2,\qquad v_2(\widetilde{J})<f_2,\\
 J=P_1-t+h,\qquad \widetilde{J}=P_2-p+h .
 \end{gathered}
\end{equation}
We still write \(L=P_1-t\), \(\beta=v_2(P_2)-f_2>v_2(h)\),
\(\gamma=v_3(J)-f_3>0\) and \(\delta=v_1(P_1)-v_1(T)\).

Give \(J\) to agent~\(3\) and add the displaced good \(t\) to
\(P_2\). This gives the complete allocation
\[
                    T,\qquad P_2+t,\qquad J.
\]
All three agents meet their floors by \eqref{eqn:activestart},
\eqref{eqn:reddata} and \eqref{l:firstC}. Agents~\(1\) and \(3\)
cover one another in full since \(v_1(J)<f_1\) and \(v_3(T)<f_3\).
Agent~\(2\) covers \(T\) and \(J\) in full since \(v_2(T)<f_2\)
and \(v_2(J)<f_2\) by \eqref{l:wprices}.
Proposition~\ref{main:price}(ii) rules out a complete feasible
allocation, so agent~\(3\) or agent~\(1\) must strongly envy
agent~\(2\). Thus at least one of
\begin{equation}
\label{l:recipchoices}
      v_3(P_2-p+t)>v_3(J),\qquad \tau_1(P_2+t)>v_1(T)
\end{equation}
holds. Indeed, removing \(t\) leaves \(P_2\) below \(f_3\), and
among the remaining deletions agent~\(3\) prefers \(P_2-p+t\)
since \(p\) is cheapest for her in \(P_2\).
We will exclude the first alternative and use the second to
choose a deletion for agent~\(1\).

In both arguments we will need to know how much of \(T\) we can
set aside while agent~\(2\) still prefers the rest together with
\(t\) to \(P_2\). Choose
\[
 \widehat{Q}=T-U+t\subseteq I+t
 \quad\text{inclusion-minimal with}\quad v_2(\widehat{Q})>v_2(P_2).
\]
Such a choice is possible by \eqref{l:recap}. The chosen bundle
contains \(t\), since \(v_2(I)\le v_2(T)<f_2<v_2(P_2)\). In particular,
\begin{equation}\label{eq:cheap}
 v_2(T-U+t)>v_2(P_2)>v_2(T)
           \quad\Longrightarrow\quad v_2(U)<v_2(t).
\end{equation}
Since \(J_t=J\), \eqref{l:recap} and \(v_3(J)>f_3\) give all
the hypotheses of Lemma~\ref{l:transfer} with \(r=t\) and
\(Q=\widehat{Q}\). Hence
\begin{equation}
\label{l:Kbasic}
 Z\subseteq U,\quad v_3(\widehat{Q})<f_3,\quad v_2(t)>v_2(U)+\beta,\quad v_2(J+U)<f_2 .
\end{equation}
The bounds in \eqref{l:Kbasic} hold for every such
\(\widehat{Q}\). We may therefore choose it inside any subset
of \(I+t\) that agent~\(2\) prefers to \(P_2\), with \(U\)
depending on the choice. We fix the \(U\) of the final
exchange in Section~\ref{l:pair}.

\begin{lemma}\label{l:Klow}
For every such \(\widehat{Q}\),
\begin{equation}
\label{l:Klowprice}
 v_1(\widehat{Q})<v_1(T),\quad v_1(U)>v_1(t),\qquad
 \tau_3(L+U)>v_3(P_2+h).
\end{equation}
\end{lemma}

\begin{proof}
Suppose \(v_1(\widehat{Q})>v_1(T)\), so \(v_1(t)>v_1(U)\).
The partial allocation \(\widehat{Q},P_2,J\) is feasible, with
agent~\(2\) envying agent~\(1\). Indeed, minimality gives
\(\tau_2(\widehat{Q})<v_2(P_2)\), and all other comparisons
hold in full. By Lemma~\ref{c:envy},
\begin{equation}\label{l:Kstart}
 v_1(P_2+J+U)<2\max\{f_1,\tau_1(\widehat{Q})\}<2v_1(\widehat{Q}).
\end{equation}
Since \(v_1(\widehat{Q})>v_1(T)>f_1\), we can use
\eqref{comb:trans} in Lemma~\ref{l:transfer} with \(r=t\) and
\(Q=\widehat{Q}\). Choose \(d\) in the nonempty set
\(\mathcal E\subseteq U\). Then \(\tau_1(J+d)>v_1(\widehat{Q})\),
so we can choose \(H\subseteq J+d\) inclusion-minimal with
\(v_1(H)>v_1(\widehat{Q})\). As \(v_1(J)<f_1\), \(H\) contains
\(d\). Put
\[
             V=J\setminus H,\qquad \widehat{W}=U\setminus H .
\]
Then \(v_1(P_2+V+\widehat{W})<v_1(\widehat{Q})\) by \eqref{l:Kstart}.
Also \(v_2(H)<f_2\) by \eqref{l:Kbasic}, since \(H\subseteq J+U\).
We must have \(v_3(H)<f_3\) as well. Otherwise
\(\widehat{Q},P_2,H\) would be feasible by minimality of
\(H,\widehat{Q}\) and \(v_3(\widehat{Q}),v_3(P_2)<f_3\).
But agent~\(1\) would envy agent~\(3\) and agent~\(2\) would envy
agent~\(1\), contrary to Lemma~\ref{c:oneedge}.

Now give \(H\) to agent~\(1\) and \(\widehat{Q}\) to agent~\(2\).
Any bundle of the remaining goods that meets agent~\(3\)'s floor
must cause strong envy by agent~\(2\). That is,
\begin{equation}
\label{l:Kforce}
 F\subseteq P_2+V+\widehat{W},\quad v_3(F)>f_3
       \quad\Longrightarrow\quad \tau_2(F)>v_2(\widehat{Q}).
\end{equation}
Otherwise \(H,\widehat{Q},F\) would be feasible and agent~\(1\)
would witness toward \(\widehat{Q}\),
since \(v_1(F)<v_1(\widehat{Q})\), \(v_2(H)<f_2\) and \(v_3(H),v_3(\widehat{Q})<f_3\).
In particular \(h\notin V\). Otherwise \(F=P_2+h\) would contradict
\eqref{l:Kforce}, since \(v_3(P_2+h)>f_3\) and
\(\tau_2(P_2+h)=v_2(P_2)<v_2(\widehat{Q})\).

Recall that \(U-\widehat{W}=\{d\}\) with \(d\in\mathcal E\).
The other bound on \(d\) in \eqref{comb:trans} of
Lemma~\ref{l:transfer}, again with \(r=t\) and \(Q=\widehat{Q}\), gives
\begin{equation}
\label{l:Kp}
                     v_3(U-\widehat{W})>v_3(p).
\end{equation}

To apply the support bound, replace \(d\) in \(H\) by \(t\).
The resulting bundle is \(\widehat{M}=P_1+h-V=(J-V)+t\). We have
\[
 v_1(\widehat{M})>v_1(H)>v_1(\widehat{Q}),\qquad v_2(\widehat{M})<v_2(P_2),\qquad
 \tau_3(\widehat{M})=v_3(J-V)<f_3.
\]
For the first comparison use \(H=(J-V)+(U-\widehat{W})\) and
\(v_1(t)>v_1(U)\). The last uses \(v_3(H)<f_3\) and the fact
that \(t\) is cheapest for agent~\(3\) in \(\widehat{M}\).
Thus \(\widehat{M},P_2+V\) is a support for agents~\(1\) and \(2\), since
\(v_1(P_2+V)<v_1(\widehat{Q})\).
Let \(z\) be cheapest for agent~\(3\) in \(P_2+V\) and put
\(E=P_2+V-z\). Since \(\tau_3(\widehat{M})<f_3\), the support
bound \eqref{eqn:support} and then \eqref{l:Kforce} give
\[
           v_3(E)>v_3(S),\qquad \tau_2(E)>v_2(\widehat{Q})>v_2(P_2).
\]
In particular \(v_2(V)>v_2(z)\).

Keep \(\widehat{M}\) with agent~\(1\) and give agent~\(2\) a
deletion of \(E\) attaining \(\tau_2(E)\). Each holder prefers her
own bundle both to \(T\) and to the other's bundle. Since \(z\)
and the good deleted from \(E\) are unused, Lemma~\ref{core:unused}(ii)
gives \(v_3(\widehat{M})<f_3\).
Also \(\tau_3(E)<f_3\). Otherwise we could give agent~\(3\) a
deletion \(E'\) of \(E\) worth more than \(f_3\) to her, leaving
\(\widehat{M}\) with agent~\(1\) and again leaving two goods unused.
The same lemma gives \(v_2(E')<f_2\),
contrary to \eqref{l:Kforce} applied to \(E'\).

Finally, moving \(z\) to agent~\(1\) gives a second support
\(\widehat{M}+z,E\) for agents~\(1\) and \(2\), since
\(v_1(E)<v_1(\widehat{Q})\) and
\(v_2(\widehat{M}+z)<v_2(P_1+h)<v_2(P_2)\) by \(v_2(V)>v_2(z)\).
But
\[
 \tau_3(\widehat{M}+z)=\max\{v_3(\widehat{M}),v_3(J-V+z)\}<f_3 ,
\]
using \(v_3(z)\le v_3(p)<v_3(U-\widehat{W})\) by \eqref{l:Kp} and
\(v_3(J-V+U-\widehat{W})=v_3(H)<f_3\). This and \(\tau_3(E)<f_3\)
contradict the support bound \eqref{eqn:support}, proving \(v_1(\widehat{Q})<v_1(T)\).

Thus \(v_1(U)>v_1(t)\). Consider the complete allocation
\(L+U,\widehat{Q},P_2+h\). Agent~\(1\) prefers \(L+U\) to \(P_1\),
which she prefers to both \(P_2+h\) and \(\widehat{Q}\).
Agent~\(2\) covers \(L+U\) in full and \(P_2+h\) on deletion.
Since \(v_3(\widehat{Q})<f_3\), only agent~\(3\) can strongly envy
another agent, and she must strongly envy agent~\(1\). This gives
the last inequality in \eqref{l:Klowprice}.
\end{proof}

We next consider how much we can remove from \(P_2+t\) while
agent~\(1\) still prefers it to \(T\). If we remove at least
two goods of \(P_2\), the remaining bundle must fall below
agent~\(2\)'s floor. This will help us rule out strong envy
by agent~\(3\). For the final exchange we can remove only
one good, so in Section~\ref{l:pair} we will choose it to
ensure the same bound. In either case the bound lets us
control how agent~\(3\) values the remaining bundle even
when we replace \(t\) by all of \(U\).

\begin{lemma}\label{l:removals}
Let \(V_0\) be a nonempty subset of \(P_2\), write
\(E_0=P_2-V_0\), \(F_0=E_0+t\), and assume \(v_1(F_0)>v_1(T)\).
If \(V_0\) contains at least two goods then
\[
                    \tau_3(F_0)<f_3,\qquad v_2(F_0)<f_2.
\]
For any size of \(V_0\), if \(v_2(F_0)<f_2\) then
\begin{equation}
\label{l:removebounds}
 v_1(\widehat{Q})<f_1,\qquad v_3(E_0+U)<f_3,\qquad v_3(F_0)<f_3.
\end{equation}
\end{lemma}
\begin{proof}
For \(|V_0|\ge2\), apply \eqref{l:removeC} with \(E=E_0\)
to get \(\tau_3(F_0)<f_3\). Give \(F_0\) to agent~\(1\) and
\(J\) to agent~\(3\). They satisfy mutual EFX since \(v_1(J)<f_1\)
and \(\tau_3(F_0)<f_3\), and both prefer their own bundles to
\(T\). The goods in \(V_0\) remain unused, so
Lemma~\ref{core:unused}(ii) gives \(v_2(F_0)<f_2\).

Now assume \(v_2(F_0)<f_2\), allowing also \(|V_0|=1\).
Replace \(t\) in \(\widehat{Q}\) by \(V_0\) to obtain
\(\widehat{S}=T-U+V_0\). By \eqref{l:Kbasic} and \eqref{l:Klowprice},
\[
\begin{gathered}
 v_2(\widehat{S})>v_2(\widehat{Q})>v_2(P_2),\qquad v_2(E_0+U)<f_2,\\
 v_1(\widehat{S})<f_1,\qquad v_1(E_0+U)>v_1(T)>v_1(\widehat{Q}).
\end{gathered}
\]
Indeed \(v_2(V_0)>v_2(t)+\beta\), while
\(v_1(t)-v_1(V_0)=v_1(F_0)-v_1(P_2)>v_1(T)-f_1\) and \(v_1(U)>v_1(t)\).

We first show \(v_3(E_0+U)<v_3(J)\). If \(v_3(E_0+U)>v_3(J)\),
then \(v_3(U)>v_3(V_0)\) by \(v_3(P_2)<f_3\), so \(v_3(\widehat{S})<f_3\).
In the complete allocation \(P_1+h,\widehat{S},E_0+U\), agent~\(2\)
covers both other bundles in full, and agent~\(3\) covers \(P_1+h\)
on deletion by \(\tau_3(P_1+h)=v_3(J)\). Since
\(v_1(\widehat{S})<f_1\), agent~\(1\) must strongly envy agent~\(3\).
But then agents~\(1\) and \(3\) can each take either \(P_1+h\)
or \(E_0+U\) against \(\widehat{S}\), contrary to
Lemma~\ref{core:cut}(i).

Now \(E_0+U,\widehat{Q},J\) is feasible and envy-free by
\(v_2(J)<f_2\), \(v_1(J)<f_1\), \(v_3(\widehat{Q})<f_3\) and
the bounds just proved. By Observation~\ref{c:noenvy},
\(v_1(\widehat Q)<f_1\) and \(v_3(E_0+U)<f_3\).
Finally \(v_3(U)>v_3(t)\) by
\(v_3(L+U)>v_3(P_2+h)>f_3>v_3(L+t)\), so \(v_3(F_0)<f_3\).
\end{proof}

\subsubsection{When agent~\(3\) prefers a deletion to \(J\)}
\label{l:mag}

Suppose that agent~\(3\) at \(J\) strongly envies \(P_2+t\),
the first alternative of \eqref{l:recipchoices}. Write
\[
 E=P_2-p,\qquad V=E+t,\qquad \widetilde{J}=E+h,\qquad v_3(V)>v_3(J).
\]
Since \(v_3(P_2)<f_3\), we have
\(v_3(p)<v_3(t)<v_3(h)\) and \(v_3(\widetilde{J})>v_3(V)>v_3(J)>v_3(S)\).
We will show that agent~\(2\) prefers \(V\) to \(P_2\) and
that agent~\(1\) prefers even a deletion of \(V\) to \(T\).
This second deletion will allow us to apply Lemma~\ref{l:removals}
in Proposition~\ref{l:magend}.

Adding \(Z\) to \(J\) will allow agent~\(3\) to cover \(V\)
on deletion. More precisely, we claim that
\begin{equation}
\label{l:JCZ}
                 v_3(J+Z)>\tau_3(V).
\end{equation}
Indeed, if \(\tau_3(V)>v_3(J)\), a deletion attaining \(\tau_3(V)\)
must remove a good \(u\in E\), giving \(v_3(p+u)<v_3(t)\).
Put \(O=E-u+h\), and order \(p,u\) as \(x,y\) with
\(v_1(x)>v_1(y)\). Give \(P_1+x\) to agent~\(1\) and \(O\)
to agent~\(3\), leaving \(y\) unused. Agent~\(1\) covers \(O\)
and \(T+y\) in full since \(v_1(P_1)>v_1(P_2+h),v_1(T)\).
Agent~\(3\) covers \(P_1+x\) on deletion since \(v_3(x)<v_3(t)\).
By the omission property she must strongly envy \(T+y\), so
\[
 v_3(T+y)>v_3(O)>\tau_3(V).
\]
As \(T=I+Z\) and \(v_3(I+y)<v_3(W)<f_3<v_3(J)\), this proves \eqref{l:JCZ}.

\begin{lemma}\label{l:ptprices}
We have \(v_2(p)<v_2(t)\) and \(v_1(p)<v_1(t)\).
In particular \(v_2(V)>v_2(P_2)\).
\end{lemma}
\begin{proof}
Take \(\widehat{Q}=T-U+t\) as in Lemma~\ref{l:Klow}.
We have \(v_3(E+U)>v_3(J)\). If \(v_1(\widehat{Q})<f_1\), use
\(v_3(U)>v_3(t+p)\) from \eqref{l:transferlow}, giving
\(v_3(E+U)>v_3(V)\). Otherwise use \eqref{l:transferhigh}.

Write \(\widehat{S}=T-U+p\). Suppose \(v_2(\widehat{S})>v_2(P_2)\). Then
\(v_2(p)>v_2(U)+\beta\) since \(v_2(T)<f_2\). In particular
\[
 v_2(E+U)<f_2,\qquad v_2(\widetilde{J}+U)<v_2(P_2),\qquad v_3(\widehat{S})<v_3(W)<f_3 .
\]
In \(P_1+h,\widehat{S},E+U\), agent~\(2\) covers both other bundles
in full. Agent~\(3\) covers \(\widehat{S}\) in full and \(P_1+h\)
on deletion by \(\tau_3(P_1+h)=v_3(J)\).
If \(v_1(\widehat{S})<v_1(P_1+h)\), agent~\(1\) must strongly
envy agent~\(3\) to prevent a complete feasible allocation.
Then agents~\(1\) and \(3\) can each take either \(P_1+h\) or
\(E+U\) against \(\widehat{S}\), contrary to Lemma~\ref{core:cut}(i).
Consequently \(v_1(\widehat{S})>v_1(P_1+h)\), so
\[
 v_1(p)>v_1(U+h)+\delta>v_1(t),\qquad v_1(\widetilde{J}+U)<f_1
\]
by \eqref{l:Klowprice}.

Now \(v_2(L+p)<f_2\). Otherwise agents~\(1\) and \(2\) could each
take either \(L+p\) or \(I+t\) against agent~\(3\) holding
\(\widetilde{J}\). Indeed, agent~\(1\) prefers both bundles to
\(P_1\), agent~\(2\) prefers \(I+t\) to \(P_2\), and both value
\(\widetilde{J}\) below their floors by \eqref{l:recap} and
the bound on \(v_1(\widetilde{J}+U)\) above. Agent~\(3\) values both
alternatives below \(f_3\), so this contradicts Lemma~\ref{core:cut}(i).

But \((L+p,\widehat{Q},\widetilde{J}+U)\) is now a complete feasible
allocation. Agent~\(1\) prefers \(L+p\) to \(P_1\) and hence to
\(\widehat{Q}\) and \(\widetilde{J}+U\). Agent~\(2\) values both
other bundles below \(v_2(P_2)<v_2(\widehat{Q})\), and agent~\(3\)
values both other bundles below \(f_3\).
This proves \(v_2(\widehat{S})<v_2(P_2)\), hence \(v_2(p)<v_2(t)\) by comparison
with \(\widehat{Q}\).

If \(v_1(p)>v_1(t)\), then \(L+p,V\) with spare \(h\)
give an improving mark for agents~\(1\) and \(2\). Indeed \(v_1(L+p)>v_1(P_1)\),
\(v_1(V)<v_1(P_2)<f_1\), \(v_2(V)>v_2(P_2)\) and \(v_2(L+p)<v_2(P_1)<f_2\).
Thus \eqref{l:marktest} proves the remaining bound.
\end{proof}

We shall also use
\begin{equation}
\label{l:smallptie}
 v_1(p)<v_1(h)\quad\Longrightarrow\quad
 v_3(\widetilde{J})<f_3+v_3(p),\quad \tau_3(V)<f_3.
\end{equation}
In fact \(P_1,\widetilde{J}\) with spare \(p\) would otherwise violate
the tie rule in \eqref{l:marktest}, since \(v_3(P_1)<f_3\),
\(v_3(\widetilde{J})>v_3(S)\) and \(v_1(\widetilde{J})<v_1(P_1)\).
Thus \(v_3(V)<v_3(\widetilde{J})<f_3+v_3(p)\). Agent~\(3\)
values every good in \(V\) more than \(p\), giving the deletion bound.

\begin{lemma}\label{l:Vdeletion}
Under \(v_3(V)>v_3(J)\) we have \(\tau_1(V)>v_1(T)\).
\end{lemma}

\begin{proof}
Suppose \(\tau_1(V)<v_1(T)\). Since agent~\(2\) prefers
\(V\) to \(P_2\), we try giving her \(V\). We move \(Z\)
from \(T\) to \(J\) so that agent~\(3\) covers \(V\) on
deletion by \eqref{l:JCZ}. Giving the displaced good \(p\)
to agent~\(1\) completes the allocation
\begin{equation}
\label{l:IpV}
                    I+p,\qquad V,\qquad J+Z .
\end{equation}
Agent~\(3\) also covers \(I+p\) in full since
\(v_3(I+p)<v_3(W)<f_3\). Moreover,
\[
 v_2(J+Z)<f_2,\qquad v_1(J+Z)<v_1(T),
\]
since \(v_2(t)>v_2(Z)+\beta\) and \(v_1(Z)<v_1(T)-f_1\).
Thus if \(v_1(I+p)>v_1(T)\), only agent~\(2\)'s comparison
with \(I+p\) can violate EFX. We first establish this inequality
when agent~\(1\) values \(p\) less than \(h\).

\smallskip
\noindent\emph{If \(v_1(p)<v_1(h)\).}
First leave \(p\) unused. By \eqref{l:smallptie}, \(T,V,J\)
is feasible with agent~\(3\) envying agent~\(2\). Indeed, agent~\(2\)
values \(T,J\) below \(f_2\), and agent~\(1\) covers \(V\) on
deletion by assumption. Applying Lemma~\ref{c:envy} to
agent~\(1\), the only agent outside the envy edge, gives
\[
 v_1(V)<f_1,\qquad v_1(J+p)>v_1(T).
\]
For the second inequality, use \((M-S)-V=T+J+p\) in
\(v_1((M-S)-V)>2v_1(T)\).
In particular \(v_1(p)>v_1(T)-v_1(J)>v_1(Z)\).

If \(v_2(I+p)>v_2(P_2)\), then \(P_1,I+p,\widetilde{J}+Z\)
is a complete feasible allocation. Indeed, \(\tau_1(I+p)<v_1(P_1)\) by minimality
of \(W\) and \(v_1(p)<v_1(h)\), and
\(v_1(\widetilde{J}+Z)<v_1(P_2+h)<v_1(P_1)\) since \(v_1(p)>v_1(Z)\).
Also \(v_2(p)>v_2(Z)+\beta\), so \(v_2(\widetilde{J}+Z)<v_2(P_2)\),
and \(v_3(P_1),v_3(I+p)<f_3\). Thus \(v_2(I+p)<v_2(P_2)\).
Now \eqref{l:IpV} is feasible since
\(v_1(I+p)>v_1(T)>v_1(J+Z)\), \(v_1(V)<f_1\) and \(v_2(V)>v_2(P_2)\).
This excludes \(v_1(p)<v_1(h)\).

\smallskip
\noindent\emph{A minimal improvement over \(V\) for agent~\(2\).}
We have \(v_1(p)>v_1(h)\), so \(v_1(I+p)>v_1(P_1)\).
Since \(\tau_1(V)<v_1(T)\), agent~\(1\) covers both other bundles
on deletion in \eqref{l:IpV}. Hence agent~\(2\) must strongly envy
agent~\(1\), so \(\tau_2(I+p)>v_2(V)\). With agent~\(3\) holding
\(J+Z\), agent~\(2\) can therefore take either \(I+p\) or \(V\).
Agent~\(1\) can take \(I+p\) against \(J+Z\), so she cannot also
take \(V\). By Lemma~\ref{core:cut}(i),
\begin{equation}
\label{l:Vsmall}
                 v_1(V)<\max\{f_1,\tau_1(J+Z)\}<v_1(T).
\end{equation}
To let agent~\(2\) keep \(V\) without strongly envying
agent~\(1\), shrink \(I+p\) to an inclusion-minimal
\(\widehat{S}\) with \(v_2(\widehat{S})>v_2(V)\).
Since \(v_2(I)<f_2\), \(\widehat{S}\) contains \(p\). Write
\(\widehat{S}=T-F+p\). Thus \(Z\subseteq F\), and
\begin{equation}
\label{l:secondB}
\begin{gathered}
 v_2(p)>\beta+v_2(F),\qquad v_2(\widetilde{J}+F)<v_2(P_2),\qquad v_2(J+F)<f_2,\\
 v_3(\widehat{S})<f_3,\qquad v_3(J+F)>\tau_3(V).
\end{gathered}
\end{equation}
Indeed \(v_2(\widehat{S})>v_2(P_2)\), \(v_2(t)>v_2(p)\),
\(v_3(\widehat{S})\le v_3(I+p)<f_3\), and \eqref{l:JCZ} applies.

We claim
\begin{equation}
\label{l:magF}
                 v_1(F)>v_1(p),\qquad v_1(\widetilde{J}+F)>v_1(P_1).
\end{equation}
Suppose \(v_1(F)<v_1(p)\). Then \(v_1(\widetilde{J}+F)<v_1(P_2+h)<v_1(P_1)\).
In the complete allocation \(P_1,\widehat{S},\widetilde{J}+F\),
agent~\(1\) must strongly envy agent~\(2\), since \eqref{l:secondB}
and \(v_2(\widehat{S})>v_2(P_2)\) give all other EFX comparisons.
Thus there exists \(u\in T-F\) with \(v_1(\widehat{S}-u)>v_1(P_1)\),
as deleting \(p\) would leave a subset of \(T\).
Since \(u\in I\), minimality of \(W\) gives
\(v_1(u)>v_1(W)-v_1(P_1)\). We conclude \(v_1(\widehat{S})>v_1(W)\).

In the complete allocation \(\widehat{S},V,J+F\), agent~\(1\)
prefers \(\widehat{S}\) to \(V\), agent~\(2\) covers \(\widehat{S}\)
on deletion by minimality, and \eqref{l:secondB} gives all EFX
comparisons involving \(J+F\) except that of agent~\(1\) toward it.
Thus agent~\(1\) must strongly envy agent~\(3\), giving
\(v_1(J+F)>v_1(\widehat{S})\).
Combining \(v_1(J+F)>v_1(W)\) with \(v_1(p)<v_1(t)\) yields
\[
 v_1(F)>v_1(t)+v_1(I)-v_1(P_1),\qquad v_1(\widehat{S})<v_1(P_1+Z).
\]
Leaving \(F-Z\) unused makes
\(\widehat{S},V,J+Z\) feasible, with agent~\(2\) envying agent~\(1\).
Indeed, \eqref{l:JCZ} lets agent~\(3\) cover \(V\) on deletion,
and \(v_1(\widehat{S})>v_1(P_1)>\max\{v_1(J+Z),v_1(V)\}\).
For agent~\(3\), Lemma~\ref{c:envy} gives
\[
 v_3(V+F-Z)>v_3(J+Z)
\]
since \((M-S)-\widehat{S}=(J+Z)+(V+F-Z)\).
Consequently \(v_3(\widetilde{J}+F-Z)>v_3(P_1+Z)\), using
\(v_3(\widetilde{J})>v_3(V)\) and \(v_3(J)>v_3(P_1)\).

Consider the complete allocation \(P_1+Z,\widehat{S},\widetilde{J}+F-Z\).
Agents~\(1\) and \(3\) cover both other bundles in full by the
comparisons just proved, \(v_1(\widetilde{J}+F)<v_1(P_1)\) and
\(v_3(\widehat{S})<f_3\). Agent~\(2\) covers \(\widetilde{J}+F-Z\)
in full by \eqref{l:secondB}, so she must strongly envy agent~\(1\).
But then agents~\(1\) and \(2\) can each take either \(P_1+Z\)
or \(\widehat{S}\) against \(\widetilde{J}+F-Z\), since
\(v_1(\widehat{S})>v_1(P_1)\). This contradicts Lemma~\ref{core:cut}(i).
Thus \(v_1(F)>v_1(p)\).
Now \(v_1(\widehat{S})<v_1(T)\), so in \(P_1,\widehat{S},\widetilde{J}+F\)
agent~\(1\) must strongly envy agent~\(3\). In particular
\(v_1(\widetilde{J}+F)>v_1(P_1)\), proving \eqref{l:magF}.

\smallskip
\noindent\emph{Agent~\(1\)'s values for \(V\) and \(\widehat{S}\).}
To bound these values, we first show how agent~\(3\) values \(F\).
In particular, we claim
\begin{equation}
\label{l:mag3bounds}
 v_3(E+F)<v_3(J),\qquad v_3(F)<v_3(t),\qquad v_3(L+F)<f_3 .
\end{equation}
If \(v_3(E+F)>v_3(J)\), consider \(P_1+h,\widehat{S},E+F\).
Agent~\(2\) values both other bundles below \(v_2(P_2)\) by
\eqref{l:secondB} and \(v_2(P_1+h)<v_2(P_2)\). Agent~\(3\)
covers \(P_1+h\) on deletion by \(\tau_3(P_1+h)=v_3(J)\),
and \(\widehat{S}\) in full. Since \(v_1(\widehat{S})<v_1(T)\),
agent~\(1\) must strongly envy agent~\(3\). Then agents~\(1\)
and \(3\) can each take either \(P_1+h\) or \(E+F\) against
\(\widehat{S}\), contrary to Lemma~\ref{core:cut}(i).
This proves \(v_3(E+F)<v_3(J)\).
The remaining bounds follow from \(v_3(V)=v_3(E+t)>v_3(J)\)
and \(v_3(P_1)=v_3(L+t)<f_3\).

By \eqref{l:Vsmall}, \(v_1(P_1)>v_1(V)\), so \(v_1(L)>v_1(E)\) and
\(v_1(J+F)>v_1(\widetilde{J}+F)>v_1(P_1)\). With agent~\(2\)
holding \(\widehat{S}\), agent~\(3\) can take either \(J+F\)
or \(V\), and agent~\(2\) covers both in full by \eqref{l:secondB}
and \(v_2(\widehat{S})>v_2(V)\). Since agent~\(1\) can take \(J+F\)
against \(\widehat{S}\), Lemma~\ref{core:cut}(i) gives
\[
 v_1(V)<\max\{f_1,\tau_1(\widehat{S})\}.
\]
If \(v_1(V)<f_1\), then \(v_1(F)>v_1(t)\) since
\(v_1(\widetilde{J}+F)>v_1(P_1)>f_1+v_1(h)\). In \(L+F,\widehat{S},V\),
agent~\(1\) thus prefers \(L+F\) to \(P_1\) and hence to both
other bundles. Agent~\(3\) values both \(L+F\) and \(\widehat{S}\)
below \(f_3\) by \eqref{l:mag3bounds} and \eqref{l:secondB}.
Since \(v_2(F)<v_2(p)<v_2(t)\), we have
\(v_2(L+F)<v_2(P_1)<f_2\). Also \(v_2(\widehat{S})>v_2(V)>f_2\).
Thus the partial allocation is feasible with \(h\) unused,
and agent~\(2\) witnesses toward \(V\).
Consequently \(v_1(\widehat{S})>v_1(V)>f_1\). Moreover
\[
 v_1(\widehat{S})+v_1(\widetilde{J}+F)=v_1(T+P_2+h),\qquad v_1(\widetilde{J}+F)>v_1(P_1)>v_1(T),
\]
so \(v_1(P_2+h)>v_1(\widehat{S})>v_1(V)>f_1\).

We have shown that \(v_3(P_2-p+F)<v_3(J)\) in
\eqref{l:mag3bounds}. To obtain the reverse inequality from
Lemma~\ref{l:transfer}(iii), we choose \(\widehat{Q}\) afresh
so that \(F\subseteq U\).
Since \(v_2(T-F+t)>v_2(\widehat{S})>v_2(P_2)\) and \(Z\subseteq F\), choose
\(\widehat{Q}=T-U+t\subseteq T-F+t\) minimal with \(v_2(\widehat{Q})>v_2(P_2)\).
By \eqref{l:transferlow} and \(v_1(P_2+h)>f_1\),
we must have \(v_1(\widehat{Q})>f_1\). Thus \(\widehat{Q},P_2,J\) is feasible with agent~\(2\)
envying agent~\(1\), as in Lemma~\ref{l:transfer}.
Apply Lemma~\ref{comb:split} to this allocation with \(i=2\),
\(x=1\), \(j=3\) and \(H=F\). Write \(\mathcal E\) for the
required subset of \(U\), as in \eqref{comb:trans}.
Since \(\widetilde{J}=P_2-p+h\) and \(v_1(p)>v_1(h)\), \eqref{l:magF} gives
\[
                   v_1(P_2+F)>v_1(\widetilde{J}+F)>v_1(P_1)>f_1 .
\]
If \(\mathcal E\nsubseteq F\), then \eqref{comb:no} gives
\(v_1(P_2+F)<f_1\), contradicting the displayed inequality.
Hence \(\mathcal E\subseteq F\), so \(v_3(P_2+F)>f_3\)
by \eqref{comb:trans}.
Lemma~\ref{l:transfer}(iii) with \(U'=F\) gives
\(v_3(P_2-p+F)>v_3(J)\), contradicting \eqref{l:mag3bounds}
because \(E=P_2-p\). This proves \(\tau_1(V)>v_1(T)\).
\end{proof}

\subsubsection{Using the two removed goods}\label{l:maglast}

\begin{proposition}\label{l:magend}
In the allocation \(T,P_2+t,J\), the only violation of EFX
is agent~\(1\)'s strong envy of agent~\(2\). In particular,
\[
                 \tau_3(P_2+t)<v_3(J),\qquad \tau_1(P_2+t)>v_1(T).
\]
\end{proposition}
\begin{proof}
Continue under \(v_3(V)>v_3(J)\), with \(E=P_2-p\) and \(V=E+t\).
Let \(r\) be cheapest for agent~\(1\) in \(E\). By Lemma~\ref{l:Vdeletion},
\[
             \widehat{S}=V-r,\qquad v_1(\widehat{S})=\tau_1(V)>v_1(T),
\]
since removing \(t\) leaves \(E\) below \(f_1\).
Apply Lemma~\ref{l:removals} with \(V_0=\{p,r\}\) to get
\(v_3(\widehat{S})<f_3\).

Suppose \(v_1(p)>v_1(h)\). Then
\begin{equation}
\label{l:SIp}
                  v_1(\widehat{S})>v_1(I+p)>v_1(P_1).
\end{equation}
Indeed, \(v_1(I+p)>v_1(W)>v_1(P_1)\). If \(v_1(\widehat{S})<v_1(I+p)\),
then in \(I+p,V,J+Z\) agent~\(1\) covers \(V\) on deletion
and \(J+Z\) in full, since \(v_1(J+Z)<v_1(T)\).
Agent~\(3\) covers \(I+p\) in full and \(V\) on deletion by
\eqref{l:JCZ}. Agent~\(2\) values \(J+Z\) below \(f_2\), so
she must strongly envy agent~\(1\). In particular,
\(v_2(I+p)>v_2(V)>v_2(P_2)\). But then agents~\(1\) and \(2\)
can each take either \(I+p\) or \(V\) against \(J+Z\), since
\(v_1(V)>v_1(T)\). This contradicts Lemma~\ref{core:cut}(i).
This proves \eqref{l:SIp}.

Whenever \(v_1(\widehat{S})>v_1(P_1)\), we have \(v_1(\widehat{S})>f_1+v_1(p)\).
For \(v_1(p)>v_1(h)\) this follows from \eqref{l:SIp}
and \(v_1(I)>f_1\). For \(v_1(p)<v_1(h)\) it follows from
\(v_1(P_1)>f_1+v_1(h)\). Also \(v_1(\widehat{S})>v_1(P_1)\) would give
\(v_1(t)>v_1(p+r+h)\) since \(v_1(P_2)<f_1\). Now take
\[
                 \widehat{S},\qquad J+r,\qquad\text{with spare }p
\]
for agents~\(1\) and \(3\). Agent~\(1\) prefers \(P_1\) to \(J+r\)
since \(v_1(t)>v_1(r+h)\). Agent~\(3\) values \(\widehat{S}\)
below \(f_3\) and \(J+r\) above \(\max\{v_3(S),f_3+v_3(p)\}\)
by \(v_3(r)>v_3(p)\).
This would contradict \eqref{l:marktest}. We conclude
\[
              v_1(\widehat{S})<v_1(P_1),\qquad v_1(p)<v_1(h).
\]

By \eqref{l:smallptie}, \(\tau_3(V)<f_3\).
Thus, with agent~\(3\) holding \(J\) and \(p\) unused,
agents~\(1\) and \(2\) can each take \(V\).
Here \(v_1(J)<f_1\), \(v_2(J)<f_2\),
\(v_1(V)>v_1(T)\), and \(v_2(V)>v_2(P_2)\). By Lemma~\ref{core:unused}(i),
\(v_3(T+p)>v_3(J)\). Put \(G=L+p+Z\). Since \(v_3(L)>v_3(I)\)
by \(v_3(J)>f_3>v_3(W)\), we get \(v_3(G)>v_3(T+p)>v_3(J)\).
Also \(v_1(G)<v_1(P_1)\) since \(v_1(p+Z)<2v_1(h)<v_1(t)\).

In the complete allocation \(W,V,G\), agents~\(1\) and \(3\)
cover each other in full. Both cover \(V\) on deletion since
\(\tau_1(V)=v_1(\widehat{S})<v_1(P_1)\) and \(\tau_3(V)<f_3\).
Agent~\(2\) values \(W\) below \(v_2(P_2)\), so she must strongly
envy agent~\(3\). In particular \(v_2(G)>v_2(V)\). But now
agents~\(2\) and \(3\) can each take either \(V\) or \(G\)
against \(W\), contrary to Lemma~\ref{core:cut}(i).
Hence \(v_3(V)<v_3(J)\).
Since \(v_3(P_2)<f_3\), the conclusion follows from
\eqref{l:recipchoices}.
\end{proof}

\subsection{Choosing a single good to remove}
\label{l:pair}

We now choose the two candidate bundles in the proof sketch
of Lemma~\ref{lem:exchange}. For agent~\(2\), fix an
inclusion-minimal \(\widehat{Q}=T-U+t\subseteq I+t\) that
she prefers to \(P_2\), as permitted by Proposition~\ref{l:whigh}.
We keep this choice of \(\widehat{Q}\) and \(U\) for the rest
of the exchange. For agent~\(1\), recall from
Proposition~\ref{l:magend} that
\begin{equation}\label{eq:failure}
          \tau_3(P_2+t)<v_3(J),\qquad \tau_1(P_2+t)>v_1(T).
\end{equation}
Since \(v_1(P_2)<f_1<v_1(T)\), deleting \(t\) cannot give the
second inequality. Thus agent~\(1\) prefers \(P_2-e+t\) to \(T\)
for some \(e\in P_2\). With only one good removed, we still
need to ensure that \(v_2(P_2-e+t)<f_2\). This will allow
us to apply Lemma~\ref{l:removals} with \(V_0=\{e\}\) and
obtain \(v_3(P_2-e+U)<f_3\), one of the bounds needed in
Lemma~\ref{lem:exchange}.

\begin{lemma}\label{l:singlefind}
There is a good \(e\in P_2\) such that
\[
                    v_1(P_2-e+t)>v_1(T),\qquad v_2(P_2-e+t)<f_2.
\]
\end{lemma}

\begin{proof}
Write \(F_i=P_2-i+t\) for \(i\in P_2\). For a contradiction
suppose that every \(i\) with \(v_1(F_i)>v_1(T)\) satisfies
\(v_2(F_i)>f_2\). For each such \(i\),
\[
 v_1(i)<v_1(t),\qquad v_3(F_i)<v_3(J),\qquad v_2(i)<v_2(t)+\beta.
\]
These inequalities follow from \(v_1(P_2)<f_1\), Proposition~\ref{l:magend}
and \(v_2(F_i)>f_2\), respectively. Since agents~\(1\) and \(2\)
both value \(J\) below their floors, either can take \(F_i\) with
agent~\(3\) holding \(J\). The good \(i\) is unused, so Lemma~\ref{core:unused}(i)
gives \(v_3(T+i)>v_3(J)\). Since \(v_3(I+h)<f_3\), this implies
\begin{equation}
\label{l:Ci}
                  v_3(i)>v_3(h)-v_3(Z)+\gamma.
\end{equation}

In fact for every such \(i\),
\begin{equation}
\label{l:Bi}
            v_2(i)<v_2(t),\qquad v_2(F_i)>v_2(P_2).
\end{equation}
Otherwise \(v_2(i)>v_2(t)\). Replace \(t\) in \(\widehat{Q}\) by \(i\)
and consider the partial allocation \(F_i,T-U+i,J\).
Agent~\(1\) prefers \(F_i\) to both other bundles, since
\(v_1(U)>v_1(t)>v_1(i)\) and \(v_1(J)<f_1\). For agent~\(2\),
\[
 v_2(T-U+i)>v_2(\widehat{Q})>v_2(P_2)>v_2(F_i)>f_2>v_2(J).
\]
Since \(v_3(F_i)<v_3(J)\), if \(v_3(T-U+i)<v_3(J)\) the allocation
would be feasible and agent~\(2\) would witness toward \(F_i\).
Thus \(v_3(T-U+i)>v_3(J)\). Hence \(v_3(i)>v_3(U)\), since \(v_3(T)<f_3\),
and \(v_3(i)>v_3(h)\), since \(T-U\subseteq I\) and \(v_3(I+h)<f_3\).

We can therefore give \(i\) to agent~\(3\) in place of \(h\)
and return \(t\) to agent~\(2\). This gives the complete allocation
\[
             P_2-i+h+U,\qquad \widehat{Q},\qquad L+i .
\]
Agent~\(1\) values her bundle above \(v_1(F_i+h)>v_1(P_1)\)
and both other bundles below \(v_1(P_1)\).
Agent~\(2\) values the first bundle below \(v_2(P_2)\) since
\(v_2(i)>v_2(t)>v_2(U)+\beta\) and \(\beta>v_2(h)\). Also
\(v_2(L+i)<v_2(P_1)+\beta<v_2(P_2)\).
Agent~\(3\) prefers \(L+i\) to \(J\) and covers both other bundles
in full, since \(v_3(\widehat{Q})<f_3\) and
\[
 v_3(L+i)-v_3(P_2-i+h+U)
 =v_3(L+U)-v_3(P_2+h)+2\bigl(v_3(i)-v_3(U)\bigr)>0
\]
by \eqref{l:Klowprice}. This contradicts the nonexistence of a
complete feasible allocation and proves \eqref{l:Bi}.

\smallskip
\noindent\emph{The two cheapest goods for agent~\(1\).}
Let \(a,r\) be the two goods in \(P_2\) that agent~\(1\) values
least, in increasing order. Then \(v_1(F_a)=\tau_1(P_2+t)>v_1(T)\)
by \eqref{eq:failure}, since deleting \(t\) leaves \(P_2\).
We show that agent~\(1\) still prefers the remaining bundle to
\(T\) after we delete \(r\) as well. This will let us use
the two-good case of Lemma~\ref{l:removals}.
If \(\tau_1(F_a)<v_1(T)\), Lemma~\ref{c:sharedtotals} applied to
the bundle \(F_a\) shared by agents~\(1\) and \(2\) gives
\[
 v_1(J+a+T)<2\max\{f_1,\tau_1(F_a)\}<2v_1(T).
\]
Hence \(v_1(J+a)<v_1(T)\). But \(F_a,J+a\) form a support for
agents~\(2\) and \(3\). Indeed \(v_2(J+a)<v_2(P_1+h)<v_2(P_2)<v_2(F_a)\)
by \eqref{l:Bi}, and \(v_3(F_a)<v_3(J)\).
Neither bundle has a deletion worth more than \(v_1(T)\) to agent~\(1\),
contrary to \eqref{eqn:support}.
Thus \(\tau_1(F_a)>v_1(T)\).

Set
\[
 E=P_2-a-r,\qquad \widehat{S}=E+t.
\]
Since deleting \(t\) from \(F_a\) leaves a subset of \(P_2\),
we have \(v_1(\widehat{S})=\tau_1(F_a)>v_1(T)\). In particular
\(v_1(a+r)<v_1(t)\). Thus for either \(i=a,r\) we have
\(v_1(F_i)>\tau_1(F_i)=v_1(\widehat{S})>v_1(T)\), so both
\eqref{l:Ci} and \eqref{l:Bi} apply. By Lemma~\ref{l:removals},
\begin{equation}
\label{l:pairrem}
             v_2(\widehat{S})<f_2,\qquad v_3(\widehat{S})<f_3,\qquad v_3(E+U)<f_3.
\end{equation}

For \(i=a,r\), we claim \(v_3(I+i)<v_3(J+Z)\).
If \(v_3(i)<v_3(h)\), use \(v_3(I+h)<f_3\). If \(v_3(i)>v_3(h)\),
then \(v_3(L+i)>v_3(J)\). Agents~\(2\) and \(3\) holding
\(F_i,L+i\), respectively, meet their floors and do not envy one
another by \eqref{l:Bi}, \(v_2(L+i)<f_2\) and \(v_3(F_i)<v_3(J)\).
Since \(v_2(F_i)>v_2(T+h)\), the omission property at \(h\) gives
\(v_3(T+h)>v_3(L+i)\). This yields
\(v_3(i)-v_3(h)<v_3(T+h)-v_3(J)<v_3(Z)\), proving the claim.

We deduce
\begin{equation}
\label{l:Sband}
              v_1(I+i)<v_1(\widehat{S})<v_1(P_1)\qquad (i=a,r).
\end{equation}
Indeed, if \(v_1(I+i)>v_1(\widehat{S})\), consider the complete
allocation \(I+i,F_i,J+Z\). By the preceding claim and
\(v_3(F_i)<v_3(J)\), agent~\(3\) prefers her bundle to both others.
Agent~\(1\) covers \(F_i\) on deletion since
\(\tau_1(F_i)=v_1(\widehat{S})\), and \(J+Z\) in full since
\(v_1(J+Z)<v_1(T)\). As \(v_2(J+Z)<f_2\), only strong envy by
agent~\(2\) toward \(I+i\) can prevent feasibility. In particular
\(v_2(I+i)>v_2(F_i)\). But then agent~\(1\) prefers both \(I+i,F_i\)
to \(T\), and agent~\(2\) prefers both to \(P_2\). With agent~\(3\)
holding \(J+Z\), this is a common cut, contrary to Lemma~\ref{core:cut}(i).

For the upper bound in \eqref{l:Sband}, suppose
\(v_1(\widehat{S})>v_1(P_1)\). Then \(v_1(t)>v_1(a+r+h)\)
since \(v_1(P_2)<f_1\) and \(v_1(P_1)>f_1+v_1(h)\).
Order \(a,r\) as \(i,j\) so that \(v_3(i)<v_3(j)\).
Give \(\widehat{S},J+j\) to agents~\(1\) and \(3\), leaving \(i\) unused. We have
\(v_1(\widehat{S})>v_1(I+i)>f_1+v_1(i)\) by the lower bound,
\(v_1(J+j)<v_1(P_1)\), and \(v_3(J+j)>\max\{v_3(S),f_3+v_3(i)\}\).
Since \(v_3(\widehat{S})<f_3\), this violates \eqref{l:marktest}.

\smallskip
\noindent\emph{Dividing \(U\) between agents~\(1\) and \(2\).}
We will give \(U-Z\) to agent~\(1\) along with \(\widehat{S}\).
This leaves \(Z\) to compensate agent~\(2\) for replacing \(t\)
in \(\widehat{Q}\) by one of the two removed goods.
For \(i=a,r\) put \(d_i=v_2(t)-v_2(i)>0\).
To bound the value of \(Z\) to agent~\(2\), give \(Z\) to agent~\(3\)
in the complete allocation
\[
                  W,\qquad F_i,\qquad L+i+Z .
\]
Agent~\(1\) covers \(F_i\) on deletion by \eqref{l:Sband},
and \(L+i+Z\) in full since \(v_1(i+Z)<v_1(t)\).
For the latter use
\(v_1(t)-v_1(a+r)=v_1(\widehat{S})-v_1(P_2)>v_1(T)-f_1>v_1(Z)\).
Agent~\(3\) prefers \(L+i+Z\) to \(J\) by \eqref{l:Ci}
and covers both other bundles in full. As \(v_2(W)<v_2(P_2)\),
agent~\(2\) must strongly envy \(L+i+Z\). In particular,
\[
 v_2(P_1)-d_i+v_2(Z)>v_2(P_2)+d_i,\qquad
 v_2(Z)>\beta+2d_i\quad(i=a,r).
\]

Replacing \(t\) in \(\widehat{Q}\) by \(i+Z\) therefore increases
its value to agent~\(2\). Put \(H=U-Z\) and
again order \(a,r\) as \(i,j\) so that \(v_3(i)<v_3(j)\). Consider
\[
                    \widehat{S}+H,\qquad T-H+i,\qquad J+j .
\]
Since \(v_1(U)>v_1(t)\), we have \(v_1(H)>v_1(t)-v_1(Z)\),
which exceeds both
\(v_1(t)/2\) and \(v_1(h)+\delta\) by \eqref{l:wprices}
and \eqref{l:terminal}. Hence
\[
 v_1(\widehat{S}+H)>v_1(T+H)>\max\{v_1(T-H+i),v_1(J+j)\},
\]
using \(v_1(i),v_1(j)<v_1(t)\).
Agent~\(2\) values \(T-H+i\) at \(v_2(\widehat{Q})+v_2(Z)-d_i>v_2(P_2)\)
and \(J+j\) below \(v_2(P_1+h)<v_2(P_2)\).
Since \(d_a+d_r<v_2(Z)\), we have
\[
 v_2(\widehat{S}+H)=v_2(P_2)-v_2(t)+d_a+d_r+v_2(U)-v_2(Z)<f_2
\]
by \eqref{l:Kbasic}. Agent~\(3\) covers \(T-H+i\)
in full since \(v_3(T)<v_3(J)\) and \(v_3(i)<v_3(j)\).
Finally
\[
 v_3(\widehat{S}+H)=v_3(E+U)+v_3(t)-v_3(Z)<v_3(J+j)
\]
by \eqref{l:pairrem}, \eqref{l:Ci} and \(v_3(t)<v_3(h)\).
We have obtained a complete feasible allocation, a contradiction.
\end{proof}

\subsection{Placing the removed good}
\label{l:displace}

Fix \(e\) as in Lemma~\ref{l:singlefind}. The two candidates
\(P_2-e+t\) and \(\widehat{Q}=T-U+t\) both require \(t\).
We keep \(t\) with agent~\(1\) and offer \(e\) to agent~\(3\)
in exchange for a good of \(J\) to give to agent~\(2\). Write
\[
 E=P_2-e,\qquad X_1^*=E+t,\qquad \widehat{M}=L+e,\qquad
 s=v_2(e)-v_2(t) .
\]
Thus \(X_1^*\) is the intended bundle for agent~\(1\), with
\(v_1(X_1^*)>v_1(T)\), \(v_2(X_1^*)<f_2\) and \(s>\beta>v_2(h)\).
Set
\[
                     G=L+U,\qquad \widehat{S}=T-U+e .
\]
Replacing \(t\) by \(e\) in \(\widehat{Q}\) gives \(\widehat{S}\).
Adding \(e\) to \(J\) gives \(\widehat{M}+h\). If agent~\(3\)
then gives up \(v\in L\), she keeps \(\widehat{M}-v+h\).
We first show that agent~\(1\) covers this bundle on deletion
for every such \(v\). We then use \(\widehat{S}\) to show that
agent~\(3\) values \(e\) more than all of \(U\) together.

Apply Lemma~\ref{l:removals} with
\(V_0=\{e\}\), so \(F_0=X_1^*\). Since \(v_2(X_1^*)<f_2\),
we obtain \(v_1(\widehat Q)<f_1\) and \(v_3(E+U)<f_3\).
We can therefore use \eqref{l:transferlow} with \(r=t\).
Together with Lemma~\ref{l:Klow} and \eqref{l:Kbasic}, this gives
\begin{equation}
\label{l:epre}
\begin{gathered}
 v_1(\widehat{Q})<f_1,\qquad v_1(P_2+h)<f_1,\qquad v_1(G)>v_1(P_1),\\
 v_3(\widehat{Q})<f_3,\qquad v_3(E+U)<f_3,\qquad v_3(G)>v_3(P_2+h)>f_3,\\
 v_2(G+h)<f_2,\qquad v_2(\widehat{Q})>v_2(P_2),\qquad v_2(t)>v_2(U)+\beta .
\end{gathered}
\end{equation}
In particular
\begin{equation}
\label{l:epre2}
\begin{aligned}
 &v_1(t)>v_1(e+h),\qquad v_1(\widehat{S})<v_1(\widehat{Q}),\qquad v_1(\widehat{M})<f_1,\\
 &v_2(\widehat{S})=v_2(\widehat{Q})+s,\quad v_2(\widehat{M})=v_2(P_1)+s,\quad v_2(X_1^*+h)<v_2(P_2).
\end{aligned}
\end{equation}
For agent~\(1\), use \(v_1(t)-v_1(e)=v_1(X_1^*)-v_1(P_2)>v_1(h)\) and
\(v_1(\widehat{M})=v_1(P_1)+v_1(P_2)-v_1(X_1^*)<v_1(P_2)+\delta<f_1\).

\begin{lemma}\label{l:Mcap}
Every good \(v\in P_1\) satisfies \(2v_1(v)>\delta\).
For \(v\in L\) we have
\begin{equation}
\label{l:Mdeletion}
       v_1(X_1^*+v)>v_1(\widehat{M}-v+h),\qquad \tau_1(\widehat{M}-v+h)<v_1(T).
\end{equation}
\end{lemma}
\begin{proof}
If \(v_1(P_1-v)>f_1\), either agent~\(2\) or agent~\(3\) can take
\(P_2+h\) with agent~\(1\) holding \(P_1-v\) and \(v\) unused.
Indeed \(v_1(P_2+h)<f_1\), and agents~\(2\) and \(3\) both value
\(P_1\) below their floors. By Lemma~\ref{core:unused}(i),
\(v_1(T+v)>v_1(P_1-v)\). This holds also when \(v_1(P_1-v)<f_1\).
Thus \(2v_1(v)>\delta\).

For \(v\in L\), we get
\[
 v_1(X_1^*+v)>v_1(T+v)>v_1(P_1-v)>v_1(\widehat{M}-v+h)
\]
by \eqref{l:epre2}. Deleting \(h\) or \(e\) from \(\widehat{M}-v+h\)
leaves a subset of \(\widehat{M}\) or \(J\), respectively, both below \(f_1\).
Deleting any other good \(u\in L\setminus\{v\}\) leaves a bundle worth
less than \(v_1(P_1-v-u)<v_1(T)\), since \(v_1(u)+v_1(v)>\delta\).
\end{proof}

It remains to compare \(e\) with \(U\) for agent~\(3\).
Since \(v_3(T)<f_3\), it suffices to show that replacing
\(U\) by \(e\) in \(T\) brings her above her floor.

\begin{lemma}\label{l:Scost}
We have \(v_3(\widehat{S})>f_3\). In particular
\[
 v_3(e)>v_3(U),\qquad v_3(e)>v_3(h),\qquad v_3(X_1^*+h)<f_3 .
\]
\end{lemma}
\begin{proof}
Suppose \(v_3(\widehat{S})<f_3\). Then \(v_3(X_1^*+h)<f_3\) as well.
Otherwise \(X_1^*+h,G\) give a common cut for agents~\(1\) and \(3\) against
agent~\(2\) on \(\widehat{S}\). Indeed \(v_1(X_1^*+h)>v_1(T+h)>v_1(P_1)\),
\(v_1(G)>v_1(P_1)\), \(v_1(\widehat{S})<f_1\) and \(v_3(G)>f_3\),
while agent~\(2\) values both alternatives below \(v_2(P_2)\).
In the complete allocation \(X_1^*+h,\widehat{S},G\), the only
possible violation of EFX is therefore strong envy by agent~\(1\)
toward \(G\). Thus \(\tau_1(G)>v_1(X_1^*+h)\).

Since a deletion of \(G\) suffices, we can choose
\(H\subsetneq G\) inclusion-minimal with \(v_1(H)>v_1(X_1^*+h)\).
Write
\[
 H=(L-V)+U',\qquad V\subseteq L,\qquad U'\subseteq U,
 \qquad \widehat{W}=(T-U'+t)+V.
\]
Then \(H+\widehat{W}=P_1+T\), and \(v_1(H)>v_1(X_1^*+h)>v_1(P_1)\). Thus
\begin{equation}
\label{l:dpre}
        v_1(\widehat{W})<v_1(T),\qquad v_1(U')>v_1(t+V).
\end{equation}
We claim
\begin{equation}
\label{l:dhc}
            v_3(\widehat{W})<f_3,\qquad v_3(H)>v_3(P_2+h).
\end{equation}
Since \(\widehat{W}\) contains \(\widehat{Q}\), \(v_2(\widehat{W})>v_2(P_2)\). If \(v_3(\widehat{W})>f_3\)
then \(v_3(H)<f_3\) since \(v_3(P_1)+v_3(T)<2f_3\).
Now \(\widehat{W},P_2+h\) give a common cut for agents~\(2\) and \(3\) with agent~\(1\)
on \(H\), as \(v_2(H)\le v_2(G)<f_2\),
\(v_1(\widehat{W})<v_1(T)<v_1(H)\) and \(v_1(P_2+h)<f_1\).
Thus \(v_3(\widehat{W})<f_3\). In the complete allocation
\(H,\widehat{W},P_2+h\), agent~\(2\) covers \(P_2+h\) on deletion,
since \(v_2(\widehat{W})>v_2(P_2)=\tau_2(P_2+h)\).
Here \(\tau_2(P_2)<f_2\) by \eqref{l:recap}, so every good in \(P_2\)
is worth more than \(\beta>v_2(h)\) to agent~\(2\).
Only strong envy by agent~\(3\) toward \(H\) can prevent feasibility,
giving the second bound of \eqref{l:dhc}.

Replacing \(G\) by \(H\) in \(X_1^*+h,\widehat{S},G\) gives a
feasible partial allocation. Agent~\(1\) envies agent~\(3\) but
covers \(H\) on deletion by minimality. Agent~\(2\) covers
\(X_1^*+h,H\) in full, and agent~\(3\) values \(X_1^*+h,\widehat{S}\)
below \(f_3\). Applying Lemma~\ref{c:envy} to the edge \(1\to3\)
gives \(v_2((M-S)-H)>2v_2(\widehat{S})\).
Since the unused goods are \(V+(U-U')\), we obtain
\[
 v_2(V+U-U')>v_2(\widehat{S})-v_2(X_1^*+h)>2s-v_2(h).
\]
Adding these goods to \(\widehat{Q}\) gives \(\widehat{W}\), so
\begin{equation}
\label{l:dwb}
 v_2(\widehat{W})>v_2(P_2)+2s-v_2(h)>v_2(P_1)+s+v_2(h)=v_2(\widehat{M}+h),
\end{equation}
by \(v_2(P_2)>v_2(P_1)+v_2(h)\) and \(s>v_2(h)\).

Suppose \(v_3(U')<v_3(e)\). Consider
\[
                   E+U'+h,\qquad \widehat{W},\qquad \widehat{M}-V .
\]
By \eqref{l:dpre}, agent~\(1\) values her bundle above
\(v_1(X_1^*+h)>v_1(P_1)\) and covers both other bundles in full.
Agent~\(2\) also covers both other bundles in full by \eqref{l:dwb} and
\(v_2(E+U'+h)<v_2(P_2)\), the latter since
\(v_2(e)>v_2(t)>v_2(U+h)\). Agent~\(3\) prefers \(\widehat{M}-V\)
to \(H\) and \(P_2+h\) to \(E+U'+h\).
Thus \eqref{l:dhc} gives a complete feasible allocation, a contradiction.

Hence \(v_3(U')>v_3(e)\), and \(V\) cannot be empty.
Indeed, if \(V=\varnothing\), adding \(U-U'\) to agent~\(2\)'s
bundle in the partial allocation gives the complete allocation
\(X_1^*+h,T-U'+e,H\). Both agents~\(1\) and \(3\) prefer \(T\)
to the middle bundle by \eqref{l:dpre}, \(v_1(t)>v_1(e)\) and
\(v_3(U')>v_3(e)\). Agent~\(2\) values it at least as much as
\(\widehat{S}\), and agent~\(1\) still covers \(H\) on deletion by
minimality. This would be a complete feasible allocation.

Since \(V\ne\varnothing\), we can use Lemma~\ref{l:Mcap} to
give \(h\) to agent~\(3\) in the allocation
\[
                   E+U',\qquad \widehat{W},\qquad \widehat{M}-V+h .
\]
Agent~\(2\) covers both other bundles in full by \eqref{l:dwb}
and \(v_2(E+U')<v_2(P_2)\). By \eqref{l:epre},
\(v_3(E+U')<f_3<v_3(P_2+h)\), so \(v_3(U')<v_3(e+h)\). Hence
\[
 v_3(\widehat{M}-V+h)=v_3(H)+v_3(e+h)-v_3(U')>v_3(H)>f_3 .
\]
Together with \eqref{l:dhc} this shows that agent~\(3\) meets her
floor and prefers her bundle to both others.
Finally \(v_1(E+U')>v_1(X_1^*)>v_1(T)>v_1(\widehat{W})\), and agent~\(1\) covers
\(\widehat{M}-V+h\) on deletion by Lemma~\ref{l:Mcap} at any
\(v\in V\), since \(\widehat{M}-V+h\subseteq \widehat{M}-v+h\).
The resulting complete feasible allocation is impossible, proving
\(v_3(\widehat{S})>f_3\).

Since \(v_3(T)<f_3\), this gives \(v_3(e)>v_3(U)\). Also
\(v_3(e)>v_3(h)\) by \(T-U\subseteq I\) and \(v_3(I+h)<f_3\).
Finally
\[
 v_3(U)>v_3(P_2+h)-v_3(L)>v_3(P_2+h)-f_3+v_3(t)
\]
by \eqref{l:epre} and \(v_3(L+t)<f_3\). Thus
\(v_3(X_1^*+h)=v_3(P_2+h)+v_3(t)-v_3(e)<f_3\).
\end{proof}

\subsection{Choosing the replacement}
\label{l:cheapest}

We now choose the good \(z\) that agent~\(3\) gives up in
return for \(e\). Her final bundle will be \(\widehat{M}-z+h\),
where \(\widehat{M}=P_1-t+e\). We take \(z\) to be her cheapest
good in \(\widehat{M}\) and show that \(z\ne e\).

For Theorem~\ref{thm:three}(ii), we want agent~\(3\) to
prefer her bundle even if all of \(U\) goes to either rival.
We already have \(v_3(P_2-e+U)<f_3\) and \(v_3(t)<v_3(h)\).
Since adding \(U\) to agent~\(2\)'s bundle gives \(T+z\)
and \(v_3(T)<f_3\), it suffices to show that
\(v_3(\widehat{M}-z)>f_3\) and \(v_3(z)<v_3(h)\).
For the latter comparison we will use a different deletion
of \(\widehat{M}\), removing agent~\(2\)'s cheapest good.

\begin{lemma}\label{l:Mprices}
Let \(y,z\) be cheapest in \(\widehat{M}\) for agents~\(2\) and \(3\), respectively.
They are distinct goods of \(L\) and
\begin{equation}
\label{l:yz}
\begin{aligned}
 v_2(\widehat{M}-y)&>v_2(\widehat{Q}),  & v_3(\widehat{M}-y)&<f_3, & v_2(y)&>\beta,\\
 v_3(\widehat{M}-z)&>v_3(S),  & v_2(\widehat{M}-z)&<f_2, & v_3(z)&<v_3(h).
\end{aligned}
\end{equation}
\end{lemma}
\begin{proof}
First consider the complete allocation
\[
                    E+U+h,\qquad \widehat{Q},\qquad \widehat{M} .
\]
Agent~\(1\) values her bundle above \(v_1(X_1^*+h)>v_1(P_1)\),
whereas \(v_1(\widehat{Q}),v_1(\widehat{M})<f_1\).
Also \(v_2(E+U+h)<v_2(P_2)\) since \(v_2(e)>v_2(t)>v_2(U+h)\).
Agent~\(3\) prefers \(\widehat{M}\) to \(J\) since \(v_3(e)>v_3(h)\),
and covers both other bundles in full by \(v_3(\widehat{Q})<f_3\) and
\[
 v_3(\widehat{M})-v_3(E+U+h)
   = v_3(G)-v_3(P_2+h)+2\bigl(v_3(e)-v_3(U)\bigr)>0
\]
from \eqref{l:epre} and Lemma~\ref{l:Scost}.
Thus agent~\(2\) must strongly envy \(\widehat{M}\), giving
\(v_2(\widehat{M}-y)=\tau_2(\widehat{M})>v_2(\widehat{Q})>v_2(P_2)\).
Now \(X_1^*+h,\widehat{M}\) form a support for agents~\(1\) and \(2\) by
\(v_1(\widehat{M})<f_1\) and \(v_2(X_1^*+h)<v_2(P_2)\). As \(v_3(X_1^*+h)<f_3\)
by Lemma~\ref{l:Scost}, the support bound \eqref{eqn:support} gives
\(v_3(\widehat{M}-z)=\tau_3(\widehat{M})>v_3(S)\).

Since agents~\(2\) and \(3\) both value \(L=\widehat{M}-e\) below
their floors, \(y,z\in L\). With agent~\(1\) holding \(X_1^*\),
give \(\widehat{M}-y\) to agent~\(2\), leaving \(h,y\) unused.
Alternatively, give \(\widehat{M}-z\) to agent~\(3\), leaving \(h,z\)
unused. In either case both holders meet their floors and neither
envies the other, since \(v_1(\widehat{M})<f_1\),
\(v_2(X_1^*)<f_2\) and \(v_3(X_1^*)<f_3\).
Both prefer their bundles to \(T\), since \(v_1(X_1^*)>v_1(T)\)
and the other holder is inactive. Thus Lemma~\ref{core:unused}(ii)
gives \(v_3(\widehat{M}-y)<f_3\) and \(v_2(\widehat{M}-z)<f_2\).
In particular, \(y\ne z\).

As \(v_2(\widehat{M}-y)=v_2(P_1)+s-v_2(y)>v_2(P_2)\), we have
\(s>v_2(y)+\beta\), so \(v_2(X_1^*+y)<f_2\).
Thus \(v_1(X_1^*+y)<v_1(P_1)\), since otherwise \(X_1^*+y,\widehat{M}-y\)
with spare \(h\) improve the mark by \eqref{l:marktest}.
Here \(v_1(\widehat{M}-y)<f_1\) and \(v_2(\widehat{M}-y)>v_2(P_2)\), and \(X_1^*+y\ne P_1\)
since \(E\ne\varnothing\).
It follows that \(v_1(y)<\delta<v_1(h)\).
Now give \(X_1^*+h,\widehat{M}-y\) to agents~\(1\) and \(2\),
respectively. Since \(v_1(X_1^*)>v_1(T)\) and \(v_1(h)>v_1(y)\),
agent~\(1\) covers \(T+y\) in full. Hence the omission property at
\(y\) gives \(v_2(T+y)>v_2(\widehat{M}-y)>v_2(P_2)\), so \(v_2(y)>\beta\).

If \(v_3(X_1^*+y)>f_3\), either agent~\(1\) or agent~\(3\) can
take \(X_1^*+y\) with agent~\(2\) holding \(\widehat{M}-y\), since
both value \(\widehat{M}-y\) below their floors and \(v_2(X_1^*+y)<f_2\).
With \(h\) unused, Lemma~\ref{core:unused}(i) would imply that
agent~\(2\) strongly envies \(T+h\). Yet she covers \(T+h\) in full,
since \(v_2(\widehat{M}-y)>v_2(P_2)>v_2(T+h)\).
Hence \(v_3(X_1^*+y)<f_3\).
Now \(X_1^*+y,\widehat{M}-y+h\) form a support for agents~\(1\) and \(2\)
by \eqref{l:Mdeletion} at \(y\), so \eqref{eqn:support} gives
\(\tau_3(\widehat{M}-y+h)>v_3(S)\). Since \(v_3(\widehat{M}-y)<f_3\) and
\(z\) is cheapest for agent~\(3\) in \(\widehat{M}-y\), necessarily \(v_3(z)<v_3(h)\).
\end{proof}

We next show that agent~\(2\) prefers \(z\) to \(t\), so
replacing \(t\) in \(\widehat{Q}\) preserves her gain over
\(P_2\). To verify the second condition in \eqref{eqn:close},
we also show that \(t\) is her cheapest good in \(X_1^*\).
Indeed, she values all of \(U\) together less than \(t\).

\begin{lemma}\label{l:tcheap}
The good in \(X_1^*\) that agent~\(2\) values least is \(t\), and
\(v_2(z)>v_2(t)\), \(v_1(z)<v_1(t)\).
\end{lemma}
\begin{proof}
This time give \(X_1^*+z,\widehat{M}-z+h\) to agents~\(1\) and \(3\).
These bundles form a support. Indeed agent~\(1\) prefers her bundle
to the other by \eqref{l:Mdeletion}, and agent~\(3\) prefers hers since
\(v_3(X_1^*+z)<v_3(X_1^*+h)<f_3<v_3(\widehat{M}-z)\).
As \(v_2(y)>\beta>v_2(h)\), \(h\) is cheapest for agent~\(2\) in
\(\widehat{M}-z+h\), so \(\tau_2(\widehat{M}-z+h)=v_2(\widehat{M}-z)<f_2\).
Consequently \eqref{eqn:support} gives \(\tau_2(X_1^*+z)>v_2(S)\).
Since \(v_2(X_1^*)<f_2\), the cheapest good for agent~\(2\) in
\(X_1^*+z\) must be some \(r\in X_1^*\). Thus
\[
 v_2(X_1^*+z-r)>v_2(S),\qquad v_2(z)>v_2(r)+s-\beta>v_2(r),
\]
using \(v_2(X_1^*)=f_2+\beta-s\), \(v_2(S)>f_2\) and \(s>\beta\).

Give \(X_1^*+z-r\) to agent~\(2\) and \(\widehat{M}-z\) to agent~\(3\).
Neither envies the other since \(v_2(\widehat{M}-z)<f_2\)
and \(v_3(X_1^*+z)<f_3\). Both are inactive, so both prefer
their bundles to \(T\). With \(r,h\) unused, Lemma~\ref{core:unused}(ii)
gives \(v_1(X_1^*+z-r)<f_1\), so \(v_1(r)>v_1(z)\).
If \(r\in E\), exchanging \(r\) and \(z\) in the original mark gives
\[
                P_1-z+r,\qquad P_2-r+z,\qquad\text{with spare }h.
\]
Each holder strictly prefers her new bundle to her original one
and values the other holder's bundle strictly less than before.
This improves the mark, contrary to \eqref{l:marktest}. It follows that \(r=t\),
proving the lemma.
\end{proof}

\subsection{Verification of the exchange}\label{step:exchange}
\begin{proof}[Proof of Lemma~\ref{lem:exchange}]
Let \(t,J\) be as defined just before \eqref{eqn:J}. Since
\(v_1(T)<v_1(P_1)<\tau_1(T+h)\), we may choose
\(W=I+h\subsetneq T+h\) inclusion-minimal with \(v_1(W)>v_1(P_1)\)
as in Proposition~\ref{core:red}. For this \(W\), fix
\(\widehat{Q}=T-U+t\subseteq I+t\) as in Section~\ref{l:pair}
and choose \(e\in P_2\) by Lemma~\ref{l:singlefind}.
As in Section~\ref{l:displace}, put
\[
 E=P_2-e,\qquad X_1^*=E+t,\qquad L=P_1-t,\qquad \widehat{M}=L+e.
\]
Let \(z\) be the cheapest good in \(\widehat{M}\) for agent~\(3\).
By Lemma~\ref{l:Mprices}, \(z\in L\). We can therefore give \(t\)
to agent~\(1\), replace it by \(z\) in \(\widehat{Q}\), and give
\(e\) to agent~\(3\) in place of \(z\). Set
\[
 X_1=P_2-e+t,\qquad X_2=T-U+z,\qquad X_3=J-z+e.
\]
Since \(X_1+X_2+X_3+U=P_1+P_2+T+h=M-S\), precisely the goods
in \(U\subseteq T\) remain unallocated.

Since \(X_1=X_1^*\), the choice of \(e\) gives \(v_1(X_1)>v_1(T)\)
and \(v_2(X_1)<f_2\). Since \(X_3=\widehat{M}-z+h\) with \(z\in L\),
\eqref{l:Mdeletion} gives \(\tau_1(X_3)<v_1(T)\).
Also \(v_3(P_2-e+U)<f_3\) by \eqref{l:epre}, and the second line
of \eqref{l:yz} yields
\[
 v_3(X_3-h)>v_3(S)>f_3,\qquad v_2(X_3-h)<f_2,\qquad v_3(z)<v_3(h).
\]
By Lemma~\ref{l:tcheap}, \(v_1(z)<v_1(t)\) and \(v_2(z)>v_2(t)\).
Comparing \(X_2\) with \(\widehat{Q}\) and using \eqref{l:epre} gives
\[
 v_1(X_2)<v_1(\widehat{Q})<f_1,\qquad
 v_2(X_2)>v_2(\widehat{Q})>v_2(P_2).
\]
Finally \eqref{eq:cheap} and Lemma~\ref{l:tcheap} yield
\(v_2(U)<v_2(t)=\min_{a\in X_1}v_2(a)\), as claimed.
\end{proof}

\end{document}